\documentclass[11pt,a4paper]{article}
\usepackage[margin=2.7cm]{geometry}
\usepackage{amsmath,amssymb,amsthm,booktabs,array}
\usepackage[colorlinks,linkcolor=blue,citecolor=blue,urlcolor=blue]{hyperref}

\newtheorem{theorem}{Theorem}
\newtheorem{proposition}{Proposition}
\newtheorem{lemma}{Lemma}
\newtheorem{corollary}{Corollary}
\theoremstyle{definition}
\newtheorem{hypothesis}{Hypothesis}

\newtheorem{condition}{Condition}
\newtheorem{property}{Property}
\newtheorem{definition}{Definition}
\theoremstyle{remark}
\newtheorem{remark}{Remark}

\newcommand{\pr}{\partial}
\newcommand{\vev}[1]{\langle #1 \rangle}
\newcommand{\vep}{\varepsilon}
\newcommand{\hb}{\hat B}
\newcommand{\hB}{B}
\newcommand{\hO}{\hat{\mathcal O}}
\newcommand{\Dh}{\hat\Delta}
\newcommand{\vk}{\varkappa}
\newcommand{\hP}{\hat P}
\newcommand{\hR}{\hat R}
\newcommand{\tL}{\tilde{\mathcal L}}
\newcommand{\cM}{\mathcal M}
\newcommand{\cV}{\mathcal V}
\newcommand{\cZ}{\mathcal Z}
\newcommand{\cY}{\mathcal Y}
\newcommand{\cW}{\mathcal W}
\newcommand{\cX}{\mathcal X}
\newcommand{\cB}{\mathcal B}
\newcommand{\cA}{\mathcal A}
\newcommand{\cL}{\mathcal L}
\newcommand{\Ec}{E_{\rm c}}
\newcommand{\Lp}{\nabla_\perp^2}
\newcommand{\sM}{\mathsf M}
\newcommand{\sQ}{\mathsf Q}
\newcommand{\sL}{\mathsf L}
\newcommand{\sP}{\mathsf P}
\newcommand{\cI}{\mathcal I}
\newcommand{\cR}{\mathcal R}
\newcommand{\bW}{\mathbb W}
\newcommand{\bD}{\mathbb D}
\newcommand{\De}{\mathbb D_{\rm e}}
\newcommand{\lh}{\ell_{\rm h}}
\newcommand{\lc}{\ell_{\rm c}}
\newcommand{\kh}{\vk_{\rm h}}
\newcommand{\kc}{\vk_{\rm c}}
\newcommand{\Ups}{\Upsilon}
\newcommand{\sU}{\mathsf U}
\newcommand{\cS}{\mathcal S}
\newcommand{\Dp}{\Delta_\phi}
\newcommand{\cG}{\mathcal G}

\title{Gradient formula for planar defects of any dimension}
\author{Marten Reehorst$^{1,2}$\\[6pt]
{\small $^1$\,\itshape Department of Mathematics, City St.\ George's, University of London,}\\
{\small\itshape Northampton Square, EC1V 0HB, London, UK}\\[4pt]
{\small $^2$\,\itshape Department of Mathematics, King's College London, Strand, London WC2R 2LS, UK}}
\date{\today}

\begin{document}
\maketitle

\begin{abstract}
We derive a gradient formula for the flow of the couplings of $p$-dimensional planar defects at a bulk fixed point near the critical dimension, with a potential and positive definite inner product without poles in $\vep$, valid to all orders. The proof applies the Ward identity of the conformal Killing vectors preserving a great sphere $S^p\subset S^d$ to the renormalised functional or, for even $p$, its constant-rescaling response. Extra terms from relevant sources are removed by a change of scheme or become, by the Weyl consistency conditions, a symmetric tensor times the vector field. The proof uses finiteness of this functional on the sphere, which we derive from two hypotheses, its flat-space finiteness with the defect and pole-free Weyl variations of the bulk sources. The formula holds for rotationally invariant defects built from the bulk fields, of every integer $p\leq6$ below the critical dimension, in bulks of scalars and Dirac fermions without $\gamma_5$. For lines in four-fermion bulks near two dimensions the bulk fixed point is that of all couplings, evanescent ones included. For scalar bulks we also treat interfaces and boundaries at codimension one, and an interface with its own field. At a perturbative fixed point the potential is $b/(6\pi)$ for surfaces and $6a/\pi^2$ for four-dimensional defects in six dimensions. The method has limits. For a defect with a preferred direction, set by a constant tangential vector coupling, we prove in an example that the potential and the inner product defined on the sphere satisfy no gradient formula. Whether a different inner product gives one is open.
\end{abstract}

\tableofcontents

\section{Introduction}
\label{sec:intro}

The renormalisation group flow of the couplings of a defect in a conformal field theory, at fixed bulk couplings, is known to be irreversible in several dimensions. For boundaries of one-dimensional quantum systems the beta function is the gradient of the boundary entropy~\cite{Friedan:2003yc}, for line defects an entropy function decreases along the flow~\cite{Cuomo:2021rkm} and for surface defects the defect Euler anomaly decreases~\cite{Jensen:2015swa,Shachar:2022fqk}. For four-dimensional defects the defect $a$-anomaly of the ultraviolet fixed point of a unitary flow exceeds that of the infrared one~\cite{Wang:2021mdq}, and a function which decreases along the whole flow is conjectured there. For a defect of general dimension $p$ a candidate is the suitably normalised defect free energy on the sphere~\cite{Kobayashi:2018lil}. We call a function of the couplings which decreases along the flow a \emph{monotone}.

In weakly coupled theories a statement stronger than the existence of a monotone can be asked for, a gradient formula $\pr_a\Pi=G_{ab}\hb^b$ for a beta function $\hb$ of the defect couplings, with a potential $\Pi$ and a symmetric inner product $G$. A beta function is defined up to a rotation of the fields, since a rotation which acts on the couplings only relabels the fields, and we distinguish two choices throughout. The first is the beta function $\hat\beta$ of minimal subtraction. The second is $\hb$, which is $\hat\beta$ plus the rotation of the fields which the bulk theory has at its fixed point~\cite{Reehorst:sphere}.\footnote{Note that in~\cite{Reehorst:sphere} a hat indicates that a vector field includes its term linear in $\vep$, so that $\hat B$ denotes there the vector field of the bulk couplings and $B$ its part which does not depend on $\vep$. In this paper a hat marks the quantities of the defect. We write $\hB$ for the vector field of the bulk couplings, with its term linear in $\vep$, and $\hb$ for the vector field of the defect couplings.} With this rotation $\sigma\hb$ is the change of the couplings under a Weyl rescaling by $\sigma$, and the conformal defects are the zeros of $\hb$ (section~\ref{sec:rotissue}). At a conformal defect $\hat\beta$ need not vanish, and it then moves the couplings by a relabelling of the fields. With a definite inner product the stationary points of the potential are the zeros of the vector field, so that the gradient formula should be asked of $\hb$, and it is for $\hb$ that we prove it. Where the rotation vanishes the two agree. Where it does not, $\hat\beta$ has no gradient formula with a definite inner product, under a condition which we state in section~\ref{sec:ngrot}. A hat marks quantities of the defect, and the corresponding vector field of the bulk couplings is $\hB$.

In~\cite{Reehorst:sphere} we derived gradient formulas for the bulk couplings of weakly coupled theories near their critical dimensions from the Ward identity of the conformal Killing vectors of the sphere $S^d$, applied to a combination of the renormalised functional with its response to a constant rescaling of the metric.\footnote{The gradient property of perturbative renormalisation group flows of bulk couplings is also studied in the independent work~\cite{Benfatto:2026lqx}.} In this paper we apply the method to defects. The bulk is at a fixed point, a zero $g_*$ of its vector field, while the defect couplings $h^a$ run with the vector field $\hb^a$, whose zeros are the conformal defects. We consider \emph{planar defects}, whose support is a plane of dimension $p$ in flat space, or equivalently, by a conformal map, a sphere of dimension $p$. We call a function \emph{regular} if it is a formal power series in the couplings and in $\vep$ without a pole at $\vep=0$, with no claim of convergence, and the order of a term is its degree in the couplings plus its power of $\vep$. Our result is a gradient formula $\pr_a\bar\Pi=\bar G_{ab}\hb^b$ for planar defects of every integer dimension $p$, whose potential $\bar\Pi$ and inner product $\bar G$ are regular, so that the formula can be expanded order by order and has a limit at $\vep=0$. The inner product $\bar G$ is positive definite at order zero for the defects of the class which we describe below.\footnote{The potential $\Pi'$ and the inner product $G'$ which the Ward identity gives directly have the term of order zero $\varpi_pc_{ab}(0)$ in the inner product, with the free two-point matrix $c_{ab}(0)$ of the marginal operators and a constant $\varpi_p$ whose sign $\varsigma_p$ depends on $p$, with $\varsigma_p=1$ for $p=1,2,5,6,\dots$ and $\varsigma_p=-1$ for $p=3,4,7,8,\dots$. In the abstract, the introduction and the conclusions we include this sign in the potential and the inner product, $\bar\Pi=\varsigma_p\Pi'$ and $\bar G=\varsigma_pG'$, which satisfy the same gradient formula. The potential $\Pi'$ and the inner product $G'$ are defined in section~\ref{sec:main}, the sign $\varsigma_p$ in section~\ref{sec:lowmetric} and $\bar\Pi$ and $\bar G$ in Corollary~\ref{cor:normalised}.} We derive the gradient formula from two hypotheses, which we describe below and whose main parts we do not prove in this paper.

We call the coefficients of the operators in the action \emph{sources}. In our derivation we take the sources to be \emph{local}, that is functions of the point, as in~\cite{Reehorst:sphere}, and we use that the theory remains finite after renormalisation for such sources. The sources of the operators which are marginal at the critical dimension we call \emph{couplings}, and they are the coordinates of the gradient formula. The sources of relevant operators we call \emph{relevant sources}, and the background gauge field, which is also a source, we call by its name. The bare sources are the coefficients of the operators in the regularised action. In minimal subtraction each bare source is the corresponding renormalised source plus counterterms, which are poles in $\vep$ with coefficients that depend on the renormalised sources. The renormalised sources are the finite parameters, and the correlation functions are finite when written in terms of them. We write $W_D$ for the renormalised functional of the defect, given by the renormalised functional with the defect minus the one without it. Its Weyl variation has a local anomaly, which comes from the counterterms that do not depend on the fields. On the defect these counterterms are integrals of local densities of dimension $p$, which do not change under a constant rescaling of the metric together with the rescaling of the sources by their dimensions. For even $p$ we therefore work, as in~\cite{Reehorst:sphere}, with the response $W^\sharp_D$ of $W_D$ to such a rescaling, a combination of $W_D$ and its anomaly in which these counterterms cancel. It is finite when $W_D$ is, and its Ward identity has no anomaly\footnote{The reason is the following. Since the counterterms which do not depend on the fields cancel in $W^\sharp_D$, it is given by the regularised functional of the bare action alone, as a function of the bare sources (section~\ref{sec:rescaling}). A conformal Killing vector of the sphere moves the points and rescales the metric. Together with the flow of the renormalised sources, this rescaling only multiplies each bare source by a power of the rescaling factor, and the regularised functional is invariant under the combined transformation.}. For odd $p$ these counterterms vanish (section~\ref{sec:rescaling}), apart from one case which we treat in section~\ref{sec:fermp3}, and we work with $W_D$ itself.

We place the defect on a great sphere $S^p\subset S^d$, the image of the plane under the stereographic map. The conformal Killing vectors which preserve the great sphere give a Ward identity for the defect couplings. The bare couplings contain no curvature terms, so that they, and with them the vector field $\hb$, are the same on the plane and on the sphere. The gradient formula which we derive on the sphere is therefore a statement on the flow of the planar defect. The bare relevant sources do contain curvature terms on the sphere, and the finiteness of the functional there, which the Ward identity needs, has to be derived from the finiteness in flat space. The derivation of~\cite[app.~G]{Reehorst:sphere} covers the functional without the defect, and we extend it to the sources and the curvature terms on the defect (section~\ref{sec:outflat}). Throughout the paper the bulk couplings are fixed at a zero $g_*$ of the bulk vector field, and we study the flow of the defect couplings at this fixed point of the bulk. This is sufficient to classify the infrared phases of a defect. The bulk vector field does not depend on the defect couplings, and a flow of the bulk and defect couplings which ends at a fixed point ends at a zero $g_*$ of the bulk vector field and at a zero of the defect vector field at $g_*$. The possible endpoints are therefore the zeros of the defect flows at the bulk zeros, while the joint flow decides which of them is reached from given initial couplings. A gradient formula for the joint flow of the bulk and defect couplings could still imply further relations among the coefficients of the two vector fields, and we study this question in section~\ref{sec:joint}.

We work in dimensional regularisation at fixed integer $p$, in which the codimension is continued with $d$, and the defect carries no fields of its own. There are two exceptions. In section~\ref{sec:codim} we treat boundaries and interfaces, for which the codimension has to stay equal to one, so that we fix the codimension and continue $p$ instead. In section~\ref{sec:dfield} an interface carries a field of its own. The loops of this field live in $p$ dimensions, so that they are not regulated when only $d$ is continued and $p$ stays an integer. There we again fix the codimension and continue $p$.

The paper has a conceptual and a formal part. Sections~\ref{sec:issues} to~\ref{sec:extraunitarity} explain, without proofs, the issues specific to defects, the conceptual arguments which overcome them, and the extra terms which the relevant sources of a defect add to the Ward identity, with the reason why each extra term can be removed or absorbed into a symmetric inner product. The last of these sections states where the unitarity of the free theory enters. From section~\ref{sec:setting} on we give the formal statements and the proofs.

Our derivation of the gradient formula has two steps. The first is the same for every $p$ (sections~\ref{sec:outkilling} and~\ref{sec:outextra}, with the proofs in section~\ref{sec:generic}). We derive the Ward identity of the Killing vectors in the presence of relevant defect sources, which contains the terms of the gradient formula and one further one-form, added by the relevant sources. We show that the gradient formula with a regular symmetric inner product holds whenever this one-form is $\pr_a\Xi+T_{ab}\hb^b$ with a regular function $\Xi$ and a regular symmetric tensor $T$ which vanish at the zeros of $\hb$.

In the second step we classify the terms which the relevant sources of scalar operators contribute to this one-form, and we show that each such term can be removed or has this form. These terms come from the Weyl variation of a relevant source of dimension $y$, which contains terms that are not proportional to the source. We divide them into two kinds. The derivative terms are those in which derivatives act on the conformal factor $\sigma$, and the constant-$\sigma$ terms are those in which no derivative acts on it. A regular redefinition of the source removes the derivative terms, since at lowest order it is governed by the number $p-y$, the free dimension of the defect operator, which is nonzero for every relevant source, and the Weyl consistency conditions~\cite{Wess:1971yu,Osborn:1989td,Jack:1990eb,Osborn:1991gm} make the flows of the constant-$\sigma$ terms quadratic in $\hb$, so that they can be absorbed into the potential and the inner product without changing them at the zeros of $\hb$ (sections~\ref{sec:extraderiv} and~\ref{sec:extraflow}). We call terms of the one-form with this property \emph{harmless}. A relevant source whose dimension is odd or not an integer has no terms of either kind, since a local scalar built from the couplings, their derivatives in pairs and the curvature has an even dimension. Such a source stays zero under the Weyl variation once it vanishes, and we set it to zero. The counterterms of the defect which do not depend on the fields multiply the identity operator, and we call them the \emph{identity sector}. They cancel in $W^\sharp_D$ by its construction, so that they do not enter the gradient formula (section~\ref{sec:identityissue}). For scalar bulk fields the only relevant source of a vector or tensor operator on the defect, apart from sources of non-integer dimension, is the restriction of the background gauge field of the field rotations, which enters only through the bulk (section~\ref{sec:extratensor}).

These steps need the Weyl variation of the sources to be regular. We derive this from the two hypotheses described below, for a choice of curvature terms of the bare sources, and from the same hypotheses we also derive the finiteness on the sphere (section~\ref{sec:outflat}). The main step is that on the conformally flat backgrounds a local expression which satisfies the consistency condition of two Weyl rescalings, and which vanishes in flat space for the dilatation and the special conformal transformations, is the Weyl variation of a local curvature term.

Our main theorem (presented in section~\ref{sec:main}) gives the gradient formula from two hypotheses of finiteness type, stated in full in section~\ref{sec:hypotheses}. It holds for planar defects whose vertices are monomials in the bulk fields restricted to the defect, of every integer dimension $p$ below the critical dimension $d_c$ of the bulk, in bulks of scalar fields and Dirac fermions with bulk vertices without $\gamma_5$ (section~\ref{sec:defectclass}). The vertices are marginal or relevant at the critical dimension. The coefficients of the marginal vertices are the couplings, whose flow we study, the relevant vertices enter through their sources, and we do not consider irrelevant vertices. For scalar bulks and $p\leq6$ these are all the defects with such vertices which are built from the bulk fields and preserve the rotations along the defect and around it, since the other vertices with these symmetries reduce to monomials, which for several bulk fields is part of the hypothesis on the defect. With fermions the vertices include the restricted fermion bilinears (section~\ref{sec:fermions}). For scalar fields the bulk is of the class of~\cite{Reehorst:sphere}, with a polynomial interaction and any critical dimension $d_c>2$. For scalar bulks we also treat boundaries and interfaces, at fixed codimension one (section~\ref{sec:codim}), and an interface with a field of its own (section~\ref{sec:dfield}).

With Dirac fermions the bulks are those for which~\cite{Reehorst:sphere} constructs the functional, under the two hypotheses for each bulk (section~\ref{sec:fermions}). These are the bulks with Yukawa and quartic couplings in $d=4-\vep$, where the defects have $p=1,2,3$, the bulks with fermions below four dimensions, where they have $p=1,2$, and the bulks with four-fermion couplings near two dimensions, where they have $p=1$. In these bulks the defect can also couple to the fermion fields. A defect vertex with two fermion fields, a fermion bilinear such as $\bar\psi M\psi$ restricted to the defect with a matrix $M$, is irrelevant for $p<d_c-1$ and marginal for $p=d_c-1$. We include the fermion bilinears as couplings where they are marginal, at $p=3$ in $d=4-\vep$, at $p=2$ below four dimensions, where they can be multiplied by scalar fields, and at $p=1$ near two dimensions. At $p=3$ they include the pseudoscalar bilinear, which we define through the chirality on the sphere.

One of these cases comes with a caveat. For $p=1$ in the bulks with four-fermion couplings the hypotheses are stated with the bare couplings of minimal subtraction, which contain the evanescent couplings, and we do not treat the restriction to the physical couplings. For the bulk alone this restriction is treated at $\vep=0$ on the invariant couplings in a forthcoming version of~\cite{Reehorst:sphere}. At $p=3$ the two bilinears with the volume element of the defect are odd under the reflection along the defect. Their inner product at order zero is positive definite in the coordinates with positive two-point functions, which are those of the unitary theory at $\vep=0$, and in these coordinates the terms of the bare functional which are odd in the two couplings are imaginary.

We also study the limits of the method. A constant coupling of a tangential vector operator gives the defect a preferred direction, and such defects are not covered. The special conformal transformations rotate such a coupling, so that its image on the sphere is moved by the rotations of the sphere, and the statement of the main theorem does not hold for such defects (section~\ref{sec:prefdir}).

We show this in an example at $p=3$. For scalar couplings the inner product of the main theorem equals, at the point of vanishing defect couplings, the inner product which the functional on the sphere defines there. On the vector couplings this inner product is proportional to the two-point matrix of the vector operators, whose term of order zero does not vanish. However, the one-loop terms of the flow of the example show that, for a regular gradient formula to hold, the term of order zero of the inner product on the vector couplings has to vanish at this point. The method therefore gives no gradient formula for this defect, and a different construction of the inner product is required. The absorption of the extra terms in the main theorem does not change the inner product at this point, so that it cannot restore a gradient formula. An inner product which begins at a higher order in $\vep$ on the vector couplings is not excluded, and for two fields we find candidates to the orders which we examined. Whether a gradient formula with such an inner product exists at all orders remains open.

The main theorem rests on the two hypotheses mentioned above, which we now describe. The first hypothesis is finiteness with the defect. It states that in flat space the renormalised functional with the planar defect is finite at each order in the sources, for local couplings and relevant sources, when the bare sources have the form of minimal subtraction, that is the renormalised sources plus local counterterms whose coefficients are poles in $\vep$. It also states that on the trivial defect\footnote{We call the defect at vanishing bare couplings and bare relevant sources the \emph{trivial defect}, and the trivial defect in the free bulk the free defect.} the restricted bulk operators need only a multiplicative normalisation.

The second hypothesis concerns the bulk. Its Weyl variations on the conformally flat backgrounds are regular, their terms which are not proportional to the relevant sources vanish at zero couplings, and the bulk is at a zero of its vector field in the divergence scheme of~\cite{Reehorst:sphere}, in which the flows of the bulk relevant sources vanish at the zero. For the $\phi^4$ bulk, at a zero which is a formal power series in a positive power of $\vep$ without constant term, this follows from results of~\cite{Reehorst:sphere}, given the finiteness hypothesis there.

The derivation also uses three properties of the free defect theory. The two-point matrices of the restricted monomials are invertible, no relevant operator has one of the exceptional free dimensions $\tfrac12(p-2)-k$ with an integer $k\geq0$, and the only relevant source of a vector or tensor operator on the defect, apart from sources of non-integer dimension, is the restriction of the background gauge field. We prove them for every defect of this kind (section~\ref{sec:flatward} and appendix~\ref{app:tensors}).

Three points in the statement of the theorem could be taken for further assumptions, and we show that they are not. First, the theorem concerns the flow of the couplings with the relevant sources of odd and of non-integer dimension set to zero. These sources stay zero under the Weyl variation (Lemma~\ref{lem:parity}), so that setting them to zero is consistent. Second, for odd $p$ the derivation uses the invariance of the theory under a reflection along the defect. We prove this invariance (Lemma~\ref{lem:reflection}). Third, the potential and the inner product depend on the scheme of the relevant sources. We prove that a scheme exists in which the gradient formula holds. In this scheme the curvature terms of the bare sources are unique on the conformally flat backgrounds.

Tables~\ref{tab:status} and~\ref{tab:status2} in section~\ref{sec:assumptions} list for each result the hypotheses on which it rests, those which we prove here and those which the forthcoming work~\cite{Reehorst:finite} proves.

Under the two hypotheses we also prove that the inner product $\bar G$ is positive definite at order zero. For every $p$ the term of order zero of $\bar G$ is the two-point matrix of the marginal operators in the free theory times a positive constant $|\varpi_p|$, which we compute (section~\ref{sec:lowmetric}). This two-point matrix is positive definite for the defects of our class, for the two bilinears at $p=3$ named above in the coordinates given there. Hence, for positive free two-point functions, the potential $\bar\Pi$ decreases towards the infrared to all orders wherever $\hb$ does not vanish.

As corollaries of the main theorem we state the gradient formula explicitly for the defects of dimension $p=1$ to $p=6$. We discuss four examples, the line $h_i\phi_i$ and the surface $h_{ij}\phi_i\phi_j$ in multiscalar $\phi^4$ theory, the cubic defect at $p=3$ in $\phi^4$ theory and a defect at $p=4$ in the theory of cubic scalars. The cubic defect is treated with the continued codimension $q=1-\vep$, and it agrees with the cubic interface of~\cite{Harribey:2023xyv}, which has codimension exactly one, only at $\vep=0$. At a zero $h_*$ which is a formal power series in a positive power of $\vep$ without constant term the potential $\bar\Pi$ is $p/V_p$ times the defect free energy $\varsigma_p\log\vev{D}$ of~\cite{Kobayashi:2018lil} for odd $p$, with $\vev{D}$ the expectation value of the defect on the unit sphere. The same holds for the line $h_i\phi_i$, whose zero does not vanish with $\vep$, by the polynomiality in $h$ at each order in $\vep$, and the value of the potential reproduces the defect entropy of~\cite{Cuomo:2021kfm} at leading order. For the line in the Gross--Neveu--Yukawa model it reproduces the defect entropy of~\cite{Giombi:2022vnz} at leading order, including a fermion loop. For the surface the potential is $b/(6\pi)$, with $b$ the coefficient of the Euler density in the defect anomaly~\cite{Jensen:2015swa}. For $p=4$ in six bulk dimensions the potential is $6a/\pi^2$, with $a$ the Euler coefficient in the convention of~\cite{Wang:2021mdq}. The identification of the potential with the Euler coefficient uses a classification of the Weyl-invariant integrals, which is computer-assisted for $p=6$ (section~\ref{sec:euler}), and it needs the curvature counterterms of the defect.\footnote{The gradient formula does not use the two classifications, and neither does the value of the potential at a zero as $p/V_p$ times the functional of the main theorem, which for odd $p$ is the logarithm of the expectation value of the defect on the sphere. They enter only the identification of this value with the Euler coefficient. Section~\ref{sec:euler} and appendix~\ref{app:curv4} describe the computations, and the scripts are part of the ancillary files.} For $p=4$ we construct these counterterms with a second computer-assisted classification, of classical Weyl cocycles, and for $p=6$ with the same classification after a reduction to the defect metric. For $p=4$ in the theory of cubic scalars the identification also needs conditions on the bulk bare sources and a condition on the bulk zero which holds at all real zeros and at the Lee--Yang zero (section~\ref{sec:eulerfixed}). At leading order and for positive free two-point functions the function $\tfrac16\pi^2\bar\Pi$ then interpolates $a$, decreases towards the infrared and has the flows as its gradient lines, and we obtain $a=-\tfrac{125}{839808}\vep^3$ for the defect $\tfrac12h\phi^2$ at the Lee--Yang zero of one cubic scalar.

The setting of the main theorem includes defects whose codimension is one at $\vep=0$, such as the cubic defect at $p=3$, but it continues the codimension to $1-\vep$. Boundaries and interfaces have codimension exactly one, which requires a different continuation, with the codimension fixed and $p$ continued. The two continuations describe the same theory at $\vep=0$ and different theories at $\vep\neq0$. Their vector fields differ at order $\vep$, and for the cubic interface a zero which is real with fixed codimension is imaginary with fixed $p$.

With codimension exactly one the unit normal of the defect is invariant, and the Weyl variations can contain terms with one normal index, such as the mean curvature of the defect and the normal derivatives of the bulk couplings. The regularisation at fixed $p$ continues the codimension, and its integrals depend on the transverse coordinates only through lengths and angles, so that they cannot contain such terms. In section~\ref{sec:codim} we use instead the regularisation with fixed codimension, in which the codimension $q=d-p$ is equal to one and the dimension of the defect is continued, $p=p_c-\vep$ with $p_c=d_c-1$. What has to be shown there is, first, that the terms with the normal vector do not enter the Killing identity and, second, that the parts of the proofs of section~\ref{sec:main} which we established at integer $p$ remain valid at non-integer $p$. We show the first for sources which are even under the reflection of the coordinate normal to the defect, that is for sources which take the same values on the two sides.

The second statement has three parts. We prove that the integrals with the codimension fixed at one are meromorphic in the dimension, as the integrals at fixed $p$ are. We prove the three properties of the free defect theory at non-integer $p$. Finally, some lemmas of the proof are established only at integer $p$, namely those on the potential, the moments and the Weyl cohomology. We show that the proof uses these lemmas only at $\vep=0$, where $p=p_c$ is an integer, and that for $p_c=2$ it does not use them.

Hence the gradient formula holds for interfaces and boundaries under two hypotheses of the same kind as those of the main theorem. The bulk hypothesis is unchanged, and the flat-space finiteness of the functional with the interface or the boundary is now stated in the regularisation with fixed codimension (Hypothesis~\ref{hyp:codim}).\footnote{The hypothesis is stated for the functional with monomial vertices only, and the theorem concerns the flow of this functional. For the cubic interface and the cubic Neumann boundary, minimal subtraction as it is usually performed generates in addition a derivative vertex of the equation of motion. The reduction of this vertex to monomial vertices is not used in the proof of the gradient formula. It is needed only to identify the flow of the theorem with the flow of that minimal subtraction beyond one loop. We give the reduction under a condition on the poles of the integrals (appendix~\ref{app:Yred}), and the forthcoming work~\cite{Reehorst:finite} proves it for a subclass of graphs at vanishing gauge field. Our comparisons of the flows of section~\ref{sec:codim} with the literature are made at one loop, where the flow does not contain the derivative vertex, and section~\ref{sec:firstconstraints} compares two-loop coefficients of the cubic interface, one of which differs through the treatment of this vertex.} For boundaries this covers several bulk fields, each with a Neumann or a Dirichlet condition. The couplings of such a boundary contain only the Neumann fields. Indeed, the Dirichlet fields vanish at the boundary, and the operators built from their normal derivatives are irrelevant when the change of sign of the Dirichlet fields is a symmetry (section~\ref{sec:codimbdy}). A boundary with Dirichlet fields only therefore has no couplings, and the theorem is empty for it.

As an example of a boundary we consider the cubic coupling $\tfrac1{3!}h\phi^3|$ at a Neumann boundary of $\phi^4$ theory with one field, whose flow has a real zero when the bulk is at its Wilson--Fisher zero. At a zero the potential is, by the theorem, a multiple of the free energy of the boundary on the unit sphere. Under the premises of the theorem we find $-\log\vev{D}=\vep^2/288$ at this zero at leading order, relative to the boundary without the cubic coupling. At a boundary of the sextic bulk with Neumann fields the bulk generates the boundary coupling of $\phi^4|$, so that the bare boundary coupling does not vanish at the renormalised coupling $h=0$. The theorem holds there as well, with the potential defined relative to the boundary at $h=0$. Without the reflection in the normal direction the transmission couplings $\phi_i\pr_n\phi_j|$, of weight zero, are added for $d_c=3,4,6$ under a hypothesis of holomorphy of the flat integrals near the line, which we carry to the sphere. With fixed codimension a defect can also carry fields of its own. We treat one example, an interface of $\phi^4$ theory with one bulk field, one interface field $\hat\phi$ and the couplings $\hat\phi^6$ and $\hat\phi^2\phi^2$. For this interface the gradient formula holds under the bulk hypothesis and the flat-space finiteness of its functional (Hypothesis~\ref{hyp:dfield}), with three relevant directions tuned to zero (section~\ref{sec:dfield}). There the interface free energy at leading order agrees with the formula of~\cite{Fei:2015oha}.

The positive definiteness of $\bar G$ at order zero follows from the positivity of the two-point matrix of the marginal operators in the free defect theory, and this positivity holds because the free scalar fields are unitary. The unitarity of the free fields enters at one more place. Our proofs of the three properties of the free defect theory use the positivity of the free propagator and the dimension $\tfrac12(d_c-2)$ of the free field. The derivation of the gradient formula does not use unitarity otherwise, and in particular not at the fixed point. At $\vep\neq0$ the theories are not unitary~\cite{Hogervorst:2015akt}, and every statement on a sign concerns the term of order zero or the leading term of a formal power series.

The theorems therefore cover fixed points which are not unitary (section~\ref{sec:nonunitary}). At the Lee--Yang point of the cubic theory the bulk coupling is imaginary, while the free fields are unitary and the inner product is positive definite at order zero. For lines and surfaces in the ${\rm O}(N)$ model at non-integer $N$ the gradient formula holds by continuation in $N$, and for the surface with $N<1$ we show that the inner product is indefinite at order zero. For free bulks which are not unitary, such as scalars with higher derivatives, our proofs of the three properties do not apply, and the properties become further conditions of the theorem. In an example of such a bulk the two-point matrix of the marginal operators is indefinite (section~\ref{sec:nonunitaryfree}).

The gradient formula with a regular potential and a regular inner product constrains $\hb$ only from a certain order on. For one coupling, and for linear flows which are self-adjoint with respect to the inner product at order zero, it is not a condition on $\hb$, and its content lies in the identification of the potential and the inner product with data on the sphere. With several couplings the formula is, order by order, a linear system for the coefficients of the potential and of the inner product, whose solvability can require linear relations among the coefficients of $\hb$ in minimal subtraction. In the examples we find that at the lowest orders it requires only relations which follow from the symmetry of the tensors of couplings, and that for generic coefficients the first further relations appear at order three or four, for $p=3,4$ under an assumption on the form of the terms which the relevant sources add to the inner product (section~\ref{sec:firstconstraints}). We computed the coefficients which enter 14 of these relations in three examples. All of them hold, which gives six independent checks of the theorems together with their hypotheses, while the other relations remain predictions. The gradient formula holds at all orders, and its proof uses none of these computations at finite order.

The vector field $\hb$ contains a rotation of the fields by a constant antisymmetric matrix, which is built from the bulk couplings at the bulk zero and by which $\hb$ differs from the beta function $\hat\beta$ of minimal subtraction. We show that this rotation is needed for a definite inner product. For positive free two-point functions, and where the matrix does not vanish, the beta function $\hat\beta$ has no regular gradient formula whose inner product is definite at order zero, under a condition on the linear term of $\hb$ on the couplings concerned (Proposition~\ref{prop:ngrot}). In the tests above the matrix vanishes at the orders which we consider.

The setting includes a free bulk. A defect of a free bulk with monomial vertices of degree three or higher is a long-range model on the defect, a model of fields whose kinetic term is a fractional power of the Laplacian, as in the description of the long-range Ising model of~\cite{Paulos:2015jfa}. The hypothesis on the bulk holds for these free bulks, so that under the hypothesis of finiteness with the defect our theorems give a gradient formula at all orders for these models, for the beta function of minimal subtraction without a rotation, and for odd $p$ and for $p=2$ the value of the potential at a fixed point is given by the partition function on the sphere relative to the free model (section~\ref{sec:longrange}). For the quartic interaction a gradient formula was previously found through three loops in~\cite{Benfatto:2026esr}.

We accompany the paper with computer checks, which appendix~\ref{app:checks} describes. They include the computation of the coefficients in the tests above. In addition they verify, with symbolic $p$, the Weyl consistency conditions for sources of dimension two and, on a list of structures, of dimension four, and the change of scheme of the relevant sources on the sphere. They also verify the value of the potential at a fixed point of a defect in the free bulk for $p=1,\dots,6$, which agrees with~\cite{Giombi:2023dqs} through order $\vep^5$.

The paper is organised as follows. Sections~\ref{sec:issues} to~\ref{sec:extraunitarity} describe the argument without proofs and point to the sections of the formal part. Section~\ref{sec:issues} lists the issues which arise when the sphere method of~\cite{Reehorst:sphere} is applied to a defect, each with the smallest example in which it occurs. Section~\ref{sec:outline} outlines the argument which resolves them. Section~\ref{sec:extra} goes through the classes of extra terms which the Weyl variation of a defect source can contain, and explains why they do not obstruct the gradient formula. Section~\ref{sec:extraunitarity} states where the unitarity of the free theory enters.

In the formal part, section~\ref{sec:setting} fixes the setting and states the hypotheses, and section~\ref{sec:bareprops} collects the properties of the bare functional. Section~\ref{sec:generic} derives the Killing identity and the gradient formula under a condition on the extra one-form, and computes the inner product of the free defect. Sections~\ref{sec:classes} to~\ref{sec:flows} classify the terms of the Weyl variation and treat the derivative terms and the constant-$\sigma$ terms. Sections~\ref{sec:weyl} and~\ref{sec:sphere} derive the regularity of the Weyl variation and the finiteness on the sphere from flat space, and section~\ref{sec:main} contains the main theorem.

The following sections concern the value of the potential and the examples. The defect has counterterms which are proportional to the identity operator, such as the Euler density of the defect. They drop out of the functional to which we apply the Ward identity (section~\ref{sec:rescaling}), so that the gradient formula does not need their form, and they matter only for the value of the potential at a fixed point. Section~\ref{sec:eulerfixed} classifies the Weyl-invariant integrals among them for $p=2,4,6$, and with this classification it identifies the potential at a fixed point with the Euler coefficient of the defect anomaly for $p=2,4,6$, and with the logarithm of the defect expectation value for odd $p$. Section~\ref{sec:cases} fixes the sign of the potential and of the inner product, which gives $\bar\Pi$ and $\bar G$, and then states the main theorem for $p=1,\dots,6$ as one corollary, with the examples to which it applies.

Section~\ref{sec:nogo} discusses when the gradient formula constrains the coefficients of $\hb$, with the bulk at its zero. It shows that the field rotation inside $\hb$ is needed, determines the cases in which the formula implies no relation among the coefficients, and derives the first relations which it does imply, together with their tests. Section~\ref{sec:joint} considers the joint flow of the bulk and defect couplings away from the bulk zero. It shows that, under conditions on the one-loop terms, the block of a regular joint inner product on the defect couplings vanishes at order zero, and that a monotone of the joint flow nevertheless exists as a formal series, under conditions which we state.

Section~\ref{sec:nonunitary} treats three kinds of theories without unitarity. These are bulk fixed points at complex couplings, families continued in a parameter, such as the ${\rm O}(N)$ model at non-integer $N$, and free theories which are not unitary. Only for the last kind do the properties of the free defect theory have to be verified directly, and for the last two the inner product at order zero can be indefinite. Section~\ref{sec:longrange} states the results for long-range models, which are the defects of a free bulk. Section~\ref{sec:codim} treats boundaries and interfaces, section~\ref{sec:dfield} an interface with a field of its own, and section~\ref{sec:fermions} defects in bulks with Dirac fermions. Section~\ref{sec:scope} lists the assumptions of the results with their status, states which planar defects of scalar bulks the results cover, and discusses the limitations and the open cases, including defects with a preferred direction. Section~\ref{sec:conclusions} contains our conclusions.

The longer proofs are in the appendices. Appendices~\ref{app:defectmero} to~\ref{app:flat} belong to the proofs of section~\ref{sec:main}. They prove the meromorphy of the integrals with defect points (appendix~\ref{app:defectmero}), the Weyl consistency conditions (appendix~\ref{app:relations}), the lemma on the Weyl cohomology (appendix~\ref{app:coh}), and the regularity of the vector field and of the Weyl variations in flat space (appendix~\ref{app:flat}). Appendix~\ref{app:defectmero} also treats defect vertices with derivatives and the integrals with fermion lines between defect points, which section~\ref{sec:fermions} uses. Appendix~\ref{app:beyond} shows that in our setting the only relevant source which is not a scalar is the restriction of the bulk gauge field, and how the method treats two cases outside the setting of the main theorem, which occur for free bulks without unitarity and for fields localised on the defect. Appendices~\ref{sec:coordinates} and~\ref{app:onerel} treat relevant sources which are used as coordinates, together with the couplings. Appendix~\ref{app:codim} contains the proofs at codimension one, among them the reduction of the derivative vertex and the proofs for the interface with its own field and for the couplings of weight zero, and appendix~\ref{app:curv4} the classification of the Weyl-invariant integrals at $p=4$ and the construction of the curvature counterterms at $p=4$ and $p=6$. Appendix~\ref{app:checks} describes the computer checks, whose scripts are in the ancillary files.

\section{Issues specific to defects}
\label{sec:issues}

In this section we explain what changes when the sphere method of~\cite{Reehorst:sphere} is applied to the couplings of a defect. We state each issue with the smallest example in which it occurs, and in parentheses we point to the section of the formal part in which we treat it. The bulk argument is the following. The renormalised functional is finite by assumption, and its Weyl variation has a local anomaly. On $S^d$ a conformal Killing vector $v=-\nabla\sigma$, with $\sigma=b\cdot X$ a harmonic of degree one, combined with the Weyl rescaling by $\sigma$, changes every bare source by its weight. Here the weight $w$ of a bare source is the number for which the bare action is invariant when the metric is multiplied by $e^{2\sigma}$, with constant $\sigma$, and the bare source by $e^{-w\sigma}$. The Ward identity is applied to a combination of the renormalised functional with its response to a constant rescaling of the metric, which in minimal subtraction is the same combination of the bare functional alone, without counterterms. This combination is invariant under the change. We let the couplings depend on the point and take the part of its Ward identity which is linear in their deviation from a constant value. This part is a gradient formula for the bulk couplings at that constant value, to all orders in the couplings.

\subsection{Bulk couplings at a fixed point}
\label{sec:bulkfixed}

A defect on $S^p\subset S^d$ preserves only the conformal Killing vectors of $S^d$ which map $S^p$ to itself. Besides the rotations which preserve $S^p$, these are the vector fields $v=-\nabla\sigma$ with $\sigma=b\cdot X$, where $b$ is a vector parallel to the defect, $b_\perp=0$ (section~\ref{sec:spheredata}). The restriction $\hat\sigma$ of such a $\sigma$ to $S^p$ is a linear function of the embedding coordinates of $S^p$, a harmonic of degree one, so that the Ward identity tests the defect couplings along the first harmonics of $S^p$. When the bulk couplings are not at a zero of the bulk vector field they run, and in the Ward identity they have to vary along $\sigma$ together with the defect couplings. The identity then contains the first variation of the defect functional in a bulk direction and the bulk vector field acting on it, and with them the one-point functions of the bulk operators in the presence of the defect, which give a term that is not of gradient form. Section~\ref{sec:jointissue} explains what we know on this joint space of bulk and defect couplings. Everywhere else we keep the bulk at a zero $g_*$ of its vector field $\hB$, with vanishing gauge field and relevant bulk sources, which is part (b) of Hypothesis~\ref{hyp:bulk} (section~\ref{sec:hypotheses}), and we study the flow of the defect couplings with the defect vector field $\hb$ at fixed $g_*$.

The coefficients of the bare defect sources are pure poles in all couplings, that is power series in the couplings whose coefficients are polynomials in $1/\vep$ without constant term, and our statements of regularity concern formal power series in $(h,g,\vep)$. We define all coefficients at general bulk couplings and prove their regularity there, and only then evaluate them at $g_*$. The bulk relevant sources, which we set to zero, must also remain zero under the Weyl rescalings of the sphere which the Ward identity uses. This holds in the divergence scheme of the bulk relevant sources of~\cite[sec.~4.5]{Reehorst:sphere}, where their Weyl variation at vanishing relevant sources is quadratic in $\hB$ and vanishes at $g_*$.

\subsection{Great sphere}
\label{sec:greatsphere}

The defect sits on a great sphere $S^p$, the intersection of $S^d$ with a linear subspace of dimension $p+1$ through its centre. It has vanishing extrinsic curvature, and we use that the conformal Killing vectors above are tangent to it. By the rotations of $S^p$ the one-point functions of the defect operators at constant couplings are constants, and for $p\geq2$ the second variation in two first harmonics, the harmonics of degree one, is a multiple of the Euclidean product (section~\ref{sec:killing}). We find that integrals over $S^p$ of local expressions in $\sigma$ reduce to numbers times $\int\hat\sigma f$, and the dimension of the bulk enters only through the normal Laplacian, $\Lp\sigma=-q\sigma$ on $S^p$ with $q=d-p$. In the relations among the data on the sphere the bulk dimension $d$ of~\cite{Reehorst:sphere} is replaced by $p$, through $\hat\nabla\cdot v=p\,\hat\sigma$.

\subsection{Integrals with defect points}
\label{sec:defectintegrals}

In dimensional regularisation at fixed integer $p$ we use the regularised integral of~\cite{Reehorst:sphere}. A term of the functional with $n$ bulk points $X_i$ is integrated over the parallel coordinates $X_{i\parallel}$ in the unit ball of $\mathbb R^{p+1}$, with the weight $|X_{i\perp}|^{q-2}$ of the lengths of the transverse parts, and over the entries of the Gram matrix $U_{ii'}=X_{i\perp}\cdot X_{i'\perp}/(|X_{i\perp}||X_{i'\perp}|)$ of the directions of the transverse parts. For our proofs we need only bulk sources which are functions of the coordinates along the defect and of the distance from it. For such sources the integrand depends on the transverse parts only through their lengths and this matrix. Section~\ref{sec:defect} gives the precise class. The defect points $Y_j\in S^p$ have vanishing transverse components, so that their distances to the bulk points and to each other do not involve the transverse angles, and we add them to the integral unchanged,
\begin{equation*}
\begin{aligned}
\int\prod_{i=1}^nd\mu_d(X_i)\prod_{j=1}^{\hat n}d\mu_p(Y_j)\,F=\prod_{l=0}^{n-1}{\rm vol}_{q-l}&\int\prod_{i=1}^nd^{p+1}X_{i\parallel}\,|X_{i\perp}|^{q-2}\int_{U>0}\prod_{i<i'}dU_{ii'}\,(\det U)^{\frac{q-n-1}2}\\
&\times\int\prod_{j=1}^{\hat n}d\mu_p(Y_j)\,F \, ,
\end{aligned}
\end{equation*}
with the normalisations ${\rm vol}_{q-l}$ of~\cite{Reehorst:sphere}. The codimension $q=d-p$ enters only as a parameter of the measure, so that the integral is defined for non-integer $d$, and in integer $d$ it is the ordinary integral with the defect sources multiplied by $\delta(X_\perp)$ (section~\ref{sec:barefunctional}). The bare functional must be covariant under the conformal maps of $S^d$ which preserve $S^p$, and invariant under the rotations of $S^p$, also with points on the defect (section~\ref{sec:points}).

\subsection{Bare defect sources}
\label{sec:baredefect}

Besides the renormalised couplings and relevant sources, the bare couplings and bare relevant sources of the defect contain the bulk couplings at the points of the defect, derivatives of the couplings, and in curved space curvature terms. The curvature terms are not fixed by flat space, which is why the regularity of the Weyl variation has to be derived (section~\ref{sec:finissue}). The bare defect couplings depend on the bulk couplings restricted to the defect, which we denote by a vertical bar, as in $g|$. For the line $h_i\phi_i$ in multiscalar $\phi^4$ theory the bare coupling is $h_0=h+L_h(h,\lambda|)$, where $h$ is the renormalised coupling and $L_h$ is the counterterm, which in minimal subtraction is a pure pole in $\vep$ and at first order in $\lambda$ is cubic in $h$. For defects with relevant sources the bare relevant sources contain derivatives. For the cubic defect $h_{ijk}\phi_i\phi_j\phi_k$ on $p=3$ in the $\phi^4$ bulk in $d=4-\vep$, the graph with three propagators between a defect vertex at $\hat y$ and a bulk vertex $\lambda_{ijkl}\phi_i\phi_j\phi_k\phi_l$ at $x$ diverges as $|x-\hat y|^{-3(d-2)}$ near the defect, and its pole is proportional to $\int h_{ijk}\Box(\lambda_{ijkl}\phi_l)$ on the defect. The bare source of $\phi$ restricted to the defect therefore contains $\hat\nabla^2$ and the normal Laplacian of the bulk coupling. In curved space it contains in addition curvature terms, which flat space does not fix.

The bare couplings $h_0^a$ and the bare relevant sources $s_{t,0}$ multiply the defect operators in the regularised action. In minimal subtraction they are the renormalised couplings and relevant sources plus counterterms with poles in $\vep$. We call the number $\ell_D$ of fields of which a defect operator is the product its \emph{number of legs}, so that $\phi_i\phi_j$ has two legs. For a defect operator with $\ell_D$ legs the bare coupling or bare relevant source has the weight $p-\ell_D\Dp$, where $\Dp=\tfrac12(d-2)$ is the dimension of the free field. The number of legs enters only here. The weight exceeds the dimension $y$ of the source at $\vep=0$ by $\vep k$ with a number $k$, where $y=0$ for a marginal coupling.

\subsection{Defect functional}
\label{sec:functionalissue}

Let $W_0$ be the bare functional, the regularised integral of the bare action. We apply the Ward identity to the response $W^\sharp_D$ of the renormalised defect functional to a constant rescaling of the metric. This response can be written through the bare functional alone. We define the operator $\Ec$ which multiplies each term of $W_0$ by the sum of the numbers $\vep k$ of the bare couplings and bare relevant sources which the term contains. When the bare defect sources vanish at $h=s=0$, the response $W^\sharp_D$ is the difference between $\Ec W_0$ with the defect and $\Ec W_0$ without it (section~\ref{sec:identityissue}). Hence $W^\sharp_D$ contains no counterterm density, so that its Ward identity has no anomaly. We write $W^\flat_D$ for the difference of $W_0$ with and without the defect, which we use for odd $p$, and $F_D$ for the functional of the Ward identity (section~\ref{sec:rescaling}).

\subsection{Relevant defect sources}
\label{sec:relevantissue}

We distinguish the relevant sources by their dimension $y$. Sources of odd dimension occur already for the surface in $\phi^4$ theory, where the source of $\phi_i|$ has $y=1$, and sources of non-integer dimension for the line in the sextic theory in $d=3-\vep$, where the source of $\phi|$ has $y=\tfrac12$. We set these sources to zero, which is consistent for the following reason. When they vanish, the Weyl variation of a source is a local scalar built from the couplings, the curvature, the sources of even dimension and derivatives. The derivatives enter in pairs, since the tangential derivatives carry one index each and are contracted with each other, and since with the codimension continued the normal directions carry no invariant vector. Such a scalar therefore has even dimension, while the variation of a source has the dimension of the source. Hence the variation of a source of odd or non-integer dimension vanishes, and these sources stay zero (section~\ref{sec:blocks}). Setting them to zero excludes no defect, since the gradient formula is a statement at vanishing relevant sources, which in minimal subtraction is their critical value. The sources of even dimension vanish there as well, but their Weyl variation does not, as we now describe.

The other relevant sources have even dimension $2\leq y<p$, which needs $p\geq3$. For the line and the surface we therefore only meet odd and non-integer sources, while from $p=3$ on there are relevant defect sources of even dimension. The smallest example is again the cubic defect on $p=3$, where the restricted field $\phi_i|$ has dimension one and its source $s_i$ has dimension $y=2$. The Weyl variation of such a source is not proportional to the source itself. For $y=2$ it reads
\begin{equation*}
\delta^{\rm W}_\sigma s=-\sigma(y-\Ups)s-\sigma\big[\mathsf d_I\hat\nabla^2g^I+\mathsf e_{IJ}\hat\nabla g^I\cdot\hat\nabla g^J+\bar\eta\hR+\dots\big]-2\theta_I\hat\nabla\sigma\cdot\hat\nabla g^I-\bar\tau\hat\nabla^2\sigma-\dots \, ,
\end{equation*}
where $\Ups$ is a matrix without term of order zero, $g^I=(h^a,g^\alpha|)$ are the defect couplings and the restricted bulk couplings, $\hR$ is the curvature scalar of the defect, the coefficients $\mathsf d_I,\mathsf e_{IJ},\bar\eta,\theta_I,\bar\tau$ are functions of the couplings, and the dots stand for terms with the bulk curvature, normal Laplacians, the bulk relevant sources and the gauge field (section~\ref{sec:levels}). The inhomogeneous terms contain curvature, derivatives of the couplings and derivatives of $\sigma$. At $s=0$ they do not vanish, and they enter the Ward identity as a one-form $n_a$, which the gradient formula of the line and the surface does not have. In the bulk the same happens for the mass source, and~\cite[sec.~4]{Reehorst:sphere} removes it with the divergence scheme and a proposition on the flows. On the defect the same holds with $p$ in place of $d$. The adaptations are that the restricted bulk couplings are among the coordinates, that the bare source of a source of higher dimension contains the defect sources of lower dimension, which we call its \emph{lower sources}, and that the restricted bulk sources enter the variations. We discuss them in section~\ref{sec:extra}.

\subsection{Restricted bulk operators}
\label{sec:restricted}

We assume that the defect carries no fields of its own (section~\ref{sec:defect}). Every defect operator is then a composite of the bulk fields restricted to the defect, and the relevant defect operators are restricted bulk composites such as $\phi_i|$ and $(\phi_i\phi_j)|$. (We study one example of a defect that goes beyond this class later, in section~\ref{sec:dfield}.) We meet three questions which do not arise in the bulk. First, a term of a bulk source which is localised on the defect, proportional to $\delta(x_\perp)$, is the same as a defect source, and we assign it to the defect source (section~\ref{sec:blocks}). Second, at $h=0$ the defect consists of the relevant sources of restricted renormalised bulk operators, and their bare sources may contain terms built from the bulk couplings and their derivatives at the points of the defect and from the restricted bulk relevant sources, so that the defect at vanishing renormalised couplings and sources need not be the trivial defect. The gradient formula needs only that the parts of these terms which are independent of the restricted bulk relevant sources have no part of degree zero in the couplings, which follows from flat finiteness (section~\ref{sec:flatstep}). Their vanishing, which makes the defect at vanishing renormalised couplings and sources the trivial defect and which we use for the identification with the defect anomaly, does not follow from bulk finiteness, and we derive it from a finiteness statement on the trivial defect, which is part (b) of the first hypothesis of section~\ref{sec:hypotheses}. Third, the step from flat finiteness to the regularity of the Weyl variation isolates the variation of each source through the two-point function of its operator at vanishing couplings. This requires that the defect operators are primaries of the trivial defect with nondegenerate two-point matrices, which is not automatic for the restriction of a bulk operator. A restricted composite with normal derivatives, such as $(\Lp\phi)|$, is not a primary in general, while a restricted monomial in the fields is a primary, and these monomials have positive two-point matrices (section~\ref{sec:flatward}). The defect vertices of our setting are such monomials, so that the requirement holds. Vertices with normal derivatives lie outside the setting of the main theorem, and we discuss them in section~\ref{sec:nottreated}.

The relevant sources are also generated by the flow on curved backgrounds. In flat space at constant couplings every inhomogeneous term contains a derivative, a curvature or a bulk relevant source, so that $s=0$ is invariant there in every scheme. On the sphere the flow of the source for constant $\sigma$, $\kc$ in the notation of section~\ref{sec:outkilling}, contains the curvature terms of its variation, and in minimal subtraction it need not vanish at a zero of $\hb$. The change of scheme which removes the contribution of the derivative terms maps the point $s=0$ of the new scheme to the constant source $s=u_0(h)$ of the old one on the unit sphere, a curvature term which vanishes in flat space, and finiteness on the sphere is needed at such constant sources (section~\ref{sec:conditions}).

\subsection{Identity sector}
\label{sec:identityissue}

The defect can carry counterterms proportional to the identity, local scalars of dimension $p$ on the defect, which form the density $\cX_D$. For the surface $h_{ij}\phi_i\phi_j$ in the $\phi^4$ bulk the density contains $\hat\nabla h\cdot\hat\nabla h$, a term with the normal Laplacian of the bulk couplings and a term linear in the mass source. For even $p$ the curvature gives in addition the Euler density of the defect. Curvature terms of the submanifold, including its extrinsic curvature, also occur in the conformal anomaly of surface observables in holography~\cite{Graham:1999pm}. We note that these terms give the renormalised defect functional $W_D$ a local Weyl anomaly. For even $p$ we apply the Ward identity, as in the bulk, to the response $W^\sharp_D$ of $W_D$ to a constant rescaling of the metric at fixed dimensionless sources (section~\ref{sec:functional}). We show that every term of $\cX_D$ is invariant under this rescaling and drops out, so that $W^\sharp_D$ is a function of the bare sources alone, in which each term of the bare functional is multiplied by the sum of the terms $\vep k$ of the weights of its bare sources (section~\ref{sec:rescaling}). For odd $p$, at vanishing odd and non-integer sources, a scalar of dimension $p$ can only be built with the Levi-Civita tensor of the defect, and such a term is odd under a reflection along the defect. With one exception, the vertices of the defects which we consider contain no Levi-Civita tensor, and we show that the bare functional is then invariant under the reflection (section~\ref{sec:rescaling}). Hence $\cX_D=0$ for odd $p$, so that $W_D$ itself has no anomaly, and we apply the Ward identity to it. The exception is a pair of fermion bilinears at $p=3$ in the bulks with fermions, whose vertices contain the Levi-Civita tensor of the defect. For them $\cX_D$ can contain a term with the Levi-Civita tensor, which is built from first derivatives of the couplings and from the gauge field and contains no curvature. We show that the Weyl variation of the integral of this term is regular, and that the gradient formula holds for these defects as well (section~\ref{sec:fermp3}).

\subsection{Field rotations}
\label{sec:rotissue}

In the bulk the vector field $\hB$ is the beta function up to an infinitesimal rotation $\xi(g)$ of the fields, and the Weyl variation of the background gauge field contains a one-form $\tilde\rho_I$ times $\pr g^I$~\cite{Reehorst:sphere}. On the defect one may ask for an independent rotation generated by the defect couplings, or for a term $\sigma\tilde\rho_a\hat\nabla h^a$ in the variation of the gauge field. We show that neither occurs. The bulk bare sources do not depend on the defect, and a term localised on the defect in the gauge field would be the source of a restricted current, which has dimension $d_c-1$, with $d_c$ the critical dimension of the bulk. For $d_c-1\geq p$, which holds for integer $d_c$, the current is marginal or irrelevant on the defect, and for $d_c-1<p$, which needs a non-integer $d_c$, its source has a non-integer dimension and stays zero, while a term $\sigma\tilde\rho_a\hat\nabla h^a$ has dimension one (section~\ref{sec:vecfield}). At $g_*$ the bulk one-form multiplies $\pr g=0$, so that at constant bulk couplings and vanishing gauge field the gauge field does not vary at all. The only trace of the rotations is the constant $\xi_*=\xi(g_*)$ inside $\hb$, so that the conformal defects are the zeros of the rotated vector field.

\subsection{Finiteness on the sphere}
\label{sec:finissue}

The gradient formula needs the functional on the unit sphere and its first and second variations around constant couplings and constant relevant sources to be regular. In the bulk this follows from flat-space finiteness in two steps~\cite[app.~G]{Reehorst:sphere}. The first step uses the Weyl covariance of the functional. On a conformally flat background the metric is rescaled to the flat metric along a path, while the sources change by their Weyl variation, so that the functional on the background is expressed through the flat functional at the transported sources. This step is available when the conformal factor of the background differs from one only in a compact region. The sphere is not such a background, since the conformal factor of the stereographic projection does not have compact support. The second step, which we call the \emph{localisation}, removes this obstruction. When all sources vanish near one point of the sphere, the conformal factor can be changed near this point without changing the functional, so that in the stereographic projection from this point the first step applies. For general sources each source is split into pieces of small support, and finitely many such pieces always leave a point of the sphere outside all supports.

On the defect the same argument needs two new ingredients. First, the sources must be allowed to depend on all coordinates along the defect. We therefore use the class $\cS_p$ of functions of $x_\parallel\in\mathbb R^p$ and $|x_\perp|^2$, which is the smallest class of the regularisation of~\cite{Reehorst:sphere} with this property. In the localisation the pieces are then cut out with functions of the coordinates along the defect, and the point lies on $S^p$, so that the defect is mapped to the plane. Second, the path needs the Weyl variation of every defect source on the backgrounds to be regular, including its curvature terms, which flat space does not fix. We therefore derive the regularity of the Weyl variation from flat-space finiteness (section~\ref{sec:weyl}) so that finiteness on the sphere follows (section~\ref{sec:spherefin}).

\subsection{Content of the gradient formula}
\label{sec:nogoissue}

The gradient formula of the preceding sections has a regular potential and a regular symmetric inner product whose term of order zero is nondegenerate, and definite for positive free two-point functions, with the bulk couplings at a zero of the bulk vector field. In this subsection we describe what a formula of this kind implies for the vector field $\hb$.

We first derive a condition which every such formula obeys. Let $\hb$ have no term below order two in the couplings and $\vep$ together, the linear term $-\vep kh$ being of order two. Let $\hb^{[2]}$ be its term of order two and $\cG_0$ the term of order zero of the inner product, a constant matrix. The lowest order of a gradient formula $\pr\Pi=\cG\hb$ then reads $\pr\Pi^{[3]}=\cG_0\hb^{[2]}$, with $\Pi^{[3]}$ the term of order three of the potential, and the gradient of a function is a closed one-form. Hence $\cG_0\hb^{[2]}$ is closed, for every regular potential and inner product. This condition is unchanged by a regular change of coordinates which is the identity at lowest order and by a change of the scheme of the relevant sources (section~\ref{sec:nogotest}).

At a zero of $\hb$ every gradient formula has a stationary potential and a symmetric product of the inner product with the derivative of $\hb$. Hence the potential is constant along a curve of zeros of $\hb$, that is along a conformal manifold of defects, and at a real zero a real inner product which is definite at order zero excludes complex scaling dimensions to all orders, as real Puiseux series, that is series in fractional powers of $\vep$ (section~\ref{sec:nogotest}).

The beta function of minimal subtraction is $\hat\beta=\hb+\xi_*h$, and it does not contain the rotation $\xi_*$ which $\hb$ contains. We show that this rotation is needed. Let the two-point matrix of the marginal operators in the free defect theory be positive definite, and let $\xi_*$ be nonzero on a block of couplings on which the linear term of $\hb$ is a multiple of the identity. Then $\hat\beta$ has no gradient formula whose inner product is definite at order zero (section~\ref{sec:ngrot}). The matrix $\xi_*$ is antisymmetric and commutes with the symmetries of the bulk zero. It therefore vanishes on a block of couplings which is irreducible under these symmetries and on which only the multiples of the identity commute with them. Hence the condition can hold only on blocks which carry an invariant antisymmetric matrix, as the real form of a complex representation does, or for couplings without such a symmetry.

In some cases the gradient formula is not a condition on $\hb$. With one marginal coupling every regular $\hb$ is a gradient with a constant inner product, so that the existence of some potential and some inner product says nothing about $\hb$. The same holds for linear flows which are self-adjoint with respect to $\cG_0$, for one constant relevant source used as a coordinate together with marginal couplings, and for the defects with matrix couplings in the free bulk, where $\hb$ is a polynomial in the matrix $h$ (section~\ref{sec:empty}).

In these cases the main theorem still has content, since it concerns a specific potential and a specific inner product, those defined by the functional on the sphere. It states that this inner product $G'$ is regular, that with this potential it satisfies the gradient formula, and that the potential takes the value $p\,\cW_F/V_p$ at the fixed points, with $\cW_F$ the value of the functional on the unit sphere at constant couplings and $V_p$ the volume of $S^p$. Under the two hypotheses and for a positive free two-point function, $\varsigma_p\Pi'$ decreases towards the infrared near the trivial defect to all orders, where $\varsigma_p$ is the sign of the free inner product (section~\ref{sec:ngrot}).

In the examples with several couplings we find that the conditions of lowest order are implied by the symmetry of the free correlators, such as the total symmetry of the three-point coefficients. We find with computer assistance that the first relations among the coefficients of $\hb$ which do not follow from the symmetry of the tensors of couplings alone appear at order three or four in the examples, and we test 14 of them in section~\ref{sec:firstconstraints}, which give six independent checks with nonzero terms. Finally, for positive free two-point functions the negative inner product at $p=3,4$ is not an obstruction to monotonicity, since it makes $-\Pi'$, and not $\Pi'$, decrease towards the infrared (section~\ref{sec:ngrot}).

\subsection{Joint flow}
\label{sec:jointissue}

The gradient formula of the preceding sections holds with the bulk couplings at a zero of the bulk vector field. Away from such a zero the bulk couplings run, and we can ask for a formula of the same kind on the joint space of bulk and defect couplings. There the flow is triangular, since the bulk vector field does not depend on the defect couplings, while the defect vector field depends on the bulk couplings from one loop on, where they enter through the anomalous dimension of the defect operator.

The condition of lowest order of section~\ref{sec:nogoissue} applies to the joint vector field as well, so that $\cG_0$ times the term of order two of the joint vector field is closed for every regular joint potential and inner product. We call the block of the inner product on the defect couplings its \emph{defect block}, and the block between the bulk and the defect couplings its \emph{mixed block}. The mixed components of the condition relate the defect block of $\cG_0$ to the mixed block. They force the mixed block to vanish between couplings of different weights, and for equal weights under a condition on the one-loop terms, and the defect block then vanishes on the directions into which the bulk couplings feed the defect vector field at lowest order (section~\ref{sec:ngjoint}). The defect block can therefore be nonzero only from order one on, and a requirement of definiteness has to be put on each block at the first order at which it does not vanish.

We study the question in two examples, both for the surface $h_{ij}\phi_i\phi_j$ in the ${\rm O}(N)$ model in $d=4-\vep$ (section~\ref{sec:ngjoint}). In the first the defect coupling is the singlet, $h_{ij}=h\delta_{ij}$. With $\lambda/(16\pi^2)$ and $h/\pi$ as couplings the vector fields are $\hB=-\vep\lambda+\tfrac13(N+8)\lambda^2$ and $\hb=-\vep h+\tfrac13(N+2)\lambda h+{\rm O}(h^2)$, and the condition above forces the defect and the mixed entries of $\cG_0$ to vanish for $N\neq-2,-14$. For $N\neq-2,-8,-14$ we prove that the joint flow obeys a regular gradient formula to all orders, whose inner product can be chosen positive definite at leading order on the whole plane of the couplings scaled by $\vep$, with a defect block which starts at order two. The proof is an induction on the order, which shows that the equation for the potential and the inner product has a solution at every order, and it does not use the sphere. It applies to every vector field with the linear and the one-loop terms of the model, so that the formula implies no relation among the coefficients.

In the second example the coupling is the full symmetric matrix $h_{ij}$ and $N\geq2$. Here we prove that no regular gradient formula has an inner product whose leading nonzero order is nondegenerate at certain joint zeros. At the joint zeros with a free bulk and $h$ proportional to a projector, a bulk coupling and a defect coupling have the same scaling dimension, as series in $\vep$, and the bulk coupling feeds the defect coupling. The matrix of first derivatives of the joint vector field at the zero then has a Jordan block, and the defect block of every regular joint inner product is degenerate there to all orders. Hence a gradient formula with a nondegenerate inner product cannot be proved for joint flows in general.

A monotone of the joint flow, that is a function which decreases along it, does not need a gradient formula. We show that a monotone exists, as a formal series, when the bulk and the defect gradient formulas have inner products which are definite at leading order and the zeros of the leading-order bulk flow are nondegenerate, whatever the zeros of the defect flow, and that resonances do not obstruct it (section~\ref{sec:ngjointmono}).

\subsection{Codimension one}
\label{sec:codimissue}

Boundaries and interfaces have codimension one, and at $q=1$ the unit normal is an invariant. Structures with one normal index then become scalars or tangential vectors, among them the mean curvature of the defect and the normal derivatives of the bulk couplings, the bulk relevant sources and the conformal factor. The mean curvature varies as $\delta\mathcal K=-\sigma\mathcal K+p\,\pr_\perp\sigma$, with $\pr_\perp$ the derivative along the unit normal, so that a counterterm with $\mathcal K$ leaves a term $\pr_\perp\sigma$ in the Weyl variation of a source. The same term occurs for a boundary with the Robin condition $(\pr_\perp+s)\phi=0$, which interpolates between the Neumann condition at $s=0$ and the Dirichlet condition at large $s$. We call $s$ the \emph{Robin parameter}, and the condition is Weyl covariant when $s$ varies as $\delta s=-\sigma s+\Dp\,\pr_\perp\sigma$. Our regularisation, with $p$ fixed and $q$ continued, has no such terms. There the codimension is $1-\vep$ and not one, the integrals of section~\ref{sec:barefunctional} depend on the transverse coordinates only through lengths and angles, and a structure with a single normal index cannot be formed. A defect whose codimension is one at $\vep=0$ is therefore treated in this regularisation as a defect without a distinguished normal, as the cubic defect at $p=3$ is, and the terms which are specific to a boundary or an interface are absent.

For this reason boundaries and interfaces are treated with a different regularisation, that of fixed codimension, $q=1$ and $p=p_c-\vep$, which~\cite{Harribey:2023xyv} uses for the cubic interface, with sources, backgrounds and conformal factors even in the normal coordinate. On this class every structure with an odd number of normal indices vanishes on the defect, and every conformal factor which the argument uses has $\pr_\perp\sigma=0$ there, so that the terms with the normal vector do not occur in any step (section~\ref{sec:codimnormal}). What changes is the regularisation. The weights of all defect couplings and relevant sources drop by $\vep$ compared with fixed $p$, and the density $\cX_D$ acquires the Weyl weight $-\vep$. We show that the integrals at $q=1$ are meromorphic with the line of evaluation outside their poles, by the argument at fixed $p$, in which at a boundary the lines to image points enter the normal quadratic form as edges of negative sign. The properties of the free defect theory hold, and the analytic lemmas enter only through the leading poles at $\vep=0$, and not at all for $p_c=2$. Hence the gradient formula at codimension one follows from the hypotheses of the main theorem, in their form at codimension one, for interfaces with vertices built from the restricted bulk fields, for Neumann boundaries and for an interface with a field of its own (section~\ref{sec:codimthm}). For the cubic interface and the cubic Neumann boundary minimal subtraction generates the vertex $Y(\pr^2\phi)|$ of the equation of motion, which is not a monomial vertex. The theorem concerns the functional with monomial vertices, and its proof does not use this vertex. The reduction of the vertex to monomial vertices is needed only to identify the flow of the theorem with the flow of that minimal subtraction beyond one loop. We give the reduction under a condition on the location and the order of the poles of the integrals (appendix~\ref{app:Yred}). For the cubic interface the forthcoming work~\cite{Reehorst:finite} proves it at vanishing gauge field and without this condition for a class of graphs, which contains those in which at most one leg of the vertex ends at each bulk point and none at a defect point. It is open for the boundary and for the remaining graphs. At a Neumann boundary of $\phi^4$ theory the cubic coupling is the only marginal monomial coupling, and under the premises of the theorem the boundary free energy relative to the Neumann boundary is $\vep^2/288$ at leading order (section~\ref{sec:codimbdy}). The cubic defect at $p=3$ of section~\ref{sec:cases} has codimension $1-\vep$, and it is related to the cubic interface only through the $\vep$-expansion, in which both reduce to the same theory at $\vep=0$. The linear terms of the two vector fields differ at order $\vep$, so that their zeros differ at leading order, and for one field with the Wilson--Fisher bulk the zero is real with fixed codimension and imaginary with fixed $p$ (section~\ref{sec:codimcubic}).

\subsection{Fields of the defect}
\label{sec:dfissue}

A defect with fields of its own needs a regulator for the loops of these fields, which the continuation in $d$ at fixed $p$ does not provide. With fixed codimension the dimension of the defect is continued together with $d$, and the loops are regulated. In a $\phi^4$ bulk a defect field then has marginal couplings only on the interface, with $p=3-\vep$. We treat one example, the interface with one bulk field $\phi$, one interface field $\hat\phi$ and the two marginal couplings $\hat\phi^6$ and $\hat\phi^2\phi^2$. For this interface the gradient formula holds, with a regular potential and a regular inner product, under the bulk hypothesis and the flat-space finiteness of its functional (section~\ref{sec:dfield}). We do not treat interfaces with several fields.

The steps of the proof which change are the following. The lines of the defect field join defect points and enter only the parallel part of the Gaussian integral, so that the integrals are meromorphic with the line of evaluation outside their poles by the argument for boundaries and interfaces. The integrals on the continued sphere are flat integrals in a stereographic chart, since the Jacobian of the chart in the Gram variables does not depend on the continued dimension, and the lemmas which separate local structures enter only through the leading poles at $\vep=0$, where the interface has one continued direction. The rescaling of the defect field which removes its kinetic counterterms enters the bare couplings as well as the bare relevant sources, and it keeps their form.

\section{Outline of the argument}
\label{sec:outline}

In this section we describe the argument which overcomes the issues of section~\ref{sec:issues}, without proofs. We use the objects and names of the formal part, and in parentheses we point to the sections in which we make each step precise.

\subsection{Killing identity}
\label{sec:outkilling}

We call the Ward identity of the conformal Killing vectors which preserve $S^p$ the \emph{Killing identity}. We start from the renormalised defect functional $W_D$ on the spheres, whose Ward identity has a local anomaly from the counterterms of the identity sector. We apply the identity to $F_D$, which is the response $W^\sharp_D$ of $W_D$ to a constant rescaling of the metric, or $W_D$ itself for odd $p$, and which we write through the bare sources alone, since the counterterms of the identity sector drop out of it (section~\ref{sec:functional}). We vary the couplings and the relevant sources by
\begin{equation*}
\delta h=\hat\sigma\hb-v\cdot\pr h \, , \qquad \delta s=\delta^{\rm W}_\sigma s-v\cdot\pr s \, ,
\end{equation*}
where $\delta^{\rm W}_\sigma s$ is the Weyl variation of the relevant source, and the bulk sources in the same way. In each variation the first term is the change under a Weyl rescaling of the metric by $\sigma$, and the second is the change under the diffeomorphism along $-v$. Together they change a bare source $\chi_0$ of weight $w$ by
\begin{equation*}
\delta\chi_0=-w\sigma\chi_0-\cL_v\chi_0 \, ,
\end{equation*}
with $\cL_v$ the Lie derivative along $v$. The Weyl rescaling by $\sigma$ is undone by the diffeomorphism, since $\cL_v\gamma=2\sigma\gamma$, so that the metric stays that of the unit sphere and only the couplings and relevant sources move.\footnote{The sphere is compact and $v$ is smooth on all of it, so that the diffeomorphism needs no condition at infinity, as in~\cite{Reehorst:sphere}. In flat space the invariance under diffeomorphisms holds for vector fields of compact support, while a conformal Killing vector grows at large distances, which is why~\cite{Reehorst:phi4} showed that the correlation functions decay sufficiently fast.} Hence $F_D$ is invariant, and the identity holds as an identity of Laurent series in $\vep$ without anomaly. We expand it to first order in $\delta h=\hat\sigma e_b$, with $e_b$ a unit vector in the space of couplings, around constant couplings and at vanishing relevant sources. With the value $\cW_F(h)$ of $F_D$ at constant $h$, its second variation $\Lambda_{ab}$ in two harmonics of degree one, the volume $V_p$ of $S^p$, the potential $\Pi_F=V_p^{-1}(p+\hb\cdot\pr)\cW_F$ and the inner product $G_{ab}=V_p^{-1}\pr_a\pr_b\cW_F-\Lambda_{ab}$, we obtain
\begin{equation*}
\pr_a\Big(\Pi_F-\sum_s\kh\cdot m\Big)=G_{ab}\hb^b-n_a \, , \qquad n_a=\sum_s\Big[\kh\cdot\big(\pr_am-\Lambda_{sa}\big)+\ell_{{\rm h}a}\cdot m\Big] \, ,
\end{equation*}
which we derive in section~\ref{sec:killing}. Here $m$ is the one-point function of a relevant source on $S^p$ and $\Lambda_{sa}$ its second variation with a coupling. The quantities $\kh$ and $\lh$ are local. They are the flow of the source and a one-form of the couplings, defined by the integrals over $S^p$ of the inhomogeneous Weyl variation $\cV_\sigma$ of the source at $s=0$ for a harmonic $\sigma$ (section~\ref{sec:spheredata}). The same integrals for constant $\sigma$ define $\kc$ and $\lc$, and the bilinear part of $\cV_1$ in the derivatives of $\delta h$ defines a symmetric form $\cM_{ab}$. These five quantities are all that the sphere sees of the extra terms.

\subsection{Extra one-form}
\label{sec:outextra}

Without relevant sources $n=0$, and the identity is the gradient formula $\pr_a\Pi_F=G_{ab}\hb^b$ with $G$ symmetric. In flat space at constant couplings the point $s=0$ is invariant, so that $\hb$ is the full flow there, and the relevant sources enter only on curved backgrounds such as the sphere. With relevant sources the one-form $n_a$ contains non-local data, the one- and two-point functions $m$ and $\pr_am-\Lambda_{sa}$, multiplied by the local data $\kh$ and $\lh$. We cannot compute the non-local data, so we have to bring the local data into a form in which $n_a$ is a gradient plus a symmetric tensor contracted with $\hb$. We use two words for this. We call an extra term harmless if it does not obstruct the gradient formula and leaves the potential and the inner product unchanged at the zeros of $\hb$. A term can be harmless in two ways. In the first a regular redefinition of the relevant sources, that is a change of scheme, removes its contribution to $n_a$ altogether. In the second its contribution is absorbed into the potential and the inner product. We call a term of $n_a$ \emph{removable} if its contribution is $\pr_a\Xi+T_{ab}\hb^b$ with regular $\Xi$ and regular symmetric $T$, since then $\Xi$ can be added to the potential and $T$ subtracted from the inner product. This is the property which the removable tensors of~\cite{Reehorst:phi4,Reehorst:sphere} have after contraction with the vector field. A removable term is harmless when $\Xi$ and $T$ vanish at the zeros of $\hb$. We show in section~\ref{sec:generalgrad} that, if also the flows $\kh$ are regular, $\pr_a\Pi'=G'_{ab}\hb^b$ with $\Pi'=\Pi_F-\sum\kh\cdot m+\Xi$ and $G'=G-T$, regular and symmetric, where $G'$ equals $G$ at the zeros of $\hb$, and $\Pi'$ equals $\Pi_F$ at those zeros at which also the flows $\kh$ vanish. This step uses neither the value of $p$ nor the bulk theory.

\subsection{Quadratic terms}
\label{sec:outquad}

The one-form $n_a$ is harmless if $\lh=0$ and the flow is quadratic in the vector field, $\kh=\hb^K\mathcal H_{KL}\hb^L$ with a regular symmetric $\mathcal H$. Then $n_a=z_{aKL}\hb^K\hb^L$ with $z_{aKL}=(\pr_am-\Lambda_{sa})\cdot\mathcal H_{KL}$, and an algebraic identity writes it as $S_{aL}\hb^L$ with a symmetric $S$ proportional to $\hb$ (section~\ref{sec:generalgrad}). The quadratic form is essential. A flow which is merely regular and vanishes at the zeros of $\hb$, such as $\kh=c_a\hb^a$, gives $n_a=(\pr_am-\Lambda_{sa})\cdot c_b\hb^b$, which is in general not a symmetric tensor contracted with $\hb$. Note also that the statement that $\mathcal H$ is regular is not trivial, since the linear term of $\hb$ is of order $\vep$ and a generic regular function divided by $\hb\hb$ has poles.

We reach this form in two steps, as in the bulk~\cite[sec.~4]{Reehorst:sphere}, in which a regular redefinition of the source removes the derivative terms and the Weyl consistency conditions make the flows of the constant-$\sigma$ terms quadratic in $\hb$ (sections~\ref{sec:extraderiv} and~\ref{sec:extraflow}, with the proofs in sections~\ref{sec:derivative} to~\ref{sec:flows} and the main theorem with relevant sources in section~\ref{sec:mainthm}).

\subsection{Regularity from flat space}
\label{sec:outflat}

These steps need that the coefficients of the Weyl variation of the sources are regular on the conformally flat backgrounds $\cB$, which is Property~\ref{c:reg} of section~\ref{sec:conditions}. Flat-space finiteness fixes only the part of a variation which flat space sees. A Weyl rescaling of flat space by a general conformal factor $\sigma$ gives a curved background. Only for two kinds of conformal factor can the rescaling be undone by a change of coordinates, so that the background is again flat space with the defect on the plane. These are $\sigma=1$, which belongs to the dilatation, and $\sigma=2b\cdot x$ with $b$ along the plane, which belongs to the special conformal transformations that preserve the plane. The variation of a source is linear in $\sigma$, and we call its values in flat space for these two conformal factors its \emph{visible part}. Terms of the variation which vanish for these two conformal factors in flat space, such as the curvature terms and the terms with second derivatives of $\sigma$, do not contribute to the visible part. Flat-space finiteness therefore does not determine whether their coefficients are regular, and their regularity depends on the curvature terms of the bare sources, which have to be chosen. The bulk argument of~\cite[app.~G]{Reehorst:sphere} has the same two parts. The visible part of the variation of the mass source is shown to be regular by the flat Ward identity with separated sources and a lemma on potentials, as below. The terms of the variation which are not visible in flat space depend on the curvature counterterms of the bare mass source and of the counterterm density. In the bulk there are only a few such counterterms, and~\cite{Reehorst:sphere} constructs them explicitly, one coefficient at a time, so that these terms are regular as well. On the defect the number of curvature terms is not bounded. It grows with the dimension $y$ of the source, since more local scalars of dimension $y$ can be built from the curvature, and a source of higher dimension has in addition curvature terms which multiply its lower sources, such as $s_2\hR$ for a source of dimension four. An explicit construction of each coefficient, as in the bulk, is therefore not available. We replace it by a statement on the Weyl cohomology of $\cB$ which holds for sources of every dimension. It gives the curvature terms at once and also makes them unique on $\cB$.

The statement concerns classical cocycles. We call the rescaling of the metric and of the sources by their dimensions, with the couplings held fixed, the \emph{classical Weyl variation}. A classical cocycle is a local expression, linear in the conformal factor $\sigma$, which satisfies the consistency condition of two classical Weyl variations. The statement is that on $\cB$, which is a single orbit of flat space under the Weyl rescalings, a classical cocycle whose visible part vanishes is the classical variation of a local curvature term (section~\ref{sec:coh}).

We use this statement to construct the curvature terms of the bare sources by induction on the degree in the couplings and on the order of the pole in $\vep$. Each step has three parts. First, the leading pole of the variation of a source is a classical cocycle. Two full Weyl variations commute, so that the variation satisfies a consistency condition. The full Weyl variation differs from the classical one through the terms in which the couplings change by $\sigma\hb$ and through the anomalous terms of the sources. In the consistency condition these terms either lower the order of the pole or raise the degree in the couplings, so that they act on parts of the variation which are already regular, and for the leading pole the condition reduces to the classical one. Second, the visible part of this cocycle vanishes. This follows from the flat Ward identity with a test source far from the support of the other sources, the orthogonality of the free two-point functions and the potential lemma which we describe below (sections~\ref{sec:flatward} and~\ref{sec:flatstep}). Third, by the statement on the cohomology the leading pole is then the variation of a local curvature term, which we subtract from the bare source (Theorem~\ref{thm:regW} in section~\ref{sec:flatstep}, with the proof in appendix~\ref{app:regW}).

This gives the regularity of the variations for a choice of curvature terms of the bare sources which are pure poles and unique as functions on $\cB$ (section~\ref{sec:flatstep}). The finiteness on the sphere then follows, as in the bulk~\cite[app.~G]{Reehorst:sphere}, by transporting the flat functional along a path of backgrounds and localising on $S^p$ (section~\ref{sec:spherefin}).

The potential lemma says that a function with compact support whose potential with the kernel $|x|^{-2\Dh}$ vanishes outside the support is zero. It holds for every positive exponent $\Dh$ except the values $\Dh=\tfrac12(p-2)-k$ with an integer $k\geq0$, which we call \emph{exceptional}. For $k=0$ this is the dimension of a free field in $p$ dimensions, for which the kernel $|x|^{-2\Dh}$ is the Green function of the Laplacian of the plane, so that the potential of $\hat\nabla^2\psi$ vanishes outside the support of $\psi$, and for $k\geq1$ the same holds with a power of the Laplacian. At an exceptional exponent the potential lemma leaves free a part of the counterterm which the poles of the functional linear in a far source do not see. In our setting this does not happen, since no relevant defect operator has an exceptional dimension (section~\ref{sec:flatward}). Exceptional dimensions occur outside the setting of the main theorem, for free bulks which are not unitary and for fields localised on the defect. For these cases we state a condition which fixes the free part of the counterterm, and which we then assume (appendix~\ref{app:excdim}). It asks that the moments with which the other sources couple to the operator of the source, which we call its \emph{effective couplings}, be regular.

The formal part is organised along these steps, and section~\ref{sec:main} collects them. From flat finiteness, a few properties of the free theory, the bulk at a zero and defect vertices without derivatives of the fields, and with the scheme fixed by these steps, it derives the properties of the functional of section~\ref{sec:conditions}, the regularity of the Weyl variations and the gradient formula with a regular symmetric inner product, for every $p$, at vanishing odd and non-integer sources.

\subsection{Potential at a fixed point}
\label{sec:outfixed}

At a zero $h_*$ of $\hb$ the potential $\Pi'$ takes the value $p\,\cW_F(h_*)/V_p$. The functional $\cW_F$ is a formal power series in $h$ and $\vep$, so that we have to say when it can be evaluated at $h_*$. This is the case when $h_*$ vanishes with $\vep$, that is when it is a formal power series in a positive power of $\vep$ without constant term. Each power of $\vep$ in the value then receives contributions from finitely many powers of $h$. For a zero with a constant term every power of $h$ contributes to each power of $\vep$, and the value would be an infinite sum, whose convergence we do not control. The zero of the line $h_i\phi_i$ in $\phi^4$ theory is of this second kind, since it tends to a nonzero value as $\vep\to0$. For the line the evaluation is possible for another reason. At the bulk zero the coefficient of $\vep^n$ of the potential $\Pi_F$ is a polynomial in $h$ of degree at most $2n+2$. The coefficient of $\vep^n$ of the inner product $G$ is likewise a polynomial in $h$, of degree at most $2n$. Each power of $\vep$ therefore again receives finitely many contributions (section~\ref{sec:corollaries}).

For odd $p$ the functional $F_D=W_D$ is the renormalised defect functional, and the value is $p/V_p$ times the logarithm of the expectation value of the defect on the unit sphere. For even $p$ the functional $W^\sharp_D$ is the response of the renormalised functional to a change of the radius, which at a fixed point is the integrated defect anomaly. The integrand of this anomaly is a local expression in the curvature and the sources. Its integral is invariant under the Weyl rescalings of the backgrounds when the sources of dimension two vary homogeneously at the fixed point, that is without inhomogeneous terms in their Weyl variation. We show that these sources can be redefined so that they do. The Weyl consistency conditions give the redefinition, and it does not require a division by an anomalous dimension (section~\ref{sec:homsources}). The classification of the Weyl-invariant integrals then shows that the integrated anomaly is a multiple of the Euler coefficient (sections~\ref{sec:euler} and~\ref{sec:potentialfix}). The identification of the potential at a fixed point with the Euler coefficient needs two further properties. The first is the finiteness of the renormalised functional on the backgrounds, which requires the curvature counterterms of the defect. We construct them for $p=2$, for $p=4$ in six bulk dimensions and for $p=6$. The second is that the bulk relevant sources vary homogeneously at the fixed point, which at $p=4$ holds under a condition on the bulk zero. For a fixed point $h_*$ of order $\vep$ near $h=0$, the gradient formula gives the leading term of the potential at $h_*$. Using the known vector field $\hb=-\vep kh+\tfrac12\mathsf B(h,h)+{\rm O}(h^3)$ at the bulk zero, with its linear term $-\vep kh$, which contains the bulk couplings besides the weights, and the one-loop coefficients $\mathsf B$, we compute the potential at $h_*$ to leading order. To this end we integrate $\pr_a\Pi'=G'_{ab}\hb^b$ from $h=0$, where $\Pi'$ vanishes, to $h_*$. At leading order only the term of order zero of the inner product enters, which is the two-point matrix $c(0)$ of the marginal operators in the free defect theory times the constant $\varpi_p$. This gives $\Pi'(h_*)=-\tfrac16\varpi_p\,\vep\,h_*c(0)kh_*$ (section~\ref{sec:potentialfix}). The constant $\varpi_p$ is negative for $p=3,4$ and positive for the other $p\leq6$. We absorb its sign $\varsigma_p$ into the potential and the inner product, and write $\bar\Pi=\varsigma_p\Pi'$ and $\bar G=\varsigma_pG'$ for the normalised potential and the normalised inner product. The gradient formula keeps its form, $\pr_a\bar\Pi=\bar G_{ab}\hb^b$, and the term of order zero of $\bar G$ is $|\varpi_p|c(0)$, which is positive definite for a positive two-point matrix, for every $p$. For such a matrix and a fixed point reached by weakly relevant couplings, $\bar\Pi(h_*)$ is then negative at leading order. The flow to $h_*$ starts at the trivial defect, where $\bar\Pi$ vanishes, so that the normalised potential is smaller at the infrared fixed point than at the ultraviolet one.

\section{Extra terms}
\label{sec:extra}

In this section we go through the classes of extra terms which the Weyl variation of a defect source can contain on the backgrounds $\cB$. For each class we say where it comes from, how it enters the Killing identity and why it is harmless, with the smallest example, and in parentheses we point to the sections of the formal part which treat it. Table~\ref{tab:class} at the end of this section lists the classes with these sections.

\subsection{Derivative terms}
\label{sec:extraderiv}

We recall the notation of section~\ref{sec:outkilling}. Let $s$ be a relevant defect source of even dimension $y$, and $\cV_\sigma$ the inhomogeneous part of its Weyl variation at $s=0$, that is the part which is not proportional to the source. On the great sphere $\cV_\sigma$ enters the Killing identity only through the flow $\kh$ of the source and the one-form $\lh$ of the couplings, for a harmonic $\sigma$, and through the same quantities $\kc$ and $\lc$ for constant $\sigma$. The derivative terms are the terms of $\cV_\sigma$ with derivatives of $\sigma$. For a source of dimension two they are $-2\theta_I\hat\nabla\sigma\cdot\hat\nabla g^I-\bar\tau\hat\nabla^2\sigma-\bar\tau_2\Lp\sigma$, which come from the Weyl variation of the derivative and curvature terms of the bare source, such as the terms with $\lambda\hat\nabla^2h$ and $h\Lp\lambda$ in the bare source of $\phi|$ for the cubic defect at $p=3$. On the great sphere we find that they enter only through $\lh-\lc=-2p\theta$ and $\kh-\kc=-p\bar\tau-q\bar\tau_2$ (section~\ref{sec:levels}). We remove their contribution to $n_a$ by a redefinition of the source $s$ in terms of a new source $s_{\rm new}$,
\begin{equation*}
s=s_{\rm new}+u_a(h)\Big(-\frac1p\hat\nabla^2\Big)^{y/2}h^a+u_0(h)\Big(\frac{\hR}{p(p-1)}\Big)^{y/2} \, ,
\end{equation*}
with functions $u_a(h)$ and $u_0(h)$ of the couplings which we are free to choose. The redefinition changes $\lh$ by $Ou$ with an operator $O$ whose term of order zero is $p-y$, and $\kh-\kc$ by $yu_0+u_a\hb^a$. We note that the numbers $p-y$ and $y$ come from the Weyl variation of the derivatives in the redefinition. For every relevant source we have $0<y<p$, so that $O$ is invertible on regular one-forms by iteration in the order, and the defect divergence scheme $\lh=0$, $\kh=\kc$ exists with regular $u_a$ and $u_0$ (section~\ref{sec:derivative}). We call a case in which the term of order zero of such an operator vanishes a \emph{resonance}, as in the theory of normal forms of vector fields, where a term cannot be removed by a change of coordinates when a combination of the eigenvalues of the linear part vanishes. The redefinition then cannot remove the term at lowest order, and for the relevant sources no resonance occurs. For the cubic defect $O=1+\dots$. The number $p-y$ is the free dimension $\Dh$ of the operator to which the source couples, and the redefinition fails only at $y=p$, the identity.

\subsection{Constant-\texorpdfstring{$\sigma$}{sigma} terms}
\label{sec:extraflow}

The constant-$\sigma$ terms are $\sigma$ times a local scalar of dimension $y$, such as $\sigma\mathsf e_{ab}\hat\nabla h^a\cdot\hat\nabla h^b$ and $\sigma\bar\eta\hR$ for $y=2$. On the sphere we obtain from them the flows $\kc$, the one-form $\lc$ and the form $\cM=p\,\mathsf e$. A redefinition $s\to s+u_0(h)$ changes $\kc$ by $(\hb\cdot\pr-\Ups)u_0$, whose eigenvalue on a monomial $\prod_a(h^a)^{t_a}$ is $\vep(k_s-\sum_at_ak_a)$ at lowest order, where $\vep k_s$ is the weight of the bare source beyond $y$ and $\Ups$ the matrix of the homogeneous part of the variation. For the cubic defect $k_h=\tfrac32$ and $k_s=\tfrac12$, so that the eigenvalue on $h$ is $-\vep$. Removing the flow would need a division by $\vep$, and we keep it.

A change of scheme does not remove the constant-$\sigma$ terms. They are harmless in the second way of section~\ref{sec:outextra}, since their contribution to $n_a$ is removable and the terms which are absorbed vanish at the zeros of $\hb$. We show this as follows. The Weyl variations $\bW_1$ and $\bW_\sigma$ with constant and with harmonic $\sigma$ commute, and evaluated on the source at $s=0$ on the unit sphere this gives two relations among the five quantities (section~\ref{sec:wz}). This commutation is a consistency condition of the kind of~\cite{Wess:1971yu}, which for the Weyl variation with local couplings gives the Weyl consistency conditions of the local renormalisation group~\cite{Osborn:1989td,Jack:1990eb,Osborn:1991gm,Jack:2013sha}. In the defect divergence scheme the second relation reads $O\lc=-2\cM\hb+\dots$, so that $\lc=\mathsf X\hb$, and the first then gives $y\kc=\hb \mathsf X\hb+\dots$ (section~\ref{sec:flowprop}). The common flow $\vk=\kh=\kc$ is quadratic in $\hb$, $\vk=\hb\mathcal H\hb$, with
\begin{equation*}
\mathcal H_{ab}=-\frac{2}{y(p-y)}\cM_{ab}+\dots \, ,
\end{equation*}
and the symmetrisation of section~\ref{sec:outquad} turns its contribution to $n_a$ into a symmetric tensor contracted with $\hb$, which is absorbed into the inner product and vanishes at the zeros of $\hb$. For the cubic defect $\mathcal H=-3\mathsf e+\dots$. Note that the Weyl consistency conditions of the defect are those of the bulk relevant sources of~\cite[sec.~4]{Reehorst:sphere} with $d$ replaced by $p$.

\subsection{Lower sources}
\label{sec:extralower}

For a source of dimension $y$ we call the defect sources of lower dimension its lower sources. The bare source of a source $s$ of dimension $y\geq4$ is the renormalised source plus counterterms, and these counterterms contain the lower sources. For $y=4$ and a lower source $s_2$ of dimension two they are terms such as $s_2\hat\nabla^2h$, $s_2\hR$ and $s_2s_2$, each of dimension four and multiplied by a coefficient with poles in $\vep$ which depends on the couplings. As a consequence the Weyl variation of $s$ has terms which are linear in the lower sources, which we call $\cZ_\sigma$, and terms of degree two and higher in them, which we call $\sU_\sigma$. At $s=0$ these terms vanish, so that we do not meet them in the Killing identity directly. We meet them in the Weyl consistency conditions of the higher source through the variation of the lower source, $\delta s'=-\sigma\vk'+\dots$ at constant couplings, as terms linear in its flow $\vk'$, in $\pr\vk'$ and in its one-form $\ell'_{\rm c}$. We therefore treat the sources in the order of increasing dimension. When we come to the source $s$, each of its lower sources has already been brought to the defect divergence scheme of section~\ref{sec:extraderiv}, and its flow is quadratic in $\hb$ by section~\ref{sec:extraflow}. The terms above are then regular multiples of $\hb$, and the argument of the two preceding sections applies to $s$ as well (section~\ref{sec:flowprop}). A redefinition of a lower source changes only the variations of the higher ones, by further regular inhomogeneous terms.

Lower sources occur for the sources of even dimension four and higher, since a source of dimension two has no even source below it. Such sources are rare. In the setting of section~\ref{sec:defect} the fields have the dimension $\tfrac12(d_c-2)$ of a unitary free field, so that a defect operator has a dimension above $\tfrac12(p-2)$ and its source has $y<\tfrac12(p+2)$. A source of dimension $y$ therefore needs $p\geq2y-1$, which is $p\geq7$ for $y=4$ and $p\geq11$ for $y=6$, and it does not occur for the defects of dimension $p\leq6$ of our corollaries. The bound $p\geq2y-1$ does not apply to free bulks which are not unitary, such as scalars with a kinetic term with more derivatives, whose fields have a lower dimension (section~\ref{sec:nonunitaryfree}). A source of dimension four can then occur already at $p=5$, while at $p=6$ its operator has the exceptional dimension $\tfrac12(p-2)$ (section~\ref{sec:flatward}).

This treatment of the lower sources allows us to state the main theorem for every even $y<p$.

\subsection{Odd and non-integer sources}
\label{sec:extraodd}

Sources of odd and of non-integer dimension occur already for the line and the surface (section~\ref{sec:relevantissue}). A term of odd or non-integer dimension cannot be built without such a source, so that these sources stay zero under the Weyl variation when they vanish. We set them to zero, and they add no term to the Killing identity (section~\ref{sec:blocks}).

\subsection{Identity terms}
\label{sec:extraid}

The terms of dimension $p$ are the c-number counterterms of the identity, which come from products of relevant sources and couplings whose dimensions add up to $p$ with derivatives, $y_1+y_2+2n=p$, such as $s_2s_2$ at $p=4$, and from the curvature, such as the Euler density of the defect. For two marginal couplings and even $p$ they include $h^aP_ph^b$. Here $P_p$ is a conformally covariant differential operator of order $p$ on the defect. Its leading term is the power $(\hat\nabla^2)^{p/2}$ of the Laplacian, and its lower terms contain the curvature in such a way that the integral of $f\,P_pf'$ over the defect is invariant under Weyl rescalings for functions $f$ and $f'$ of dimension zero. For $p=2$ it is the Laplacian itself, and for $p=4$ it is the Paneitz operator~\cite{Paneitz:2008afy}, which adds to $\hat\nabla^4$ terms with the curvature and two derivatives. In the language of the derivative terms of section~\ref{sec:extraderiv} they are the resonance $y=p$, at which the term of order zero $p-y$ of the operator $O$ vanishes, so that no redefinition of a source removes them. They drop out of $W^\sharp_D$ (section~\ref{sec:rescaling}). Terms with the Levi-Civita tensor of the defect have dimension at least $p$, so that they occur only here, and they vanish in reflection-invariant theories, which in our setting are all theories (section~\ref{sec:rescaling}) except those with the fermion bilinears of section~\ref{sec:fermp3}. The classification of the Weyl-invariant integrals of dimension $p$ on $\cB$ matters only for the value of the potential at a fixed point (section~\ref{sec:euler}).

\subsection{Tensor sources and rotations}
\label{sec:extratensor}

A relevant source of a tangential tensor could add a new class of extra terms. Sources of symmetric tensors of rank two and higher and of forms of degree $2\leq k\leq p-2$ do not enter the Killing identity, and those of degree $p-1$ do not enter it in reflection-invariant theories, since the traceless and antisymmetric parts of the derivatives of a first harmonic vanish on $S^p$, and a source of rank $\ell$ and dimension $y$ with $y-\ell$ odd stays zero by parity. A vector source of odd dimension is different, since $\hat\nabla\hat\sigma$ is a vector, and its inhomogeneous variation enters the one-form $n_a$. When its variation is regular and the vector operators do not keep their free dimension at a zero, the Weyl consistency condition makes the coefficient a regular multiple of $\hb$, which a redefinition removes. For scalar bulk fields with integer $d_c$ no such source occurs, since a tangential tensor primary built from restricted scalars has the dimension at least $d_c-2+\ell\geq p-1+\ell$ at $\vep=0$, and for non-integer $d_c$ the relevant ones have a non-integer dimension and stay zero, so that no relevant non-scalar source other than the restricted gauge field enters (appendix~\ref{app:tensors}). Restricted bilinears of Dirac fermions include tensors without derivatives, but their dimension $d_c-1$ is at least $p$, so that they give no relevant source either (section~\ref{sec:fermions}). Outside this setting Property~\ref{c:tensor}, with the third kind of appendix~\ref{app:vectors}, assumes the regular variation or excludes such sources. Sources with an odd number of normal indices stay zero by parity. The background gauge field of the field rotations enters only through the bulk (section~\ref{sec:vecfield}), and at $g_*$ only through the constant rotation $\xi_*$ inside $\hb$ and $\Ups$, which needs no treatment of its own.

\subsection{Relevant coordinates}
\label{sec:extracoord}

A constant relevant source $j$ of dimension $y_J$ can also be used as a coordinate together with the couplings. Extending the relations formally to $j$ among the coordinates, we find that the eigenvalue of the redefinition on a term with $D$ derivatives of $j$ becomes $p-D-2y_J$, which vanishes when $y+y_J=p$, a resonance between the operator of $j$ and a descendant of the operator of $s_y$ (appendix~\ref{sec:resonance}). For one relevant coordinate such a resonance needs $\Dh_y=\tfrac12(p-D)$, an exceptional dimension of the source (appendix~\ref{sec:resonance}), at which Property~\ref{c:exc} applies when the source is even, and which does not occur in the setting of section~\ref{sec:defect}. With several relevant coordinates of half-integer dimension a resonance can also occur at a dimension which is not exceptional. For one relevant coordinate we show in appendix~\ref{sec:onerel} that the resonance is absorbed by a redefinition of the potential and by the mixed block of the inner product, under assumptions which we state there. For several relevant coordinates we obtain in appendix~\ref{sec:several} the gradient formula when the dimensions are pairwise different, and for equal dimensions under the self-adjointness of the anomalous dimension matrix of each block, which does not follow from the Killing identity alone.

\begin{table}[h]
\centering\small
\begin{tabular}{>{\raggedright}p{3.2cm}>{\raggedright}p{2.9cm}>{\raggedright}p{3.0cm}>{\raggedright\arraybackslash}p{4.6cm}}
\toprule
class & present for & on $S^p$ & treatment \\
\midrule
derivative terms & even $2\leq y<p$ & $\kh-\kc$, $\lh-\lc$ & change of scheme, section~\ref{sec:derivative} \\
constant-$\sigma$ terms & even $2\leq y<p$ & $\kc$, $\lc$, $\cM$ & flows quadratic in $\hb$, sections~\ref{sec:generalgrad} and~\ref{sec:flows} \\
lower sources & even $y\geq4$ & maps $\cY$ of section~\ref{sec:wz} & induction in $y$, section~\ref{sec:flowprop} \\
odd and non-integer $y$ & $p\geq1$, depending on the bulk & none at vanishing values & section~\ref{sec:blocks} \\
identity & $y=p$ & none & functional $W^\sharp_D$, section~\ref{sec:rescaling} \\
tensor sources & vectors of odd $y$ & term with $\hat\nabla\sigma$ in the variation & appendix~\ref{app:tensors} \\
field rotations & all $p$ & inside $\hb$, $\Ups$ & section~\ref{sec:vecfield} \\
relevant coordinates & $y+y_J=p$ & resonance & appendix~\ref{sec:coordinates} \\
\bottomrule
\end{tabular}
\caption{Classes of extra terms in the Weyl variation of a scalar defect source of dimension $y$ on $\cB$, the quantities through which they enter on the great sphere, and the sections which treat them. The regularity which all treatments need is derived in section~\ref{sec:weyl}.}
\label{tab:class}
\end{table}

\section{Role of unitarity}
\label{sec:extraunitarity}

The gradient formula itself does not use unitarity. The Killing identity is the Ward identity of $F_D$ written through the bare sources, the symmetry of $G'$ comes from the symmetry of second variations and from the Weyl consistency conditions, and the operators which we invert have the terms of order zero $p-y$ and $y$, none of which depends on the sign of a two-point function. Unitarity of the free theory enters only through three properties of the free defect theory, which we prove for scalar bulk fields with monomial defect vertices and which are otherwise conditions to be checked. The first is the free two-point matrix $c_y(0)$ in the proof of Proposition~\ref{prop:flat}, where we test the pole of a variation against a far source. Since the test source is arbitrary, we need only that $c_y(0)$ is invertible, once the bare sources at zero couplings have the form of minimal subtraction. For scalar bulk fields $c_y(0)$ is a positive multiple of the Gram matrix of the symmetric tensors of the vertices.

The second place is the bound $\Dh\geq\tfrac12(d_c-2)$ on the free dimensions, which excludes the exceptional dimensions $\tfrac12(p-2)-k$, for which the potential lemma of section~\ref{sec:outflat} does not hold. Without the bound, Property~\ref{c:exc} asks at an exceptional dimension that the effective couplings of the source be regular, which fixes the part of the counterterm that the potential lemma leaves free (appendix~\ref{app:exceptional}). For a restricted composite this means that the one-point function of the null descendant away from the other sources vanishes at $\vep=0$, and we derive it from flat finiteness in appendix~\ref{app:excdim} for definite $c_y(0)$ and poles of order one, under an assumption on the exchange between two clusters. For a source of even dimension $y$ at odd $p$ the free dimension $p-y$ is an integer, while the exceptional values are half-integers, and at even $p$ it is exceptional exactly for $y\geq\tfrac12p+1$. The bound also excludes the resonances of one relevant coordinate, and of several with integer dimensions, which require an exceptional source (appendix~\ref{sec:resonance}). The third place is the dimension of tensor operators. Without unitarity at $\vep=0$ the sources of tensors of rank two and higher and of forms still do not enter the Killing identity on the great sphere, while a vector source of odd dimension which couples to a non-conserved operator can, and a regular redefinition removes it when the vector operators do not keep their free dimension at a zero. Property~\ref{c:tensor} therefore requires that the tensor and form sources vanish, since their regular Weyl variation on $\cB$, which the transport to the sphere needs, is not derived from flat space, and it assumes the regular variation of the vector sources.

In $d=d_c-\vep$ the theories are not unitary. Already the free scalar has operators which vanish at the integer dimension, the evanescent operators, with norms of either sign, and at the Wilson--Fisher point some scaling dimensions are complex~\cite{Hogervorst:2015akt}. With a defect and a continued codimension this happens at low dimension, for instance for the traceless part of $(\pr_i\pr_j\phi)|$ with normal indices $i,j$ at codimension one, whose norm is proportional to $(q-1)(q+2)$. This does not affect our results, for two reasons. First, the derivation of the gradient formula uses no sign. For integer $d_c$ the unitarity of the free theory at $\vep=0$ enters only through the terms of order zero of the free data, which in the setting we obtain from the free propagator also for non-integer $d_c$, the invertibility of the matrices $c_y(0)$, the bound on the free dimensions and the absence of relevant tensor sources, while the properties of the free defect theory themselves are statements on the free data at every $\vep$ as formal power series. Second, normal tensors such as this one do not couple to the sources of the class, and their sources stay zero (appendix~\ref{app:tensors}), and the evanescent operators which do couple to them have dimension above $p$ (section~\ref{sec:flatward}), so that their sources are neither relevant sources nor directions of the inner product. The complex dimensions of~\cite{Hogervorst:2015akt} arise in blocks in which the free two-point matrix vanishes at $\vep=0$, which nondegenerate free two-point matrices exclude on the space of couplings. Statements on signs, such as the definiteness of the inner product, the reality of the scaling dimensions at a real zero and the decrease of $\varsigma_p\Pi'$, therefore assume signs of terms of order zero or of leading terms, and they are statements on formal power series, not on the theory at a finite value of $\vep$.

Without unitarity the gradient formula holds under the same hypotheses together with the three properties of the free defect theory, which are then to be checked, while the definiteness of its inner product at order zero is no longer guaranteed. We apply this to three kinds of theories in section~\ref{sec:nonunitary}: free theories which are unitary at $\vep=0$ with a fixed point at complex couplings, as at the Lee--Yang point of the cubic theory, families which depend rationally on a parameter, as the ${\rm O}(N)$ model at non-integer $N$, where the inner product at order zero can be indefinite, and free theories which are not unitary, whose free data then enter as conditions.

\section{Setting and hypotheses}
\label{sec:setting}

In this section we fix the setting of the formal part. We define the defect, its couplings and relevant sources, the bare functional with points on the defect, the Weyl variation of the sources and the renormalised defect functional, and we state the properties of the functional which the Ward identity uses, two properties of the free defect theory, which hold in this setting, and the two hypotheses from which the later sections derive the properties of the functional. We use the framework of~\cite{Reehorst:sphere} for the bulk.

\subsection{Defect, couplings and relevant sources}
\label{sec:defect}

\paragraph{Bulk.} The bulk is a theory of scalar fields of the class of~\cite[sec.~2]{Reehorst:sphere} in $d=d_c-\vep$ dimensions, where $d_c$ is the critical dimension at which its interaction is marginal. The interaction is a polynomial in the fields without derivatives, and for an interaction of degree $m\geq3$ we have $d_c=2m/(m-2)>2$, as for the cubic, quartic and sextic bulks with $d_c=6,4,3$ and for the multicritical bulks with non-integer $d_c$. It has couplings $g^\alpha$ of marginal operators, the vector field $\hB^\alpha$ of minimal subtraction, a background gauge field $a_\mu$ for the rotations of the fields and sources $\sM$ of relevant bulk operators. A free bulk, without interaction, has the critical dimension $d_c>2$ at which the defect coupling is marginal. Such a theory is free at $g=0$, and at $\vep=0$ the free theory is conformal, and unitary when $d_c$ is an integer, while at $\vep\neq0$ it is not unitary~\cite{Hogervorst:2015akt}. The free defect theory enters the formal part through two properties (section~\ref{sec:freeconditions}), which hold in this setting with the vertices of section~\ref{sec:barefunctional} by the results of section~\ref{sec:flatward} and appendix~\ref{app:tensors}. Section~\ref{sec:nonunitary} treats theories outside the setting of the main theorem, for which they are assumed. The vector field $\hB^\alpha$ is the beta function up to an infinitesimal rotation $\xi(g)$ of the fields, which acts on the sources as a background gauge transformation~\cite{Reehorst:sphere}. As in~\cite{Reehorst:sphere} the couplings may depend on the point, and we write $\psi$ for the bulk sources, which comprise the bulk couplings $g^\alpha(x)$, the gauge field $a_\mu$ and the relevant sources $\sM$. Section~\ref{sec:fermions} extends the results for lines and surfaces to bulks with Dirac fermions and Yukawa couplings, and treats defects of dimension three there with the restricted fermion bilinears as further couplings. It also treats bulks with Dirac fermions below four dimensions and lines in bulks with four-fermion couplings near two dimensions.

\paragraph{Geometry.} Let $X=(X_\parallel,X_\perp)\in\mathbb R^{p+1}\times\mathbb R^{d-p}$ be embedding coordinates of the unit sphere $S^d$. The defect sits on the great sphere $S^p=\{X_\perp=0\}$, the intersection of $S^d$ with a linear subspace of dimension $p+1$ through its centre, which has the radius of $S^d$ and vanishing extrinsic curvature. We write $V_p$ for its volume and $\hat\gamma_{ab}$ for its metric. The dimension $p\geq1$ is an integer which is kept fixed while $d$ is continued, and we write $q=d-p$ for the codimension. We take $p<d_c$, so that at $\vep=0$ the codimension is $q_c=d_c-p>0$, an integer when $d_c$ is an integer. In the stereographic chart from a point of $S^p$ the defect becomes the plane $x_\perp=0$ of flat space, with $x=(x_\parallel,x_\perp)\in\mathbb R^p\times\mathbb R^q$.

\paragraph{Sources of the class.} For non-integer $d$ the bulk sources are restricted to a class of functions on which the regularised integrals are defined~\cite[sec.~6]{Reehorst:sphere}. On $S^d$ the class $\cS_p$ consists of the smooth functions of $X_\parallel$ on the closed unit ball of $\mathbb R^{p+1}$, and in flat space of the smooth compactly supported functions of $x_\parallel$ and $|x_\perp|^2$, together with the one-forms $\alpha_a\,dx_\parallel^a+\beta\,x_\perp\cdot dx_\perp$ with $\alpha_a$ and $\beta$ in the class~\cite[sec.~6.2.6]{Reehorst:sphere}. The defect couplings and relevant sources are smooth functions on $S^p$, or smooth compactly supported functions on the plane. Larger classes, whose functions depend on more embedding coordinates, also define the regularised integrals~\cite[sec.~6]{Reehorst:sphere}. We do not need them, since the Ward identity and the Weyl consistency conditions which we use involve only constant conformal factors, the harmonics $\sigma=b\cdot X$ with $b$ parallel to the defect, and functions of the coordinates along the defect and of the distance from it.

\paragraph{Couplings.} The defect couples to scalar operators $\hO_a$ through couplings $h^a$, whose bare couplings have the weights $\vep k_a$, so that $\hO_a$ has the dimension $p-\vep k_a$ in the free theory. We call these couplings \emph{marginal}. We write $g^I=(h^a,g^\alpha|)$ for the defect couplings together with the bulk couplings restricted to the defect. Section~\ref{sec:defectclass} states which defects built from the bulk fields this setting covers.

\paragraph{Relevant sources.} A relevant scalar defect operator $\hO_t$ has, in the free theory at $\vep=0$, a dimension $\Dh_t=p-y_t$ with $0<y_t<p$, and it couples to a relevant source $s_t$ of dimension $y_t$, whose bare source has the weight $w_t=y_t+\vep k_t$. We call the source \emph{even} or \emph{odd} according to the parity of $y_t$, and \emph{non-integer} if $y_t$ is not an integer. The identity operator has $y=p$, and its terms are collected in a defect density $\cX_D$. We assume that at $h=g=0$ every defect operator is a composite of the free bulk fields and their derivatives restricted to the defect, so that the defect carries no fields of its own, and that the marginal couplings are scalars on the defect. We say that the relevant sources are \emph{scalar} if every relevant defect source of an operator with tangential indices, that is of a tangential tensor of rank one or higher, is the restriction of the bulk gauge field, or vanishes consistently, that is, stays zero under the Weyl variation when it vanishes. Appendix~\ref{app:tensors} shows that in this setting the relevant sources are scalar, and Property~\ref{c:tensor} below gives this in general. Appendix~\ref{app:vectors} adds vector sources outside the setting of the main theorem.

\paragraph{Regular quantities.} A function is regular if it is a formal power series in the couplings whose coefficients are formal power series in $\vep$, so that it has no pole at $\vep=0$. We make no statement on the convergence of these series. A pure pole is a power series in the couplings whose coefficients are polynomials in $1/\vep$ without constant term. The order of a term is its degree in the couplings plus its power of $\vep$, and a term of order zero is a constant independent of both. A functional is finite if at each order in the sources it has no pole at $\vep=0$. A regular function evaluated at a zero $g_*$ of the bulk vector field which is a formal power series in $\vep^{1/\mathsf m}$ without constant term, with an integer $\mathsf m\geq1$, is a formal power series in $\vep^{1/\mathsf m}$, and we call it regular as well.

\paragraph{Definite inner products.} We order the real formal series in a positive power of $\vep$ by the sign of their first nonzero coefficient, so that $\vep$ is positive and smaller than every positive real number. A regular symmetric matrix $\cG$, evaluated at a point of the space of couplings which may itself be such a series without constant term, is \emph{positive definite} if $w^{\rm T}\cG w>0$ in this order for every nonzero vector $w$ of real series, and it is \emph{definite} if $\cG$ or $-\cG$ is positive definite. The term of order zero of a definite $\cG$ need not be definite and can vanish, and the first nonzero terms of $w^{\rm T}\cG w$ can have different orders for different $w$. If the term of order zero is definite, then $\cG$ is definite. Note that the signs of the first nonzero terms of the entries of $\cG$ do not decide the question, since the mixed entries contribute as well. By a gradient formula with a definite inner product we mean a regular potential and a regular symmetric inner product which is definite in this sense at the points at which it is used, and we use this one notion throughout. We show in section~\ref{sec:nogo} that it is this property which gives real eigenvalues of the linearised flow at a real zero of the vector field. In our theorems the term of order zero of the inner product is given by the free two-point functions, while for the joint flows of bulk and defect couplings discussed in section~\ref{sec:ngjoint} the defect block starts at a higher order.

\subsection{Bare functional}
\label{sec:barefunctional}

\paragraph{Sphere.} The bare functional $W_0^S$ of~\cite{Reehorst:sphere} on $S^d$ is a sum of integrals over $n$ bulk points with the vertices of the bulk theory, in which the transverse directions enter through the lengths $|X_{i\perp}|$ and the cosines $U_{ii'}$ of the angles between the transverse parts~\cite[eq.~(71)]{Reehorst:sphere}. We add $\hat n$ points $Y_j$ on $S^p$, each with a defect vertex, a monomial in the bulk fields restricted to the defect times a bare defect coupling or relevant source. We call a vertex monomial also when a source multiplies a linear combination of monomials with constant coefficients, and we take the vertices of the couplings, and those of the relevant sources of one dimension, to be linearly independent, so that each source is a direction of its own. For such a term we define
\begin{equation}
\begin{aligned}
\int\prod_{i=1}^nd\mu_d(X_i)\prod_{j=1}^{\hat n}d\mu_p(Y_j)\,F={}&\prod_{l=0}^{n-1}{\rm vol}_{q-l}\int\prod_{i=1}^nd^{p+1}X_{i\parallel}\,|X_{i\perp}|^{q-2} \\
&\times\int_{U>0}\prod_{i<i'}dU_{ii'}\,(\det U)^{\frac{q-n-1}2}\int\prod_{j=1}^{\hat n}d\mu_p(Y_j)\,F \, ,
\end{aligned}
\label{eq:gramD}
\end{equation}
with the normalisations ${\rm vol}_{q-l}$ of~\cite[eq.~(71)]{Reehorst:sphere} and $U$ the matrix of the $U_{ii'}$ of the bulk points. This is possible because a defect point has $Y_{j\perp}=0$, so that its chordal distances to a bulk point, $2-2X_{i\parallel}\cdot Y_j$, and to another defect point, $2-2Y_j\cdot Y_{j'}$, do not involve the transverse angles. In integer $d$ the integral \eqref{eq:gramD} is the ordinary integral with the defect sources multiplied by $\delta(X_\perp)$. The propagator is the chordal power with the exponent $\Dp$, continued as in~\cite{Reehorst:sphere}, and the bare functional is the value on the line $\Dp=\tfrac12(d-2)$. A defect vertex with $\ell_D$ legs, that is whose monomial is a product of $\ell_D$ fields, has the weight $p-\ell_D\Dp$, which is the weight $w_t$ of its bare coupling or relevant source. The defect enters as $\exp\int d\mu_p\,(h_0^a\mathcal O_a|+\sum_ts_{t,0}\mathcal O_t|)$, where $\mathcal O_a|$ and $\mathcal O_t|$ are the monomials in the restricted fields of the vertices.

\paragraph{Chart and backgrounds.} In the stereographic chart from a point $P\in S^p$, with conformal factor $\Omega=2/(1+x^2)$, the integral \eqref{eq:gramD} is the flat functional $W_0^{\rm fl}$ with each bare source $\chi_0$ of weight $w$ rescaled by $\Omega^w$, for sources which vanish near $P$, since the induced measure on the plane is $\Omega^pd^px_\parallel$ and each propagator leg at a point gives $\Omega^{-\Dp}$ there~\cite[eq.~(81)]{Reehorst:sphere}. We work on the class $\cB$ of conformally flat backgrounds $\Omega^2\delta_{\mu\nu}$ with $\Omega>0$ and $\log\Omega$ a function of $x_\parallel$ and $|x_\perp|^2$ in the class, and on these we define
\begin{equation}
W_0\big[\Omega^2\delta;\chi_0\big]=W_0^{\rm fl}\big[\Omega^{w}\chi_0\big] \, ,
\label{eq:defcurved}
\end{equation}
where $\chi_0$ stands for all bare sources and $w$ for their weights, the one-form entering with the weight zero. This is an identity of the classical actions in every integer $d$, since the fields are rescaled by $\Omega^{-(d-2)/2}$. On the sphere of radius $r$, with $\mathring\gamma$ the metric of the unit sphere, we define in the same way $W_0[r^2\mathring\gamma;\chi_0]=W_0^S[r^w\chi_0]$, which in integer dimension is the change of variables $X\to rX$. On every background of $\cB$ the plane has vanishing extrinsic curvature, the Weyl tensor vanishes, and the first normal derivatives of $\log\Omega$ and of the bulk sources vanish on the plane. The sphere in the chart is in $\cB$ after a change of $\Omega$ outside the supports of the sources, which does not change the functional.

\paragraph{Bare sources.} We take the bare quantities in the form of minimal subtraction. The bare couplings are $h_0=\mu^{\vep k}(h+L_h(h,g|))$, with a real pure pole $L_h$ without term of degree zero in $(h,g|)$ and without term linear in $h$ at $g=0$. These properties are part of the bare form, and for $p\geq3$ and definite $c_0(0)$ we show in section~\ref{sec:flatstep} that finiteness forces the absence of the term linear in $h$ at $g=0$. The value $L_h(0,g|)$ at $h=0$ can contain a term linear in the restricted bulk couplings. For the defects at fixed $p$ and for interfaces we take $L_h(0,g|)=0$ as part of the bare form, and Lemma~\ref{lem:transparent} in section~\ref{sec:rescaling} shows that finiteness forces it when the bulk correlators with a restricted monomial at a point outside the support of the bulk couplings are finite. At the boundaries of the class it holds by the count of section~\ref{sec:codimbdy}, except at a boundary of the sextic bulk with Neumann fields, where the bulk generates a marginal boundary coupling and there is no even relevant source with $2\leq y<p$. We call the bare sources at the renormalised sources $h\equiv0$ and $s\equiv0$ the \emph{reference bare sources} $h_0^\circ$ and $s_{t,0}^\circ$. They are local functions of the bulk sources, and they vanish when $L_h(0,g|)=0$ and the parts of the $F_t$ independent of the lower sources vanish at $h\equiv0$. We order the relevant sources by increasing $y_t$ and take the bare sources of the form
\begin{equation}
s_{t,0}=\mu^{\vep k_t}\bar Z_t\big(s_t-F_t\big) \, , \qquad \bar Z_t=Z^{\rm b}_t(g|)\,Z_t(h,g|) \, ,
\label{eq:bare}
\end{equation}
where $Z^{\rm b}_t-1$ and $Z_t-1$ are real pure poles without term of degree zero and $F_t$ is a local covariant expression of dimension $y_t$, built from the jets of the couplings, the curvature, the bulk relevant sources restricted to the defect and the sources of lower dimension, with real coefficients. Here the jet of a function at a point of the defect is the function together with its derivatives at this point, tangential and, for a bulk quantity, also normal. We call the defect sources of lower dimension than $s_t$ its lower sources, and we call \eqref{eq:bare} \emph{triangular}, since $F_t$ contains only lower sources. The factor $Z^{\rm b}_t$ depends on the restricted bulk couplings only, and it normalises the restricted bulk operator, so that the defect vertex is $Z_t(s_t-F_t)\cdot\hO_t$ with the restricted renormalised operator $\hO_t=Z^{\rm b\,T}_t\,\mathcal O_t|$, where $\mathcal O_t|$ is the monomial in the restricted fields of the bare functional. Only the product $\bar Z_t$ enters the bare functional, and we fix the split by taking $Z^{\rm b}_t$ equal to $\bar Z_t$ at $h\equiv0$, so that $Z_t=1$ at $h\equiv0$. Products and inverses of matrices which are the unit matrix plus a real pure pole without term of degree zero are of the same form, so that $Z^{\rm b}_t$ and $Z_t$ have the stated form. Under Hypothesis~\ref{hyp:defect}(b) below this $Z^{\rm b}_t$ is a matrix of that hypothesis, by Lemma~\ref{lem:low}(c). In minimal subtraction the coefficients of $F_t$ are pure poles, and after the changes of scheme of section~\ref{sec:derivative} they are pure poles plus regular functions. The density $\cX_D$ is a local scalar or pseudoscalar of dimension $p$ with pure-pole coefficients, where a pseudoscalar contains the Levi-Civita tensor of the defect once. The pure-pole property of a term with normal derivatives depends on the basis of local monomials, since different contractions of normal derivatives differ on the class by rational functions of $d$, and we take the basis in which the normal derivatives enter through iterated normal Laplacians $\Lp$. A basis related to it by coefficients regular at $d=d_c$ changes the pure-pole parts by finite local terms, which does not affect finiteness. Local and covariant refer to the metric, the field rotations and the defect geometry, and dimensions are counted at $\vep=0$. The renormalised functional is $W=W_0+\int\sqrt\gamma\,\cX+\int\sqrt{\hat\gamma}\,\cX_D$ with the bulk counterterm density $\cX$ of~\cite{Reehorst:sphere}.

\subsection{Weyl variation}
\label{sec:bare}

The Weyl variation $\bW_\sigma$ rescales the metric $\gamma_{\mu\nu}$ by $2\sigma\gamma_{\mu\nu}$, changes the defect couplings $h^a$ by $\sigma\hb^a$ and the bulk couplings $g^\alpha$ by $\sigma\hB^\alpha$, and changes each relevant source such that its bare source changes by $-\sigma$ times its weight, up to a background gauge transformation, while the gauge field changes by $\sigma\tilde\rho_\alpha D_\mu g^\alpha$ as in~\cite[Lemma~24]{Reehorst:sphere}, where this one-form is written $\hat\rho$. We show in section~\ref{sec:vecfield} that this defines the defect vector field $\hb^a$, with $\hb^a=-\vep k_ah^a$ up to terms of degree two when $L_h(0,g|)=0$. For a source $s$ of dimension $y$ it defines
\begin{equation}
\delta^{\rm W}_\sigma s=-\sigma\,(y-\Ups)\,s+\cV_\sigma+\cZ_\sigma[s']+\sU_\sigma[s',s']+\dots \, ,
\label{eq:var}
\end{equation}
where $\Ups$ is a matrix on the components of $s$ which, when it is regular, has no term of order zero, $\cV_\sigma$ contains no relevant defect source, $\cZ_\sigma$ is linear and $\sU_\sigma$ of degree two and higher in the defect sources $s'$ of lower dimension, and the dots stand for terms with $s$ times other sources. The restricted bulk sources may appear in all three terms. From \eqref{eq:bare} the inhomogeneous term is $\cV_\sigma=(\bW_\sigma+\sigma(y-\Ups))F|_{s'=0}$, the Weyl variation of a local functional. The variations commute, $[\bW_\sigma,\bW_{\sigma'}]=0$, since each changes every bare source by its weight~\cite[Lemma~12]{Reehorst:sphere}. This commutation gives the Weyl consistency conditions which we use.

\subsection{Defect functional}
\label{sec:functional}

As in~\cite{Reehorst:sphere} we start from the renormalised functional $W$. Let $\De$ generate the constant rescaling of the metric together with the rescaling of each renormalised source by its dimension, $\De F=\pr_\lambda F[\lambda^2\gamma;\{\lambda^{-y_\chi}\chi\}]|_{\lambda=1}$, where $\chi$ runs over all renormalised sources, bulk and defect, with their dimensions $y_\chi$, and $y_\chi=0$ for the couplings and the one-form. On the unit sphere $\De$ is the derivative $r\pr_r$ with respect to the radius at fixed dimensionless sources.

\begin{definition}[Defect functional]
\label{def:bare}
The \emph{renormalised defect functional} $W_D$ and its response $W^\sharp_D$ to a constant rescaling of the metric at fixed dimensionless sources are
\begin{equation}
W_D[\psi,h,s]=W[\psi,h,s]-W[\psi,0,0] \, , \qquad W^\sharp_D=\De W_D \, ,
\label{eq:sharpdef}
\end{equation}
where $\psi$ are the bulk sources and $W^\sharp_D$ is defined on the backgrounds of $\cB$ and on the spheres, with $W_0$ on the metrics $\lambda^2\Omega^2\delta$ given by \eqref{eq:defcurved} for constant $\lambda>0$. The \emph{anomaly} of $W_D$ is $\cA_D[\sigma]=\bW_\sigma W_D$.
\end{definition}

In flat space $W_D$ is finite by Hypothesis~\ref{hyp:defect}(a) below, while on curved backgrounds its finiteness needs admissible curvature terms of the bare sources and the counterterms of $\cX_D$, which we construct only in some cases (section~\ref{sec:eulerfixed}). The anomaly comes from $\cX_D$ alone, since a Weyl rescaling together with the Weyl variation of the sources changes every bare source by its weight and the bulk density cancels in $W_D$ (section~\ref{sec:eulerconv}). Since $\bW_1W_D=\cA_D[1]$, we have $W^\sharp_D=\cA_D[1]-\bD W_D$ with $\bD=\bW_1-\De$, which acts on the sources alone. This is the combination of~\cite{Reehorst:sphere} without its term $\vep W$, which there compensates $\De\cA=-\vep\cA$, while here $\De\cA_D[\sigma]=0$, since $\cX_D$ is integrated over the $p$ dimensions of the defect.

In section~\ref{sec:rescaling} we show that, when the bare defect sources vanish at $h=s=0$, $W^\sharp_D$ is the difference of $\Ec W_0$ with and without the defect, where $\Ec$ multiplies each term of the bare functional $W_0$ by the sum of the terms $\vep k$ of the weights of its bare sources. It contains no counterterm which does not depend on the fields, its Ward identity has no anomaly, and we derive its finiteness on the sphere from flat space alone (section~\ref{sec:sphere}). For odd $p$ the integral of the density $\cX_D$ vanishes in flat space at vanishing odd and non-integer sources, since the theories of our setting are invariant under a reflection along the defect (Lemma~\ref{lem:reflection}), and we apply the Ward identity to $W_D$ itself, as~\cite{Reehorst:sphere} does for odd critical dimension. The conditions below therefore concern a functional $F_D=\Phi[\psi_0,h_0,s_0]-\Phi[\psi_0,h_0^\circ,s_0^\circ]$ of the bare sources, where the subscript $0$ denotes bare quantities, $h_0^\circ$ and $s_0^\circ$ are the reference bare sources, those at $h=s=0$ (Definition~\ref{def:FD}), and $\Phi$ is $\Ec W_0$ or $W_0$ (section~\ref{sec:rescaling}).

\subsection{Properties of the functional}
\label{sec:conditions}

The Ward identity of section~\ref{sec:generic} uses the following properties of the functional $F_D$.\footnote{Section~\ref{sec:hypotheses} states the two hypotheses from which we derive these properties in sections~\ref{sec:bareprops}, \ref{sec:weyl} and~\ref{sec:sphere}.} We recall that for odd $p$ this functional is the logarithm of the expectation value of the defect, and that for even $p$ it is the response of this logarithm to a constant rescaling of the metric (section~\ref{sec:functional}). In the following $\sigma$ is either $b\cdot X$ with $b=(b_\parallel,0)$, with the vector field $v=-\nabla\sigma$, or a constant, with $v=0$. We write $\hat\sigma$ for the restriction of $\sigma$ to $S^p$ and $\cL_v$ for the Lie derivative.

\begin{property}[Covariance]
\label{c:cov}
(a) The bare couplings and relevant sources have the form of section~\ref{sec:barefunctional}, and the Weyl variation of the renormalised sources, together with the rescaling of the metric by $e^{2\sigma}$, changes every bare quantity $\chi_0$ of weight $w$ by $-w\sigma\chi_0$, up to a background gauge transformation. Here the gauge field varies by $\sigma\tilde\rho_\alpha D_\mu g^\alpha$ as in~\cite[Lemma~24]{Reehorst:sphere}, without a term in $\pr_\mu\sigma$, and the background gauge transformation has the parameter $\sigma\xi(g)$ of Lemma~\ref{lem:vecfield}. (b) For $\sigma=b\cdot X$ the functional $\Phi$ is invariant under $\delta\chi_0=-w\sigma\chi_0-\cL_v\chi_0$ of all bare quantities and under the background gauge transformations, at each order in the sources as an identity of Laurent series in $\vep$. (c) On the sphere of radius $r$, $\Phi$ equals $\Phi$ on the unit sphere with every bare quantity multiplied by $r^w$.
\end{property}

\begin{lemma}[Rotations]
\label{lem:rotinv}
Let $\Phi$ satisfy part (b) of Property~\ref{c:cov}. Then at each order in the sources $\Phi$ is invariant under the infinitesimal rotations of ${\rm SO}(p+1)$ acting on $X_\parallel$, under which every bare quantity changes by $-\cL_u\chi_0$, with $u$ the Killing vector of the rotation.
\end{lemma}

\begin{proof}
For a vector field $v$ with $\cL_v\gamma_{\mu\nu}=2\sigma_v\gamma_{\mu\nu}$ we write $\delta_v\chi_0=-w\sigma_v\chi_0-\cL_v\chi_0$ for each bare quantity of weight $w$. From $[\cL_v,\cL_{v'}]=\cL_{[v,v']}$ and $\sigma_{[v,v']}=v(\sigma_{v'})-v'(\sigma_v)$ we find $[\delta_v,\delta_{v'}]=-\delta_{[v,v']}$. Differentiating the invariance $\int\delta_v\chi_0\cdot\delta\Phi/\delta\chi_0=0$, which holds for all sources of the class, in the direction $\delta_{v'}\chi_0$ and subtracting the same with $v$ and $v'$ exchanged, the second derivatives of $\Phi$ cancel by symmetry, so that $\Phi$ is invariant under $\delta_{[v,v']}$. For $\sigma=b\cdot X$ the vector field is the tangential part $v_b=-b+(b\cdot X)X$ of a vector field of $\mathbb R^{d+1}$, and we find $[v_b,v_{b'}]=(b\cdot X)b'-(b'\cdot X)b$, the rotation in the plane of $b$ and $b'$, with $\sigma_{[v_b,v_{b'}]}=0$ since $v_b(\sigma_{b'})=-\nabla\sigma_b\cdot\nabla\sigma_{b'}$ is symmetric. For $b,b'$ parallel to the defect these rotations span the Lie algebra of ${\rm SO}(p+1)$.
\end{proof}

The lemma follows from part (b) of Property~\ref{c:cov} alone. The Killing identity uses it at constant couplings. In the proof of the main theorem we restrict ourselves to defects which couple to scalar operators only (section~\ref{sec:defect}). Constant couplings are then invariant under the rotations, and by the lemma so are the functional at constant couplings and its variations. A constant coupling of a tangential vector operator gives the defect a preferred direction, and it is not invariant under the rotations. For $p\geq2$ no nonzero one-form on $S^p$ is invariant under ${\rm SO}(p+1)$, so that such a coupling on the plane has no invariant image on the sphere, and its image in a stereographic chart is moved by the rotations. In section~\ref{sec:prefdir} we consider such couplings, and we show in an example at $p=3$ that the statement of the main theorem does not hold for them.

\begin{property}[Regular variation]
\label{c:reg}
(a) The vector field $\hb$ is regular. (b) For every relevant defect source of even dimension $2\leq y<p$ the coefficients of $\cV_\sigma$, $\cZ_\sigma$ and $\sU_\sigma$ on $\cB$ and the matrix $\Ups$ are regular. (c) At vanishing odd and non-integer bulk sources, the bulk vector field $\hB$, the rotation parameter $\xi$ and the coefficients of the Weyl variation of the bulk relevant sources at constant couplings are regular.
\end{property}

Proposition~\ref{prop:flat} proves part (a) for every $p$, and Theorem~\ref{thm:regW} proves part (b) for $p\geq3$, while for $p=1,2$ part (b) is empty at vanishing odd and non-integer sources. Part (c) concerns the bulk alone and follows from Hypothesis~\ref{hyp:bulk}(a).

\begin{property}[Finiteness on the sphere]
\label{c:fin}
On the unit sphere, around constant couplings, vanishing gauge field, vanishing bulk relevant sources in the scheme of Hypothesis~\ref{hyp:bulk}(b), and constant defect sources $s_t=u_t(h)$, with every $u_t$ regular and without term of order zero, the value of $F_D$ and its first and second variations in the defect couplings and relevant sources and in the bulk couplings and bulk relevant sources, including the mixed second variations, are regular.
\end{property}

\subsection{Free defect theory}
\label{sec:freeconditions}

The proofs of the formal part use two properties of the free defect theory. A third, for exceptional dimensions, enters only outside the setting of the main theorem (appendix~\ref{app:excdim}).

\begin{property}[Nondegenerate free two-point matrices]
\label{c:twopt}
At $h=g=0$ the marginal and the relevant defect operators are, in a basis of each, primaries of the free defect theory for every $\vep$, the bare forms of section~\ref{sec:barefunctional} hold in this basis, and the change from restricted composites to this basis is regular at $\vep=0$. For each free dimension $p-y$, including the marginal operators with $y=0$, the two-point matrix of these operators in flat space is $c_y(\vep)|x|^{-2\Dh_y(\vep)}$, where $\Dh_y(\vep)$ is a regular diagonal matrix of exponents equal to $p-y$ at $\vep=0$, $c_y$ is regular and $c_y(0)$ is invertible. In particular, operators of different free dimensions have vanishing two-point functions at separated points. For the marginal operators we write $c_{ab}$ for the entries of $c_0$.
\end{property}

\begin{property}[Tensor sources]
\label{c:tensor}
Let $s$ be the source of a relevant operator on the defect which is a tangential tensor of rank one or higher. Then $s$ is the restriction of the bulk gauge field, or $s$ can be set to zero consistently. By this we mean that its Weyl variation vanishes when $s$ vanishes, so that the couplings and the even scalar sources do not generate it. This holds, for instance, when $s$ is odd under a symmetry under which the couplings and the even scalar sources are even.
\end{property}

In the setting of section~\ref{sec:defect}, with the vertices of section~\ref{sec:barefunctional}, the two properties hold. Property~\ref{c:twopt} holds in the basis of the vertices and with positive definite $c_y(0)$, no free dimension is exceptional (section~\ref{sec:flatward}), and Property~\ref{c:tensor} holds since the only relevant non-scalar sources are the restricted gauge field and, for non-integer $d_c$, sources of non-integer dimension, which vanish consistently (appendix~\ref{app:tensors}). The theorems in this setting therefore do not assume them. Outside it, for free bulks which are not unitary, they are assumptions, which we state where we use them (section~\ref{sec:nonunitary}), while at codimension one with fixed codimension and for an interface with a field of its own Proposition~\ref{prop:free1} proves them.

\subsection{Hypotheses}
\label{sec:hypotheses}

The first hypothesis concerns finiteness in flat space with the defect, the second the bulk.

\begin{hypothesis}[Finiteness with the defect]
\label{hyp:defect}
(a) In flat space with the defect on the plane $x_\perp=0$, the renormalised functional $W$ with the bare couplings and relevant sources of section~\ref{sec:barefunctional} and the density $\cX_D$ is finite at each order in the sources at vanishing odd and non-integer defect and bulk sources, for smooth compactly supported defect couplings and relevant sources, for bulk sources of the class $\cS_p$, and for families which depend analytically on $\vep$. The flat parts of the coefficients of $F_t$ are pure poles, while the curvature terms of $F_t$ are not part of the hypothesis. At $h=0$ the bulk bare sources and $\cX$ are those of the finiteness hypothesis of~\cite{Reehorst:sphere}. (b) There are matrices $Z^{\rm b}_t(g|)$, with $Z^{\rm b}_t-1$ a real pure pole without term of degree zero, such that at $h\equiv0$ the correlators of the restricted operators $\hO_t=Z^{\rm b\,T}_t\mathcal O_t|$ integrated against smooth compactly supported defect sources, in the presence of bulk sources of the class, are finite when the support of one defect source has positive distance from the supports of all other sources, including the bulk couplings. Here the correlators are the derivatives of $W$ at $h\equiv0$, which are connected, and we need them only at first order in the separated source.
\end{hypothesis}

\begin{hypothesis}[Bulk]
\label{hyp:bulk}
(a) At vanishing odd and non-integer bulk sources, the bulk vector field, the rotation parameter and the coefficients of the Weyl variations of the bulk sources on $\cB$ are regular, and the inhomogeneous variations $V^\sM$ of the bulk relevant sources vanish at $g=0$ on $\cB$. (b) The bulk couplings are constant at a zero $g_*$ of the bulk vector field $\hB$ which is a formal power series in $\vep^{1/\mathsf m}$ without constant term, with an integer $\mathsf m\geq1$, and $a=0$. The bulk relevant sources vanish, in a scheme in which their Weyl variation at constant couplings and vanishing relevant sources vanishes at $g_*$ on the spheres of every radius, for $\sigma=b\cdot X$ and for constant $\sigma$. This scheme differs from that of the bulk bare sources of Hypothesis~\ref{hyp:defect}(a) by a local redefinition of the bulk relevant sources with regular coefficients which vanish at $g=0$.
\end{hypothesis}

For the mass source of a scalar bulk the scheme of part (b) of Hypothesis~\ref{hyp:bulk} is the divergence scheme $\sM=\sM'-d_\alpha\nabla^2g^\alpha-k_RR$ of~\cite[secs.~4.4 and~4.5]{Reehorst:sphere}. In it the Weyl variation of the bulk source at constant couplings on the unit sphere is $-\sigma\vk(g)$ with $\vk$ quadratic in $\hB$~\cite[Prop.~8]{Reehorst:sphere}, which vanishes at $g_*$. On a sphere of another radius the variation is multiplied by the ratio of the scalar curvatures, so that it vanishes at $g_*$ on the spheres of every radius. The values of the couplings are those at $g_*$, while all coefficients are defined as regular functions at general $g$ and evaluated at $g_*$. Hypothesis~\ref{hyp:defect} is stated for the bare sources of minimal subtraction, in which $\sM'=0$ is the source $\sM=-k_RR$ on a sphere at constant couplings. The redefinition is local with regular coefficients, so that the defect bare sources keep the form of section~\ref{sec:barefunctional}, with the terms in $\sM|$ becoming curvature terms whose coefficients are those of these terms multiplied by the regular $k_R$, and the statements below at vanishing bulk relevant sources hold at $\sM'=0$, provided $k_R$ vanishes at $g=0$. This follows from~\cite[Lemma~8]{Reehorst:sphere}, the bulk form of the change of scheme of section~\ref{sec:derivative}, in which $k_R=-y_0/(d(d-1))$ for a source of dimension two and $y_0$ is fixed by $\vk_{\rm h}-\vk_{\rm c}$ of the mass source on the unit sphere and by a term proportional to $\hB$, which vanishes at $g=0$, so that $k_R(0)=0$ when $\vk_{\rm h}-\vk_{\rm c}$ vanishes at $g=0$. This vanishing follows from the vanishing part of Hypothesis~\ref{hyp:bulk}(a), since the sphere is locally a background of $\cB$ and at $g\equiv0$ the inhomogeneous variation of the mass source vanishes. The one-form $\ell_{\rm h}$ of the mass source does not enter $k_R(0)$. It fixes $d_\alpha$ in the same way~\cite[Lemma~8]{Reehorst:sphere}, so that $d_\alpha(0)=0$ when $\ell_{\rm h}$ vanishes at $g=0$, which is the other half of the last statement of~\cite[Property~2]{Reehorst:sphere}. Part (a) gives Property~\ref{c:reg}(c), since $\hB$ and $\xi$ do not depend on the background, the coefficients of the Weyl variation of the bulk relevant sources are local, and the spheres are locally backgrounds of $\cB$. Part (b) fixes the bulk, and section~\ref{sec:bulkfixed} explains why it is needed. Every theorem on the gradient formula outside section~\ref{sec:joint} assumes it, so that these theorems concern the flow of the defect couplings at a fixed point $g_*$ of the bulk. All coefficients are defined at general bulk couplings, Proposition~\ref{prop:On} also allows the bulk coupling as a parameter, and the bulk couplings run only in section~\ref{sec:joint}, where we consider the joint space of bulk and defect couplings. Sections~\ref{sec:bareprops}, \ref{sec:weyl} and~\ref{sec:sphere} derive Properties~\ref{c:cov} to~\ref{c:fin} from the two hypotheses and the vertices of section~\ref{sec:points}.

Part (b) of Hypothesis~\ref{hyp:defect} states that at $h\equiv0$ the restricted operators need a multiplicative normalisation only, without mixing with the jets of the bulk couplings or with the curvature, which would otherwise enter $F_t$. The operators $\hO_t$ need not be the restrictions of the operators to which the bulk sources couple. Through Lemma~\ref{lem:low}(c) and Theorem~\ref{thm:regW} part (b) makes the reference bare relevant sources vanish, so that $F_D$ is the difference of $\Phi$ with and without the defect. Section~\ref{sec:eulerfixed} uses this for $p\geq3$, while Theorem~\ref{thm:flat} does not use part (b). It uses the property $L_h(0,g|)=0$ of the bare form, which part (a) contains and which Lemma~\ref{lem:transparent} derives from finiteness under a condition on the correlators of the restricted marginal operators of the same kind as part (b).

Hypothesis~\ref{hyp:bulk} concerns the bulk alone. Its part (a) gives the vanishing of $\vk_{\rm h}-\vk_{\rm c}$ at $g=0$ of~\cite[Property~2]{Reehorst:sphere}, and not the vanishing of $\ell_{\rm h}$ at $g=0$ stated there (section~\ref{sec:flatward}). For multiscalar $\phi^4$ theory part (a), and part (b) at every zero of the stated form, follow from results of~\cite{Reehorst:sphere}, given its finiteness hypothesis~\cite[Hypothesis~1]{Reehorst:sphere}, which part (a) of Hypothesis~\ref{hyp:defect} contains at $h=0$. For the Yukawa bulk both follow in the same way (Lemma~\ref{lem:yukbulk}). For the theory of cubic scalars part (b) holds in this sense for bulk bare sources of the kind described in section~\ref{sec:corollaries}, while part (a) is assumed for them. For a free bulk with $2<d_c<6$ both parts hold by Lemma~\ref{lem:freebulk}, with the curvature term of the bare mass source fixed as stated there. For the sextic bulk in $d=3-\vep$ both parts follow from results of~\cite{Reehorst:sphere}, given its finiteness hypothesis for the sextic theory (section~\ref{sec:codim}). For the other bulks of the class, among them the interacting bulks with non-integer $d_c$ and the free bulks with $d_c\geq6$, both parts are assumed. The forthcoming work~\cite{Reehorst:finite} proves part (a) for the cubic bulk and for the scalar bulks with non-integer $d_c$. Both hypotheses are stated at vanishing odd and non-integer bulk sources, and no theorem of this paper switches these sources on. In part (a) of Hypothesis~\ref{hyp:bulk} the restriction is needed for the sextic bulk, whose bare mass source contains a pole quadratic in the odd source of $\phi^4$ already in the free theory (section~\ref{sec:flatward}). For bulks for which~\cite{Reehorst:sphere} states no finiteness hypothesis, such as those with non-integer $d_c$, Hypothesis~\ref{hyp:defect}(a) at $h=0$ is itself the bulk finiteness statement, the flat part of the hypothesis of~\cite[sec.~8.1]{Reehorst:sphere}, for the class $\cS_p$. Sections~\ref{sec:corollaries} and~\ref{sec:scope} give the results of~\cite{Reehorst:sphere} which we use.

In the other settings of this paper the two hypotheses take the following forms. Hypothesis~\ref{hyp:codim} is Hypothesis~\ref{hyp:defect} for the interfaces and boundaries of codimension one (section~\ref{sec:codim}). Hypothesis~\ref{hyp:dfield} takes the place of part (a) of Hypothesis~\ref{hyp:defect} for an interface with a field of its own (section~\ref{sec:dfield}). Hypothesis~\ref{hyp:ferm} is Hypotheses~\ref{hyp:defect} and~\ref{hyp:bulk} for the bulks with Dirac fermions (section~\ref{sec:fermions}).

\section{Bare functional}
\label{sec:bareprops}

In this section we collect the properties of the bare functional with points on the defect which the Ward identities need, we define the defect vector field and the Weyl variation of the sources, we show that the field rotations enter only through the bulk, and we write the functional $W^\sharp_D$ of Definition~\ref{def:bare} through the bare sources. Together they give Property~\ref{c:cov}.

\subsection{Points on the defect}
\label{sec:points}

\begin{proposition}[Integrals with points on the defect]
\label{prop:C}
Let the bulk vertices be those of~\cite[apps.~C to~E]{Reehorst:sphere} and let the defect vertices be monomials in the restricted bulk fields. (i) The integrals \eqref{eq:gramD} extend to meromorphic functions of $d$ and $\Dp$, whose poles lie on a locally finite set of lines. (ii) The line $\Dp=\tfrac12(d-2)$ is not a line of poles, and there is no line of poles on which $d$ is fixed. (iii) On the line, away from its poles in $\vep$, the bare functional is covariant under the conformal maps $f$ of $S^d$ which preserve $S^p$ and lie in the component of the identity,
\begin{equation}
W_0^S\big[\{\Omega_f^{w}\,\chi_0\circ f\}\big]=W_0^S\big[\{\chi_0\}\big] \, ,
\label{eq:covD}
\end{equation}
with $\Omega_f$ the conformal factor of $f$, each bare quantity transformed with its weight and the one-form pulled back, also in its first-order form. At constant sources it is invariant under ${\rm O}(p+1)$ acting on $X_\parallel$, and with one defect point $Y$ held fixed at constant other sources an integral with the factor $b\cdot X$ at another point is a multiple of $b\cdot Y$. It is invariant under the background gauge transformations of~\cite[Prop.~27]{Reehorst:sphere} combined with $\chi_0\to\chi_0-(\omega|\,\chi_0)$ for the defect couplings and relevant sources, where $\omega|$ acts on their field indices. (iv) The bounds of~\cite[Lemma~29]{Reehorst:sphere} on the polar parts hold, with the defect sources measured by the suprema of their derivatives on $S^p$, and the same statements hold for the flat functional in the chart.
\end{proposition}

We prove the proposition in appendix~\ref{app:defectmero}, where we follow~\cite[apps.~C to~E]{Reehorst:sphere} and write out the steps which the defect points change. The lines of poles of fixed $\Dp$ are those of sets of defect points alone, such as the poles at $2\Dp=1+2k$ of $\int\!\!\int s^{-2\Dp}$ on $S^1$, and they cross the line $\Dp=\tfrac12(d-2)$ in isolated points, where the defect couplings are renormalised. Appendix~\ref{app:derivvert} shows that in the setting of section~\ref{sec:defect} the relevant and marginal defect vertices with derivatives are single restricted fields with derivatives or tangential derivatives of monomials.

\begin{lemma}[Flat conformal invariance]
\label{lem:flatinv}
The flat bare functional with the defect on the plane is invariant, at first order, under the conformal transformations of $\mathbb R^d$ which preserve the plane and lie in the component of the identity, when each bare quantity of weight $w$ transforms as a scalar density of weight $w$ and the one-form as a one-form. This holds for compactly supported sources of the class and smooth compactly supported defect sources. The conformal factors of the dilatation and of the special conformal transformation with parameter $b$ parallel to the plane are $\sigma=1$ and $\sigma=2b\cdot x$, with the vector fields $v=x$ and $v=2(b\cdot x)x-x^2b$.
\end{lemma}

\begin{proof}
The conformal maps of $S^d$ which preserve $S^p$ form the group ${\rm SO}(p+1,1)\times{\rm SO}(q)$, and in the chart from $P\in S^p$ their Lie algebra acts as the algebra of the translations, rotations, dilatations and special conformal transformations along the plane, together with the rotations of the normal directions. We first note that the boost along $P$ is the dilatation $x\to e^\zeta x$ of the chart, since $x^2=(1+P\cdot X)/(1-P\cdot X)$ is multiplied by $e^{2\zeta}$~\cite[app.~B.3]{Reehorst:sphere}. We let the sources on the sphere vanish near $P$. For a small parameter we find that their images under the map vanish near $P$ as well, so that the chart applies on both sides of the first-order form of \eqref{eq:covD}. A bare source of weight $w$ is $\Omega^w\chi_0$ in the chart, and we find that the transformation induces on it the flat transformation with the conformal factor $\sigma-v\cdot\pr\log\Omega$. Finally we use that every compactly supported source of the class is the image in the chart of a source on the sphere which vanishes near $P$, which gives the statement.
\end{proof}

\subsection{Vector field and rotations}
\label{sec:vecfield}

\begin{lemma}[Vector field and Weyl variation]
\label{lem:vecfield}
Let the Weyl variation $\sigma\hB$ of the bulk couplings change the bare bulk couplings by their weights and by the rotation of the fields with the parameter $\sigma\xi(g)$. (i) There is a unique variation $\delta^{\rm W}_\sigma h=\sigma\hb(h,g|)$, without derivatives of $\sigma$, which together with it changes $h^a_0$ by $-\vep k_a\sigma h^a_0-\sigma(\xi(g)h_0)^a$, where $\xi$ acts on the field indices. The vector field $\hb$ is a covariant power series in $(h,g|)$ with real coefficients which are Laurent polynomials in $\vep$. At $h=0$ it takes the value $\hb(0,g|)=-(1+\pr_hL_h)^{-1}\big(\vep kL_h+\pr_gL_h\cdot\hB+\xi L_h\big)|_{h=0}$, which vanishes when $L_h(0,g|)=0$, and up to terms of degree two it is $-\vep k_ah^a+\vep(k_\alpha-k_a)L^{(1)}_{a\alpha}g^\alpha$, where $L^{(1)}_{a\alpha}g^\alpha$ is the part of $L_h$ linear in $g|$. (ii) For each relevant source there is a unique local variation which changes $s_{t,0}$ by $-w_t\sigma s_{t,0}-\sigma\xi s_{t,0}$, given the variations of the sources of lower dimension. It has the form \eqref{eq:var} with
\begin{equation}
\Ups=-\vep k_t-\bar Z_t^{-1}\big(\hb\cdot\pr_h\bar Z_t+\hB\cdot\pr_g\bar Z_t+\xi\bar Z_t\big) \, , \qquad \cV_\sigma=\big(\bW_\sigma+\sigma(y_t-\Ups)\big)F_t\big|_{s'=0} \, ,
\label{eq:Upsdef}
\end{equation}
and if $\Ups$ is regular it has no term of order zero.
\end{lemma}

\begin{proof}
(i) Since $h_0$ is a function of $h$ and $g|$ at the same point, we see that the required change of $h_0$ depends only on $\sigma$ and on the values of the couplings there. We write the condition as $\pr_hh_0\cdot\hb+\pr_gh_0\cdot\hB=-\vep k\,h_0-\xi h_0$, with $k$ the diagonal matrix of the $k_a$. We invert the matrix $\pr_hh_0=1+\pr_hL_h$ as a formal power series, which gives a unique $\hb$. Its term of degree one follows from the part of $L_h$ linear in $g|$, since $L_h$ has no other term of degree one, and from the term $-\vep k_\alpha g^\alpha$ of $\hB^\alpha$, and setting $h=0$ gives $\hb(0,g|)$. Covariance and reality follow from those of $L_h$, $\hB$ and $\xi$. (ii) We require the change of \eqref{eq:bare} and obtain $\bar Z_t(\delta s_t-\delta F_t)+(\delta\bar Z_t)(s_t-F_t)=-(w_t+\xi)\sigma\bar Z_t(s_t-F_t)$, where $\delta\bar Z_t=\sigma(\hb\cdot\pr_h+\hB\cdot\pr_g)\bar Z_t$ and $\delta F_t$ is the change of $F_t$ under the metric and under the variations of the couplings and of the lower sources. Solving for $\delta s_t$ we obtain $\delta s_t=-\sigma(y_t-\Ups)(s_t-F_t)+\delta F_t$ with $\Ups$ of \eqref{eq:Upsdef}, which is \eqref{eq:var}. If $\Ups$ is regular, its term of order zero is its value at $h=g=\vep=0$, where $\bar Z_t=1$ since $Z^{\rm b}_t-1$ and $Z_t-1$ have no term of degree zero, $\hb$ and $\hB$ vanish and $\xi$ vanishes, so that it equals $-\vep k_t$ at $\vep=0$, which is zero.
\end{proof}

We note that the renormalised couplings vary by $\sigma\hb$, and the rotation $\xi$ is part of $\hb$ and of $\Ups$. At a zero $g_*$ of $\hB$ the constant rotation $\xi_*=\xi(g_*)$ remains in both. We now show that the field rotations enter in no other way.

\begin{lemma}[Field rotations]
\label{lem:rot}
In the setting of section~\ref{sec:defect}, the Weyl variations of the bulk relevant sources and of the background gauge field do not depend on the defect couplings and relevant sources. At constant bulk couplings and $a=0$ on $S^d$ the Weyl variation of the gauge field vanishes.
\end{lemma}

\begin{proof}
The bulk bare sources and the bulk density $\cX$ do not depend on the defect quantities, since at $h=0$ they are those of the bulk theory by Hypothesis~\ref{hyp:defect}(a), and by the convention of section~\ref{sec:blocks} a term localised on the defect, proportional to $\delta(x_\perp)$ or its normal derivatives, is part of the bare source of the corresponding restricted operator. Such a term of the one-form $a_\mu$ of dimension one would be $\delta(x_\perp)$ times a tangential one-form of dimension $1-q_c$, since the normal components carry an odd number of normal indices. For $q_c\geq1$ this dimension is not positive, and such a one-form cannot be built from the blocks. For $q_c=1$ the restricted current is marginal on the defect, but its coupling is a vector, which the scalar setting excludes. For $0<q_c<1$, which needs a non-integer $d_c$, the term is by the convention of section~\ref{sec:blocks} the source of the restricted current, a vector source of the non-integer dimension $1-q_c$, and it stays zero at vanishing non-integer sources, since all other blocks have integer dimension, as in Lemma~\ref{lem:parity}(ii) and Proposition~\ref{prop:tensors}(i). Hence the variation of $a_\mu$ is that of the bulk, $\sigma\tilde\rho_\alpha D_\mu g^\alpha$~\cite[Lemma~24]{Reehorst:sphere}, which vanishes at constant couplings and $a=0$. It is the unique variation without a term in $\pr_\mu\sigma$ which changes the bare quantities by their weights up to a gauge transformation, and its gauge parameter $\sigma\xi$ is the rotation inside $\hb$.
\end{proof}

Note that another split of the Weyl variation, with a term $c(g)\pr_\mu\sigma$ in the variation of the gauge field, changes the parameter of the gauge transformation to $\sigma(\xi+c)$ and the vector field to $\hb-ch$. Such a term does not drop out of a Ward identity by gauge invariance, since the gauge invariance concerns the joint transformation of the gauge field and of all charged quantities, so that a variation of the gauge field alone acts as a rotation of the couplings and relevant sources with the parameter $-c\sigma$.

In the bulk the corresponding one-form $\tilde\rho_I$ of~\cite[Property~2 and Lemma~24]{Reehorst:sphere} multiplies $\pr g^I$ and does not vanish in general. At a zero $g_*$ the bulk couplings are constant, so that it does not enter and the gauge field does not vary, and by the lemma no defect counterpart exists. Hence the only trace of the field rotations at $g_*$ is the constant rotation $\xi_*$ inside $\hb$ and $\Ups$. In particular the conformal defect is a zero of the rotated vector field $\hb$.

\subsection{Constant rescaling}
\label{sec:rescaling}

We now write the functional $W^\sharp_D=\De W_D$ of Definition~\ref{def:bare} through the bare sources. Let $\chi_{i,0}$ denote the bare sources, bulk and defect, with weights $w_i=y_i+\vep k_i$, where $y_i$ is the dimension at $\vep=0$ ($y_i=0$ for couplings). Let $\Ec=\sum_i\vep k_i\int\chi_{i,0}\,\delta/\delta\chi_{i,0}$, in which each integral counts $\chi_{i,0}$. At each order in the bare sources the bare functional $W_0$ is a sum of terms with fixed numbers of each bare quantity, and $\Ec$ multiplies each term by the sum of the terms $\vep k_i$ of the weights of its bare quantities.

\begin{lemma}[Constant rescaling]
\label{lem:ident}
Let every term of $\cX_D$ have dimension $p$, and let the bare sources be local covariant functions of their dimension. Then on $\cB$ and on the spheres
\begin{equation}
W^\sharp_D=\Ec W_0\big[\psi_0,h_0,s_0\big]-\Ec W_0\big[\psi_0,h_0^\circ,s_0^\circ\big]
\label{eq:ident}
\end{equation}
at each order in the sources, so that $\cX_D$ drops out of $W^\sharp_D$. In flat space
\begin{equation}
W^\sharp_D=-\sum_\chi\int\big(\cL_x\chi+y_\chi\chi\big)\cdot\frac{\delta W_D}{\delta\chi} \, ,
\label{eq:sharpflat}
\end{equation}
where the sum runs over all renormalised sources $\chi$ with their dimensions $y_\chi$, with $y=0$ for the one-form, and $\cL_x$ is the Lie derivative along $x^\mu\pr_\mu$.
\end{lemma}

\begin{proof}
We use \eqref{eq:defcurved} and the definition on the spheres of section~\ref{sec:barefunctional}, which give $W_0[\lambda^2\gamma;\chi_0]=W_0[\gamma;\lambda^{w}\chi_0]$. The rescaling of $\gamma$ together with $\chi\to\lambda^{-y_\chi}\chi$ for every renormalised source multiplies every bare quantity by $\lambda^{-y}$, since it is a local covariant function of its dimension, so that $W_0$ becomes $W_0[\gamma;\lambda^{\vep k}\chi_0]$, whose derivative at $\lambda=1$ is $\Ec W_0$. Hence $\De W_0=\Ec W_0$, at the bare sources and at the reference bare sources. We note that a term of $\cX_D$ has dimension $p$ and is integrated over $p$ dimensions, so that its integral is invariant under the same rescaling and $\De$ annihilates it. The bulk density does not depend on the defect quantities and cancels in $W_D$. The renormalised functional at $h=s=0$ is the bare functional at the reference bare sources, so that $W_D$ is $W_0[\psi_0,h_0,s_0]-W_0[\psi_0,h_0^\circ,s_0^\circ]$ plus the integrals of $\cX_D$ at the two sets of sources, and \eqref{eq:sharpdef} gives \eqref{eq:ident}, since the reference bare sources are local covariant functions of their dimension as well. In flat space we use that the background $\lambda^2\delta$ is the image of $\delta$ under $x\to\lambda x$. By Lemma~\ref{lem:flatinv} and the covariance of the bare sources and of the densities, $W[\lambda^2\delta;\chi]$ is $W$ on $\delta$ at the sources pulled back by the map $x\to x/\lambda$, which for a function is $\chi(x/\lambda)$, and its derivative at $\lambda=1$ is minus the Lie derivative term.
\end{proof}

For defects without images the following lemma derives the vanishing of the reference bare sources from finiteness.

\begin{lemma}[Defects without images]
\label{lem:transparent}
Let the bare functional at vanishing bare defect sources be the bulk functional, as for the defects of section~\ref{sec:defect} and for the interfaces of section~\ref{sec:codimsetting}. Assume Hypothesis~\ref{hyp:defect}(a), let Property~\ref{c:twopt} hold, let no relevant defect operator with an even source have an exceptional free dimension $\tfrac12(p-2)-k$ with an integer $k\geq0$, and let the connected correlators of the bulk theory with a restricted monomial of the defect vertices at a point outside the support of the bulk couplings be finite. Then $L_h(0,g|)=0$, and in flat space at vanishing bulk relevant sources the reference bare relevant sources vanish.
\end{lemma}

\begin{proof}
In flat space at vanishing bulk relevant sources a reference bare source is, by the bare form, a local expression in the jets of the bulk couplings of the dimension of the source. For a relevant source it is a scalar of dimension $0<y<p$ with an even number of derivatives, since its indices are contracted with the metric and the Levi-Civita tensor of the defect would need $p$ of them, so that the reference bare sources of odd and of non-integer dimension vanish. We proceed by induction in the degree $n$ in the bulk couplings, jointly for $L_h(0,g|)$ and the reference bare sources of even dimension. Their terms of degree zero vanish, since $L_h$ has no term of degree zero and in flat space no constant has a positive dimension. Let $n\geq1$, and let these terms vanish below degree $n$. We take bulk couplings $g$ with compact support near the origin and, far away, a coupling $h$ or an even relevant source $s_y$, with support at positive distance from that of $g$, and we take the term of $W$ of degree $n$ in $g$ and linear in the far source. The density $\cX_D$ does not contribute to it, since the supports are disjoint. Its other contributions are of two kinds. The first is the free two-point function of the term of degree $n$ of a reference bare source with the far source. A reference bare source of degree $n$ together with further bulk vertices has a degree above $n$, the terms of lower degree vanish, and at the far point the bulk couplings vanish, so that there the bare source is the renormalised one times $\mu^{\vep k}$ by the bare form. By Property~\ref{c:twopt} only the reference bare sources of the free dimension of the far source enter. The second is the connected correlator of the restricted operator at the far point with the bulk interactions near the origin. It is a correlator of the bulk theory, in which no defect vertex sits near the origin and the operator sits where the couplings vanish, so that no counterterm involves its point, and it is finite by assumption. Hence the first kind is finite. For the far coupling we take $g=\chi\bar g$ with a constant $\bar g$ and $\chi\geq0$, so that the term of degree $n$ of $L_h(0,g|)$ is $\chi^nL^{(n)}(\bar g)$, and Lemma~\ref{lem:far}(ii) gives that the pure pole $L^{(n)}(\bar g)$ is regular, hence zero. For the far source $s_y$ the term of degree $n$ of the reference bare source of dimension $y$ is a polynomial $\Psi$ in the jets of $g$ whose coefficients are pure poles, since $L_h$ and the flat parts of the coefficients of $F_t$ are pure poles and the terms of lower degree vanish, and Lemma~\ref{lem:far}(i) with $\alpha=\Dh_y(0)$, which is not exceptional, gives that $\Psi$ is regular, hence zero. This holds for every $g$, and the jets of $g$ at a point are independent, so that the coefficients of $\Psi$ vanish, which is the step.
\end{proof}

When $L_h(0,g|)=0$ the reference bare couplings vanish, and the reference bare relevant sources vanish when the parts of the $F_t$ independent of the lower sources vanish at $h\equiv0$, which holds under Hypothesis~\ref{hyp:defect}(b) for the curvature terms of Theorem~\ref{thm:regW}. Then \eqref{eq:ident} is the difference of $\Ec W_0$ with and without the defect. In both cases the counterterms of the identity sector drop out of $W^\sharp_D$, which is finite where $W_D$ is, although $W_0$ alone is not finite. In flat space each term of \eqref{eq:sharpflat} is a first derivative of $W$ in the direction of a source of the class, since $\cL_x\chi$ is again in the class. For odd $p$, at vanishing odd and non-integer sources, a scalar of odd dimension $p$ needs the Levi-Civita tensor of the defect (Lemma~\ref{lem:parity}, whose proof applies at $y=p$), and by the reflection of Lemma~\ref{lem:reflection} below the integral of $\cX_D$ vanishes in flat space, so that there $W_D$ is the difference of $W_0$ with and without the defect. With non-integer sources switched on, such as the products $s_{5/2}s_{5/2}$ at $p=5$, the density is not zero and we use $W^\sharp_D$. We collect the functionals of the bare sources which we use in the following definition.

\begin{definition}[Bare-type functional]
\label{def:FD}
Let $\Phi$ be a polynomial in $\Ec$, whose coefficients are polynomials in $\vep$, applied to $W_0$. A \emph{bare-type defect functional} is
\begin{equation}
F_D[\psi,h,s]=\Phi\big[\psi_0,h_0,s_0\big]-\Phi\big[\psi_0,h_0^\circ,s_0^\circ\big] \, .
\label{eq:FD}
\end{equation}
We write $W^\flat_D$ for $\Phi=W_0$, and $W^\sharp_D$ also for $\Phi=\Ec W_0$, which under the assumptions of Lemma~\ref{lem:ident} is the functional of Definition~\ref{def:bare}. In the following we take $F_D=W^\flat_D$ for odd $p$ and $F_D=W^\sharp_D$ for even $p$.
\end{definition}

By Lemma~\ref{lem:ident} the two meanings of $W^\sharp_D$ agree, and at vanishing odd and non-integer sources $W^\flat_D$ is the renormalised defect functional $W_D$ in flat space for odd $p$, for the vertices of Lemma~\ref{lem:reflection} below. For $p=1,2$ the reference bare sources vanish, since there are no relevant defect sources at vanishing odd and non-integer sources and $L_h$ vanishes at $h=0$ by the bare form. For $p\geq3$ they vanish under Hypothesis~\ref{hyp:defect}(b), for the curvature terms of Theorem~\ref{thm:regW}, and the defect divergence scheme keeps the vanishing, since then $Y=0$ at $h\equiv0$ (Lemma~\ref{lem:scheme}). They vanish under the assumptions of Theorems~\ref{thm:dfield} and~\ref{thm:codim}, except at the boundaries of the sextic bulk with Neumann fields, where the reference is the boundary at the renormalised coupling $h=0$. Besides these two functionals we use only $(\vep+\Ec)W_0$, for the defects of codimension one in section~\ref{sec:codim}, where it is $(\vep+\De)W_D$.

Note that the choice matters for the inner product, since $W^\flat_D$ has a pole at $\vep=0$ in its inner product for even $p$ while the inner product of $W^\sharp_D$ is of order $\vep$ for odd $p$ (Proposition~\ref{prop:low}). For odd $p$ the functional $W^\sharp_D$ is no substitute for $W^\flat_D$. Since the Ward identity of $W^\flat_D$ has no anomaly (section~\ref{sec:covrot}), we have $W^\sharp_D=-\bD W^\flat_D$, so that at $g_*$ and without relevant sources the inner product of $W^\sharp_D$ on the sphere data is minus the Lie derivative along $\hb$ of the inner product $G$ of $W^\flat_D$, while its potential $-G(\hb,\hb)$ vanishes at every zero of $\hb$.

\begin{lemma}[Reflection along the defect]
\label{lem:reflection}
Let the bulk and the defect vertices be those of Proposition~\ref{prop:C}, or let the bulk be one of section~\ref{sec:fermsetting} with defect vertices which are monomials in the restricted scalar fields and the restricted bilinears of section~\ref{sec:fermions} without the volume element of the defect, with hermitian flavour matrices. Then no integrand of the bare functional contains the Levi-Civita tensor of the defect, and the following holds. Let $R\in{\rm O}(p+1)$ with $\det R=-1$ act on $X_\parallel$, or let $R$ be a reflection of the coordinates $x_\parallel$ of the plane. (i) The bare functional is invariant when every bare source is replaced by its pullback by $R$, the one-form pulled back as a one-form. (ii) Assume in addition Hypothesis~\ref{hyp:defect}(a). Then for odd $p$, at vanishing odd and non-integer sources, the integral of the density $\cX_D$ vanishes in flat space for all sources.
\end{lemma}

\begin{proof}
(i) In \eqref{eq:gramD} the measure $d^{p+1}X_\parallel$, the chordal distances and the transverse lengths and cosines are invariant under $R$, and so is the class $\cS_p$. The bulk vertices of~\cite[apps.~C to~E]{Reehorst:sphere} and the monomial defect vertices contain no Levi-Civita tensor, so that each integrand is a function of the scalar products of the chords and of their contractions with the one-form. In the bulk of section~\ref{sec:fermsetting} the trace of a fermion loop whose vertex matrices carry no gamma matrices is a polynomial in these scalar products~\cite[eq.~(84)]{Reehorst:sphere}, and a bilinear defect point enters the loop as a Yukawa vertex does, with $M$ in place of a Yukawa matrix. A pseudoscalar bilinear point gives, by the reduction of pseudoscalar points of section~\ref{sec:fermp3}, a constant times the loop with a scalar bilinear point, and the contracted traces of the four-fermion vertices are polynomials in the scalar products~\cite[sec.~8.6]{Reehorst:sphere}. Hence each term is invariant under the change of variables $X_\parallel\to RX_\parallel$ in its region of convergence, and on the line by the meromorphy of Proposition~\ref{prop:C} and of its analogues in section~\ref{sec:fermions}, which for the four-fermion bulks we show in appendix~\ref{app:fermlines}. In flat space the same argument applies to the reflections of $x_\parallel$. (ii) The bulk bare sources and the bulk density contain no Levi-Civita tensor, since $d$ is not an integer. The counterterm $L_h$ depends only on the values of the couplings, and the terms of $F_t$ have dimension below $p$, while a term with the Levi-Civita tensor of the defect has dimension at least $p$ by the counting of Lemma~\ref{lem:parity}(iii). Hence the bare sources of the pulled-back sources are the pullbacks of the bare sources, and by (i) $W_0$ takes the same value at $\chi$ and at $R^*\chi$, where $\chi$ stands for all renormalised sources. We write $\cX_D=\cX_D^++\cX_D^-$ with $\cX_D^\pm$ even and odd under $R$, so that $\int\cX_D[R^*\chi]=\int(\cX_D^+-\cX_D^-)[\chi]$. The sources $R^*\chi$ are again in the class, and Hypothesis~\ref{hyp:defect}(a) for $\chi$ and for $R^*\chi$ gives that $W[\chi]-W[R^*\chi]=2\int\cX_D^-[\chi]$ is finite. Since it is a pure pole, it vanishes. The part $\cX_D^+$ is a scalar of dimension $p$ built from the blocks of section~\ref{sec:blocks} without the Levi-Civita tensor, and at vanishing odd and non-integer sources the counting of Lemma~\ref{lem:parity}(i), which applies at $y=p$, gives it an even dimension, so that it vanishes for odd $p$.
\end{proof}

By part (ii), for the bulks and vertices of the lemma and every odd $p$ the functional $W^\flat_D$ is the renormalised defect functional in flat space, which is why we take $F_D=W^\flat_D$ for odd $p$. The lemma rests on the absence of the Levi-Civita tensor of the defect from the vertices. A vertex of the restricted scalar fields with this tensor has a dimension above $p$ (section~\ref{sec:defectclass}), so that it is neither marginal nor relevant. Among the theories which we study the exceptions are fermion bilinears. Two bilinears at $p=3$ contain the tensor, the axial bilinear $\epsilon^{abc}\bar\psi\gamma_{abc}M\psi|$ and the normal component of the vector current. In section~\ref{sec:fermp3} we show that the gradient formula holds with these two couplings as well, with a density whose integral need not vanish. At $p=2$ below four dimensions a further bilinear contains the tensor, and so does the tangential bilinear on a line in the four-fermion bulks, and we set their couplings to zero (sections~\ref{sec:fermbelow} and~\ref{sec:fermtwo}).

\subsection{Covariance and rotations}
\label{sec:covrot}

\begin{proposition}[Covariance and rotations]
\label{prop:covrot}
Let the bare couplings and relevant sources have the form of section~\ref{sec:barefunctional}, with the variations of Lemma~\ref{lem:vecfield}, and let $\Phi=W_0$ or $\Phi=\Ec W_0$. Then the bare-type functional $F_D$ satisfies Property~\ref{c:cov}, and by Lemma~\ref{lem:rotinv} it is invariant under the infinitesimal rotations of ${\rm SO}(p+1)$.
\end{proposition}

\begin{proof}
Property~\ref{c:cov}(a) is Lemma~\ref{lem:vecfield} together with the corresponding statements for the bulk couplings and the gauge field~\cite[Lemma~24]{Reehorst:sphere} and for the bulk relevant sources, whose bare sources change by their weights up to the gauge transformation by their bare form in minimal subtraction~\cite[sec.~6]{Reehorst:sphere}, which is the hypothesis of~\cite[Lemma~12]{Reehorst:sphere}, all with the gauge parameter $\sigma\xi(g)$. For (b) we use that each term of $W_0^S$ is invariant under the first-order form of \eqref{eq:covD} and under the gauge transformations, by Proposition~\ref{prop:C}(iii). The operator $\Ec$ multiplies each term by a constant, and the gauge transformations change each bare quantity linearly, except the bare gauge field which changes by $D\omega$, and since the gauge field has the weight $\vep k=0$, which $\Ec$ does not count, $\Ec$ commutes with the gauge transformations and $\Ec W_0$ is invariant as well. Part (c) is the definition on the spheres, since $\Ec$ commutes with the multiplication of the bare sources by $r^w$.
\end{proof}

The proof uses no property of counterterms, so that the Ward identities of $W^\flat_D$ and $W^\sharp_D$ have no anomaly, while that of $W_D$ has the anomaly $\cA_D$.

\section{Killing identity and gradient formula}
\label{sec:generic}

In this section we derive the Killing identity with relevant defect sources from the properties of section~\ref{sec:conditions}. Beyond the terms of the gradient formula it contains a one-form built from the inhomogeneous Weyl variation of the relevant sources, and we show that the gradient formula holds whenever this one-form is $\pr_a\Xi+T_{ab}\hb^b$ with a regular function $\Xi$ and a regular symmetric tensor $T$ which vanish at the zeros of $\hb$. The argument does not depend on $p$, on the bulk theory or on the form of the defect vertices. Finally we compute the inner product of the free defect for every $p$.

\subsection{Killing vectors and sphere data}
\label{sec:spheredata}

\begin{lemma}[Conformal Killing vectors preserving the defect]
\label{lem:ckv}
Let $\sigma=b\cdot X$ with $b=(b_\parallel,0)$ and $v^\mu=-\nabla^\mu\sigma$. Then $\nabla_\mu\nabla_\nu\sigma=-\sigma\gamma_{\mu\nu}$ on $S^d$, so that $v$ is a conformal Killing vector with $\cL_v\gamma_{\mu\nu}=2\sigma\gamma_{\mu\nu}$. On $S^p$ the vector $v$ is tangent to $S^p$ and equals $-\hat\nabla\hat\sigma$, with $\hat\nabla^2\hat\sigma=-p\hat\sigma$ and $\hat\nabla\cdot v=p\hat\sigma$, and the first normal derivatives of $\sigma$ vanish on $S^p$.
\end{lemma}

\begin{proof}
In embedding coordinates $\nabla\sigma=b-\sigma X$, whose covariant derivative on the unit sphere is $-\sigma\gamma_{\mu\nu}$. On $S^p$ both $b$ and $X$ lie in the parallel subspace, so that $v$ is tangent to $S^p$, and $\hat\sigma=b_\parallel\cdot X_\parallel$ is a harmonic of degree one on $S^p$.
\end{proof}

These vectors generate, with ${\rm SO}(p+1)$, the conformal group ${\rm SO}(p+1,1)$ of the defect. For a harmonic $\hat\sigma$ every linear differential expression $\mathsf T$ built from the metric and the curvature of the round $S^d$, with constant coefficients and the normal derivatives acting on $\sigma$, satisfies $\mathsf T\sigma=e_{\mathsf T}\sigma$ on $S^p$ with a number $e_{\mathsf T}$, since every derivative of $\sigma$ reduces to $\sigma$ or $\hat\nabla\sigma$ and no vector is available to contract $\hat\nabla\sigma$ with~\cite[sec.~4.3]{Reehorst:sphere}. The Levi-Civita tensor of the defect does not enter, since by Lemma~\ref{lem:parity}(iii) its terms have dimension at least $p$, above the dimension of the relevant sources. Hence, for a function $f$ on $S^p$ and such an expression $\mathsf T$ which contains only derivatives along $S^p$, we have $\int_{S^p}\hat\sigma\,\mathsf Tf=e_{\mathsf T^\dagger}\int_{S^p}\hat\sigma f$ with the formal adjoint $\mathsf T^\dagger$, an expression of the same kind, and $\int_{S^p}\mathsf Tf=0$ if $\mathsf T$ contains at least one derivative.

Let $s$ be an even source of dimension $y$, at vanishing relevant sources, vanishing gauge field and constant bulk couplings $g_*$. We expand its inhomogeneous variation on the unit sphere at defect couplings $h_c+\delta h(x)$ around constant $h_c$,
\begin{equation}
\cV_\sigma=-\sigma\,\kh(h)-\sL_a[\sigma;\delta h^a]-\sQ_{ab}[\sigma;\delta h^a,\delta h^b]+\dots \, , \qquad
\cV_1=-\kc(h)-\sL_a[1;\delta h^a]-\sQ_{ab}[1;\delta h^a,\delta h^b]+\dots \, ,
\label{eq:Vexp}
\end{equation}
for a harmonic $\sigma$ and for $\sigma=1$ respectively. Here $h=h_c+\delta h$ in the functions $\kh$ and $\kc$, the term $\sL_a$ is linear in $\delta h^a$ with at least one derivative of it, and $\sQ_{ab}$ is bilinear with at least one derivative of each argument and symmetric under the exchange of the pairs $(a,\cdot)$ and $(b,\cdot)$. The coefficients of $\sL$ and $\sQ$ are functions of the couplings at the point $x$. We call $\kh$ and $\kc$ the \emph{flows} of the source, and we define the one-forms $\lh$, $\lc$ and the bilinear form $\cM$ by
\begin{equation}
\int_{S^p}\sL_a[\sigma;f]=-\ell_{{\rm h}a}\int_{S^p}\hat\sigma f \, , \qquad \int_{S^p}\hat\sigma\,\sL_a[1;f]=-\ell_{{\rm c}a}\int_{S^p}\hat\sigma f \, , \qquad \int_{S^p}\sQ_{ab}[1;\sigma,f]=\cM_{ab}\int_{S^p}\hat\sigma f
\label{eq:elldef}
\end{equation}
for all functions $f$ on $S^p$. By the reduction of $\mathsf T\sigma$ to $e_{\mathsf T}\sigma$ above these numbers exist, and $\cM_{ab}$ is symmetric, since a bilinear expression with a derivative on each argument reduces on two harmonics to a combination of $\sigma\sigma'$ and $\hat\nabla\sigma\cdot\hat\nabla\sigma'$ with constant coefficients. These are the defect forms of the quantities of~\cite[secs.~4.1 and~4.3]{Reehorst:sphere}, with the integral over $S^d$ replaced by the integral over $S^p$. The values are taken in the space of components of $s$.

We write $\cW_F(h)$ for the value of $F_D$ at constant $h$ and $s=0$ on the unit sphere, and for each relevant source $m=V_p^{-1}\pr_s\cW_F$ for its one-point function, where the derivative is taken with respect to a constant source. For a harmonic $\hat\sigma$ we define $\Lambda_{ab}$ and $\Lambda_{sa}$ by
\begin{equation}
\Lambda_{ab}\int_{S^p}\hat\sigma^2=\frac{\delta^2F_D}{\delta h^a\delta h^b}\big[\hat\sigma,\hat\sigma\big] \, , \qquad \Lambda_{sa}\int_{S^p}\hat\sigma^2=\frac{\delta^2F_D}{\delta s\,\delta h^a}\big[\hat\sigma,\hat\sigma\big] \, ,
\label{eq:Lambda}
\end{equation}
the second variations at constant $h$ and $s=0$ on the directions $\hat\sigma$ times unit vectors, and we set
\begin{equation}
\Pi_F=\frac1{V_p}\big(p+\hb^a\pr_a\big)\cW_F \, , \qquad G_{ab}=\frac1{V_p}\pr_a\pr_b\cW_F-\Lambda_{ab} \, .
\label{eq:PiG}
\end{equation}

We call $G$ the inner product of $F_D$. The gradient formula with relevant sources uses part (b) of Property~\ref{c:reg}, the regularity of the Weyl variation of the even sources, which section~\ref{sec:weyl} derives from flat-space finiteness.

\subsection{Killing identity with relevant sources}
\label{sec:killing}

\begin{proposition}[Killing identity with relevant sources]
\label{prop:killing}
Let $F_D$ have Properties~\ref{c:cov}, \ref{c:reg}(a), \ref{c:reg}(c) and~\ref{c:fin}, with the Weyl variation of section~\ref{sec:bare} and scalar relevant sources, let Hypothesis~\ref{hyp:bulk}(b) hold, and let the coefficients of $\cV_\sigma$ at $s=0$ on the unit sphere be regular. Then $\Lambda_{ab}$ and $\Lambda_{sa}$ do not depend on $\hat\sigma$, $\Lambda_{ab}$ is symmetric, and
\begin{equation}
\pr_a\Big(\Pi_F-\sum_s\kh\cdot m\Big)=G_{ab}\,\hb^b-n_a \, , \qquad n_a=\sum_s\Big[\kh\cdot\big(\pr_am-\Lambda_{sa}\big)+\ell_{{\rm h}a}\cdot m\Big] \, ,
\label{eq:killing}
\end{equation}
where the sums run over the relevant defect sources and the dot contracts the components of each source.
\end{proposition}

\begin{proof}
We recall that $F_D$ is the logarithm of the expectation value of the defect for odd $p$ and the response of this logarithm to a constant rescaling of the metric for even $p$, written through the bare sources (Definition~\ref{def:FD}). We first derive a Ward identity for $F_D$ on the unit sphere. We derive it at general bulk couplings, at which $\hB$ does not vanish, and we set the bulk couplings to $g_*$ at the end. The bare sources have poles in $\vep$, and $g_*$ is a power series in $\vep^{1/\mathsf m}$ without constant term, so that we can set $g=g_*$ only in expressions with regular coefficients. By Property~\ref{c:cov}(a) the variation $\delta h=\hat\sigma\hb-v\cdot\pr h$, $\delta s=\delta^{\rm W}_\sigma s-v\cdot\pr s$, together with the corresponding variation of the bulk sources, changes every bare source by $-w\sigma\chi_0-\cL_v\chi_0$ up to a background gauge transformation. For $\sigma=b\cdot X$ the Weyl rescaling $2\sigma\gamma_{\mu\nu}$ equals $\cL_v\gamma_{\mu\nu}$, so that the Weyl variation followed by the diffeomorphism along $-v$ leaves the metric fixed and changes the covariant bare quantities by $-w\sigma\chi_0-\cL_v\chi_0$. By Property~\ref{c:cov}(b) the functional $\Phi$ is invariant. The second term of~\eqref{eq:FD}, the reference term $\Phi[\psi_0,h_0^\circ,s_0^\circ]$, depends on the bulk sources only. Under the variation the reference bare coupling $h_0^\circ=h_0(0,g|)$ changes by $\pr_gh_0(0,g|)\cdot(\sigma\hB-v\cdot\pr g)$, which by the equation of Lemma~\ref{lem:vecfield}(i) at $h=0$ is $-\vep k\sigma h_0^\circ-\cL_vh_0^\circ-\sigma\xi h_0^\circ$ minus $\sigma\,\pr_hh_0(0,g|)\cdot\hb(0,g|)$, and in the same way $s_0^\circ$ changes by its weight, its Lie derivative and its rotation minus the change which the variation $\cV_\sigma|_{h\equiv0}$ of the renormalised source induces. By Property~\ref{c:cov}(b) we obtain
\begin{equation*}
\delta\,\Phi\big[\psi_0,h_0^\circ,s_0^\circ\big]=-\int_{S^p}\Big[\hat\sigma\,\hb(0,g|)\cdot\frac{\delta F_D}{\delta h}+\sum_s\cV_\sigma\big|_{h\equiv0}\cdot\frac{\delta F_D}{\delta s}\Big]_{h=0,\,s=0} \, ,
\end{equation*}
since the derivatives of $\Phi$ at the reference bare sources are those of $F_D$ at $h=s=0$. This does not depend on $h$, and at constant bulk couplings, $a=0$ and vanishing bulk relevant sources on the unit sphere it is a constant times $\int_{S^p}\hat\sigma=0$. When the bare defect sources vanish at $h=s=0$ the reference bare sources vanish and the reference term is invariant. Hence $F_D$ is invariant on the unit sphere at constant bulk couplings, $a=0$ and vanishing bulk relevant sources, and in general its variation does not depend on $h$. We first take the bulk couplings constant but general, with $a=0$ and vanishing bulk relevant sources. The gauge field then does not vary, since its variation $\sigma\tilde\rho_\alpha D_\mu g^\alpha$ of Property~\ref{c:cov}(a) vanishes at constant bulk couplings and $a=0$, while the bulk couplings change by $\sigma\hB$ and the bulk relevant sources by their inhomogeneous variation, which gives two additional terms, $\int_{S^d}\sigma\hB^\alpha\,\delta F_D/\delta g^\alpha$ and the corresponding term of the bulk relevant sources. The gauge transformation with the parameter $\sigma\xi$ of Property~\ref{c:cov}(a) acts on the bare quantities, where it is a symmetry of $\Phi$ by Property~\ref{c:cov}(b). By Property~\ref{c:fin} the first variations of $F_D$ in the bulk directions and their first variations in $h$ are regular, and their coefficients are regular by Property~\ref{c:reg}(c) and vanish at $g_*$, the coefficient $\hB$ since $g_*$ is a zero and the variation of the bulk relevant sources by Hypothesis~\ref{hyp:bulk}(b). Hence both terms and their first variations in $h$ vanish at $g_*$. The remaining terms are products of the regular vector field $\hb$, of the regular coefficients of $\cV_\sigma$ and of the regular first variations of $F_D$, so that we can evaluate them at $g_*$, which is a formal power series without constant term by Hypothesis~\ref{hyp:bulk}(b). The relevant non-scalar sources other than the restricted gauge field vanish and stay zero, since the relevant sources are scalar. At $s=0$ the terms of \eqref{eq:var} which contain relevant sources vanish, and we obtain at zeroth and first order in $h$ around constant couplings on $S^p$
\begin{equation}
\int_{S^p}\Big[\big(\hat\sigma\,\hb^a(h)-v\cdot\pr h^a\big)\frac{\delta F_D}{\delta h^a}+\sum_s\cV_\sigma\cdot\frac{\delta F_D}{\delta s}\Big]_{s=0}=0 \, .
\label{eq:ward}
\end{equation}

We next determine the first and second variations of $F_D$ at constant couplings. By Lemma~\ref{lem:rotinv} the first variation at constant $h$ and $s=0$ is invariant under the infinitesimal rotations of ${\rm SO}(p+1)$, whose Killing vectors span the tangent space of $S^p$ at every point, so that it is the constant density $V_p^{-1}\pr_a\cW_F$ in the direction $h^a$ and $m$ in the direction $s$. The second variation restricted to the directions $fe_a$ and $f'e_b$ with harmonics $f,f'$ of degree one is a bilinear form on $\mathbb R^{p+1}$ invariant under the Lie algebra of ${\rm SO}(p+1)$. For $p\geq2$ it is a multiple of the Euclidean product, and for $p=1$ it is a combination of the Euclidean product and the antisymmetric form, which vanishes at $f=f'$. Hence $\Lambda_{ab}$ and $\Lambda_{sa}$ do not depend on $\hat\sigma$, and the symmetry of second derivatives at $f=f'$ gives $\Lambda_{ab}=\Lambda_{ba}$.

Finally we vary \eqref{eq:ward} at first order in $\delta h=\hat\sigma e_b$ around constant $h$, with the same $\hat\sigma$ as in $v$. The terms of order zero vanish, since $\int\hat\sigma=0$. The term $-v\cdot\pr\delta h^b$ gives $p\,V_p^{-1}\pr_b\cW_F\int\hat\sigma^2$, since $-v\cdot\pr\hat\sigma=|\hat\nabla\hat\sigma|^2$ integrates to $p\int\hat\sigma^2$. The variation of $\hb$ gives $V_p^{-1}\pr_b\hb^a\pr_a\cW_F\int\hat\sigma^2$, and the variation of the first derivative of $F_D$ gives $\hb^a\Lambda_{ab}\int\hat\sigma^2$. For each relevant source, \eqref{eq:Vexp} at $\delta h=\hat\sigma e_b$ gives three terms. The variation of $\kh$ gives $-\pr_b\kh\cdot m\int\hat\sigma^2$, the term with $\sL_b$ multiplies the constant $m$ and gives $\ell_{{\rm h}b}\cdot m\int\hat\sigma^2$ by \eqref{eq:elldef}, and the term $-\hat\sigma\kh$ times the variation of $\delta F_D/\delta s$ gives $-\kh\cdot\Lambda_{sb}\int\hat\sigma^2$. Dividing by $\int\hat\sigma^2$ and using $\pr_b\hb^a\pr_a\cW_F=\pr_b(\hb\cdot\pr\cW_F)-\hb^a\pr_a\pr_b\cW_F$ and $\pr_b\kh\cdot m=\pr_b(\kh\cdot m)-\kh\cdot\pr_bm$ we obtain \eqref{eq:killing}.
\end{proof}

Without relevant sources \eqref{eq:killing} is the gradient formula $\pr_a\Pi_F=G_{ab}\hb^b$, and the proposition is the defect form of~\cite[Prop.~7]{Reehorst:sphere}. Note that only the inhomogeneous variation at $s=0$ enters, so that the terms $\cZ_\sigma$ and $\sU_\sigma$ with lower sources play no role in \eqref{eq:killing}. They enter through the Weyl consistency conditions of section~\ref{sec:flows}. The one-form $n_a$ contains the one-point functions of the relevant operators on $S^p$ and their two-point functions with the marginal operators, which are not local, while the scheme-dependent data $\kh$ and $\lh$ are local.

\subsection{Gradient formula}
\label{sec:generalgrad}

The following algebraic fact turns a one-form which is quadratic in $\hb$ into a symmetric tensor contracted with $\hb$. Here and below the indices $K,L$ run over the defect couplings, since the bulk couplings are constant at $g_*$ and $\hB(g_*)=0$.

\begin{lemma}[Symmetrisation]
\label{lem:sym}
Let $z_{aKL}=z_{aLK}$ be regular. Then $z_{aKL}\hb^K\hb^L=S_{aL}\hb^L$ with the regular symmetric tensor $S_{aL}=(z_{aKL}+z_{LKa}-z_{KaL})\hb^K$, which vanishes at the zeros of $\hb$.
\end{lemma}

\begin{proof}
We contract $S_{aL}$ with $\hb^L$. The second term gives $z_{LKa}\hb^K\hb^L=z_{LaK}\hb^K\hb^L$ by the symmetry of $z$ in its last two indices, and the third term gives $z_{KaL}\hb^K\hb^L$, which is the same after renaming $K\leftrightarrow L$. They cancel. The difference is $S_{aL}-S_{La}=(z_{KLa}-z_{KaL})\hb^K$, which vanishes by the same symmetry.
\end{proof}

\begin{proposition}[Gradient formula from the Killing identity]
\label{prop:generic}
In the situation of Proposition~\ref{prop:killing}, let the flows $\kh$ of all relevant sources be regular, and let $n_a=\pr_a\Xi+T_{ab}\hb^b$ with a regular function $\Xi$ and a regular symmetric tensor $T$ which both vanish at the zeros of $\hb$. Then
\begin{equation}
\pr_a\Pi'=G'_{ab}\,\hb^b \, , \qquad \Pi'=\Pi_F-\sum_s\kh\cdot m+\Xi \, , \qquad G'_{ab}=G_{ab}-T_{ab} \, ,
\label{eq:grad}
\end{equation}
with $\Pi'$ and the inner product $G'$ regular and $G'$ symmetric. At a zero $h_*$ of $\hb$ we have $G'(h_*)=G(h_*)$, and if also $\kh(h_*)=0$, then $\Pi'(h_*)=p\,\cW_F(h_*)/V_p$.
\end{proposition}

\begin{proof}
By \eqref{eq:killing}, $\pr_a(\Pi_F-\sum\kh\cdot m)=G_{ab}\hb^b-\pr_a\Xi-T_{ab}\hb^b$, which is \eqref{eq:grad}. Regularity follows from Properties~\ref{c:reg}(a) and~\ref{c:fin} and from the regularity of $\Xi$, $T$ and $\kh$, and symmetry from Proposition~\ref{prop:killing}. At $h_*$ the tensor $T$, the function $\Xi$ and the term $\hb\cdot\pr\cW_F$ vanish.
\end{proof}

Without relevant sources $n=0$, and the proposition is the gradient formula $\pr_a\Pi_F=G_{ab}\hb^b$ with the inner product $G$ of \eqref{eq:PiG}. With relevant sources the following sections show that $n_a$ has this form. Two of the classes contribute to $n_a$ directly, the derivative terms through $\lh-\lc$ and $\kh-\kc$, and the constant-$\sigma$ terms through $\kc$ and $\lc$. The others enter only through the relations among these data or not at all.

\subsection{Inner product of the free defect}
\label{sec:lowmetric}

We now compute the inner product $G$ of \eqref{eq:PiG} for the free defect, at vanishing bulk couplings and $h=0$. In section~\ref{sec:main} we use the result for the term of order zero of the inner product.

\begin{proposition}[Lowest-order inner product]
\label{prop:low}
Let $c_{ab}(\vep)\,\varrho^{-2\Dh}$ be the two-point function of the marginal operators on $S^p$ in the free theory, with $\varrho$ the chordal distance and $\Dh=p-\vep k$, and let
\begin{equation}
\mu_\ell=\frac{2^{p-2\Dh}\pi^{p/2}\,\Gamma(\tfrac p2-\Dh)\,\Gamma(\ell+\Dh)}{\Gamma(\Dh)\,\Gamma(p+\ell-\Dh)}
\label{eq:mu}
\end{equation}
be the eigenvalues of the kernel $\varrho^{-2\Dh}$ on the harmonics of degree $\ell$ on $S^p$, continued in $\Dh$ from ${\rm Re}\,\Dh<\tfrac p2$. At vanishing bulk couplings and $h=0$, and for $\mu=1$ on the unit sphere, the inner products of $W^\flat_D$ and $W^\sharp_D$ are
\begin{equation}
G^\flat_{ab}=c_{ab}\,(\mu_0-\mu_1)=2c_{ab}\,2^{2\vep k-p}\pi^{p/2}\,\frac{\Gamma(1-\tfrac p2+\vep k)}{\Gamma(1+\vep k)} \, , \qquad G^\sharp_{ab}=2\vep k\,G^\flat_{ab} \, .
\label{eq:low}
\end{equation}
At $\vep=0$, with $F_D=W^\flat_D$ for odd $p$ and $F_D=W^\sharp_D$ for even $p$, the inner product is $\varpi_pc_{ab}(0)$ with
\begin{equation}
\varpi_p=\varsigma_p\,|\varpi_p| \, , \qquad \varsigma_p=\begin{cases}\sin(\pi p/2) & p\ \text{odd} \, ,\\ (-1)^{p/2+1} & p\ \text{even} \, ,\end{cases}
\label{eq:sign}
\end{equation}
and $\varpi_p=\pi,\ \pi,\ -\tfrac{\pi^2}2,\ -\tfrac{\pi^2}4,\ \tfrac{\pi^3}{12},\ \tfrac{\pi^3}{32}$ for $p=1,\dots,6$. For even $p$ the inner product of $W^\flat_D$ has a simple pole at $\vep=0$, and for odd $p$ that of $W^\sharp_D$ is of order $\vep$.
\end{proposition}

\begin{proof}
For a quadratic functional $\tfrac12\int\!\!\int h\,c\,K\,h$ with an invariant kernel $K$ with eigenvalues $\mu_\ell$ we have $\cW=\tfrac12V_p\mu_0\,h\,c\,h$ at constant $h$ and $\Lambda=c\,\mu_1$, so that $G=c\,(\mu_0-\mu_1)$ by \eqref{eq:PiG}. At vanishing bulk couplings and second order in $h$ we have $W^\flat_D=\tfrac12\int\!\!\int h_0\,c\,\varrho^{-2\Dh}h_0$ with $h_0=h+O(h^2)$, and $\Ec$ multiplies this term by $2\vep k$. The eigenvalues \eqref{eq:mu} follow from the Funk--Hecke formula, and $\mu_1/\mu_0=\Dh/(p-\Dh)$, so that $\mu_0-\mu_1=\mu_0(p-2\Dh)/(p-\Dh)$. With $(p-2\Dh)\Gamma(\tfrac p2-\Dh)=2\Gamma(1+\tfrac p2-\Dh)$, $p-\Dh=\vep k$ and $\Gamma(p-\Dh)=\Gamma(\vep k)$ we obtain \eqref{eq:low}. For odd $p$ the factor $\Gamma(1-\tfrac p2)=\pi/(\Gamma(\tfrac p2)\sin\tfrac{\pi p}2)$ is finite with the sign of $\sin(\pi p/2)$. For even $p$ the factor $\Gamma(1-\tfrac p2+\vep k)$ has a simple pole at $\vep=0$, with the residue $(-1)^{p/2-1}/(\tfrac p2-1)!$ in the variable $\vep k$, which the factor $2\vep k$ of $G^\sharp$ cancels. Evaluating at $\vep=0$ gives the listed values. With marginal couplings of different weights $\vep k_a$ the matrix $c_{ab}$ is block diagonal, since by Property~\ref{c:twopt} the operators are primaries of the dimensions $p-\vep k_a$ for every $\vep$, and the formulas hold block by block.
\end{proof}

We checked the eigenvalues against a quadrature on $S^p$ for $p=3,\dots,6$ and the values and signs for $p\leq8$ (appendix~\ref{app:checks}).

\section{Terms of the Weyl variation}
\label{sec:classes}

In this section we list the terms which the Weyl variation of a defect source can contain on the backgrounds $\cB$, we show that the odd and non-integer sources decouple, and we compute the data on the great sphere through which the remaining terms enter the Killing identity.

\subsection{Local building blocks and parity}
\label{sec:blocks}

On $\cB$ every term of $\cV_\sigma$, $\cZ_\sigma$ or $\sU_\sigma$ is a product of local covariant quantities of a few kinds, with all indices contracted. We call these quantities \emph{building blocks}, or \emph{blocks} for short. They are the couplings $h^a$ and $g^\alpha|$ of dimension zero and the tangential covariant derivative $\hat\nabla_a$ of dimension one. Of dimension two are the normal Laplacian $\Lp$ of a bulk quantity ($\sigma$, a bulk coupling, a bulk relevant source or the bulk curvature), the intrinsic Schouten tensor $\hP_{ab}$ and the normalised normal trace $P_\perp$ of the restricted bulk Schouten tensor, defined by $P_{ij}|=P_\perp\gamma_{ij}$, and the iterates of $\Lp$ have dimension four, six and so on. Finally there are the restricted bulk relevant sources and the sources of lower dimension, each of its own dimension, and the background gauge field, which by the gauge covariance of the bare sources enters only through the tangential covariant derivatives, the tangential components of its field strength and the normal divergence of the mixed components described below. Vector sources of odd dimension, if present, count like $\hat\nabla_a$, with one index and odd dimension. With $p$ fixed and $q=d-p$ continued the normal directions carry no invariant vector, so that an odd number of normal indices cannot be contracted. Pairs of first normal derivatives, such as $\pr_i\sigma\,\pr^ig^\alpha$, are invariant but vanish on $\cB$, and so do the mixed components $F_{ai}$ of the field strength, whose normal divergence $(\nabla^iF_{ia})|$ is a further block of dimension three with one tangential index, which counts like $\hat\nabla_a$. The normal divergence of the gauge field is not gauge covariant and does not occur. The Levi-Civita tensor of the defect needs $p$ independent vectors. Other structures do not occur on $\cB$, where the extrinsic curvature, the Weyl tensor and the curvature of the normal bundle vanish. Since the background, $\sigma$ and the sources depend on $x_\perp$ only through $|x_\perp|^2$, the traceless parts of the second normal derivatives, the mixed components $P_{ai}|$ and the traceless part of $P_{ij}|$ vanish on the plane, and the intrinsic Weyl tensor vanishes since the induced metric is conformally flat.

We adopt the convention that every part of the Weyl variation of a bulk source which is localised on the defect, that is proportional to $\delta(x_\perp)$ or its normal derivatives, belongs to the defect source of the corresponding restricted operator. Such terms can be moved into the defect action, and the convention avoids counting the source of one restricted operator twice.

\begin{lemma}[Parity]
\label{lem:parity}
Let the bare couplings and relevant sources have the form of section~\ref{sec:barefunctional}, with scalar couplings and scalar relevant sources, and call odd, and non-integer, the defect sources and the restricted bulk sources of odd, and of non-integer, dimension at $\vep=0$. Then the terms of the Weyl variation on $\cB$ are complete contractions of the blocks above, and the following holds. (i) A local scalar of dimension $y<p$ built from the blocks other than the odd and the non-integer sources has even dimension. (ii) At vanishing odd and non-integer sources, $\cV_\sigma=\cZ_\sigma=\sU_\sigma=0$ for every odd and every non-integer source, so that these sources stay zero under the Weyl variation. (iii) Terms with the Levi-Civita tensor of the defect have dimension at least $p$, and they occur only if the theory is not invariant under a reflection along the defect.
\end{lemma}

\begin{proof}
By Lemma~\ref{lem:vecfield} every term of the variation is obtained from $\bW_\sigma+\sigma(y-\Ups)$ acting on $F_t$ and on its parts with lower sources, and it is a local covariant expression in the metric, the defect geometry, the jets of the couplings, of $\sigma$, of the restricted bulk relevant sources and of the lower sources, and the field strength. On $\cB$ these quantities depend on $x_\perp$ only through $|x_\perp|^2$, so that their restricted derivatives with an odd number of normal indices vanish, while those with an even number are, by the ${\rm O}(q)$ invariance with continued $q$, sums of products of $\delta_{ij}$ times tangential derivatives of iterated normal Laplacians. The curvature of $\cB$ restricted to the plane reduces in the same way to $\hP_{ab}$, $P_\perp$ and their tangential derivatives and normal Laplacians, since the Weyl tensor and the extrinsic curvature vanish. This gives the blocks, with the convention above for the terms localised on the defect. Every block other than $\hat\nabla_a$, the gauge field, the vector sources and the odd or non-integer sources has even dimension and an even number of tangential indices. A scalar needs the tangential indices of the derivatives and of the gauge field contracted in pairs with the metric, which gives (i), and (ii) follows since a term of odd or non-integer dimension cannot be built from these blocks alone. A contraction with the Levi-Civita tensor needs $p$ antisymmetrised vectors, each with at least one derivative or one gauge field, which gives the first part of (iii). Such a term is odd under the reflection, which gives the second part.
\end{proof}

Statement (ii) means that the odd and non-integer sources can be set to zero consistently, and then they drop out of the Killing identity, in which the relevant defect sources enter through $\cV_\sigma\cdot\delta F_D/\delta s$ at $s=0$. Since the dimensions are counted at $\vep=0$, the parity of a source, that is whether its dimension is even or odd, is that of the free theory. In the rest of this paper the odd and the non-integer sources vanish, and by (iii) the Levi-Civita tensor enters only the identity sector, which we treat in section~\ref{sec:identity}.

\subsection{Constant-\texorpdfstring{$\sigma$}{sigma} terms and derivative terms}
\label{sec:levels}

We order the terms of $\cV_\sigma$ by the number of derivatives which act on $\sigma$, counting $\Lp\sigma$ as two. The terms without derivatives of $\sigma$ are $\sigma$ times a scalar of dimension $y$, and we call them \emph{constant-$\sigma$ terms}. The others we call \emph{derivative terms}. For $y=2$ the general form is
\begin{equation}
\cV_\sigma=-\sigma\big[\mathsf d_I\hat\nabla^2g^I+\mathsf d^\perp_\alpha\Lp g^\alpha+\mathsf e_{IJ}\hat\nabla g^I\cdot\hat\nabla g^J+\bar\eta\,\hR+\bar\eta_2R|+\bar\zeta\cdot\sM|\big]-2\theta_I\hat\nabla\sigma\cdot\hat\nabla g^I-\bar\tau\,\hat\nabla^2\sigma-\bar\tau_2\Lp\sigma \, ,
\label{eq:y2}
\end{equation}
with six flow structures and three derivative structures, where $\hR$ is the intrinsic and $R|$ the restricted bulk scalar curvature. For $y=4$ the constant-$\sigma$ terms are $\sigma$ times the scalars of dimension four in the curvature, the jets of the couplings and the sources of dimension two, and the derivative terms include $\hat\nabla^4\sigma$, $\hat\nabla^2\Lp\sigma$, $(\Lp)^2\sigma$, the curvature times $\hat\nabla^2\sigma$ or $\Lp\sigma$, and terms of $\cZ_\sigma$ such as $s'\hat\nabla^2\sigma$ and $\hat\nabla\sigma\cdot\hat\nabla s'$. We do not need the full list, since on the sphere all these terms enter through the five quantities $\kh$, $\kc$, $\lh$, $\lc$ and $\cM$ of section~\ref{sec:spheredata}.

On $S^d$ we have $\hat\nabla^2\hat\sigma=-p\hat\sigma$ and $\Lp\sigma=-q\sigma$ on $S^p$ for a harmonic $\sigma$, and the curvature blocks are the constants $\hP_{ab}=\tfrac12\hat\gamma_{ab}$ and $P_\perp=\tfrac12$. For \eqref{eq:y2} we find
\begin{equation}
\kc=p(p-1)\bar\eta+d(d-1)\bar\eta_2 \, , \qquad \kh=\kc-p\bar\tau-q\bar\tau_2 \, , \qquad \lc=p\,\mathsf d \, , \qquad \lh=p\,(\mathsf d-2\theta) \, , \qquad \cM=p\,\mathsf e \, .
\label{eq:y2data}
\end{equation}
Thus the constant-$\sigma$ terms are seen on the sphere through $\kc$, $\lc$ and $\cM$, and the derivative terms only through $\kh-\kc$ and $\lh-\lc$. Terms with $\hat\nabla\sigma\cdot\hat\nabla$ of a bulk coupling or with $\Lp g^\alpha$ vanish at constant bulk couplings, and terms with a bulk relevant source vanish at its zero.

The classes of extra terms and the sections which treat them are listed in table~\ref{tab:class} of section~\ref{sec:extra}. The derivative terms are removed by a change of scheme in section~\ref{sec:derivative}, the constant-$\sigma$ terms are made quadratic in $\hb$ in section~\ref{sec:flows}, and the regularity which both steps need is derived in section~\ref{sec:weyl}.

\section{Derivative terms}
\label{sec:derivative}

In this section we remove the derivative terms of the even sources by a local redefinition of these sources. The redefinition is governed by an operator whose term of order zero is $p-y$, the free dimension of the defect operator to which the source couples, so that for $y<p$ it is invertible on regular one-forms.

By Property~\ref{c:cov}(a) and Hypothesis~\ref{hyp:bulk}(b), in which the bulk couplings are constant and $a=0$, the field rotations enter at $g_*$ only through the constant rotation $\xi_*$ inside $\hb$ and $\Ups$. For a source of dimension $y$ we define the operators
\begin{equation}
\hP^{(y)}{}_a{}^b=\tfrac12(p-y)\,\delta_a{}^b+\pr_a\hb^b \, , \qquad (\tL\omega)_a=\hb\cdot\pr\,\omega_a+\pr_a\hb^b\,\omega_b \, , \qquad O=2\hP^{(y)}-(\tL-\Ups) \, ,
\label{eq:O}
\end{equation}
acting on regular one-forms $\omega_a$ with values in the space of components of the source, where $\Ups$ acts on the values. The operator $\tL$ is the Lie derivative along $\hb$ on one-forms.

\begin{lemma}[Change of scheme]
\label{lem:change}
Let $p\geq3$, let $s$ be an even source of dimension $2\leq y<p$, and let $s=s_{\rm new}+Y$ with
\begin{equation}
Y=u_a(h)\Big(-\frac1p\hat\nabla^2\Big)^{y/2}h^a+u_0(h)\Big(\frac{\hR}{p(p-1)}\Big)^{y/2}
\label{eq:Y}
\end{equation}
and regular $u_a$ and $u_0$. Then the sphere data of $s_{\rm new}$ are those of $s$ with
\begin{equation}
\kh-\kc\to\kh-\kc+y\,u_0+u_a\hb^a \, , \qquad \lh\to\lh+O\,u \, , \qquad \lc\to\lc-(\tL-\Ups)\,u \, .
\label{eq:change}
\end{equation}
Separately $\kc\to\kc+(\hb\cdot\pr-\Ups)u_0$, and $\cM$ changes as described after the lemma. The term of order zero of $O$ is multiplication by $p-y$.
\end{lemma}

\begin{proof}
We use that by \eqref{eq:var} the redefinition changes $\cV_\sigma$ by $-(\bW_\sigma+\sigma(y-\Ups))Y$, which we evaluate on the unit sphere at $h_c+\delta h$ with \eqref{eq:Vexp}. We write $D=(-\hat\nabla^2/p)^{y/2}$ and $C=(\hR/(p(p-1)))^{y/2}$, so that $C=1$ on the unit sphere and $D\hat\sigma=\hat\sigma$. At constant couplings the term with $u_a$ vanishes, and its variation is $u_aD(\sigma\hb^a)=\sigma u_a\hb^a$ for a harmonic $\sigma$ and zero for $\sigma=1$. The term with $u_0$ changes under the couplings by $\sigma\hb\cdot\pr u_0$. Under the metric $C$ is transported into itself for a harmonic $\sigma$ (Lemma~\ref{lem:ckv}), while for $\sigma=1$ it changes by $-yC$. Hence $\kh\to\kh+(\hb\cdot\pr+y-\Ups)u_0+u_a\hb^a$ and $\kc\to\kc+(\hb\cdot\pr-\Ups)u_0$, which gives the first relation. For $\lc$ we take $\sigma=1$ and the part of $Y$ linear in $\delta h$ with a derivative of $\delta h$, $u_aD\delta h^a$. A constant rescaling multiplies $D$ by $-y$, and the couplings act on the coefficient through $\hb\cdot\pr u_a$ and on the argument through $u_b\pr_a\hb^b$, so that $(\bW_1+y-\Ups)(u_aD\delta h^a)=((\tL-\Ups)u)_aD\delta h^a$, and $\int\hat\sigma D\delta h=\int\hat\sigma\delta h$ gives the third relation. For $\lh$ we take a harmonic $\sigma$. The metric variation of $D$ is $\cL_v(D\delta h)-D(\cL_v\delta h)$, whose integral is $-p\int\hat\sigma\delta h$ by $\hat\nabla\cdot v=p\hat\sigma$. The variation of the argument is $u_bD(\sigma\,\delta h^a\pr_a\hb^b)$, whose part with a derivative of $\delta h$ is $u_b\pr_a\hb^b(D(\sigma\delta h^a)-\sigma\delta h^a)$, with the integral $-u_b\pr_a\hb^b\int\hat\sigma\delta h^a$, since $\int D(\cdot)=0$. Together with the terms $\sigma\hb\cdot\pr u_a\,D\delta h^a$ and $\sigma(y-\Ups)u_aD\delta h^a$ the change of the integral of $\sL_a[\sigma;\delta h^a]$ is $-[(p-y)u_a+\pr_a\hb^bu_b-\hb\cdot\pr u_a+\Ups u_a]\int\hat\sigma\delta h^a$, that is $\lh\to\lh+Ou$ with $O$ of \eqref{eq:O}. The term of order zero of $O$ is $p-y$, since $\pr\hb$, $\hb\cdot\pr$ and $\Ups$ have no term of order zero.
\end{proof}

Note that the redefinition also changes $\cM$, through $\bW_1$ acting on the argument of $u_aDh^a$, which gives $u_aD(\hb^a(h))$ with terms bilinear in derivatives of two variations $\delta h$, and the later statements use $\cM$ in the new scheme. The lemma is the defect form of~\cite[eq.~(55)]{Reehorst:sphere}, with the bulk dimension replaced by $p$ through $\hat\nabla\cdot v=p\hat\sigma$. Note that $p-y=\Dh$ is the free dimension of the operator $\hO$ to which $s$ couples, while in the bulk the corresponding number is $d_c$ minus the dimension of the source. The curvature in \eqref{eq:Y} needs $p\geq2$, and an even source with $2\leq y<p$ needs $p\geq3$.

\begin{lemma}[Defect divergence scheme]
\label{lem:scheme}
Let Property~\ref{c:reg} hold, let $L_h(0,g|)=0$ (section~\ref{sec:barefunctional}), and let $s$ be an even source with $2\leq y<p$, where for a source above the lowest one, after the redefinitions of the lower sources, we use only the regularity of part (b). There is a unique redefinition of the form \eqref{eq:Y} with regular $u_a$ and $u_0$ after which $\lh=0$ and $\kh=\kc$, namely $u=-O^{-1}\lh$ and $u_0=-(\kh-\kc+u_a\hb^a)/y$. If the coefficients of $\cV_\sigma$ which multiply structures without derivatives of $h$ vanish at $h=0$ for $s$ and for its lower sources, then $u_0$ vanishes at $h=0$, $Y=0$ at $h\equiv0$, and these coefficients vanish at $h=0$ in the new scheme. With several even sources the redefinitions are made in the order of increasing $y$, each keeps the coefficients of the variations of the sources of higher dimension regular, and Property~\ref{c:reg}(b) holds in the new scheme. In the new scheme the functional at $s_{\rm new}$ is $F_D[\psi,h,s_{\rm new}+Y(h)]-F_D[\psi,0,Y|_{h\equiv0}]$ with the functional $F_D$ of the original scheme, whose second term depends on the bulk sources only and vanishes when $Y=0$ at $h\equiv0$, the bare form holds with $F$ replaced by $F-Y$, whose coefficients are pure poles plus regular functions, and Properties~\ref{c:cov}, \ref{c:reg}(a), \ref{c:reg}(c) and~\ref{c:fin} and Hypothesis~\ref{hyp:bulk}(b) hold if they hold in the original scheme. For Property~\ref{c:fin} we assume here that $u_0$ has no term of order zero.
\end{lemma}

\begin{proof}
We use that by Lemma~\ref{lem:change} the operator $O$ is $p-y$ plus terms which raise the order in the couplings and in $\vep$. It is therefore invertible on regular one-forms by iteration in the order, and at each order the equation is solved by division by $p-y\neq0$ after subtracting terms of lower order, so that the inverse has no pole at $\vep=0$. The value of $u_0$ follows from \eqref{eq:change} with $y\neq0$. When the coefficients of $\cV_\sigma$ which multiply structures without derivatives of $h$ vanish at $h=0$, $\kh$ and $\kc$ vanish at $h=0$, and since $\hb(0)=0$ by Lemma~\ref{lem:vecfield}(i), as $L_h(0,g|)=0$, we find $u_0(0)=0$. A redefinition of a source of dimension $y$ changes only the variations of the sources of higher dimension, through their terms $\cZ_\sigma$ and $\sU_\sigma$, which become further regular inhomogeneous terms $\cZ_\sigma[Y]+\sU_\sigma[Y,Y]$, local and with regular coefficients. When $u_0(0)=0$ we have $Y=0$ at $h\equiv0$, these terms vanish at $h\equiv0$, and the higher sources keep the vanishing at $h=0$ of the coefficients of $\cV_\sigma$ which multiply structures without derivatives of $h$, so that $u_0(0)=0$ holds for them as well. For the source itself the new variation $\cV_\sigma-(\bW_\sigma+\sigma(y-\Ups))Y$ has regular coefficients, so that Property~\ref{c:reg}(b) holds in the new scheme. Its terms without derivatives of $h$ carry a factor $u_0$, $u_a\hb^a$ or $\hb\cdot\pr u_0$, which vanish at $h=0$ when $u_0(0)=0$, while $\lh=0$. For the last statement we note that $s_0=\mu^{\vep k}\bar Z(s_{\rm new}+Y-F)$, so that the bare form holds with $F-Y$. The reference bare sources of the new scheme are those at $h\equiv0$ and $s_{\rm new}=0$, that is at $s=Y|_{h\equiv0}$ in the original scheme, which gives the second term of the functional. Properties~\ref{c:cov}(b), \ref{c:cov}(c), \ref{c:reg}(a) and~\ref{c:reg}(c) and Hypothesis~\ref{hyp:bulk}(b) concern the bare quantities, $\hb$ and the bulk, which the redefinition does not change, and Property~\ref{c:cov}(a) holds with the extended bare form, since $Y$ is local and covariant. On the unit sphere at constant couplings and constant regular $s_{\rm new}$ the source $s=s_{\rm new}+u_0(h)$ is constant and regular, and so is the source $u_0(0)$ of the second term. Neither has a term of order zero when $s_{\rm new}$ and $u_0$ have none. The variations of the new functional are those of the original one at these sources composed with the derivatives of $Y$, which are local with regular coefficients, so that Property~\ref{c:fin} holds in the new scheme.
\end{proof}

We call the resulting scheme the \emph{defect divergence scheme}, as in the bulk~\cite[sec.~4.5]{Reehorst:sphere}. For $y=2$ the conditions read $\mathsf d=2\theta$ and $\kh=\kc$, by \eqref{eq:y2data}. The point $s_{\rm new}=0$ at constant couplings is the constant source $s=u_0(h)$ of the old scheme on the unit sphere, and in the following the bare form of section~\ref{sec:bare} is understood with the extension of the lemma. No later step uses that the coefficients of $F$ are pure poles, except Theorem~\ref{thm:regW}, which works in the original scheme.

We note that the redefinition acts on three kinds of data with different eigenvalues. On $\lh$ the operator $O$ has the term of order zero $p-y$, and on $\kh-\kc$ the redefinition acts by $y$. Both numbers come from the Weyl variation of the derivatives and of the curvature in $Y$ and do not depend on $\vep$. On the flow $\kc$ itself the redefinition by the curvature term of \eqref{eq:Y} acts by $(\hb\cdot\pr-\Ups)u_0$, whose eigenvalue on a monomial $\prod_a(h^a)^{t_a}$ is $\vep(k_s-\sum_at_ak_a)$ at lowest order, where $\Ups=-\vep k_s+\dots$ and $\vep k_s$ is the weight of the bare source beyond its dimension $y$. This is at most of order $\vep$ for every monomial, so that removing the flow would need poles in $\vep$. We therefore keep the flows, and section~\ref{sec:flows} shows that after the redefinition they are quadratic in $\hb$.

For the identity, $y=p$, we find that the term of order zero of $O$ vanishes, and on a monomial with index $a$ its eigenvalue $\vep(\sum_bt_bk_b-k_a)$ at lowest order vanishes for the monomial $h^a$ itself. The inverse then has poles or does not exist, and these terms belong to the anomaly of the defect (section~\ref{sec:identity}).

\section{Constant-\texorpdfstring{$\sigma$}{sigma} terms}
\label{sec:flows}

The constant-$\sigma$ terms are not removed by a change of scheme. In this section we show that the commutation of two Weyl variations makes them quadratic in $\hb$ once the derivative terms are removed, and we combine this with Proposition~\ref{prop:generic}. The argument is that of~\cite[sec.~4]{Reehorst:sphere} for the bulk relevant sources, with the integral over $S^d$ replaced by the integral over $S^p$.

\subsection{Weyl consistency conditions}
\label{sec:wz}

\begin{lemma}[Weyl consistency conditions]
\label{lem:rel}
Let Properties~\ref{c:reg}(b) and~\ref{c:reg}(c) and Hypothesis~\ref{hyp:bulk}(b) hold, and let the even sources of lower dimension satisfy $\vk'_{\rm h}=\vk'_{\rm c}$ and $\ell'_{\rm h}=0$, where we write $\vk'$ for the common value of their two flows. Then the sphere data of an even source of dimension $2\leq y<p$ satisfy
\begin{align}
y\,\kc&=\ell_{{\rm c}b}\hb^b+(\hb\cdot\pr-\Ups)(\kh-\kc)+\cY\cdot\vk' \, , \label{eq:R1}\\
0&=2\hP^{(y)}{}_a{}^b\ell_{{\rm c}b}+\big[(\tL-\Ups)(\lh-\lc)\big]_a+2\cM_{ab}\hb^b+\cY_1\cdot\pr_a\vk'+\cY_{2a}\cdot\vk'+\cY_3\cdot\ell'_{{\rm c}a} \, , \label{eq:R2}
\end{align}
where the sums over the lower sources are implicit and $\cY$, $\cY_1$, $\cY_{2a}$, $\cY_3$ are regular linear maps from the components of the lower sources to those of $s$, determined by $\cZ_\sigma$, which vanish without lower sources.
\end{lemma}

We prove the lemma in appendix~\ref{app:relations}, by evaluating $[\bW_1,\bW_\sigma]s=0$ at $s=0$ on the unit sphere at zeroth and first order around constant couplings. We follow the derivation of~\cite[Lemma~7]{Reehorst:sphere}. We find that the dimension enters only through $\int_{S^p}v\cdot\hat\nabla F=-p\int_{S^p}\hat\sigma F$, which gives $p$ in place of $d$ in $\hP^{(y)}$, and through the factor $y$ of a constant rescaling. The maps $\cY$, $\cY_1$, $\cY_{2a}$, $\cY_3$ enter the next proposition only through their regularity and linearity, which appendix~\ref{app:relations} establishes. For $y=2$, with \eqref{eq:y2data}, relation \eqref{eq:R1} reads $2p(p-1)\bar\eta+2d(d-1)\bar\eta_2=p\,\mathsf d_a\hb^a-(\hb\cdot\pr-\Ups)(p\bar\tau+q\bar\tau_2)$, and \eqref{eq:R2} reads $2p\,[\hP^{(2)}\mathsf d+\mathsf e\hb-(\tL-\Ups)\theta]=0$.

\subsection{Flows}
\label{sec:flowprop}

\begin{proposition}[Flows]
\label{prop:flows}
Let Property~\ref{c:reg} and Hypothesis~\ref{hyp:bulk}(b) hold, and let every even source with $2\leq y<p$ be in the defect divergence scheme of Lemma~\ref{lem:scheme}. Then for each such source $\lh=0$, $\kh=\kc\equiv\vk$ and
\begin{equation}
\ell_{{\rm c}a}=\mathsf X_{ab}\hb^b \, , \qquad \vk=\hb^a\mathcal H_{ab}\hb^b \, ,
\label{eq:flowsform}
\end{equation}
with regular $\mathsf X$ and regular symmetric $\mathcal H$. At lowest order
\begin{equation}
\mathcal H_{ab}=-\frac{2}{y(p-y)}\,\cM_{ab}+\dots \, ,
\label{eq:xlow}
\end{equation}
where $\cM$ is the bilinear form of \eqref{eq:elldef} in the scheme, and the dots stand for terms of higher order and for the contributions of the sources of lower dimension.
\end{proposition}

\begin{proof}
We proceed by induction in $y$. Let \eqref{eq:flowsform} hold for the lower sources, $\vk'=\hb \mathcal H'\hb$ and $\ell'_{\rm c}=\mathsf X'\hb$. In the scheme \eqref{eq:R2} reads
\begin{equation}
O\,\lc=-\big(2\cM\hb+\cY_1\cdot\pr\vk'+\cY_2\cdot\vk'+\cY_3\cdot\ell'_{\rm c}\big) \, .
\label{eq:Olc}
\end{equation}
We note that each term on the right-hand side is of the form $Z_{ab}\hb^b$ with regular $Z$, since $\pr_a\vk'=(2\pr_a\hb^c\mathcal H'_{cb}+\pr_a\mathcal H'_{cb}\hb^c)\hb^b$ and $\vk'=(\mathcal H'_{ab}\hb^a)\hb^b$. For a one-form $\mathsf X_{ab}\hb^b$ we compute from \eqref{eq:O}
\begin{equation}
O(\mathsf X\hb)_a=(\tilde O\mathsf X)_{ab}\hb^b \, , \qquad (\tilde O\mathsf X)_{ab}=(p-y)\mathsf X_{ab}+\pr_a\hb^c\mathsf X_{cb}-\mathsf X_{ac}\pr_b\hb^c-\hb\cdot\pr \mathsf X_{ab}+\Ups \mathsf X_{ab} \, ,
\label{eq:Ohat}
\end{equation}
where we used $\hb\cdot\pr\hb^c=\pr_b\hb^c\hb^b$. We see that the operator $\tilde O$ on regular tensors has the term of order zero $p-y$, so that $\mathsf X=-\tilde O^{-1}Z$ is regular and $O(\mathsf X\hb)=O\lc$. Since $O$ is invertible, $\lc=\mathsf X\hb$. With $\lh=0$ and $\kh=\kc$, \eqref{eq:R1} gives $y\vk=\hb^a(\mathsf X_{ab}+\cY\cdot \mathcal H'_{ab})\hb^b$, whose symmetric part divided by $y$ is $\mathcal H$. At lowest order $\tilde O^{-1}=1/(p-y)$ and $Z=2\cM$, which gives \eqref{eq:xlow}.
\end{proof}

This is the defect form of~\cite[Prop.~8]{Reehorst:sphere}. Note that a generic regular function divided by $\hb\hb$ has poles in $\vep$, since $\hb$ is of order $\vep$ at lowest order, so that the regularity of $\mathcal H$ uses the Weyl consistency conditions. The proposition uses the Weyl consistency conditions only for the flows. The regularity of the redefinition of Lemma~\ref{lem:scheme} needs only $p\neq y$ and regular sphere data.

\section{Regularity from flat space}
\label{sec:weyl}

The gradient formula with relevant sources uses Property~\ref{c:reg}(b), the regularity of the Weyl variation of the even sources on $\cB$. In this section we derive it from part (a) of Hypothesis~\ref{hyp:defect} and part (a) of Hypothesis~\ref{hyp:bulk}, for a choice of the curvature terms of the bare sources. Flat space sees a term of the variation only through the dilatation and the special conformal transformations which preserve the defect, so that terms with curvature are not fixed by it. We show first that on $\cB$ the local Weyl cohomology is trivial for cocycles whose visible part vanishes, which reduces the question to flat space, and then that the flat Ward identity makes the flat parts regular.

\subsection{Cohomology on the backgrounds}
\label{sec:coh}

Let $\delta^{\rm cl}_\sigma$ be the classical Weyl variation, in which the couplings are inert, the metric changes by $2\sigma\gamma_{\mu\nu}$ and a source of dimension $y_t$ changes by $-y_t\sigma s_t$. We call the visible part of a local expression $C_\sigma$, linear in $\sigma$, its values in flat space for $\sigma=1$ and for $\sigma=2b\cdot x$ with $b$ parallel to the defect. These are the conformal factors of the dilatation and of the special conformal transformations which preserve the plane. Structures such as $\hat\nabla^2\sigma\,\hat\nabla^2g$, $\hR\,\hat\nabla\sigma\cdot\hat\nabla g$ or $\hat\nabla^4\sigma$ vanish for both, and they are not fixed by flat space.

\begin{definition}
\label{def:cocycle}
A \emph{classical cocycle} of dimension $y$ is a local covariant scalar $C_\sigma$ of dimension $y$, linear in $\sigma$, with two properties. It is a complete contraction of restricted covariant derivatives of the bulk curvature (including iterated normal Laplacians), of the intrinsic curvature, of the jets of the couplings, of the restricted bulk relevant sources and the lower sources, of the field strength of the background gauge field and of derivatives of $\sigma$. It satisfies $(\delta^{\rm cl}_{\sigma'}+y\sigma')C_\sigma=(\delta^{\rm cl}_\sigma+y\sigma)C_{\sigma'}$ for all $\sigma,\sigma'$ of the form of section~\ref{sec:barefunctional}.
\end{definition}

\begin{lemma}[Cohomology on $\cB$]
\label{lem:coh}
Let $y\geq1$ and $q\notin\{0,-2,-4,\dots\}$, and let $C_\sigma$ be a classical cocycle of dimension $y$ on $\cB$ whose visible part vanishes for all jets of the sources. Then there is a local covariant scalar $K$ of dimension $y$ which vanishes on flat backgrounds, so that each of its terms contains a curvature factor, such that $C_\sigma=(\delta^{\rm cl}_\sigma+y\sigma)K$ on $\cB$. The function $K$ on $\cB$ is unique, and its coefficients are linear combinations of those of $C_\sigma$ with factors rational in $p$ and $d$, whose denominators, in the basis of the blocks of section~\ref{sec:blocks}, are products of integers and of factors $q+2k$ with $k\geq0$.
\end{lemma}

We prove the lemma in appendix~\ref{app:coh}. The proof uses that $\cB$ is a single orbit of flat space under the Weyl rescalings of the class, and it does not extend to general backgrounds, where $\sigma C_{\mu\nu\rho\lambda}C^{\mu\nu\rho\lambda}$ with the Weyl tensor is a cocycle of dimension four with vanishing visible part which is not of this form. The proof does not use $y\neq p$. In the identity sector the cocycles are integrated, $C_1$ is covariant only up to a total derivative, and the first step of the proof does not apply, which is consistent with the existence of the Euler anomaly. We checked the lemma at $y=4$ for one coupling and one lower source of dimension two, at six values of $(p,q)$ (appendix~\ref{app:checks}). In this setting we find that the cocycles with vanishing visible part span a space of dimension $17$, which is the image of $\delta^{\rm cl}_\sigma+4\sigma$ on the $17$ independent scalars which vanish on flat backgrounds, and that this map is injective, in agreement with the lemma. We did not check several couplings, the gauge field, restricted bulk relevant sources or the statement on the denominators.

\subsection{Flat Ward identity}
\label{sec:flatward}

The flat-space hypothesis is Hypothesis~\ref{hyp:defect}, which we use together with part (a) of Hypothesis~\ref{hyp:bulk}. We first show that the free defect theory satisfies Property~\ref{c:twopt}.

\begin{proposition}[Free defect operators]
\label{prop:free}
In the setting of section~\ref{sec:defect}, let the defect vertices be those of section~\ref{sec:barefunctional}, and write a vertex with $\ell$ legs as $\hO_T=T_{i_1\dots i_\ell}\phi_{i_1}\cdots\phi_{i_\ell}|$ with a symmetric tensor $T$. At $h=g=0$ and for every $\vep$, $\hO_T$ is a primary of the free defect theory of dimension $\ell\Dp$, with $\Dp=\tfrac12(d-2)$. Two vertices with different numbers of legs have vanishing two-point function, and two vertices with $\ell$ legs have the flat two-point function $\ell!\,C_\phi^{\,\ell}\,(T\cdot T')\,|x|^{-2\ell\Dp}$, where $T\cdot T'$ contracts all indices and $C_\phi$ is the normalisation of the propagator. Hence Property~\ref{c:twopt} holds in the basis of the vertices, without a change of basis, with $\Dh_y=\ell\Dp$ times the unit matrix and positive definite $c_y(0)$.
\end{proposition}

\begin{proof}
At $h=g=0$ the correlators of vertices at separated points of the plane are, by Wick's theorem, sums over the pairings of legs at different points of products of the propagator $C_\phi\delta_{ij}|x-x'|^{-2\Dp}$, since propagators at coincident points vanish~\cite[sec.~6.2.2]{Reehorst:sphere}. A conformal map $f$ of $\mathbb R^p$ satisfies $|f(x)-f(x')|^2=\Omega_f(x)\Omega_f(x')|x-x'|^2$, so that each product changes by $\Omega_f^{\Dp}$ for every leg, that is by $\Omega_f^{\ell\Dp}$ at a point with $\ell$ legs, which is the transformation of a primary of dimension $\ell\Dp$. Equivalently, $\phi_{i_1}\cdots\phi_{i_\ell}$ is a primary of the free bulk, and its restriction is a primary of the trivial defect, also in correlators with bulk operators. The rotations of the normal directions act trivially on the restricted fields. This holds for every $\vep$, since $\Dp$ enters only as an exponent. Between two points with $\ell$ and $\ell'$ legs a pairing exists only for $\ell=\ell'$, and then the $\ell!$ bijections of the legs give $\sum_\pi T_{i_1\dots i_\ell}T'_{i_{\pi(1)}\dots i_{\pi(\ell)}}=\ell!\,T\cdot T'$, as in~\cite[Lemma~15]{Reehorst:sphere}. The dimension $p-y=\ell\Dp$ at $\vep=0$ fixes $\ell$, since $\Dp>0$, so that the vertices of one free dimension have the same $\ell$, and the exponent $\ell\Dp(\vep)$ is regular and equal to $p-y$ at $\vep=0$. Their two-point matrix $c_y$ is $\ell!\,C_\phi^{\,\ell}$ times the Gram matrix of their tensors in the Euclidean inner product, which does not depend on $\vep$ and is positive definite, since the vertices of one dimension are linearly independent (section~\ref{sec:barefunctional}). The constant $C_\phi=\Gamma(\tfrac d2-1)/(4\pi^{d/2})$ is regular and positive at $d=d_c>2$. The basis is that of the vertices, in which section~\ref{sec:barefunctional} states the bare forms, so that no change of basis enters.
\end{proof}

In the proofs below we use Property~\ref{c:twopt}, which in this setting holds by the proposition, and of $c_y(0)$ only its invertibility. The one exception is the property $\bar Z_t=1$ at $h=g=0$, which we take from the bare form of section~\ref{sec:barefunctional}. In minimal subtraction it holds since at zero couplings no graph gives a pole proportional to a single source, and for positive $c_y(0)$ it also follows from finiteness (Lemma~\ref{lem:low}(a)). For an indefinite $c_y(0)$, which occurs outside the setting of the main theorem, finiteness alone does not imply it. With $c_{13}=c_{31}=c_{22}=1$ and the other entries zero, and with the nilpotent matrix $\mathsf N$ with the entries $\mathsf N_{12}=1$, $\mathsf N_{23}=-1$, we have $\mathsf N^{\rm T}c+c\mathsf N=0$, so that $Z=\exp(\mathsf N/\vep)$ satisfies $Z^{\rm T}cZ=c$, and three generalised free fields with this two-point matrix give the same functional for the sources $s$ and $Zs$. At $\vep\neq0$ the free theory is not unitary~\cite{Hogervorst:2015akt}, and the operators which vanish at the integer dimension, the evanescent operators, have norms of either sign. Only operators invariant under the rotations of the normal directions couple to the sources of the class (Proposition~\ref{prop:tensors}(iii)). For these the relations which hold at an integer codimension $q_c=d_c-p$ are generated, by the second fundamental theorem of invariant theory for ${\rm O}(q_c)$, by antisymmetrisations over $q_c+1$ normal indices contracted with a second such set. Since the derivatives of one field are symmetric, each derivative factor carries at most one index of each set, and a factor $\pr_i\phi|$ or $\pr_i\pr_j\phi|$ has the dimension $\Dp+1$ or $\Dp+2$ at $\vep=0$, so that such an operator has dimension at least $(q_c+1)(\Dp+2)=(q_c+1)(\tfrac12d_c+1)>p$. For non-integer $q_c$ there are no such relations. Hence no evanescent operator which couples to the sources is relevant or marginal, and none enters the matrices $c_y$ or the bare form of a relevant source. In the examples of section~\ref{sec:cases} the lowest such operator has dimension $12$ for the line, $9$ for the surface, $6$ for the cubic defect at $p=3$ and $12$ at $p=4$ in the theory of cubic scalars. Normal tensors can be evanescent at lower dimension, such as the traceless part of $(\pr_i\pr_j\phi)|$ at $q_c=1$, of dimension $\Dp+2$, which equals $p$ for the cubic defect, but their sources stay zero by Proposition~\ref{prop:tensors}(iii). Restricted operators with normal derivatives, such as $(\Lp\phi)|$, are not primaries in general, and for vertices of this kind, which are not those of section~\ref{sec:barefunctional}, Property~\ref{c:twopt} asks that the triangular change to a basis of primaries, whose coefficients are rational in $d$, be regular at $\vep=0$.

The last statement of~\cite[Property~2]{Reehorst:sphere} is that the sphere data $\ell_{\rm h}$ and $\vk_{\rm h}-\vk_{\rm c}$ of the even bulk sources vanish at $g=0$. Part (a) of Hypothesis~\ref{hyp:bulk} gives the second of these and not the first, since at $g=0$ the terms of the variation which determine $\ell_{\rm h}$ multiply derivatives of the couplings. On $\cB$ the free theory is the flat free theory with rescaled sources by \eqref{eq:defcurved}, so that at $g=0$ the bulk sources without curvature terms vary homogeneously, provided the flat bulk bare sources equal the renormalised ones at $g=0$. This holds at vanishing odd bulk sources for the bulks of section~\ref{sec:cases}, while for instance in the sextic theory the bare mass source contains a free-theory pole quadratic in an odd source~\cite{Reehorst:sphere}. Hence the vanishing part of Hypothesis~\ref{hyp:bulk}(a) holds when the curvature terms of the bare bulk sources vanish at $g=0$, in particular when they are fixed uniquely by the regularity of their variation on $\cB$. For multiscalar $\phi^4$ theory it follows from~\cite[Lemma~17]{Reehorst:sphere} with~\cite[eq.~(106)]{Reehorst:sphere}, and for the theory of cubic scalars it holds for bulk bare sources with this property. Part (b) of Hypothesis~\ref{hyp:defect} is not a consequence of the bulk finiteness hypothesis of~\cite{Reehorst:sphere}, whose sources are smooth functions on the whole space. It is a statement on the trivial defect, of the kind of part (a) at $h\equiv0$.

For a free bulk we take the bare mass source on the backgrounds of $\cB$ and on the spheres in the form of~\cite[eq.~(102)]{Reehorst:sphere} at vanishing couplings, and we fix its curvature term by the rule of~\cite[app.~G.5]{Reehorst:sphere}, as the pure pole for which the coefficients of the Weyl variation of the mass source are regular. We now show that this term vanishes and that Hypothesis~\ref{hyp:bulk} then holds.

\begin{lemma}[Free bulk]
\label{lem:freebulk}
Let the bulk be free with $2<d_c<6$. At vanishing odd and non-integer bulk sources the only bulk sources which need not vanish are the mass source $\sM$ of $\phi_i\phi_j$ and the gauge field $a_\mu$, the curvature term of the bare mass source vanishes, and on $\cB$ and on the spheres of every radius
\begin{equation}
\delta^{\rm W}_\sigma\sM=-2\sigma\sM \, , \qquad \delta^{\rm W}_\sigma a_\mu=0 \, .
\label{eq:freebulkvar}
\end{equation}
In particular Hypothesis~\ref{hyp:bulk} holds, and its part (b) holds in minimal subtraction.
\end{lemma}

\begin{proof}
The relevant bulk operators without derivatives are the monomials of degree $k$ in the fields, whose sources have the dimension $y_k=d_c-\tfrac12k(d_c-2)$ at $\vep=0$. For $2<d_c<6$ we find $2<y_1<4$, $y_2=2$ and $y_k<2$ for $k\geq3$, so that the mass source is the only relevant source of a monomial with an even dimension. A scalar operator with $2m\geq2$ derivatives has a source of dimension $y_k-2m<2$, and the only further source of the class is the gauge field. Without couplings the bare gauge field is $a_\mu$, of weight zero, the rotation parameter vanishes~\cite[Lemma~24]{Reehorst:sphere} and there is no bulk vector field, so that the gauge field does not vary, since the gauge transformation of the Weyl variation has the parameter $\sigma\xi=0$. The bare mass source is $\sM$ plus a local expression of dimension two in the sources and the curvature, covariant under the background gauge transformations, with constant pure-pole coefficients. The sources of dimension below two are odd or non-integer, so that their products vanish at vanishing odd and non-integer sources. Since the gauge field enters a covariant expression only through its field strength, the only covariant scalars of dimension two which remain are $\sM$ and $R$, and we obtain $\sM_0=Z(\sM-\mathfrak k R)$ with a constant linear map $Z$, where $Z-1$ is a pure pole, and with the constant pure pole $\mathfrak k$ of~\cite[eq.~(102)]{Reehorst:sphere}. The bare mass source has the weight $d-2\Dp=2$. With $\delta^{\rm W}_\sigma R=-2\sigma R-2(d-1)\nabla^2\sigma$ the variation which changes $\sM_0$ by $-2\sigma\sM_0$ is $\delta^{\rm W}_\sigma\sM=-2\sigma\sM-2(d-1)\mathfrak k\,\nabla^2\sigma$. Since $2(d-1)$ does not vanish at $\vep=0$, its coefficient is regular only for $\mathfrak k=0$~\cite[app.~G.5]{Reehorst:sphere}, which gives the first relation of \eqref{eq:freebulkvar}. On the sphere of radius $r$ the functional is that of the bare sources rescaled by $r^w$ (section~\ref{sec:barefunctional}), and we obtain the same relations. The coefficients of the variations are therefore the constants $-2$ and $0$, and the inhomogeneous variation of the mass source vanishes on $\cB$ and on the spheres, which is part (a) of Hypothesis~\ref{hyp:bulk}. In part (b) the condition on the couplings is empty, with $\mathsf m=1$. At vanishing relevant sources and $a=0$ the Weyl variation of the mass source vanishes on the spheres of every radius, and so does that of an odd or a non-integer source, since a local scalar of odd or non-integer dimension cannot be built from the curvature alone. This scheme is the divergence scheme of~\cite[secs.~4.4 and~4.5]{Reehorst:sphere} with $k_R=0$.
\end{proof}

The potential lemma of appendix~\ref{app:potential} needs that the free dimensions of the operators of the even sources are not exceptional, that is not of the form $\tfrac12(p-2)-k$ with an integer $k\geq0$. In the setting no free dimension is exceptional, by the following lemma, and we treat exceptional dimensions in appendix~\ref{app:excdim}.

\begin{lemma}[Exceptional dimensions]
\label{lem:E}
Let $s$ be a source of even dimension $2\leq y<p$, so that $p\geq3$. For odd $p$ its free dimension $p-y$ is not exceptional. For even $p$ it is exceptional if and only if $y\geq\tfrac12p+1$. If the operator of $s$ is a restricted composite of $\ell$ free bulk fields, then $\Dh(\vep)=\Dh(0)-\tfrac12\ell\vep$. In the setting of section~\ref{sec:defect} no relevant defect operator has an exceptional free dimension, so that Property~\ref{c:exc} of appendix~\ref{app:excdim} is empty for every $p\geq1$.
\end{lemma}

\begin{proof}
The free dimension $p-y$ is an integer with the parity of $p$. For odd $p$ the exceptional values $\tfrac12(p-2)-k$ are half-integers. For even $p$ they are the integers up to $\tfrac12p-1$, and $p-y\leq\tfrac12p-1$ means $y\geq\tfrac12p+1$. A free bulk field has the dimension $\tfrac12(d_c-2-\vep)$, which gives the dependence on $\vep$, while the exceptional values do not depend on $\vep$. In the setting of section~\ref{sec:defect} a defect operator at $h=g=0$ is a restricted composite of free bulk fields, whose dimension at $\vep=0$ is at least $\tfrac12(d_c-2)>\tfrac12(p-2)$ since $p<d_c$, and the same bound holds for composites with derivatives. Hence no relevant operator has an exceptional dimension, and both parts of Property~\ref{c:exc} are empty.
\end{proof}

By Lemma~\ref{lem:flatinv} the flat bare functional is invariant under the conformal transformations which preserve the plane, when each bare quantity transforms as a scalar density of its weight. For an element of this group near the identity let $v$ be its vector field and $\sigma=\tfrac1p\hat\nabla\cdot v$, so that $v=x$, $\sigma=1$ for the dilatation and $v=2(b\cdot x)x-x^2b$, $\sigma=2b\cdot x$ for the special conformal transformation with $b$ parallel to the plane. By the definition of the Weyl variation the changes $\delta g^I=\sigma\hb^I-v\cdot\pr g^I$ and $\delta s_t=\delta^{\rm W}_\sigma s_t-v\cdot\pr s_t$, together with the corresponding changes of the bulk sources, induce on the bare quantities this transformation and a background gauge transformation. Let $W$ be the flat renormalised functional including the defect density. Then
\begin{equation}
\sum_t\int\big(\delta^{\rm W}_\sigma s_t-v\cdot\pr s_t\big)\frac{\delta W}{\delta s_t}+\sum_I\int\big(\sigma\hb^I-v\cdot\pr g^I\big)\frac{\delta W}{\delta g^I}+\sum_{\sM}\int\big(\delta^{\rm W}_\sigma\sM-v\cdot\pr\sM\big)\frac{\delta W}{\delta\sM}+\mathbb G_\sigma W=\cA_\sigma \, ,
\label{eq:flatWI}
\end{equation}
where the first sum runs over the relevant defect sources, the third over the bulk relevant sources, $\mathbb G_\sigma W=\int(\sigma\tilde\rho_\alpha D_\mu g^\alpha-\cL_va_\mu)\,\delta W/\delta a_\mu$ is the term of the gauge field, while the bare gauge transformation is a symmetry of the bare functional, and $\cA_\sigma$, the variation of the integrated densities, is a local functional. Each variation of a source enters with all its parts, $\cV_\sigma$, $\cZ_\sigma$ and $\sU_\sigma$. Since $\sigma$ is $1$ or $2b\cdot x$, each part enters only through its visible part. The identity contains the lower sources as background functions on the same footing as the couplings, which the following argument needs.

\subsection{Regularity in flat space and regular variation}
\label{sec:flatstep}

We expand each coefficient of a variation in its degree $n$ in the couplings $g^I=(h^a,g^\alpha|)$ and in the monomial $\nu$ of sources which its structure contains, a product of lower defect sources and restricted bulk relevant sources. We write $(n',\nu')<(n,\nu)$ if $n'\leq n$, $\nu'$ divides $\nu$ and the pairs differ, and we count the defect couplings as sources of dimension zero whose variation is $\sigma\hb^a$. All statements below are at vanishing odd and non-integer sources.

\begin{lemma}[Counterterms at low orders]
\label{lem:low}
Let $p\geq3$, and assume Properties~\ref{c:twopt} and~\ref{c:exc} and Hypothesis~\ref{hyp:defect}(a). (a) At $h=g=0$, $F_t$ has no flat part of degree zero or one in the lower defect sources which is independent of the restricted bulk relevant sources, and for positive $c_y(0)$ the property $\bar Z_t=1$ of the bare form also follows from finiteness. (b) At $g=0$ the flat part of every $F_t$ which is linear in $h$ and independent of the relevant sources vanishes, and for definite $c_0(0)$ the pure pole $L_h$ has no term linear in $h$ at $g=0$. (c) Assume in addition Hypothesis~\ref{hyp:defect}(b) and Hypothesis~\ref{hyp:bulk}(a). Then at $h\equiv0$ and arbitrary bulk couplings $\bar Z_t$ is a matrix $Z^{\rm b}_t$ of Hypothesis~\ref{hyp:defect}(b), the flat parts of $F_t$ of degree zero or one in the lower defect sources and independent of the restricted bulk relevant sources vanish, and so do the flat parts of $F_t$ built from restricted bulk relevant sources alone.
\end{lemma}

\begin{proposition}[Regularity in flat space]
\label{prop:flat}
Assume Properties~\ref{c:twopt} and~\ref{c:exc}, Hypothesis~\ref{hyp:defect}(a) and Hypothesis~\ref{hyp:bulk}(a). Then $\hb$ is regular, and for $p\geq3$ the visible parts of the coefficients of $\Ups$, of $\cV_\sigma$, of $\cZ_\sigma$ and of $\sU_\sigma$ are regular for every even defect source.
\end{proposition}

We prove both in appendix~\ref{app:flat}. In the setting of section~\ref{sec:defect} Property~\ref{c:twopt} holds by Proposition~\ref{prop:free}, and Property~\ref{c:exc} is empty by Lemma~\ref{lem:E}. The idea of the proof is the following. We take the couplings and the relevant sources of a monomial near the origin and a test source $s_{y,2}$ of the source under study far away, and we take the part of \eqref{eq:flatWI} linear in $s_{y,2}$. By the orthogonality of Property~\ref{c:twopt} and Lemma~\ref{lem:low} the variation of $s_y$ at the order under study multiplies only the free two-point function of its own operator, and all other terms are regular by induction and by finiteness. Hence the potential of the leading pole of the visible variation, with the kernel $|x-x'|^{-2\Dh_y}$, vanishes outside its support, and a potential lemma (appendix~\ref{app:flat}) gives that the leading pole vanishes when $\Dh_y$ is not exceptional. For the couplings, whose visible variation $\sigma\hb$ has no structure other than $\sigma$, test functions proportional to one bump function and the positivity of the kernel take the place of the potential lemma, for every $p$. At an exceptional dimension the same identity, written for the moments of the effective couplings, holds at every order in $\vep$, and Property~\ref{c:exc} makes all its terms other than the variation regular (appendix~\ref{app:exceptional}).

\begin{theorem}[Regular variation from flat finiteness]
\label{thm:regW}
Assume Properties~\ref{c:twopt} and~\ref{c:exc}, Hypothesis~\ref{hyp:defect}(a) and Hypothesis~\ref{hyp:bulk}(a), and $p\geq3$. Then there are pure poles in the curvature terms of the $F_t$, unique as functions on $\cB$, such that all coefficients of $\cV_\sigma$, $\cZ_\sigma$, $\sU_\sigma$ and $\Ups$ on $\cB$ are regular for every even source with $2\leq y<p$, and $\hb$ is regular. With these, the parts of $F_t$ of degree zero in the couplings and of degree zero or one in the lower defect sources which are independent of the restricted bulk relevant sources vanish on $\cB$, and the part of $\cV_\sigma$ independent of the restricted bulk relevant sources has no term of degree zero in the couplings and no term linear in $h$ at $g=0$. Hence Property~\ref{c:reg} holds for every $2\leq y<p$, and, at a zero $g_*$ as in Hypothesis~\ref{hyp:bulk}(b) and at vanishing bulk relevant sources, the coefficients $u_a$ and $\pr_au_0$ of Lemma~\ref{lem:scheme} have no term of order zero and $u_0$ vanishes at $h=0$ and $g=0$. If in addition Hypothesis~\ref{hyp:defect}(b) holds, then $\cV_\sigma$ and the parts of $F_t$ independent of the lower defect sources vanish on $\cB$ at $h\equiv0$, and the coefficients of $\cV_\sigma$ which multiply structures without derivatives of $h$ vanish at $h=0$.
\end{theorem}

The proof, in appendix~\ref{app:flat}, is an induction in $y$, in the degree in the couplings and downward in the order of the poles. At each step the leading pole of the variation is a classical cocycle on $\cB$ by the commutation of two Weyl variations, its visible part vanishes by Proposition~\ref{prop:flat}, and Lemma~\ref{lem:coh} writes it as $(\delta^{\rm cl}_\sigma+y\sigma)K$ with a curvature term $K$, which we subtract from $F_t$. The coefficients of $K$ are regular at $\vep=0$ since $q_c=d_c-p>0$. For $y=2$ and without lower sources this is the argument which removes the curvature terms $\bar\eta$, $\bar\eta_2$ with the factors $2(p-1)$ and $2(d-1)$.

Note that $\cZ_\sigma$ need not vanish at $h\equiv0$. A term of $F_y$ at $h\equiv0$ proportional to $\sM|\,s_w/\vep$, with a coefficient which depends on $g$, is allowed by Lemma~\ref{lem:low}, and it leaves in $\cZ_\sigma$ the same coefficient times $V^\sM s_w/\vep$, which need not vanish for non-constant bulk couplings. By the theorem the sum of the terms of $\cZ_\sigma$ of this form is regular. Theorem~\ref{thm:regW} therefore states the vanishing at $h\equiv0$, under Hypothesis~\ref{hyp:defect}(b), for $\cV_\sigma$ only, which is the form used in Lemma~\ref{lem:scheme}. Moreover, $\cV_\sigma$ can have terms of degree zero or one in the couplings when restricted bulk relevant sources are present, such as $\bar\zeta\cdot\sM|$ in \eqref{eq:y2} with $\bar\zeta$ linear in $h$. Similarly $\sU_\sigma$ need not vanish at $h\equiv0$, and Theorem~\ref{thm:regW} says nothing on it.

We checked Proposition~\ref{prop:flat} at lowest order with a conformal three-point function, for a source of dimension four at $p=5$ and $p=7$ with a term $\cZ_\sigma$ and a term $\sU_\sigma$, and for $y=6$ at $p=9$ (appendix~\ref{app:checks}). The counterterm is fixed by finiteness, the change of the source under the conformal transformations is computed from the bare sources as densities, and the pole of its visible part vanishes, while three-point functions with non-conformal exponents give a nonzero pole. At $p=5$ the operator of dimension one is below the unitarity bound, so that these cases test the algebra only. The check is at first order in the couplings and relevant sources, so that it does not test the induction.

\section{Finiteness on the sphere}
\label{sec:sphere}
\label{sec:spherefin}

In this section we derive Property~\ref{c:fin} from flat-space finiteness. We transport the flat functional to the backgrounds $\cB$ and to the sphere, which needs the regularity of the Weyl variation of all sources on $\cB$.

We call a choice of the curvature terms of the bare sources \emph{admissible} if all coefficients of the Weyl variations of the defect couplings and relevant sources on $\cB$ are regular, and if the parts of $F_t$ and of $\cV_\sigma$ of degree zero in the couplings which are independent of the lower defect sources and of the restricted bulk relevant sources vanish on $\cB$. For $p=1,2$ at vanishing odd and non-integer sources there are no relevant defect sources, and the condition concerns $\hb$ alone. For $p\geq3$ Theorem~\ref{thm:regW} gives an admissible choice under Hypothesis~\ref{hyp:defect}(a) and Hypothesis~\ref{hyp:bulk}(a).

\begin{proposition}[Finiteness on the sphere]
\label{prop:fin}
Assume Hypothesis~\ref{hyp:defect}(a), Hypothesis~\ref{hyp:bulk}(a) and the vertices of Proposition~\ref{prop:C}, let the odd and non-integer sources vanish, let the curvature terms of the bare sources be admissible, and let $\hb$ be regular. Let $F_D$ be $W^\flat_D$ for odd $p$ and $W^\sharp_D$ for even $p$ (Definition~\ref{def:FD}). Then (i) $F_D$ is finite on the backgrounds $\Omega^2\delta$ of $\cB$, with bulk sources of the class and smooth compactly supported defect couplings and relevant sources. (ii) Its terms of order $n\geq1$ in the sources on $S^d$ are finite for all bulk sources of the class and all smooth defect couplings and relevant sources on $S^p$, in particular for constant ones. (iii) Its value and its first and second variations around constant couplings, $a=0$ and constant relevant sources, in the defect couplings and relevant sources and in the bulk sources, are regular. In particular Property~\ref{c:fin} holds.
\end{proposition}

\begin{proof}
We first consider flat space. For $W^\flat_D$ at odd $p$ the integral of the density $\cX_D$ vanishes by Lemma~\ref{lem:reflection}, so that $W^\flat_D$ is the renormalised defect functional $W_D$, which is finite by Hypothesis~\ref{hyp:defect}(a). For $W^\sharp_D$ we use Lemma~\ref{lem:ident}, and each term of \eqref{eq:sharpflat} is a first derivative of the finite functional $W$ in the direction of a source of the class, and by polarisation it is finite at each order in the sources. The same holds for the difference of the values of $F_D$ at two sets of defect sources with the same bulk sources.

We next consider the backgrounds $\Omega^2\delta$ of $\cB$. Along the path $\Omega_t=\Omega^{1-t}$, $0\leq t\leq1$, we let the sources change by the Weyl variation with $\sigma=-\log\Omega$, starting from the given sources at $t=0$, as in~\cite[app.~G.7]{Reehorst:sphere}. We solve the equations one after the other. First $g_t$ from $\pr_tg_t=-\log\Omega\,\hB(g_t)$ and $h_t$ from $\pr_th_t=-\log\Omega\,\hb(h_t,g_t|)$ at each point, then $a_t$, then the linear equations for the bulk relevant sources, and then the equations for the relevant defect sources in the order of increasing dimension, each of which is linear in the source itself with the inhomogeneous terms $\cV_\sigma$, $\cZ_\sigma$ and $\sU_\sigma$ of section~\ref{sec:bare}. The coefficients are regular by Hypothesis~\ref{hyp:bulk}(a), by the regularity of $\hb$ and by the admissibility of the curvature terms. The sources at $t$ are therefore local functions of the jets of the sources at $t=0$ and of $\log\Omega$, with regular coefficients. A smooth function of sources of the class is again a smooth function of $x_\parallel$ and $|x_\perp|^2$, and the supports do not grow. For the bulk this is~\cite[app.~G.8]{Reehorst:sphere}, for the couplings it holds since $\hb$ vanishes at $h=g=0$, so that the support of $h_t$ lies in the union of the supports of $h$ and of the bulk couplings, and for the relevant defect sources since by admissibility $\cV_\sigma$ vanishes where $h$, the bulk couplings and the bulk relevant sources vanish, while $\cZ_\sigma$ and $\sU_\sigma$ contain lower defect sources. Hence the sources $(\check\psi,\check h,\check s)$ at $t=1$ are in the class, have no poles and depend analytically on $\vep$. By Property~\ref{c:cov}(a), which holds by Proposition~\ref{prop:covrot}, the bare quantities $\chi_0(t)$ on $\Omega_t^2\delta$ change along the path by their weights and by a gauge transformation, so that by \eqref{eq:defcurved} the flat bare quantities $\Omega_t^{w}\chi_0(t)$ change by a gauge transformation only. The flat functional $\Phi$ is gauge invariant (Proposition~\ref{prop:covrot}), and the derivative with respect to $t$ is taken term by term by the bounds of Proposition~\ref{prop:C}(iv), as in~\cite[app.~G.7]{Reehorst:sphere}. Hence the first term of \eqref{eq:FD} on $\Omega^2\delta$ equals the flat functional $\Phi$ at the flat bare sources of $(\check\psi,\check h,\check s)$, without an integral of an anomaly, since $\Phi$ is a function of the bare sources (Definition~\ref{def:FD}). We transport the reference term of \eqref{eq:FD} in the same way, starting at $h=s=0$. Along the path the reference sources move to sources $(\check h^\circ,\check s^\circ)$ of the class whose supports lie in the union of the supports of the bulk sources, by the argument above, with $\check h^\circ=0$ when $L_h(0,g|)=0$, since then $\hb(0,g|)=0$. The reference term on $\Omega^2\delta$ therefore equals $\Phi$ at the flat bare sources of $(\check\psi,\check h^\circ,\check s^\circ)$, and we obtain
\begin{equation}
F_D\big[\Omega^2\delta;\psi,h,s\big]=F^{\rm fl}_D\big[\check\psi,\check h,\check s\big]-F^{\rm fl}_D\big[\check\psi,\check h^\circ,\check s^\circ\big] \, ,
\label{eq:path}
\end{equation}
in which the reference terms of the two flat functionals cancel. The right-hand side is the difference of the values of $F^{\rm fl}_D$ at two sets of defect sources with the same bulk sources, which is finite by the first step. By the bare form a nonzero $L_h(0,g|)$ occurs in the class only at the boundaries of the sextic bulk with Neumann fields (section~\ref{sec:codimbdy}), which have no even relevant defect source.

We now turn to the sphere. The term of order $n$ of $F_D$ on $S^d$ is a homogeneous polynomial of degree $n$ on the space of bulk and defect sources~\cite[app.~G.8]{Reehorst:sphere}. Let all sources vanish near a point $P$ of $S^p$. Then the bare sources and the reference bare sources vanish there, since $L_h$ has no term of degree zero and by the properties of $F_t$ used above. For the bulk we note that where all sources vanish a bulk bare source reduces to its curvature term $K$ at $g=0$, since its flat part is a local expression of positive dimension in the vanishing jets. By Property~\ref{c:cov}(a) and the vanishing part of Hypothesis~\ref{hyp:bulk}(a) the Weyl variation changes it by $-w\sigma$ times itself, since the rotation parameter $\xi$ vanishes at $g=0$, so that $(\delta^{\rm cl}_\sigma+w\sigma)K=0$, and since $w=y+\vep k$ differs from $y$ by $\vep k$, the uniqueness step of appendix~\ref{app:coh}, applied order by order in $\vep$ from the lowest power on, gives that $K$ vanishes on $\cB$, and by locality on the sphere. This is the property which~\cite[app.~G.8]{Reehorst:sphere} uses for the bulk. In the chart from $P$ the sources are in the class. We modify $\Omega=2/(1+x^2)$ outside the supports so that $\log\Omega$ is in the class, which does not change $F_D$, and \eqref{eq:path} shows that the term of order $n$ is finite on such sources. By polarisation its symmetric multilinear form is finite on arguments which all vanish near a common point of $S^p$. Let $\chi_\alpha(X_\parallel)$ be a partition of unity of the closed unit ball of $\mathbb R^{p+1}$ by functions with supports of diameter less than $\varrho_0$. The products of $\chi_\alpha$ with sources of the class are in the class, also for the one-form, and $\chi_\alpha|_{S^p}$ times a defect source is a smooth defect source. A closed set of diameter at most $\varrho_0$ which meets $S^p$ lies in the closed ball of radius $\varrho_0$ around one of its points on $S^p$, and this ball meets $S^p$ in a cap of chordal radius $\varrho_0$, whose volume is at most a constant times $\varrho_0^p$. For $n$ arguments we choose $\varrho_0$ so small that $n$ such caps have a total volume below $V_p$, so that they do not cover $S^p$, so that a point of $S^p$ has a neighbourhood which meets none of the supports. We expand each argument of the multilinear form in the partition. By the previous step every term is finite, and we conclude (ii).

Finally we expand $F_D$ around constant sources. By (ii) the terms of order $n\geq1$ are finite for all sources of the class, which contains the constants. Hence $F_D$ is a formal power series in the variations of the sources around constant couplings and constant relevant sources, whose terms are regular functions of the constants, by the argument of the first paragraph of the proof of~\cite[Lemma~18]{Reehorst:sphere}, which uses only this finiteness and the multilinearity of the terms, with the gauge invariance of Proposition~\ref{prop:C}(iii) for the bare gauge field at $a=0$. Since the bulk couplings, the gauge field and the bulk relevant sources are among the sources of the class, the expansion includes the variations in these directions. This is (iii). Property~\ref{c:fin} concerns constant sources $u_t(h)$ which are regular functions of the constant couplings without term of order zero, and its value and variations are obtained from (iii) by substitution.
\end{proof}

The steps taken from~\cite{Reehorst:sphere} concern either bulk coefficients, which are regular by Hypothesis~\ref{hyp:bulk}(a), or operations which are pointwise in $x$ or combinatorial, namely the solution of the path equations, the closure of the class under them, the vanishing of the bulk bare sources outside the supports and the polarisation. None of them depends on $p$. Only the covering of $S^p$ by caps uses the dimension of the defect.

\section{Main theorem}
\label{sec:main}

In this section we combine the previous sections. We first state the main theorem, which derives the gradient formula with relevant sources from the properties of the functional of section~\ref{sec:conditions}. We then identify the term of order zero of its inner product, and finally we show that the two hypotheses of section~\ref{sec:hypotheses} give these properties.

\subsection{Gradient formula with relevant sources}
\label{sec:mainthm}

\begin{theorem}[Gradient formula]
\label{thm:main}
Let $F_D$ have Properties~\ref{c:cov} to~\ref{c:fin} for the bare sources of section~\ref{sec:barefunctional}, with scalar relevant sources, let Hypothesis~\ref{hyp:bulk}(b) hold, let the odd and non-integer sources vanish, and let every even source with $2\leq y<p$ then be brought to the defect divergence scheme of Lemma~\ref{lem:scheme}, and assume that its $u_0$ has no term of order zero. Let $\cW_F$, $\Pi_F$, $G$, $m$ and $\Lambda_{sa}$ be as in section~\ref{sec:spheredata}, with $\mathcal H$ of Proposition~\ref{prop:flows} for each even source. Then
\begin{equation}
\pr_a\Pi'=G'_{ab}\hb^b \, , \qquad \Pi'=\Pi_F-\sum_s\vk\cdot m \, , \qquad G'_{ab}=G_{ab}-\sum_s\big(z_{aKb}+z_{bKa}-z_{Kab}\big)\hb^K \, ,
\label{eq:main}
\end{equation}
with $z_{aKL}=(\pr_am-\Lambda_{sa})\cdot\mathcal H_{KL}$. The potential $\Pi'$ and the inner product $G'$ are regular, $G'$ is symmetric and equals $G$ at $h=0$, and at a zero $h_*$ of $\hb$ we have $\Pi'(h_*)=p\,\cW_F(h_*)/V_p$.
\end{theorem}

\begin{proof}
We first note that Property~\ref{c:reg}(b) makes the coefficients of $\cV_\sigma$ regular on the unit sphere, which is locally a background of $\cB$, so that Proposition~\ref{prop:killing} applies, and that Property~\ref{c:reg}(b) holds in the defect divergence scheme by Lemma~\ref{lem:scheme}. By the same lemma Properties~\ref{c:cov} to~\ref{c:fin} hold in this scheme, since $u_0$ has no term of order zero. By Lemma~\ref{lem:parity}, whose premises are those of Property~\ref{c:cov}(a) with scalar relevant sources, the odd and non-integer sources have vanishing sphere data at vanishing odd and non-integer sources, so that only the even sources contribute to $n_a$ in \eqref{eq:killing}. By Proposition~\ref{prop:flows}, $\lh=0$ and $\kh=\hb\mathcal H\hb$ for each of them, so that we find $n_a=z_{aKL}\hb^K\hb^L$ with $z$ regular and symmetric in $K,L$. We apply Lemma~\ref{lem:sym}, which gives $n_a=T_{ab}\hb^b$ with the symmetric tensor of \eqref{eq:main}, and Proposition~\ref{prop:generic} with $\Xi=0$ gives the gradient formula. The flows $\kh$ are regular by Proposition~\ref{prop:flows}. The tensor $T$ is proportional to $\hb$, which vanishes at $h=0$ by Lemma~\ref{lem:vecfield}(i), since $L_h(0,g|)=0$ is part of the bare form of Property~\ref{c:cov}(a), so that $G'=G$ there, and $\vk(h_*)=0$.
\end{proof}

This is the defect form of~\cite[Thm.~1]{Reehorst:sphere}. In the language of section~\ref{sec:outextra} the one-form $n_a$ of the even relevant sources is harmless, by the same two steps as for the mass source of the bulk. The redefinition of the sources of Lemma~\ref{lem:scheme} removes the derivative terms, and the remaining terms are removable, since the flows are quadratic in $\hb$ and are absorbed into $\Pi'$ and $G'$, whose differences from $\Pi_F$ and $G$ vanish at the zeros of $\hb$. For $p=1,2$ there is no even relevant source and nothing is absorbed. Section~\ref{sec:eulerfixed} identifies the value $\Pi'(h_*)$ with the Euler coefficient of the defect anomaly for $p=2,4,6$ and with $(p/V_p)\log\vev{D}$ for odd $p$. Note that the symmetry of $G'$ needs nothing beyond the Weyl consistency conditions, through Proposition~\ref{prop:flows}, and the symmetry of the second variation. All flows vanish at the zeros of $\hb$, so that the point $s=0$ of the scheme is a common zero of the flows of the couplings and of the relevant sources on the unit sphere. In flat space at constant couplings $s=0$ is invariant in every scheme, since every inhomogeneous term contains a derivative, a curvature or a bulk relevant source. The next lemma identifies the term of order zero of $G$.

\begin{lemma}[Inner product at the free point]
\label{lem:G0}
Assume the premises of Theorem~\ref{thm:flat}. Then (a) the one-point function $m$ of every even source has no term of order zero, (b) the coefficients $u_a$ and $\pr_au_0$ of Lemma~\ref{lem:scheme} have no term of order zero, and $u_0$ vanishes at $h=0$ and $g=0$, and (c) the term of order zero of $G$ is the inner product of the free defect, $\varpi_pc_{ab}(0)$ of Proposition~\ref{prop:low}.
\end{lemma}

\begin{proof}
We use that $m$, $G$ and the second variations below are regular by Property~\ref{c:fin}, which under these assumptions holds by Proposition~\ref{prop:fin} (proof of Theorem~\ref{thm:flat}), and that $g_*$ has no constant term, so that their terms of order zero are their values at $h=0$, $g=0$ and $\vep=0$. (a) At $h=g=0$ the bare couplings vanish, since $L_h$ has no term of degree zero, and the bare source of $s$ is $\mu^{\vep k_s}s$, since $\bar Z=1$ there by the bare form and the parts of the $F_t$ of degree zero or one in the lower sources vanish at $h=g=0$ and vanishing bulk relevant sources by Theorem~\ref{thm:regW}. This holds also after the redefinition of Lemma~\ref{lem:scheme}, which replaces $F$ by $F-Y$ with $Y=0$ at $h=g=0$, since $u_0$ vanishes there by Theorem~\ref{thm:regW}. The bulk is free and massless, since at $g=0$ the bulk bare sources vanish where the bulk sources vanish (proof of Proposition~\ref{prop:fin}). Hence $m$ is $\mu^{\vep k_s}$, for $F_D=W^\sharp_D$ times $\vep k_s$, times the one-point function on $S^p$ of the vertex of $s$ in the free theory. By Wick's theorem this is a sum of products of propagators which join legs at the same point, and these vanish, since propagators at coincident points vanish~\cite[sec.~6.2.2]{Reehorst:sphere}, so that $m$ vanishes at $h=g=0$ identically in $\vep$. (b) This is the statement of Theorem~\ref{thm:regW} on $u_a$ and $u_0$, which uses only Hypothesis~\ref{hyp:defect}(a) and Hypothesis~\ref{hyp:bulk}(a), since the bulk relevant sources vanish by Hypothesis~\ref{hyp:bulk}(b). (c) At $s_{\rm new}=0$ the functional is that of the old scheme at the source $s=Y(h)$ of \eqref{eq:Y}, up to a term which depends on the bulk sources only, by Lemma~\ref{lem:scheme}. Since the terms of order zero are the values at $g=0$, we take $g=0$, where $Y=0$ at $h=0$ by (b). We find that its second variation in the directions $\hat\sigma e_a$, $\hat\sigma e_b$ and its second derivative at constant $h$ differ from those at $s=0$ by $m\cdot\pr_a\pr_bY$, by the second variation in two relevant-source directions contracted with two first derivatives of $Y$, and by the second variation in one relevant-source and one marginal direction contracted with one first derivative of $Y$. At order zero the first term vanishes by (a). We note that the first derivatives of $Y$ at $h=0$ are $u_a$ and $\pr_au_0$ times local expressions, so that the other two terms have no term of order zero by (b). The remaining terms of order zero are those of the free defect at $s=0$, so that they come from the bare sources at $g=0$ to second order in $h$. The bare sources of degree two in $h$ multiply the free one-point functions of the defect operators on $S^p$, which vanish identically in $\vep$ as in (a). The part of $L_h$ linear in $h$ at $g=0$ vanishes by the bare form, and the parts of the bare relevant sources linear in $h$ at $g=0$ vanish, their flat parts by Lemma~\ref{lem:low}(b) and their curvature parts by the proof of Theorem~\ref{thm:regW} in appendix~\ref{app:regW}. The remaining term is the free two-point function of the couplings, whose term of order zero Proposition~\ref{prop:low} computes.
\end{proof}

Statement (a) is the defect form of the last statement of~\cite[Property~6]{Reehorst:sphere}, which in the bulk is related to the absence of a term of the anomaly linear in a relevant source~\cite[Lemma~11]{Reehorst:sphere}. The proof of the lemma uses the assumptions of Theorem~\ref{thm:flat} only through the premises of Theorem~\ref{thm:main}, the form $\mu^{\vep k}s$ of the bare relevant sources and the free massless bulk at $h=g=0$, the vanishing of the free one-point functions of the defect operators on $S^p$, the vanishing of the parts of the bare sources linear in $h$ at $g=0$ and statement (b), so that it applies wherever these hold.

\subsection{Properties from the two hypotheses}
\label{sec:mainflat}

\begin{theorem}[Properties of the functional]
\label{thm:flat}
Let $p\geq1$, let the bulk and the defect vertices be those of Proposition~\ref{prop:C}, let the odd and non-integer sources vanish, and assume Hypothesis~\ref{hyp:defect}(a) and Hypothesis~\ref{hyp:bulk}. Let $F_D$ be that of Definition~\ref{def:FD}, for $p\geq3$ with the curvature terms of the bare sources of Theorem~\ref{thm:regW} and every even source with $2\leq y<p$ in the defect divergence scheme of Lemma~\ref{lem:scheme}. Then $F_D$ has Properties~\ref{c:cov} to~\ref{c:fin}, with scalar relevant sources, and by Theorem~\ref{thm:regW} $u_0$ vanishes at $h=g=0$ and hence has no term of order zero, so that the premises of Theorem~\ref{thm:main} hold.
\end{theorem}

\begin{proof}
We obtain Property~\ref{c:cov} from Proposition~\ref{prop:covrot}. By Proposition~\ref{prop:tensors}(ii) the relevant non-scalar sources are the restriction of the bulk gauge field, treated by Lemma~\ref{lem:rot}, and sources of non-integer dimension, which stay zero. Hence the relevant sources are scalar, and the bare forms, the Killing identity and the transport of Proposition~\ref{prop:fin} concern scalar relevant sources only. Proposition~\ref{prop:flat} and Lemma~\ref{lem:low} use Property~\ref{c:twopt}, which holds by Proposition~\ref{prop:free}, and Proposition~\ref{prop:flat} uses Lemma~\ref{lem:E}, by which no free dimension is exceptional, for the potential lemma. The bare form contains $L_h(0,g|)=0$ (section~\ref{sec:barefunctional} and Lemma~\ref{lem:transparent}), which Lemma~\ref{lem:scheme} and the proof of Theorem~\ref{thm:regW} use. Property~\ref{c:reg}(a) holds by Proposition~\ref{prop:flat} for every $p$, and Property~\ref{c:reg}(c) by Hypothesis~\ref{hyp:bulk}(a). For $p=1,2$ there is no even source and Property~\ref{c:reg}(b) is empty, and for $p\geq3$ Theorem~\ref{thm:regW} gives Property~\ref{c:reg}(b) and an admissible choice of the curvature terms. We then obtain Property~\ref{c:fin} in the original scheme from Proposition~\ref{prop:fin}, since by Hypothesis~\ref{hyp:bulk}(b) the vanishing bulk relevant sources of its scheme are constant sources without term of order zero in the scheme of Hypothesis~\ref{hyp:defect}(a). By Lemma~\ref{lem:scheme} these properties hold in the defect divergence scheme as well. For odd $p$ the functional is $F_D=W^\flat_D$, and in the step of flat space of Proposition~\ref{prop:fin} the integral of $\cX_D$ vanishes by Lemma~\ref{lem:reflection}.
\end{proof}

\begin{corollary}[Gradient formula under the two hypotheses]
\label{cor:flat}
Under the premises of Theorem~\ref{thm:flat} the gradient formula \eqref{eq:main} holds with a regular potential $\Pi'$ and a regular symmetric inner product $G'$, with $G'=G$ at $h=0$ and $\Pi'(h_*)=p\,\cW_F(h_*)/V_p$ at every zero $h_*$ of $\hb$, relative to the defect at the renormalised sources $h=s=0$ of the scheme, which is the defect without the defect sources under Hypothesis~\ref{hyp:defect}(b). The term of order zero of $G'$ is $\varpi_pc_{ab}(0)$ of Proposition~\ref{prop:low}. It is nondegenerate, and it is definite when $c_{ab}(0)$ is, which in the setting holds by Proposition~\ref{prop:free}.
\end{corollary}

\begin{proof}
By Theorem~\ref{thm:flat} the premises of Theorem~\ref{thm:main} hold, and this theorem gives the gradient formula and the values at $h=0$ and at the zeros, and Lemma~\ref{lem:G0}(c) gives the term of order zero, since $G'=G$ at $h=0$. The value $\cW_F$ is that of $F_D$, which by \eqref{eq:FD} is the difference of $\Phi$ at the bare sources and at the reference bare sources, and these are the bare sources at the renormalised sources $h=s=0$ of the scheme (section~\ref{sec:barefunctional}, and Lemma~\ref{lem:scheme} for the defect divergence scheme). Hence the value at a zero is relative to the defect at $h=s=0$. For $p=1,2$ the reference bare sources vanish, and for $p\geq3$ they vanish under Hypothesis~\ref{hyp:defect}(b), as noted after Definition~\ref{def:FD}, so that the reference is then the defect without the defect sources. The last statement holds since $\varpi_p$ is real and nonzero by Proposition~\ref{prop:low} and $c_{ab}(0)$ is invertible by Property~\ref{c:twopt}, which holds by Proposition~\ref{prop:free}. In the setting this proposition also gives that $c_{ab}(0)$ is positive definite.
\end{proof}

Note that Theorem~\ref{thm:flat} and Corollary~\ref{cor:flat} are existence statements for a scheme. The curvature terms of the bare sources are fixed on $\cB$ by Theorem~\ref{thm:regW}, and the defect divergence scheme by Lemma~\ref{lem:scheme}, while part (b) of Hypothesis~\ref{hyp:bulk} is an assumption on the bulk. For $p=1,2$ there are no even relevant sources at vanishing odd and non-integer sources, so that $\Pi'=\Pi_F$ and $G'=G$ (Corollary~\ref{cor:cases}(i)). Part (b) of Hypothesis~\ref{hyp:defect} adds that the reference bare sources of \eqref{eq:FD} vanish, for the curvature terms of Theorem~\ref{thm:regW} and in the defect divergence scheme, so that $F_D$ is the difference of $\Phi$ with and without the defect. Corollary~\ref{cor:normalised} multiplies $\Pi'$ and $G'$ by the sign of $\varpi_p$, which gives a gradient formula whose inner product has a positive definite term of order zero when $c_{ab}(0)$ is positive definite.

\section{Potential at a fixed point}
\label{sec:eulerfixed}

In this section we identify the value $\Pi'(h_*)=p\,\cW_F(h_*)/V_p$ of Theorem~\ref{thm:main} with the Euler coefficient of the defect Weyl anomaly for $p=2,4,6$, and with the logarithm of the defect expectation value for odd $p$. We first describe the terms of the identity operator and show that the defect anomaly is local. We then show that the even sources can be chosen to vary homogeneously on the backgrounds at a fixed point, we classify the Weyl-invariant integrals on these backgrounds, and finally we derive the identification. For $p=2$, and for $p=4$ with $d_c=6$ and $p=6$ with computer assistance, we construct the curvature counterterms of the defect, so that the identification follows from the premises of Corollary~\ref{cor:cases}(i), respectively of Theorem~\ref{thm:flat} and Hypothesis~\ref{hyp:defect}(b), with a condition on the bulk zero at $p=4$.

\subsection{Terms of the identity}
\label{sec:identity}
\label{sec:resonid}

We call the terms of dimension $p$ those of the identity operator. They sit in the defect density $\cX_D$, and Lemma~\ref{lem:scheme} does not apply to them, since the term of order zero of $O$ vanishes at $y=p$. By Lemma~\ref{lem:ident} they drop out of $W^\sharp_D$, so that the gradient formula does not need their form. They matter only for the value of the potential at a fixed point.

We call \emph{resonances of the identity sector} the products of relevant sources and couplings whose dimensions add up to $p$ together with derivatives, $y_1+y_2+2n=p$. They give c-number counterterms, for instance $s_2s_2$ at $p=4$, the terms $s_2\hat\nabla^2s_2$, $s_2s_4$, $s_2^3$ and $s_2^2\hR$ at $p=6$, and for two marginal couplings terms $h\,P_ph$ with a conformally covariant operator $P_p$ of order $p$, such as the Paneitz operator~\cite{Paneitz:2008afy} at $p=4$. All of them have dimension $p$ and drop out of $W^\sharp_D$ by Lemma~\ref{lem:ident}.

\subsection{Conventions and locality}
\label{sec:eulerconv}

We use the renormalised defect functional $W_D$, which includes $\cX_D$, and its anomaly $\cA_D[\sigma]=\bW_\sigma W_D$ of Definition~\ref{def:bare}. We normalise the Euler density so that $\hat E_p=p!$ on the unit sphere, which gives $\hat E_2=\hR$, the usual $\hat E_4$ and the $\hat E_6$ of section~\ref{sec:euler}, with $\int_{S^p}\hat E_p=p!\,V_p$. Jensen and O'Bannon write the surface anomaly as $\tfrac1{24\pi}\int\sigma\,(b\hR+\dots)$, where the dots vanish on $\cB$~\cite{Jensen:2015swa}, and in Euclidean signature the anomaly of a defect of dimension four of Wang, whose form in Lorentzian signature carries a factor $i$, reads $\tfrac1{(4\pi)^2}\int\sigma\,(-a\hat E_4+\dots)$~\cite{Wang:2021mdq}. For even $p$ we define $a_p$ by the term $\varsigma_p\tfrac{4a_p}{p!V_p}\hat E_p$ of the anomaly, with $\varsigma_p$ of \eqref{eq:sign}, so that
\begin{equation}
r\pr_r\log\vev{D}\big|_{S^p_r}=\varsigma_p\,4a_p \, , \qquad a_2=\frac b{12} \, , \qquad a_4=a \, ,
\label{eq:convE}
\end{equation}
at a fixed point, where $\vev{D}$ is the expectation value of the defect on the sphere of radius $r$.

Besides $\cB$ we use the class $\cB_S$ of the metrics $e^{2\tau}\mathring\gamma$ on $S^d$ with $\tau$ in $\cS_p$, on which we set
\begin{equation}
W_0\big[e^{2\tau}\mathring\gamma;\chi_0\big]=W_0^S\big[e^{w\tau}\chi_0\big] \, .
\label{eq:defBS}
\end{equation}
For constant $\tau=\log r$ this is the definition on the sphere of radius $r$, and in the chart it agrees with \eqref{eq:defcurved}, so that the backgrounds of $\cB_S$ are locally backgrounds of $\cB$. The Weyl variations commute on $\cB_S$ for the reason given in section~\ref{sec:bare}.

\begin{lemma}[Locality of the defect anomaly]
\label{lem:loc}
For the bare forms of section~\ref{sec:barefunctional} and the vertices of Proposition~\ref{prop:C}, with vanishing reference bare defect sources, on $\cB$ and on $\cB_S$ we have $\cA_D[\sigma]=\bW_\sigma\int\sqrt{\hat\gamma}\,\cX_D[\gamma;\psi,h,s]-\bW_\sigma\int\sqrt{\hat\gamma}\,\cX_D[\gamma;\psi,0,0]$ at each order in the sources. Hence $\cA_D[\sigma]$ is a local functional whose integrand is a covariant scalar of dimension $p$ linear in $\sigma$, and $\bW_\tau\cA_D[\sigma]=\bW_\sigma\cA_D[\tau]$.
\end{lemma}

\begin{proof}
By \eqref{eq:defBS}, and by \eqref{eq:defcurved} on $\cB$, the bare functional is invariant under the change of the metric by $2\sigma\gamma$ together with $\delta\chi_0=-w\sigma\chi_0$, and under the gauge transformations by Proposition~\ref{prop:C}(iii). This is the change which $\bW_\sigma$ induces, so that $\bW_\sigma W_0=0$, also at $h=s=0$, where the bare defect sources vanish. The bulk density does not depend on the defect quantities and cancels in $W_D$. The last statement follows from the commutation of the Weyl variations.
\end{proof}

The finiteness of the anomaly and of $W_D$ on the backgrounds needs the curvature counterterms of the identity sector in $\cX_D$.

\begin{definition}[Curvature counterterms]
\label{def:curvct}
Let $p$ be even, and let $\cX_D$ be a local covariant density of dimension $p$, built from the blocks of section~\ref{sec:blocks}, with pure-pole coefficients, which vanishes at $h=s=0$. It is a \emph{density of curvature counterterms} if, for local couplings and relevant sources and bulk sources of the class at vanishing odd and non-integer sources, the anomaly on $\cB$ takes the form
\begin{equation}
\cA_D[\sigma]=\int\sqrt{\hat\gamma}\,\sum_{k=0}^{p/2}((\Lp)^k\sigma)|\,\mathcal E_k
\label{eq:Aregular}
\end{equation}
with regular local covariant scalars $\mathcal E_k$. Here regular means that at each order in the sources the $\mathcal E_k$ are polynomials in the jets at the defect of the conformal factor and of the sources with regular coefficients. It is a density of curvature counterterms at vanishing gauge field if \eqref{eq:Aregular} holds for these sources at $a=0$.
\end{definition}

The integrand of Lemma~\ref{lem:loc} takes the form \eqref{eq:Aregular} after integrating the tangential derivatives of $\sigma$ by parts, which produces the divergence of a local covariant vector. The scalars $\mathcal E_k$ are unique, since the restrictions $((\Lp)^k\sigma)|$ are related to the coefficients of $\sigma$ in $|x_\perp|^2$ by a triangular map whose diagonal entries do not vanish at $\vep=0$, where $q_c>0$, so that they are arbitrary compactly supported functions on the plane.

In a free bulk the gauge field does not vary under $\bW_\sigma$ (Lemma~\ref{lem:rot}), and the path of Proposition~\ref{prop:fin} keeps $a=0$, since its gauge transformation has the parameter $\sigma\xi$ with the rotation $\xi$ of the bulk, which vanishes. For a free bulk Lemma~\ref{lem:finB} at $a=0$ and Propositions~\ref{prop:radius} and~\ref{prop:eulerfix} therefore hold with a density of curvature counterterms at vanishing gauge field, with the same proofs.

\begin{lemma}[Finiteness on the backgrounds]
\label{lem:finB}
Let $p$ be even, assume the premises of Theorem~\ref{thm:flat}, for $p\geq4$ also Hypothesis~\ref{hyp:defect}(b), and let $\cX_D$ be a density of curvature counterterms. Then $W_D$ is finite on $\cB$ and on $\cB_S$ at each order in the sources, for local couplings and relevant sources and bulk sources of the class, at vanishing odd and non-integer sources.
\end{lemma}

\begin{proof}
The premises of Proposition~\ref{prop:fin} hold, as in the proof of Theorem~\ref{thm:flat}, and the reference bare defect sources vanish, for $p=2$ by the bare form, since $L_h(0,g|)=0$ and there are no even relevant defect sources, and for $p=4,6$ by Hypothesis~\ref{hyp:defect}(b) with the curvature terms of Theorem~\ref{thm:regW} (section~\ref{sec:rescaling}). Along the path of Proposition~\ref{prop:fin} the bare quantities in the chart change only by a gauge transformation, so that by Lemma~\ref{lem:loc}
\begin{equation}
W_D\big[\Omega^2\delta;\psi,h,s\big]=W^{\rm fl}_D\big[\check\psi,\check h,\check s\big]+\int_0^1dt\,\cA_D[\log\Omega]\big(\Omega_t^2\delta;\psi_t,h_t,s_t\big) \, .
\label{eq:pathA}
\end{equation}
The first term is finite by Hypothesis~\ref{hyp:defect}(a). The second is the integral over a compact set of \eqref{eq:Aregular}, whose scalars $\mathcal E_k$ are regular and are evaluated at sources which are local functions of the jets of the given sources and of $\log\Omega$ with regular coefficients, so that it is finite. On the spheres and on $\cB_S$ we repeat the localisation of Proposition~\ref{prop:fin}, which applies since $\cX_D$ vanishes where $h$ and $s$ vanish.
\end{proof}

For $p=2$, for $p=4$ with $d_c=6$ and for $p=6$, Proposition~\ref{prop:surf} and Theorems~\ref{thm:curv4} and~\ref{thm:curv6} below construct a density of curvature counterterms under the premises of Theorem~\ref{thm:flat}, for $p=4$ and $p=6$ with the computer-assisted Lemmas~\ref{lem:comp4} and~\ref{lem:comp6}.

\begin{proposition}[Radius derivative]
\label{prop:radius}
Let $p$ be even, assume the premises of Theorem~\ref{thm:flat}, for $p\geq4$ also Hypothesis~\ref{hyp:defect}(b), and let $\cX_D$ be a density of curvature counterterms. Then $\cA_D[\sigma]$ and its first variations are finite on $\cB$ and $\cB_S$. At a zero $h_*$ of $\hb$ which is a formal power series in a positive power of $\vep$ without constant term, at $g_*$, $a=0$ and $s=0$ in the scheme of Theorem~\ref{thm:main},
\begin{equation}
r\pr_r\cW_D(h_*)=W^\sharp_D(h_*)=\cA_D[1](h_*)
\label{eq:rdr}
\end{equation}
on the sphere of radius $r$, where $\cW_D$ is the value of $W_D$, so that $\cW_D(r)=\cW_D(1)+\cA_D[1](h_*)\log r$ at the fixed point.
\end{proposition}

\begin{proof}
By Lemma~\ref{lem:finB}, $W_D$ is finite on $\cB$ and on $\cB_S$. The anomaly is the derivative of $W_D$ along the family of metrics $e^{2t\sigma}\gamma$ plus first variations of $W_D$ in directions with regular coefficients, by Property~\ref{c:reg}(a), Theorem~\ref{thm:regW} and Hypothesis~\ref{hyp:bulk}(a). Derivatives of a finite family are finite, and by polarisation so are the variations. By Definition~\ref{def:bare} we have $W^\sharp_D=\De W_D$, and $\bD=\bW_1-\De$ consists of the terms $\hb\cdot\pr_h$, $\hB\cdot\pr_g$, $\int(\Ups s+\cV_1+\cZ_1+\sU_1)\cdot\delta/\delta s$ and their bulk analogues, while the gauge field does not vary at constant bulk couplings and $a=0$ by Lemma~\ref{lem:rot}. At the fixed point $\hb$ and $\hB$ vanish, $\cV_1=-\kc=0$ by Proposition~\ref{prop:flows}, $\cZ_1$ and $\sU_1$ vanish at vanishing lower sources, and the bulk variations vanish on the spheres by Hypothesis~\ref{hyp:bulk}(b). Each such term is a vanishing regular factor times a regular first variation, which is zero as a formal series in $\vep$. The integrand of $\cA_D[1]$ at constant couplings has dimension $p$, so that its integral does not depend on $r$.
\end{proof}

Note that the terms of \eqref{eq:rdr} cannot be evaluated at $h_*$ in the Laurent coefficients of $\cX_D$, since a pure pole at $h_*={\rm O}(\vep)$ is not a formal series in $\vep$, and the regularity of the first variations is what makes the products vanish.

\subsection{Relevant sources at a fixed point}
\label{sec:homsources}

\begin{lemma}[Bulk sources of dimension two]
\label{lem:bulk2}
Under Hypothesis~\ref{hyp:bulk}(b), at $g_*$, constant couplings and vanishing bulk relevant sources, the inhomogeneous Weyl variation of every bulk source of dimension two vanishes on $\cB$ and on $\cB_S$.
\end{lemma}

\begin{proof}
It is $c_1\sigma R+c_2\nabla^2\sigma$ with constants $c_1$ and $c_2$, since these are the only scalars of dimension two linear in $\sigma$ on a conformally flat background at constant couplings. On the sphere of radius $r$ it is $c_1d(d-1)r^{-2}$ for $\sigma=1$ and $(c_1d(d-1)-c_2d)r^{-2}\sigma$ for $\sigma=b\cdot X$, and Hypothesis~\ref{hyp:bulk}(b) requires both to vanish.
\end{proof}

At the fixed point, at constant couplings, $a=0$ and vanishing relevant sources, the inhomogeneous variation \eqref{eq:y2} of an even source of dimension two on $\cB$ therefore reduces to
\begin{equation}
\cV_\sigma=-\sigma\big(\bar\eta\,\hR+\bar\eta_2R|\big)-\bar\tau\,\hat\nabla^2\sigma-\bar\tau_2\Lp\sigma \, ,
\label{eq:V2fix}
\end{equation}
with constant coefficients.

\begin{lemma}[Homogeneous variation at a fixed point]
\label{lem:hom}
Let $p\geq3$, assume the premises of Theorem~\ref{thm:flat}, and let $h_*$ be a zero of $\hb$ as in Proposition~\ref{prop:radius}. At $g_*$, $a=0$, constant couplings $h_*$ and vanishing bulk relevant sources and lower sources, every even source of dimension two has $\bar\eta=\Ups_*(\bar\tau-\bar\tau_2)/(2(p-1))$ and $\bar\eta_2=\Ups_*\bar\tau_2/(2(d-1))$, with $\Ups_*=\Ups(h_*)$, and the source $s''=s-Y$ with
\begin{equation}
Y=\frac{\bar\tau-\bar\tau_2}{2(p-1)}\,\hR+\frac{\bar\tau_2}{2(d-1)}\,R|
\label{eq:Yhom}
\end{equation}
varies homogeneously at the fixed point, $\delta^{\rm W}_\sigma s''=-\sigma(2-\Ups_*)s''$, on $\cB$ and on $\cB_S$. If $\kh=\kc$ at $h_*$, then $Y$ vanishes on the spheres of every radius.
\end{lemma}

\begin{proof}
At the fixed point only the metric varies in $\cV_\sigma$, by Lemmas~\ref{lem:rot} and~\ref{lem:bulk2}, and the commutation of two Weyl variations at $s=0$ gives $\delta_\tau\cV_\sigma-\delta_\sigma\cV_\tau=w(\sigma\cV_\tau-\tau\cV_\sigma)$ with $w=2-\Ups_*$. We use $\delta_\tau\hR=-2\tau\hR-2(p-1)\hat\nabla^2\tau$, $\delta_\tau R|=-2\tau R|-2(d-1)(\hat\nabla^2\tau+\Lp\tau)$, $\delta_\tau\hat\nabla^2\sigma=-2\tau\hat\nabla^2\sigma+(p-2)\hat\nabla\tau\cdot\hat\nabla\sigma$ and $\delta_\tau\Lp\sigma=-2\tau\Lp\sigma+q\hat\nabla\tau\cdot\hat\nabla\sigma$ on $\cB$. In the antisymmetric part the terms $\sigma\tau$ and $\hat\nabla\sigma\cdot\hat\nabla\tau$ cancel, and the independent structures $\sigma\hat\nabla^2\tau-\tau\hat\nabla^2\sigma$ and $\sigma\Lp\tau-\tau\Lp\sigma$ give the two relations. With them we find $\cV_\sigma=(\delta_\sigma+w\sigma)Y$, so that $\delta_\sigma s''=-\sigma ws''$. No division by $\Ups_*$ occurs, and the coefficients of $Y$ are regular by Theorem~\ref{thm:regW}. On the unit sphere $Y=\tfrac12(p\bar\tau+q\bar\tau_2)=-\tfrac12(\kh-\kc)$ by \eqref{eq:y2data}, and on the sphere of radius $r$ it is multiplied by $r^{-2}$.
\end{proof}

In the setting of section~\ref{sec:defect} the even sources have dimension two for $p\leq6$, so that the lemma applies to all of them, and in the defect divergence scheme $\kh=\kc$, so that the scheme of $s''$ agrees with that of Theorem~\ref{thm:main} on the spheres. For bulk sources of dimension four and six the counting of Lemma~\ref{lem:bulk2} does not close, and we use the following notion, which holds in the free bulk and, under conditions on the bulk bare sources and the bulk zero, for the theory of cubic scalars at $p=4$ (Lemma~\ref{lem:source4}).

\begin{definition}[Homogeneous bulk sources]
\label{def:homsrc}
The bulk relevant sources are \emph{homogeneous at $g_*$} if every even bulk source of dimension $4\leq y\leq p$ has a scheme, which agrees on the spheres with that of Hypothesis~\ref{hyp:bulk}(b), in which its inhomogeneous Weyl variation at $g_*$, constant couplings and vanishing bulk relevant sources vanishes on $\cB$.
\end{definition}

\subsection{Classification of the Weyl-invariant integrals}
\label{sec:euler}

The identification of the potential at a fixed point with a coefficient of the defect anomaly needs the classification of the integrated local scalars of dimension $p$ which are invariant under the Weyl rescalings of $\cB$. On $\cB$ the background is fixed by the coefficients $f_k$ of $\log\Omega=f_0+\rho f_1+\tfrac12\rho^2f_2+\dots$ with $\rho=|x_\perp|^2$, and a Weyl rescaling of the class shifts each $f_k$ by an independent function. We write $\hat E_p$ for the Euler density of the defect metric $e^{2f_0}\delta$.

\begin{proposition}[Weyl-invariant integrals on $\cB$]
\label{prop:euler}
Let $p\in\{2,4,6\}$, let $q(q+2)(q+4)\neq0$, and let $L$ be a local covariant scalar of dimension $p$ built from the metric of a background of $\cB$, whose integral over the plane is invariant under the Weyl rescalings of $\cB$ with compact support. Then $L=a_E\hat E_p+\hat\nabla_aV^a$ on $\cB$ with a constant $a_E$ and a local vector $V^a$. For $p=2$ this is proved below and for $p=4$ in appendix~\ref{app:curv4}. For $p=6$ it is a computer-assisted result. The cases $p=4$ and $p=6$ use the reduction to the generating scalars described below.
\end{proposition}

\begin{proof}[Proof for $p=2$]
We first note that at dimension two the covariant scalars on $\cB$ are combinations of the intrinsic Schouten trace $\hat J=\tfrac12\hR$ and of $P_\perp=e^{-2f_0}(-2f_1-\tfrac12|\pr f_0|^2)$, the normal trace divided by $q$ of the restricted Schouten tensor $P_{\mu\nu}=-\pr_\mu\pr_\nu\omega+\pr_\mu\omega\pr_\nu\omega-\tfrac12\delta_{\mu\nu}|\pr\omega|^2$ of $e^{2\omega}\delta$, evaluated at $x_\perp=0$. The integral of $\sqrt{\hat\gamma}\hat J=-\pr^2f_0$ is invariant, and $\hat E_2$ is a multiple of $\hat J$. The integral of $\sqrt{\hat\gamma}P_\perp=-2f_1-\tfrac12|\pr f_0|^2$ changes by $-2\int\sigma_1$ under the shift $f_1\to f_1+\sigma_1$, which is independent of the shift of $f_0$, so that its coefficient must vanish.
\end{proof}

For $p=4$ and $p=6$ the proof has two parts. First, every covariant scalar on $\cB$ is a contraction of $\hat\nabla^m\hP_{ab}$ and of the restricted scalars $\phi_2=J|$, $\phi_4=(\Lp J)|$ and $\phi_6=((\Lp)^2J)|$ of the bulk Schouten trace $J$ with their derivatives $\hat\nabla^m$, on the defect metric $e^{2f_0}\delta$. This is the reduction of the step ``Expression in the blocks'' of appendix~\ref{app:coh}, in a gauge in which $f_0$ and its first derivatives vanish at a point, and it uses that the normal jets of $\omega$ are recovered from these scalars by dividing by $-2q$, $-4q(q+2)$ and $-8q(q+2)(q+4)$, which is where the condition on $q$ enters. Second, we determine the invariant integrals among these contractions. At $p=4$ there are seven independent contractions, and appendix~\ref{app:curv4} determines the invariant integrals by hand. At $p=6$ we use a computer. Since $\cB$ is a single Weyl orbit, an integral is invariant under compactly supported rescalings if and only if it vanishes on all compactly supported data, and by the exactness of the variational complex on $\mathbb R^p$ the integrand is then a total derivative. The integral is a polynomial in independent fields, and its parts of each degree in $(\phi_2,\phi_4,\phi_6)$ must vanish separately. At $p=6$ the space of scalars has dimension $23$, distributed over the sectors of degree $0$, $\phi_2$, $\phi_2^2$, $\phi_2^3$, $\phi_4$, $\phi_4\phi_2$ and $\phi_6$ as $8,7,3,1,2,1,1$. In each sector we compute two ranks in exact arithmetic modulo two primes. The rank of the listed scalars as functions equals the number of contraction graphs, which bounds the dimension of the space of scalars, so that the list spans this space. The rank of the symbol matrix of the integrals modulo a prime bounds its rank from below, so that the invariant integrals span at most the difference of the two ranks. We compare this difference with the rank of the known invariant integrals, the ten divergences of the vectors $\hat\nabla^a\hat\nabla^2\hat J$, $\hat J\hat\nabla^a\hat J$, $\hP^{ab}\hat\nabla_b\hat J$, $\hP^{bc}\hat\nabla^a\hP_{bc}$, $\hat\nabla^a\hat\nabla^2\phi_2$, $\hat J\hat\nabla^a\phi_2$, $\phi_2\hat\nabla^a\hat J$, $\hP^{ab}\hat\nabla_b\phi_2$, $\phi_2\hat\nabla^a\phi_2$, $\hat\nabla^a\phi_4$ and the Euler density $\hat E_6=48(\hat J^3-3\hat J\hP_{ab}\hP^{ab}+2\hP_a{}^b\hP_b{}^c\hP_c{}^a)$, which is not a divergence since $\int_{S^6}\hat E_6=768\pi^3\neq0$. We find that the two numbers agree in every sector. At $p=4$ the same computation gives the invariant integrals $\hat E_4$, $\hat\nabla^2\hat J$ and $\hat\nabla^2\phi_2$, with $\hat E_4=8(\hat J^2-\hP_{ab}\hP^{ab})$, in agreement with the proof of the appendix. Appendix~\ref{app:checks} lists the controls of the computation. The completeness of the list of generating scalars rests on the first part.

We stress that the proposition concerns the integrals at constant couplings. Terms with derivatives of the couplings, such as $h\,P_ph$, vanish at constant couplings. With the proposition, the coefficient of $\log r$ in the defect functional at a fixed point is a multiple of the Euler coefficient $a_E$ for $p=2,4,6$, provided the relevant sources do not vary on $\cB$ at the fixed point. Lemma~\ref{lem:hom} gives the redefinition after which the sources of dimension two vary homogeneously at the fixed point, and section~\ref{sec:identification} derives the identification.

\subsection{Identification}
\label{sec:identification}

\begin{proposition}[Euler coefficient]
\label{prop:eulerfix}
Let $p\in\{2,4,6\}$, assume the premises of Theorem~\ref{thm:flat}, for $p=4,6$ also Hypothesis~\ref{hyp:defect}(b), let $\cX_D$ be a density of curvature counterterms, let the bulk relevant sources be homogeneous at $g_*$, and let the even sources be in the scheme of Lemma~\ref{lem:hom}. Let $h_*$ be a zero as in Proposition~\ref{prop:radius}. Then at $h_*$ and $g_*$, at $a=0$ and vanishing relevant sources of this scheme, $\cA_D[1]$ takes the same value on every background of $\cB_S$, its integrand is $a_E\hat E_p+\hat\nabla_aV^a$ on $\cB$ with a unique constant $a_E$ and a local vector $V^a$, and $\cA_D[1](h_*)=a_E\,p!\,V_p$. For $p=6$ this uses the computer-assisted part of Proposition~\ref{prop:euler}.
\end{proposition}

\begin{proof}
The reference bare defect sources vanish, for $p=2$ by the bare form and for $p=4,6$ by Hypothesis~\ref{hyp:defect}(b) (section~\ref{sec:rescaling}), so that Lemma~\ref{lem:loc} gives $\bW_\tau\cA_D[1]=\bW_1\cA_D[\tau]$. At the fixed point the couplings do not vary, the gauge field does not vary by Lemma~\ref{lem:rot}, and the relevant sources on which $\cA_D$ depends do not vary, by Lemmas~\ref{lem:hom}, \ref{lem:parity} and~\ref{lem:bulk2} and the homogeneity of the bulk relevant sources, since a term of dimension $p$ contains only bulk sources of dimension at most $p$. Each of these changes multiplies a first variation of $\cA_D$, which is regular by Proposition~\ref{prop:radius}, so that only the metric variations remain. The metric part of $\bW_1$ is the constant rescaling, under which $\cA_D[\tau]$ at constant couplings is invariant. Hence the metric variation of $\cA_D[1]$ vanishes at every background of $\cB_S$, which is connected by the paths $e^{2t\tau}\mathring\gamma$. At $\sigma=1$ only the scalar $\mathcal E_0$ of \eqref{eq:Aregular} contributes, and since the integrand of Lemma~\ref{lem:loc} takes this form up to the divergence of a local covariant vector, with unique scalars, $\cA_D[1]$ is the integral of $\mathcal E_0$ also on $\cB_S$, whose backgrounds are locally backgrounds of $\cB$. At the fixed point the Euler--Lagrange expressions of $\mathcal E_0$, the coefficients of the variation of $\tau$ and of its iterated normal Laplacians on $S^p$, therefore vanish on $\cB_S$, and hence identically, since these backgrounds realise every jet, so that the integral of $\mathcal E_0$ is invariant under compactly supported rescalings on $\cB$. Proposition~\ref{prop:euler}, with $q(q+2)(q+4)\neq0$, then gives $\mathcal E_0=a_E\hat E_p+\hat\nabla_aV^a$ with a constant $a_E$, which is unique since $\int_{S^p}\hat E_p\neq0$ and regular since $\mathcal E_0$ is regular, and the divergence integrates to zero on $S^p$.
\end{proof}

\subsection{Surface}
\label{sec:surfacecurv}

For $p=2$ there are no relevant defect sources at vanishing odd and non-integer sources, and we write $g^I=(h^a,g^\alpha|)$ and $Dg^I$ for its covariant derivative. By Lemma~\ref{lem:loc} and the blocks of section~\ref{sec:blocks} the anomaly on $\cB$ has the form
\begin{equation}
\cA_D[\sigma]=\int\sqrt{\hat\gamma}\Big\{\sigma\Big[e\,\hR+e'J|+\tfrac12\chi_{IJ}\,Dg^I\cdot Dg^J+j_\alpha\Lp g^\alpha+j_\psi\cdot\psi|\Big]+\hat\nabla\sigma\cdot Dg^I\,w_I+u'\Lp\sigma\Big\} \, ,
\label{eq:Aform}
\end{equation}
where $J=R/(2(d-1))$ is the bulk Schouten trace, $\psi|$ are the restricted bulk sources of dimension two and the coefficients are functions of the $g^I$. Terms with $\hat\nabla\cdot Dg$ and $\hat\nabla^2\sigma$ are integrated by parts, there is no gauge-invariant scalar of dimension two built from the field strength, and terms with the Levi-Civita tensor do not occur, since the bare functional is invariant under ${\rm O}(p+1)$.

\begin{proposition}[Curvature counterterms of the surface]
\label{prop:surf}
Assume the premises of Corollary~\ref{cor:cases}(i) for $p=2$, and let $\cX^{\rm fl}_D$ be the density of Hypothesis~\ref{hyp:defect}(a), written covariantly. There are unique pure poles $\mathsf k(g)$ and $\mathsf k'(g)$, vanishing at $h=0$, such that with $\cX_D=\cX^{\rm fl}_D+\mathsf k\,\hR+\mathsf k'J|$ all coefficients of \eqref{eq:Aform} are regular. Hence $\cX_D$ is a density of curvature counterterms.
\end{proposition}

\begin{proof}
We first show that $\chi$, $j_\alpha$ and $j_\psi$ are regular and that the pole part of $w$ is closed. The flat Ward identity \eqref{eq:flatWI} for $\sigma=1$ and for $\sigma=2b\cdot x$ has a finite left-hand side, by Hypothesis~\ref{hyp:defect}(a), Proposition~\ref{prop:flat}, Hypothesis~\ref{hyp:bulk}(a) and Lemma~\ref{lem:rot}. At $h\equiv0$ its right-hand side is the bulk part, and since the bulk density does not depend on $h$ the defect part is finite by itself. In flat space $\hR$, $J|$, $\hat\nabla^2\sigma$ and $\Lp\sigma$ vanish for both choices of $\sigma$, so that the curvature counterterms do not enter. For $\sigma=1$ we find that $\chi$, $j_\alpha$ and $j_\psi$ are regular, since $\Lp g^\alpha$ and $\psi|$ are independent of the jets of $g$ on the plane, and since a finite functional $\int\chi_{IJ}(g)Dg^I\cdot Dg^J$ has a regular $\chi$, as one sees at second order in $t$ for a compactly supported $g$ which equals a constant plus $t\varphi v$ on a neighbourhood of the support of $\varphi$. For $\sigma=2b\cdot x$ the remaining term is $2\int b\cdot Dg^I\,w_I$. Hence $\int b\cdot Dg^I\,{\rm PP}[w_I](g)=0$ for all $g$, and the first variation of this integral shows that the pole part of $w$ is closed.

We now choose $\mathsf k$ and $\mathsf k'$. With $\delta_\sigma(\sqrt{\hat\gamma}\hR)=-2\sqrt{\hat\gamma}\,\hat\nabla^2\sigma$ and $\delta_\sigma(\sqrt{\hat\gamma}J|)=-\sqrt{\hat\gamma}\,(\hat\nabla^2\sigma+\Lp\sigma)$ at $p=2$ the counterterms give
\begin{equation}
e=e_0+\hB_g\cdot\pr\mathsf k \, , \qquad e'=e'_0+\hB_g\cdot\pr\mathsf k' \, , \qquad w_I=w_{0I}+2\pr_I\mathsf k+\pr_I\mathsf k' \, , \qquad u'=u'_0-\mathsf k' \, ,
\label{eq:kcontr}
\end{equation}
with $\hB_g=(\hb,\hB)$ and the index $0$ for the contributions of $\cX^{\rm fl}_D$. We take $\mathsf k'$ equal to the pole part of $u'_0$ and $\mathsf k=-\tfrac12\int_0^1dt\,g^I\,{\rm PP}[w_{0I}+\pr_I\mathsf k'](tg)$, so that $u'$ and $w$ are regular, since a closed one-form is the gradient of this integral. A pure pole with a regular gradient is constant, which gives the uniqueness. At $h\equiv0$ the flat density vanishes, so that $u'_0$ and the components $w_{0\alpha}$ vanish at $h=0$, and so do $\mathsf k'$ and $\mathsf k$ and then $\cA_D$.

It remains to show that $e$ and $e'$ are regular. Let $P_E[\sigma]=\int\sqrt{\hat\gamma}\,\sigma(e_P\hR+e'_PJ|)$ collect the pole parts of $e$ and $e'$. All other coefficients are regular, and $\bW$ has regular coefficients, so that by Lemma~\ref{lem:loc} the pole part of $\bW_\tau P_E[\sigma]-\bW_\sigma P_E[\tau]$ vanishes. We find
\begin{equation}
\bW_\tau P_E[\sigma]-\bW_\sigma P_E[\tau]=-\int\sqrt{\hat\gamma}\,\Big[(2e_P+e'_P)\big(\sigma\hat\nabla^2\tau-\tau\hat\nabla^2\sigma\big)+e'_P\big(\sigma\Lp\tau-\tau\Lp\sigma\big)\Big] \, ,
\end{equation}
since the terms $\sigma\tau$ cancel. At $\tau=1$ the independence of $\Lp\sigma$ gives $e'_P=0$, and then $\int e_P(g)\hat\nabla^2\sigma=0$ for all $\sigma$ and $g$ gives $\pr e_P=0$. Since $\cA_D$ vanishes at $h\equiv0$, $e_P=0$.

Finally, integrating the term with $\hat\nabla\sigma$ by parts and writing the blocks as polynomials in the jets, whose coefficients are polynomials in $d$ or rational functions of $d$ regular at $d=d_c$, we obtain \eqref{eq:Aregular} with regular scalars.
\end{proof}

\subsection{Dimension four}
\label{sec:curv4}

For $p=4$ we construct a density of curvature counterterms under the premises of Theorem~\ref{thm:flat}, and for the theory of cubic scalars a scheme of the bulk source of dimension four in which the bulk relevant sources are homogeneous, under conditions on the bulk bare sources and the bulk zero. We take $d_c=6$, the critical dimension of the theory of cubic scalars, which also covers the free bulk in six dimensions. Then the bulk relevant sources of dimension at most four are the mass source $\sM$ and the source $\mathsf H_i$ of the field $\phi_i$, and the even defect source is the source of $\phi_i|$, of dimension two. Other free bulks with $d_c>6$, such as the defect coupling $h\phi$ at $d_c=10$, have other sectors, which we have not computed. In this subsection $\delta_\sigma$ is the classical Weyl variation at $d=6$, which leaves the couplings and the gauge field unchanged and multiplies each relevant source of dimension $y$ by $1-y\sigma$. The bare functional depends only on distances and is invariant under the reflections along the defect, so that no structure with the Levi-Civita tensor of the defect occurs.

\begin{definition}
\label{def:adm4}
An \emph{admissible functional} is a local functional $A[\sigma]=\int\sqrt{\hat\gamma}\,\big(\sigma|X_0+(\nabla^2\sigma)|X_2+(\nabla^4\sigma)|X_4\big)$, where $X_k$ is a covariant scalar of dimension $4-k$ built from the blocks of section~\ref{sec:blocks}, polynomial in the relevant sources, the field strength and the jets of the couplings, with coefficients which are formal power series in $g^I=(h^a,g^\alpha|)$. It is a classical cocycle if $\delta_\tau A[\sigma]=\delta_\sigma A[\tau]$, and its visible part vanishes if $A[1]$ and $A[x^a]$ vanish in flat space for all smooth compactly supported sources. A \emph{coboundary} is a functional $\delta_\sigma\int\sqrt{\hat\gamma}\,C$ in which each term of $C$ contains $\hP_{ab}$, $J|$, $(\nabla^2J)|$ or a tangential derivative of them.
\end{definition}

Coboundaries are classical cocycles with vanishing visible part. Two further cocycles occur. The first is $\int\sqrt{\hat\gamma}\,\sigma\hat E_4$, since $\delta_\sigma(\sqrt{\hat\gamma}\,\hat E_4)=-16\sqrt{\hat\gamma}\,\hat\nabla_a(T^{ab}\hat\nabla_b\sigma)$ with the divergence-free tensor $T^{ab}=\hat J\hat\gamma^{ab}-\hP^{ab}$. The second, for a coupling $u$, is its image
\begin{equation}
\mathcal T_u=\delta_\sigma\int\sqrt{\hat\gamma}\,u\,\hat E_4=-16\int\sqrt{\hat\gamma}\,\sigma\,T^{ab}\hat\nabla_a\hat\nabla_bu \, .
\label{eq:Tu}
\end{equation}

\begin{proposition}[Reduction to classical cocycles]
\label{prop:reduce4}
Let $p=4$, assume the premises of Theorem~\ref{thm:flat} and Hypothesis~\ref{hyp:defect}(b), with the curvature terms of the even defect source of Theorem~\ref{thm:regW}, and assume that every classical cocycle with vanishing visible part which vanishes at $h=s=0$ is a coboundary. Then there are real pure poles, vanishing at $h=s=0$, for the coefficients of curvature monomials of $\cX_D$ such that the coefficients of $\cA_D[\sigma]$ are regular.
\end{proposition}

The assumption concerns a family of problems, one for each degree in the couplings. We first replace the gauge field $a$ by $\mathfrak t a$ with a real number $\mathfrak t$ and expand in $\mathfrak t$. Since $\delta_\sigma$ leaves the gauge field unchanged, the coefficient of the lowest power $\mathfrak t^m$ of a classical cocycle is a classical cocycle of the abelian problem, in which the components of the gauge field are abelian gauge fields, which enter through their field strengths with total degree $m$, and the couplings and the relevant sources are neutral, and a coboundary of the abelian problem lifts to a coboundary which removes this coefficient (appendix~\ref{app:curv4}). In the abelian problem we filter by the number $k$ of factors with a derivative of a coupling, with the undifferentiated couplings in the coefficients. In the associated graded the coefficients are constants, and by polarisation we obtain frozen sectors of distinguishable defect couplings, restricted bulk couplings with their normal blocks, relevant defect sources, mass sources, sources of the field and abelian field strengths, each appearing once.

\begin{lemma}[Frozen sectors]
\label{lem:frozen4}
Assume the following. (F0) In each frozen sector the cocycles with vanishing visible part are coboundaries, except in the sector without sources, where they are coboundaries plus multiples of $\int\sqrt{\hat\gamma}\,\sigma\hat E_4$, and in the sectors of one coupling, where they are coboundaries plus multiples of $\mathcal T_u$, and these classes are not coboundaries in their sectors. (F1) For one coupling $u$, every cocycle of degree one in $u$, with $u$ also undifferentiated, with vanishing visible part is a coboundary. (F2) The same holds for two couplings $u$ and $v$ of degree one each. Then every classical cocycle with vanishing visible part which vanishes at $h=s=0$ is a coboundary.
\end{lemma}

\begin{lemma}[Computed sectors]
\label{lem:comp4}
At $p=4$ and $d=6$ the statements (F0), (F1) and (F2) hold. Apart from the statement that the classes are not coboundaries in their sectors, which is Lemma~\ref{lem:nontriv4}, this is a computer-assisted result, which uses the reduction of the covariant scalars on $\cB$ to the blocks of appendix~\ref{app:coh}.
\end{lemma}

We prove the proposition and the lemmas in appendix~\ref{app:curv4}. The lemma rests on an exact computation modulo two primes of an upper bound on the cocycles and a lower bound on the coboundaries in the $38$ non-empty frozen sectors and in the sectors of (F1) and (F2), which agree in all of them once the classes, which are not coboundaries by Lemma~\ref{lem:nontriv4}, are added. The same computation at $p=2$ and codimension two gives the Euler class $\int\sqrt{\hat\gamma}\,\sigma\hat J$, the class $\mathcal T_u\propto\int\sqrt{\hat\gamma}\,\sigma\hat\nabla^2u$, and (F1) and (F2), which are the statements $e'_P=0$, $\pr e_P=0$ and the closedness of $w$ in the proof of Proposition~\ref{prop:surf}.

\begin{theorem}[Curvature counterterms of dimension four]
\label{thm:curv4}
Let $p=4$ and $d_c=6$, and assume the premises of Theorem~\ref{thm:flat} and Hypothesis~\ref{hyp:defect}(b). Then there is a density $\cX_D$, the flat density of Hypothesis~\ref{hyp:defect}(a) written covariantly plus curvature monomials with real pure-pole coefficients, which vanish at $h=s=0$, among them a term $\mathfrak a(g^I)\hat E_4$, which is a density of curvature counterterms. The statement uses the computer-assisted Lemma~\ref{lem:comp4}.
\end{theorem}

\begin{proof}
Lemmas~\ref{lem:comp4} and~\ref{lem:frozen4} give the assumption of Proposition~\ref{prop:reduce4}, so that the admissible functional $\cA_D[\sigma]$ has regular coefficients. The change from $(\nabla^2\sigma)|$ and $(\nabla^4\sigma)|$ to $(\Lp\sigma)|$ and $((\Lp)^2\sigma)|$ is triangular, with coefficients polynomial in $d$ and tangential derivatives of $\sigma$, which we integrate by parts, so that \eqref{eq:Aregular} holds with regular scalars.
\end{proof}

For the cubic bulk the premises of Theorem~\ref{thm:flat} which the proof uses are Hypothesis~\ref{hyp:defect}(a) with the gauge field and Hypothesis~\ref{hyp:bulk}(a). We consider bulk bare sources for which, at a zero $g_*$, at constant couplings, $a=0$ and $\sM'=0$, the Weyl variation of the source of the field reads $\delta^{\rm W}_\sigma\mathsf H=-\sigma\mathsf W\mathsf H+F_\sigma$, with the constant matrix $\mathsf W=d-\tfrac12(d-2)-\gamma_\phi(g_*)$, where $\gamma_\phi$ is the anomalous dimension matrix of $\phi$ including the rotation $\xi_*$, and a local scalar $F_\sigma$ of dimension four, linear in $\sigma$ and built from the metric.

\begin{lemma}[Source of the field at a fixed point]
\label{lem:source4}
Let $p=4$, let the bulk be the theory of cubic scalars with bulk bare sources in the divergence scheme for which the Weyl variation of the source of the field has the form above, assume Hypothesis~\ref{hyp:bulk}(a), and assume that $F_\sigma$ has no term of degree zero or one in the bulk couplings at $\sM=0$. Let the coefficient of $\vep$ of the matrix $\tfrac12\vep+\gamma_\phi(g_*)$ be invertible. Then $Y=(\mathsf W-4)^{-1}F_1$, taken at $g_*$, is a local scalar of dimension four whose coefficients are formal power series in $\vep^{1/2}$, it vanishes on the spheres of every radius, and $\mathsf H''=\mathsf H-Y$ varies homogeneously at $g_*$ on $\cB$ and $\cB_S$. Hence the bulk relevant sources of the theory of cubic scalars are homogeneous at $g_*$ for $p=4$.
\end{lemma}

\begin{proof}
At the zero only the metric varies, by Lemmas~\ref{lem:rot} and~\ref{lem:bulk2}, and the commutation of two Weyl variations at $\mathsf H=0$ gives $(\delta_\tau+\tau\mathsf W)F_\sigma=(\delta_\sigma+\sigma\mathsf W)F_\tau$. At $\tau=1$ we use $\delta_1F_\sigma=-4F_\sigma$, by dimension, and obtain $(\mathsf W-4)F_\sigma=(\delta_\sigma+\sigma\mathsf W)F_1$, so that $F_\sigma=(\delta_\sigma+\sigma\mathsf W)Y$ and $\delta^{\rm W}_\sigma\mathsf H''=-\sigma\mathsf W\mathsf H''$. On the unit sphere $F_1$ is the flow of the source at constant couplings, which vanishes at the zero in the divergence scheme, and by dimension it vanishes on all spheres. The function $F_1$ is regular, it is odd under $\phi\to-\phi$ together with the sign change of the bulk couplings and of $\mathsf H$, and by assumption it starts at degree three, so that $F_1(g_*)={\rm O}(\vep^{3/2})$. Since $\mathsf W-4=-(\tfrac12\vep+\gamma_\phi(g_*))$, the condition on the coefficient of $\vep$ gives $Y={\rm O}(\vep^{1/2})$.
\end{proof}

The assumption on the degree holds for bulk bare sources whose bare source of the field has no curvature terms of degree zero and one in the bulk couplings at $\sM=0$. At one loop $\gamma_\phi=\tfrac1{12}\lambda\lambda^{\rm T}$ in units of $(4\pi)^3$~\cite[eq.~(2.3)]{Osborn:2017ucf}, with $(\lambda\lambda^{\rm T})_{ij}=\lambda_{ikl}\lambda_{jkl}$, which is positive semidefinite for real couplings, so that the condition holds at every real zero, with a coefficient at least $\tfrac12$. At the Lee--Yang zero of one field $\gamma_\phi=-\tfrac1{18}\vep$, and the coefficient is $\tfrac49$. The condition fails only if the dimension of $\phi$ is $d-4$ at leading order. In the free bulk the bulk relevant sources are homogeneous by the vanishing part of Hypothesis~\ref{hyp:bulk}(a), since there are no bulk couplings.

\subsection{Dimension six}
\label{sec:curv6}

For $p=6$ the bulk is free, since the interacting bulks of the setting have $d_c\leq6$ (section~\ref{sec:defectclass}). With a marginal monomial $h\phi^\ell$ on the defect we have $\ell(d_c-2)=12$, which leaves the defect $h_{ij}\phi_i\phi_j$ at $d_c=8$, with $q_c=2$, and the Gaussian defect $h_i\phi_i$ at $d_c=14$, with $q_c=8$. The free bulk at $d_c=10$, with $q_c=4$ and $\Dp=4=p-2$, has no marginal monomial on the defect, and its only marginal vertex is the normal Laplacian $h_L\cdot\Lp\phi|$ of Proposition~\ref{prop:class}(i). By Proposition~\ref{prop:normal} this vertex equals the vertex of $\phi|$ with a shifted source, together with a term which is linear in the source of the bulk field and does not contain the field, so that at $d_c=10$ the theorem concerns the defect of the even defect source of $\phi_i|$ alone, without defect couplings. This defect has the structure of the case $p=4$, $d_c=6$ of section~\ref{sec:curv4}, with an even defect source of dimension two and a source of the field of dimension $p$, but without bulk and defect couplings. For $d_c=8$ the relevant scalar operators on the plane, $\phi_i|$ and $\Lp\phi_i|$, have sources of the odd dimensions three and one, and for $d_c=14$ there is no relevant scalar operator on the plane, so that at vanishing odd sources there is no relevant defect source. For $d_c=10$ the operator $\phi_i|$ has dimension four, and its source $s_i$ has the even dimension two and no lower source. The source of the bulk field has the odd dimension five at $d_c=8$, the dimension eight at $d_c=14$ and the even dimension six at $d_c=10$, where we write it $\mathsf H_i$ as at $p=4$. The bulk relevant sources which enter a term of dimension six are the mass source $\sM$, of dimension two, and at $d_c=10$ the source $\mathsf H$, which enters only through its restriction to the plane. The background gauge field $a_\mu$ of the rotations of the $N$ fields enters through its field strength. In this subsection $\delta_\sigma$ is the classical Weyl variation at $d=d_c$, which leaves the couplings and the gauge field unchanged and multiplies $\sM$ and $s$ by $1-2\sigma$ and $\mathsf H$ by $1-6\sigma$. As at $p=4$ no structure with the Levi-Civita tensor of the defect occurs.

We write a background of $\cB$ as $e^{2\omega}\delta$ with $\omega=f_0+\rho f_1+\tfrac12\rho^2f_2+\tfrac16\rho^3f_3+{\rm O}(\rho^4)$ and $\rho=|x_\perp|^2$, and a conformal factor of the class as $\sigma=\sigma_0+\rho\sigma_1+\tfrac12\rho^2\sigma_2+\tfrac16\rho^3\sigma_3+{\rm O}(\rho^4)$. The field strength of a gauge field of the class has the tangential components $F_{ab}$, the mixed components $F_{ia}=-x_i\mathfrak g_a$ and vanishing normal components, and its normal divergence $\mathfrak f_a=(\nabla^iF_{ia})|$ is the block of dimension three of section~\ref{sec:blocks}.

\begin{definition}
\label{def:adm6}
At $p=6$ an admissible functional is a local functional
\begin{equation}
A[\sigma]=\int\sqrt{\hat\gamma}\,\big(\sigma|X_0+(\nabla^2\sigma)|X_2+(\nabla^4\sigma)|X_4+(\nabla^6\sigma)|X_6\big)\, ,
\label{eq:adm6}
\end{equation}
where $X_k$ is a covariant scalar of dimension $6-k$ built from the blocks of section~\ref{sec:blocks}, polynomial in the relevant sources $s$, $\sM$ and $\mathsf H$, the field strength and the jets of the couplings, with coefficients which are formal power series in $h$. Classical cocycles, the visible part and coboundaries are defined as in Definition~\ref{def:adm4}, where the terms of a counterterm $C$ contain $\hP_{ab}$, $J|$, $(\nabla^2J)|$, $(\nabla^4J)|$ or a tangential derivative of them.
\end{definition}

The representation \eqref{eq:adm6} is unique when $q(q+2)(q+4)\neq0$, since $(\nabla^{2k}\sigma)|$ contains $\sigma_k$ with the coefficient $2^k\prod_{j<k}(q+2j)\,e^{-2kf_0}$ and no $\sigma_l$ with $l>k$. At $q=q_c$ this holds for the three defects. Two cocycles occur besides the coboundaries. The Euler density of the defect metric, $\hat E_6=48(\hat J^3-3\hat J\hP_{ab}\hP^{ab}+2\hP_a{}^b\hP_b{}^c\hP_c{}^a)$, satisfies
\begin{equation}
\delta_\sigma\big(\sqrt{\hat\gamma}\,\hat E_6\big)=-288\sqrt{\hat\gamma}\,\hat\nabla_a\big(T_2^{ab}\hat\nabla_b\sigma\big)\, , \qquad T_2^{ab}=\tfrac12\big(\hat J^2-\hP_{cd}\hP^{cd}\big)\hat\gamma^{ab}-\hat J\hP^{ab}+\hP^{ac}\hP_c{}^b\, ,
\label{eq:E6var}
\end{equation}
with the second Newton tensor $T_2^{ab}$ of $\hP$, which is divergence free on $\cB$, so that $\int\sqrt{\hat\gamma}\,\sigma\hat E_6$ is a cocycle. For a coupling $u$ the second is
\begin{equation}
\mathcal T^{(6)}_u=\delta_\sigma\int\sqrt{\hat\gamma}\,u\,\hat E_6=-288\int\sqrt{\hat\gamma}\,\sigma\,T_2^{ab}\hat\nabla_a\hat\nabla_bu \, .
\label{eq:Tu6}
\end{equation}

To show \eqref{eq:E6var} we note that $\hat E_6=288\,\mathfrak s_3(\hP)$, with the elementary symmetric functions $\mathfrak s_k$ of the eigenvalues of $\hP^a{}_b$. Under $\delta_\sigma$ the induced metric changes by $2\sigma|\hat\gamma_{ab}$, so that $\delta_\sigma\hP^a{}_b=-2\sigma\hP^a{}_b-\hat\nabla^a\hat\nabla_b\sigma$, and $\pr\mathfrak s_3/\pr\hP^a{}_b=T_2{}^b{}_a$ with $T_2{}^b{}_a\hP^a{}_b=3\mathfrak s_3$. Hence $\delta_\sigma\mathfrak s_3=-6\sigma\mathfrak s_3-T_2^{ab}\hat\nabla_a\hat\nabla_b\sigma$, and with $\delta_\sigma\sqrt{\hat\gamma}=6\sigma\sqrt{\hat\gamma}$ the factor $\sigma\mathfrak s_3$ cancels. From $\hat\nabla_a\hP^a{}_b=\pr_b\hat J$ we find $\hat\nabla_aT_2^{ab}=\hP_{ac}(\hat\nabla^a\hP^{cb}-\hat\nabla^b\hP^{ca})$, which vanishes since the Cotton tensor of the conformally flat metric $\hat\gamma$ vanishes. This gives \eqref{eq:E6var}, and two integrations by parts give the second form of \eqref{eq:Tu6}.

The reduction of the next lemma removes the normal jets of the conformal factor. We call \emph{slice scalars} the restrictions
\begin{equation}
\mathfrak n_2=J|-\hat J\, , \qquad \mathfrak n_4=(\nabla^2J)|\, , \qquad \mathfrak n_6=(\nabla^4J)|\, ,
\label{eq:chi}
\end{equation}
and we call \emph{slice} the set of backgrounds of $\cB$ on which $\mathfrak n_2=\mathfrak n_4=\mathfrak n_6=0$. Flat space lies on the slice. A functional on the slice is a functional of $f_0$, of $\sigma|$ and of the sources. We call \emph{slice problem} of a frozen sector the classical cohomology of the functionals $\int\sqrt{\hat\gamma}\,\sigma|E$, with covariant scalars $E$ of the blocks evaluated on the slice. Its visible part is defined as before, and its coboundaries are the functionals $\delta_\sigma\int\sqrt{\hat\gamma}\,C$ in which each term of $C$ contains $\hP_{ab}$ or its tangential derivatives.

\begin{lemma}[Reduction to the defect metric]
\label{lem:slice}
Let $p=6$ and $q(q+2)(q+4)\neq0$, and fix a frozen sector or a sector of (F1) or (F2) of Lemma~\ref{lem:frozen6}. (i) For every background $\gamma$ of $\cB$ there is a function $\nu$ of the class with $\nu=\rho n_1+\tfrac12\rho^2n_2+\tfrac16\rho^3n_3+{\rm O}(\rho^4)$, whose jets at the plane up to order six are unique, such that $e^{-2\nu}\gamma$ lies on the slice, and the restrictions $(\nabla^{2k}\nu)|$ are polynomials in $\mathfrak n_2$, $\mathfrak n_4$, $\mathfrak n_6$, their tangential covariant derivatives and the blocks of $\gamma$, each term of which contains a slice scalar. (ii) Every classical cocycle $A$ of the sector is $A=\delta_\sigma\int\sqrt{\hat\gamma}\,K+A_S$. Here $K$ is a local covariant scalar each of whose terms contains a slice scalar or a tangential derivative of one, and its coefficients are linear combinations of those of $A$ with rational numbers. The functional $A_S$ is a classical cocycle which depends on $\sigma$ only through $\sigma|$ and on the background only through $f_0$ and the sources. It agrees with $A$ on the slice for conformal factors tangent to it, and its visible part is that of $A$. (iii) $A$ is a coboundary if and only if its restriction to the slice is a coboundary of the slice problem. Hence the classical cocycles with vanishing visible part modulo coboundaries of the sector and of its slice problem are isomorphic.
\end{lemma}

The relevant sources multiplied by their weights are unchanged by $\delta_\sigma$, so that the lemma does not remove the normal jets of the relevant sources: the blocks $(\nabla^{2k}\sM)|$ and the normal blocks of the gauge field remain blocks of the slice problem, evaluated on the slice. In the sectors with couplings only, the slice problem is the classical cohomology of the conformally flat metric $e^{2f_0}\delta$ on $\mathbb R^6$ with $f_0$ and the couplings of compact support, since $\hat\gamma=e^{2f_0}\delta$ and $\delta_\sigma$ shifts $f_0$ by $\sigma|$.

\begin{proposition}[Reduction to classical cocycles at dimension six]
\label{prop:reduce6}
Let $p=6$, let the bulk be free, assume the premises of Theorem~\ref{thm:flat} and Hypothesis~\ref{hyp:defect}(b), at $d_c=10$ with the curvature terms of the even defect source of Theorem~\ref{thm:regW}, and assume that every classical cocycle with vanishing visible part which vanishes at $h=s=0$ is a coboundary. Then there are real pure poles, vanishing at $h=s=0$, for the coefficients of curvature monomials of $\cX_D$ such that the coefficients of $\cA_D[\sigma]$ are regular. If the assumption holds for the cocycles at $a=0$, the same conclusion holds for the coefficients of $\cA_D$ at $a=0$.
\end{proposition}

At $p=6$ the free bulk has no bulk couplings, so that after the expansion in $\mathfrak t$ we filter the abelian problem only by the number $k$ of factors with a derivative of a defect coupling. The frozen sectors consist of $k$ distinguishable differentiated defect couplings, $l$ mass sources, $m$ abelian field strengths and, at $d_c=10$, $n$ even defect sources, each appearing once, with $k+2l+2m+2n\leq6$, and at $d_c=10$ the sector of $\mathsf H$ alone. At $d_c=8$ and $d_c=14$ there are $29$ such sectors with a non-vanishing contraction, seven with couplings only, nine with mass sources and no field strength and thirteen with field strengths. At $d_c=10$ there are in addition eighteen sectors with the even defect source, four of them with field strengths, and the sector of $\mathsf H$, $48$ in all. The defect at $d_c=10$ has no defect coupling, so that only the sectors with $k=0$ occur for it. The sectors with $k\geq1$ at $d_c=10$ belong to the larger algebra with a differentiated coupling of dimension zero, in which we computed.

\begin{lemma}[Frozen sectors at dimension six]
\label{lem:frozen6}
Assume the following. (F0) In each frozen sector the cocycles with vanishing visible part are coboundaries, except in the sector without sources, where they are coboundaries plus multiples of $\int\sqrt{\hat\gamma}\,\sigma\hat E_6$, and in the sector of one coupling, where they are coboundaries plus multiples of $\mathcal T^{(6)}_u$, and these classes are not coboundaries in their sectors. (F1) For one coupling $u$, every cocycle of degree one in $u$, with $u$ also undifferentiated, with vanishing visible part is a coboundary. (F2) The same holds for two couplings $u$ and $v$ of degree one each. Then every classical cocycle with vanishing visible part which vanishes at $h=s=0$ is a coboundary, and the same holds at $a=0$ if (F0) is assumed only in the sectors without field strength.
\end{lemma}

\begin{lemma}[Computed sectors at dimension six]
\label{lem:comp6}
At $p=6$, for $d_c=8$, $d_c=10$ and $d_c=14$, the statements (F0), (F1) and (F2) hold. Apart from the statement that the classes are not coboundaries in their sectors, which is Lemma~\ref{lem:nontriv6}, this is a computer-assisted result. In the sectors with couplings only and in those of (F1) and (F2) it rests on Lemma~\ref{lem:slice} and a computation of the slice problem. In the sectors with relevant sources and without field strength it rests on a computation in the full sector, and in the sectors with field strengths on Lemma~\ref{lem:slice} and a computation of the slice problem.
\end{lemma}

We prove the lemmas and the proposition in appendix~\ref{app:curv4}.

\begin{theorem}[Curvature counterterms of dimension six]
\label{thm:curv6}
Let $p=6$, let the bulk be free with $N$ fields and the defect $h_{ij}\phi_i\phi_j$ at $d_c=8$, the defect $s_i\phi_i|$ of the even defect source alone at $d_c=10$ or $h_i\phi_i$ at $d_c=14$, and assume the premises of Theorem~\ref{thm:flat} and Hypothesis~\ref{hyp:defect}(b), at $d_c=10$ with the curvature terms of the even defect source of Theorem~\ref{thm:regW}. (i) There is a density $\cX_D$, the flat density of Hypothesis~\ref{hyp:defect}(a) written covariantly plus curvature monomials without the field strength, with real pure-pole coefficients, which vanish at $h=s=0$, among them a term $\mathfrak a(h)\hat E_6$, which is a density of curvature counterterms at vanishing gauge field. At $d_c=10$ there is no defect coupling, and $\mathfrak a=0$. (ii) Adding curvature monomials which contain the field strength, with real pure-pole coefficients, which vanish at $h=s=0$, gives a density of curvature counterterms. Part (i) uses the computer-assisted parts of Lemma~\ref{lem:comp6} in the sectors without field strength, and part (ii) all of them. For $N=1$ there is no gauge field and the two parts coincide.
\end{theorem}

\begin{proof}
Lemmas~\ref{lem:comp6} and~\ref{lem:frozen6} give the assumption of Proposition~\ref{prop:reduce6}, for part (i) at $a=0$, where the sectors with field strengths do not enter. The admissible functional $\cA_D[\sigma]$ then has regular coefficients. The change from $(\nabla^{2k}\sigma)|$ to $((\Lp)^k\sigma)|$, $k\leq3$, is triangular, with coefficients polynomial in $d$ and tangential derivatives of $\sigma$, which we integrate by parts, so that \eqref{eq:Aregular} holds with regular scalars.
\end{proof}

\begin{corollary}[Normal Laplacian at $d_c=10$]
\label{cor:normal10}
Let $p=6$, let the bulk be free with $N$ fields at $d_c=10$, with vanishing background gauge field for $N\geq2$, and let the defect carry the vertices $h_L\cdot\Lp\phi|$ and $s\cdot\phi|$. We take its functional on the backgrounds of $\cB$ and on the spheres to be the functional of the defect $s_i\phi_i|$ of Theorem~\ref{thm:curv6} at the source
\begin{equation}
s'=s+Dh_L \, , \qquad D=-\hat\nabla^2+\xi R|+\sM| \, ,
\label{eq:sprime}
\end{equation}
and with the additional term $\int d^px\sqrt{\hat\gamma}\,h_{L,0}\cdot V'(0)|$ in the action. Here $V'(0)$ is the part of the derivative of the bare potential which does not contain the field. In the free bulk it is the bare source of the bulk field $\mathsf H$, with the sign with which this source enters the potential. The additional term does not depend on the field, it vanishes at $\mathsf H=0$, and it is invariant under the Weyl rescalings, since the weights $\tfrac12\vep$ of $h_{L,0}$ and $6-\tfrac12\vep$ of the bare source of the bulk field add up to $p$. On the unit sphere this functional equals, graph by graph, the functional with the vertices $h_{L,0}\cdot\Lp\phi|$ and $s_0\cdot\phi|$, with $h_{L,0}=\mu^{\vep/2}h_L$ and $s_0=\mu^{\vep/2}s$, by Proposition~\ref{prop:normal}, since the bare mass source of the free bulk is $\sM$ under the vanishing part of Hypothesis~\ref{hyp:bulk}(a). We assume the premises of Theorem~\ref{thm:curv6} for the defect $s_i\phi_i|$. (i) The bare source $h_{L,0}$ is not renormalised and $\hb_L=-\tfrac12\vep h_L$. The effective bare source $\mu^{\vep/2}s'$ of $\phi|$ changes by its weight when $s$ varies by $\bW_\sigma s=-(2+\tfrac12\vep)\sigma s+q\hat\nabla_a(h_L\hat\nabla^a\sigma)+\tfrac12(d-2)h_L(\Lp\sigma)|$. (ii) The pole part of the density $\cX_D$ of Theorem~\ref{thm:curv6}(i) at $d_c=10$, evaluated at $s'$ and expanded in the jets of $s$, $h_L$, $\sM$ and the curvature, is a density of curvature counterterms at vanishing gauge field. (iii) In flat space at constant $h_L$, $\sM=0$ and $\mathsf H=0$ the functional does not depend on $h_L$. In the defect divergence scheme of Lemma~\ref{lem:scheme} the new source on the unit sphere at $\sM=0$ and $\mathsf H=0$ is $s'$. Hence $\cW_F$, $\Lambda$ and $m$ do not depend on $h_L$, and the potential and the inner product of \eqref{eq:main} are $\Pi'=0$ and $G'=0$.
\end{corollary}

\begin{proof}
We note that the bare source $h_{L,0}$ enters only through $s'$ and that the defect $s_i\phi_i|$ has no couplings, so that $h_{L,0}$ receives no counterterm. Hence $h_{L,0}=\mu^{\vep/2}h_L$, and Lemma~\ref{lem:vecfield} gives $\hb_L=-\tfrac12\vep h_L$. (i) The source of the defect $s_i\phi_i|$ has no inhomogeneous variation, since its bare form has $\bar Z=1$ and no covariant ${\rm O}(N)$ vector of dimension two is built from $\sM|$, the curvature and the field strength. We write $w=\tfrac12\vep=p-\tfrac12d-1$ for the weight of $h_{L,0}$ and rescale the metric of a background of $\cB$ by $e^{2\sigma}$. From the variations of the Laplacian of the defect metric, of the scalar curvature and of $\sM$, and from $(\nabla^2\sigma)|=\hat\nabla^2\sigma+(\Lp\sigma)|$ on the totally geodesic plane, we find
\begin{equation}
\delta_\sigma(Dh_L)=-(2+w)\sigma\,Dh_L-q\hat\nabla_a\big(h_L\hat\nabla^a\sigma\big)-\tfrac12(d-2)\,h_L(\Lp\sigma)| \, ,
\label{eq:Dvar}
\end{equation}
where $2+w$ is the weight of the bare source of $\phi|$. Hence $s=s'-Dh_L$ varies as stated when $s'$ varies as the source of the defect $s_i\phi_i|$. (ii) With these variations $\bW_\sigma$ acts on $W_D$ as on the functional of the defect $s_i\phi_i|$ at $s'$, and the anomaly is that of this defect at $s'$, since the additional term of the action is invariant. By Theorem~\ref{thm:curv6}(i) its scalars $\mathcal E_k$ are polynomials with regular coefficients in the jets of $s'$, hence in those of $s$, $h_L$, $\sM$ and the curvature. The density $\cX_D$ at $s'$ vanishes at $h_L=s=0$, and since $\xi$ is regular at $d=d_c$ it differs from its pole part by a local density with regular coefficients, whose Weyl variation is local with regular coefficients, so that the pole part gives the same regular scalars $\mathcal E_k$ up to regular terms. (iii) In flat space we have $\xi R|=0$ and hence $s'=s$ at constant $h_L$ and $\sM=0$, and the additional term vanishes at $\mathsf H=0$. On the unit sphere at constant $h_L$ and $\sM=0$ we obtain from \eqref{eq:Dvar} the flows $\kh=q\big(p+\tfrac12(d-2)\big)h_L$ and $\kc=0$ and the one-form $\lh=qp$. With $\hb_L=-wh_L$ and $\Ups=-w$ we find $O=p-2-\vep$ on constant one-forms, which equals $q$ at $d=2p-2-\vep$. Lemma~\ref{lem:scheme} then gives $u=-p$ and $u_0=-\tfrac14d(d-2)h_L$. Since $\xi R|=\tfrac14d(d-2)$ on the unit sphere, we obtain $Y=\hat\nabla^2h_L-\xi R|\,h_L$ and $s_{\rm new}=s+Dh_L=s'$. The functional at $s_{\rm new}$ is therefore that of the defect $s_i\phi_i|$ at the source $s_{\rm new}$, which does not depend on $h_L$. We find $\cW_F=0$, $\Lambda$ vanishes in the directions of $h_L$, and $m$ is the one-point function of $\phi|$ on $S^p$ in the free massless bulk, which vanishes. Then \eqref{eq:PiG} and \eqref{eq:main} give $\Pi'=0$ and $G'=0$.
\end{proof}

We note that the operator $\Lp\phi_i|$ is not a primary of the free defect theory, since at separated points on the plane it equals the descendant $-\hat\nabla^2\phi_i|$. Its two-point function at separated points is $1920\,C_\phi\delta_{ij}|x|^{-12}$ at $\vep=0$, while its integral against constant sources vanishes. Property~\ref{c:twopt} therefore does not hold for $h_L$, since no change of basis makes $\Lp\phi_i|$ a marginal primary, and for this defect we use the corollary in place of Corollary~\ref{cor:flat}. We do not count $h_L$ among the coordinates of the gradient formula, and in the defect divergence scheme the inner product vanishes in its directions. For $N\geq2$ at nonzero background gauge field the vertex is $h_L\cdot(D_\perp^2\phi)|$, and Proposition~\ref{prop:normal} does not cover its reduction to \eqref{eq:sprime} with the gauge-covariant tangential Laplacian. If we assume this reduction, Theorem~\ref{thm:curv6}(ii) adds the curvature monomials with the field strength to the density of part (ii) of the corollary.

For the Gaussian defect $h_i\phi_i$ at $d_c=14$ the defect functional is quadratic in $h$ and its vector field is linear in $h$, so that its only zero is $h_*=0$. There the theorem gives the curvature counterterms along the whole flow, while the statement of Theorem~\ref{thm:euler}(ii) at the zero is the value of the trivial defect. At $d_c=10$ the defect of the theorem has no couplings, and the source $h_L$ of the normal Laplacian enters only through the source $s'$ of Corollary~\ref{cor:normal10}, with the vector field $-\tfrac12\vep h_L$, whose only zero is $h_L=0$. The fixed-point statement has content for the defect $h_{ij}\phi_i\phi_j$ at $d_c=8$.

\subsection{Fixed-point value of the potential}
\label{sec:potentialfix}

\begin{theorem}[Potential at a fixed point]
\label{thm:euler}
Let $h_*$ be as in Proposition~\ref{prop:radius}, and for $p\geq3$ let the even sources be in the scheme of Lemma~\ref{lem:hom}, which agrees with that of Theorem~\ref{thm:main} on the spheres. (i) For $p=2$, under the premises of Corollary~\ref{cor:cases}(i),
\begin{equation}
r\pr_r\log\vev{D}\big|_{h_*}=\frac b3 \, , \qquad \Pi'(h_*)=4\,a_E=\frac b{6\pi} \, .
\label{eq:Pip2}
\end{equation}
(ii) For $p=4$ and $d_c=6$, under the premises of Theorem~\ref{thm:flat}, Hypothesis~\ref{hyp:defect}(b) and, for the theory of cubic scalars, those of Lemma~\ref{lem:source4}, and for $p=6$ under the premises of Theorem~\ref{thm:curv6}, in both cases with the curvature terms of the even defect sources of Theorem~\ref{thm:regW},
\begin{equation}
\Pi'(h_*)=p\,p!\,a_E=\frac{4p\,\varsigma_pa_p}{V_p} \, ,
\label{eq:Pip46}
\end{equation}
that is $\Pi'(h_*)=96a_E=-6a/\pi^2$ for $p=4$ and $\Pi'(h_*)=4320a_E=45a_6/(2\pi^3)$ for $p=6$. For $p=4$ the statement uses the computer-assisted Lemma~\ref{lem:comp4}, and for $p=6$ the computer-assisted parts of Proposition~\ref{prop:euler} and of Lemma~\ref{lem:comp6} in the sectors without field strength. (iii) For odd $p$, under the premises of Theorem~\ref{thm:flat} and, for $p\geq3$, Hypothesis~\ref{hyp:defect}(b), $\Pi'(h_*)=(p/V_p)\log\vev{D}$ on the unit sphere, and $\vev{D}$ does not depend on the radius at the fixed point.
\end{theorem}

\begin{proof}
At $p=2$ part (b) of Hypothesis~\ref{hyp:defect} is empty at vanishing odd sources, so that the premises of Corollary~\ref{cor:cases}(i) are those of Theorem~\ref{thm:flat}. For $p=2$ Proposition~\ref{prop:surf} gives a density of curvature counterterms, the condition of Definition~\ref{def:homsrc} is empty and there are no even defect sources. For $p=4$ Theorem~\ref{thm:curv4} gives a density of curvature counterterms, and for $p=6$ Theorem~\ref{thm:curv6}(i) gives one at vanishing gauge field, which suffices in the free bulk by the remark after Definition~\ref{def:curvct}. For $p=4$ Lemma~\ref{lem:source4} gives the homogeneity of the bulk relevant sources for the cubic bulk, since $\mathsf H$ is its only bulk source of dimension four, while for the free bulk, and hence for every bulk at $p=6$, since an interacting bulk has $d_c\leq6$, it holds by the vanishing part of Hypothesis~\ref{hyp:bulk}(a). For even $p$, Proposition~\ref{prop:radius} gives $W^\sharp_D(h_*)=\cA_D[1](h_*)$ and Proposition~\ref{prop:eulerfix} gives $\cA_D[1](h_*)=a_E\,p!\,V_p$. For $p=2$ the integrand at the fixed point is $e\hR+e'J|=(2e+e')\hat J+qe'P_\perp$, with $\hat J=\tfrac12\hR$ and $J|=\hat J+qP_\perp$, so that $e'(h_*)=0$ by the proof of Proposition~\ref{prop:euler} for $p=2$, $a_E=e(h_*)$, and \eqref{eq:convE} gives $b=24\pi a_E$. Theorem~\ref{thm:main} gives $\Pi'(h_*)=p\,W^\sharp_D(h_*)/V_p$, where by Lemma~\ref{lem:ident} the functional of Definition~\ref{def:FD} is that of Definition~\ref{def:bare}, since the bare defect quantities vanish at $h=s=0$, for $p=4,6$ by Hypothesis~\ref{hyp:defect}(b) with the curvature terms of Theorem~\ref{thm:regW} and for $p=2$ since there are no relevant defect sources and $L_h(0,g|)=0$ by the bare form, and $\varsigma_p4a_p=a_E\,p!\,V_p$ gives the second form of \eqref{eq:Pip46}. For odd $p$, on the unit sphere at constant couplings and $a=0$, the part of $\cX_D$ without the Levi-Civita tensor vanishes by the count in the proof of Lemma~\ref{lem:reflection}(ii), and the part with it needs derivatives of the couplings or the gauge field and vanishes as well. Hence $\cX_D=0$ there, so that $F_D=W^\flat_D=W_D$ by Definition~\ref{def:FD}, which is $\log\vev{D}$, since the reference bare defect sources vanish, for $p=1$ by the bare form and for $p\geq3$ by Hypothesis~\ref{hyp:defect}(b), and Theorem~\ref{thm:main} gives the value. Its radius derivative is $W^\sharp_D(h_*)$ by Definition~\ref{def:bare}, which vanishes since $\cX_D=0$, by the argument of Proposition~\ref{prop:radius} with Proposition~\ref{prop:fin} in place of Lemma~\ref{lem:finB}.
\end{proof}

The proof applies to every even $p$ for which the classification of Proposition~\ref{prop:euler} and the homogeneous scheme of the even sources hold. For odd $p$ the value is $(p/V_p)\,\tilde D/\sin(\tfrac{\pi p}2)$ with the defect free energy $\tilde D=\sin(\tfrac{\pi p}2)\log\vev{D}$ of~\cite{Kobayashi:2018lil}. For $p=1$ it is $s_{\rm D}/(2\pi)$ with the defect entropy $s_{\rm D}=\log\vev{D}$ of~\cite{Cuomo:2021rkm} at the fixed point, at zeros of the form of Proposition~\ref{prop:radius}. The zero $h_*$ of the line $h_i\phi_i$ in $\phi^4$ theory does not vanish with $\vep$ and is not of this form, and Corollary~\ref{cor:linezero} gives the same value there by the polynomiality of Lemma~\ref{lem:polyh}.

\begin{corollary}[Value at a perturbative fixed point]
\label{cor:LO}
Assume the premises of Theorem~\ref{thm:flat}, let $\hb^a=-\vep k^a{}_bh^b+\tfrac12\mathsf B^a{}_{bc}h^bh^c+{\rm O}(h^3)$ at $g_*$, where the matrix $\vep k$ of the linear term contains the bulk couplings at $g_*$ besides the weights, and let $h_*={\rm O}(\vep)$ be a zero. Then $\Pi'(h_*)=-\tfrac16\varpi_p\vep\,h_*^ac_{ab}(0)k^b{}_ch_*^c$ up to terms of order $\vep^{3+1/\mathsf m}$, with $\mathsf m$ of Hypothesis~\ref{hyp:bulk}(b). Under the premises of Theorem~\ref{thm:euler} this gives $b=-\pi^2\vep\,h_*c(0)kh_*$, $a=-\tfrac{\pi^4}{144}\vep\,h_*c(0)kh_*$ and $a_6=-\tfrac{\pi^6}{4320}\vep\,h_*c(0)kh_*$, up to terms of order $\vep^{3+1/\mathsf m}$. The values of $a$ and $a_6$ use the computer-assisted parts of Theorem~\ref{thm:euler}(ii).
\end{corollary}

\begin{proof}
We integrate $\pr_a\Pi'=G'_{ab}\hb^b$ along the line from $h=0$, where $\Pi'(0)=0$ since $F_D$ vanishes at $h=s=0$ by \eqref{eq:FD} and $\hb$ and $\vk$ vanish there, with $G'=\varpi_pc(0)+{\rm O}(h,\vep)$ by Corollary~\ref{cor:flat}. This gives $\varpi_p(-\tfrac12\vep h_*ckh_*+\tfrac16h_*c\mathsf B(h_*,h_*))$, and $\mathsf B(h_*,h_*)=2\vep kh_*$ at the zero. The corrections of $G'$ and of $\hb$ are of relative order $\vep^{1/\mathsf m}$, and since $h_*={\rm O}(\vep)$ they change the result by terms of order $\vep^{3+1/\mathsf m}$. The Euler coefficients follow from \eqref{eq:Pip2}, \eqref{eq:Pip46} and $\varpi_2=\pi$, $\varpi_4=-\tfrac{\pi^2}4$, $\varpi_6=\tfrac{\pi^3}{32}$.
\end{proof}

The matrix $\vep k$ is the linearisation of $-\hb$ at $h=0$ and $g_*$, so that its eigenvalues are $p-\Dh$ with the dimensions $\Dh$ of the defect operators at the trivial defect. In the theory of cubic scalars $g_*^2$ is of order $\vep$, and the bulk contributes to $\vep k$ at the order of the weight. For $c=k=1$ and one coupling the value of $b$ is that of Shachar, Sinha and Smolkin~\cite{Shachar:2022fqk}. Hence for positive $c(0)$, with respect to which $k$ is self-adjoint at leading order by Proposition~\ref{prop:ngzero}(i) at $h=0$, and for weakly relevant couplings, where $k$ has positive eigenvalues, near the trivial defect, the quantity $\varsigma_p\Pi'$ at a fixed point reached by weakly relevant couplings lies below its value zero at $h=0$ at leading order, and so do $b$, $a$, $a_6$ and, for odd $p$, $\tilde D$. The signs of these leading terms agree with the inequalities which~\cite{Jensen:2015swa,Wang:2021mdq,Kobayashi:2018lil} prove or conjecture for unitary theories in integer dimension. Away from the fixed points $\Pi'$ depends on the scheme, through the shift $\vk\cdot m$, and it is not the defect free energy.

At $p=4$ we compare with the defect $a$-theorem of Wang~\cite{Wang:2021mdq}, which states $a_{\rm UV}>a_{\rm IR}$ for unitary flows between unitary defects of dimension four. With $\tilde a=-\tfrac{\pi^2}6\Pi'$, which equals $a$ at the zeros by \eqref{eq:Pip46}, the gradient formula reads $\pr_a\tilde a=-\tfrac{\pi^2}6G'_{ab}\hb^b$, and with $\varpi_4=-\tfrac{\pi^2}4$ we find $\hb\cdot\pr\tilde a=\tfrac{\pi^4}{24}\hb\,c(0)\hb$ at leading nonzero order, which is positive for positive $c(0)$ wherever $\hb$ does not vanish. The sign of a series in $\vep$ is that of its leading nonzero term (section~\ref{sec:defect}). Thus $\tilde a$ decreases towards the infrared, in agreement with the direction of the theorem, and it has the properties of the function which~\cite[sec.~2]{Wang:2021mdq} conjectures, with the flows as its gradient lines, as in the strongest form mentioned there. The formula gives three further statements at a zero, as formal power series. The function $\tilde a$ is stationary there, its Hessian is
\begin{equation}
\pr_a\pr_b\tilde a(h_*)=-\frac{\pi^2}6\,G'_{ac}(h_*)\,\pr_b\hb^c(h_*) \, ,
\label{eq:Hess}
\end{equation}
which at leading order is $\tfrac{\pi^4}{24}(\Dh_i-4)c_{ii}$ along an eigendirection of $\pr\hb$ with the dimension $\Dh_i$. Hence, at leading order and for positive $c(0)$, a zero which is stable in the infrared is a local minimum of $\tilde a$, and the trivial defect is a local maximum when all defect couplings are relevant there. Finally, the value of $a$ at a zero reached by weakly relevant couplings follows from the one-loop vector field by Corollary~\ref{cor:LO}. For the free bulk the corollary gives $a=-\tfrac1{1152}\vep^3$ for each field in the image of the projector which the zero selects, and the exact values of $W^\sharp_D$ below add $\tfrac1{7680}\vep^5$. At the Lee--Yang zero of one cubic scalar the one-loop terms of section~\ref{sec:firstconstraints}, with $c_u=\tfrac16$, give the linear term $-\tfrac59\vep h$ of the vector field of $\tfrac12h\phi^2$, which is $\Dh-4$ for the dimension $\Dh=\tfrac12(d-2)+\gamma_\phi+2$ that the equation of motion gives to $\phi^2|$, and with the quadratic term of the free defect the corollary gives $a=-\tfrac{125}{839808}\vep^3$ at leading order, below the value zero of the trivial defect, although the bulk is not unitary there.

We checked the theorem and the corollary on the defect $\exp\int h_0\phi^2$ in the free bulk in $d=p+2-\vep$ for $p=2,4,6$ (appendix~\ref{app:checks}). From the eigenvalues \eqref{eq:mu} we computed the traces of the powers of the kernel, continued in $\vep$, and found $W^\sharp_D$ regular through order $h^6$ with $\hb=-\vep h-h^2/\pi$, and $W^\sharp_D(h_*)=-\tfrac1{24}\vep^3$, $\tfrac1{288}\vep^3-\tfrac1{1920}\vep^5$ and $-\tfrac1{2160}\vep^3+\tfrac1{11520}\vep^5$ through order $\vep^5$ for $p=2,4,6$. These agree with the exact defect free energy of Giombi and Liu~\cite[eq.~(6.23)]{Giombi:2023dqs}, translated with \eqref{eq:convE}, and at order $\vep^3$ with the corollary. For $p=2$ this is $b=-\vep^3/8$, the value of~\cite{Shachar:2022fqk,Raviv-Moshe:2023yvq,Giombi:2023dqs}. For $p=1,3,5$ the same computation gives $\log\vev{D}$ on the unit sphere, which is regular through order $h^6$ with the same $\hb$ and takes the values $-\tfrac{\pi^2}{24}\vep^3-\tfrac{\pi^4}{480}\vep^5$, $\tfrac{\pi^2}{576}\vep^3+\big(\tfrac{\pi^4}{11520}-\tfrac{\pi^2}{960}\big)\vep^5$ and $-\tfrac{\pi^2}{5120}\vep^3+\big(\tfrac{\pi^2}{7680}-\tfrac{\pi^4}{102400}\big)\vep^5$ at the zero. These agree with the free energy $-\log\vev{D}$ of~\cite[eq.~(6.23)]{Giombi:2023dqs} as it stands, so that for odd $p$ the comparison involves no anomaly coefficient, and at order $\vep^3$ with the corollary. For all six values of $p$ the quantity $\varsigma_p\Pi'(h_*)$ is negative.

\section{Defects of dimension one to six}
\label{sec:cases}

We now collect what the theorems give for $p=1,\dots,6$. We first fix the sign of the potential and of the inner product, and then state the cases in one corollary of Theorems~\ref{thm:main} and~\ref{thm:flat}, with the examples to which it applies.

\subsection{Normalised inner product}
\label{sec:normalised}

By Corollary~\ref{cor:flat} the term of order zero of the inner product $G'$ is $\varpi_pc_{ab}(0)$, with the constant $\varpi_p$ of Proposition~\ref{prop:low}, whose sign is $\varsigma_p$ of \eqref{eq:sign}.

\begin{corollary}[Normalised potential and inner product]
\label{cor:normalised}
Assume the premises of Theorem~\ref{thm:flat}, and let $\varsigma_p$ be the sign of \eqref{eq:sign}. Then the normalised potential $\bar\Pi=\varsigma_p\Pi'$ and the normalised inner product $\bar G=\varsigma_pG'$ are regular, $\bar G$ is symmetric, and $\pr_a\bar\Pi=\bar G_{ab}\hb^b$. The term of order zero of $\bar G$ is $|\varpi_p|\,c_{ab}(0)$, which is positive definite whenever $c_{ab}(0)$ is positive definite, and in the setting of section~\ref{sec:defect} this holds by Proposition~\ref{prop:free}. At a zero $h_*$ of $\hb$ and under the premises of Theorem~\ref{thm:euler}, the normalised potential is $\bar\Pi(h_*)=(p/V_p)\sin(\tfrac{\pi p}2)\log\vev{D}$ on the unit sphere for odd $p$, $\bar\Pi(h_*)=b/(6\pi)$ for $p=2$ and $\bar\Pi(h_*)=6a/\pi^2$ for $p=4$ and $d_c=6$.
\end{corollary}

\begin{proof}
Multiplying \eqref{eq:main} by the constant $\varsigma_p\in\{1,-1\}$ gives the gradient formula, and regularity and symmetry follow from Corollary~\ref{cor:flat}. By the same corollary and \eqref{eq:sign} the term of order zero of $\bar G$ is $\varsigma_p\varpi_pc_{ab}(0)=|\varpi_p|\,c_{ab}(0)$. The values at the zeros are $\varsigma_p$ times those of Theorem~\ref{thm:euler}, with $\varsigma_p=\sin(\tfrac{\pi p}2)$ for odd $p$, with $\varsigma_2=1$, which leaves $b/(6\pi)$ unchanged, and with $\varsigma_4=-1$, which turns $-6a/\pi^2$ into $6a/\pi^2$.
\end{proof}

By Proposition~\ref{prop:ngsign}(i), for positive $c_{ab}(0)$ the derivative $d\bar\Pi/d\log\mu=\hb\bar G\hb$ has the positive leading term $|\varpi_p|\,\hb_{\rm l}c(0)\hb_{\rm l}$ in a scaling $h=\vep^\alpha u$ with $\alpha>0$ wherever the leading term $\hb_{\rm l}$ of $\hb$ does not vanish, and elsewhere with the first nonvanishing term of $\hb$ in its place. The normalised potential therefore decreases towards the infrared to all orders wherever $\hb$ does not vanish. For the line the same holds at $\alpha=0$, since there the inner product at $\vep=0$ is $\pi c$ for all $h$ (proof of Corollary~\ref{cor:linezero}). For odd $p$ the value of $\bar\Pi$ at a zero is $p/V_p$ times the defect free energy $\tilde D=\sin(\tfrac{\pi p}2)\log\vev{D}$ of~\cite{Kobayashi:2018lil}, and for $p=1$ it is $s_{\rm D}/(2\pi)$ with the defect entropy $s_{\rm D}=\log\vev{D}$ of~\cite{Cuomo:2021rkm} (section~\ref{sec:potentialfix}). For $p=6$, under the premises of Theorem~\ref{thm:euler}(ii), the value of $\bar\Pi$ at a zero is $45a_6/(2\pi^3)$, since $\varsigma_6=1$. The direction in which $\bar\Pi$ decreases is therefore the direction of the inequalities for $\tilde D$, $b$ and $a$ which~\cite{Kobayashi:2018lil,Jensen:2015swa,Wang:2021mdq} prove or conjecture for unitary theories in integer dimension. Without unitarity the free two-point matrix need not be positive definite, and then the term of order zero of $\bar G$ need not be either (section~\ref{sec:nonunitary}). For the two bilinears at $p=3$ which are odd under the reflection along the defect, the term of order zero of $\bar G$ is positive definite in the coordinates with positive two-point functions, those of the unitary theory at $\vep=0$, in which the term of order zero of $G'$ is negative definite, and it is indefinite in the coordinates in which every term of the bare functional is real (Corollary~\ref{cor:fermodd}). We use $\bar\Pi$ and $\bar G$ in the abstract, the introduction, section~\ref{sec:outfixed} and the conclusions, and $\Pi'$ and $G'$ elsewhere.

\begin{table}[h]
\centering\small
\begin{tabular}{cccccc}
\toprule
$p$ & even $y$ & $p-y$ & $\mathcal H/\cM$ at lowest order & functional & $\varpi_p$ \\
\midrule
$1$ & none & & & $W^\flat_D$ & $\pi$ \\
$2$ & none & & & $W^\sharp_D$ & $\pi$ \\
$3$ & $2$ & $1$ & $-1$ & $W^\flat_D$ & $-\tfrac{\pi^2}2$ \\
$4$ & $2$ & $2$ & $-\tfrac12$ & $W^\sharp_D$ & $-\tfrac{\pi^2}4$ \\
$5$ & $2$, ($4$) & $3$, ($1$) & $-\tfrac13$, ($-\tfrac12$) & $W^\flat_D$ & $\tfrac{\pi^3}{12}$ \\
$6$ & $2$, ($4$) & $4$, ($2$) & $-\tfrac14$, ($-\tfrac14$) & $W^\sharp_D$ & $\tfrac{\pi^3}{32}$ \\
\bottomrule
\end{tabular}
\caption{Even relevant sources with $2\leq y<p$, the term of order zero of the operator $O$, the coefficient $-2/(y(p-y))$ of $\cM$ in the lowest-order flow \eqref{eq:xlow}, the functional at vanishing odd and non-integer sources, and the inner product of the free defect at $\vep=0$ in units of $c_{ab}$. The entries in brackets, $y=4$ at $p=5,6$, give only the algebra of Proposition~\ref{prop:flows}. At $p=5$ the operator lies below the unitarity bound, and at $p=6$ it has the dimension of a free defect field, where the source is exceptional.}
\label{tab:cases}
\end{table}

\subsection{Corollaries}
\label{sec:corollaries}

\begin{corollary}[Defects of dimension one to six]
\label{cor:cases}
Let $1\leq p\leq6$, let the bulk and the defect vertices be those of Proposition~\ref{prop:C}, let the odd and non-integer sources vanish, and let $F_D=W^\flat_D$ for odd $p$ and $F_D=W^\sharp_D$ for even $p$. (i) Let $p\in\{1,2\}$ and assume Hypothesis~\ref{hyp:defect}(a) and Hypothesis~\ref{hyp:bulk}. Then there is no even source with $2\leq y<p$, and the gradient formula $\pr_a\Pi_F=G_{ab}\hb^b$ holds with a regular potential and a regular symmetric inner product whose term of order zero is $\pi c_{ab}(0)$. (ii) Let $3\leq p\leq6$, assume Hypothesis~\ref{hyp:defect}(a) and Hypothesis~\ref{hyp:bulk}, and let the curvature terms of the bare sources be those of Theorem~\ref{thm:regW}. Then every even source has $y=2$ and no lower defect source, and after the redefinition of Lemma~\ref{lem:scheme}, whose operator $O$ has the term of order zero $p-2$, the gradient formula \eqref{eq:main} holds with the flows $\vk=\hb\mathcal H\hb$, $\mathcal H=-\cM/(p-2)+\dots$, and the term of order zero of $G'$ is $\varpi_pc_{ab}(0)$, with $\varpi_3=-\tfrac{\pi^2}2$, $\varpi_4=-\tfrac{\pi^2}4$, $\varpi_5=\tfrac{\pi^3}{12}$ and $\varpi_6=\tfrac{\pi^3}{32}$.
\end{corollary}

\begin{proof}
(i) The proofs of Theorems~\ref{thm:flat} and~\ref{thm:main} apply without even sources, with $n=0$ by Lemma~\ref{lem:parity}, so that Proposition~\ref{prop:generic} applies with $\Xi=0$ and $T=0$. Property~\ref{c:tensor} holds by Proposition~\ref{prop:tensors}(ii). For $p=1$ we use that the integral of $\cX_D$ vanishes in flat space at vanishing odd and non-integer sources, by Lemma~\ref{lem:reflection}. We obtain the term of order zero from Proposition~\ref{prop:low}, since there are no relevant sources. (ii) In the setting of section~\ref{sec:defect} a defect operator has $\Dh\geq\tfrac12(d_c-2)>\tfrac12(p-2)$, so that an even source has $y=p-\Dh<\tfrac12(p+2)\leq4$, that is $y=2$, and the defect sources of lower dimension $0<y'<2$ are odd or non-integer and vanish. The statement is Corollary~\ref{cor:flat} with \eqref{eq:xlow} at $y=2$ and Proposition~\ref{prop:low}.
\end{proof}

For $p=5,6$ no defect of the setting with a marginal monomial coupling has an even relevant source, as we show at the end of this section, so that there part (ii) is the gradient formula without relevant sources.

The proof for $p=1,2$ uses Hypothesis~\ref{hyp:bulk}(a) for the regularity of the bulk coefficients on $\cB$, in Proposition~\ref{prop:flat} and in the path of Proposition~\ref{prop:fin}, and its vanishing part for the localisation of Proposition~\ref{prop:fin}, where it implies that the bulk bare sources and their variations vanish where the sources vanish. Examples are the line $h_i\phi_i$ with $k=\tfrac12$ and the surface $h_{ij}\phi_i\phi_j$ with $k=1$ in multiscalar $\phi^4$ theory in $d=4-\vep$. For both, the corollary rests on Hypothesis~\ref{hyp:defect}(a), and we now check its other hypotheses. The regularity of the bulk coefficients on $\cB$ with the curvature counterterms of the bulk is~\cite[Lemma~42 and Prop.~30]{Reehorst:sphere}, given the bulk finiteness hypothesis of~\cite{Reehorst:sphere}, which Hypothesis~\ref{hyp:defect}(a) contains at $h=0$, and the vanishing of the bulk bare sources and of their variations where the sources vanish is shown in~\cite[app.~G.8]{Reehorst:sphere}. Here the bulk bare sources are chosen as in~\cite[Lemma~25]{Reehorst:sphere}, for which the rotation parameter is regular. Hypothesis~\ref{hyp:bulk}(b) holds in the divergence scheme of the mass source~\cite[Prop.~8]{Reehorst:sphere}, and the vertices are those of Proposition~\ref{prop:C}. The statements of~\cite{Reehorst:sphere} which we use concern coefficients and do not refer to a class of sources, so that they hold for the class $\cS_2$ of the surface as well. Hence, under Hypothesis~\ref{hyp:defect}(a) for these defects, the corollary holds for the line and the surface in multiscalar $\phi^4$ theory, with the rotated vector field of Lemma~\ref{lem:vecfield} for several fields. By Theorem~\ref{thm:euler} the potential at a fixed point of the surface is $b/(6\pi)$. For the line the zero at $g_*$ does not vanish with $\vep$, since $\hb$ is of order $\vep$ at fixed $h$, so that it is not a formal power series in $\vep$ without constant term. We can nevertheless evaluate the formal power series of the theorems there, since we find that each power of $\vep$ has coefficients which are polynomials in $h$.

\begin{lemma}[Polynomiality in the line coupling]
\label{lem:polyh}
For the line $h_i\phi_i$ in multiscalar $\phi^4$ theory, at each order $\lambda^L$ in the bulk coupling, the value of $F_D=W^\flat_D$ on the unit sphere at constant couplings is a polynomial in $h$ of degree at most $2L+2$, its second variations in $h$ are polynomials of degree at most $2L$, and $L_h$ and $\hb$ are polynomials of degree at most $2L+1$. At $g_*$ the coefficients of $\vep^n$ of $\Pi_F$ and $G$ are polynomials in $h$ of degree at most $2n+2$ and $2n$.
\end{lemma}

\begin{proof}
We count the points on the line. A connected graph with $L$ quartic bulk vertices, $m$ bulk vertices with two legs and $\hat n$ points on the line, each with one leg, has $2I=4L+2m+\hat n$ lines and $I\geq L+m+\hat n-1$, so that $\hat n\leq2L+2$. Each point on the line carries one factor $h_0$. Hence we find that the coefficient of $\lambda_0^L$ of $W_0$ is a polynomial of degree at most $2L+2$ in $h_0$, and its terms with one or two points held fixed have degree at most $2L+1$ and $2L$. We proceed by induction in $L$ and let $L_h$ have degree at most $2L'+1$ at the orders $L'<L$. Replacing $j$ of the factors $h_0$ of a term $\lambda_0^{L_1}h_0^{\hat n}$ by terms of $L_h$ of the orders $\lambda^{L'_1},\dots,\lambda^{L'_j}$ gives a term of order $\lambda^{L_1+\sum L'_i}$ and degree $\hat n+2\sum L'_i\leq2(L_1+\sum L'_i)+2$, and the renormalisation of $\lambda_0$ raises the order without changing the degree. The poles of the one-point function at order $\lambda^L$, which fix $L_h$ in minimal subtraction, therefore have degree at most $2L+1$, and so has $\hb$ by Lemma~\ref{lem:vecfield}. The bulk density does not depend on $h$ and cancels in $F_D$. At $g_*$, a formal power series in $\vep$ without constant term, the coefficient of $\vep^n$ collects the orders $L\leq n$, and $\Pi_F$ and $G$ of \eqref{eq:PiG} inherit the degrees, where the term $-\tfrac12\vep h$ of $\hb$ counts as order one.
\end{proof}

\begin{corollary}[Potential at the zero of the line]
\label{cor:linezero}
Assume the premises of Corollary~\ref{cor:cases}(i) for the line $h_i\phi_i$ in multiscalar $\phi^4$ theory, and let $h_*$ be a zero of $\hb$ at $g_*$ which is a formal power series in $\vep$ with the constant term $h_{*0}$. Then $\Pi_F(h_*)=\log\vev{D}/(2\pi)$ on the unit circle, with $\log\vev{D}=-\tfrac1{16}\vep\,h_{*0}\cdot h_{*0}+{\rm O}(\vep^2)$.
\end{corollary}

\begin{proof}
By Lemma~\ref{lem:polyh} the gradient formula of Corollary~\ref{cor:cases}(i) and $\Pi_F=V_1^{-1}(1+\hb\cdot\pr)\cW_F$ hold at each order in $\vep$ as identities of polynomials in $h$, which can be evaluated at $h_*$. Since $\hb(h_*)=0$ and $\cX_D=0$, we obtain $\Pi_F(h_*)=W^\flat_D(h_*)/(2\pi)$ with the renormalised defect functional $W^\flat_D=\log\vev{D}$. At $\vep^0$ only graphs without bulk vertices contribute, so that $G=\pi c$ for all $h$ with $c=1/(4\pi^2)$ by Proposition~\ref{prop:low}, and $\hb=\vep(-\tfrac12h+\tfrac16\lambda_1hhh)+{\rm O}(\vep^2)$, where $\lambda_1hhh$ is the vector $\lambda_{1,ijkl}h_jh_kh_l$, for the bulk vertex $\lambda_{ijkl}\phi_i\phi_j\phi_k\phi_l/4!$ with $\lambda_{*ijkl}=(4\pi)^2\sum_{k\geq1}\vep^k\lambda_{k,ijkl}$. Hence we find that $\Pi_F$ vanishes at $\vep^0$, and we integrate the gradient formula at order $\vep$, which gives $\pi c\,\vep(-\tfrac14h\cdot h+\tfrac1{24}h\cdot\lambda_1hhh)$. At the zero $\lambda_1h_{*0}h_{*0}h_{*0}=3h_{*0}$, which gives $\Pi_F(h_*)=-\vep h_{*0}\cdot h_{*0}/(32\pi)+{\rm O}(\vep^2)$.
\end{proof}

For the ${\rm O}(N)$-invariant coupling $\lambda_{ijkl}=\tfrac\lambda3(\delta_{ij}\delta_{kl}+\delta_{ik}\delta_{jl}+\delta_{il}\delta_{jk})$ of $N$ fields the zero has $h_{*0}\cdot h_{*0}=N+8$, and the corollary gives $\log\vev{D}=-\tfrac1{16}(N+8)\vep$, which is the value of the defect entropy of Cuomo, Komargodski and Mezei~\cite[eq.~(3.27)]{Cuomo:2021kfm}.

We give two examples to which part (ii) of Corollary~\ref{cor:cases} applies when its premises hold. The first is the cubic defect $h_{ijk}\phi_i\phi_j\phi_k$ on $p=3$ in multiscalar $\phi^4$ theory in $d=4-\vep$, where the source of $\phi_i$ has $y=2$ and the source of $\phi_i\phi_j$ has $y=1$ and is set to zero. The second is the defect $h_{ij}\phi_i\phi_j$ on $p=4$ in the theory of cubic scalars in $d=6-\vep$, where again the source of $\phi_i$ has $y=2$. For both, the corollary rests on Hypothesis~\ref{hyp:defect}(a) at vanishing odd sources, with the background gauge field, and on Hypothesis~\ref{hyp:bulk}(a), and we now check its other hypotheses. For the cubic bulk~\cite{Reehorst:sphere} states its finiteness hypothesis on the backgrounds $\Omega^2\delta$, with curvature counterterms, for flat sources with $D_0=3$, while Hypothesis~\ref{hyp:defect}(a) uses its flat form for the class $\cS_4$ at $h=0$. In both examples Hypothesis~\ref{hyp:defect}(a) asks for a bare functional with monomial defect vertices, while minimal subtraction generates the marginal vertex $\Lp\phi|$. By Proposition~\ref{prop:normal} a vertex $h_{L,0}\cdot\Lp\phi|$ equals, graph by graph, monomial vertices with shifted bare sources, which keep the form of section~\ref{sec:barefunctional} when $h_{L,0}$ is a pure pole vanishing at $h=0$. For one bulk field Hypothesis~\ref{hyp:defect}(a) is therefore equivalent to the finiteness of minimal subtraction with such normal-Laplacian counterterms. For several bulk fields Hypothesis~\ref{hyp:defect}(a) includes non-constant bulk couplings and the background gauge field of their rotations, at which the bare gauge field does not vanish and Proposition~\ref{prop:normal} does not apply, so that there the hypothesis contains the reduction of the normal Laplacian as an assumption. The cubic defect has codimension $q=1-\vep$, an interface at $\vep=0$. In our regularisation $q$ is continued and the sources depend on $x_\perp$ only through $|x_\perp|^2$, so that it is treated as a reflection-symmetric defect without a normal vector, and Hypothesis~\ref{hyp:defect}(b) concerns this regularised trivial defect. This example agrees with the cubic interface of~\cite{Harribey:2023xyv}, which has codimension one, only at $\vep=0$. The weight of the coupling is $\tfrac32\vep$ instead of $\tfrac12\vep$, so that the linear terms of the vector fields differ at order $\vep$ and their zeros differ at leading order, and section~\ref{sec:codim} treats the interface with fixed codimension. In both cases at the zero $g_*$ the conformal defect is a zero of the vector field $\hb$ rotated by $\xi_*$, by Lemma~\ref{lem:rot}. For the $\phi^4$ bulk Hypothesis~\ref{hyp:bulk}(a) holds as for Corollary~\ref{cor:cases}(i), with its vanishing part by~\cite[Lemma~17 and eq.~(106)]{Reehorst:sphere}, while for the cubic bulk it is an assumption on its bulk bare sources. Hypothesis~\ref{hyp:bulk}(b) holds in the divergence scheme of the mass source~\cite[Prop.~8]{Reehorst:sphere} for the $\phi^4$ bulk and in the divergence scheme of both bulk relevant sources~\cite[Thm.~5 and its proof]{Reehorst:sphere} for the cubic bulk. For the cubic bulk we take bulk bare sources and a density which satisfy the finiteness hypothesis of~\cite{Reehorst:sphere} on the backgrounds $\Omega^2\delta_{\mu\nu}$, whose coefficients are covariant and satisfy the frame condition~\cite[eq.~(347)]{Reehorst:sphere}, whose Weyl variation has regular coefficients, as Hypothesis~\ref{hyp:bulk}(a) requires, and whose density has no part without sources. Then the field shifts and the redefinitions of the source of $\phi_i$ of~\cite[Thm.~5]{Reehorst:sphere} are not needed, the average of the density over ${\rm O}(N)$ changes the functional by a finite local term only, and that theorem holds for this set. We take Hypotheses~\ref{hyp:defect}(a) and~\ref{hyp:bulk}(a) with these bulk bare sources. In the frame the redefinitions of both bulk relevant sources to the divergence scheme vanish at $g=0$~\cite[Lemma~8 and the text after it, and the text after Prop.~40]{Reehorst:sphere}, so that the argument after Hypothesis~\ref{hyp:bulk}(b) applies to both, with the coefficients $y_0$ and $y_J$ of~\cite[eq.~(54)]{Reehorst:sphere} in place of $k_R$ and $d_\alpha$. Hence, under Hypothesis~\ref{hyp:defect}(a) for these defects and Hypothesis~\ref{hyp:bulk}(a), with these bulk bare sources for the cubic bulk, the corollary holds for both examples, for the cubic defect in the regularisation with continued $q$.

A source of dimension four at $p=5$ requires an operator below the unitarity bound, as in non-unitary free theories, and at $p=6$ an exceptional source, which for free bulks unitary at $d=d_c$ is that of a free defect field. Theorem~\ref{thm:main} itself holds for every even $y<p$ for which Property~\ref{c:reg}(b) holds, and the bracketed entries of table~\ref{tab:cases} give its lowest-order flows for such cases. Scalar defects with marginal couplings $h\phi^\ell$ in a free bulk require $\ell(d_c-2)/2=p$, which for $p=5,6$ leaves, apart from the Gaussian case $\ell=1$, the defect $h\phi^2$ in $d=p+2-\vep$ and, at $p=5$, the defect $h\phi^3$ in $d=\tfrac{16}3-\vep$. For $h\phi^2$ the source of $\phi$ has $y=\tfrac52$ at $p=5$ and $y=3$ at $p=6$, and for $h\phi^3$ the sources of $\phi$ and $\phi^2$ have $y=\tfrac{10}3$ and $y=\tfrac53$, while the source of $\Lp\phi|$ has $y=\tfrac12$, $1$ and $\tfrac43$ in the three cases, so that there is no even source and the formula is that of Proposition~\ref{prop:generic} with $n=0$. The interacting bulks of the setting have $d_c=2m/(m-2)\leq6$, so that at $p=6$ the bulk is free, and we know no interacting example at $p=5$ without fields localised on the defect. For $p\geq7$ free bulks give even sources with $y\geq4$, such as the source of $\phi_i|$ with $y=4$ for the defect $h_{ij}\phi_i\phi_j$ at $p=8$ in $d=10-\vep$, whose free dimension four is not exceptional, and Corollary~\ref{cor:flat} applies to them with the general $y$ of sections~\ref{sec:derivative} to~\ref{sec:weyl}.

\section{No-go statements and empty cases}
\label{sec:nogo}

In this section we state what can be excluded and in which cases the gradient formula is not a condition on $\hb$. The bulk is at its zero $g_*$ as in Hypothesis~\ref{hyp:bulk}(b), and the vector field is that of the defect couplings. A gradient formula for a regular vector field $\mathsf v$ is a pair $(\tilde\Pi,\cG)$ of a regular function and a regular symmetric tensor with $\pr\tilde\Pi=\cG\mathsf v$. Such a pair always exists with $\cG=0$ and a constant $\tilde\Pi$, so that a statement of non-existence has to say which inner products it excludes. We write $\cG_0$ for the term of order zero of $\cG$, and $\hb^{[k]}$ for the term of order $k$ of $\hb$. At $\vep=0$ and at the bulk zero $g_*$, which tends to zero with $\vep$, we write $\hb_{(\mathsf r)}$ for the term of lowest degree $\mathsf r\geq2$ of $\hb$, when $\hb$ does not vanish there.

\subsection{Lowest-order test}
\label{sec:nogotest}

\begin{lemma}[Lowest-order test]
\label{lem:ngcurl}
Let $(\tilde\Pi,\cG)$ be a regular gradient formula for $\hb$, where $\hb$ has no term of order below two in $(h,\vep)$ jointly. Then $\cG_0\hb^{[2]}$ and $\cG_0\hb_{(\mathsf r)}$ are closed one-forms. With $\hb^{[2]}=-\vep\mathsf Lh+\hb_{(2)}$, where $\mathsf L$ is a constant matrix, this means that $\cG_0\mathsf L$ is symmetric and that $\cG_0\hb_{(2)}$ is closed.
\end{lemma}

\begin{proof}
The term of order two of $\cG\hb$ is $\cG_0\hb^{[2]}$, since $\cG-\cG_0$ has no term of order zero and $\hb$ none of order below two. The exterior derivative acts on $h$ only and lowers the order by one, so that the term of order one of $d(\cG\hb)=0$ is $d(\cG_0\hb^{[2]})=0$. Setting $\vep=0$ commutes with $\pr_h$, and the term of degree $\mathsf r$ of $\cG\hb$ at $\vep=0$ is $\cG_0\hb_{(\mathsf r)}$.
\end{proof}

The two-forms $d(\cG_0\hb^{[2]})$ and $d(\cG_0\hb_{(\mathsf r)})$ do not change under a regular change of coordinates $h'=h+{\rm O}(h^2,\vep h)$, since then $\hb'^{[2]}(h')=\hb^{[2]}(h')$ and $\cG'_0=\cG_0$. They do not depend on the scheme of the relevant defect sources, which does not change $\hb$, on the potential or on the terms of $\cG$ beyond order zero.

\begin{proposition}[Zeros]
\label{prop:ngzero}
(i) At a zero $x_*$ of $\mathsf v$ every gradient formula has $d\tilde\Pi(x_*)=0$ and a symmetric $\cG(x_*)\pr\mathsf v(x_*)$, and $\tilde\Pi$ is constant along every regular formal curve of zeros. (ii) Let $\mathsf v$ and $x_*$ be real and let $\cG(x_*)$ be real and definite in the sense of section~\ref{sec:defect}. Then $\pr\mathsf v(x_*)$ is diagonalisable over the field of real Puiseux series in $\vep$, with eigenvalues in this field. The leading term of $\pr\mathsf v(x_*)$ then has real eigenvalues, and it is diagonalisable if the term of order zero of $\cG(x_*)$ is definite. (iii) Every real square matrix is self-adjoint with respect to some nondegenerate symmetric bilinear form.
\end{proposition}

\begin{proof}
(i) We have $d\tilde\Pi=\cG\mathsf v$, and at $x_*$ we find $\pr\pr\tilde\Pi(x_*)=\cG(x_*)\pr\mathsf v(x_*)$. (ii) We use that the real Puiseux series form a real closed field, ordered by the sign of the leading coefficient, and we take $\cG(x_*)$ positive definite over this field. By (i) the matrix $\pr\mathsf v(x_*)$ is self-adjoint with respect to $\cG(x_*)$. The Gram--Schmidt process needs only square roots of positive elements, which exist in a real closed field, so that $\pr\mathsf v(x_*)$ is symmetric in an orthonormal basis, and the proof of the spectral theorem with the hermitian form on the extension by $i$ shows that a symmetric matrix over a real closed field is orthogonally diagonalisable with eigenvalues in the field. If $\pr\mathsf v(x_*)$ vanishes there is nothing more to show, and otherwise let $\vep^a\mathsf M_1$ be its leading term. The characteristic polynomial of $\vep^{-a}\pr\mathsf v(x_*)$ is monic with coefficients without negative powers of $\vep$, so that its roots have no negative powers either, and at $\vep=0$ it is the characteristic polynomial of $\mathsf M_1$. The eigenvalues of $\mathsf M_1$ are therefore the terms of order zero of these roots, which are real. Note that $\mathsf M_1$ need not be diagonalisable, since two eigenvectors of $\pr\mathsf v(x_*)$ can agree at leading order. Let now the term of order zero $\cG_0$ of $\cG(x_*)$ be positive definite. A nonzero vector $w$ of real series with the leading power $\vep^b$ and the leading coefficient $w_0\neq0$ has $w^{\rm T}\cG(x_*)w=\vep^{2b}(w_0^{\rm T}\cG_0w_0+{\rm o}(1))>0$, so that $\cG(x_*)$ is positive definite over this field. The leading term of the symmetric matrix $\cG(x_*)\pr\mathsf v(x_*)$ is then $\vep^a\cG_0\mathsf M_1$, and a matrix which is self-adjoint with respect to a definite form is symmetric in an orthonormal basis of the form. (iii) In the real Jordan form a block $\lambda1+E$ with the shift $E$ is self-adjoint with respect to the exchange matrix, and a block with the $2\times2$ blocks $\big(\begin{smallmatrix}a&-b\\ b&a\end{smallmatrix}\big)$ on the diagonal and the unit matrix above it is self-adjoint with respect to the block exchange matrix with blocks ${\rm diag}(1,-1)$.
\end{proof}

By Theorem~\ref{thm:main} and part (i), at every zero of $\hb$ in the defect divergence scheme $\Pi'=p\,\cW_F/V_p$, so that $\cW_F$ is constant along regular curves of conformal defects in the setting of section~\ref{sec:defect}. By Corollary~\ref{cor:flat} and part (ii), under the premises of Theorem~\ref{thm:flat}, when $c_{ab}(0)$ is definite the stability matrix at a real perturbative zero of $\hb$ has real eigenvalues to all orders, as real Puiseux series, when $g_*$ and the inner product are real.

\subsection{Rotations and sign}
\label{sec:ngrot}

The beta function of minimal subtraction, defined by the bare weights alone, is $\hat\beta=\hb+\xi_*h$ at $g_*$, and Theorem~\ref{thm:main} concerns $\hb$, with the rotation included. The following proposition shows that the rotation is needed.

\begin{proposition}[Rotation]
\label{prop:ngrot}
Let $c_{ab}(0)$ be positive, and let $\xi_*=\vep^\ell\xi_\ell+{\rm O}(\vep^{\ell+1})$ with $\xi_\ell\neq0$ act on a block of defect couplings which it maps to itself and which is invariant under the linear term of $\hb$ and on which this term is a multiple of the identity. Then $\hat\beta$ has no regular gradient formula whose inner product is definite at order zero.
\end{proposition}

\begin{proof}
At the zero $h=0$, part (i) of Proposition~\ref{prop:ngzero} and the invariance of the block require $\cG(0)\xi_*$ to be symmetric on the block, and at order $\vep^\ell$ this makes $\xi_\ell$ self-adjoint with respect to the definite $\cG_0$, so that its eigenvalues are real. Since a rotation of the bulk fields preserves the free two-point function, $\xi_\ell$ is antisymmetric with respect to the positive $c_{ab}(0)$, so that its eigenvalues are imaginary, and hence $\xi_\ell=0$.
\end{proof}

The proposition does not exclude an indefinite inner product. Since $\xi_*$ commutes with the symmetries of $g_*$, it vanishes on irreducible blocks of real type, that is on irreducible real representations on which only the multiples of the identity commute with the symmetries, when such a representation occurs once among the couplings. Hence the condition concerns blocks of complex or quaternionic type, which carry an invariant antisymmetric matrix, representations of real type which occur more than once, between whose copies $\xi_*$ can rotate, or couplings without such a symmetry.

\begin{proposition}[Sign]
\label{prop:ngsign}
Let $p\geq1$, assume the premises of Theorem~\ref{thm:flat} and a positive $c_{ab}(0)$, and let $\hb=dh/d\log\mu$. (i) The derivative $d\Pi'/d\log\mu=\hb G'\hb$ has the leading term $\varpi_p\hb_{\rm l}c(0)\hb_{\rm l}$, whose sign is the sign $\varsigma_p$ of $\varpi_p$ in \eqref{eq:sign}, in a scaling $h=\vep^\alpha u$ with $\alpha>0$ wherever the leading term $\hb_{\rm l}$ of $\hb$ does not vanish. Where $\hb_{\rm l}$ vanishes and $\hb$ does not, the same holds with the first nonvanishing term of $\hb$ in place of $\hb_{\rm l}$. The first term of a series fixes its sign, so that $\varsigma_p\Pi'$ decreases towards the infrared to all orders wherever $\hb$ does not vanish. (ii) If a leading-order flow line connects two zeros of $\hb$, no regular gradient formula with an inner product whose term of order zero is $-\varsigma_p$ times a positive definite matrix has a potential which equals $\Pi'$ at both zeros at leading order, up to a common additive constant. (iii) For one coupling with $\hb=-\vep kh+\mathsf fh^2+\dots$ at $g_*$, where $-\vep k$ is the coefficient of the linear term, we have $\Pi'(h_*)-\Pi'(0)=-\varpi_pc\,(\vep k)^3/(6\mathsf f^2)$ up to terms of relative order $\vep^{1/\mathsf m}$, with $\mathsf m$ of Hypothesis~\ref{hyp:bulk}(b).
\end{proposition}

\begin{proof}
(i) We contract the gradient formula with $\hb$ and use $G'=\varpi_pc(0)+{\rm o}(1)$ in the scaling, by Corollary~\ref{cor:flat}. The first nonvanishing term of $\hb$ at the point is a real vector times a power of $\vep$, and the first term of $\hb G'\hb$ is $\varpi_pc(0)$ evaluated on this vector times the square of this power. (ii) Along the connecting orbit of the leading-order flow, which does not depend on $\vep$, the leading term of the potential $\tilde\Pi$ of the gradient formula has the derivative $\cG_0(\hb_{\rm l},\hb_{\rm l})$ with respect to $\log\mu$, so that it is monotone along the orbit, and its difference between the two zeros, which are the limits of the orbit, has the sign of $\cG_0$ on $\hb_{\rm l}$. This sign is opposite for $\cG_0$ equal to $-\varsigma_p$ times a positive definite matrix and for $\cG_0=\varpi_pc(0)$. (iii) We integrate $\varpi_pc\,\hb$ from $0$ to $h_*=\vep k/\mathsf f$.
\end{proof}

For $p=3$ we have $\Pi'(h_*)=(3/V_3)\log\vev{D}$ on the unit sphere, so that the function which decreases takes the values $-(3/V_3)\log\vev{D}$ at the fixed points. Where the leading term $\hb_{\rm l}$ vanishes and $\hb$ does not, part (i) holds with the leading nonzero term of $\hb$ in place of $\hb_{\rm l}$, since the sign of a series in $\vep$ is that of its leading nonzero term (section~\ref{sec:defect}).

\subsection{Empty cases}
\label{sec:empty}

In a gradient formula $\pr\tilde\Pi=\cG\hb$ the one-form $\cG\hb$ is closed. When the term of order zero $\cG_0$ is prescribed, this condition can relate the coefficients of $\hb$ to each other. We now give classes of vector fields for which it implies no such relation, so that the gradient formula with the prescribed $\cG_0$ is not a condition on the vector field.

\begin{definition}[Empty gradient formula]
\label{def:content}
Let $P_0$ be a symmetric matrix, and consider a class of regular vector fields on a space of couplings, the $m$ marginal couplings possibly together with relevant coordinates. The gradient formula is \emph{empty} on this class if every vector field of the class has a regular gradient formula with $\cG_0=P_0$.
\end{definition}

\begin{lemma}[Counting]
\label{lem:ngcount}
For a nondegenerate $P_0$, block diagonal in the weights, and general vector fields of degree $\mathsf r$ on $\mathbb R^m$ whose linear term preserves the blocks of equal weight, the closedness of $P_0\hb_{(\mathsf r)}$ is $m\binom{m+\mathsf r-1}{\mathsf r}-\binom{m+\mathsf r}{\mathsf r+1}$ independent linear conditions, which is $\tfrac13(m^3-m)$ for $\mathsf r=2$. The symmetry of $P_0\mathsf L$ is $\tfrac12m'(m'-1)$ conditions for a block of $m'$ couplings of equal weight.
\end{lemma}

\begin{proof}
The map $f\mapsto P_0^{-1}df$ on homogeneous polynomials of degree $\mathsf r+1$ is injective, and its image is the set of $P_0$-gradients among the vector fields of degree $\mathsf r$. For the linear term, with $P_0$ block diagonal in the weights, as $\varpi_pc(0)$ is by Property~\ref{c:twopt}, and $\mathsf L$ preserving the blocks, the condition is the vanishing of the antisymmetric part of $P_0\mathsf L$ in each block.
\end{proof}

\begin{proposition}[Empty cases]
\label{prop:empty}
Each of the following conditions on a class of vector fields is sufficient for the gradient formula to be empty on it, for every nondegenerate $P_0$ in (a) and (b) and for the stated $P_0$ in (c) to (e). (a) There is one marginal coupling. (b) The vector field is linear, $\hb=-\mathsf L(\vep)h$, with $P_0\mathsf L$ symmetric. (c) The vector fields have the form $f(h\cdot P_0h,\vep)\,h$, as for vector couplings with an ${\rm O}(N)$ symmetry and $P_0\propto1$. (d) The couplings are symmetric matrices, $P_0$ is the trace form and $\hb=\sum_kf_k(\vep)h^k$. (e) One relevant coordinate $j$ is added to marginal couplings which have a gradient formula with $\cG_0=P_{0hh}$, with $\hb_h$ independent of $j$, $\hb_j=-Y(h,j)\,j$ with $Y$ invertible, and $P_0$ block diagonal in $(h,j)$.
\end{proposition}

\begin{proof}
(a) We take $\cG=P_0$ and $\tilde\Pi=P_0\int_0^h\hb$. (b) We take $\cG=P_0$ and $\tilde\Pi=-\tfrac12h\,P_0\mathsf Lh$. (c) The vector field is $P_0^{-1}$ times the gradient of $\tfrac12F(h\cdot P_0h)$ with $F'=f$. (d) We use that $h^k$ is the gradient of ${\rm tr}\,h^{k+1}/(k+1)$ in the trace form. (e) Let $\tilde\Pi=\tilde\Pi_0(h)-\tfrac12P_{0jj}Y(0,0)j^2$ with $\pr_h\tilde\Pi_0=\cG^h\hb_h$ the given formula. We take $\cG_{hh}=\cG^h$, $\cG_{hj}=0$ and $\cG_{jj}=P_{0jj}Y(0,0)Y(h,j)^{-1}$, which is regular since $Y$ is invertible. Then $\cG_{hh}\hb_h=\pr_h\tilde\Pi$ and $\cG_{jj}\hb_j=-P_{0jj}Y(0,0)j=\pr_j\tilde\Pi$, and $\cG_{0jj}=P_{0jj}$.
\end{proof}

With one coupling the symmetry of $G'$ is empty, and the theorems give the regularity of the ratio $G'=\pr\Pi'/\hb$, so that $\Pi'$ is stationary at each zero of $\hb$ to the order of the zero, the value $\Pi'(h_*)=p\,\cW_F(h_*)/V_p$ and the sign of Proposition~\ref{prop:ngsign}. In case (e) the coordinate $j$ is the coordinate $j'$ of Proposition~\ref{prop:onerel}(i) on the invariant surface, and in a relevant direction the content lies in the identification of the inner product with data on the sphere. An interface with a field of its own and relevant sources only has no marginal coupling and lies outside the setting of section~\ref{sec:defect}.

In the examples of section~\ref{sec:cases} we find the conditions of lowest order implied by the symmetry of free correlators. For $\mathsf r=2$ the term $\hb_{(2)}$ is proportional to $c^{-1}$ times the contraction of the free three-point coefficients $C_{abc}$ with $hh$, which are totally symmetric, and for the surface it is the gradient of ${\rm tr}\,h^3$. For the cubic defect at $p=3$ the free three-point coefficient of $\phi^3$ vanishes, $\mathsf r=3$, and the two connected graph structures with three defect vertices, $h_{ilm}h_{jmn}h_{knl}$ and $h_{ijl}h_{lmn}h_{kmn}$ symmetrised, are the gradients of the two quartic invariants. For the line at $g_*$ we have $\hb=0$ at $\vep=0$, and the term of order $\vep$ is the gradient of $\pi c(-\tfrac14|h|^2+\tfrac1{24}\lambda_1hhhh)$ with respect to the inner product $\pi c$ of the Gaussian line, for $c$ proportional to the unit matrix. At $\vep=0$ the bulk is free, so that for the surface and for $h_{ij}\phi_i\phi_j$ at $p=4$ the defect is Gaussian and case (d) applies. Table~\ref{tab:content} lists the numbers.

\begin{table}[h]
\centering\small
\begin{tabular}{>{\raggedright}p{3.2cm}cc>{\raggedright}p{3.4cm}>{\raggedright\arraybackslash}p{4.0cm}}
\toprule
defect & $m$ & degree & conditions & implied by \\
\midrule
line $h_i\phi_i$, $p=1$ & $N$ & $3$ & $N\binom{N+2}3-\binom{N+3}4$ at order $\vep$ & symmetry of $\lambda_{ijkl}$; none for ${\rm O}(N)$, case (c) \\
surface $h_{ij}\phi_i\phi_j$, $p=2$ & $\tfrac12N(N+1)$ & $2$ & $\tfrac13(m^3-m)$ & $C_{abc}$; none for the singlet, case (a) \\
cubic defect, $p=3$ & $\binom{N+2}3$ & $3$ & $m\binom{m+2}3-\binom{m+3}4$ & graph structures; none for $N=1$ \\
$h_{ij}\phi_i\phi_j$, $p=4$ & $\tfrac12N(N+1)$ & $2$ & $\tfrac13(m^3-m)$ & $C_{abc}$; case (d) at $\vep=0$ \\
$h\phi^2$, $p=5,6$ & $1$ & $2$ & none & case (a) \\
\bottomrule
\end{tabular}
\caption{Number of conditions of lowest order on general vector fields of degree $\mathsf r$, and what implies them in the examples. The linear term adds $\tfrac12m'(m'-1)$ conditions per block of $m'$ couplings of equal weight, which the one-loop anomalous dimensions satisfy. For the line the count uses that the inner product at $\vep=0$ is $\pi c$ for all $h$, which holds by the proof of Corollary~\ref{cor:linezero}.}
\label{tab:content}
\end{table}

For the surface with two fields we also checked the next order, at which a term of $\cG$ of order one enters (appendix~\ref{app:checks}). The terms of order $\vep h^2$ with one bulk vertex give no condition, and the linear term of order $\vep^2$ gives conditions only on its part which is not self-adjoint with respect to $c$. At the orders of table~\ref{tab:content} the content of the gradient formula as a condition on $\hb$ is therefore implied by the symmetry of the graphs, and the next subsection gives the first orders at which it is not.

\subsection{First relations}
\label{sec:firstconstraints}

We now determine the lowest order at which the gradient formula at a bulk zero implies a relation among the coefficients of $\hb$ beyond those which follow from the symmetry of the tensors of couplings. Without a defect, in multiscalar $\phi^4$ theory near four dimensions, the regularity of the potential and of the inner product first requires relations which are not required in four dimensions at five loops, four of them~\cite{Pannell:2024sia}, and they follow from the gradient formula of~\cite{Reehorst:sphere} given the identification of its scheme with minimal subtraction stated there. In minimal subtraction we write $\hb=-\vep kh+\sum_\Gamma\beta_\Gamma\Gamma(h,g_*)$, where $\Gamma$ runs over the graphs obtained from a connected vacuum graph by removing one coupling vertex, and the numbers $\beta_\Gamma$ do not depend on $\vep$, on the number of fields or on the tensors. The coefficient of a graph multiplies its tensor averaged over the permutations of its free indices. Order by order the gradient formula is a linear system for the coefficients of the potential and of the inner product, and its solvability can require linear relations among the $\beta_\Gamma$. Some of them hold for all values of the coefficients, since they follow from the symmetry of the tensors themselves, such as the total symmetry of the free three-point coefficients, and we say that they hold \emph{graph by graph}. We insert $g_*=\sum_k\vep^k\lambda_k$, with the bulk zero to three loops for the quartic bulk and to two loops for the cubic bulk from the bulk vector fields of~\cite[eqs.~(2.2)--(2.4), (3.6)]{Osborn:2017ucf}, where in eq.~(3.6) we use the term $2\lambda_{ijkl}V_{im}V_{jkn}V_{lmn}$, with which the values for one field and for ${\rm O}(N)$ quoted there are reproduced. We write the inner product as the term of order zero of Corollary~\ref{cor:flat} plus graphs with two removed coupling vertices, with coefficients which are power series in $\vep$. For $p=1,2$ this form follows from the construction of $G'$ from the sphere data, while for $p=3,4$ we assume it for the terms which the relevant sources add. For the line, where the order is the power of $\vep$ at fixed $h$, the inner product contains every graph with two removed coupling vertices, $L$ bulk vertices and up to $2L$ factors $h$. For $p=4$ the order is the power of $\vep$ with the cubic coupling counted as $\vep^{1/2}$, and in the other cases it is the degree in $h$ plus the power of $\vep$. In the computation each graph carries a separate coefficient for every power of $\vep$ and every total order of the terms $\lambda_k$ of $g_*$ at its bulk vertices, which allows more inner products than the form above, so that each relation which we find is also implied by that form. The one exception is a coefficient of the inner product of order $\vep$ for the line, which we fix at three values as described below. We then solve the closedness of $G'\hb$ order by order as a linear system, with the graphs evaluated at complex zeros of the bulk vector field without a continuous stabiliser, which section~\ref{sec:complex} allows. Since the $\beta_\Gamma$ do not depend on the zero, a relation found at one zero holds at all, and we report the relations implied at several zeros together. The number of relations at a given order is the difference of two ranks of linear systems whose entries depend polynomially on the coefficients of lower order and on the bulk zero. Such a rank takes the same value for all values of the coefficients outside a proper algebraic subset, while at special values one of the two ranks can drop, which changes the count, and zeros with a larger symmetry imply fewer relations. We take the coefficients of lower order at random values allowed by the lower orders, which gives the count for generic coefficients, and we combine the relations over the stated zeros without a continuous stabiliser. For the surface and the cubic defect at order four, keeping the free part of the term of order one of $G'$ as unknowns does not change the counts.

We solve the system in two ways. In floating point we use numerically found zeros and compute the ranks from singular values, which at every rank cut are separated by at least nine orders of magnitude. In exact arithmetic we work modulo two primes near $2^{20}$, at points of the zero set over the finite field at which the reduced Jacobian of the bulk vector field is invertible, so that by Hensel's lemma each point is the reduction of an algebraic zero. Where the three-loop term of the bulk zero enters, $\zeta(3)$ is replaced by a random residue, so that the computation treats it as an indeterminate. A rank modulo a prime is a lower bound for the rank at that zero in characteristic zero. A relation count is a difference of two ranks, which agrees with the count modulo a prime for all but finitely many primes, so that the agreement of the counts and of the rationally reconstructed relations at the two primes, and with floating point, supports the counts in characteristic zero, with $\zeta(3)$ treated as an indeterminate, but does not prove them. Table~\ref{tab:first} lists the results, all of which are computer-assisted, and the relations are listed in the ancillary files with their graph labels.

\begin{table}[h]
\centering\small
\begin{tabular}{>{\raggedright}p{3.1cm}cc>{\raggedright\arraybackslash}p{6.6cm}}
\toprule
defect & no relation through & first relations & content \\
\midrule
line $h_i\phi_i$, $p=1$ & $\vep^3$ & $\vep^4$: 4 & two mixing three and four loops, \eqref{eq:firstline}, two on four loops, the same for three values of the free coefficient of the inner product of order $\vep$; exact modulo a prime; at $\vep^5$ 33 at each of two zeros invariant under sign changes (42 at the two together), the same for five values of that coefficient, with the four-loop fixed-point equation not imposed; the number at $\vep^5$ is undetermined \\
surface $h_{ij}\phi_i\phi_j$, $p=2$ & order 3 & order 4: 1 & tested, holds; ten more at order 5 with it imposed; exact modulo a prime \\
cubic defect, $p=3$ & order 3 & order 4: 5 & four on $\lambda h^3$, one on two linear graphs of the same vacuum graph, among the four one on the ratio of two openings of one vacuum graph; tested, all hold, three as $0=0$; exact modulo a prime; 46 more at order 5, 41 of them exact modulo a prime, among them four on $h^5$, tested, all hold, two as $0=0$ \\
$h_{ij}\phi_i\phi_j$, $p=4$, cubic bulk & $\vep^{5/2}$ & $\vep^3$: 4 & combined over five zeros; tested, all hold, two as $0=0$; these two exact modulo a prime at the Lee--Yang zero \\
\bottomrule
\end{tabular}
\caption{Lowest order at which the gradient formula implies a relation among the coefficients of $\hb$ in minimal subtraction which does not hold graph by graph, and the relations of the next order. The counts are for four fields, and for the line in floating point for five. They are for random values of the coefficients of lower order allowed by the lower orders, which are generic outside a proper algebraic subset, and they are combined over the stated zeros without a continuous stabiliser. They are found with computer assistance in floating point, and the entries marked exact modulo a prime are also computed exactly modulo two primes at algebraic zeros, which supports the count in characteristic zero without proving it. For the line the order is the power of $\vep$ at fixed $h$, for $p=4$ the power of $\vep$ with the cubic coupling counted as $\vep^{1/2}$, otherwise the degree in $h$ plus the power of $\vep$, and for the line the relations are those common to three values (at $\vep^4$) or five values (at $\vep^5$) of the free coefficient of the inner product of order $\vep$. The rows $p=3,4$ assume that the terms which the relevant sources add to $G'$ are graphs with two removed coupling vertices, and the cubic defect is regularised with fixed $p=3$. The relations marked tested hold with exact rational agreement for the coefficients of $\hb$ in minimal subtraction, which we identify with rational numbers from computations to 40, 50 or 60 digits.}
\label{tab:first}
\end{table}

For the line we use the two-loop values of~\cite[eq.~(2.22)]{Pannell:2023pwz}, and we find four relations at order $\vep^4$, in floating point with five fields and in exact arithmetic with four fields, with the three-loop fixed-point equation imposed. One of them reads
\begin{equation}
\beta_{g_9}-\beta_{g_{10}}+\tfrac12\mathsf F=0 \, , \qquad g_9=\lambda_{iapr}\lambda_{pbmn}\lambda_{rcmn}h_ah_bh_c \, , \quad g_{10}=\lambda_{ipmn}\lambda_{prab}\lambda_{rcmn}h_ah_bh_c \, ,
\label{eq:firstline}
\end{equation}
where $\mathsf F$ is a combination of five four-loop coefficients with the coefficients $1,-1,-1,-2,2$, and another equates one four-loop coefficient with twice another. The graphs $g_9$ and $g_{10}$ arise from the same vacuum graph, and $\beta_{g_9}=\beta_{g_{10}}$ is what the term of $\hb$ of these graphs needs to be a gradient with a constant inner product, so that the relation ties the deviation of the three-loop coefficients from this ratio to four-loop ones. The coefficient of the term $\lambda_{ijkl}h_kh_l$ of the inner product, which is of order $\vep$ at fixed $h$, is not fixed by the lower orders, and at order $\vep^4$ each of three values of this coefficient implies the same four relations. In the linear system the matrix which multiplies the unknown coefficients of the inner product does not contain this coefficient, and the other entries are of first degree in it. The relations at every value are therefore linear combinations of the relations at two of the sampled values, so that they lie in the space of these four relations, and they span it for all but finitely many values. Through order $\vep^4$ we find no linear relation among the three-loop coefficients, which is consistent with the remark of~\cite{CarrenoBolla:2023vrv} that in a generic scheme the coefficients from three loops on need not satisfy the relations which hold in the scheme of holography. Zeros with a larger symmetry imply fewer relations. At order $\vep^5$ we find 33 relations at each of two zeros invariant under sign changes of the fields and 42 at the two together, the same for five values of this coefficient, in floating point, but the four-loop fixed-point equation is not imposed and the equations of this order also constrain the three-loop coefficients, so that the number of relations at $\vep^5$ is undetermined.

For the surface with four fields the relation at order four reads
\begin{equation}
a\,\big(b_{\tilde\gamma hh}-2b_{h\tilde\gamma h}\big)-g_0\,\big(b_{\tilde\gamma\lambda h}-b_{\lambda\tilde\gamma h}\big)=-\tfrac12\,t_\gamma\,(s_2-2s_1) \, ,
\label{eq:firstsurf}
\end{equation}
where $g_0$, $a$, $s_1$, $s_2$ and $t_\gamma$ are the coefficients of $h^2$, $\lambda_{ijkl}h_{kl}$, $\lambda_{ijkl}(h^2)_{kl}$, $\lambda_{ikln}h_{ln}h_{kj}$ and $\tfrac12(\tilde\gamma h+h\tilde\gamma)$ with $\tilde\gamma_{ij}=\lambda_{iklm}\lambda_{jklm}$, and the $b$ are the coefficients of the graphs in which the self-energy $\tilde\gamma$ dresses the Gaussian term and the one-loop term, $b_{\tilde\gamma hh}$ and $b_{h\tilde\gamma h}$ of $\tilde\gamma hh$ and $h\tilde\gamma h$, and $b_{\tilde\gamma\lambda h}$ and $b_{\lambda\tilde\gamma h}$ of $\tilde\gamma_{ia}\lambda_{ajkl}h_{kl}$ and $\lambda_{ijab}(\tilde\gamma h)_{ab}$. With \eqref{eq:firstsurf} imposed on the lower coefficients we find ten relations at order five, in floating point at two zeros invariant under sign changes of the fields and at a zero without imposed symmetry, the same ten at the three, and exact modulo the primes with the same rational coefficients. One of them equates the coefficient of a graph with three bulk vertices and two couplings with one half of that of another. The other nine have right-hand sides fixed by the coefficients of orders three and four, which we take at random values allowed by the lower orders. At the zero of four decoupled Ising fixed points we find no relation at orders four and five.

We test \eqref{eq:firstsurf} against the coefficients of $\hb$ in minimal subtraction, with the defect term $\exp(-\int h_{ij}\phi_i\phi_j)$, so that $h$ has the sign opposite to that of section~\ref{sec:barefunctional} and equal to that of~\cite{Pannell:2024hbu,Diatlyk:2024ngd}, and in the couplings $h/\pi$ and $\lambda/(16\pi^2)$, in which the one-loop values of~\cite[eq.~(4.2)]{Pannell:2024hbu} give $g_0=a=1$ and the field anomalous dimension gives $t_\gamma=\tfrac16$. The rotation $\xi_*$ inside $\hb$ is an antisymmetric matrix built from the bulk couplings. We find that through three loops in the $\phi^4$ bulk and two loops in the cubic bulk each graph with two external legs and without a tadpole has an automorphism which exchanges the legs, so that its tensor with two field indices is symmetric, while the graphs with a tadpole vanish in the massless bulk. Hence $\xi_*$ vanishes at the orders of the tests below and the coefficients of minimal subtraction are those of $\hb$. The coefficients $b_{\tilde\gamma hh}$ and $b_{\tilde\gamma\lambda h}$, with the self-energy on an external line, vanish, since the counterterms are fixed by the finiteness of the kernel between full bulk propagators. For the other four we find
\begin{equation}
s_1=0 \, , \qquad s_2=-2 \, , \qquad b_{h\tilde\gamma h}=-\tfrac{13}{48} \, , \qquad b_{\lambda\tilde\gamma h}=-\tfrac38 \, .
\label{eq:surfvalues}
\end{equation}
We compute each of them with computer assistance in momentum space, as Laurent coefficients of products of Gamma functions to 60 digits, which we identify with rational numbers, and each has a second determination. For $b_{h\tilde\gamma h}$ we use position space, for $s_1$ and $s_2$ a mass regulator, and their sum agrees with the singlet value of~\cite[eq.~(3.14)]{Diatlyk:2024ngd}. The coefficient $b_{\lambda\tilde\gamma h}$ belongs to the bulk mass term, and the three-loop vector field of~\cite[eq.~(3.6)]{Osborn:2017ucf} gives the same value. The double poles agree with those which the renormalisation group predicts from the coefficients of lower order. With \eqref{eq:surfvalues} the left-hand side of \eqref{eq:firstsurf} is $\tfrac{13}{24}-\tfrac38=\tfrac16$ and the right-hand side is $-\tfrac1{12}(s_2-2s_1)=\tfrac16$, so that the relation holds with exact rational agreement. The test is sensitive to the assignment of the graphs. Exchanging $b_{h\tilde\gamma h}$ with $b_{\tilde\gamma hh}$ gives $-\tfrac{13}{48}-\tfrac38$ on the left, and exchanging $b_{\lambda\tilde\gamma h}$ with $b_{\tilde\gamma\lambda h}$ gives $\tfrac{13}{24}+\tfrac38$. We also inserted the values into the full linear system, in exact arithmetic modulo a prime, so that the transcription of \eqref{eq:firstsurf} is not used. The system is consistent with them, and it becomes inconsistent when $b_{h\tilde\gamma h}$ or $b_{\lambda\tilde\gamma h}$ is changed by $\tfrac1{48}$ or when the two graphs of either bracket are exchanged.

For the cubic defect with four fields the five relations at order four are homogeneous, and they are the same for random values of the coefficients of lower order allowed by the lower orders and for the computed values below. With these relations imposed we find 46 relations at order five in floating point at each of two zeros, and 41 of them exactly modulo the primes at a point of the zero set over the finite field. The other five, of which four involve only the graphs $\lambda^4h$ and one also two graphs $\lambda^2h^3$, are not implied at this point, which has a residual permutation symmetry, and we have not represented a zero without such a symmetry exactly. Four of the 46 involve only the coefficients of the graphs of order $h^5$ without bulk vertices, while their right-hand sides depend on coefficients of lower order. Zeros with a larger symmetry again imply fewer relations at order five, 16 at four decoupled Ising fixed points and 39 at the zero built from an Ising fixed point and the ${\rm O}(3)$ fixed point. At all these zeros the terms $\lambda_4$ and $\lambda_5$ of the bulk zero are random, since the four-loop fixed-point equation is not imposed. At order five they enter only through the linear term $\lambda_4h$, which is self-adjoint with respect to $\cG_0$ and gives no condition, and at the free zero random and vanishing $\lambda_4,\lambda_5$ give the same relations.

We test the relations of the cubic defect with fixed $p=3$, that is with codimension $q=1-\vep$ and $k=\tfrac32$, so that this defect is related to the cubic interface only through the $\vep$-expansion. In the couplings $h/(2\pi)$ and $\lambda/(16\pi^2)$, with the vertex $\tfrac1{3!}h_{ijk}\phi_i\phi_j\phi_k$, the one-loop vector field with fixed codimension is $-\tfrac12\vep h_{ijk}+(\lambda_{ijab}h_{abk}+2\text{ perms})-\tfrac14h_{iab}h_{jbc}h_{kac}$~\cite[eq.~(5.2)]{Pannell:2024hbu}, \cite[eq.~(2.15)]{Harribey:2024gjn}. In our regularisation we reproduced its terms of order $\vep^0$, and the linear term is $-\tfrac32\vep h_{ijk}$. The two-loop terms linear in $h$, symmetrised in $ijk$, are $\tfrac14\tilde\gamma_{ia}h_{ajk}$ from the field anomalous dimension, $-3$ times each of $h_{abi}\lambda_{acdj}\lambda_{bcdk}$ and $\lambda_{ijab}h_{acd}\lambda_{bcdk}$, zero for $\lambda_{ijab}\lambda_{abcd}h_{cdk}$, as in the potential vector field of the bulk~\cite[eq.~(3.6)]{Osborn:2017ucf}, and $\tfrac16\lambda_{ijkm}\lambda_{mabc}h_{abc}$. The last graph is one-particle reducible through a line which ends on the one-point function of $\phi$ that the defect induces, and the pole of its subgraph is proportional to the square of the momentum, which the propagator makes local. The bulk equation of motion fixes its coefficient independently, since for one field it makes $\phi^3|$ of the trivial defect a multiple of $\pr^2\phi|$ up to the redundant operator, with the dimension $\Delta_\phi+2$, and we also checked the value for four fields at a numerically found zero. In the labels of the ancillary files, with $c_n$ the coefficient of $(1,3)\#n$, the relations of order four read
\begin{equation}
c_0-2c_2-c_4+c_7-c_{10}+2c_{11}=0 \, , \qquad c_3=\tfrac12c_9 \, , \qquad c_5=2c_{13} \, , \qquad c_6=c_{13} \, , \qquad \beta_{(3,1)\#6}=\beta_{(3,1)\#17} \, ,
\label{eq:cubicrel}
\end{equation}
where the graphs and their coefficients are listed in table~\ref{tab:cubictest}.

\begin{table}[h]
\centering\small
\begin{tabular}{>{\raggedright}p{2.6cm}>{\raggedright}p{4.4cm}c>{\raggedright\arraybackslash}p{5.2cm}}
\toprule
graph & tensor & coefficient & second determination \\
\midrule
$(1,3)\#0$ & $h_{ija}\lambda_{abcd}h_{bce}h_{edk}$ & $-\tfrac38$ & Schwinger parameters \\
$(1,3)\#10$ & $\lambda_{ijab}h_{kac}h_{cde}h_{bde}$ & $-\tfrac38$ & \cite[eqs.~(A.4), (A.7)]{Harribey:2024gjn} with fixed codimension, no subdivergence \\
$(1,3)\#3$ & $\lambda_{abcd}h_{iab}h_{jce}h_{kde}$ & $\tfrac34$ & Schwinger parameters \\
$(1,3)\#9$ & $\lambda_{iabc}h_{abd}h_{dej}h_{cek}$ & $\tfrac32$ & second routing, Schwinger parameters \\
$(1,3)\#2$ & $h_{ija}h_{abc}\lambda_{bcde}h_{dek}$ & $0$ & power counting of a defect two-point subgraph \\
$(1,3)\#7$ & $h_{ija}h_{abc}h_{bde}\lambda_{deck}$ & $0$ & factorisation \\
$(1,3)\#4$, $\#11$ & bubble of two defect lines on the external leg of $\lambda$, resp.\ of $h$, in $\lambda_{ijab}h_{abk}$ & $0$ & finite \\
$(1,3)\#5$, $\#13$, $(3,1)\#17$ & scaleless subgraph & $0$ & -- \\
$(1,3)\#6$, $(3,1)\#6$ & separable & $0$ & -- \\
\bottomrule
\end{tabular}
\caption{Coefficients of $\hb$ in minimal subtraction at order four for the cubic defect with fixed $p=3$, in the couplings $h/(2\pi)$ and $\lambda/(16\pi^2)$, each multiplying its tensor symmetrised in $ijk$. The first determination is in momentum space with Gamma functions, and the determinations with Schwinger parameters and other routings of the momenta were made with separate code. A graph is separable when the removed vertex separates the vacuum graph.}
\label{tab:cubictest}
\end{table}

We computed the coefficients in momentum space, as Laurent coefficients of products of Gamma functions to 40 digits, which we identify with rational numbers. For each graph we choose a routing of one external momentum which makes the integral a product of Gamma functions and infrared finite, and we checked that the poles do not depend on the external momentum. The graphs with a bubble of two defect lines on one leg are finite after the subtraction of the one-loop counterterm, and the graphs which end on a one-point subgraph or contain a loop without external momentum are scaleless. Inserting the values we find
\begin{equation}
c_0-c_{10}=-\tfrac38+\tfrac38=0 \, , \quad c_2=c_4=c_7=c_{11}=0 \, , \qquad c_3-\tfrac12c_9=\tfrac34-\tfrac12\cdot\tfrac32=0 \, ,
\label{eq:cubictest}
\end{equation}
so that the two relations with nonzero terms hold with exact rational agreement, and the other three hold as $0=0$. The second relation is the ratio which a constant inner product requires for two openings of one vacuum graph, and its test compares two graphs of this vacuum graph whose subtracted integrals have the same residue, so that their coefficients differ only through the combinatorial factors $\tfrac32$ and $3$ of the graphs. With fixed codimension both coefficients vanish, so that this test has nonzero terms only with fixed $p$.

With the values of orders three and four inserted, the four relations of order five among the graphs $h^5$ read
\begin{equation}
\beta_{(0,5)\#0}=2\beta_{(0,5)\#4} \, , \qquad \beta_{(0,5)\#3}=2\beta_{(0,5)\#6} \, , \qquad \beta_{(0,5)\#n}-\beta_{(0,5)\#9}=-\tfrac3{64} \, , \quad n=2,5 \, .
\label{eq:cubich5}
\end{equation}
We find them exactly modulo the primes at a point of the zero set over the finite field and at the zeros built from Ising, ${\rm O}(2)$ and ${\rm O}(3)$ fixed points, and in floating point at the complex zeros. Among the coefficients of lower order which we varied, the right-hand sides depend on the individual coefficients of the first relation of \eqref{eq:cubicrel}, on the coefficient of the graph of order $h^3$ with a bubble on one leg and on the one-loop term $\lambda h$, and not on the two-loop terms linear in $h$. The graph $(0,5)\#9$ is the triangle with one side dressed by the bubble of two defect lines, which has no subdivergence, and we find $\beta_{(0,5)\#9}=\tfrac3{64}$ with fixed $p$ and with fixed codimension. The graphs $(0,5)\#0$ and $\#2$ end on a defect two-point subgraph through a line with fixed external momentum and vanish as $(1,3)\#2$, the graphs $(0,5)\#4$ and $\#5$ factorise through such a line into finite or subtracted subgraphs, $(0,5)\#3$ ends on a scaleless one-point subgraph and $(0,5)\#6$ is separable, so that all of them vanish. Hence the last two relations of \eqref{eq:cubich5} hold as $0-\tfrac3{64}=-\tfrac3{64}$, with exact rational agreement, and they test the same coefficient $\beta_{(0,5)\#9}$, while the first two hold as $0=0$. At the free bulk zero only the first two of them appear.

Harribey, Pannell and Stergiou give the two-loop terms of the multiscalar cubic interface for part of the graphs~\cite[eqs.~(A.2)--(A.7)]{Harribey:2024gjn}, with fixed codimension and $p=3-\vep$. Our integrals give this regularisation when only the dimensions are changed, and we compared the coefficients with fixed codimension, where each of their coefficients of a term with two permutations is multiplied by three, since such a term is a sum of three. Their one-loop terms and their two-loop terms linear in $h$, with the self-energy, the two graphs $\lambda^2h$ with the coefficient $-3$ and the bubble chain, agree with ours, and so do the graphs which they call $U_2$, $U_3$, $U_4$ and $I_2$, our $(1,3)\#12$, $(1,3)\#3$, $(1,3)\#10$ and $(0,5)\#9$, with the values $\tfrac34$, $0$, $-\tfrac38$ and $\tfrac3{64}$. The graphs $U_4$ and $I_2$ have no subdivergence and the same coefficients with fixed $p$, while $(1,3)\#12$ enters no relation of order four and $(1,3)\#3$ has the coefficient $\tfrac34$ with fixed $p$. For their graph $K_2$, our $(1,3)\#1$, which enters no relation of order four, we find $\tfrac3{32}$ in both regularisations, and in this normalisation their eqs.~(A.16) and (A.4) give $\tfrac3{32}$, and their eq.~(A.7) quotes $\tfrac3{16}$. Their eq.~(A.4) sets the coefficients of the graphs $K_3$ and $K_4$ equal, without values, and for these graphs, our $(1,3)\#7$ and $(1,3)\#0$, we find $0$ and $-\tfrac38$ in both regularisations. The test of the first relation of \eqref{eq:cubicrel} rests on $c_7=0$, since with equal coefficients $c_7=c_0$ its left-hand side would be $-\tfrac38$. Their eq.~(A.2) contains no term with the tensor $\lambda_{ijkm}\lambda_{mabc}h_{abc}$, and for the terms linear in $h$ they use the dimension $4-\vep-\Delta_\phi$ of the equation-of-motion operator for the cubic operator in the vector representation~\cite[sec.~2]{Harribey:2024gjn}. In our basis, with only $h_{ijk}\phi_i\phi_j\phi_k$ on the defect, this graph has the coefficient $\tfrac16$ and the restricted operator has the dimension $\Delta_\phi+2$. In~\cite[sec.~2]{Harribey:2024gjn} the defect operator $\pr_\perp^2\phi$ is regarded as essentially included in the cubic coupling through the bulk equation of motion, while our basis contains only the cubic coupling, and the coefficient $\tfrac16$ is the one which gives the dimension $\Delta_\phi+2$ in this basis.

At $p=4$ in the cubic bulk with four fields we take the one-loop values from the potential form of the bulk vector field~\cite[eqs.~(2.2), (2.3)]{Osborn:2017ucf}, with the quadratic term $\tfrac12h_{ij}\phi_i\phi_j$ added to the potential, and from the graph $d_{ijm}d_{mkl}h_{kl}$, which is one-particle reducible through a line ending on the one-point function of $\phi$ that the defect induces in the cubic bulk. With the bulk vertex $\tfrac16d_{ijk}\phi_i\phi_j\phi_k$ and in the couplings $h/\pi$ and $d/(4\pi)^{3/2}$ the terms of $\hb_{ij}$ linear in $h$ and of order $d^2$ are $-d_{ikm}h_{kl}d_{jlm}+(\gamma h+h\gamma)_{ij}+c_u\,d_{ijm}d_{mkl}h_{kl}$, with $\gamma_{ij}=\tfrac1{12}d_{ikl}d_{jkl}$ and $c_u=\tfrac16$, and with the defect term $\exp(-\int h_{ij}\phi_i\phi_j)$, for which the values below are given, the Gaussian term of order $h^2$ has the coefficient $g_0=1$. The factor $\tfrac12$ in the potential only serves to read off the linear terms, which do not depend on the normalisation of $h$. The pole of the bubble in the graph of $c_u$ is proportional to the square of the transverse momentum, which the propagator makes local, and we computed $c_u$ in momentum and in position space. For one field at the Lee--Yang zero it gives the restricted operator $\phi^2|$ of the trivial defect the dimension $\Delta_\phi+2$, which the bulk equation of motion requires, since $\phi^2$ is proportional to $\pr^2\phi$ up to the redundant operator, while $c_u=0$ would give $d-\Delta_\phi$. At order $\vep^3$ we find four relations, combined over five zeros with the bulk zero to two loops and with the same rational coefficients for 24 and 48 sample points, since a single zero can show fewer, with these in the span of the four. In the labels $(L,D)\#n$ of the ancillary files, with $L$ bulk and $D$ defect vertices, they read
\begin{align}
&\beta_{(2,2)\#2}=2\beta_{(2,2)\#8} \, , \qquad \beta_{(4,1)\#4}=\beta_{(4,1)\#16} \, , \label{eq:p4triv}\\
&\beta_{(2,2)\#3}-2\beta_{(2,2)\#4}-\tfrac1{12}\beta_{(2,2)\#5}+\tfrac16\beta_{(2,2)\#6}+g_0\big(\beta_{(4,1)\#8}-\beta_{(4,1)\#14}\big)=0 \, , \label{eq:p4ii}\\
&\beta_{(4,1)\#1}+\tfrac16\beta_{(4,1)\#2}-\beta_{(4,1)\#5}-\tfrac16\beta_{(4,1)\#17}-c_u\big(\beta_{(4,1)\#8}-\beta_{(4,1)\#14}\big)=0 \, , \label{eq:p4iii}
\end{align}
where $(2,2)\#8=u_iu_j$ with $u_i=d_{ikl}h_{kl}$ and the other graphs are listed in table~\ref{tab:p4test}. At the zero of four decoupled Lee--Yang fixed points, with coordinates in $\mathbb{Q}(\sqrt{-6})$, we find the two relations \eqref{eq:p4triv} exactly modulo the primes. We have not constructed an exact zero of the cubic bulk without a residual symmetry, so that \eqref{eq:p4ii} and \eqref{eq:p4iii} are found in floating point only.

\begin{table}[h]
\centering\small
\begin{tabular}{>{\raggedright}p{3.0cm}>{\raggedright}p{5.4cm}c>{\raggedright\arraybackslash}p{4.0cm}}
\toprule
graph & tensor & coefficient & second determination \\
\midrule
$(2,2)\#4$ & $h\tilde\gamma h$, here $\tilde\gamma_{ij}=d_{ikl}d_{jkl}$ & $-\tfrac29$ & position space \\
$(2,2)\#5$ & $\big((dhd)h\big)_{ij}$, $(dhd)_{ij}=d_{ikm}h_{kl}d_{jlm}$ & $2$ & mass regulator \\
$(2,2)\#6$ & $d_{iab}d_{jac}(hh)_{bc}$ & $-\tfrac12$ & mass regulator \\
$(4,1)\#14$ & $d_{iab}(\tilde\gamma h)_{bc}d_{jca}$ & $\tfrac7{36}$ & \cite[eq.~(2.4)]{Osborn:2017ucf} \\
$(4,1)\#1$ & $d_{ija}d_{abc}(\tilde\gamma h)_{bc}$ & $-\tfrac{11}{216}$ & position space \\
$(4,1)\#2$ & $d_{ija}d_{abc}d_{bde}d_{cdf}h_{ef}$ & $\tfrac19$ & independent code, Mellin--Barnes check of the kite \\
$(4,1)\#17$ & $d_{iab}d_{jbc}d_{mca}u_m$ & $0$ & factorisation into one-loop factors \\
$(2,2)\#3$, $(4,1)\#5$, $(4,1)\#8$ & self-energy on an external line & $0$ & -- \\
$(2,2)\#2$, $\#8$, $(4,1)\#4$, $\#16$ & separable or scaleless & $0$ & -- \\
\bottomrule
\end{tabular}
\caption{Coefficients of $\hb$ in minimal subtraction at order $\vep^3$ for $h_{ij}\phi_i\phi_j$ at $p=4$ in the cubic bulk, in the couplings $h/\pi$ and $d/(4\pi)^{3/2}$ with the defect term $\exp(-\int h_{ij}\phi_i\phi_j)$, with $g_0=1$ and $c_u=\tfrac16$. The first determination is in momentum space with Gamma functions, and for $(4,1)\#2$ the kite integral is reduced by integration by parts and checked against a Mellin--Barnes representation.}
\label{tab:p4test}
\end{table}

We test \eqref{eq:p4triv} to \eqref{eq:p4iii} against the coefficients in minimal subtraction. The graphs $(2,2)\#8$ and $(4,1)\#16$ are separable, and $(2,2)\#2$ and $(4,1)\#4$ contain a scaleless integral, so that \eqref{eq:p4triv} hold as $0=0$. The graphs with the self-energy on an external line vanish as for the surface. For the others table~\ref{tab:p4test} lists the coefficients, each with two determinations, which we computed as for the surface. Inserting them we find
\begin{equation}
\tfrac49-\tfrac16-\tfrac1{12}-\tfrac7{36}=0 \quad\text{in \eqref{eq:p4ii}} \, , \qquad -\tfrac{11}{216}+\tfrac1{54}+\tfrac7{216}=0 \quad\text{in \eqref{eq:p4iii}} \, ,
\label{eq:p4test}
\end{equation}
so that both relations hold with exact rational agreement. The test of \eqref{eq:p4iii} is sensitive to the one-loop value $c_u$, since the form of the relation at $c_u=0$, without its last term, gives $-\tfrac7{216}$ with the same coefficients. Note that $c_u=0$ is not a consistent subtraction, since the subdivergence of $(4,1)\#17$ then stays unsubtracted, so that this number only shows the sensitivity. In the full linear system in exact arithmetic modulo a prime, with random tensors and the fixed-point equations of the bulk at one and two loops imposed as an ideal, the values are consistent, and the system becomes inconsistent when $(2,2)\#4$, $(4,1)\#1$ or $(4,1)\#14$ is changed by $\tfrac1{216}$, when $c_u$ is set to zero, or when $(2,2)\#3$ is given the value of $(2,2)\#4$. The system tests only the difference of the coefficients of $(4,1)\#2$ and $(4,1)\#17$, which are both one-particle reducible.

Several relations contain separable graphs, such as the graph $u_iu_j$ above. The tensor of a separable graph belongs to a disconnected Feynman graph, which does not contribute to the connected vertex function, so that its coefficient vanishes in minimal subtraction. The one-particle reducible graphs through the one-point function of $\phi$, such as those of $c_u$ and of $\lambda_{ijkm}\lambda_{mabc}h_{abc}$, are connected and have nonzero coefficients. Separable graphs enter two of the four relations at $p=4$, two of the five at order four and 14 of the 46 at order five for the cubic defect in the basis of the ancillary files, and no relation for the surface. In the relations of lowest order which contain them, \eqref{eq:p4triv} and the relations $c_6=c_{13}$ and $\beta_{(3,1)\#6}=\beta_{(3,1)\#17}$ of \eqref{eq:cubicrel}, the other graph is scaleless, so that these relations hold as $0=0$ and do not test a nonzero coefficient.

The published coefficients enter as lower data, the two-loop vector fields of the line~\cite{Cuomo:2021kfm,Pannell:2023pwz}, the one-loop results for the multiscalar surface~\cite{Anataichuk:2025zoq,Pannell:2024hbu} and for the cubic defect~\cite{Harribey:2023xyv,Pannell:2024hbu,Harribey:2024gjn} and the one-loop values at $p=4$ above, while the singlet surface to four loops~\cite{Diatlyk:2024ngd} lies in case (a) of Proposition~\ref{prop:empty}. We have tested 14 relations in three examples, and all of them hold with exact rational agreement of the coefficients, which we computed with computer assistance to 40, 50 or 60 digits and identified with rational numbers. Seven of them have nonzero terms, the relation \eqref{eq:firstsurf} of the surface at order four, the relations \eqref{eq:p4ii} and \eqref{eq:p4iii} at $p=4$ at order $\vep^3$, the first two relations of \eqref{eq:cubicrel} of the cubic defect at order four and the last two relations of \eqref{eq:cubich5} at order five, and the other seven hold as $0=0$. The last two relations of \eqref{eq:cubich5} test the same coefficient $\beta_{(0,5)\#9}$, so that the seven give six independent checks. One of these, $c_3=\tfrac12c_9$, is the ratio which a constant inner product requires for two openings of one vacuum graph, and it holds since the two subtracted integrals have the same residue, so that five of the checks are not the ratio which a constant inner product requires for the openings of one vacuum graph. Among these five, the first relation of \eqref{eq:cubicrel} is tested on $c_0$, $c_7$ and $c_{10}$, three openings of one vacuum graph, and holds with $c_7=0\neq c_0$, against the ratio $c_0=c_7=c_{10}$ of a constant inner product. The relations themselves are computer-assisted, found in floating point and, except \eqref{eq:p4ii} and \eqref{eq:p4iii}, also exactly modulo two primes. These tests are consistency tests of the gradient formula at the lowest order at which it is a condition on $\hb$ beyond the symmetry of the graphs, for the cubic defect also at the next order on the graphs $h^5$, and at $p=3,4$ also of the assumed form of the inner product. The relations of the line at $\vep^4$, the ten relations at order five for the surface, the other 42 relations at order five for the cubic defect and the relations of higher order remain predictions. Their coefficients include, for the cubic defect, the other coefficients $\lambda^3h$ of order four and $\lambda^2h^3$ and $\lambda^4h$ of order five, coefficients of order five for the surface and three- and four-loop coefficients for the line, which are not in the literature that we know.

\section{Joint flow of bulk and defect couplings}
\label{sec:joint}

In this section the bulk couplings are not fixed at a zero, so that they run together with the defect couplings, and we consider the joint vector field. We use the notation of section~\ref{sec:nogo} for gradient formulas.

The joint flow is not needed to classify the conformal defects of a bulk theory in the infrared. Since the defect couplings do not enter the bulk vector field, the bulk couplings flow independently of the defect. When they reach a zero $g_*$ in the infrared, every endpoint of a joint flow is a zero of $\hb$ at $g_*$, which the flow of the defect couplings at fixed $g_*$ reaches from a suitable starting value.

The joint flow answers a different question. For a given defect of the theory in the ultraviolet it determines at which of these zeros the defect arrives. While the bulk couplings run they drive the defect couplings, and the values which the defect couplings have when the bulk arrives at $g_*$ select the basin of attraction. A function which decreases along the joint flow would relate the defects of the ultraviolet bulk theory to those of the infrared one, which a potential at a fixed bulk zero cannot do. When the bulk also flows, the boundary entropy~\cite{Green:2007wr,Sato:2020upl}, the defect anomaly $b$~\cite{Shachar:2024ubf,Arav:2024exg} and defect free energies and entanglement entropies~\cite{Arav:2024wyg,Conti:2025wwf} can increase along the flow, and a decreasing combination of bulk and defect anomalies has been conjectured from holographic examples~\cite{Arav:2024exg}. We are not aware of an analysis of whether the joint flow is a gradient flow. Apart from these applications, a joint gradient formula with a regular potential and a regular inner product is a condition on the two vector fields, which can in principle imply relations among their coefficients beyond those of the gradient formulas at the bulk zeros.

\subsection{Joint space}
\label{sec:ngjoint}

On the joint space of the couplings $x=(g^\alpha,h^a)$ the vector field $\mathsf v=(\hB(g),\hb(g,h))$ is triangular. In this section we assume $\hb(g,0)=0$, so that the bulk couplings do not generate defect couplings. This holds in the setting except at the boundaries of the sextic bulk with Neumann fields (section~\ref{sec:codimbdy}), which we exclude here. We call $\cG_{ab}$ the defect block and $\cG_{\alpha a}$ the mixed block of a joint inner product. A change of scheme $g'=g'(g)$, $h'=h'(g,h)$ acts on the defect block of $\cG_0$ by congruence with an invertible matrix, so that its vanishing does not depend on the scheme. The bulk gradient formula of~\cite{Reehorst:sphere} in its instance with a regular potential, extended by $\cG_{ab}=\cG_{a\alpha}=0$, is a joint gradient formula with a vanishing defect block.

\begin{lemma}[Order zero]
\label{lem:jzero}
Let $\mathsf v=(\hB,\hb)$ be regular without terms of order zero and one in $(x,\vep)$ jointly, with $\mathsf v(0)=0$, $\hB$ independent of $h$ and $\hb(g,0)=0$, so that its term of order two reads
\begin{equation}
\hB^{[2]\gamma}=-\vep\mathsf L^\gamma{}_\alpha g^\alpha+\tfrac12\mathsf B^\gamma{}_{\alpha\beta}g^\alpha g^\beta \, , \qquad \hb^{[2]c}=-\vep\mathsf K^c{}_bh^b+(\mathsf A_\alpha)^c{}_bg^\alpha h^b+\mathsf C^c{}_{bd}h^bh^d \, ,
\label{eq:jtwo}
\end{equation}
with constant $\mathsf L$, $\mathsf K$, $\mathsf B$, $\mathsf A_\alpha$ and $\mathsf C$, symmetric in the lower indices, where $\mathsf K$ is the matrix called $\mathsf L$ in Lemma~\ref{lem:ngcurl}. Let $(\tilde\Pi,\cG)$ be a regular joint gradient formula, and let $X_{\alpha a}=\cG_{0\alpha a}$ and $H_{ab}=\cG_{0ab}$ be the mixed and the defect blocks of $\cG_0$. Then
\begin{equation}
H_{ab}\pr_\alpha\hb^{[2]b}=X_{\alpha b}\pr_a\hb^{[2]b}-X_{\beta a}\pr_\alpha\hB^{[2]\beta} \, ,
\label{eq:jmixed}
\end{equation}
which is equivalent to the three equations
\begin{equation}
\mathsf L^{\rm T}X=X\mathsf K \, , \qquad X_{\beta a}\mathsf B^\beta{}_{\alpha\gamma}=X_{\alpha b}(\mathsf A_\gamma)^b{}_a \, , \qquad H_{ab}(\mathsf A_\alpha)^b{}_c=2X_{\alpha b}\mathsf C^b{}_{ac} \, .
\label{eq:jthree}
\end{equation}
(i) If the first two equations have only the solution $X=0$, the mixed block of $\cG_0$ vanishes. The first equation alone has only this solution when $\mathsf L$ and $\mathsf K$ have no common eigenvalue, and for $\mathsf L={\rm diag}(k_\alpha)$ and $\mathsf K={\rm diag}(k_a)$ it gives $X_{\alpha a}=0$ whenever $k_\alpha\neq k_a$, so that only the entries of equal weight remain as unknowns of the second equation. (ii) If the mixed block of $\cG_0$ vanishes, then $H\mathsf A_\alpha=0$ for every $\alpha$, so that $H$ vanishes on the vectors $\pr_\alpha\hb^{[2]}=\mathsf A_\alpha h$ and their sums, and $H=0$ when the images of the matrices $\mathsf A_\alpha$ span all defect directions.
\end{lemma}

\begin{proof}
By the proof of Lemma~\ref{lem:ngcurl}, which applies to every regular vector field without terms of order below two, $\cG_0\mathsf v^{[2]}$ is closed. Its component $(\alpha,a)$ reads $\cG_{0aD}\pr_\alpha\mathsf v^{[2]D}=\cG_{0\alpha D}\pr_a\mathsf v^{[2]D}$, with $D$ running over all couplings, and since $\pr_a\hB=0$ this is \eqref{eq:jmixed}. Both sides of \eqref{eq:jmixed} are linear in $(g,h,\vep)$, and the coefficients of $\vep$, $g^\gamma$ and $h^c$ give the three equations \eqref{eq:jthree}, where the left-hand side contributes only to the last one since $\hb^{[2]}$ has no term $\vep g$ or $gg$. For (i), the first equation is a Sylvester equation, which has only the solution zero when $\mathsf L^{\rm T}$ and $\mathsf K$ have no common eigenvalue, and for diagonal matrices it reads $(k_\alpha-k_a)X_{\alpha a}=0$. For (ii), the third equation with $X=0$ gives $H\mathsf A_\alpha=0$ for all $\alpha$.
\end{proof}

For couplings of equal weight the first equation of \eqref{eq:jthree} is empty, and the lemma gives $\cG_0={\rm diag}(P,0)$, with a bulk block $P$, when the second equation has only the solution $X=0$ and the images of the matrices $\mathsf A_\alpha$ span all defect directions. When a bulk and a defect coupling have different weights, the first equation removes their entry of the mixed block without a condition on the terms of order $x^2$. The lemma gives no condition on the defect block when the bulk couplings enter $\hb$ only beyond order two, that is $\mathsf A_\alpha=0$, as for the line $h_i\phi_i$ in multiscalar $\phi^4$ theory, where they enter through the term $\lambda_{ijkl}h_jh_kh_l$ and, at two loops, through the anomalous dimension of $\phi$, both of order at least three, and for $h_{ij}\phi_i\phi_j$ at $p=4$ in the cubic bulk, where the terms linear in $h$ are of order $d^2$ (section~\ref{sec:firstconstraints}). It also does not force the defect block to vanish at special values of the coefficients, such as $N=-2$ and $N=-14$ for the singlet surface below.

Since the defect block of $\cG_0$ can vanish, we also consider joint formulas whose defect block starts at a higher order. We use a scaling $x=\vep^wu$ of the couplings with positive rational \emph{scaling exponents} $w_A$ and a rational $e>0$ such that $\mathsf v^A(\vep^wu)=\vep^{w_A+e}(v^A(u)+{\rm o}(1))$, where ${\rm o}(1)$ stands for terms with positive powers of $\vep$ and $v=(v_g(u_g),v_h(u_g,u_h))$ is a polynomial vector field which does not depend on $\vep$, the leading-order joint flow. For one-loop flows near the critical dimension all scaling exponents and $e$ are one. We call a regular joint formula \emph{nondegenerate at leading nonzero order} if for some $\mathsf k$ the defect block $\vep^{w_a+w_b-\mathsf k}\cG_{ab}(\vep^wu)$ has a limit at $\vep=0$ which is invertible at every zero of $v$, real or complex.

\begin{lemma}[Resonance]
\label{lem:jres}
Let $x_*$ be a zero of $\mathsf v$, with $J=\pr\mathsf v(x_*)$, $J_{gg}=\pr_g\hB$, $J_{hh}=\pr_h\hb$ and $C=\pr_g\hb$ at $x_*$, and let $e_\alpha$, $\alpha\in I$, be eigenvectors of $J_{gg}$ with the eigenvalue $\omega$. Let the defect directions be the sum $E\oplus E'$ of two subspaces which $J_{hh}$ maps into themselves, with $J_{hh}=\omega$ on $E$ and $J_{hh}-\omega$ invertible on $E'$ over the field of real Puiseux series, as when $J_{hh}$ is diagonalisable and its other eigenvalues differ from $\omega$ as series. Then every regular joint gradient formula has $\cG_{hh}(x_*)C_{\alpha,E}=0$ for $\alpha\in I$, where $C_{\alpha,E}$ is the component of $C_\alpha=Ce_\alpha$ in $E$. If some $C_{\alpha,E}\neq0$, then $\cG_{hh}(x_*)$ is degenerate to all orders, $\cG(x_*)$ is not definite and $J$ has a Jordan block.
\end{lemma}

\begin{proof}
By Proposition~\ref{prop:ngzero}(i) the matrix $\cG(x_*)J$ is symmetric, where $\pr_h\hB=0$. Its defect block gives $\cG_{hh}J_{hh}=J_{hh}^{\rm T}\cG_{hh}$, so that $\cG_{hh}(w,(J_{hh}-\omega)w')=0$ for $w\in E$ and $w'\in E'$, and hence $\cG_{hh}(E,E')=0$. Its mixed block gives $\cG_{hh}C+\cG_{hg}J_{gg}=J_{hh}^{\rm T}\cG_{hg}$, which contracted with $w\in E$ and $e_\alpha$, $\alpha\in I$, gives $\cG_{hh}(w,C_\alpha)=0$. Together these give $\cG_{hh}(x_*)C_{\alpha,E}=0$. If $C_{\alpha,E}\neq0$, the vector $(0,C_{\alpha,E})$ is isotropic for $\cG(x_*)$. With $z\in E'$ solving $(J_{hh}-\omega)z=C_\alpha-C_{\alpha,E}$ we find $(J-\omega)(e_\alpha-z)=C_{\alpha,E}$ and $(J-\omega)C_{\alpha,E}=0$, which is a Jordan block.
\end{proof}

The resonance is a bulk coupling and a defect coupling of equal dimension at a joint fixed point, that is $d-\Delta=p-\Dh$ for the dimensions $\Delta$ and $\Dh$ of the bulk and of the defect operator. At leading order $C_{\alpha,E}\neq0$ corresponds, in conformal perturbation theory around the joint fixed point, to the statement that the bulk operator contains the defect operator in its defect expansion.

We illustrate the two lemmas with the surface $h_{ij}\phi_i\phi_j$ in the ${\rm O}(N)$ model in $d=4-\vep$, with $\lambda/(16\pi^2)$ and $h/\pi$ as couplings and the defect term $\exp(-\int h_{ij}\phi_i\phi_j)$ as in section~\ref{sec:firstconstraints}. All couplings have $k=1$ and the scaling exponent one, and to one loop $\hB=-\vep\lambda+\tfrac13(N+8)\lambda^2$ and $\hb=-\vep h+\tfrac13({\rm tr}\,h+2h)\lambda+h^2$. We first take the singlet coupling $h_{ij}=h\delta_{ij}$, which the ${\rm O}(N)$ symmetry keeps singlet along the flow, with $\hb=-\vep h+\tfrac13(N+2)\lambda h+h^2+{\rm O}(3)$. Lemma~\ref{lem:jzero} with $\mathsf B=\tfrac23(N+8)$ and $\mathsf A_\lambda=\tfrac13(N+2)$ gives $\cG_0={\rm diag}(P,0)$ for $N\neq-2,-14$. On the slice of a bulk zero, where $\hB=0$, the potential of every regular joint formula then has the gradient $\cG_{hh}\hb$ in $h$, which is of order at least three. Under the premises of Proposition~\ref{prop:low} the gradient of $\Pi'$ of Theorem~\ref{thm:main} has the term $\varpi_2c(0)\hb^{[2]}$ of order two, which is nonzero for $\varpi_2c(0)\neq0$. Hence $\Pi'$ is not the restriction of the potential of a regular joint formula, while this argument does not exclude $\vep\Pi'$.

\begin{remark}[Singlet surface on the joint space]
\label{rem:jsinglet}
Let $\mathsf v=(\hB(\lambda),\hb(\lambda,h))$ be regular, with $\mathsf v(0)=0$, the terms linear in the couplings equal to $-\vep(\lambda,h)$, $\hB=-\vep\lambda+\mathsf b\lambda^2+{\rm O}(3)$ and $\hb=-\vep h+\mathsf a\lambda h+\mathsf ch^2+{\rm O}(3)$, and with $\mathsf a\neq0$, $\mathsf b\neq0$ and $2\mathsf b\neq\mathsf a$. Then the term of order zero of every regular joint gradient formula is ${\rm diag}(P,0)$, and for every $P$ a regular joint gradient formula with this term exists. For $\mathsf c\neq0$ it can be chosen such that the term of order one of its defect block, in the variables $\lambda=\vep u$ and $h=\vep w$, is positive at the zeros of the leading-order joint flow, of which there are four for $\mathsf a\neq\mathsf b$. Since this holds for every $\mathsf v$ with these terms, the joint formula implies no relation among the coefficients of $\mathsf v$. For the singlet surface in the ${\rm O}(N)$ model $\mathsf a=\tfrac13(N+2)$, $\mathsf b=\tfrac13(N+8)$ and $\mathsf c=1$, and the conditions hold for $N\neq-2,-8,-14$.
\end{remark}

\begin{proof}
The term of order zero follows from Lemma~\ref{lem:jzero} with $\mathsf L=\mathsf K=1$, $\mathsf B=2\mathsf b$ and $\mathsf A_\lambda=\mathsf a$, and ${\rm diag}(P,0)\mathsf v$ is closed since $\hB$ does not depend on $h$. In the variables $\lambda=\vep u$, $h=\vep w$ the closedness at order $k\geq1$ reads $d(\cG^{(k)}v)=r_k$, with $v=(-u+\mathsf bu^2,-w+\mathsf auw+\mathsf cw^2)$, a symmetric matrix $\cG^{(k)}$ of polynomials of degree at most $k$ and a two-form $r_k$ of degree at most $k+1$ fixed by the lower orders, which vanishes at $u=w=0$ since the terms of $\mathsf v$ beyond $v$ vanish to second order at $x=0$. The map $\cG\mapsto d(\cG v)$ is onto these two-forms. Indeed, the entry $\cG_{uu}$ gives $u(1-\mathsf bu)$ times all polynomials of degree at most $k-1$, modulo which every monomial reduces to $w^j$ or $uw^j$. The entry $\cG_{ww}=D(w)$ gives $\mathsf awD(w)$, the entry $\cG_{ww}=uD(w)$ gives $2\mathsf auwD(w)$ modulo these, and $\cG_{uw}=1$ gives $(2\mathsf b-\mathsf a)u-2\mathsf cw$. Hence every order can be solved, and the closed one-form $\cG\mathsf v$ is the gradient of a regular potential. For $\mathsf c\neq0$ the zeros of $v$ are $(0,0)$, $(0,\mathsf c^{-1})$, $(\mathsf b^{-1},0)$ and $(\mathsf b^{-1},(1-\mathsf a/\mathsf b)\mathsf c^{-1})$. The symmetric matrix $K$ with $K_{ww}=u-4/(3\mathsf b)$, $K_{uw}=(2\mathsf a+\mathsf b)(\mathsf bu-1)/(3\mathsf b\mathsf c)+w/3$ and $K_{uu}=(3\mathsf b-\mathsf a)(2\mathsf a+\mathsf b)w/(3\mathsf b\mathsf c)$ has $d(Kv)=0$, and $K_{ww}$ equals $-4/(3\mathsf b)$ at $u=0$ and $-1/(3\mathsf b)$ at $u=\mathsf b^{-1}$. Adding $-t\,{\rm sgn}(\mathsf b)K$ with a large real $t$ to a solution $\cG^{(1)}$ makes $\cG^{(1)}_{ww}$ positive at the four zeros, and the higher orders are solved as before.
\end{proof}

The inner product of the remark is positive at the four zeros. We now ask where the inner product of a regular joint gradient formula for the singlet surface can be positive definite. We call $\cG$ \emph{positive at leading order} at a point $(u,w)\in\mathbb R^2$ of the scaled couplings if at every point $x=\vep(u,w)+{\rm o}(\vep)$, with coordinates in the real Puiseux series, the entry $\cG_{\lambda\lambda}$ and the determinant of $\cG$ are positive in the ordered field of these series. By Sylvester's criterion, which holds in a real closed field, this is the positive definiteness of $\cG(x)$, and it is decided by the leading coefficients.

\begin{proposition}[Positivity of the singlet joint formula]
\label{prop:jpos}
Let $\mathsf v$ satisfy the conditions of Remark~\ref{rem:jsinglet}, with $\mathsf c\neq0$, let $(\tilde\Pi,\cG)$ be a regular joint gradient formula with $\cG_0={\rm diag}(P,0)$ and $P>0$, and let $g(u,w)$ be the coefficient of $\vep$ in $\cG_{hh}(\vep u,\vep w)$. (i) The function $g$ is affine and vanishes at the point
\begin{equation}
p_*=\Big(\frac4{3\mathsf b}\,,\ \frac{3\mathsf b-2\mathsf a}{3\mathsf b\mathsf c}\Big) \, .
\label{eq:jpospstar}
\end{equation}
If $g\neq0$, then at every $(u,w)$ with $g(u,w)<0$ the leading terms of $\cG_{hh}$ and of $\det\cG$ are negative, so that $\cG$ is not positive at leading order on the whole plane. (ii) There is a regular joint gradient formula with $g=0$ and
\begin{equation}
\cG_{hh}=\Big(\lambda-\frac{4\vep}{3\mathsf b}\Big)^2+\frac{\vep^2}{9\mathsf b^2}+{\rm O}(3) \, ,
\label{eq:jposq}
\end{equation}
and each such formula is positive at leading order on all of $\mathbb R^2$.
\end{proposition}

\begin{proof}
(i) By the proof of Remark~\ref{rem:jsinglet} the term of order one, in the scaled variables, solves $d(\cG^{(1)}v)=0$, since ${\rm diag}(P,0)\mathsf v$ is closed. Solving this linear equation we find a four-parameter family, with parameters $x_1$, $x_3$, $y_1$ and $y_2$,
\begin{equation}
\cG^{(1)}_{\lambda\lambda}=x_1u+x_3+\frac{3\mathsf b-\mathsf a}{\mathsf b}y_1w \, , \qquad \cG^{(1)}_{\lambda h}=y_1u+y_2w-\frac{y_1}{\mathsf b} \, , \qquad g=z_1u+z_2w+z_3 \, ,
\label{eq:jposone}
\end{equation}
where $\mathsf az_1=\mathsf cy_1+(\mathsf a-\mathsf b)y_2$, $\mathsf az_2=\mathsf c(3y_2-z_1)$ and $\mathsf az_3=z_1-y_2-2\mathsf cy_1/\mathsf b$. The coefficients of $y_1$ and of $y_2$ in $g$ are two affine functions, and both vanish at $p_*$. The map $(y_1,y_2)\mapsto(z_1,z_2)$ is invertible, so that $g\neq0$ has a nonzero linear part and is negative on an open half-plane. There $\cG_{\lambda\lambda}=P+{\rm O}(\vep)$, $\cG_{\lambda h}={\rm O}(\vep)$ and $\cG_{hh}=\vep g+{\rm O}(\vep^2)$, and thus $\det\cG=\vep Pg+{\rm O}(\vep^2)$.

(ii) With $g=0$ we have $y_1=y_2=0$ in \eqref{eq:jposone}, and the terms of order zero and one vanish except in $\cG_{\lambda\lambda}$, where they depend on $\lambda$ and $\vep$ only. Since $\hB$ does not depend on $h$, their products with $\mathsf v$ are closed, and the term of order two solves the homogeneous equation $d(\cG^{(2)}\mathsf v^{[2]})=0$, which does not involve the terms of $\mathsf v$ of order three. A direct computation shows that it is solved by $\cG^{(2)}_{hh}$ as in \eqref{eq:jposq} together with
\begin{equation}
\begin{aligned}
\cG^{(2)}_{\lambda h}&=\frac{(12\mathsf b^2\mathsf ch-17\mathsf a\mathsf b\vep-16\mathsf b^2\vep)\lambda-16\mathsf b\mathsf c\vep h+(17\mathsf a+16\mathsf b)\vep^2}{18\mathsf b^2\mathsf c} \, , \\
\cG^{(2)}_{\lambda\lambda}&=\frac{h\big((15\mathsf a+18\mathsf b)\mathsf b\mathsf ch+(17\mathsf a^2-35\mathsf a\mathsf b-48\mathsf b^2)\vep\big)}{18\mathsf b^2\mathsf c} \, .
\end{aligned}
\label{eq:jpostwo}
\end{equation}
The higher orders are solved as in the proof of Remark~\ref{rem:jsinglet}. At $x=\vep(u,w)+{\rm o}(\vep)$ we then find $\cG_{\lambda\lambda}=P+{\rm O}(\vep)$, $\cG_{\lambda h}={\rm O}(\vep^2)$ and $\cG_{hh}=\vep^2(f(u)+{\rm o}(1))$ with $f(u)=(u-4/(3\mathsf b))^2+1/(9\mathsf b^2)>0$, and $\det\cG=\vep^2(Pf(u)+{\rm o}(1))$ is positive.
\end{proof}

For the ${\rm O}(N)$ model $p_*=(4/(N+8),(N+20)/(3N+24))$, which for $N>-8$ lies in the quadrant $u,w>0$ of positive couplings. A defect block of order one is therefore positive only on a half-plane whose boundary passes through $p_*$, while the block \eqref{eq:jposq} of order two is positive on the whole plane of scaled couplings. With \eqref{eq:jposq} the differences of the potential between the two defects at the same bulk zero are of order $\vep^5$, two orders above the difference of order $\vep^3$ between the two bulk zeros. Note that the statement concerns points whose scaled coordinates have a finite limit, and it gives no bound which is uniform on the plane at a fixed real $\vep$, since the terms of order three of $\cG_{hh}$ can compete with \eqref{eq:jposq} when $h$ is much larger than $\vep$.

At the four zeros $(0,0)$, $(0,1)$, $(\mathsf b^{-1},0)$ and $(\mathsf b^{-1},\kappa)$ of the leading-order flow of the ${\rm O}(N)$ singlet for $N\neq-8$, with $\kappa=1-\mathsf a/\mathsf b=6/(N+8)$, the bulk and the defect exponents are $(-1,-1)$, $(-1,1)$, $(1,-\kappa)$ and $(1,\kappa)$ in units of $\vep$, so that they coincide at leading order at the first zero for all $N$, at the third for $N=-14$ and at the fourth for $N=-2$. At the first and the third zero $\pr_\lambda\hb$ vanishes to all orders, since $\hb(\lambda,0)=0$, and at the fourth its one-loop term $\mathsf ah$ vanishes for $N=-2$, so that these coincidences give no condition through Lemma~\ref{lem:jres} at leading order.

For the full matrix coupling with $N\geq2$, Lemma~\ref{lem:jzero} gives $\cG_0={\rm diag}(P,0)$ as well, since $\mathsf A_\lambda$ is invertible with the eigenvalues $\tfrac23$ and $\tfrac13(N+2)$, which differ from $\mathsf B=\tfrac23(N+8)$. At the joint zeros of the free bulk at which $h=h_1\mathsf E$ with a projector $\mathsf E$ of rank between one and $N-1$ the resonance gives the stronger statement that the defect block is degenerate to all orders.

\begin{corollary}[Matrix surface on the joint space]
\label{cor:jmatrix}
For $h_{ij}\phi_i\phi_j$ in the ${\rm O}(N)$ model with $N\geq2$, in the couplings of section~\ref{sec:firstconstraints}, in which the term of $\hb$ of order $h^2$ is $h^2$, let $\mathsf E$ be an orthogonal projector of rank between one and $N-1$ and $h_1=\vep+{\rm O}(\vep^2)$ the nonzero zero of the vector field of one coupling of the free defect. At the joint zero $(\lambda,h)=(0,h_1\mathsf E)$ every regular joint gradient formula has $\cG_{hh}(1-\mathsf E)=0$ to all orders, and none is nondegenerate at leading nonzero order.
\end{corollary}

\begin{proof}
We use an ${\rm O}(N)$-covariant scheme. In the free bulk the connected graphs with two external legs are chains of defect vertices, so that $\hb$ is a power series in the matrix $h$ with the linear term $-\vep h$, so that $J_{hh}$ preserves the blocks of the symmetric matrices defined by $\mathsf E$ and $1-\mathsf E$, with the eigenvalue $-\vep$ exactly on the matrices supported on $1-\mathsf E$ and eigenvalues which differ from $-\vep$ on the others, while $J_{gg}=-\vep$ at $\lambda=0$. The one-loop term $\tfrac13({\rm tr}\,h+2h)\lambda$ gives the component $\tfrac13({\rm tr}\,\mathsf E)\,h_1(1-\mathsf E)+{\rm O}(\vep^2)$ of $C$ in the resonant eigenspace, which is proportional to $1-\mathsf E$ to all orders by the invariance under the rotations which preserve $\mathsf E$, and Lemma~\ref{lem:jres} applies.
\end{proof}

Hence for the matrix surface the resonance excludes every regular joint formula which is nondegenerate at leading nonzero order.\footnote{The same degeneracy occurs at a joint zero with an interacting bulk, for the surface $h_{ij}\phi_i\phi_j$ with two fields in a bulk which at the zero is the product of the Ising theory of $\phi_1$ and the free theory of $\phi_2$, so that the coupling of $\phi_1^2\phi_2^2$ vanishes there, with $h_{22}$ at the nonzero zero of the free surface and $h_{11}=h_{12}=0$. If the counterterms of decoupled sectors and of products of their operators factorise, the coupling of $\phi_1^2\phi_2^2$ and $h_{11}$ share an exponent which no other defect coupling has, and the term $\lambda_{1122}h_{22}$ of $\hb_{11}$ feeds the first into the second.}

In these examples the resonance is a condition on the inner product at the joint zeros, which holds for every vector field with the stated symmetry and one-loop terms, and not a relation among the coefficients of the vector field.

The two lemmas differ in their reach. Lemma~\ref{lem:jzero} concerns regular formulas, in minimal subtraction or in schemes related to it by regular changes of coordinates, and it does not apply to potentials and inner products with poles in $\vep$, such as functions of $h/\vep$. The proof of Lemma~\ref{lem:jres} uses only the symmetry of $\cG\pr\mathsf v$ at the zero, which holds at fixed $\vep$ when $\tilde\Pi$ is twice and $\cG$ once differentiable there, also with poles in $\vep$, and a definite $\cG$ then makes $\pr\mathsf v$ self-adjoint and hence diagonalisable. The Jordan block is a property of the flow at the zero, which a change of coordinates that is differentiable with an invertible derivative there does not remove, and Lemma~\ref{lem:jres} with the proof of Corollary~\ref{cor:jmatrix} gives it as a formal series in $\vep$, so that at small fixed $\vep$ it excludes a real definite $\cG$ where these series converge.

\subsection{Joint monotone}
\label{sec:ngjointmono}

A function which decreases along the joint flow does not need a gradient formula. We use the scaling $x=\vep^wu$ and the leading-order joint flow $v$ of section~\ref{sec:ngjoint}, and $\mathsf v=dx/d\log\mu$ as for $\hb$ in Proposition~\ref{prop:ngsign}, so that a function which decreases towards the infrared has $\mathsf v\cdot\pr\Pi\geq0$. Let $\mathcal U$ be a compact set of scaled couplings $u$. We call a regular function $\Pi$ a \emph{monotone on $\mathcal U$} if at every point $x=\vep^wu(\vep)$, in the window $\vep^w\mathcal U$, where the components of $u(\vep)$ are real Puiseux series without negative powers whose value $u(0)$ at $\vep=0$ lies in $\mathcal U$, the series $\mathsf v\cdot\pr\Pi$ is nonnegative in the ordered field of real Puiseux series and vanishes only where $\mathsf v$ vanishes. This is a formal statement, in which the sign at each point is that of the leading coefficient, and we do not show the convergence of any series. Let $\mathsf v$ and $\Pi$ be polynomials in the couplings whose coefficients are algebraic functions of $\vep$, as for truncated vector fields together with polynomial potentials and inner products which satisfy the gradient formulas below exactly, and let $\mathcal U$ be semialgebraic, such as a box. Then the transfer principle for real closed fields turns the statement into an inequality: for $0<\vep<\vep_0$, where $\vep_0$ depends on $\mathsf v$, $\Pi$ and $\mathcal U$, the derivative $\mathsf v\cdot\pr\Pi$ is nonnegative on $\vep^w\mathcal U$ and vanishes only at zeros of $\mathsf v$. The order of a regular function $f$ in the scaling is the lowest power of $\vep$ in $f(\vep^wu)$. A regular symmetric matrix $M$ is positive at leading order on a set of scaled couplings if $\vep^{w_A+w_B}M_{AB}(\vep^wu)=\vep^{\mathsf o}(M^{\rm l}_{AB}(u)+{\rm o}(1))$ for some rational $\mathsf o$, as an identity of series in $\vep$ whose coefficients are polynomials in $u$, with $M^{\rm l}(u)$ positive definite on that set. Thus the coefficients below the order $\mathsf o$ vanish as polynomials, and only the positivity is tested on the set. We use this notion, with one power $\mathsf o$ for all entries, for the bulk and for the defect inner products, whose terms of order zero are definite and whose couplings have one scaling exponent in each block. Note that a joint inner product with a nonzero bulk entry of order zero and a defect block which starts at a higher order is never positive at leading order in this sense, and for it we use the notion before Proposition~\ref{prop:jpos}, the positivity of the leading terms of the bulk entry and of the determinant. We write $\mathcal U_{\rm b}$ for the projection of $\mathcal U$ to the bulk couplings and $\mathcal U_j$ for the slice of $\mathcal U$ at a zero $u_j$ of $v_g$.

\begin{theorem}[Joint monotone]
\label{thm:jmono}
Let the scaling exponents and $e$ be integers, and assume the following conditions.
\begin{enumerate}
\item The bulk has a regular gradient formula $\pr_g\Pi_{\rm b}=\cG_{\rm b}\hB$ with $\cG_{\rm b}$ positive at leading order on $\mathcal U_{\rm b}$.
\item At each real zero $g_*^j$ of $\hB$ with leading term $u_j$ in $\mathcal U_{\rm b}$ the defect has a regular gradient formula $\pr_h\Pi'_j=G'_j\hb(g_*^j,\cdot)$, with $s_jG'_j$ positive at leading order on $\mathcal U_j$ for a sign $s_j$, and with $\Pi'_j(0)=0$.
\item The zeros of $v_g$ in $\mathcal U_{\rm b}$ are nondegenerate.
\end{enumerate}
Then there are a function $S$ and an integer $\rho_0$ such that for every integer $\rho\geq\rho_0$ and every real $\nu>0$ the function $\Pi_\nu=\Pi_{\rm b}+\nu\vep^\rho S$ is regular and a monotone on $\mathcal U$. On the slice $g=g_*^j$ we have $S=s_j\Pi'_j$ and $\pr_gS=0$, so that there $\Pi_\nu=\Pi_{\rm b}(g_*^j)+\nu\vep^\rho s_j\Pi'_j(h)$ and $\pr\Pi_\nu=(0,\nu\vep^\rho s_jG'_j\hb)$.
\end{theorem}

\begin{proof}
Since they are nondegenerate, the zeros of $v_g$ in the compact set $\mathcal U_{\rm b}$ are isolated and hence finitely many, $u_1,\dots,u_n$. If there is none, we take $S=0$, and $\Pi_\nu=\Pi_{\rm b}$ is a monotone on $\mathcal U$, since $v_g$ does not vanish on $\mathcal U_{\rm b}$ and the leading term of $\cG_{\rm b}$ is positive definite there. Let now $n\geq1$. By the implicit function theorem for formal series each $u_j$ is the leading term of a zero $g_*^j$ of $\hB$, which is real. Since the scaling exponents and $e$ are integers, its scaled coordinates $\tilde u_j=\vep^{-w}g_*^j$ are power series in $\vep$. The leading terms $u_i$ and $u_j$ differ for $i\neq j$, and we take the polynomials
\begin{equation}
\ell_j(u_g)=\prod_{i\neq j}\frac{(u_j-u_i)\cdot(u_g-\tilde u_i)}{(u_j-u_i)\cdot(\tilde u_j-\tilde u_i)}
\label{eq:jmonoell}
\end{equation}
in the scaled bulk couplings $u_g$, with the Euclidean scalar product, and $\ell_1=1$ for $n=1$. Each denominator is a power series in $\vep$ with the nonzero constant term $|u_j-u_i|^2$, so that the coefficients of $\ell_j$ are power series in $\vep$, and $\ell_j(\tilde u_i)=\delta_{ij}$. The polynomial $\mathsf q(y)=3y^2-2y^3$ has $\mathsf q(0)=0$, $\mathsf q(1)=1$ and $\mathsf q'(0)=\mathsf q'(1)=0$, and we take
\begin{equation}
S(g,h)=\sum_j\mathsf q\big(\ell_j(\vep^{-w}g)\big)\,s_j\Pi'_j(h) \, .
\label{eq:jmonoS}
\end{equation}
Each factor $\mathsf q(\ell_j(\vep^{-w}g))$ is a polynomial in $g$ of degree at most $3(n-1)$, and its coefficients have poles in $\vep$ of order at most $3(n-1)w_{\rm b}$, with $w_{\rm b}$ the largest bulk scaling exponent. Hence $\vep^\rho S$ is regular for $\rho\geq3(n-1)w_{\rm b}$. On the slice $g=g_*^j$ we have $\mathsf q(\ell_i)=\delta_{ij}$ and $\mathsf q'(\ell_i)=0$, so that $S=s_j\Pi'_j$ and $\pr_gS=0$ there, while $\hB=0$ gives $\pr_g\Pi_{\rm b}=\cG_{\rm b}\hB=0$. This proves the statement on the slices.

For the sign we write $\tilde v(u)=\vep^{-e-w}\mathsf v(\vep^wu)=v(u)+{\rm o}(1)$ and $\tilde b_j(u_h)=\vep^{-e-w}\hb(g_*^j,\vep^wu_h)$. Let $\mathsf o_j$ be the power with which $s_jG'_j$ is positive at leading order, and let $\tilde G'_j$ have the entries $\vep^{w_a+w_b-\mathsf o_j}G'_{j\,ab}(\vep^wu_h)$, so that $s_j\tilde G'_j=G^{\prime\,\rm l}_j+{\rm o}(1)$ with $G^{\prime\,\rm l}_j$ positive definite on $\mathcal U_j$. The rescaled defect potential $\tilde\pi_j(u_h)=\vep^{-\mathsf o_j-e}\Pi'_j(\vep^wu_h)$ has the gradient $\tilde G'_j\tilde b_j$, and since $\Pi'_j(0)=0$ it is a power series in $\vep$ whose coefficients are polynomials in $u_h$. With $\mathsf o=\min_j\mathsf o_j$ we set $\tilde t(u)=\vep^{-\mathsf o-e}S(\vep^wu)=\sum_j\vep^{\mathsf o_j-\mathsf o}\mathsf q(\ell_j(u_g))s_j\tilde\pi_j(u_h)$. Let $\mathsf o_{\rm b}$ be the power with which $\cG_{\rm b}$ is positive at leading order, let $\tilde\cG_{\rm b}$ have the entries $\vep^{w_\alpha+w_\beta-\mathsf o_{\rm b}}\cG_{{\rm b}\,\alpha\beta}(\vep^wu_g)$, and let $o_{\rm b}=\mathsf o_{\rm b}+e$, which is the order of $\Pi_{\rm b}-\Pi_{\rm b}(0)$. Then
\begin{equation}
\mathsf v\cdot\pr\Pi_\nu=\vep^{e+o_{\rm b}}\big(\tilde v_g\cdot\tilde\cG_{\rm b}\tilde v_g+\nu\vep^r\,\tilde v\cdot\pr\tilde t\big) \, , \qquad r=\rho+\mathsf o+e-o_{\rm b} \, ,
\label{eq:jmonoproof}
\end{equation}
where the leading term of $\tilde\cG_{\rm b}$ is positive definite on $\mathcal U_{\rm b}$. We choose $\rho_0\geq3(n-1)w_{\rm b}$ such that $r>0$ for $\rho\geq\rho_0$, so that $\nu\vep^r$ is positive and infinitesimal. All rescaled functions are power series in $\vep$ whose coefficients are polynomials in $u$, so that at a point $u(\vep)$ with $u(0)\in\mathcal U$ their values have no negative powers of $\vep$. In the following $|\cdot|$ is the Euclidean norm, and $c_i$ and $C$ are positive real numbers, which may depend on the point, since the sign is decided at each point separately. Let $u(0)\in\mathcal U$.

(1) If $v_g(u_g(0))\neq0$, the first term of \eqref{eq:jmonoproof} has a positive leading coefficient of order zero, and it dominates the second, since $\nu\vep^r$ is infinitesimal.

(2) If $u_g(0)=u_j$, let $\eta=u_g-\tilde u_j$, which vanishes or has positive order, and let $\tilde b=\tilde b_j(u_h)$ be the exact rescaled defect vector field on the slice at the defect couplings of the point. Since $\tilde v_g(\tilde u_j)=0$ and $\pr v_g(u_j)$ is invertible, we have $c_2|\eta|\leq|\tilde v_g|\leq C|\eta|$. In particular $g_*^j$ is the only zero of $\hB$ with the leading term $u_j$, also among the real Puiseux series. Since the leading term of $\tilde\cG_{\rm b}$ is positive definite at $u_j$, the first term of \eqref{eq:jmonoproof} is at least $c_1|\tilde v_g|^2\geq c_1c_2^2|\eta|^2$. Since $\ell_i(\tilde u_j)=\delta_{ij}$, we have $|\mathsf q(\ell_i)-\delta_{ij}|\leq C|\eta|^2$ and $|\mathsf q'(\ell_i)|\leq C|\eta|$, so that $|\pr_{u_g}\tilde t|\leq C|\eta|$ and $\pr_{u_h}\tilde t=\vep^{\mathsf o_j-\mathsf o}s_j\tilde G'_j\tilde b+R$ with $|R|\leq C|\eta|^2$. Since $\tilde v_h(\tilde u_j,u_h)=\tilde b$, also $\tilde v_h=\tilde b+R'$ with $|R'|\leq C|\eta|$. Since $u_h(0)$ lies in $\mathcal U_j$, condition 2 gives $\tilde b\cdot s_j\tilde G'_j\tilde b\geq c_3|\tilde b|^2$, and $|\tilde b|\leq C$. With $\nu_j=\nu\vep^{r+\mathsf o_j-\mathsf o}\leq\nu\vep^r$ these bounds give
\begin{equation*}
\nu\vep^r\,\tilde v\cdot\pr\tilde t\geq\nu_j\big(c_3|\tilde b|^2-C|\eta||\tilde b|\big)-\nu\vep^rC|\eta|^2\geq\tfrac12\nu_jc_3|\tilde b|^2-\nu\vep^r\Big(C+\frac{C^2}{2c_3}\Big)|\eta|^2 \, .
\end{equation*}
Since $\nu\vep^r$ is infinitesimal, we obtain
\begin{equation*}
\vep^{-e-o_{\rm b}}\,\mathsf v\cdot\pr\Pi_\nu\geq\tfrac12c_1c_2^2|\eta|^2+\tfrac12\nu_jc_3|\tilde b|^2 \, .
\end{equation*}
The right-hand side is nonnegative, and it vanishes only for $\eta=0$ and $\tilde b=0$, that is for $g=g_*^j$ and $\hb(g_*^j,h)=0$, where $\mathsf v$ vanishes.
\end{proof}

Conditions 1 and 2 are what the bulk gradient formula of~\cite{Reehorst:sphere} and Theorem~\ref{thm:main} provide when their inner products are definite at order zero and the bulk couplings, as well as the defect couplings, have equal scaling exponents, for the defect under the conditions stated after Proposition~\ref{prop:ngzero}, with $s_j$ the sign of $\varpi_pc(0)$. For rational scaling exponents, as for the cubic coupling at $p=4$, the zeros are series in $\vep^{1/m}$, and the proof of the theorem with $\vep^{1/m}$ in place of $\vep$, both in the formal implicit-function theorem and in the transfer, gives a function with the properties of a monotone which is a power series in the couplings and $\vep^{1/m}$. When $\mathsf v$, $\Pi_{\rm b}$ and the $\Pi'_j$ are polynomials whose coefficients are algebraic functions of $\vep$, the coordinates of the $g_*^j$ are algebraic as well, and so are the coefficients of $\Pi_\nu$, so that the transfer principle applies to it. Resonances do not obstruct a monotone, since the proof uses of the defect flow only its regularity and the gradient formulas on the slices, while by Lemma~\ref{lem:jres} they obstruct a gradient formula with a definite inner product. The monotone is the bulk potential plus $\vep^\rho$ times the defect potentials, continued off the slices by the factors $\mathsf q(\ell_j)$, which take the values zero and one at the bulk zeros and have a vanishing derivative there. In the couplings $x$ the function $S$ has coefficients with negative powers of $\vep$, since the zeros approach each other as $\vep\to0$, and the factor $\vep^\rho$ makes it regular.

Condition 3 says that no bulk exponent, that is no eigenvalue of $\pr v_g$, vanishes at a zero of $v_g$ in $\mathcal U_{\rm b}$. It ensures that each such zero is the leading term of a unique zero of $\hB$, that the polynomials $\ell_j$ have bounded coefficients in the scaled couplings, and that $|\tilde v_g|$ bounds the distance to the bulk zero from below. The last property absorbs the terms which arise when the bulk couplings move off a slice. The theorem makes no assumption on the zeros of the defect vector field. They can be degenerate, they need not be the leading terms of zeros of $\mathsf v$, several zeros of $\mathsf v$ can share one leading term, and they can form continuous families, such as orbits of a symmetry. Near a slice the sign is fixed by the bulk term and by the term $s_j\hb\cdot G'_j\hb$, which by condition 2 is positive wherever $\hb\neq0$. For the matrix surface of Corollary~\ref{cor:jmatrix} the zeros proportional to a projector $\mathsf E$ form orbits of ${\rm O}(N)$, along which some defect exponents vanish, and the theorem makes no assumption on them, at the free and at the interacting bulk zero. Condition 3 cannot be dropped from the construction. For one bulk and one defect coupling of scaling exponent one with $\hB=\lambda^2$ and $\hb=-\vep h+h^2+\lambda h$ there is one bulk zero, which is degenerate, and with unit inner products $\Pi_\nu=\lambda^3/3+\nu\vep^\rho(h^3/3-\vep h^2/2)$. At $h=\vep-\lambda/2$ we find $\mathsf v\cdot\pr\Pi_\nu=\lambda^4-\tfrac14\nu\vep^\rho(\vep-\lambda/2)^2\lambda^2$, which is negative for $\lambda=\vep^k$ with $2k>\rho+2$.

For the singlet surface in the ${\rm O}(N)$ model, in the couplings $\lambda=\vep u$ and $h=\vep w$ of Remark~\ref{rem:jsinglet}, the leading-order flow reads
\begin{equation}
v_g=-u+\mathsf bu^2 \, , \qquad v_h=-w+\mathsf auw+\mathsf cw^2 \, , \qquad \mathsf a=\tfrac13(N+2) \, , \quad \mathsf b=\tfrac13(N+8) \, , \quad \mathsf c=1 \, .
\label{eq:jsingletflow}
\end{equation}
For $N\neq-8$ it has the four zeros $(0,0)$, $(0,1)$, $(\mathsf b^{-1},0)$ and $(\mathsf b^{-1},\kappa)$, with $\kappa=1-\mathsf a/\mathsf b=6/(N+8)$, at which the bulk and the defect exponents are $(-1,-1)$, $(-1,1)$, $(1,-\kappa)$ and $(1,\kappa)$. The bulk exponents $\mp1$ do not vanish, so that condition 3 holds for every real $N$, and for $N=-8$ only the bulk zero $u=0$ remains. With one bulk and one defect coupling, conditions 1 and 2 hold with $\Pi_{\rm b}=\int_0^\lambda\hB\,d\lambda'$, $\Pi'_j=\int_0^h\hb(g_*^j,h')\,dh'$ and unit inner products, so that the theorem gives a monotone on every compact $\mathcal U$ for every regular vector field with the leading-order flow \eqref{eq:jsingletflow}, and no further condition on $N$, such as $N>-2$, enters. The same example shows how a defect zero becomes degenerate. As $N\to\infty$ we have $\kappa\to0$, and in the variable $\bar u=\mathsf bu$ the leading-order flow $(-\bar u+\bar u^2,-w+(\mathsf a/\mathsf b)\bar uw+w^2)$ tends to $(-\bar u+\bar u^2,-w+\bar uw+w^2)$. At the interacting bulk zero $\bar u=1$ the two defect zeros $w=0$ and $w=\kappa$, with the exponents $\mp\kappa$, then merge into the double zero of $w^2$, so that in the limit the defect coupling is marginal at leading order there. The theorem applies also to every regular vector field with this limiting leading-order flow, since its bulk zeros $\bar u=0$ and $\bar u=1$ are nondegenerate.

\begin{remark}[Uncorrected defect potentials]
\label{rem:jnaive}
Let $D$ be regular with $\pr D(z)\neq0$ at a zero $z$ of $\mathsf v$ with leading term in $\mathcal U$ at which $J=\pr\mathsf v(z)$ is invertible. Then $\Pi_{\rm b}+c_DD$ is not a monotone on $\mathcal U$ for any constant $c_D\neq0$, whatever power of $\vep$ it contains. Indeed, if $\zeta=\pr\Pi(z)\neq0$ for a regular $\Pi$, the point $z-\vep^kJ^{-1}\zeta$, which has the leading term of $z$ for large $k$, gives $\mathsf v\cdot\pr\Pi=-\vep^k|\zeta|^2+{\rm O}(\vep^{2k-k_0})$ with $k_0$ independent of $k$, which is negative for large $k$, while $\pr\Pi_{\rm b}(z)=\cG_{\rm b}\hB(z)=0$. For the singlet surface, with $\mathcal U$ containing $(0,1)$, the defect potential at running bulk coupling, $D=\int_0^h\hb\,dh'$, has $\pr_hD=0$ at the joint zeros, while $\pr_\lambda D=\mathsf a\vep^2/(2\mathsf c^2)$ at leading order at the joint zero with $\lambda=0$ and $h=\vep/\mathsf c+{\rm O}(\vep^2)$.
\end{remark}

At the zeros the monotone of Theorem~\ref{thm:jmono} takes the values of the bulk potential, with the defect potential added at a relative order of at least $\vep^r$, which depends on the zero when the defect inner products at different zeros start at different orders. We read this as saying that at weak coupling it orders the joint zeros but adds no condition on which infrared defect a given ultraviolet defect reaches beyond those of the bulk and the defect gradient formulas.

\section{Theories without unitarity}
\label{sec:nonunitary}

In the setting of section~\ref{sec:defect} the free defect theory satisfies Properties~\ref{c:twopt}, \ref{c:exc} and~\ref{c:tensor} by Proposition~\ref{prop:free}, Lemma~\ref{lem:E} and Proposition~\ref{prop:tensors}(ii), whatever the value of the bulk zero, and the proofs of the formal part use these three statements only through the properties. In this section we apply Theorem~\ref{thm:flat} and Corollary~\ref{cor:flat} to theories in which the fixed point or the free theory is not unitary. A bulk zero at complex couplings stays in the setting (section~\ref{sec:complex}), for lines and surfaces a family whose coefficients are rational in a parameter inherits the gradient formula from its members at integer values (section~\ref{sec:continuation}), and for a free bulk which is not unitary the three properties are assumptions on its free data (section~\ref{sec:nonunitaryfree}). The inner product of the free defect $\varpi_pc_{ab}(0)$ is nondegenerate wherever Property~\ref{c:twopt} holds, and in a continued family away from isolated values of the parameter, but it can be indefinite.

\subsection{Complex couplings}
\label{sec:complex}

No premise of Theorem~\ref{thm:flat} refers to the value of $g_*$, since all coefficients are regular functions of the couplings evaluated at $g_*$. The reality which the bare form requires concerns the coefficients of the pure poles as power series in the couplings, not the values of the couplings, and the gradient formula is an identity between power series in the couplings, so that it holds at complex values of $g_*$ and of $h$ as well. The order of section~\ref{sec:defect}, and with it the notion of a definite inner product, is defined for real series, so that the statements on signs apply at a complex zero only where the inner product is real. For a single cubic scalar in $d=6-\vep$ with the interaction $\tfrac1{3!}g\phi^3$ the zero of the one-loop vector field $\hB=-\tfrac12\vep g-\tfrac34g^3/(4\pi)^3$ lies at $g_*^2=-\tfrac23(4\pi)^3\vep$, the Lee--Yang fixed point. The defect $h\phi^2$ at $p=4$ of Corollary~\ref{cor:cases}(ii) is covered there with the same premises, and its free data are those of a unitary scalar, so that $G'$ is definite at order zero, while at the Lee--Yang zero the bulk coupling $g_*$ is imaginary.

\subsection{Continuation in a parameter}
\label{sec:continuation}

\begin{proposition}[Continuation in a parameter]
\label{prop:cont}
Let $p\in\{1,2\}$, consider a family of theories labelled by $N$, and let $e_A$ be a basis, independent of $N$, of a family of couplings on which $\hb$ is tangent for every integer $N\geq2$. Let every coefficient of $L_h$, of $\hb$, of $\cW_F$ and of $\Lambda_{ab}$, pulled back to the family, be a rational function of $N$ without poles at the integers $N\geq2$, and let the premises of Corollary~\ref{cor:cases}(i) hold for infinitely many integers $N$. Then for every complex $N$ away from the poles the pulled-back formal power series $\Pi'$, $G'_{AB}=e^a_AG'_{ab}e^b_B$ and $\hb^A$ satisfy $\pr_A\Pi'=G'_{AB}\hb^B$, with $\Pi'$ and $G'$ regular and $G'$ symmetric.
\end{proposition}

\begin{proof}
At integer $N$ the gradient formula of Corollary~\ref{cor:cases}(i) restricts to the family, since $\hb^b=e^b_B\hb^B$ there. For $p\leq2$ there are no even sources, so that $\Pi'=\Pi_F$ and $G'=G$ are built from $\hb$, $\cW_F$ and $\Lambda_{ab}$ by \eqref{eq:PiG}, and their coefficients are rational functions of $N$ without poles at the integers $N\geq2$. The coefficients of $\pr_A\Pi'-G'_{AB}\hb^B$ and of $G'_{AB}-G'_{BA}$, and those of the negative powers of $\vep$ in $\Pi'$ and $G'$, are rational functions of $N$ which vanish at infinitely many integers, and therefore identically.
\end{proof}

For the ${\rm O}(N)$ model with an invariant bulk coupling and defect couplings invariant under ${\rm O}(m)\times{\rm O}(N-m)$, the condition on the coefficients holds by the following lemma. For $p\geq3$ the scheme of Theorem~\ref{thm:flat} also redefines the even sources, and we have not shown that these constructions stay inside an $N$-independent family, so that we do not state the continuation there.

\begin{lemma}[Rationality in $N$]
\label{lem:polyn}
Let $p\in\{1,2\}$, consider the ${\rm O}(N)$ bulk with the coupling $\lambda_{ijkl}=\tfrac\lambda3(\delta_{ij}\delta_{kl}+\delta_{ik}\delta_{jl}+\delta_{il}\delta_{jk})$, and let the defect couplings be $h_i=he_{1,i}$ for the line and invariant under ${\rm O}(m)\times{\rm O}(N-m)$ for the surface, with $m$ fixed. Then at fixed $\lambda$ every coefficient of $L_h$, $\hb$, $\cW_F$, $\Lambda_{ab}$, $\Pi'$ and $G'$, pulled back to the ansatz, is a polynomial in $N$, and at the bulk zero $g_*$ every coefficient of $\hb$, $\cW_F$, $\Lambda_{ab}$, $\Pi'$ and $G'$ is a rational function of $N$ whose denominator is a power of $N+8$.
\end{lemma}

\begin{proof}
We note that each graph is an integral which does not depend on $N$ times a contraction of Kronecker symbols, of the projector onto the first $m$ components and of $e_1$, in which each closed index loop gives $m$, $N-m$ or a number independent of $N$. The symmetry maps invariant couplings to invariant ones, so that the counterterms of minimal subtraction stay in the ansatz, and they are obtained from the poles of graphs by additions and multiplications. The inversion of $\pr_hh_0$ in Lemma~\ref{lem:vecfield} is a formal power series in the couplings with polynomial coefficients. At the zero we write $\lambda_*/(16\pi^2)=\sum_k\vep^k\lambda_k$, so that $\lambda_1=3/(N+8)$, and in the equation of order $\vep^k$ the coefficient of $\lambda_k$ is $-1+\tfrac23(N+8)\lambda_1=1$, so that $\lambda_k$ is a polynomial in $N$ and in the lower $\lambda_l$. Hence $\lambda_k$ is a polynomial in $N$ divided by a power of $N+8$, and the coefficient of $\vep^k$ of every quantity at $g_*$ collects finitely many orders in $\lambda$.
\end{proof}

Given the lemma and Corollary~\ref{cor:cases}(i) for every integer number of fields, the gradient formula for the line $h\phi_1$ and for surface couplings $h_{ij}\phi_i\phi_j$ in an invariant ansatz holds at non-integer and negative $N$. For an ${\rm O}(N)$-invariant defect every connected vacuum graph contains a closed index loop, so that $\cW_F$, $\Pi'$ and $G'$ are divisible by $N$, and $\Pi'/N$ and $G'/N$ satisfy the same formula and stay nondegenerate at $N=0$.

\begin{proposition}[Surface defect of the ${\rm O}(N)$ model]
\label{prop:On}
Consider the surface defect of the ${\rm O}(N)$ model in $d=4-\vep$ with the bulk interaction $\tfrac{\lambda}{4!}(\phi\cdot\phi)^2$ and the defect couplings $h_{ij}={\rm diag}(h_1,h_2,\dots,h_2)$, with the one-loop vector field
\begin{equation}
\hb^1=-\vep h_1-\frac{h_1^2}\pi+g\big(3h_1+(N-1)h_2\big) \, , \qquad \hb^2=-\vep h_2-\frac{h_2^2}\pi+g\big(h_1+(N+1)h_2\big) \, ,
\label{eq:Onbeta}
\end{equation}
where $g=\lambda/(48\pi^2)$, the defect enters as $\exp\int h_{ij}\phi_i\phi_j$, and $g$ is either a parameter or the zero $g_*=\vep/(N+8)$ with $N\neq-8$. Every gradient formula $\pr\tilde\Pi=\cG\hb$ for this vector field with regular $\tilde\Pi$ and $\cG$ has $\cG_0=A\,{\rm diag}(1,N-1)$ with a constant $A$, up to congruence under a regular change of coordinates, which is indefinite for $N<1$ and $A\neq0$.
\end{proposition}

\begin{proof}
The vector field \eqref{eq:Onbeta} starts at order two, with a parameter $g$ counted like $\vep$, so that by Lemma~\ref{lem:ngcurl} the matrix $\cG_0\,\pr\hb$ must be symmetric for all $h$ and $\vep$, and for all $g$ or at $g=g_*\neq0$. We write $\cG_0=\big(\begin{smallmatrix}A&C\\C&D\end{smallmatrix}\big)$. The terms linear in $h$ give $C=0$, and the terms with $g$ give $D=A(N-1)$. A change of coordinates whose nonlinear part is of order two leaves the term of order two of $\hb$ unchanged up to its linear part, under which $\cG_0$ transforms as a bilinear form.
\end{proof}

We computed \eqref{eq:Onbeta} from the pole coefficients of the regulated integrals with explicit tensors for $N=2,\dots,7$, and its linear part at $h=0$ reproduces the one-loop anomalous dimensions $(N+2)g$ and $2g$ of the singlet and traceless bilinears (appendix~\ref{app:checks}). The inner product of the free defect, $\varpi_2c_{ab}(0)$ with $c_{ab}(0)=\tfrac1{8\pi^4}{\rm diag}(1,N-1)$, has this form, as Proposition~\ref{prop:On} requires. For $N<1$ this inner product is indefinite, as Proposition~\ref{prop:On} requires of every inner product with a nonzero term of order zero, and for part of this range the following test shows directly that no inner product definite at order zero exists. At a real zero of a real vector field, a gradient formula whose inner product is real and definite at order zero makes the stability matrix $\pr\hb$ self-adjoint with respect to a definite form, so that its eigenvalues, which give the scaling dimensions of the defect operators at the defect fixed point, are real, to all orders and already at leading order (Proposition~\ref{prop:ngzero}(ii)). At the Wilson--Fisher zero $g_*=\vep/(N+8)$ the one-loop equations $\hb=0$ can be solved in closed form. In the variables $h_i=\pi\vep x_i$ their difference gives $x_1=x_2$ or $x_1+x_2=-(N+6)/(N+8)$. On the first branch the zeros are $x_1=x_2=0$ and $x_1=x_2=-6/(N+8)$, and the eigenvalues of $\pr\hb$ are real. On the second branch $T=(N+8)(x_1-x_2)$ takes the values $2-N\pm2\sqrt{10-N}$, which are real for $N\leq10$, and the discriminant of the characteristic polynomial of $\pr\hb$ is $\vep^2\big[(2-N-2T)^2+4(N-1)\big]/(N+8)^2$. It is negative exactly for the lower sign and $N_-<N<N_+$, where $N_-\approx-38.37$ and $N_+\approx-9.13$ are the two real roots of $N^4+32N^3-320N^2-2304N+23040$. For these $N$ the vector field therefore has a real zero at which the eigenvalues of $\pr\hb$ are complex conjugate, for instance $(2.5\pm0.76\,i)\vep$ at $h\approx-\pi\vep(1.764,0.236)$ for $N=-10$, that is a real defect fixed point with complex scaling dimensions. No gradient formula with an inner product definite at order zero can hold there, in agreement with Proposition~\ref{prop:On}, which makes every inner product whose term of order zero is nonzero indefinite for $N<1$. For $N>1$, where $\cG_0$ is definite, the discriminant is positive and all real zeros have real eigenvalues. At $N=0$ the linearisations at the trivial defect and at the zero $h=-\tfrac34\pi\vep(1,1)$ have a double eigenvalue with a Jordan block. These are one-loop statements, obtained in closed form with computer algebra, and the window likely moves at higher orders. An indefinite inner product thus allows complex and logarithmic scaling dimensions at a real zero of $\hb$, and with an indefinite $G'$ the potential need not change monotonically along the flow, since $\hb\cdot\pr\Pi'=\hb G'\hb$ has no sign.

\subsection{Degenerate two-point matrices}
\label{sec:degenerate}

In the proof of Proposition~\ref{prop:flat} the variation of a source at the order under study enters only through $c_y(\vep)$ applied to its Laurent coefficients, and all other terms are regular. For invertible $c_y(0)$ this makes the variation regular. For a degenerate $c_y(0)$ we use the following algebra.

\begin{lemma}[Degenerate two-point matrix]
\label{lem:smith}
Let $c(\vep)$ be regular and symmetric with $\det c\neq0$ as a formal series, let $K=\ker c(0)$, and let $c^{\rm T}P$ be regular for a vector $P$ of Laurent series. Then the poles of $P$ have order at most the largest exponent $\nu$ of the Smith normal form $c=U\,{\rm diag}(\vep^{\nu_i})\,V$ with invertible regular $U$, $V$. For $K\neq0$ we have $\nu=1$ if and only if the term $c_1$ of order $\vep$ of $c$ is nondegenerate on $K$, and then $P=\vep^{-1}P_{-1}+$ regular, with $P_{-1}\in K$ fixed by the projection on $K$ of the term of order zero of $c^{\rm T}P$.
\end{lemma}

\begin{proof}
Formal power series in $\vep$ form a principal ideal domain, so that the Smith normal form exists, and $V^{\rm T}{\rm diag}(\vep^{\nu_i})U^{\rm T}P$ regular gives that $(U^{\rm T}P)_i$ has a pole of order at most $\nu_i$. In a basis adapted to $c(0)$, with $c(0)$ invertible on $K^\perp$, the Schur complement of the block on $K^\perp$ is $\vep(c_1|_K+{\rm O}(\vep))$, so that $\vep c^{-1}$ is regular if and only if $c_1|_K$ is invertible. Then $P=c^{-\rm T}R$ with regular $R$ has the residue $(0,(c_1|_K)^{-1}R_0|_K)$, which lies in $K$.
\end{proof}

Thus the argument of Proposition~\ref{prop:flat} determines the poles along the kernel, and they can be nonzero, so that Property~\ref{c:reg}(b) need not hold. A rescaling of the kernel sources by a power of $\vep$ makes either the variation or the two-point function singular, and we do not know whether a gradient formula holds in this case. When the kernel decouples, the formula holds on the quotient.

\begin{proposition}[Quotient by a decoupled kernel]
\label{prop:quot}
Let $K$ be a subspace, independent of the couplings, of the components of the sources such that $F_D$ depends on the bare sources only through their classes modulo $K$, and such that the bare forms, the vector field and the Weyl variations are compatible with the projection $\pi$ to the quotient. If the theory induced on the quotient satisfies the premises of Theorem~\ref{thm:flat}, then the gradient formula holds on the quotient, and on the full space with the potential $\Pi'\circ\pi$ and the degenerate inner product $\pi^{\rm T}\bar G'\pi$, where $\bar G'$ is the inner product on the quotient.
\end{proposition}

\begin{proof}
The induced bare forms, vector field $\bar\hb$ with $\pi\hb=\bar\hb\circ\pi$ and Weyl variations define a theory on the quotient with the same functional $F_D$, to which Corollary~\ref{cor:flat} applies. Its gradient formula $\pr\bar\Pi'=\bar G'\bar\hb$ pulls back to $\pr(\bar\Pi'\circ\pi)=\pi^{\rm T}\bar G'\pi\,\hb$.
\end{proof}

For the surface defect of Proposition~\ref{prop:On} at $N=1$ the operator of $h_2$ has no components, and every connected graph with it carries a factor $N-1$ from a closed index loop, since the bulk vertex contracts indices in pairs. Its kernel therefore decouples, $\hb^1$ does not depend on $h_2$, and the gradient formula holds on $\{h_1\}$ and, on the full space, with the degenerate inner product $A\,{\rm diag}(1,0)$, which Proposition~\ref{prop:On} forces. At $N=0$ the inner product $A\,{\rm diag}(1,-1)$ is nondegenerate for $A\neq0$, and the Jordan blocks of $\pr\hb$ at $h=0$ and at $h=-\tfrac34\pi\vep(1,1)$ are compatible with it, since for a matrix which is self-adjoint with respect to a nondegenerate form the eigenvector of a Jordan block is isotropic. Logarithmic scaling dimensions at a zero are thus compatible with a nondegenerate indefinite inner product and do not require a degenerate one, while among the nondegenerate inner products they require an indefinite one, and a degenerate matrix at $N=0$ appears for instance in a basis whose change from $(h_1,h_2)$ contains $1/N$. We checked these statements at one loop with computer assistance (appendix~\ref{app:checks}).

\subsection{Free theories without unitarity}
\label{sec:nonunitaryfree}

If the free bulk is not unitary, it lies outside the setting of section~\ref{sec:defect}, and Properties~\ref{c:twopt}, \ref{c:exc} and~\ref{c:tensor}, the last with the third kind of appendix~\ref{app:vectors}, become assumptions on its free data, which Theorem~\ref{thm:flat} then needs in addition to its premises. For a free scalar with the kinetic term $\phi\,\Box^2\phi$, of dimension $\tfrac12(d-4)$, the restriction to the trivial defect contains the defect primaries $\hat\phi$ of dimension $\tfrac12(d-4)$ and $\hat P=(\Lp\phi)|+q(d-2-p)^{-1}\hat\nabla^2\phi|$ of dimension $\tfrac12d$. In $d=6-\vep$ the defect $h\phi^5$ at $p=5$ has even sources of $\hat\phi$, of dimension four, and of $\hat\phi^3$ and $\hat P$, of dimension two, none of them exceptional by Lemma~\ref{lem:E}. At $p=3$ the marginal operators $\hat\phi^3$ and $\hat P$ have two-point functions of opposite sign, which we computed by direct differentiation of the bulk two-point function, so that the inner product of the free defect is indefinite. These bulks lie outside the class of~\cite{Reehorst:sphere}, and we expect the theorems to apply to them given the analogue of Proposition~\ref{prop:C} for their vertices, which we have not shown, and the analogue of Hypothesis~\ref{hyp:bulk}. For the free bulk of the setting all vertices lie on the defect at vanishing bulk sources, and there the flat-space hypothesis is the finiteness of a theory of generalised free fields on $\mathbb R^p$ with polynomial interactions, a long-range model (section~\ref{sec:longrange}).

\section{Long-range models}
\label{sec:longrange}

A defect of a free bulk whose couplings multiply monomials in the restricted fields is a long-range model on the defect, that is a model of fields with a fractional power of the Laplacian as kinetic term and a polynomial interaction. In this section we state what our theorems give for these models. The free bulk belongs to the setting of section~\ref{sec:defect}, so that we apply the theorems as they stand and no new hypothesis enters.

\subsection{Defects of a free bulk}
\label{sec:lrdict}

We take a free bulk with $N$ fields and a defect whose vertices are the monomials of degree $\ell\geq3$ in the restricted fields, with the couplings $h$, which are marginal at $d_c=2+2p/\ell$. At vanishing bulk sources every vertex of a graph lies on the defect, and the lines are the restricted propagators $C_\phi\delta_{ij}|x-x'|^{-2\Dp}$ between points of the plane, with $\Dp=\tfrac12(d-2)$. No point is integrated over the bulk, so that the functional is that of $N$ generalised free fields of dimension $\Dp$ on $\mathbb R^p$ with the interaction given by the defect vertices. Up to its normalisation the generalised free field of dimension $\Dp$ is the Gaussian field with the kinetic term $\tfrac12\phi\,(-\hat\nabla^2)^{1-q/2}\phi$, whose propagator is proportional to $|x|^{-(p-2+q)}$, where $q=d-p$ is the codimension. We call $2-q$ the \emph{long-range exponent}. It is the parameter which the literature on long-range models calls $s$ or $\sigma$, with the kinetic term written as $\tfrac12\phi\,(-\hat\nabla^2)^{s/2}\phi$. For the Ising model with long-range interactions this description as a defect of a free field in $p+q$ dimensions was given by Paulos, Rychkov, van Rees and Zan~\cite{Paulos:2015jfa}.

At $\vep=0$ the long-range exponent is $2-q_c=p(\ell-2)/\ell$, and in $d=d_c-\vep$ it is $p(\ell-2)/\ell+\vep$, so that $\vep$ is the distance of the long-range exponent from the value at which the interaction is marginal. The condition $p<d_c$ of the setting states that this value is below two, and it allows $p\leq5$ for $\ell=3$, $p\leq3$ for $\ell=4,5$ and $p\leq2$ for $\ell\geq6$. We list these models in table~\ref{tab:longrange}. For the quartic interaction they are the models in one, two and three dimensions with the long-range exponent $\tfrac12p+\vep$, and the expansion parameter of~\cite{Benedetti:2020rrq,Benfatto:2026esr} is $2\vep$.

\begin{table}[t]
\centering
\begin{tabular}{cccc}
\toprule
$\ell$ & $p$ & $d_c$ & long-range exponent at $\vep=0$ \\
\midrule
$3$ & $1,\dots,5$ & $2+\tfrac23p$ & $\tfrac13p$ \\
$4$ & $1,2,3$ & $2+\tfrac12p$ & $\tfrac12p$ \\
$5$ & $1,2,3$ & $2+\tfrac25p$ & $\tfrac35p$ \\
$\ell\geq6$ & $1,2$ & $2+2p/\ell$ & $p(\ell-2)/\ell$ \\
\bottomrule
\end{tabular}
\caption{Long-range models with an interaction of degree $\ell$ in $p$ dimensions which are defects of a free bulk in the setting of section~\ref{sec:defect}. The long-range exponent is $2-q$, with the kinetic term $\tfrac12\phi\,(-\hat\nabla^2)^{(2-q)/2}\phi$, and $d=d_c-\vep$ adds $\vep$ to its value at $\vep=0$.}
\label{tab:longrange}
\end{table}

The regularisation of the defect is that of the long-range model. We continue in $d$ at fixed $p$, which changes the exponent of the propagator while the integrals over the vertices remain integrals over $\mathbb R^p$, as in the analytic regularisation of the long-range models~\cite{Benedetti:2020rrq}. The normalisation $C_\phi$ of the propagator differs from that of the kinetic term above by a factor which is regular and positive at $\vep=0$. Minimal subtraction in the two normalisations therefore differs by a regular redefinition of the couplings. Note that a gradient formula keeps its form under such a redefinition, and that the term of order zero of the inner product is multiplied by a positive constant.

On the sphere the chordal distance between two points of $S^p$ is the same in $S^p$ and in $S^d$. The defect on $S^p\subset S^d$ is therefore the long-range model on $S^p$ whose free two-point function is $C_\phi$ times the power $-2\Dp$ of the chordal distance. We write $Z$ and $Z_0$ for the partition functions of the interacting and of the free model on the sphere, so that the expectation value of the defect is $\vev{D}=Z/Z_0$. We compute $Z$ with the bare couplings of minimal subtraction and, where they occur, with the bare relevant sources and the local density of the couplings of section~\ref{sec:barefunctional}, so that $Z/Z_0$ is finite at each order.

The relevant operators of the model without derivatives are the monomials of degree $j<\ell$, whose sources have the dimension $p(\ell-j)/\ell$. Our theorems hold at vanishing odd and non-integer sources. Among the sources of the monomials we find only one even source, the source of $\phi|$ for the cubic interaction at $p=3$, which has dimension two. In all other cases the theorems therefore concern the model at vanishing relevant sources, without the directions of the temperature and of the magnetic field. For the cubic interaction at $p=3$ the normal Laplacian $\Lp\phi|$ is also marginal. In the free bulk Proposition~\ref{prop:normal} reduces its vertex to the vertex of $\phi|$ with the source shifted by $(-\hat\nabla^2+\xi R|+\sM|)h_L$, where $h_L$ is the source of the normal Laplacian, and we do not count $h_L$ among the coordinates of the gradient formula (see Corollary~\ref{cor:normal10} for $p=6$). In some cases there are further marginal operators which are tangential vectors (section~\ref{sec:defectclass}). These are the restricted currents $\phi_{[i}\hat\nabla_a\phi_{j]}|$ for $(\ell,p)=(3,3)$ and $(4,2)$ and, for $p=2$ and even $\ell\geq6$, the vectors with $\tfrac12\ell$ fields and one derivative. Their couplings give the model a preferred direction and are not part of the setting. For the cubic interaction at $p=3$ they are the couplings of the example of section~\ref{sec:prefdir}.

\subsection{Gradient formula}
\label{sec:lrformula}

A free bulk has no bulk couplings, so that the rotation $\xi$ vanishes and the vector field $\hb$ is the beta function $\hat\beta$ of minimal subtraction itself (section~\ref{sec:ngrot}). The critical dimension $d_c=2+2p/\ell$ of the models of table~\ref{tab:longrange} lies between two and six, so that Hypothesis~\ref{hyp:bulk} holds by Lemma~\ref{lem:freebulk}, with vanishing mass source and gauge field, and part (a) of Hypothesis~\ref{hyp:defect} is the only hypothesis among the premises of Theorem~\ref{thm:flat}.

\begin{corollary}[Long-range models]
\label{cor:longrange}
Let the bulk be free, let the defect vertices be the monomials of degree $\ell\geq3$ in the restricted fields with $p<2+2p/\ell$, let the odd and non-integer sources vanish, let $F_D$ be that of Theorem~\ref{thm:flat}, and assume part (a) of Hypothesis~\ref{hyp:defect}. (i) The beta function $\hb$ of minimal subtraction of the long-range model on $\mathbb R^p$ with the long-range exponent $2-q$ satisfies the gradient formula $\pr_a\bar\Pi=\bar G_{ab}\hb^b$ with a regular potential $\bar\Pi$ and a regular symmetric inner product $\bar G$, whose term of order zero $|\varpi_p|\,c_{ab}(0)$ is positive definite. (ii) Let $h_*$ be a zero of $\hb$ which is a formal power series in a positive power of $\vep$ without constant term. For odd $p$ we have $\bar\Pi(h_*)=(p/V_p)\sin(\tfrac{\pi p}2)\log(Z/Z_0)$ on the unit sphere, and $Z/Z_0$ does not depend on the radius. For $(\ell,p)=(3,3)$ this holds under Hypothesis~\ref{hyp:defect}(b) and with the source of $\phi|$ in the scheme of Lemma~\ref{lem:hom}, and $Z$ then contains the bare source of $\phi|$ of this scheme. For $p=2$ we have $\bar\Pi(h_*)=b/(6\pi)$ with $r\pr_r\log(Z/Z_0)=\tfrac13b$ on the sphere of radius $r$. (iii) The potential $\bar\Pi$ decreases towards the infrared to all orders at the points $h=\vep^\alpha u$ with $\alpha>0$ at which $\hb$ does not vanish, and at a real zero $h_*$ at which $\bar G$ is real the stability matrix $\pr\hb(h_*)$ has real eigenvalues to all orders.
\end{corollary}

\begin{proof}
The free bulk with these vertices is in the setting of section~\ref{sec:defect}, the vertices are those of Proposition~\ref{prop:C}, and Hypothesis~\ref{hyp:bulk} holds by Lemma~\ref{lem:freebulk}, so that the premises of Theorem~\ref{thm:flat} hold. (i) We apply Corollary~\ref{cor:normalised}, with $\hb=\hat\beta$ since $\xi=0$ and with $c_{ab}(0)$ positive definite by Proposition~\ref{prop:free}. (ii) We apply Theorem~\ref{thm:euler}(iii) and~(i) with Corollary~\ref{cor:normalised} and $\vev{D}=Z/Z_0$. For odd $p\geq3$ part (b) of Hypothesis~\ref{hyp:defect} and the scheme of Lemma~\ref{lem:hom} concern the even relevant sources, and there is none except for $(\ell,p)=(3,3)$. (iii) The first statement is Proposition~\ref{prop:ngsign}(i) with $\bar\Pi=\varsigma_p\Pi'$, and the second is Proposition~\ref{prop:ngzero}(ii), since the term of order zero of $\bar G$ is positive definite.
\end{proof}

For odd $p$ the value of the potential at a zero is $p/V_p$ times the difference of $\tilde F=\sin(\tfrac{\pi p}2)\log Z$ of~\cite{Fei:2015oha} between the interacting and the free model, both at the same long-range exponent. For even $p\geq4$, which occurs for the cubic interaction at $p=4$, the value at a zero is $\Pi'(h_*)=p\,\cW_F(h_*)/V_p$ by Corollary~\ref{cor:flat}. Theorem~\ref{thm:euler}(ii), which identifies this value with the coefficient of the Euler density of the defect anomaly, concerns $d_c=6$.

With one field and one coupling, as for the Ising model with long-range interactions, the existence of a gradient formula is not a condition on the beta function (Proposition~\ref{prop:empty}(a)). In this case we learn from the corollary that the potential and the inner product defined by the functional on the sphere are regular, that the potential takes the stated value at the fixed point, and that it decreases along the flow at leading order.

We now turn to the hypotheses. Hypothesis~\ref{hyp:bulk} holds by Lemma~\ref{lem:freebulk}, and we are left with Hypothesis~\ref{hyp:defect}. Its part (a) at vanishing bulk sources states that the long-range model with point-dependent couplings is made finite by the renormalisation of its couplings, without a renormalisation of the field, together with a local density of the couplings where the dimension allows one. For the cubic interaction at $p=3$ the hypothesis also concerns the even relevant source of $\phi|$, of dimension two. Its bare source contains terms which are local in the couplings and their derivatives, and the functional is required to be finite also with this source. The absence of a renormalisation of the field is argued in~\cite{Paulos:2015jfa,Benedetti:2020rrq}. The forthcoming work~\cite{Reehorst:finite} proves Hypothesis~\ref{hyp:defect}(a) for the free bulk, with the bulk sources, for $p=1$ and $p=2$ and every $\ell$, for $\ell=4,5$ at $p=3$ and for $\ell=3$ at $p=5$, and it proves both parts for $\ell=3$ at $p=3$. This includes the quartic interaction in one, two and three dimensions. For the cubic interaction at $p=4$ the hypothesis is not among these cases.

\subsection{Comparison with the literature}
\label{sec:lrcompare}

For the quartic interaction with several fields, Benfatto and Zanusso~\cite{Benfatto:2026esr} showed that the three-loop beta function of~\cite{Benedetti:2020rrq} satisfies a gradient formula, with free parameters in the potential and in the inner product, and that through this order the existence of such a formula is not a condition on the coefficients of the beta function. For the ${\rm O}(N)$ and the hypercubic models in two and three dimensions they matched the potential with the free energy on the sphere, and the inner product with the two-point functions, at the leading nontrivial order. They leave open whether the gradient formula holds at higher orders, where terms from a rotation of the fields could enter. Under part (a) of Hypothesis~\ref{hyp:defect} Corollary~\ref{cor:longrange} gives a gradient formula at all orders for the beta function of minimal subtraction, without a rotation, and hence for every beta function related to it by a regular redefinition of the couplings, which we expect to include the subtraction at zero momentum of~\cite{Benedetti:2020rrq}. The value of the potential at every perturbative fixed point is given by $\log(Z/Z_0)$ on the unit sphere for $p=1,3$ and by $r\pr_r\log(Z/Z_0)$ for $p=2$. Through three loops the existence of a regular gradient formula is not a condition on the coefficients of the beta function~\cite{Benfatto:2026esr}, so that a condition from the existence alone first appears at four loops or beyond. The corollary fixes in addition the inner product at the trivial defect and the values of the potential at the fixed points, and we did not examine whether these give relations at lower orders.

At leading order we compare the values of the potential. For the ${\rm O}(N)$-invariant quartic coupling we insert the one-loop zero into Corollary~\ref{cor:LO} and find
\begin{equation}
\bar\Pi(h_*)=-\frac{|\varpi_p|\,\Gamma(\tfrac p2)^2}{6\,\pi^p}\,\frac{N(N+2)}{(N+8)^2}\,\vep^3
\label{eq:lrON}
\end{equation}
up to terms of order $\vep^4$. With Corollary~\ref{cor:longrange}(ii) this gives $\log(Z/Z_0)=-\tfrac13\pi^2\vep^3N(N+2)/(N+8)^2$ on the circle for $p=1$, $b=-\vep^3N(N+2)/(N+8)^2$ for $p=2$, and $\tilde F-\tilde F_0=-\tfrac1{72}\pi^2\vep^3N(N+2)/(N+8)^2$ for $p=3$. For the Ising model, with $N=1$, these values are $-\tfrac1{81}\pi^2\vep^3$, $-\tfrac1{27}\vep^3$ and $-\tfrac1{1944}\pi^2\vep^3$. In terms of the parameter $2\vep$ the values for $p=2$ and $p=3$ agree with the leading terms of~\cite[sec.~4]{Benfatto:2026esr}, where our $b$ is the change of the central charge given there. The values for $p=1$ and $p=3$ also agree with the leading term of the free energy of the long-range ${\rm O}(N)$ model at general dimension in~\cite{Fraser-Taliente:2026iuj}.

Finally we list the limitations of these statements. The corollary is a statement on formal power series in $\vep$, and it says nothing on the crossover to the short-range model, which takes place near the long-range exponent two, the value at which the codimension vanishes and the setting ends. The relevant sources vanish, so that the corollary describes the flow of the marginal couplings of the critical model only. The potential at a fixed point is the free energy relative to the free model at the same long-range exponent, and a comparison of fixed points at different exponents needs the free energy of the free model in addition. The couplings of tangential vectors, which are marginal in the cases named above, are not included. For the cubic interaction at $p=3$ we show in section~\ref{sec:prefdir} that in every regular gradient formula the entries of the inner product between two of these couplings vanish at order zero at the trivial defect. For a symmetric inner product the entries between these couplings and the cubic couplings vanish there as well, so that the term of order zero of the inner product is degenerate there. The bulk is an auxiliary object here. It is not unitary for non-integer $d$, while the model on the defect has integer dimension, and the positivity which the corollary uses is that of the free two-point functions of the monomials.

\section{Boundaries and interfaces}
\label{sec:codim}

In this section we treat defects of codimension one with the regularisation of fixed codimension, in which $q=1$ and $p=p_c-\vep$ is continued. We state the setting and show that the terms with the normal vector do not occur for sources which are even in the normal coordinate. We then prove the meromorphy of the integrals and the conditions on the free defect theory at $q=1$, and we state the gradient formula under hypotheses of the kind of the main theorem. Finally we compare the two regularisations for the cubic interface, treat boundaries and add the couplings of weight zero.

\subsection{Setting with fixed codimension}
\label{sec:codimsetting}

\paragraph{Geometry.} The bulk is a theory of the class of section~\ref{sec:defect} in $d=d_c-\vep$ dimensions at a zero $g_*$ of $\hB$, as in Hypothesis~\ref{hyp:bulk}(b). The defect sits on the equator $S^p=\{X_n=0\}$ of $S^d$, with $p=d-1=p_c-\vep$ and the integer $p_c=d_c-1\geq2$. An interface has the bulk on both sides and the free propagator $C_\phi\varrho^{-2\Dp}$, with $\varrho$ the chordal distance and $C_\phi$ its normalisation. A boundary has the bulk on the hemisphere $X_n\geq0$ and the propagator
\begin{equation}
C_\phi\big(\varrho(X,Y)^{-2\Dp}+\mathsf J\,\varrho(X,\bar Y)^{-2\Dp}\big) \, ,
\label{eq:image}
\end{equation}
where $\bar Y$ is the reflection of $Y$ in the equator and $\mathsf J$ a symmetric involution on the field indices, $\mathsf J=1$ for the Neumann and $\mathsf J=-1$ for the Dirichlet condition. We assume that the bulk vertices and the bulk sources are invariant under $\mathsf J$, so that the integrand of each bulk point is even in its normal coordinate, and we keep the line $C_\phi\mathsf J|2x_n|^{-2\Dp}$ of a bulk vertex contracted with its own image. An interface between two different bulk theories is a boundary of the folded theory whose bulk vertices are not invariant under $\mathsf J$, and we do not treat it.

\paragraph{Even class.} In the chart from a point of the defect we write $x=(x_{D_0},x_n,x_{\rm in})$, with $D_0=p_c-1$ integer coordinates along the defect, which correspond to $D_0+1$ fixed embedding coordinates along the defect on the sphere, the normal coordinate $x_n$ and $m=p-D_0$ continued directions along the defect. The bulk sources are smooth functions of $x_{D_0}$, $|x_{\rm in}|$ and $x_n^2$, the one-forms are $\alpha_a\,dx^a_\parallel+\beta\,x_n\,dx_n$ with $\alpha_a$ and $\beta$ of this kind and $\alpha$ along the continued directions proportional to $x_{\rm in}$, the defect couplings and relevant sources are smooth functions of $x_{D_0}$ and $|x_{\rm in}|$, and the backgrounds $\cB_1$ are $\Omega^2\delta$ with $\log\Omega$ of the bulk kind. We call this the \emph{even class}. In flat space a term of the bare functional with $n$ bulk and $\hat n$ defect points, $t=n+\hat n$, is an integral over the coordinates $x_{D_0}$, the normal coordinates of the bulk points and the Gram matrix of the continued parts of all points. It reads
\begin{equation}
\prod_{l=0}^{t-1}{\rm vol}_{m-l}\int\prod_{i=1}^td^{D_0}x_{i\parallel}\,dr_i\,r_i^{m-1}\prod_{i\leq n}dx_{i\perp}\int_{U>0}\prod_{i<j}du_{ij}\,(\det U)^{\frac{m-t-1}2}\,\Phi \, ,
\label{eq:ifgram}
\end{equation}
where $x_{i\parallel}$ are the coordinates $x_{D_0}$ of the point, $r_i=|x_{i,{\rm in}}|$ and $u_{ij}$ are the cosines between the continued parts. Here ${\rm vol}_k$ is as in \eqref{eq:gramD}, and $\Phi$ is the product of the sources and of the powers of $|x_i-x_j|^2=|x_{i\parallel}-x_{j\parallel}|^2+(x_{i\perp}-x_{j\perp})^2+r_i^2+r_j^2-2r_ir_ju_{ij}$, with $x_{i\perp}=0$ at the defect points. We take its value on the line $\Dp=\tfrac12(d-2)$ in the plane of the two continued parameters $(d,\Dp)$.

\paragraph{Weights.} A marginal coupling of an operator with $\ell_a$ legs has the weight $\vep k_a=p-\ell_a\Dp$ beyond its dimension, and with $p$ lowered by $\vep$ at the same $d$ every defect weight is smaller by $\vep$ than at fixed $p$. The transmission operators $\phi_i\pr_n\phi_j|$ have the dimension $2\Dp+1=d-1=p$, so that their couplings have the weight zero for every $p_c$, and so have at a boundary the operators $\phi_a\pr_n\phi_b|$ with a Neumann field $\phi_a$ and a Dirichlet field $\phi_b$. These operators are not generated when the reflection $x_n\to-x_n$ with even fields is a symmetry of the interface, under which they are odd, or when $\mathsf J$ is a symmetry of the boundary vertices, and we assume this up to section~\ref{sec:codimzero}, which adds them to the couplings. The same symmetry excludes a term $\sigma f(h,g|)\delta(x_n)$ in the variation of the gauge field, which counting allows at $q=1$.

\subsection{Normal vector}
\label{sec:codimnormal}

At $q=1$ the unit normal is an invariant, and the local structures with an odd number of normal indices, which the counting of section~\ref{sec:blocks} excludes, can be contracted. They are the mean curvature $\mathcal K$ of the defect, of dimension one, the odd normal derivatives of the bulk couplings, the bulk relevant sources, the curvature and $\sigma$, the mixed components $F_{an}$ of the field strength and the restricted normal component $a_n|$ of the gauge field. The traceless part of the extrinsic curvature is Weyl covariant and vanishes on $\cB_1$, since it vanishes in flat space. We write $\pr_\perp=\Omega^{-1}\pr_n$ for the derivative along the unit normal.

\begin{lemma}[Mean curvature]
\label{lem:Kvar}
On $e^{2w}\delta$ the plane $x_n=0$ has $\mathcal K=p\,e^{-w}\pr_nw$, and under $w\to w+\sigma$ it varies by $\delta\mathcal K=-\sigma\mathcal K+p\,\pr_\perp\sigma$.
\end{lemma}

\begin{proof}
The unit normal is $e^{-w}\delta^\mu_n$, and the Christoffel symbols of $e^{2w}\delta$ give the extrinsic curvature $\mathcal K_{ab}=e^{w}\pr_nw\,\delta_{ab}$, whose trace with $e^{-2w}\delta^{ab}$ is $\mathcal K$. Replacing $w$ by $w+\sigma$ and expanding to first order gives the variation.
\end{proof}

\begin{lemma}[Even class]
\label{lem:even}
On the even class $\mathcal K$, the components with an odd number of normal indices of the jets of the bulk couplings, the bulk relevant sources and the curvature, $F_{an}$ and $a_n|$ vanish on the defect. The conformal factors $\sigma=1$, $\sigma=b\cdot X$ with $b\perp e_n$ on $S^d$, $\sigma=2b\cdot x$ with $b$ along the plane in flat space and $\sigma=-\log\Omega$ on the paths of Proposition~\ref{prop:fin} have $\pr_\perp\sigma=0$ on the defect.
\end{lemma}

\begin{proof}
A smooth function of $x_n^2$ has vanishing odd normal derivatives at $x_n=0$, and so have products of such functions and their tangential derivatives. Hence $\pr_nw=0$ on the plane, and $\mathcal K=0$ by Lemma~\ref{lem:Kvar}. For the one-form $a_n|=x_n\beta|=0$ and $F_{an}|=(x_n\pr_a\beta-\pr_n\alpha_a)|=0$. In the chart $\Omega=2/(1+x^2)$ is even in $x_n$, and so is $b\cdot X$ for $b\perp e_n$, since $X_n$ is the only embedding coordinate which is odd in $x_n$.
\end{proof}

A conformal factor which is not even in $x_n$ comes from a conformal map which moves the defect, and no step of the formal part uses one. For a sphere of latitude $X_n=c\neq0$ the statement fails, since it has $\mathcal K\neq0$ and its tangent conformal Killing vectors have $\pr_\perp\sigma\neq0$.

\begin{proposition}[Terms at codimension one]
\label{prop:class1}
Let the bare couplings and relevant sources have the form of section~\ref{sec:barefunctional}, with $F_t$ local and covariant with respect to the metric, the field rotations and the defect geometry including its unit normal. On the even class the terms of $\cV_\sigma$, $\cZ_\sigma$ and $\sU_\sigma$ on $\cB_1$ are complete contractions of the blocks of section~\ref{sec:blocks} with $q=1$ and $\Lp=\pr_n^2$, every term which contains $\mathcal K$, $\pr_\perp\sigma$, a component of a bulk quantity with an odd number of normal indices, $F_{an}$ or $a_n|$ vanishes on the defect, and Lemma~\ref{lem:parity}(i) and (ii) hold. For odd $p_c$, at vanishing odd and non-integer sources, $\cX_D=0$ on the even class.
\end{proposition}

\begin{proof}
By Lemma~\ref{lem:even} the components of the jets of the bulk quantities with an odd number of normal indices vanish on the plane, and at $q=1$ a component with an even number of normal indices is a tangential derivative of an iterated $\pr_n^2$. The Weyl tensor and the traceless extrinsic curvature vanish on $\cB_1$ and $\mathcal K=0$, so that the curvature restricted to the plane reduces to $\hP_{ab}$, $P_\perp=P_{nn}|$ and their derivatives, as in section~\ref{sec:blocks}. A term with a factor of odd normal parity therefore vanishes on the plane, and the remaining terms are contractions of the blocks. The proof of Lemma~\ref{lem:parity} counts the dimensions and the tangential indices of the blocks and applies without change. A scalar of odd dimension $p_c$ needs a block of odd normal parity or the Levi-Civita tensor of the defect, which does not exist at non-integer $p$.
\end{proof}

The identities of the formal part, the Killing identity, the Weyl consistency conditions, the flat Ward identity, the cohomology on the backgrounds and the paths of Proposition~\ref{prop:fin}, use the Weyl variations only on $\cB_1$, on the unit sphere with the conformal factors of Lemma~\ref{lem:even}, and in flat space at sources of the class. Hence the terms with the normal vector do not enter them, neither as extra terms nor through a change of scheme. At $q=1$ the normal component $J_n|$ of the restricted current is a scalar of dimension $p$, and its coupling $a_n|$ and the bulk variation $\sigma\tilde\rho_\alpha\pr_ng^\alpha$ vanish on the even class, so that Lemma~\ref{lem:rot} holds with the symmetry assumed above. A Robin boundary condition $(\pr_\perp+s)\phi=0$ is Weyl covariant when $\delta s=-\sigma s+\Dp\,\pr_\perp\sigma$, so that the Neumann condition $s=0$ is invariant for the conformal factors of Lemma~\ref{lem:even}, and the source $s$ of $\phi^2|$ has $y=1$ at $p_c=3$ and stays zero at vanishing odd sources.

\subsection{Sphere data and functional}
\label{sec:codimsphere}

\begin{lemma}[Killing vectors of the equator]
\label{lem:ckv1}
Let $\sigma=b\cdot X$ with $b$ among the fixed embedding directions along the defect, and $v=-\nabla\sigma$. Then $\nabla_\mu\nabla_\nu\sigma=-\sigma\gamma_{\mu\nu}$, $v$ is tangent to $S^p$ and $\pr_\perp\sigma=0$ there, and for functions $f$ of the defect class $\int_{S^p}v\cdot\hat\nabla f=-p\int_{S^p}\hat\sigma f$ and $\hat\nabla^2\hat\sigma=-p\hat\sigma$.
\end{lemma}

\begin{proof}
The first statement is Lemma~\ref{lem:ckv}, since $\nabla\sigma=b-\sigma X$. On $X_n=0$ we have $e_n\cdot(b-\sigma X)=0$, which gives the tangency and $\pr_\perp\sigma=0$. The equator is a sphere of dimension $p$ in the embedding coordinates along it, and the defect class depends on its fixed coordinates, so that the rules for local functionals on spheres of non-integer dimension of~\cite[sec.~3.1]{Reehorst:sphere} apply with $d$ replaced by $p$.
\end{proof}

\begin{proposition}[Covariance and rotations at fixed codimension]
\label{prop:rot1}
Let the integrals of section~\ref{sec:codimsetting} on $S^d$ be meromorphic in $d$ and $\Dp$ with poles on a locally finite set of lines, for the interface and for the boundary. Then on the line $\Dp=\tfrac12(d-2)$, away from its poles, each term of the bare functional is covariant under the conformal maps of $S^d$ generated by $\sigma=b\cdot X$ of Lemma~\ref{lem:ckv1}, with each bare source transformed with its weight. At constant sources its one-point functions on $S^p$ are constant, and with one defect point $Y$ held fixed an integral with the factor $b\cdot X$ at another point is a multiple of $b\cdot Y$.
\end{proposition}

We prove the proposition in appendix~\ref{app:codim}. It replaces Proposition~\ref{prop:C}(iii) and Lemma~\ref{lem:rotinv}, since ${\rm SO}(p+1)$ does not act at non-integer $p$. With Lemma~\ref{lem:ckv1} and Proposition~\ref{prop:rot1} the proof of Proposition~\ref{prop:killing} applies at $p=p_c-\vep$, and Proposition~\ref{prop:low} holds with $p=p_c-\vep$ and $\vep k=p-\Dh$, since its proof uses only the Funk--Hecke eigenvalues \eqref{eq:mu}, which are analytic in $p$. For odd $p_c$ the inner product of $W^\flat_D$ at the free defect tends to $\varpi_{p_c}c_{ab}(0)$. Its sign at $\vep=0$ is therefore $\varsigma_{p_c}$ for positive $c_{ab}(0)$, as at fixed $p$.

\begin{lemma}[Functional at fixed codimension]
\label{lem:ident1}
Let every term of $\cX_D$ have dimension $p_c$, and let the other assumptions of Lemma~\ref{lem:ident} hold. Then on $\cB_1$ and on the spheres $W^\sharp_\vep=(\vep+\De)W_D$ is the bare-type functional with $\Phi=(\vep+\Ec)W_0$ in Definition~\ref{def:FD}, for which we use the same symbol, and $\cX_D$ drops out of it. Its inner product at the free defect is $\vep(1+2k)G^\flat$, whose value at $\vep=0$ is $\varpi_{p_c}c_{ab}(0)$ for even $p_c$.
\end{lemma}

\begin{proof}
The proof of Lemma~\ref{lem:ident} gives $\De W_0=\Ec W_0$. A term of $\cX_D$ of dimension $p_c$ is integrated over $p_c-\vep$ dimensions and scales as $\lambda^{-\vep}$, so that $\vep+\De$ annihilates it. At second order in $h$ the operator $\vep+\Ec$ multiplies $W^\flat_D$ by $\vep(1+2k)=2\vep(k+\tfrac12)$, while $\Gamma(1-\tfrac p2+\vep k)=\Gamma(1-\tfrac{p_c}2+\vep(k+\tfrac12))$ has a simple pole with residue $(-1)^{p_c/2-1}/(\tfrac{p_c}2-1)!$ in $\vep(k+\tfrac12)$ for even $p_c$, as in the proof of Proposition~\ref{prop:low}.
\end{proof}

\subsection{Gradient formula at codimension one}
\label{sec:codimthm}

In this subsection we show that the integrals and the free defect data need no assumption at codimension one, and that the analytic lemmas are needed only at $\vep=0$. The gradient formula then follows from hypotheses of the same kind as those of the main theorem. We first state the result on the integrals, whose proof in appendix~\ref{app:codim} follows appendix~\ref{app:defectmero} with $q=1$.

\begin{proposition}[Integrals at codimension one]
\label{prop:C1}
Let the defect be an interface or a boundary of section~\ref{sec:codimsetting} whose vertices are monomials in the restricted bulk fields, or the interface of section~\ref{sec:dfield}, whose points are also joined by lines of its own field with the exponent $\Delta_{\hat\phi}$, and let the bulk vertices include those of the current. Then the integrals of section~\ref{sec:codimsetting} on $S^d$, and in flat space for sources of the even class, extend to meromorphic functions of $d$ and of the exponents of the lines, whose poles lie on a locally finite set of hyperplanes. With one defect point held fixed the integral over the other points is an integral of the same form, with the continued direction of that point as one more fixed direction along the defect, and the integral is the integral over that point of the integral over the other points. No hyperplane of poles contains the line $\Dp=\tfrac12(d-2)$, $\Delta_{\hat\phi}=\tfrac12(p-2)$, and the bounds of~\cite[Lemma~29]{Reehorst:sphere} on the polar parts hold.
\end{proposition}

At a boundary the normal quadratic form of the Gaussian integral is the Laplace matrix of a signed graph, in which a line to an image point is an edge of negative sign, and in the proof we use its determinant and its cofactors in place of the spanning trees and forests. A sector in which the only large parameters are those of $k\geq1$ lines between a bulk point and its own image gives a hyperplane of fixed $\Dp$, which meets the line at $d=2+(1+2\nu)/k$ with an integer $\nu\geq0$, that is at $d=3+2\nu$ for $k=1$. We note that these are poles at points of the line, such as the pole of the boundary counterterm of the sextic bulk in section~\ref{sec:codimbdy}.

\begin{proposition}[Free data at codimension one]
\label{prop:free1}
For an interface and for a boundary of section~\ref{sec:codimsetting} whose vertices are monomials in the restricted bulk fields, and for the interface of section~\ref{sec:dfield}, Properties~\ref{c:twopt}, \ref{c:exc} and~\ref{c:tensor} hold with $p=p_c-\vep$. At a Neumann boundary the restricted propagator is $2C_\phi|x|^{-2\Dp}$, and at a Dirichlet boundary $\vev{\pr_n\phi\,\pr_n\phi}|=4\Dp C_\phi|x|^{-2\Dp-2}$.
\end{proposition}

\begin{proof}
At an interface the restricted monomials are restrictions of free bulk primaries, as in Proposition~\ref{prop:free}. At a Neumann boundary the propagator \eqref{eq:image} between two points of the plane is $2C_\phi|x-y|^{-2\Dp}$, since both terms agree there. By Wick's theorem the two-point matrix of the monomials with $\ell$ fields is $\ell!\,(C_\phi)^\ell$, or $\ell!\,(2C_\phi)^\ell$, times the positive Gram matrix of their tensors, with the exponent $\ell\Dp$, and monomials with different numbers of fields have vanishing two-point functions. For an involution $\mathsf J$ of both signs the same holds for the restricted fields with $\mathsf J=1$, since those with $\mathsf J=-1$ vanish on the plane. We obtain the Dirichlet propagator from \eqref{eq:image} with $\mathsf J=-1$ by a derivative in each normal coordinate. A restricted composite of $\ell$ fields with $j$ derivatives has the free dimension $\tfrac12\ell(p_c-1)+j\geq\tfrac12(p_c-1)$ at $\vep=0$, which lies above every exceptional value $\tfrac12(p_c-2)-k$, so that Property~\ref{c:exc} imposes nothing. For Property~\ref{c:tensor} we follow Proposition~\ref{prop:tensors}(ii) at $q=1$. A tangential tensor built from one field is a tangential derivative of a restricted scalar, since $\pr_a\pr_n^k\phi|=\hat\nabla_a(\pr_n^k\phi|)$ on the plane. A tangential primary built from two or more fields needs a derivative, so that its dimension is at least $2\Dp(0)+1=p_c$ and its source is not relevant, and the only non-scalar source of positive dimension is the restriction of the gauge field. An evanescent tangential operator needs $p_c+1$ antisymmetrised tangential indices, which gives a dimension above $p_c$. For the interface of section~\ref{sec:dfield} the three properties are shown in steps (3) and (4) of appendix~\ref{app:dfield}.
\end{proof}

The critical dimension of an interacting bulk of the class is $d_c=2+4/(m_{\rm b}-2)$ for an interaction of degree $m_{\rm b}$, which is an integer only for $m_{\rm b}=3,4,6$, so that $p_c\in\{5,3,2\}$, and the interface of section~\ref{sec:dfield} has $p_c=3$. For $p_c\geq3$ we show in Lemma~\ref{lem:dfeps0} that the lemmas on the potential, the moments and the cohomology enter only through the coefficients of leading poles at $\vep=0$, where they hold in their form at $p=p_c$. For $p_c=2$ there is no even relevant defect source, since an even source needs $2\leq y<p_c$, and the proof does not use these lemmas at all, as in Corollary~\ref{cor:cases}(i).

\begin{hypothesis}[Codimension one]
\label{hyp:codim}
Hypothesis~\ref{hyp:defect} holds in flat space with the defect on $x_n=0$, for the interface or the boundary, with monomial defect vertices and sources of the even class. For a boundary its statements at $h=0$ concern the boundary at the renormalised coupling $h=0$, with the reference bare couplings $h_0^\circ$, and the matrices $Z^{\rm b}_t$ of its part (b) include the renormalisation of the restricted operators by this boundary at $h\equiv0$.
\end{hypothesis}

\begin{theorem}[Gradient formula at codimension one]
\label{thm:codim}
Let the bulk satisfy Hypothesis~\ref{hyp:bulk}. Let the defect be an interface of section~\ref{sec:codimsetting} whose vertices are monomials in the restricted bulk fields, invariant under $x_n\to-x_n$, or a boundary whose bulk and boundary vertices are invariant under $\mathsf J$ and whose boundary vertices are monomials in the restricted bulk fields. Let the sources be of the even class with vanishing odd and non-integer sources, and assume Hypothesis~\ref{hyp:codim}. Let $F_D=W^\flat_D$ for odd $p_c$ and $F_D=W^\sharp_\vep$ for even $p_c$. Then the gradient formula \eqref{eq:main} holds, for $p_c\geq3$ with curvature terms of the bare sources constructed as in Theorem~\ref{thm:regW} and the defect divergence scheme, with a regular potential and a regular symmetric inner product. The term of order zero of the inner product is $\varpi_{p_c}c_{ab}(0)$. At a zero $h_*$ of $\hb$ which is a formal power series in a positive power of $\vep$ without constant term the potential is $p\,\cW_F(h_*)/V_p$, which for odd $p_c$ is $(p/V_p)\log\vev{D}$ on the unit sphere, both relative to the defect at the renormalised couplings $h=s=0$.
\end{theorem}

The proof in appendix~\ref{app:codim} goes through the proofs of Theorems~\ref{thm:flat} and~\ref{thm:main}, with Propositions~\ref{prop:C1} and~\ref{prop:free1} in place of Propositions~\ref{prop:C} and~\ref{prop:free}, and we find that its steps use $p$ only through $\int v\cdot\hat\nabla F=-p\int\hat\sigma F$, the curvature in \eqref{eq:Y} and the term of order zero $p_c-y$ of the operator $O$. Hence we find that for every $p_c$ the theorem rests on flat finiteness with the defect and on the bulk hypothesis, as the main theorem does. At a boundary the flat finiteness includes the renormalisation of the restricted operators by the boundary at $h\equiv0$, such as the boundary anomalous dimension of $\phi|$ in $\phi^4$ theory, and the reference of $F_D$ is the boundary at the renormalised coupling $h=0$, at which the bulk can generate a boundary coupling (section~\ref{sec:codimbdy}). At a Dirichlet boundary the restricted fields vanish, and we see in section~\ref{sec:codimbdy} that in the class of section~\ref{sec:codimsetting} it has no marginal coupling and no even relevant source, so that the theorem says nothing there. At a boundary with fields of both conditions the couplings and the even relevant sources sit on the Neumann fields alone, and the Dirichlet fields enter only through the bulk vertices and the lines (section~\ref{sec:codimbdy}). For the $\phi^4$ bulk Hypothesis~\ref{hyp:bulk}(a) is the bulk statement of section~\ref{sec:corollaries}, which holds by~\cite[Lemma~42 and Prop.~30]{Reehorst:sphere} and~\cite[Lemma~17 and eq.~(106)]{Reehorst:sphere}, given the finiteness hypothesis of~\cite{Reehorst:sphere}, which Hypothesis~\ref{hyp:codim} contains at $h=0$ for the interfaces but not for the boundaries. For the sextic bulk Hypothesis~\ref{hyp:bulk} follows in the same way, at vanishing odd sources and with its part (b) at every zero of the stated form. The bulk vector field and the coefficients of the Weyl variations of the bulk sources are regular~\cite[Lemma~57 and Prop.~39]{Reehorst:sphere}, the rotation parameter is regular for the bulk bare sources chosen in~\cite[app.~L.2]{Reehorst:sphere}, and the inhomogeneous variation of the mass source vanishes at $g=0$~\cite[Lemma~59]{Reehorst:sphere}. The vanishing of the bulk bare sources and of their variations where the sources vanish is shown in the proof of~\cite[Prop.~39]{Reehorst:sphere}. The mass source is the only relevant source of even dimension, and in its divergence scheme its Weyl variation at constant couplings is quadratic in $\hB$~\cite[Prop.~8 and app.~L.7]{Reehorst:sphere}. These statements hold given the finiteness hypothesis of~\cite{Reehorst:sphere} for the sextic theory. This hypothesis includes the source of the quartic operators, which has odd dimension and vanishes in Hypothesis~\ref{hyp:codim}, so that it is a further assumption at the interface and at the boundaries. The forthcoming work~\cite{Reehorst:finite} proves the finiteness hypothesis of~\cite{Reehorst:sphere} for the $\phi^4$ and the sextic theory.

The reflection $x_n\to-x_n$ of an interface and the involution $\mathsf J$ of a boundary exclude the operators $\phi_i\pr_n\phi_j|$ of weight zero and a term $\sigma f(h,g|)\delta(x_n)$ in the variation of the gauge field (section~\ref{sec:codimsetting}), which enters Lemma~\ref{lem:rot}. A reflection along the defect is not needed, since for odd $p_c$ the density $\cX_D$ vanishes on the even class by Proposition~\ref{prop:class1}, and for $p_c=2$ it drops out of $W^\sharp_\vep$ by Lemma~\ref{lem:ident1}. We list the status of the hypotheses for the two examples of the next subsections and for the interface of section~\ref{sec:dfield} in table~\ref{tab:codim}.

\begin{table}[h]
\centering\small
\begin{tabular}{>{\raggedright}p{3.2cm}>{\raggedright}p{3.9cm}>{\raggedright}p{3.2cm}>{\raggedright\arraybackslash}p{3.4cm}}
\toprule
statement & cubic interface & interface with its own field & cubic boundary \\
\midrule
Lemmas~\ref{lem:Kvar}, \ref{lem:even}, \ref{lem:ckv1}, \ref{lem:ident1}, Propositions~\ref{prop:class1}, \ref{prop:rot1} & proved here & proved here & proved here \\
integrals & Proposition~\ref{prop:C1} & Proposition~\ref{prop:C1} & Proposition~\ref{prop:C1} \\
free data & Proposition~\ref{prop:free1} & Proposition~\ref{prop:free1} & Proposition~\ref{prop:free1} \\
analytic lemmas & at $\vep=0$, Lemma~\ref{lem:dfeps0} & at $\vep=0$, Lemma~\ref{lem:dfeps0} & at $\vep=0$, Lemma~\ref{lem:dfeps0} \\
Hyp.~\ref{hyp:defect}(a) & assumed; proved in~\cite{Reehorst:finite} & Hypothesis~\ref{hyp:dfield} & assumed; proved in~\cite{Reehorst:finite} \\
Hyp.~\ref{hyp:defect}(b) & assumed; proved in~\cite{Reehorst:finite} & shown in appendix~\ref{app:dfield} & assumed, with the renormalisation by the boundary; proved in~\cite{Reehorst:finite} \\
Hyp.~\ref{hyp:bulk} & by~\cite{Reehorst:sphere} & by~\cite{Reehorst:sphere} & by~\cite{Reehorst:sphere}, with its bulk finiteness hypothesis assumed; proved in~\cite{Reehorst:finite} \\
\bottomrule
\end{tabular}
\caption{Status of the statements and hypotheses of Theorem~\ref{thm:codim} for the cubic interface and for the cubic boundary with $N$ fields and a symmetric involution $\mathsf J$, whose couplings sit on the Neumann fields, and of Theorem~\ref{thm:dfield} for the interface of section~\ref{sec:dfield} with one bulk and one interface field, all at $p_c=3$. The entries give the status in this paper, and for Hypothesis~\ref{hyp:defect} at the cubic interface and the cubic boundary also the results of the forthcoming work~\cite{Reehorst:finite}, which this paper does not use. The bulk hypothesis for the $\phi^4$ bulk follows from~\cite{Reehorst:sphere} given its finiteness hypothesis, which part (a) of Hypothesis~\ref{hyp:defect} contains at $h=0$ for the two interfaces. At the boundary part (a) at $h=0$ concerns the half-space with the image lines, so that the bulk finiteness hypothesis is an extra assumption there, which the forthcoming work~\cite{Reehorst:finite} proves.}
\label{tab:codim}
\end{table}

\subsection{Cubic interface}
\label{sec:codimcubic}

Harribey, Klebanov and Sun consider the ${\rm O}(N)$ model in $d=4-\vep$ with the interface couplings $\tfrac12\lambda_1\phi_N\phi_a\phi_a+\tfrac1{3!}\lambda_2\phi_N^3$, $a=1,\dots,N-1$, on a plane of dimension $3-\vep$ and the bare couplings $\mu^{\vep/2}(\lambda_{1,2}+\delta\lambda_{1,2})$, that is with fixed codimension and $k=\tfrac12$~\cite[eqs.~(2.10), (2.11)]{Harribey:2023xyv}. With $g_4=\lambda_4/(4\pi)^2$ and $g_{1,2}=\lambda_{1,2}/(2\pi)$ their one-loop vector field reads~\cite[eq.~(2.13)]{Harribey:2023xyv}
\begin{equation}
\beta_{g_1}=-\tfrac\vep2g_1-\tfrac14g_1^2(g_1+g_2)+\tfrac13g_4\big((N+5)g_1+g_2\big) \, , \qquad \beta_{g_2}=-\tfrac\vep2g_2-\tfrac14\big((N-1)g_1^3+g_2^3\big)+g_4\big((N-1)g_1+3g_2\big) \, .
\label{eq:HKS}
\end{equation}
This is the cubic defect of section~\ref{sec:corollaries} with $N$ fields, which in the regularisation of section~\ref{sec:barefunctional} has $k=\tfrac32$ and codimension $1-\vep$.

\paragraph{Inner product.} With the defect term $\exp\int\tfrac1{3!}h_{ijk}\phi_i\phi_j\phi_k$ we have $h_{Naa}=-\lambda_1$ and $h_{NNN}=-\lambda_2$, and the free two-point matrix is $c=\tfrac16C_\phi^3$ on the ordered triples, with $C_\phi=\Gamma(\tfrac d2-1)/(4\pi^{d/2})$. Proposition~\ref{prop:low} with $p=3-\vep$ and $\vep k=\tfrac12\vep$, and with $p=3$ and $\vep k=\tfrac32\vep$, gives
\begin{equation}
G^\flat=-\frac1{768\pi^4}\Big(1+(\gamma_E+\log\pi+2)\,\vep+{\rm O}(\vep^2)\Big) \quad\text{and}\quad G^\flat=-\frac1{768\pi^4}\Big(1+\tfrac32(\gamma_E+\log\pi+2)\,\vep+{\rm O}(\vep^2)\Big)
\label{eq:Gcubic}
\end{equation}
per ordered triple, with fixed codimension and with fixed $p$. Both terms of order zero equal $\varpi_3c(0)$, which is negative. On the couplings $(g_1,g_2)$ the inner product of order zero is proportional to ${\rm diag}(3(N-1),1)$, the number of ordered triples of each coupling, and we find that $G_0\beta$ is closed for \eqref{eq:HKS} and for the boundary vector field of~\cite[eq.~(6.10)]{Harribey:2023xyv}, while with the identity matrix it is not closed for $N\neq\tfrac43$. The one-loop terms are integrated correlators of the free theory, whose total symmetry makes them gradients graph by graph, so that this checks the relative normalisation of the entries of the inner product and does not test the theorem.

\paragraph{Zeros.} The two regularisations describe the same theory at $\vep=0$ and different theories at $\vep\neq0$, of codimension one and $1-\vep$. The one-loop coefficients of order $\vep^0$ agree, since the simple pole of a one-loop graph enters $\hb$ multiplied by the weight $\vep(\sum k_{\rm in}-k_{\rm out})$ of its divergence, so that the product does not depend on the regularisation. The linear terms differ, $-\tfrac12\vep h$ with fixed codimension against $-\tfrac32\vep h$ with fixed $p$, and so do the inner products at order $\vep$, by \eqref{eq:Gcubic}. The zeros depend on the vector field only, and they differ at leading order. For one field, $N=1$, with the free bulk the zero has $g_2^{*2}=-2\vep$ with fixed codimension and $g_2^{*2}=-6\vep$ with fixed $p$. With the Wilson--Fisher bulk, $g_4=\tfrac13\vep$, the linear term of $\beta_{g_2}$ is $+\tfrac12\vep g_2$ with fixed codimension and $-\tfrac12\vep g_2$ with fixed $p$, so that the zero is real, $g_2^{*2}=2\vep$~\cite[eqs.~(3.11), (3.12)]{Harribey:2023xyv}, with fixed codimension and imaginary with fixed $p$.

\paragraph{Free energy.} At the real zero with the Wilson--Fisher bulk the potential at leading order is obtained by integrating $G_0\hb$, which gives $\Pi'(h_*)=-\vep^2/(768\pi^2)$. The one-loop terms of the vector field come from graphs without the derivative vertex of appendix~\ref{app:Yred}, so that \eqref{eq:HKS} is also the vector field of the functional with monomial vertices at this order. Under Hypothesis~\ref{hyp:codim} for this interface Theorem~\ref{thm:codim} identifies $\Pi'(h_*)$ with $(3/V_3)\log\vev{D}$, and we obtain the interface free energy relative to the trivial interface,
\begin{equation}
-\log\vev{D}=\frac{\vep^2}{1152} \, ,
\label{eq:ifF}
\end{equation}
at this ultraviolet zero, at leading order. The authors of~\cite{Harribey:2023xyv} do not give this quantity. A computation in conformal perturbation theory with the free correlators would determine it independently at this order, and it would test the normalisation of the inner product and the identification of the potential, not the higher orders of the theorem.

\subsection{Boundaries}
\label{sec:codimbdy}

We now list the marginal boundary couplings with $k\neq0$ and the even relevant boundary sources, with vertices invariant under $\mathsf J$, for the integer critical dimensions $d_c=3,4,6$ of the class. We take $N$ fields and $\mathsf J={\rm diag}(1_{N_{\rm N}},-1_{N_{\rm D}})$, and we write $a,b,c,d$ for the indices of the $N_{\rm N}$ Neumann fields and $\alpha$ for those of the $N_{\rm D}$ Dirichlet fields. As a function of $x_n$ the propagator \eqref{eq:image} is $f(x_n)+\mathsf Jf(-x_n)$, so that its normal derivative of order $j$ at the boundary is $f^{(j)}(0)(1+(-1)^j\mathsf J)$, and $\pr_n^j\phi_a|$ vanishes for odd $j$ and $\pr_n^j\phi_\alpha|$ for even $j$. A monomial invariant under $\mathsf J$ has an even number of Dirichlet legs, each with at least one normal derivative, and two of them have the dimension $2\Dp+2=d_c>p_c$ at $\vep=0$, so that no invariant monomial of dimension at most $p_c$ contains a Dirichlet field. At a boundary of $\phi^4$ theory in $d=4-\vep$ the marginal operators are therefore $\phi_a\phi_b\phi_c|$, with $k=\tfrac12$, and $\pr_n^2\phi_a|$, of dimension $\Dp+2$ and $k=-\tfrac12$, which is the direction of the equation of motion (appendix~\ref{app:Yred}). The operators $\phi_a|$, with $y=2$, and $\phi_a\phi_b|$, with $y=1$, are relevant, and at vanishing odd sources the boundary mass is tuned to zero, which is the special transition. At a Dirichlet boundary, with $N_{\rm N}=0$, there is neither a marginal coupling nor an even relevant source. For the cubic bulk in $d=6-\vep$ we find no marginal coupling among the invariant monomials, since $\phi^3|$ has dimension six, $\pr_n^2\phi_a|$ has $y=1$, and the marginal operators $\pr_n^3\phi_\alpha|$ and $\phi_a\pr_n\phi_\alpha|$ are odd under $\mathsf J$. Hence the only even relevant boundary source with $2\leq y<p_c$ at these critical dimensions is that of $\phi_a|$ at $d_c=4$. For $\mathsf J=-1$ the cubic bulk vertex is itself odd under $\mathsf J$, so that the Dirichlet boundary of the cubic bulk is outside the class, and its marginal operator $\pr_n^3\phi_i|$, which by the equation of motion equals $-\hat\nabla^2\pr_n\phi_i|$ there, is not a coupling of Theorem~\ref{thm:codim}.

For the sextic bulk in $d=3-\vep$ the couplings of $\tfrac1{4!}h_{abcd}\phi_a\phi_b\phi_c\phi_d|$ on the Neumann fields are marginal, with $k=1$. There the contraction of two legs of the bulk vertex $\tfrac1{6!}g_{ijklmn}\phi_i\phi_j\phi_k\phi_l\phi_m\phi_n$ with each other through the image, whose line carries the factor $\mathsf J$, generates the term $-\tfrac1{4!}\mathsf J_{ij}g_{ijabcd}\phi_a\phi_b\phi_c\phi_d|/(16\pi\vep)$ in the exponent, so that with the defect couplings in the exponent and the bulk interaction in the action we find $L_h(0,g)_{abcd}=\mathsf J_{ij}g_{abcdij}/(16\pi\vep)$, which for one field and $\mathsf J=1$ is $g/(16\pi\vep)$. For the ${\rm O}(N)$-invariant tensor $g_{ijklmn}=g\,\mathsf S_{ijklmn}$, with $\mathsf S$ the symmetrisation of $\delta_{ij}\delta_{kl}\delta_{mn}$, we find $L_h(0,g)=\tfrac15({\rm tr}\,\mathsf J+4)\,g\,\mathsf S_{abcd}/(16\pi\vep)$, with ${\rm tr}\,\mathsf J=N_{\rm N}-N_{\rm D}$, which vanishes at this order for $N_{\rm D}=N_{\rm N}+4$. A term which the bulk generates at $h\equiv0$ is a local boundary scalar of dimension $p_c$ which is even under $\mathsf J$ and under the symmetries of the bulk, and the odd normal derivatives of the Neumann fields vanish on the boundary at $h\equiv0$. For the quartic and the cubic bulk the candidates listed above are odd in the fields or under $\mathsf J$, or they do not exist, also for involutions $\mathsf J$ of both signs, and with Lemma~\ref{lem:transparent} we find that the boundaries of the sextic bulk with Neumann fields are the only boundaries or interfaces of the class at which the bulk generates a marginal coupling. At $p_c=2$ there is no even relevant source, so that the bare form of section~\ref{sec:barefunctional} with $L_h(0,g)\neq0$ applies and part (b) of Hypothesis~\ref{hyp:defect} is empty. Theorem~\ref{thm:codim} then holds under Hypotheses~\ref{hyp:codim} and~\ref{hyp:bulk}, with $F_D=W^\sharp_\vep$ of Lemma~\ref{lem:ident1} and the boundary at $h=0$ as the reference of $F_D$, and the vector field is regular by Proposition~\ref{prop:flat}, whose test at degree one shows that the term of $L_h(0,g)$ linear in $g$ has a simple pole. At the interface of the sextic bulk nothing is generated at $h=0$, and since all its vertices have an even number of legs no derivative vertex of a single field arises.

For the interfaces Lemma~\ref{lem:transparent} of section~\ref{sec:rescaling} applies with Proposition~\ref{prop:free1}, whose proof shows that no free dimension of a restricted operator is exceptional, and, for $p_c\geq3$, with Lemma~\ref{lem:dfeps0} in place of Lemma~\ref{lem:potential}.

\paragraph{Sextic Neumann boundary.} At this boundary the vector field contains a term of order zero in $h$. The graphs with one self-image line, with two boundary vertices joined by two lines and with a bulk and a boundary vertex give
\begin{equation}
\hb_h=-\vep h+\frac g{16\pi}-\frac3{4\pi}h^2+\frac{61}{384\pi^2}\,gh+\dots \, , \qquad \hB=-2\vep g+\frac5{48\pi^2}g^2+\dots \, ,
\label{eq:sexticbdy}
\end{equation}
where the dots stand for terms of higher order, among them those of order $h^3$ and $g^2$, which enter the zeros at relative order $\vep^{1/2}$ and $\vep$. The coefficient of $gh$ contains a graph in which the bulk vertex is joined to its image twice, whose divergence at the boundary is a power and is continued to a finite value. With their boundary coupling $\lambda=-h/3$, the coefficient of $h^2$, the ratio of the coefficients of $gh$ and $g$ and the zeros below, which do not depend on the normalisation of the bulk coupling, agree with~\cite[eqs.~(2.3) and~(2.6)]{SoderbergRousu:2023vpe} for one field, apart from a factor $\pi$ in the coefficient of the bulk coupling in their eq.~(2.3). At $g_*=96\pi^2\vep/5$ there are two real zeros, $h_\pm^2=8\pi^2\vep/5$, formal power series in $\vep^{1/2}$. The derivative of $\hb_h$ at $h_\pm$ is $\mp\tfrac35\sqrt{10\vep}$, so that $h_+$ is the ultraviolet and $h_-$ the infrared zero, while $h=0$ is not a zero. The inner product of order zero is $G_0=\pi c(0)=1/(384\pi^3)$, with $c(0)=(2C_\phi)^4/4!$, and integrating $G_0\hb$ we find, under the premises of Theorem~\ref{thm:codim},
\begin{equation}
\Pi'(h_+)-\Pi'(h_-)=\frac{\sqrt{10}}{600\pi}\,\vep^{3/2}
\label{eq:sexticPi}
\end{equation}
at leading order, with corrections of relative order $\vep$, since the corrections of relative order $\vep^{1/2}$ are odd in $h$ and cancel in the difference. By Theorem~\ref{thm:codim} this is the difference of $p\,\cW_F/V_p$ at the two zeros, which does not depend on the reference, and it is positive, in agreement with a potential which decreases towards the infrared for $G_0>0$. The value $\Pi'(0)=\hb(0,g_*)\cdot\pr\cW_F(0)/V_p$ at the reference is of order $\vep^2$, since the free one-point function of $\phi^4|$ vanishes on the line. Section~\ref{sec:eulerfixed} identifies the potential with the Euler coefficient only at fixed $p$, and we do not compare \eqref{eq:sexticPi} with the boundary central charges.

\paragraph{Cubic Neumann boundary.} The simplest boundary with a marginal coupling is $\tfrac1{3!}h\phi^3|$ at a Neumann boundary of $\phi^4$ theory with one field in $d=4-\vep$, with fixed codimension and $k=\tfrac12$. The symmetry $\phi\to-\phi$ of the boundary at $h=0$ gives $L_h(0,g)=0$, and the even relevant source is that of $\phi|$, with $y=2$, whose dimension is not exceptional. With $g_2=-h/(2\pi)$ and $g_4=\lambda/(16\pi^2)$ as for the interface, the one-loop vector field reads
\begin{equation}
\beta_{g_2}=-\tfrac\vep2g_2-2g_2^3+\tfrac92g_4g_2 \, ,
\label{eq:bdybeta}
\end{equation}
where the last term contains the boundary anomalous dimension of $\phi|$, which comes from the contraction of the bulk vertex with its own image. This agrees with~\cite[eqs.~(6.5) and~(6.10)]{Harribey:2023xyv} at $q=1$. The propagator on the boundary is twice that of the interface~\cite[eq.~(6.4)]{Harribey:2023xyv}, so that $G_0=-1/(96\pi^4)$ per ordered triple, and the boundary vector field is closed with it. With the Wilson--Fisher bulk the zero $g_2^{*2}=\tfrac12\vep$ is real, with the exponent $-2\vep$~\cite[eq.~(6.13)]{Harribey:2023xyv}, and with the free bulk it is imaginary. Integrating $G_0\hb$ we find $\Pi'(h_*)=-\vep^2/(192\pi^2)$ at leading order. Under Hypothesis~\ref{hyp:codim} for this boundary and the finiteness hypothesis of~\cite{Reehorst:sphere} for the bulk, Theorem~\ref{thm:codim} then gives
\begin{equation}
-\log\vev{D}=\frac{\vep^2}{288}
\label{eq:bdyF}
\end{equation}
relative to the Neumann boundary at the special transition, at leading order. We do not know of an independent computation of this quantity, which conformal perturbation theory on the hemisphere with the free Neumann correlators would provide. For the cubic interface and the cubic Neumann boundary minimal subtraction generates the vertices $Y_r(\pr^2\phi_r)|$ on the defect, which are not monomial vertices, while Hypothesis~\ref{hyp:codim} is stated for the functional with monomial vertices, and appendix~\ref{app:Yred} relates the two.

\subsection{Couplings of weight zero}
\label{sec:codimzero}

In this subsection we drop the reflection $x_n\to-x_n$ of an interface and the invariance of the boundary vertices under $\mathsf J$, and we add the operators of weight zero to the couplings. On the line we have $2\Dp+1=p$, so that the restricted normal derivative $\pr_n\phi|$, of dimension $\Dp+1=p-\Dp$, is the shadow of $\phi|$ on the plane, and $\mathcal T_{ij}=\phi_i\pr_n\phi_j|$ has the dimension $p$ for every $\vep$. We couple these operators through $\exp\int d\mu_p\,\theta^{ij}\phi_iD_n\phi_j|$, with $D_n$ the covariant normal derivative, which equals $\pr_n$ on the even class, and at a boundary only for Neumann fields $i$ and Dirichlet fields $j$. The vertex of $\theta$ has the weight $d-2-2\Dp$, which vanishes on the whole line, so that $k=0$ for $\theta$, and we do not count $\theta$ in the operator $\Ec$, as for the gauge field. For the cubic bulk, $p_c=5$, the source of the operator $\pr_n\phi|$ has the even dimension $y=2$, the operator is odd under the reflection $x_n\to-x_n$, and with $\theta\neq0$ we add its source $s_{\rm d}$ to the even relevant sources.

The operators $\mathcal T_{ij}$ are restricted normal components of currents of the free theory. Folding the interface we obtain $2N$ fields on a half-space with the boundary involution which exchanges the two copies. The free theory of the $2N$ fields is invariant under ${\rm O}(2N)$, the trivial interface preserves only the commutant ${\rm O}(N)\times{\rm O}(N)$ of the involution, and the normal components at the boundary of the currents of the $N^2$ broken generators are the operators $\mathcal T_{ij}$. As for every defect which breaks a symmetry~\cite{Drukker:2022pxk}, they are exactly marginal in the free theory, and $\theta$ moves the interface along the free interfaces with the gluing conditions $\phi_+=M\phi_-$ and $\pr_n\phi_+=M^{-{\rm T}}\pr_n\phi_-$, where $M=(1-\tfrac12\theta^{\rm T})^{-1}(1+\tfrac12\theta^{\rm T})$ (Proposition~\ref{prop:zerofree}). For antisymmetric $\theta$ the matrix $M$ is orthogonal and the interface rotates the fields on one side. With the bulk interaction at $g_*$ the symmetric part $\tfrac12\pr_n(\phi_i\phi_j)|$ has the dimension of $\phi_i\phi_j$ plus one at the trivial interface, so that its weight is minus the anomalous dimension of $\phi_i\phi_j$.

\paragraph{Integrals.} The vertex of $\theta$ has one leg with a normal derivative. Between two defect points the line of $\phi$ with $\pr_n\phi$ vanishes, since both normal coordinates vanish, the line of $\pr_n\phi$ with $\pr_n\phi$ is $2\Dp C_\phi|y_1-y_2|^{-2\Dp-2}$, a line with the exponent $\Dp+1$ and without numerator, and a leg $\pr_n\phi$ into the bulk is a marked line of appendix~\ref{app:defectmero}. The proofs of the meromorphy, of the form with one defect point held fixed and of the bounds of the polar parts in Proposition~\ref{prop:C1} apply to these integrals, since they use the exponents of the pairs as independent complex numbers and the marked lines only through their numerators. The exclusion of the line in Proposition~\ref{prop:Aline} does not carry over, since there are sectors whose exponent \eqref{eq:Aexp} vanishes identically on the line, such as the line of $\pr_n\phi$ between two vertices of $\theta$ together with a line of $\phi$ between two cubic vertices. We therefore determine the hyperplanes of possible poles which contain the line, and we show in Lemma~\ref{lem:zerochain} that the residues on them vanish. For a set of coincidences $F$, that is a partition of some of the points into sets which collapse, with the lines to image points counted as lines at a boundary, let $s_F$ be the exponent of the collapse plus the order $\nu$ of the Taylor term, $K_F$ the product of the lines inside the sets of $F$ and $H_F$ the space of the normal coordinates of $F$. The residue on the hyperplane $s_F=0$ is $\int_{S(H_F)}K_FP_\nu$, with $P_\nu$ a homogeneous polynomial of degree $\nu$. We state the holomorphy of the integrals near the line in flat space as a hypothesis, and we carry it to $S^d$ in appendix~\ref{app:codimzero}.

\begin{hypothesis}[Holomorphy at the line]
\label{c:residues}
In flat space let the defect be an interface, or a boundary whose bulk vertices are invariant under $\mathsf J$, of section~\ref{sec:codimsetting}, with the vertices of the current and of the seagull among the bulk vertices, and with defect vertices which are monomials in the restricted fields, vertices of $\theta$ and, for $p_c=5$, vertices of $s_{\rm d}$. We admit in addition bulk vertices with two legs and no derivative whose coefficient is a matrix of functions of the even class, which at a boundary commutes with $\mathsf J$, with distinguished legs, so that the coefficient need not be symmetric. Let $\Gamma$ be a graph with these vertices and independent exponents of its lines, where the exponent of a line is that of the propagator before its normal derivatives and at a boundary the direct and the image term have one exponent. Then for sources and gauge field of the even class with compact support the integral of $\Gamma$, and this integral with one defect point held fixed, are holomorphic near every point of the line on which all exponents equal $\tfrac12(d-2)$, with $d$ outside a discrete set.
\end{hypothesis}

The hypothesis concerns flat space, and Theorem~\ref{thm:codim} does not use it. In appendix~\ref{app:codimzero} we show that some hyperplanes of possible poles contain the line and that the residues on them vanish identically, so that the hypothesis states that these hyperplanes carry no poles. The vertices with two legs and no derivative arise on $S^d$, where the derivative at a vertex of the current also acts on the conformal factors of its two lines, and in the same appendix we carry the hypothesis to $S^d$, at an interface and at a boundary, with a neighbourhood and bounds which do not depend on the sources. For $d_c=3,4,6$ the forthcoming work~\cite{Reehorst:finite} proves it at interfaces and at boundaries.

\begin{theorem}[Couplings of weight zero]
\label{thm:codimzero}
Let the bulk satisfy Hypothesis~\ref{hyp:bulk} with $d_c\in\{3,4,6\}$. Let the defect be an interface whose vertices are monomials in the restricted bulk fields together with the vertices of $\theta^{ij}$ for all $i,j$, or a boundary whose bulk vertices are invariant under $\mathsf J$ and whose vertices are monomials in the restricted fields together with the vertices of $\theta^{ab}$ for Neumann fields $a$ and Dirichlet fields $b$, without a reflection symmetry, and for $d_c=6$ with the vertex of the source $s_{\rm d}$ of $\pr_n\phi|$. Let the sources be of the even class with vanishing odd and non-integer sources. Assume Hypothesis~\ref{hyp:codim} for these vertices, with $\theta$ among the couplings and the bare couplings $\theta_0=\theta+L_\theta(h,\theta,g|)$, where $L_\theta$ is a real pure pole without terms of degree zero and one which vanishes at $h=\theta=0$, and assume Hypothesis~\ref{c:residues}. Then the gradient formula \eqref{eq:main} holds on the space of the couplings $(h,\theta)$, with $F_D$ and the curvature terms of Theorem~\ref{thm:codim}, a regular potential and a regular symmetric inner product, and the value at a zero is that of Theorem~\ref{thm:codim}. The term of order zero of the inner product is $\varpi_{p_c}$ times the block diagonal matrix of $c_{ab}(0)$ and $c_\theta(0)$, with $c_\theta=2\Dp C_\phi^2$ at an interface and $8\Dp C_\phi^2$ at a boundary for each ordered pair of indices, and it is nondegenerate.
\end{theorem}

We prove the theorem in appendix~\ref{app:codimzero}, where we go through the proof of Theorem~\ref{thm:codim}. No step of it uses a nonzero weight, since the inner product of $W^\flat_D$ at the free defect is finite at $k=0$, and for $p_c=2$ the factor $\vep(1+2k)=\vep$ of Lemma~\ref{lem:ident1} multiplies the pole of $\Gamma(1-\tfrac p2)$. Hypothesis~\ref{c:residues} enters only through the integrals, for which it gives, with Lemmas~\ref{lem:zerochain} and~\ref{lem:sphereflat}, the statements of Proposition~\ref{prop:C1}, on $S^d$ and in flat space, for sources of the class and couplings which depend on the point. For the cubic bulk the vertex of $s_{\rm d}$ has a single leg with a normal derivative, whose lines are of the kinds above. At the trivial interface $\pr_n\phi|$ is a primary with a positive two-point function and the free dimension three, which is not exceptional, so that $s_{\rm d}$ enters Theorem~\ref{thm:regW} and the defect divergence scheme as any even source. Once $\theta$ breaks the reflection, at $d_c=6$ also $\pr_n^3\phi|$, and $\pr_n^3\phi_\alpha|$ at a boundary, of dimension $\Dp+3=p_c$ at $\vep=0$, is marginal. By the equation of motion it is a combination of $\hat\nabla^2\pr_n\phi|$, a tangential derivative of the operator of $s_{\rm d}$, and of the operators $\phi\,\pr_n\phi|$ of $\theta$ with the bulk coupling as coefficient, so that we do not take it as a further coupling, and Hypothesis~\ref{hyp:codim} for these vertices contains this reduction. The reflection maps $\theta$ to $-\theta$, and for $p_c=5$ also $s_{\rm d}$ to $-s_{\rm d}$, and it leaves the other couplings and the even sources invariant, so that $\hb^\theta$ is odd in $\theta$, the point $\theta=s_{\rm d}=0$ is invariant under the flow, and there the theorem reduces to Theorem~\ref{thm:codim}. At $h=g=0$ the vector field $\hb^\theta$ vanishes, and the free functional on the unit sphere at constant $\theta$ vanishes for non-integer $p$ and every $\theta$ (Proposition~\ref{prop:zerofree}), which gives the constant potential which the gradient formula then requires. Hypothesis~\ref{hyp:codim} for these vertices concerns the bare functional whose defect vertices are the monomial vertices and the vertices of $\theta$, and for $d_c=6$ of $s_{\rm d}$. For $d_c=4$, since the rule of Proposition~\ref{prop:Yred} does not extend to the vertices of $\theta$, this hypothesis is not obtained through that proposition from the finiteness of minimal subtraction with the vertices $Y_r(\pr^2\phi_r)|$. The forthcoming work~\cite{Reehorst:finite} proves Hypothesis~\ref{hyp:codim} for these vertices at interfaces and at boundaries for $d_c=3,4,6$.

\paragraph{Example.} For one field and the quartic bulk in $d=4-\vep$, with the vertex $-\tfrac1{4!}\lambda\phi^4$ in the exponent, we take the coupling $\theta$ alone. At first order in $\lambda$ and to all orders in $\theta$, the pole of a bulk vertex near the interface gives
\begin{equation}
\hb^\theta=\frac{\lambda}{16\pi^2}\,\frac{\theta\,(1-\tfrac14\theta^2)}{1+\tfrac14\theta^2} \, ,
\label{eq:zerobeta}
\end{equation}
whose slope at $\theta=0$ is the anomalous dimension $\lambda/(16\pi^2)$ of $\phi^2$, so that $\theta$ is irrelevant at the Wilson--Fisher zero. On the unit sphere the functional at first order is $W_D=-\tfrac18\lambda C_\phi^2r^2\int_{S^4}(2|X_n|)^{-4}=-\lambda r^2/(768\pi^2)$, with the reflection coefficient $r=\theta/(1+\tfrac14\theta^2)$ of Proposition~\ref{prop:zerofree}, and the two-point coefficient of $\mathcal T$ at the interface $\theta$ is $c(\theta)=c(0)/(1+\tfrac14\theta^2)^2$. With $G=\varpi_3c(\theta)$ we find
\begin{equation}
\frac{3}{V_3}\,\pr_\theta W_D=G\,\hb^\theta=\frac{\lambda\,\theta\,(\theta^2-4)}{16\pi^4(\theta^2+4)^3}
\label{eq:zerocheck}
\end{equation}
for all $\theta$ (appendix~\ref{app:checks}). This check involves integrated free correlators along the free interfaces, and it tests the term of order zero of the inner product at weight zero and the summation of the chains of vertices of $\theta$, not the higher orders of the theorem. The zeros of \eqref{eq:zerobeta} at finite $\theta$ are the trivial interface and the factorised Neumann and Dirichlet boundaries at $\theta=\pm2$. In the coordinate $\alpha$ with $\theta=2\tan(\alpha/2)$, which covers the whole circle of free interfaces, the vector field is $\lambda\sin(2\alpha)/(32\pi^2)$, with the further zero $\alpha=\pi$, the interface $\phi_+=-\phi_-$ at $\theta=\infty$. The boundaries at $\theta=\pm2$ and the interface at $\alpha=\pi$ are zeros with a constant term, so that the theorem does not identify their potential, and we compute their free energy directly from $W_D$, which vanishes at $\alpha=\pi$, while at $\theta=\pm2$ and at the Wilson--Fisher zero it gives $-\log\vev{D}=\vep/144$ relative to the trivial interface at leading order. At $\lambda_*=16\pi^2\vep/3$ the slope of \eqref{eq:zerobeta} at $\theta=\pm2$ is $-\tfrac13\vep$, which is the dimension of $\phi|$ at the special transition plus that of $\pr_n\phi|$ at the ordinary transition minus $p$, each shifted by $-\tfrac16\vep$ from its free value~\cite[sec.~3]{Bissi:2018mcq}.

\section{Defects with their own fields}
\label{sec:dfield}

In this section an interface carries a scalar field $\hat\phi$ of its own. With the dimension of the defect fixed the continuation in $d$ does not regulate the loops of $\hat\phi$, and we use the regularisation with fixed codimension of section~\ref{sec:codim}. For the interface of $\phi^4$ theory with one bulk field, one interface field and the marginal couplings $\hat\phi^6$ and $\hat\phi^2\phi^2$ we state a hypothesis on the bare form and the finiteness of the flat functional. The integrals with lines of the interface field are those of Proposition~\ref{prop:C1}, and we state the gradient formula under this hypothesis and the bulk hypothesis.

\subsection{Setting}
\label{sec:dfsetting}

Let $d=4-\vep$ and $p=3-\vep$, and let the interface sit on the equator of $S^d$ as in section~\ref{sec:codimsetting}, with $D_0=2$ fixed directions along it, the normal coordinate and $m=1-\vep$ continued directions. A term of the bare functional with bulk and interface points is the Gram integral of section~\ref{sec:codimsetting}, with the propagator $C_\phi\varrho^{-2\Dp}$ of the bulk field between any two points and the propagator $C_{\hat\phi}\varrho^{-2\Delta_{\hat\phi}}$ of the interface field between interface points, where $C_{\hat\phi}=\Gamma(\tfrac p2-1)/(4\pi^{p/2})$, and the bare functional is its value on the line $\Dp=\tfrac12(d-2)$, $\Delta_{\hat\phi}=\tfrac12(p-2)$ in the space of $(d,\Dp,\Delta_{\hat\phi})$. By Proposition~\ref{prop:C1} this line lies in no hyperplane of poles of the integrals, with the exponents of all lines as parameters. There $C_{\hat\phi}\varrho^{-(p-2)}$ is the inverse of $-\hat\nabla^2+\tfrac14p(p-2)$ on $S^p$ also at non-integer $p$, since by \eqref{eq:mu} the kernel $\varrho^{-(p-2)}$ has the eigenvalues $4\pi^{p/2}/\big(\Gamma(\tfrac p2-1)(l+\tfrac p2)(l+\tfrac p2-1)\big)$ on the harmonics of degree $l$. A conformal map multiplies $\varrho^2$ by $\Omega\Omega'$, so that an interface vertex with $a$ legs $\hat\phi$ and $b$ legs $\phi$ has the weight $p-a\Delta_{\hat\phi}-b\Dp$ for all values of the parameters, which is $y+\vep k$ with $y=3-\tfrac a2-b$ and $k=\tfrac12(a+b-2)$.

We take one bulk field with the interaction $\tfrac1{4!}\lambda\phi^4$ and the interface vertices $\exp\int(\tfrac1{6!}h_6\hat\phi^6+\tfrac14h_4\hat\phi^2\phi^2)$, with $k=2$ for $h_6$ and $k=1$ for $h_4$, and we assume the reflections $\hat\phi\to-\hat\phi$, $\phi\to-\phi$ and $x_n\to-x_n$. They exclude the marginal vertices $\hat\phi^4\phi$ and $\phi^3$, the second of which generates the vertices $Y_r(\pr^2\phi_r)|$ of appendix~\ref{app:Yred}. The relevant sources are those of $\hat\phi^2$ and $\phi|$, with $y=2$, those of $\hat\phi^4$, $\phi^2|$ and $\hat\phi^2\phi$, with $y=1$, and sources of non-integer dimension. The source of $\pr_n\phi|$ and the marginal operators $\phi\pr_n\phi|$ and $\hat\phi^2\pr_n\phi|$ are odd under $x_n\to-x_n$. We set the sources of odd and of non-integer dimension to zero, and the source of $\phi|$, whose dimension is even, vanishes by the reflection of $\phi$. Then only the source $s_2$ of $\hat\phi^2$ remains. The sources of $\hat\phi^4$ and $\phi^2|$ are invariant under the three reflections and vanish only since their dimension is odd. They mix with each other through $h_4^2$, and since no odd term can be built from the even blocks (Lemma~\ref{lem:parity}), they can be set to zero together. Hence the conformal interface at a zero of $\hb$ is multicritical, with the three relevant directions $s_2$, $\hat\phi^4$ and $\phi^2|$ tuned to zero. The defect density vanishes on the even class by Proposition~\ref{prop:class1}, so that $F_D=W^\flat_D$ is the renormalised interface functional. The flat bare quantities are those of the following hypothesis, which include a rescaling of the legs of $\hat\phi$, and on $\cB_1$ and on the spheres we define the functional by \eqref{eq:defcurved}, with the curvature terms $A\hR+CP_{\perp \perp}$ in the bare source of $s_2$, where $P_{\perp \perp}$ is the normal component of the restricted bulk Schouten tensor.

\begin{hypothesis}[Interface field in flat space]
\label{hyp:dfield}
Let the interface of this section lie on the plane $x_n=0$ of flat space, with the bulk bare sources and the density of the finiteness hypothesis of~\cite{Reehorst:sphere} for the class with $D_0+1$ fixed coordinates and with bulk sources even in $x_n$. At vanishing sources of $\hat\phi^4$ and $\phi^2|$ there are bare relevant sources of the interface $s_{t,0}=\mu^{\vep k_t}Z_t(s_t-F_t)$ and a local density $\cX_D$ of dimension $p$ with pure-pole coefficients and Weyl weight $-\vep$. Here $Z_t-1$ is a pure pole in $h$ and $g|$ which vanishes at $h\equiv0$, and $F_t$ is local of dimension $y_t$ at $\vep=0$ with pure-pole coefficients, built from sources of lower dimension, among them the gradients of the couplings along the interface and the normal Laplacians of the bulk sources at the interface. The flat functional of these bare sources, with the bulk and interface densities added, is finite at each order in the sources, for sources of the even class and families which depend analytically on $\vep$. The bare functional is written in the field $\hat\chi$ with $\hat\phi=\hat{\mathsf Z}\hat\chi$, $\hat{\mathsf Z}=(1+\hat\zeta)^{-1/2}$, where $\hat\zeta$ is a real pure pole in $(h,g|)$ which vanishes at $h=0$ and has no term of degree zero or one, and the legs of $\phi$ at the interface carry a rescaling $\mathsf Z|$ of the bulk field, where $\mathsf Z|^2-1$ is a real pure pole in $g|$ without term of degree zero or one. With these rescalings included the bare marginal couplings are $\mu^{\vep k}(h+L_h(h,g|))$ with real pure poles $L_h$ which vanish at $h=0$ and have no terms of degree zero and one. The functional contains no kinetic vertex of $\hat\phi$ or of $\phi$ and no vertex $\pr^2\phi$ or $\pr_n^2\phi$ on the interface, and the bare sources and $\cX_D$ are covariant under the constant rotations of $\phi$ and $\hat\phi$ and under the rotations and translations along the interface.
\end{hypothesis}

\subsection{Gradient formula}
\label{sec:dfthm}

\begin{theorem}[Interface with its own field]
\label{thm:dfield}
Let the bulk be $\phi^4$ theory with one field in $d=4-\vep$ at a zero $g_*$ as in Hypothesis~\ref{hyp:bulk}(b), and let the interface of dimension $p=3-\vep$ carry one field $\hat\phi$ with the couplings $h=(h_6,h_4)$, in the regularisation with fixed codimension, with the three reflections, sources of the even class and vanishing odd and non-integer sources, so that the sources of $\hat\phi^4$ and $\phi^2|$, invariant under the reflections, are tuned to zero. Let the source $s_2$ of $\hat\phi^2$ be in the defect divergence scheme of Lemma~\ref{lem:scheme}, with the curvature terms of its bare source constructed as in Theorem~\ref{thm:regW}. Assume Hypothesis~\ref{hyp:dfield}. Then the gradient formula \eqref{eq:main} holds for $F_D=W^\flat_D$ with a regular potential and a regular symmetric inner product whose term of order zero is $\varpi_3c_{ab}(0)$. At a zero $h_*$ of $\hb$ which is a formal power series in a positive power of $\vep$ without constant term, $\Pi'(h_*)=(p/V_p)\log\vev{D}$ on the unit sphere, relative to the transparent interface with the decoupled field $\hat\phi$.
\end{theorem}

We prove the theorem in appendix~\ref{app:dfield}. The proof goes through that of Theorem~\ref{thm:codim}, and the field $\hat\phi$ enters it at five places, which we write out there: the integrals with lines of $\hat\phi$ on the sphere, the bare form, in which the rescaling $\hat{\mathsf Z}$ enters the bare marginal couplings as well as the bare source, the free data of the composites of $\hat\phi$, its exceptional dimension, and the defect density. The analytic lemmas at non-integer $p$ are needed only for the leading poles at $\vep=0$, where the continued directions of the interface number one (Lemma~\ref{lem:dfeps0}). With several bulk or interface fields the bare functional contains vertices with derivatives and the bare field of the rotations of $\hat\phi$, whose covariance under the background gauge transformations is open, and we do not state the theorem there. With $p$ continued, tangential evanescent operators exist, and their lowest dimensions at $\vep=0$ are $5$ and $10$ for tensors and singlets, above $p_c=3$.

\paragraph{Example.} With the interface vertices in the exponent as above and the relevant sources at zero we find, to second order in the couplings,
\begin{equation}
\hb^6=-2\vep h_6-\frac5{48\pi^2}h_6^2 \, , \qquad \hb^4=-\vep h_4-\frac1{2\pi^2}h_4^2+\frac\lambda{16\pi^2}h_4 \, ,
\label{eq:dfbeta}
\end{equation}
so that in the sign of the action, $-h$, the couplings have positive quadratic terms. The terms in $h_4$ come from one-loop graphs, and the term in $h_6^2$ from the graph with three lines of $\hat\phi$ between two vertices, which has two loops. At third order the triangle of bulk lines between three vertices $h_4$ is a one-loop graph without subdivergence, and it adds $-\tfrac{15}{16\pi^2}h_4^3$ to $\hb^6$. Of the other terms of third order we have computed only the term $h_6h_4^2$ of $\hb^4$, which we give below. They change the zeros at relative order $\vep$ and do not enter the slopes and the free energies at leading order. With the Wilson--Fisher bulk, $\lambda_*=\tfrac{16}3\pi^2\vep$, the zeros are $h_{6*}=-\tfrac{96}5\pi^2\vep$ and $h_{4*}=-\tfrac43\pi^2\vep$, both stable in the infrared, with the slopes $2\vep$ and $\tfrac23\vep$. The free two-point coefficients are $C_{\hat\phi}^6/720$ and $C_{\hat\phi}^2C_\phi^2/4$, so that the inner product of order zero is ${\rm diag}\big(-1/(5898240\pi^4),-1/(2048\pi^4)\big)$, negative definite, and $G_0$ times the vector field \eqref{eq:dfbeta} is closed, as Lemma~\ref{lem:ngcurl} requires at second order. The term $h_4^3$ is not of this form. The terms of the inner product linear in the couplings are diagonal, and the entry for $h_4$ does not contain $h_6$, so that at third order the gradient formula requires the term $-\tfrac1{1024\pi^2}h_6h_4^2$ in $\hb^4$. We find this term with this coefficient. It comes from one graph, in which two lines of $\hat\phi$ join the vertex $h_6$ to each of two vertices $h_4$ and a bulk line joins the latter. Integrating $G_0\hb$ and using the theorem, we obtain the interface free energy relative to the transparent interface at leading order,
\begin{equation}
-\log\vev{D}=-\frac{\pi^2\vep^3}{72000}-\frac{\pi^2\vep^3}{15552}=-\frac{19\pi^2\vep^3}{243000} \, ,
\label{eq:dfF}
\end{equation}
and $-133\pi^2\vep^3/576000$ with the free bulk, where $h_{4*}=-2\pi^2\vep$. The first term is that of the decoupled $\hat\phi^6$ theory in $3-\vep$ dimensions. Fei, Giombi, Klebanov and Tarnopolsky derive the leading change of $\tilde F=\sin(\tfrac{\pi d}2)\log Z_{S^d}$ of a conformal field theory in $d$ dimensions under a weakly relevant perturbation from integrated correlators on the sphere~\cite[eqs.~(4.21)--(4.23)]{Fei:2015oha}. The same integrals on $S^p$, with $d$ replaced by $p$, give the change of $\tilde F=\sin(\tfrac{\pi p}2)\log\vev{D}$ under a defect perturbation, and in this form their eq.~(4.21) is the gradient formula at leading order, with the inner product $2\pi^{1+p}C_2/\Gamma(1+p)$. Each term of \eqref{eq:dfF} agrees with their eq.~(4.22). At $p=3$ this agreement is equivalent to the identity $-\tfrac13V_3\varpi_3=\tfrac13\pi^4$, so that it tests the normalisation of the inner product of order zero together with the identification of the potential, and neither the coefficients of \eqref{eq:dfbeta} nor the orders beyond the leading one. We do not know of a computation of \eqref{eq:dfbeta} in the literature.

\section{Bulks with fermions}
\label{sec:fermions}

In this section we extend the results for lines and surfaces to bulks of scalar fields and Dirac fermions with Yukawa and quartic couplings in $d=4-\vep$, whose functional on the sphere is constructed in~\cite[sec.~6.3]{Reehorst:sphere}, with defect vertices which are monomials in the restricted scalar fields, and we treat defects of dimension three, on which the restricted fermion bilinears are further couplings. We then treat lines and surfaces in bulks with fermions below four dimensions, whose surfaces carry restricted bilinears as well, and lines in bulks with four-fermion couplings near two dimensions.

\subsection{Setting}
\label{sec:fermsetting}

The bulk has $N$ real scalar fields $\phi_i$ and $N_f$ Dirac fermions, with the quartic couplings $\tfrac1{4!}\lambda_{ijkl}\phi_i\phi_j\phi_k\phi_l$ and the Yukawa couplings $\phi_i\bar\psi Y^i\psi$, where the flavour matrices $Y^i$ are hermitian and contain no $\gamma_5$, with $k=1$ and $k=\tfrac12$~\cite[sec.~8.3]{Reehorst:sphere}. The background gauge field of the field rotations takes values in the Lie algebra of ${\rm O}(N)\times{\rm U}(N_f)$. The fermion field has no source, so that the fermions enter the bare functional only through closed loops, whose traces are polynomials in the scalar products of the chords between their points and of the gauge field~\cite[eq.~(84)]{Reehorst:sphere}. The bulk sources of odd dimension vanish, and the bulk relevant source is the source $\sM$ of $\tfrac12\sM_{ij}\phi_i\phi_j$. The defect vertices and the bare defect sources are those of section~\ref{sec:barefunctional}, with monomials in the restricted scalar fields, together with the restricted bilinears of section~\ref{sec:fermp3} at $p=3$.

A restricted fermion bilinear has the free dimension three, so that it is irrelevant on lines and surfaces and marginal at $p=3$. Section~\ref{sec:fermlinesurf} treats lines and surfaces and section~\ref{sec:fermp3} defects of dimension three.

Below four dimensions we consider the bulks with the vertices $\tfrac1{(2m+2)!}\lambda\cdot\phi^{2m+2}$ and $\phi_{a_1}\cdots\phi_{a_m}\bar\psi Y^{a_1\dots a_m}\psi$, with an integer $m\geq2$ and hermitian flavour matrices which are symmetric in the scalar indices, with $k=m$ and $k=\tfrac12m$, whose critical dimension is $d_c=2+2/m$. For $m=2$ this is the sextic bulk in $d=3-\vep$ with the couplings $\phi_a\phi_b\bar\psi Y^{ab}\psi$, and for $m\geq3$ the critical dimension is not an integer. The relevant bulk sources of integer dimension are the sources of $\phi^{m+2}$ and of the fermion bilinears with a flavour matrix, of dimension one, and the source $\sM$ of $\phi_a\phi_b$, of dimension two, while all others have non-integer dimension. Near two dimensions we consider the bulks of Dirac fermions with the four-fermion couplings of~\cite[sec.~8.6]{Reehorst:sphere}, infinitely many, in $d=2-\vep$ with $\vep<0$, whose relevant sources are those of the bilinears, of dimension one. We call the three kinds the \emph{Yukawa bulk}, the \emph{bulks below four dimensions} and the \emph{four-fermion bulks}. None of them contains $\gamma_5$, and their traces are polynomials in the scalar products of the chords and of the gauge field~\cite[eq.~(84) and sec.~8.6]{Reehorst:sphere}.

\begin{hypothesis}[Bulks with fermions]
\label{hyp:ferm}
For a bulk of this section, Hypotheses~\ref{hyp:defect} and~\ref{hyp:bulk} are the statements of section~\ref{sec:hypotheses} with the bare functional of this section and with the following bulk bare sources and density $\cX$ at $h=0$. For the Yukawa bulk they are those of~\cite[Hypothesis~1]{Reehorst:sphere} for the Yukawa theory~\cite[sec.~8.3]{Reehorst:sphere}, with gauge-field counterterms in the Lie algebra of the field rotations without a term of degree zero~\cite[Prop.~36]{Reehorst:sphere} and the regular rotation parameter of~\cite[Lemma~25]{Reehorst:sphere}. For the bulks below four dimensions the bare couplings are $g+L(g)$ with a real covariant pure pole $L$ without terms of degree zero and one, and the bare gauge field is $a_\mu+N_ID_\mu g^I$ with a covariant pure pole $N_I$ in the Lie algebra of the field rotations without a term of degree zero. The bare source of $\sM$ is $Z_\sM\big(\sM-\mathsf d_ID^2g^I-\mathsf e_{IJ}D_\mu g^ID^\mu g^J\big)$, with real pure poles $Z_\sM-1$, $\mathsf d_I$ and $\mathsf e_{IJ}$, and $\cX$ is a local scalar of dimension $d_c$ with pure-pole coefficients. For the four-fermion bulks they are those of~\cite[sec.~8.6]{Reehorst:sphere}. Part (a) of Hypothesis~\ref{hyp:bulk} states the regularity of the bulk vector field, of the rotation parameter $\xi$, which has a part in ${\rm u}(N_f)$, and of the coefficients of the Weyl variations of the bulk sources on $\cB$, and the vanishing of the inhomogeneous variation of $\sM$ at $g=0$ on $\cB$. Part (b) places the bulk at a zero which is a formal power series in $\vep^{1/2}$ without constant term, with $\mathsf m=2$ in Hypothesis~\ref{hyp:bulk}(b), in the divergence scheme of $\sM$ where this source exists.
\end{hypothesis}

For the bulks below four dimensions, with $m\geq2$, the sphere paper states no finiteness hypothesis, and Hypothesis~\ref{hyp:defect}(a) at $h=0$ with these bare sources is the bulk finiteness statement. For $m\geq3$ no local scalar of the non-integer dimension $d_c$ can be built from sources of integer dimension, so that there $\cX$ vanishes, there is no anomaly, and the only curvature term of the bulk is that of the bare source of $\sM$. The sphere paper constructs the fermion loops and proves their properties for the Yukawa vertex, with one scalar leg, and the following lemma extends them to the vertices with $m$ scalar legs.

\begin{lemma}[Vertices with several scalar legs]
\label{lem:fermmleg}
Let the bulk be one of the bulks below four dimensions, with the bare functional of~\cite[sec.~6.3.2]{Reehorst:sphere} in which a vertex $\phi_{a_1}\cdots\phi_{a_m}\bar\psi Y^{a_1\dots a_m}\psi$ enters the factor~\cite[eq.~(86)]{Reehorst:sphere} of a fermion loop with the vertex matrix $M_i=Y^{a_1\dots a_m}(X_{i\parallel})$ and its $m$ scalar legs are paired elsewhere. Then the statements of~\cite[Lemma~46, Props.~33 to~35, Lemmas~47 to~50]{Reehorst:sphere} hold for these vertices, with the bounds~\cite[eq.~(316)]{Reehorst:sphere}, with the weight $d-m\Dp-2\Delta_\psi$ of the couplings $Y^{a_1\dots a_m}$ in the covariance, where $\Delta_\psi=\Dp+\tfrac12$, with the gauge variation $\delta_\omega Y^{a_1\dots a_m}=[Y^{a_1\dots a_m},\omega_f]-\sum_{k=1}^m\omega_{s,a_kb}Y^{a_1\dots a_{k-1}ba_{k+1}\dots a_m}$, and with hermitian $Y^{a_1\dots a_m}$ in the statement on reality.
\end{lemma}

\begin{proof}
The vertex matrices commute with the gamma matrices, so that~\cite[Lemma~13]{Reehorst:sphere}, whose proof uses only the chords, gives the chart~\cite[eq.~(89)]{Reehorst:sphere} of a loop, with the factor $\Omega_i$ at each vertex with a vertex matrix. Count. The scalar lines and the vertices of the scalars are treated as in~\cite[app.~D.3]{Reehorst:sphere}. A vertex with $m$ scalar legs and two fermion lines has $n_i=m+2$ lines. The factor $\Omega_i$ of the chart raises $\kappa_i$ by one, so that $\kappa_i\geq\mathsf h+\mu_i$, and the linear factors of the numerator at the point are at most the two chords and three factors for each marked scalar line, so that $\mathsf n_i-\mu_i\leq2+3m\leq3(m+2)=3n_i$. At the other points the proof of~\cite[Lemma~46]{Reehorst:sphere} applies without change. Covariance. The identity~\cite[eq.~(318)]{Reehorst:sphere} follows from the chart as there, and the factor of a loop is multiplied by $\Omega_{f,i}^{-2\Dp-2}$ at each of its vertices and by $\Omega_{f,i}$ at each vertex with a vertex matrix. With the factor $\Omega_{f,i}^{\,d}$ of the measure and $\Omega_{f,i}^{-\Dp}$ for each of the $m$ scalar legs the coupling receives the weight $d-m\Dp-2\Dp-1=d-m\Dp-2\Delta_\psi$. On the line $\Dp=\tfrac12(d-2)$ this weight is $\tfrac12m(d_c-d)$ with $d_c=2+2/m$, which is $\vep k$ with $k=\tfrac12m$. Gauge invariance. The replacement $R_\omega$ of~\cite[sec.~K.3]{Reehorst:sphere} changes the vertex by $-\sum_k\omega_{s,a_kb}\,\phi_{a_1}\cdots\phi_b\cdots\phi_{a_m}\bar\psi Y^{a_1\dots a_m}\psi$, with $\phi_b$ in the place of $\phi_{a_k}$, and by $\phi_{a_1}\cdots\phi_{a_m}\bar\psi\,(\omega_fY^{a_1\dots a_m}-Y^{a_1\dots a_m}\omega_f)\psi$. Exchanging the names of $a_k$ and $b$ in the first sum and using $\omega_{s,ba_k}=-\omega_{s,a_kb}$ we find minus the change of the vertex under $\delta_\omega Y$, so that the vertex, which has no derivatives, adds nothing to either side of~\cite[eq.~(319)]{Reehorst:sphere}, and the identity holds for the sum of the vertices. \cite[Lemmas~47 and~48]{Reehorst:sphere} hold by Lemma~\ref{lem:fermpoint}(iii), and in the proof of~\cite[Lemma~49]{Reehorst:sphere} the bounds~\cite[eq.~(316)]{Reehorst:sphere} hold at the ends of the line $e_0$ by Lemma~\ref{lem:fermpoint}(ii), since $r_i\leq n_i$. The part of the identity in which $R_\omega$ acts on a scalar leg is that of~\cite[app.~E]{Reehorst:sphere}, which treats each scalar leg of a vertex in turn, with the factors of the loops among the remaining factors of the integrand, and the proof of~\cite[Prop.~35]{Reehorst:sphere} then applies without change. Reality. The proof of~\cite[Lemma~50]{Reehorst:sphere} uses of the vertices only that their matrices are hermitian and commute with the gamma matrices, and the scalar parts are real.
\end{proof}

For the Yukawa bulk Hypothesis~\ref{hyp:bulk} follows from part (a) of Hypothesis~\ref{hyp:defect}, as for $\phi^4$ theory (section~\ref{sec:hypotheses}), with its part (b) at every zero of the stated form.

\begin{lemma}[Bulk coefficients of the Yukawa bulk]
\label{lem:yukbulk}
For the Yukawa bulk, part (a) of Hypothesis~\ref{hyp:defect} implies part (a) of Hypothesis~\ref{hyp:bulk}. It also implies the statement of part (b) on the scheme of the bulk relevant sources, in the divergence scheme of the mass source, at every zero of the bulk vector field which is a formal power series in $\vep^{1/2}$ without constant term.
\end{lemma}

\begin{proof}
At $h=0$ part (a) of Hypothesis~\ref{hyp:defect} states the finiteness of the bulk with the bulk bare sources of Hypothesis~\ref{hyp:ferm} for bulk sources of the class $\cS_p$ and for families which depend analytically on $\vep$. The class $\cS_p$ contains the class of flat sources of~\cite{Reehorst:sphere}, so that this is~\cite[Hypothesis~1]{Reehorst:sphere} for the Yukawa theory. Under this hypothesis, with gauge-field counterterms in the Lie algebra without a term of degree zero, \cite[app.~K.6]{Reehorst:sphere} shows that~\cite[Lemma~42, Prop.~30 and Lemma~17]{Reehorst:sphere} hold for the Yukawa theory. By~\cite[Lemma~42]{Reehorst:sphere} the bulk vector field and the coefficients $\tilde\rho_I$, $\gamma_\sM$, $\delta_I$, $\epsilon_{IJ}$ and $\theta_I$ are regular, by the first statement of~\cite[Prop.~30]{Reehorst:sphere} all coefficients of the Weyl variation~\cite[eq.~(106)]{Reehorst:sphere} of the mass source are regular, and the rotation parameter is regular by the choice of~\cite[Lemma~25]{Reehorst:sphere} in Hypothesis~\ref{hyp:ferm}. At vanishing odd sources the mass source is the only bulk relevant source. These coefficients are functions of the couplings, so that the Weyl variations have regular coefficients on every background of $\cB$. By~\cite[Lemma~17]{Reehorst:sphere} the coefficients $\bar\eta$ and $\bar\tau$ vanish at $g=0$, so that at $g=0$ and vanishing mass source the variation~\cite[eq.~(106)]{Reehorst:sphere} is $-\sigma\bar\eta R-\bar\tau\nabla^2\sigma=0$, which is the vanishing part. For part (b), the last statement of~\cite[Property~2]{Reehorst:sphere} holds for the Yukawa theory~\cite[app.~K.6]{Reehorst:sphere}, so that the divergence scheme of the mass source exists and the coefficients of its redefinition vanish at $g=0$~\cite[Lemma~8]{Reehorst:sphere}. In this scheme $\bar\tau$ vanishes and $\bar\eta$ is $\vk$ divided by the scalar curvature of the unit sphere, so that at constant couplings and vanishing mass source the variation of the mass source is $-\sigma\bar\eta R$, and $\vk$ is quadratic in $\hB$~\cite[Prop.~8]{Reehorst:sphere}. These are identities of formal power series in the couplings and in $\vep$. We conclude that the variation vanishes at such a zero, for every $\sigma$ and on the spheres of every radius.
\end{proof}

We do not prove the hypotheses for the other bulks of this section. For the bulks below four dimensions the forthcoming work~\cite{Reehorst:finite} proves both hypotheses for lines and surfaces, and for the Yukawa bulk it proves part (a) of Hypothesis~\ref{hyp:defect} for them.

\subsection{Integrals and tensor sources}
\label{sec:fermint}

Appendix~\ref{app:defectmero} uses the bulk integrand only through the exponents and the numerators of its marked lines and through the bounds on $\kappa_a$ and on the degree of the numerator. By~\cite[Lemma~46]{Reehorst:sphere} every fermion line is a marked line with $\mathsf z=\Dp+1$, whose chord occurs once in a scalar product over all $d$ components, with the bounds in a weaker form~\cite[eq.~(316)]{Reehorst:sphere} which gives the same bound $\mathsf b\geq(\mathsf h-\tfrac52n_{\max})|\mathsf S|$.

\begin{proposition}[Fermion loops with defect points]
\label{prop:fermC}
Let the bulk be the Yukawa bulk of section~\ref{sec:fermsetting} and let the defect vertices be monomials in the restricted scalar fields. Then statements (i), (ii) and (iv) of Proposition~\ref{prop:C} hold, and statement (iii) holds with the background gauge transformations of~\cite[Prop.~35]{Reehorst:sphere}, which also rotate the Yukawa couplings.
\end{proposition}

\begin{proof}
By~\cite[sec.~6.3.2 and Lemma~46]{Reehorst:sphere} each term is a finite sum of integrals \eqref{eq:gramD} in which the fermion lines are marked lines. Since the defect vertices have scalar legs only, each fermion line joins two bulk points, so that the marked lines keep a bulk first end and all lines at defect points are scalar lines. We note that Lemma~\ref{lem:Acand} uses the exponents only. Lemma~\ref{lem:Aschw} pairs the linear factors of the numerator, the parallel components with $\mathsf K^{-1}$ and the transverse components of bulk points with $\mathsf K_{BB}^{-1}$, and a scalar product of two chords is a sum of products of two such factors at bulk points. The exponents \eqref{eq:Aexp} and the bound on $\mathsf b$ use only $r\leq n$ and the bounds above. In the step of the large parameters of Proposition~\ref{prop:Aline} we use that a marked line has a bulk first end and that its difference sits in a pairing, which holds for the chords, while the sets of defect points alone carry scalar lines only. For the same reason the region of convergence in the proof of Proposition~\ref{prop:C}(ii) is unchanged, since the fermion lines enter the exponents as the marked lines of the currents do, with two bulk ends. Hence we obtain (i), (ii) and (iv) as in appendix~\ref{app:defectmero}. For (iii) the loops are covariant by~\cite[Lemma~13 and Prop.~34]{Reehorst:sphere}, with the weight $d-3\Dp-1$ of the Yukawa couplings, and a defect point with $\ell_D$ legs gives $\Omega_f^{p-\ell_D\Dp}$ as before. The integrands are functions of the $X_{i\parallel}$ and of the cosines of the transverse angles~\cite[app.~K.4]{Reehorst:sphere}, which gives the statements on rotations. For the gauge invariance we follow~\cite[Prop.~35]{Reehorst:sphere}. Its Lemmas~47 and~48 hold with the defect points present by Lemma~\ref{lem:fermpoint}(iii). Its Lemma~49 follows from the proof of Proposition~\ref{prop:Aline}(iv), since the line with the independent exponent is a fermion line between two bulk points or a scalar line from a bulk point, and the other lines have the properties listed above, with the bound~\cite[eq.~(316)]{Reehorst:sphere}, which the proof of~\cite[Lemma~49]{Reehorst:sphere} establishes for the integrals with this line. The legs at defect points are scalar legs, which the defect step of appendix~\ref{app:defectmero} treats.
\end{proof}

The background gauge field has a part in ${\rm u}(N_f)$, which acts on the fermions and on the Yukawa couplings. For $p\in\{1,2\}$ the defect couplings carry only indices of the scalar fields, so that only the part of $\xi$ in ${\rm so}(N)$ acts on them in Lemma~\ref{lem:vecfield}. The frame transformations of~\cite[Prop.~37]{Reehorst:sphere} rotate the bare bulk sources by elements of the stabiliser of the couplings, whose part in ${\rm so}(N)$ vanishes~\cite[Lemma~51]{Reehorst:sphere}. Hence the part of $\xi$ in ${\rm so}(N)$, and with it $\hb$, does not depend on the frame. At $p=3$ the part of $\xi$ in ${\rm u}(N_f)$ acts on the bilinear couplings (section~\ref{sec:fermp3}).

The proof of Proposition~\ref{prop:tensors}(ii) uses that a tangential tensor primary needs derivatives, which holds for scalar fields but not for the restricted bilinears $\bar\psi\gamma_a\psi|$ and $\bar\psi\gamma_{ab}\psi|$. For this bulk we replace it by the following proposition.

\begin{proposition}[Tensor sources with fermions]
\label{prop:fermtensors}
Let the bulk be the Yukawa bulk of section~\ref{sec:fermsetting}, with $p\leq3$. (i) The source of a defect operator with an odd number of fermion fields, such as $\psi|$, anticommutes and stays zero, and no defect operator of fermion number zero which contains fermion fields is relevant. The only relevant non-scalar source is the restriction of the bulk gauge field, and Property~\ref{c:tensor} holds. (ii) Let $p=3$ and let the theory be invariant under a reflection along the defect. Then the vector field of a marginal coupling of a tangential vector, form or traceless symmetric tensor operator, such as $\bar\psi\gamma_a\psi|$ or $\bar\psi\gamma_{ab}\psi|$, vanishes where all such couplings vanish, so that these couplings stay zero.
\end{proposition}

\begin{proof}
(i) An anticommuting source cannot be built from the commuting sources, the metric and their derivatives, so that it stays zero, as for the source of the fermion field in~\cite[sec.~6.3]{Reehorst:sphere}. A restricted operator of fermion number zero which contains fermion fields contains a bilinear, whose free dimension at $\vep=0$ is $2\Delta_\psi=3\geq p$, and further fields or derivatives raise the dimension. Hence its source has $y\leq0$. For operators of the scalar fields alone the count in the proof of Proposition~\ref{prop:tensors}(ii) applies, and the restricted gauge field, with values in ${\rm so}(N)\oplus{\rm u}(N_f)$, enters only through the bulk by Lemma~\ref{lem:rot}. (ii) By Lemma~\ref{lem:vecfield} the vector field is a covariant function of the couplings at a point, without derivatives and curvature, which carry a positive dimension for each free tangential index, while a coupling has dimension zero. At vanishing tensor couplings the couplings are scalars, and a tangential tensor of rank $\ell\geq1$ built from them needs an invariant tensor of the defect other than the metric, whose traceless and antisymmetric parts vanish. The only such tensor is the Levi-Civita tensor, which the reflection excludes. The same argument applies to the counterterm of a tensor coupling, which by the bare form is a covariant function of the couplings at a point without derivatives, so that it vanishes at vanishing tensor couplings and the bare tensor couplings vanish there as well.
\end{proof}

Since $2\Delta_\psi=d_c-1$ for Dirac fermions in every critical dimension, restricted fermion bilinears are not relevant on a defect of codimension at least one. In the Yukawa bulk they are marginal at $p=3$, and with a reflection along the defect part (ii) sets the couplings of the non-scalar ones to zero (section~\ref{sec:fermp3}).

\subsection{Line and surface}
\label{sec:fermlinesurf}

\begin{theorem}[Line and surface in a Yukawa bulk]
\label{thm:yukawa}
Let the bulk be the Yukawa bulk of section~\ref{sec:fermsetting}, let $p\in\{1,2\}$, let the defect vertices be monomials in the restricted scalar fields, and let the odd and non-integer sources vanish. Assume part (a) of Hypothesis~\ref{hyp:defect} and part (b) of Hypothesis~\ref{hyp:bulk} for this bulk, in the form of Hypothesis~\ref{hyp:ferm}. Then the conclusions of Corollary~\ref{cor:cases}(i) hold. The gradient formula $\pr_a\Pi_F=G_{ab}\hb^b$ holds with $F_D=W^\flat_D$ for $p=1$ and $F_D=W^\sharp_D$ for $p=2$, with a regular potential and a regular symmetric inner product whose term of order zero is $\pi c_{ab}(0)$, with $c_{ab}$ of Proposition~\ref{prop:free}, and $\Pi_F(h_*)=p\,\cW_F(h_*)/V_p$ at a zero $h_*$ of $\hb$. The vector field $\hb$ contains the rotation of the couplings by the part of $\xi(g_*)$ in ${\rm so}(N)$.
\end{theorem}

\begin{proof}
We follow the proofs of Theorem~\ref{thm:flat} and Corollary~\ref{cor:cases}(i), with Hypothesis~\ref{hyp:bulk}(a) from Lemma~\ref{lem:yukbulk}. Proposition~\ref{prop:C} holds by Proposition~\ref{prop:fermC}, so that Proposition~\ref{prop:covrot} gives Property~\ref{c:cov} and the invariance under rotations, with the bulk statements of~\cite[Lemma~24]{Reehorst:sphere} for this bulk~\cite[app.~K.6]{Reehorst:sphere}. The bare functional is real for real sources~\cite[Lemma~50]{Reehorst:sphere}, in agreement with the real pure pole $L_h$ of the bare form which Lemma~\ref{lem:vecfield} uses. In the proof of Lemma~\ref{lem:rot} a term of either part of the gauge field localised on the defect would be a one-form of dimension $1-q<0$, since $q\geq2$ at $\vep=0$, so that the lemma holds. We obtain Property~\ref{c:tensor} from Proposition~\ref{prop:fermtensors}(i). We see that the proof of Proposition~\ref{prop:free} applies without change, since at $h=g=0$ the vertices contain only scalar fields and the fermions do not enter their correlators, and Property~\ref{c:exc} concerns only $p\geq3$. For $p=1$ the integral of $\cX_D$ vanishes in flat space by Lemma~\ref{lem:reflection}. We obtain Property~\ref{c:reg}(a) from Proposition~\ref{prop:flat}, whose proof without relevant defect sources uses the bulk only through the regularity of its coefficients, Lemma~\ref{lem:rot} and the free two-point function of the couplings. We obtain Property~\ref{c:fin} from Proposition~\ref{prop:fin}, which uses the bulk through Hypothesis~\ref{hyp:bulk}(a) and the steps of~\cite[app.~G]{Reehorst:sphere}, which hold for this bulk~\cite[app.~K.6]{Reehorst:sphere}. The rest is the proof of Corollary~\ref{cor:cases}(i).
\end{proof}

\paragraph{Gross--Neveu--Yukawa line.} We consider one scalar field $\phi$ and $N_f$ Dirac fermions, the couplings $g_1\phi\bar\psi\psi$ and $\tfrac1{24}g_2\phi^4$, and the line $h\int\phi|$. For this line Giombi, Helfenberger and Khanchandani find~\cite[eqs.~(2.12) and (2.41)]{Giombi:2022vnz}
\begin{equation}
\beta_h=-\frac\vep2h+\frac{g_2h^3}{96\pi^2}+\frac{g_1^2N_f\,{\rm tr}\,1\,h}{32\pi^2} \, , \qquad \log\vev{D}=-\frac\vep8h^2+\frac{g_2h^4}{768\pi^2}+\frac{g_1^2N_f\,{\rm tr}\,1\,h^2}{128\pi^2} \, ,
\label{eq:GNYlogg}
\end{equation}
where $\log\vev D$ is the renormalised functional on the unit circle at leading order, whose last term comes from a fermion loop. At this order $\hb$ is the $\beta_h$ of~\cite{Giombi:2022vnz}, since the one-loop poles agree in minimal subtraction. With the inner product $\pi C_\phi=1/(4\pi)$ of order zero of Theorem~\ref{thm:yukawa}, the gradient formula gives at leading order $2\pi\Pi_F=\tfrac12\int_0^h\beta_h\,dh$, which is the second expression of \eqref{eq:GNYlogg}. The zero does not vanish with $\vep$. A connected graph has at most two points on the line for each quartic vertex, one for each Yukawa vertex, and two more, so that the induction of Lemma~\ref{lem:polyh} gives polynomials in $h$ at each order in the bulk couplings, and as in Corollary~\ref{cor:linezero} we obtain $\Pi_F(h_*)=\log\vev{D}/(2\pi)$, the defect entropy of~\cite[eq.~(2.42)]{Giombi:2022vnz}. Since there is one coupling, this is not a test of the gradient property. We interpret it as a test of the normalisation of the inner product of order zero together with the identification of the potential, including the fermion loop. The closed form of the fermion-loop graph~\cite[eq.~(2.39)]{Giombi:2022vnz} agrees with an independent evaluation from flat convolutions and the integral on the circle, while $\beta_h$ and the renormalisation leading to \eqref{eq:GNYlogg} are taken from~\cite{Giombi:2022vnz} (script in the ancillary files).

\subsection{Defects of dimension three}
\label{sec:fermp3}

At $p=3$ the restricted bilinears $\bar\psi M\psi|$, with hermitian flavour matrices $M$, have the free dimension $2\Delta_\psi=d-1$, so that they are marginal with $k=1$. We therefore take at $p=3$ the defect vertices $h_{ijk}\phi_i\phi_j\phi_k|$, with $k=\tfrac32$, and $\bar\psi M\psi|$, together with the relevant sources of $\phi_i|$, of dimension two, and of $\phi_i\phi_j|$, of dimension one, the latter of which we set to zero. A bilinear vertex at a defect point $Y_j$ enters the factor of a fermion loop~\cite[eq.~(86)]{Reehorst:sphere} with the matrix $M(Y_j)$ in place of a Yukawa matrix, so that fermion lines now end on the defect. The theory is invariant under a reflection along the defect by Lemma~\ref{lem:reflection}, and the couplings of the vector and form bilinears $\bar\psi\gamma_aM\psi|$ and $\bar\psi\gamma_{ab}M\psi|$ stay zero by Proposition~\ref{prop:fermtensors}(ii), and so do the couplings of the axial bilinear $\epsilon^{abc}\bar\psi\gamma_{abc}M\psi|$ and of the normal component of the vector current, which are odd under the reflection, so that the flow keeps them at zero by Lemma~\ref{lem:reflection}(i), since the counterterms of minimal subtraction are fixed graph by graph. As for the cubic defect in $\phi^4$ theory (section~\ref{sec:corollaries}), the normal Laplacian $\Lp\phi_i|$ is marginal. By Proposition~\ref{prop:normal}, whose equation of motion now contains $\bar\psi Y^i\psi$, a vertex $h_{L,0,i}\Lp\phi_i|$ equals monomial vertices and the bilinear vertex $h_{L,0,i}\bar\psi Y^i\psi|$, graph by graph, when the part of the bare gauge field in ${\rm so}(N)$ vanishes. Hence for one scalar field, as in the Gross--Neveu--Yukawa model, Hypothesis~\ref{hyp:defect}(a) for this vertex set is equivalent to the finiteness of minimal subtraction with normal-Laplacian counterterms whose coefficient $h_{L,0}$ is a pure pole vanishing at $h=M=0$. For $N\geq2$ Hypothesis~\ref{hyp:defect}(a) includes non-constant bulk couplings and the part of the gauge field in ${\rm so}(N)$, at which the bare gauge field does not vanish, and there it contains the reduction of the normal Laplacian as an assumption. The coefficients of the vector field below are computed at constant couplings and vanishing gauge field, where Proposition~\ref{prop:normal} applies for every $N$.

\paragraph{Pseudoscalar bilinears.} We write $a,b,c$ for the tangential indices and $\gamma_\parallel=\gamma_1\gamma_2\gamma_3=\tfrac16\epsilon^{abc}\gamma_a\gamma_b\gamma_c$ for the volume element of the defect. With continued $q$ the normal indices of a vertex are contracted among themselves (appendix~\ref{app:derivvert}), and the normal directions have no invariant antisymmetric tensor. A product of gamma matrices contracted with invariant tensors of ${\rm SO}(3)\times{\rm O}(q)$ is therefore a combination of $1$ and $\gamma_\parallel$, and of $1$, $\gamma_5$, $\gamma_\parallel$ and $\gamma_5\gamma_\parallel$ if we adjoin a matrix $\gamma_5$ which anticommutes with all $\gamma_\mu$ and squares to one. In $d=4$, with the normal direction $n$ and $\gamma_5=\gamma_1\gamma_2\gamma_3\gamma_n$, we have $\gamma_\parallel=\gamma_5\gamma_n$ and $\gamma_5\gamma_\parallel=\gamma_n$, so that the four scalar bilinears are $\bar\psi\psi|$, the normal component of the axial current, which we call the \emph{axial bilinear}, the pseudoscalar $\bar\psi\gamma_5\psi|$ and the normal component of the vector current. With hermitian flavour matrices the spin matrices $1$, ${\rm i}\gamma_5$, ${\rm i}\gamma_\parallel$ and ${\rm i}\gamma_5\gamma_\parallel$ give the free two-point functions ${\rm tr}\,1\,C_\psi^2\,{\rm tr}(MM')\,|x|^{-2(2\Dp+1)}$ on the defect, with $C_\psi=\Gamma(\tfrac d2)/(2\pi^{d/2})$, and the mixed two-point functions vanish. Since the sources depend on the normal coordinates only through $|x_\perp|$, the pullback by the reflection of a tangential coordinate in Lemma~\ref{lem:reflection} is also the pullback by the rotation by $\pi$ in the plane of that coordinate and a normal direction. In $d=4$ this rotation changes the sign of the two bilinears with $\gamma_\parallel$ and leaves $\bar\psi\psi|$ and $\bar\psi\gamma_5\psi|$ invariant, so that the pseudoscalar is allowed by the reflection. It needs a definition of $\gamma_5$ at the defect points, and we use the chirality $\Gamma\!\cdot\!X$ on the sphere, which anticommutes with the tangent gamma matrices at $X$. At a defect point $Y$ the pseudoscalar vertex $\bar\psi\,{\rm i}\gamma_5M_5\psi|$, with a hermitian flavour matrix $M_5$, enters the factor of a fermion loop~\cite[eq.~(86)]{Reehorst:sphere} with the matrix ${\rm i}\,\Gamma\!\cdot\!Y\,M_5$, and the trace is the rule~\cite[eq.~(84)]{Reehorst:sphere} with $Y$ as one more vector.

\begin{lemma}[Pseudoscalar points]
\label{lem:fermp5}
Let a closed fermion loop on $S^d$ carry Yukawa vertices and vertices of the fermion current at bulk points, and scalar and pseudoscalar bilinear vertices at points of $S^p$. If the number of pseudoscalar points is odd its trace vanishes. If it is even, its trace equals $\prod_r(-1)^{m_r+1}$ times the trace in which each matrix ${\rm i}\,\Gamma\!\cdot\!Y_jM_{5,j}$ is replaced by $M_{5,j}$, where the pseudoscalar points are paired consecutively along the loop and $m_r$ is the number of chords and current vertices between the two points of the $r$-th pair.
\end{lemma}

\begin{proof}
We choose $P\in S^p$ different from the points of the loop and use the chart lemma of~\cite[sec.~6.3]{Reehorst:sphere}, with $Y=P+\Omega\,\tilde y$, $\tilde y^2=2/\Omega$ and $\tilde y\cdot P=-1$. At a pseudoscalar point the two factors $\Gamma\!\cdot\!\tilde y$ of the adjacent chords enclose $\Gamma\!\cdot\!Y$, and
\begin{equation*}
\Gamma\!\cdot\!\tilde y\,\Gamma\!\cdot\!Y\,\Gamma\!\cdot\!\tilde y=2(\tilde y\cdot P)\,\Gamma\!\cdot\!\tilde y-\tilde y^2\,\Gamma\!\cdot\!P+\Omega\,\tilde y^2\,\Gamma\!\cdot\!\tilde y=-\tilde y^2\,\Gamma\!\cdot\!P \, ,
\end{equation*}
so that the point gives the same power of $\Omega$ as a scalar point and the flat vertex $-{\rm i}\,\Gamma\!\cdot\!P\,M_5$. The flat chords and the flat gauge field lie in the hyperplane orthogonal to $P$, so that $\Gamma\!\cdot\!P$ anticommutes with all other gamma matrices of the flat trace and squares to one. For an odd number of pseudoscalar points every term of the rule~\cite[eq.~(84)]{Reehorst:sphere} contains a scalar product of $P$ with a flat vector, which vanishes. For an even number we move each $\Gamma\!\cdot\!P$ to its partner, which gives the sign, and the chart lemma read backwards gives the trace with scalar points. Both sides are polynomials in the scalar products, so that the identity holds for the integrands of \eqref{eq:gramD} at non-integer $d$.
\end{proof}

Since the points of $S^p$ and the vector $P$ lie in the parallel directions, the integrands with pseudoscalar points are invariant under ${\rm O}(p+1)$, including its reflections, and the bare functional is even in $M_{5,0}$. In flat space, with $\gamma_5=-\Gamma\!\cdot\!P$, the lemma says that the pseudoscalar vertex is the vertex ${\rm i}\gamma_5M_5$ of naive dimensional regularisation, with $\gamma_5$ anticommuting with all $\gamma_\mu$ and with the traces of an odd number of $\gamma_5$ set to zero. This definition agrees with $d=4$ on every loop with an even number of pseudoscalar points. A loop with an odd number of them has in $d=4$ a term with the Levi-Civita tensor, which vanishes when the loop has no current vertex and at most five vertices, since the chords of a closed loop sum to zero, and which the definition drops otherwise. Such a term is odd under the reflection of the normal coordinates, so that a single loop of this kind integrates to zero.\footnote{A script checks the lemma with explicit gamma matrices for four hundred random loops (appendix~\ref{app:checks}).} In a graph with two such loops the product of the two terms is even under the reflection and need not integrate to zero, so that for these graphs we take the definition, and not the traces of $d=4$, as part of the definition of the theory.

The bound of~\cite[Lemma~32]{Reehorst:sphere}, which estimates each linear factor of the numerator by $\Omega^{-1/2}$, gives for the loop through two bilinear points only the region ${\rm Re}\,\Dp<-\tfrac14$, while a scalar line needs ${\rm Re}\,\Dp>0$. We use instead that the chord of a fermion line vanishes with the distance which it spans. We write $r_{ab}$ for the number of marked lines between the points $a$ and $b$ and $L$ for the number of lines, and we use the chart and the sources of appendix~\ref{app:defectmero}.

\begin{lemma}[Fermion lines between defect points]
\label{lem:fermregion}
Let $p=3$, let the bulk be the Yukawa bulk of section~\ref{sec:fermsetting}, and let the defect vertices be monomials in the restricted scalar fields and the bilinears $\bar\psi M\psi|$ and $\bar\psi\,{\rm i}\gamma_5M_5\psi|$. (i) Each term of \eqref{eq:gramD} in the chart and its representation by Schwinger parameters converge absolutely and agree if ${\rm Re}\,q>n-1$, ${\rm Re}\,c_a>0$, ${\rm Re}\,\mathsf z_{ab}>0$, ${\rm Re}\,\kappa_a\geq\tfrac12\mathsf n_a$, and the brackets of Lemma~\ref{lem:Acand} are positive with $\mathsf z_{ab}$ replaced by $\mathsf z_{ab}-\tfrac12r_{ab}$. (ii) For $\mathsf h>\tfrac52n_{\max}$ these conditions hold in the region $0<{\rm Re}\,\Dp<1/(2L)$ with ${\rm Re}\,d$ large enough, and there all exponents \eqref{eq:Aexp} have positive real parts, except for sets with an edge to $\infty$ among the large parameters.
\end{lemma}

We prove the lemma in appendix~\ref{app:fermlines}. The chord of a fermion line from $a$ to $b$ has the length $s_{ab}(\Omega_a\Omega_b)^{-1/2}$, and a set of $\hat n$ defect points carries at most $\hat n$ fermion lines, so that its bracket is at least $2\hat n-3-2{\rm Re}\,\Dp\,n(\mathsf B)$. In the exponents $z_j^+$ the only negative contribution comes from a loop through two bilinear points, which its two chords compensate.

\begin{proposition}[Integrals with bilinear defect vertices]
\label{prop:fermp3C}
With the vertices of Lemma~\ref{lem:fermregion}, statements (i), (ii) and (iv) of Proposition~\ref{prop:C} hold, and statement (iii) holds with the background gauge transformations of~\cite[Prop.~35]{Reehorst:sphere} combined with $M_0\to M_0-[\omega_f|,M_0]$ and $M_{5,0}\to M_{5,0}-[\omega_f|,M_{5,0}]$ for the bilinear couplings, where $\omega_f$ is the part of the gauge parameter in ${\rm u}(N_f)$. The terms are real for real $\lambda$ and hermitian $Y^i$, $M$ and $M_5$, and the terms with an odd number of pseudoscalar points vanish. The lines of poles of fixed $\Dp$ include the lines $\Dp=\tfrac14+\tfrac12j$, with integers $j\geq0$, of the loop through two bilinear points, which cross the line $\Dp=\tfrac12(d-2)$ at $d=\tfrac52+j$.
\end{proposition}

We give the proof in appendix~\ref{app:fermlines}, where the gauge invariance follows from~\cite[Lemmas~47 to~49]{Reehorst:sphere} with a bilinear defect point as a neighbour of the vertex of the fermion current.

With the bilinears the part of $\xi$ in ${\rm u}(N_f)$ acts on $M$ by the commutator in Lemma~\ref{lem:vecfield}. The frame transformations of~\cite[Prop.~37]{Reehorst:sphere} rotate the bulk bare sources by $\mathsf R=\exp\vartheta(g)$ with a pure pole $\vartheta$ in the stabiliser of the couplings, whose part in ${\rm u}(N_f)$ need not vanish. For two frames in which the coefficients $N_I$ of the bare gauge field take values in the Lie algebra without a term of degree zero, $\vartheta$ takes values in the Lie algebra~\cite[app.~K.7]{Reehorst:sphere}, and for $N\geq2$ it is central~\cite[Lemma~51]{Reehorst:sphere}, so that it commutes with $M$. The derivation of the second statement of~\cite[Lemma~25]{Reehorst:sphere} uses only the change $\sigma\hB^J\pr_J\mathsf R$ of $\mathsf R$ under the Weyl variation and the group property of the gauge transformations, and it gives $\xi'=\mathsf R\,\xi\,\mathsf R^{-1}-\hB^J\pr_J\mathsf R\,\mathsf R^{-1}$ \cite[eq.~(174)]{Reehorst:sphere}. Let $\vartheta$ take values in the Lie algebra of the field rotations, and let us rotate the bare bilinear coupling along, $M_0'=\mathsf R|\,M_0\,\mathsf R|^{-1}$, which is again hermitian. By the gauge invariance of Proposition~\ref{prop:fermp3C} the bare functional does not change, and its counterterm $\mathsf R|(M+L_M)\mathsf R|^{-1}-M$ is a pure pole. Under the Weyl variation $M_0'$ changes by $-\vep\sigma M_0'-\sigma[\xi',M_0']$, so that by the uniqueness in Lemma~\ref{lem:vecfield} the vector field $\hb$ is the same in both frames. By the following proposition the rotated counterterm is the only one which makes the flat functional finite for the bulk bare sources of the second frame, so that the statement holds for every such choice of the defect counterterms.

\begin{proposition}[Uniqueness of the defect counterterms]
\label{prop:fermunique}
Let $p=3$, let the bulk be the Yukawa bulk of section~\ref{sec:fermsetting} and let the defect vertices be those of Theorem~\ref{thm:fermp3}, at vanishing odd sources. Fix the bulk bare sources as local functionals of the bulk sources. Let two sets of defect counterterms $(L_h,L_M,L_{M_5},\bar Z,F)$ and $(L'_h,L'_M,L'_{M_5},\bar Z',F')$ of the form of section~\ref{sec:barefunctional}, with hermitian $L_M$, $L_{M_5}$, $L'_M$ and $L'_{M_5}$ vanishing at $h=M=M_5=0$, both make the flat functional finite in the sense of Hypothesis~\ref{hyp:defect}(a). Then their flat parts agree.
\end{proposition}

We give the proof in appendix~\ref{app:fermlines}. It tests the lowest difference of the counterterms with bulk couplings localised near one defect source and a second defect source far away, as in the proof of Lemma~\ref{lem:low}. The point dependence of the bulk couplings is needed, since at constant couplings $g_*$ the rotation $\mathsf R(g_*)$ lies in the stabiliser, the bulk bare sources do not change, and $M_0$ and $\mathsf R M_0\mathsf R^{-1}$ give the same functional. The same proof applies to the vertices of Proposition~\ref{prop:C} for $p\geq3$, where no free dimension is exceptional (Lemma~\ref{lem:E}).

The bilinears have to be included, since the cubic couplings generate them. We show this with the leading terms of the vector field, which the next two propositions give. The gradient formula of Theorem~\ref{thm:fermp3} below holds at all orders and its proof does not use these terms, so that they also serve as a check of it. We count the bulk couplings with the degrees two for $\lambda$ and one for $Y$, and we use the normalisations of section~\ref{sec:fermsetting} with the vertex $h_{ijk}\phi_i\phi_j\phi_k|$.

\begin{proposition}[Bilinears from the cubic couplings]
\label{prop:fermp3close}
With the defect vertices $h_{ijk}\phi_i\phi_j\phi_k|$ and $\bar\psi M\psi|$ and the reduction of the normal Laplacian of Proposition~\ref{prop:normal}, the terms of $\hb_M$ at $M=0$ which are linear in $h$ and of degree at most four in the bulk couplings are
\begin{equation}
\hb_M\big|_{M=0}=\frac{1}{256\pi^4}\Big(h_{ijk}\lambda_{ijkl}Y^l-12\,h_{ijk}Y^iY^jY^k\Big) \, .
\label{eq:fermp3close}
\end{equation}
\end{proposition}

The terms of degree three come from the graphs in which the three legs of the cubic vertex end either on three Yukawa vertices of one fermion line or on one quartic vertex, the latter through the counterterm of the normal Laplacian and its reduction. We give the proof in appendix~\ref{app:fermlines}.

The pole of the cube of the propagator, which gives the counterterm of the normal Laplacian, also reproduces the anomalous dimension of $\phi$ at two loops (script in the ancillary files). At a bulk zero $\lambda_*$ is of order $\vep$ and $Y_*$ of order $\vep^{1/2}$, so that both terms of \eqref{eq:fermp3close} are of order $\vep^{3/2}h$, while the terms of higher degree are of order $\vep^{5/2}h$. Hence the cubic couplings alone are not closed at a zero at which $h_{ijk}(\lambda_{*ijkl}Y_*^l-12Y_*^iY_*^jY_*^k)$ is nonzero for some $h$. This is the case whenever $h_{ijk}Y_*^iY_*^jY_*^k$ lies outside the span of the $Y_*^i$ for some $h$, since the term with $\lambda_*$ lies in this span. It is also the case at the zeros of the Gross--Neveu--Yukawa model of section~\ref{sec:fermlinesurf} with $g_1\neq0$, where the bracket is $hg_1(g_2-12g_1^2)$. Its one-loop vector field is $\hB_{g_1}=-\tfrac12\vep g_1+(\mathcal N+6)g_1^3/(32\pi^2)$ and $\hB_{g_2}=-\vep g_2+(3g_2^2+2\mathcal Ng_1^2g_2-12\mathcal Ng_1^4)/(16\pi^2)$, with $\mathcal N=N_f\,{\rm tr}\,1$. At its zeros with $g_1\neq0$ the ratio $g_2/g_1^2$ is a root of $3x^2+(\mathcal N-6)x-12\mathcal N=0$, either $\tfrac16\big(6-\mathcal N+(\mathcal N^2+132\mathcal N+36)^{1/2}\big)$, which lies between $2$ and $12$, or a negative number, so that it is never $12$. A bilinear coupling in the span of the $Y^i$ is equivalent through the equation of motion to a normal-Laplacian vertex and a shift of the cubic couplings. Since Hypothesis~\ref{hyp:defect}(a) reduces normal Laplacians to monomial vertices and not conversely, the bilinear couplings are needed in this case as well.

\begin{proposition}[Flow of the bilinear couplings at one loop]
\label{prop:fermp3M}
With the defect vertices and the reduction of Proposition~\ref{prop:fermp3close}, the terms of $\hb_M$ at $h=0$ which are linear in $M$ and of degree at most two in the bulk couplings, and the terms of $\hb_h$ linear in $M$ and of degree at most three in the bulk couplings, are, up to the rotation term $-[\xi,M]$ of the part of $\xi$ in ${\rm u}(N_f)$,
\begin{align}
\hb_M\big|_{h=0}&=-\vep M+\frac1{8\pi^2}Y^iMY^i+\frac1{32\pi^2}\{Y^iY^i,M\}+\frac{{\rm tr}\,1}{16\pi^2}\,{\rm tr}(MY^i)\,Y^i \, ,\notag\\
\hb_{h,ijk}&\supset\frac{{\rm tr}\,1}{96\pi^2}\,{\rm tr}(MY^l)\,\lambda_{lijk}-\frac{{\rm tr}\,1}{8\pi^2}\,{\rm tr}\big(MY^{(i}Y^jY^{k)}\big) \, ,\notag\\
\hb_{M_5}\big|_{h=0}&=-\vep M_5-\frac1{8\pi^2}Y^iM_5Y^i+\frac1{32\pi^2}\{Y^iY^i,M_5\} \, ,
\label{eq:fermp3M}
\end{align}
where the parentheses denote the symmetrisation of the indices. The last line gives the terms linear in $M_5$ at degree at most two in the bulk couplings, and the terms of $\hb_h$ and $\hb_M$ linear in $M_5$ vanish.
\end{proposition}

The first three terms of $\hb_M$ come from the one-loop corrections of the bilinear vertex and of its two fermion legs. The last term comes from the fermion loop through the bilinear point and one Yukawa vertex, whose pole multiplies $\Box\phi_i|$ and which Proposition~\ref{prop:normal} turns into the vertices $\bar\psi Y^i\psi|$ and $\tfrac16\lambda_{ijkl}\phi_j\phi_k\phi_l|$. The latter gives the first term of $\hb_h$, and the fermion loop through the bilinear point and three Yukawa vertices gives the second. We give the proof in appendix~\ref{app:fermlines}. For the Gross--Neveu--Yukawa model, with $Y=g_1$ and $M$ a multiple of the unit matrix, the first line of \eqref{eq:fermp3M} gives the eigenvalue $-\vep+(\mathcal N+3)g_1^2/(16\pi^2)=-3\vep/(\mathcal N+6)$ at the zero $g_1^2=16\pi^2\vep/(\mathcal N+6)$. This is $2-3$ plus the dimension $1-3\vep/(\mathcal N+6)$ of the scalar field at one loop, as for the restricted descendant $\Box\phi|$, to which the bilinear is related by the equation of motion. For $M_5$ a multiple of the unit matrix the last line of \eqref{eq:fermp3M} gives the eigenvalue $-\vep-g_1^2/(16\pi^2)=-\vep(\mathcal N+7)/(\mathcal N+6)$, since the exchange of the scalar changes its sign for the pseudoscalar, while the loop through the pseudoscalar point and one Yukawa vertex vanishes.

We count $\lambda$ as of order $\vep$ and $Y$, $h$ and $M$ as of order $\vep^{1/2}$, the size of the couplings at the zeros. Then $\hb$ starts at order $\vep^{3/2}$, the inner product $G'$ of Theorem~\ref{thm:fermp3} has no term of order $\vep^{1/2}$, and the terms of order $\vep^2$ of the one-form $G'\hb$ are those of the inner product \eqref{eq:fermp3G} of order zero with the four cross terms of \eqref{eq:fermp3close} and \eqref{eq:fermp3M} (appendix~\ref{app:fermlines}). The rotation term does not enter them. The gradient formula makes this one-form closed at every order, and we test this at order $\vep^2$ with the terms computed above. At this order, with coefficients $\kappa_\lambda$ and $\kappa_Y$ in place of $1/(96\pi^2)$ and $-1/(8\pi^2)$ in \eqref{eq:fermp3M}, closedness holds if and only if $6C_\phi^3\kappa_\lambda=C_\psi^2/(256\pi^4)$ and $6C_\phi^3\kappa_Y=-12\,C_\psi^2/(256\pi^4)$, that is $\kappa_\lambda=1/(96\pi^2)$ and $\kappa_Y=-1/(8\pi^2)$, which are the values of Proposition~\ref{prop:fermp3M}. The linear map in the last line of \eqref{eq:fermp3M} is symmetric for ${\rm tr}(M_5M_5')$, and the terms of order $\vep^{3/2}$ which contain $M_5$ are this line, so that the block of $M_5$ is closed at order $\vep^2$ without cross terms. The terms of $\hb_M$ linear in $h$ come from graphs with two loops, those of $\hb_h$ linear in $M$ from fermion loops, and the inner product of order zero relates the two, which we checked with random couplings (script in the ancillary files).

\begin{theorem}[Defects of dimension three in a Yukawa bulk]
\label{thm:fermp3}
Let the bulk be the Yukawa bulk of section~\ref{sec:fermsetting}, let $p=3$, let the defect vertices be $h_{ijk}\phi_i\phi_j\phi_k|$, $\bar\psi M\psi|$ and $\bar\psi\,{\rm i}\gamma_5M_5\psi|$ with hermitian $M$ and $M_5$, together with the relevant sources of $\phi_i|$ and $\phi_i\phi_j|$. Let the odd and non-integer sources and the couplings of the two bilinears with $\gamma_\parallel$ and of the vector and form bilinears vanish. Assume Hypothesis~\ref{hyp:defect} and part (b) of Hypothesis~\ref{hyp:bulk} for this bulk and this vertex set, in the form of Hypothesis~\ref{hyp:ferm}. For $N\geq2$ Hypothesis~\ref{hyp:defect} contains the reduction of the normal Laplacian at nonzero bare gauge field described above. Then, after the redefinition of Lemma~\ref{lem:scheme} for the source of $\phi_i|$, the gradient formula \eqref{eq:main} holds with $F_D=W^\flat_D$, a regular potential and a regular symmetric inner product $G'$, whose term of order zero is
\begin{equation}
-\frac{\pi^2}{2}\,{\rm diag}\Big(6\,C_\phi^3\,h\cdot h',\ {\rm tr}\,1\,C_\psi^2\,{\rm tr}(MM'),\ {\rm tr}\,1\,C_\psi^2\,{\rm tr}(M_5M_5')\Big) \, ,
\label{eq:fermp3G}
\end{equation}
and which is negative definite. The vector field $\hb$ contains the rotation of the couplings by $\xi(g_*)$, whose part in ${\rm u}(N_f)$ acts on $M$ and $M_5$ by the commutator. The vector field $\hb_{M_5}$ is odd in $M_5$, and $\hb_h$ and $\hb_M$ are even.
\end{theorem}

\begin{proof}
We follow the proofs of Corollary~\ref{cor:cases}(ii) and Theorem~\ref{thm:yukawa}, with Proposition~\ref{prop:fermp3C} in place of Proposition~\ref{prop:fermC}, and Proposition~\ref{prop:covrot} gives Property~\ref{c:cov} and the invariance under rotations. By Lemma~\ref{lem:fermp5} the correlators of $\bar\psi\,{\rm i}\gamma_5M_5\psi|$ in the free theory are those of $\bar\psi M_5\psi|$ up to signs, or vanish, its two-point functions with the other two operators vanish, and the equation of motion in Proposition~\ref{prop:normal} contains no $\gamma_5$. The bare functional is even in $M_{5,0}$, so that with a set of counterterms which makes the flat functional finite also the set with $M_5$ and $L_{M_5}$ replaced by their negatives does, and Proposition~\ref{prop:fermunique} gives that $L_h$ and $L_M$ are even and $L_{M_5}$ is odd in $M_5$, which gives the parities of $\hb$. The bare functional is real for real $\lambda$, hermitian $Y^i$ and hermitian $M$, since the proof of~\cite[Lemma~50]{Reehorst:sphere} uses only that the vertex matrices of a loop are hermitian and carry no gamma matrices. In Lemma~\ref{lem:rot} at $q=1-\vep$ the restricted currents of both parts of the gauge field are marginal, and their couplings are vectors, which stay zero by Proposition~\ref{prop:fermtensors}(ii) with the reflection of Lemma~\ref{lem:reflection}. Property~\ref{c:tensor} holds by Proposition~\ref{prop:fermtensors}(i) and Proposition~\ref{prop:tensors}(iii). At $h=g=0$ the operators $\phi_i\phi_j\phi_k|$ and $\bar\psi M\psi|$ are restrictions of primaries of the free bulk, and hence primaries of the free defect of the dimensions $3\Dp$ and $2\Dp+1$, as in the proof of Proposition~\ref{prop:free}. Their mixed two-point function vanishes, and their two-point functions are $6C_\phi^3\,h\cdot h'\,|x|^{-6\Dp}$ and $-C_\psi^2\,{\rm tr}[M\gamma\cdot x\,M'\gamma\cdot(-x)]\,|x|^{-4\Dp-4}={\rm tr}\,1\,C_\psi^2\,{\rm tr}(MM')\,|x|^{-2(2\Dp+1)}$, both positive definite, so that Property~\ref{c:twopt} holds. Property~\ref{c:exc} holds by Lemma~\ref{lem:E}, since $p$ is odd, and the only even source is that of $\phi_i|$, whose operator is the free restricted field, so that Theorem~\ref{thm:regW} applies as in Corollary~\ref{cor:cases}(ii). Property~\ref{c:fin} follows from Proposition~\ref{prop:fin} with Hypothesis~\ref{hyp:bulk}(a), which holds by Lemma~\ref{lem:yukbulk}, as in Theorem~\ref{thm:yukawa}. By Lemma~\ref{lem:reflection} the integral of $\cX_D$ vanishes in flat space, so that $F_D=W^\flat_D$. The free one-point function of $\phi_i|$ on $S^3$ vanishes by Wick's theorem, as in the proof of Lemma~\ref{lem:G0}, and Proposition~\ref{prop:low} with $\varpi_3=-\tfrac{\pi^2}2$, block by block for the two weights, gives \eqref{eq:fermp3G}. Lemma~\ref{lem:reflection}(ii) holds with the pseudoscalar vertices, since $M_5$ brings no Levi-Civita tensor into the bare sources.
\end{proof}

\paragraph{Reflection-odd bilinears.} We now add the two bilinears with $\gamma_\parallel$ to the couplings. On the sphere their vertex matrices at a defect point $Y$ are $\Gamma_\parallel\,\Gamma\!\cdot\!Y\,u_T$ and $\Gamma_\parallel\,u_V$, where $\Gamma_\parallel$ is the product of the gamma matrices of an oriented orthonormal basis of the parallel space $\mathbb R^4$ of the embedding space and $u_T$ and $u_V$ are hermitian flavour matrices. In the chart their flat images are $\gamma_\parallel u_T$ and $\gamma_5\gamma_\parallel u_V$ up to signs. With this normalisation, without a factor ${\rm i}$, every term of the bare functional is real (appendix~\ref{app:fermodd}), while the free two-point functions of the two operators on the defect are negative,
\begin{equation}
\vev{\bar\psi\,\Gamma u\,\psi|(x)\,\bar\psi\,\Gamma u'\,\psi|(0)}=-{\rm tr}\,1\,C_\psi^2\,{\rm tr}(uu')\,|x|^{-2(2\Dp+1)} \, , \qquad \Gamma\in\{\gamma_\parallel,\gamma_5\gamma_\parallel\} \, ,
\label{eq:fermodd}
\end{equation}
since $\gamma_\parallel^2=-1$ and $(\gamma_5\gamma_\parallel)^2=1$, while $\gamma_\parallel$ commutes and $\gamma_5\gamma_\parallel$ anticommutes with the tangential gamma matrices. A reflection of $X_\parallel$ maps $\Gamma_\parallel$ to $-\Gamma_\parallel$, so that the reflection of Lemma~\ref{lem:reflection} holds only combined with $(u_T,u_V)\to-(u_T,u_V)$, and the density $\cX_D$ can contain terms with the Levi-Civita tensor of the defect, odd in $(u_T,u_V)$, whose integral in flat space need not vanish.

\begin{corollary}[Defects of dimension three with all scalar bilinears]
\label{cor:fermodd}
Let the bulk, the vertices and the sources be those of Theorem~\ref{thm:fermp3}, together with the vertices $\bar\psi\,\gamma_\parallel u_T\psi|$ and $\bar\psi\,\gamma_5\gamma_\parallel u_V\psi|$ with hermitian $u_T$ and $u_V$, defined on the sphere as above. Assume Hypothesis~\ref{hyp:defect} and part (b) of Hypothesis~\ref{hyp:bulk} for this bulk and this vertex set, in the form of Hypothesis~\ref{hyp:ferm}. Then, after the redefinition of Lemma~\ref{lem:scheme} for the source of $\phi_i|$, the gradient formula \eqref{eq:main} holds with $F_D=W^\flat_D$, a regular potential and a regular symmetric inner product $G'$, whose term of order zero is
\begin{equation}
\begin{split}
&-\frac{\pi^2}{2}\,{\rm diag}\Big(6C_\phi^3\,h\cdot h',\ {\rm tr}\,1\,C_\psi^2\,{\rm tr}(MM'),\ {\rm tr}\,1\,C_\psi^2\,{\rm tr}(M_5M_5'),\\
&\qquad-{\rm tr}\,1\,C_\psi^2\,{\rm tr}(u_Tu_T'),\ -{\rm tr}\,1\,C_\psi^2\,{\rm tr}(u_Vu_V')\Big) \, ,
\end{split}
\label{eq:fermoddG}
\end{equation}
and which is nondegenerate and indefinite. The vector field $\hb$ contains the rotation of the couplings by $\xi(g_*)$, whose part in ${\rm u}(N_f)$ acts on $M$, $M_5$, $u_T$ and $u_V$ by the commutator. The vector field of the couplings is covariant under $(u_T,u_V)\to-(u_T,u_V)$, under $(M_5,u_V)\to-(M_5,u_V)$ and under $(h,M,M_5)\to-(h,M,M_5)$. There are a potential and an inner product for which the formula holds and which are invariant, respectively covariant, under $(u_T,u_V)\to-(u_T,u_V)$. In the coordinates $(h,M,M_5,M_T,M_V)$ with $u_T={\rm i}M_T$ and $u_V={\rm i}M_V$, for hermitian $M_T$ and $M_V$, their potential, vector field and inner product are real, and the term of order zero of the inner product is \eqref{eq:fermoddG} with the last two entries replaced by ${\rm tr}\,1\,C_\psi^2\,{\rm tr}(M_TM_T')$ and ${\rm tr}\,1\,C_\psi^2\,{\rm tr}(M_VM_V')$, which is negative definite.
\end{corollary}

We give the proof in appendix~\ref{app:fermodd}. It follows the proof of Theorem~\ref{thm:fermp3}, which uses the free two-point matrix only through its invertibility. The integral of the density is a functional of the couplings and of the gauge field along the defect which does not depend on the metric, and we control it on the sphere through its Weyl variation, which flat finiteness makes regular. The third symmetry comes from a symmetry of the bare functional which also changes the sign of the source of $\phi_i|$, and it follows from the number of gamma matrices in each fermion loop. In $d=4$ it is $\psi\to\gamma_5\psi$, $\bar\psi\to-\bar\psi\gamma_5$ combined with $\phi\to-\phi$, whose anomaly depends on the background gauge field alone and drops out of $W_D$. The vertex of $u_V$ contains $\gamma_5$, and we define it as we defined the pseudoscalar vertex above, so that every loop with an odd number of points of $M_5$ and $u_V$ is set to zero. For $u_V$ this differs from the trace in $d=4$ already for a loop through one point of $u_V$ and two Yukawa vertices whose matrices do not commute. Such a loop is odd under the reflection of the normal coordinates, so that it integrates to zero alone, while two of them in one graph need not. Beyond the free two-point function we therefore take the definition as part of the definition of the vertex of $u_V$.

The coordinates $M_T$ and $M_V$ give the vertices $\bar\psi\,{\rm i}\gamma_\parallel M_T\psi|$ and $\bar\psi\,{\rm i}\gamma_5\gamma_\parallel M_V\psi|$, whose free two-point functions are positive. We note that of the two vertices $\bar\psi\,\Gamma M\psi|$ and $\bar\psi\,{\rm i}\Gamma M\psi|$ with hermitian $M$ one is a hermitian operator after continuation to real time, and it is the one with the positive two-point function, so that hermitian $M_T$ and $M_V$ are the couplings of the unitary theory at $\vep=0$, as hermitian $M$ and $M_5$ are. In these coordinates the bare functional is not real for sources which are not constant, its terms odd in $(M_T,M_V)$ being imaginary, while the potential, the vector field and the inner product of the gradient formula are real. Hence the statements of section~\ref{sec:potentialfix} at leading order, among them Corollary~\ref{cor:LO}, which use the definiteness of the term of order zero of the inner product, hold for the flow of $(h,M,M_5,M_T,M_V)$, with the premises of the corollary in place of those of Theorem~\ref{thm:flat}. In the real form they hold on the subspace $u_T=u_V=0$ and with the opposite inequalities on the subspace $h=M=M_5=0$, both of which the flow preserves by the symmetries of the corollary, while on the subspaces which mix the two the sign of $\hb\cdot G'\hb$ at leading order is indefinite. A zero with hermitian $u_T$ or $u_V$ different from zero has imaginary $M_T$ or $M_V$.

At one loop the exchange of the scalar between the two legs of a bilinear vertex with the spin matrix $\Gamma$ gives the factor $c_\Gamma=\gamma_\mu\Gamma\gamma_\mu/(d\,\Gamma)$, with $\mu$ running over the $d$ directions, which is $(-1)^r(d-2r)/d$ for a product $\Gamma$ of $r$ orthonormal vectors and changes its sign when $\Gamma$ is multiplied by $\gamma_5$. Hence $c_{\gamma_\parallel}=(6-d)/d$ and $c_{\gamma_5\gamma_\parallel}=-(6-d)/d$, which are $\tfrac12$ and $-\tfrac12$ at $d=4$. The fermion loops through the bilinear point and one or three Yukawa vertices vanish, since their traces contain an odd number of gamma matrices for $u_T$ and a single factor $\gamma_5$ for $u_V$. In the notation of Proposition~\ref{prop:fermp3M} we obtain, up to the rotation term,
\begin{equation}
\hb_{u_T}\big|_{h=0}=-\vep u_T+\frac1{16\pi^2}Y^iu_TY^i+\frac1{32\pi^2}\{Y^iY^i,u_T\} \, , \qquad \hb_{u_V}\big|_{h=0}=-\vep u_V+\frac1{32\pi^2}\big[Y^i,[Y^i,u_V]\big] \, ,
\label{eq:fermoddM}
\end{equation}
for the terms linear in $u_T$ and $u_V$ at degree at most two in the bulk couplings, and the same lines for $M_T$ and $M_V$, while the terms of $\hb_h$, $\hb_M$ and $\hb_{M_5}$ linear in $(u_T,u_V)$ vanish by the first symmetry. For $u_V$ commuting with all $Y^i$ the second line gives $-\vep u_V$, as the conservation of the current requires at this order. For the Gross--Neveu--Yukawa model the eigenvalues are $-\vep(\mathcal N+4)/(\mathcal N+6)$ and $-\vep$. The linear maps in \eqref{eq:fermoddM} are symmetric for ${\rm tr}(uu')$. By the three symmetries, the pairing of the scalar legs by lines between different points, since a line from a defect point to itself vanishes, and connectedness, a term of degree at most four in the couplings which couples $(u_T,u_V)$ to $(h,M,M_5)$ is a product of three bilinear couplings without bulk couplings. It comes from graphs of bilinear defect points alone, which are open fermion chains on the plane, and the integrand of such a chain changes its sign when the last chord is reversed at fixed other chords, so that in minimal subtraction, graph by graph and by induction over the length of the chain, these graphs give no counterterms. Hence the vector field contains no term which couples $(u_T,u_V)$ to $(h,M,M_5)$ below degree five in the couplings. The inner product has no term of order $\vep^{1/2}$, since the free three-point functions of the marginal operators vanish as in appendix~\ref{app:fermlines}, the loops through three defect points by the proof of the corollary. Hence the one-form $G'\hb$ is closed at the orders $\vep^{3/2}$ and $\vep^2$ without cross terms, as Corollary~\ref{cor:fermodd} requires at every order. The relative sign of the blocks of \eqref{eq:fermoddG} does not enter at these orders, so that this check does not test it.

\subsection{Bulks below four dimensions}
\label{sec:fermbelow}

In this subsection the bulk is one of the bulks below four dimensions of section~\ref{sec:fermsetting}, with $d_c=2+2/m$ and $m\geq2$, so that $\Dp=1/m$ and $2\Delta_\psi=d_c-1$ at $\vep=0$. On a line the marginal operators are the monomials with $m$ fields, with $k=\tfrac12m$, such as $h_{ab}\phi_a\phi_b|$ for $m=2$, the restricted bilinears are irrelevant, and every relevant source is odd or non-integer. On a surface the marginal scalar operators are $\phi^{2m}|$, with $k=m$, and the bilinears $\bar\psi M\psi\phi^{m-2}|$, with flavour matrices which are hermitian and symmetric in the scalar indices and $k=\tfrac12m$, and every relevant source is again odd or non-integer. The couplings of the vector bilinears, of the restricted currents and of $\epsilon^{ab}\bar\psi\gamma_{ab}M\psi\phi^{m-2}|$ stay zero by the reflection along the defect, as in Proposition~\ref{prop:fermtensors}(ii). The free two-point matrices of the couplings are $(2m)!\,C_\phi^{2m}h\cdot h'$ and $(m-2)!\,C_\phi^{m-2}\,{\rm tr}\,1\,C_\psi^2\,{\rm tr}(M\cdot M')$, which are positive.

On a surface fermion lines end on the defect. For $m\geq3$ the bilinear vertex has scalar legs, and the loop through two bilinear points needs ${\rm Re}\,\Dp<0$ while its scalar lines need ${\rm Re}\,\Dp>0$. We therefore give the fermion lines the factor $C_\psi\,\Gamma\!\cdot\!X_{ij}\,(s_{ij}^2)^{-\Delta_\psi-1/2}$ with an exponent $\Delta_\psi$ which is independent of $\Dp$.

\begin{proposition}[Two exponents]
\label{prop:twoexp}
With the vertices above at $p=2$, each term of \eqref{eq:gramD} is a meromorphic function of $(d,\Dp,\Delta_\psi)$ whose poles lie on a locally finite set of hyperplanes, and on the plane $\Delta_\psi=\Dp+\tfrac12$ it is the continuation in $(d,\Dp)$. The line $\Dp=\tfrac12(d-2)$, $\Delta_\psi=\tfrac12(d-1)$ lies on no hyperplane of poles, no hyperplane of poles has fixed $d$, and statements (iii) and (iv) of Proposition~\ref{prop:C} hold, with the background gauge transformations which rotate $M$ by the part of the gauge parameter in ${\rm u}(N_f)$.
\end{proposition}

We prove the proposition in appendix~\ref{app:fermlines}. The background gauge invariance needs no region of convergence which is common to the graphs related by the contact limit, since the identities of~\cite[Lemmas~47 and~48]{Reehorst:sphere} hold where every term converges absolutely, and~\cite[Lemma~49]{Reehorst:sphere} concerns one function at a time.

\begin{theorem}[Lines and surfaces below four dimensions]
\label{thm:fermbelow}
Let the bulk be a bulk below four dimensions of section~\ref{sec:fermsetting}, let $p\in\{1,2\}$, let the defect vertices be the marginal vertices above, and let the odd and non-integer sources and the couplings of the vector bilinears, of the restricted currents and of $\epsilon^{ab}\bar\psi\gamma_{ab}M\psi\phi^{m-2}|$ vanish. Assume part (a) of Hypothesis~\ref{hyp:defect} and Hypothesis~\ref{hyp:bulk} for this bulk, in the form of Hypothesis~\ref{hyp:ferm}. Then the conclusions of Theorem~\ref{thm:yukawa} hold, with the term of order zero of the inner product equal to $\pi$ times the free two-point matrix of the couplings, and the part of $\xi(g_*)$ in ${\rm u}(N_f)$ acts on $M$ by the commutator.
\end{theorem}

\begin{proof}
We follow the proof of Theorem~\ref{thm:yukawa}, with Hypothesis~\ref{hyp:bulk}(a), which we assume, in place of Lemma~\ref{lem:yukbulk}. The statements of~\cite[Lemma~24]{Reehorst:sphere} for these bulks follow from the weighted form of its proof in~\cite[app.~K.6]{Reehorst:sphere}, which uses only the bare form of Hypothesis~\ref{hyp:ferm} and the values $k=m$ and $k=\tfrac12m$, and Proposition~\ref{prop:fin} uses the bulk only through Hypothesis~\ref{hyp:bulk}(a) and these statements. For $p=1$ every fermion line has two bulk ends, and Proposition~\ref{prop:fermC} holds for these bulks, with Lemma~\ref{lem:fermmleg} in place of the results of~\cite{Reehorst:sphere} on the Yukawa vertex which its proof uses and with the weight $d-m\Dp-2\Delta_\psi$ of the couplings $Y$. For $p=2$ Proposition~\ref{prop:twoexp} takes the place of Proposition~\ref{prop:C}. In Lemma~\ref{lem:rot} a term of the gauge field localised on the defect would be a tangential one-form of dimension $1-q_c$ built from couplings without derivatives, which does not exist for $q_c\geq1$ and has a non-integer dimension for $0<q_c<1$. The operators of the couplings are restrictions of free bulk primaries with the positive two-point matrices above, so that Property~\ref{c:twopt} holds, Property~\ref{c:exc} concerns $p\geq3$ only, and Property~\ref{c:tensor} holds, since the relevant non-scalar sources are the restricted gauge field and sources of non-integer dimension. The bare functional is real for real $\lambda$ and hermitian $Y$ and $M$, by Lemma~\ref{lem:fermmleg}, and for $p=1$ the integral of $\cX_D$ vanishes in flat space by Lemma~\ref{lem:reflection}. The rest is the proof of Corollary~\ref{cor:cases}(i).
\end{proof}

\paragraph{Example.} We consider one scalar $\phi$ and $N_f$ Dirac fermions with $\tfrac1{720}\lambda\phi^6+\tfrac12\phi^2\bar\psi \mathsf Y\psi$ in $d=3-\vep$, and the surface $\int d^2\tau\,[\tfrac1{24}h\phi^4+\bar\psi M\psi]$, with all couplings in the action. At leading order we find
\begin{equation}
\hb_h=-2\vep h+\frac{3h^2}{16\pi}+\frac{\lambda h}{24\pi^2}+\frac{5\,{\rm tr}\,1\,{\rm tr}(\mathsf Y^2)\,h}{24\pi^2} \, , \qquad \hb_M=-\vep M+\frac{\mathsf YM\mathsf Y}{32\pi^2}+\frac{\{\mathsf Y^2,M\}}{192\pi^2} \, .
\label{eq:fermbelowex}
\end{equation}
The term $h^2$ is $\pi$ times the coefficient $3/(16\pi^2)$ of the free product of two vertices. The terms with $\mathsf Y^2$ contain the anomalous dimensions $\gamma_\phi={\rm tr}\,1\,{\rm tr}(\mathsf Y^2)/(192\pi^2)$ and $\gamma_\psi=\mathsf Y^2/(192\pi^2)$ and the two vertex graphs, while the graphs in which two one-loop subgraphs are chained give no pole in three dimensions. The coefficient of $\lambda h$ reproduces $\gamma_{\phi^4}=\tfrac45\vep$ at the zero with $\mathsf Y=0$, as the proportionality of $\gamma_{\phi^k}$ to $\binom k3$ requires.\footnote{The self-energies and the vertex graphs with $\mathsf Y^2$ are computed from the poles in position space and independently in momentum space (appendix~\ref{app:checks}).} At this order $\hb_h$ does not depend on $M$ and the linear map $M\mapsto\hb_M$ is symmetric for ${\rm tr}(MM')$, so that the gradient formula holds with the inner product of order zero. For $m=3$, with the bulk vertex $\tfrac1{8!}\lambda\phi^8$ and the surface vertex $\tfrac1{6!}h\phi^6|$ in the action, the terms of order $h^2$ and $\lambda h$ of $\hb_h$ are $\tfrac{10\pi}3C_\phi^3h^2$ and $\tfrac58C_\phi^4\,{\rm vol}(S^{d-1})\,\lambda h$ at $\vep=0$, the latter giving $\gamma_{\phi^6}=\tfrac97\vep$ at the zero with $\mathsf Y=0$, and the terms with $\mathsf Y$ are not computed.

\subsection{Lines in four-fermion bulks}
\label{sec:fermtwo}

For the four-fermion bulks of section~\ref{sec:fermsetting} the marginal operators on a line are the restricted bilinears $\bar\psi M\psi|$, of dimension $2\Delta_\psi=d-1$ with $k=1$, and the tangential bilinears $\bar\psi\gamma_\tau M\psi|$, of the same dimension and weight. For hermitian $M$ the latter are the restricted currents of the flavour rotations, so that their couplings are one-forms on the line and the terms of the gauge field localised on the line in Lemma~\ref{lem:rot}. The bilinears with a normal index have no continuation in $q$, and a bilinear restricted to a line has at most one tangential index, so that there is no evanescent defect operator. At $d=2$ the reflection $R_n$ of the normal coordinate acts as $\psi\to\gamma_n\psi$, $\bar\psi\to-\bar\psi\gamma_n$, under which $\bar\psi M\psi|$ is odd. At $d=2$ the bilinears $\bar\psi\gamma_n\psi|$ and $\bar\psi\gamma_\tau\gamma_n\psi|$ with a normal index exist, and together with $\bar\psi\gamma_\tau\psi|$ they are not generated from $\bar\psi M\psi|$. At $d=2$ and vanishing gauge field $R_n$, the reflection $R_\tau$ of the tangential coordinate and the discrete chiral transformation $\psi\to\gamma_5\psi$, $\bar\psi\to-\bar\psi\gamma_5$ are symmetries of the bulk, under which $\bar\psi\psi$, $\bar\psi\gamma_n\psi$, $\bar\psi\gamma_\tau\psi$ and $\bar\psi\gamma_\tau\gamma_n\psi$ have the parities $(-,-,-)$, $(-,+,+)$, $(+,-,+)$ and $(+,+,-)$, while an operator generated at order $k$ in $M$ has the parities $(-1)^k(1,1,1)$. The couplings of the tangential bilinears stay zero for every $d$. By the bare form and Lemma~\ref{lem:vecfield} their counterterm and their vector field at vanishing tangential couplings are functions of $M$ at a point without derivatives, so that they are multiples of the unit tangent one-form of the line, its Levi-Civita tensor, which changes sign under the pullback by a reflection $R$ of Lemma~\ref{lem:reflection}. The integrals are invariant under this pullback, with $M$ pulled back as a function, and also with the vertex of $\bar\psi\gamma_\tau M\psi|$, which enters a fermion loop as $\gamma\cdot A$ with its coupling $A$ pulled back as a one-form. The counterterms of minimal subtraction are determined by the integrals graph by graph, so that these multiples vanish. At $d=2$ the pullback acts as $R_nR_\tau$, under which $\bar\psi M\psi|$ is even and $\bar\psi\gamma_\tau M\psi|$ is odd, while under $R_\tau$ alone both are odd, so that $R_\tau$ allows the tangential bilinears at odd orders in $M$. The free two-point function ${\rm tr}\,1\,C_\psi^2\,{\rm tr}(MM')\,|x|^{-2(d-1)}$ is positive definite. All lines of the integrals are fermion lines with the exponent $\Dp+1$, and a region of absolute convergence with fermion lines between points of the line has a negative ${\rm Re}\,\Dp$.

\begin{proposition}[Lines in four-fermion bulks]
\label{prop:fermtwo}
Let the bulk be a four-fermion bulk of section~\ref{sec:fermsetting}, let $p=1$, let the defect vertex be $\bar\psi M\psi|$ with hermitian $M$, and let the coupling of $\bar\psi\gamma_\tau M\psi|$ vanish. Assume part (a) of Hypothesis~\ref{hyp:defect} and Hypothesis~\ref{hyp:bulk} for this bulk, in the form of Hypothesis~\ref{hyp:ferm}, with the bare couplings of minimal subtraction. Then the gradient formula $\pr_a\Pi_F=G_{ab}\hb^b$ holds with $F_D=W^\flat_D$, a regular potential and a regular symmetric inner product whose term of order zero is $\pi\,{\rm tr}\,1\,C_\psi^2\,{\rm tr}(MM')$, and $\Pi_F(h_*)=\cW_F(h_*)/V_1$ at a zero $h_*$ of $\hb$. The vector field contains the rotation of $M$ by the part of $\xi(g_*)$ in ${\rm u}(N_f)$. If $g_*$ is invariant under ${\rm U}(N_f)$, the same holds when part (a) of Hypothesis~\ref{hyp:bulk} is assumed only for bulk couplings with values in the subspace $V^{\rm inv}$ of the couplings which are invariant under ${\rm U}(N_f)$, and then the vector field contains no rotation of $M$.
\end{proposition}

\begin{proof}
We follow the proof of Theorem~\ref{thm:yukawa}, with Hypothesis~\ref{hyp:bulk}(a), which we assume, in place of Lemma~\ref{lem:yukbulk}, and with the statements of Proposition~\ref{prop:C} for these integrals, which we show in appendix~\ref{app:fermlines} and below, with the background gauge transformations of Proposition~\ref{prop:fermp3C}, in place of Proposition~\ref{prop:fermC}. There is no relevant defect source, since the bilinears are marginal and a scalar of dimension below one does not exist on the line. In Lemma~\ref{lem:rot} a term of the gauge field localised on the line is a coupling of the tangential bilinears, which stays zero by the argument above. The bare functional is real for hermitian $M$ and real couplings, Lemma~\ref{lem:reflection} applies, and Properties~\ref{c:twopt}, \ref{c:exc} and~\ref{c:tensor} hold with the positive two-point function above, since the only relevant non-scalar source is the restricted gauge field. The rest is the proof of Theorem~\ref{thm:yukawa} for $p=1$. For $g_*$ in $V^{\rm inv}$ we take the bulk couplings with values in $V^{\rm inv}$ in Propositions~\ref{prop:flat} and~\ref{prop:fin}. The bulk vector field, $\tilde\rho_I$ and $\xi$ are covariant~\cite[Lemma~24]{Reehorst:sphere}, so that $\hB$ maps $V^{\rm inv}$ into itself and the paths of the Weyl variation stay in $V^{\rm inv}$, while at invariant couplings $\xi$ and $\tilde\rho_IDg^I$ commute with ${\rm U}(N_f)$ and are multiples of the unit matrix. We obtain the regularity of $\hb$ at bulk couplings in $V^{\rm inv}$ and Property~\ref{c:fin} for the variations in the defect couplings, in the bulk couplings along $V^{\rm inv}$ and in the bulk relevant sources. These forms suffice. The proof of Proposition~\ref{prop:killing} uses $\hb$, the coefficients of the variations and the first variations of $F_D$ at constant bulk couplings, which we take in $V^{\rm inv}$, it varies the bulk couplings only by $\sigma\hB(g)$, which lies in $V^{\rm inv}$, and the gauge field does not vary at constant couplings and $a=0$. Proposition~\ref{prop:generic} uses $\hb$ and the variations in the defect couplings at $g_*$, and the term of order zero of the inner product is the value at $h=0$ and $g=0$, which lies in $V^{\rm inv}$. In the same way Property~\ref{c:reg}(c) is needed only at constant couplings in $V^{\rm inv}$, where part (a) of Hypothesis~\ref{hyp:bulk} on $V^{\rm inv}$ gives it. Since $\xi(g_*)$ is a multiple of the unit matrix, the rotation of $M$ vanishes.
\end{proof}

We prove the statements of Proposition~\ref{prop:C} for these integrals other than the background gauge invariance in appendix~\ref{app:fermlines}, and the background gauge invariance follows as in Proposition~\ref{prop:fermp3C}. The identities of~\cite[Lemmas~47 and~48]{Reehorst:sphere} hold with the defect points by Lemma~\ref{lem:fermpoint}(iii), with $S=1$, and with the four-fermion slots by~\cite[app.~O]{Reehorst:sphere}. Since the vertex of the fermion current has no derivatives, no integration by parts at the vertices of the current is needed. The property of~\cite[Lemma~49]{Reehorst:sphere} follows from the analysis of the exponents of appendix~\ref{app:defectmero} in the region ${\rm Re}\,d>d_0$, $-1<{\rm Re}\,\Dp<-\tfrac34$, $0<{\rm Re}\,\Dp'<1$, with the exponent $\mathsf h>\tfrac52n_{\max}+L+2$ of the sources, where $L$ is the number of lines, and with the bounds of Lemma~\ref{lem:fermpoint}(ii) at the defect ends of $e_0$. Each graph of the function with the line $e_0$ is connected and contains the bulk point of the vertex of the current, so that the lines between defect points form vertex-disjoint paths. A set of $\hat n$ defect points then carries $l\leq \hat n-1$ lines, and its bracket is $\hat n-1-2l\,{\rm Re}(\Dp+1)>\hat n-1-l\geq0$. For an exponent $z_j^+$ with ${\rm rk}'=0$, twice its real part is at least $-1-2\,{\rm Re}\,\Dp>0$ times the number of its lines. The other exponents contain $d$ or $\mathsf h$ with a positive coefficient, and the pair of $e_0$ has the exponent $\Dp'+(l-1)(\Dp+1)$, with a positive real part. All lines other than $e_0$ are marked fermion lines, so that on the line $\ell_0$ the coefficient of $d$ in $z_j^+$ is ${\rm rk}'-n'(\mathsf a^+)-\mathsf e^+$, and the argument of Proposition~\ref{prop:Aline}(iv) leaves the plane $d=2\Dp'$ as the only candidate which contains $\ell_0$. Hypothesis~\ref{hyp:bulk}(a) for these bulks contains more than their finiteness hypothesis. It contains the regularity of the vector field in the evanescent directions, which~\cite[sec.~8.6]{Reehorst:sphere} derives from the finiteness hypothesis only together with the pole equations of minimal subtraction, and the regularity of the Weyl variation of the bulk sources on $\cB$. Finiteness does not fix the components of the bare couplings in the evanescent directions~\cite[sec.~8.6]{Reehorst:sphere}. The term of order $\vep$ of the free two-point coefficient of the bulk couplings is indefinite on these directions, and a pole of the bare couplings along a direction which is null for it passes the test of finiteness at second order, so that the proposition names minimal subtraction. For ${\rm tr}\,1>2$ the evanescent couplings are those with $n\geq3$~\cite[Lemma~79]{Reehorst:sphere}, and on the invariant couplings this choice matters only if the bare couplings for which the bulk is finite are not unique there. The term of order zero of the inner product of the bulk is degenerate on the evanescent couplings~\cite[sec.~8.6]{Reehorst:sphere}. The proposition does not use the inner product of the bulk. For these bulks the forthcoming work~\cite{Reehorst:finite} proves the finiteness hypothesis of~\cite{Reehorst:sphere} in flat space with the counterterms of minimal subtraction and part (a) of Hypothesis~\ref{hyp:defect} for the line with the vertex $\bar\psi M\psi|$. For spinors with more than two components it also proves part (a) of Hypothesis~\ref{hyp:bulk} on the couplings invariant under ${\rm U}(N_f)$, on which the bare couplings for which the bulk is finite are unique. For ${\rm tr}\,1\,N_f\notin\{2,6\}$ a forthcoming version of~\cite{Reehorst:sphere} derives from these statements and the one-loop counterterm of~\cite{Reehorst:finite} the existence of a zero of the bulk vector field with invariant couplings which is a formal power series in $\vep$ without constant term. By these results all assumptions of the proposition then hold at this zero, with $\mathsf m=1$ in Hypothesis~\ref{hyp:bulk}(b), and the inner product on the line is definite in the sense of section~\ref{sec:defect}, since its term of order zero is. The forthcoming work~\cite{Reehorst:finite} also proves at $\vep=0$ the locality of the insertions of the evanescent couplings. From it a forthcoming version of~\cite{Reehorst:sphere} derives at $\vep=0$ the gradient formula of the bulk on its physical invariant couplings, for ${\rm tr}\,1=2$ on a complement of the couplings whose operators vanish in two dimensions, with an inner product whose term of order zero is definite. For $\vep\neq0$ it also shows that the inner product of the bulk on the invariant couplings is not definite at zero coupling and at this zero (section~\ref{sec:nottreated}).

\section{Scope}
\label{sec:scope}

In this section we list what the results assume, their limitations and the cases which remain open.

\subsection{Assumptions}
\label{sec:assumptions}

The Killing identity of Proposition~\ref{prop:killing} and the gradient formula of Proposition~\ref{prop:generic} take as given Properties~\ref{c:cov}, \ref{c:reg}(a), \ref{c:reg}(c) and~\ref{c:fin} of the functional, scalar relevant sources in the sense of section~\ref{sec:defect} and regular coefficients of $\cV_\sigma$ at vanishing relevant sources on the unit sphere, and they assume Hypothesis~\ref{hyp:bulk}(b). Proposition~\ref{prop:generic} takes in addition regular flows $\kh$ and the form of $n_a$ stated there. Property~\ref{c:cov}(a) contains the bare forms of section~\ref{sec:barefunctional}, from which Lemma~\ref{lem:parity} derives that the Weyl variations are built from the blocks of section~\ref{sec:blocks}, Property~\ref{c:reg}(c) contains regular coefficients of the Weyl variation of the bulk relevant sources and a regular bulk vector field, and Hypothesis~\ref{hyp:bulk}(b) a zero $g_*$ of it which is a formal power series in $\vep^{1/\mathsf m}$ without constant term. Theorem~\ref{thm:main} takes in addition Property~\ref{c:reg}(b) as given and needs vanishing odd and non-integer sources and the defect divergence scheme of Lemma~\ref{lem:scheme} for the even sources, with $u_0$ without term of order zero.

Theorem~\ref{thm:flat} derives Properties~\ref{c:cov} to~\ref{c:fin} from part (a) of Hypothesis~\ref{hyp:defect} and Hypothesis~\ref{hyp:bulk}, for bulk vertices of the class of~\cite[apps.~C to~E]{Reehorst:sphere} and defect vertices which are monomials in the restricted fields, at vanishing odd and non-integer sources. For odd $p$ it uses the reflection along the defect, which these vertices have by Lemma~\ref{lem:reflection}. It is an existence statement for a scheme, with the curvature terms of the bare sources of Theorem~\ref{thm:regW}, unique on $\cB$, and the defect divergence scheme.

Tables~\ref{tab:status} and~\ref{tab:status2} list for each main result the Hypotheses on which it rests, those of them which we prove in this paper, those which the forthcoming work~\cite{Reehorst:finite} proves and those which remain open.

For the $\phi^4$ bulk Hypothesis~\ref{hyp:bulk} follows from~\cite{Reehorst:sphere} given its finiteness hypothesis, which Hypothesis~\ref{hyp:defect}(a) contains at $h=0$. For the free bulk with $2<d_c<6$ it holds by Lemma~\ref{lem:freebulk}, and for the cubic bulk part (b) holds for the bulk bare sources of section~\ref{sec:corollaries}. A density of curvature counterterms (Definition~\ref{def:curvct}) exists for $p=2$ by Proposition~\ref{prop:surf}, for $p=4$ and $d_c=6$ by Theorem~\ref{thm:curv4} and for $p=6$ by Theorem~\ref{thm:curv6}, under Hypothesis~\ref{hyp:defect}. Beyond the entries of table~\ref{tab:status}, the forthcoming work proves part (a) of Hypothesis~\ref{hyp:defect} for the monomial defects of every integer dimension below $d_c$ in the scalar bulks with an interaction of degree at least five, and part (a) of Hypothesis~\ref{hyp:bulk} for the scalar bulks with non-integer $d_c$. It also proves the finiteness hypothesis of~\cite{Reehorst:sphere} for the sextic theory, from which Hypothesis~\ref{hyp:bulk} follows for the sextic bulk (section~\ref{sec:codim}).

\begin{table}[p]
\centering\footnotesize
\setlength{\tabcolsep}{3pt}
\begin{tabular}{>{\raggedright}p{2.4cm}>{\raggedright}p{2.7cm}>{\raggedright}p{3.3cm}>{\raggedright}p{3.3cm}>{\raggedright\arraybackslash}p{2.8cm}}
\toprule
result & Hypotheses & proved in this paper & proved in the forthcoming work~\cite{Reehorst:finite} & open \\
\midrule
Theorem~\ref{thm:flat} and Corollary~\ref{cor:flat}, $p\geq1$ & \ref{hyp:defect}(a), \ref{hyp:bulk} & \ref{hyp:bulk} for the $\phi^4$ bulk and for the free bulk with $2<d_c<6$ (Lemma~\ref{lem:freebulk}); \ref{hyp:bulk}(b) for the cubic bulk & \ref{hyp:defect} for the examples of section~\ref{sec:corollaries}; \ref{hyp:defect}(a), in one case both parts, for the long-range models listed in section~\ref{sec:lrformula}; \ref{hyp:bulk}(a) for the cubic bulk; further cases in the text & \ref{hyp:defect}(a) for the other defects; \ref{hyp:bulk}(b) for non-integer $d_c$; \ref{hyp:bulk} for free bulks with $d_c\geq6$ \\
Corollaries~\ref{cor:cases}(i), $p=1,2$, and~\ref{cor:linezero} & \ref{hyp:defect}(a), \ref{hyp:bulk} & as Theorem~\ref{thm:flat} & \ref{hyp:defect}(a) for the line $h_i\phi_i$ and the surface $h_{ij}\phi_i\phi_j$ in multiscalar $\phi^4$ theory & as Theorem~\ref{thm:flat} \\
Corollary~\ref{cor:cases}(ii), $3\leq p\leq6$ & \ref{hyp:defect}(a), \ref{hyp:bulk} & as Theorem~\ref{thm:flat} & \ref{hyp:defect} for the cubic defect at $p=3$ in $\phi^4$ theory and for $h_{ij}\phi_i\phi_j$ at $p=4$ in the theory of cubic scalars & as Theorem~\ref{thm:flat} \\
Theorem~\ref{thm:euler}(i), $p=2$ & as Corollary~\ref{cor:cases}(i) & as Theorem~\ref{thm:flat}; curvature counterterms (Definition~\ref{def:curvct}) by Proposition~\ref{prop:surf} & \ref{hyp:defect}(a) for the surface & as Theorem~\ref{thm:flat} \\
Theorem~\ref{thm:euler}(ii), $p=4$, $d_c=6$ & \ref{hyp:defect}, \ref{hyp:bulk}; for the cubic bulk the conditions of Lemma~\ref{lem:source4} & as Theorem~\ref{thm:flat}; curvature counterterms by Theorem~\ref{thm:curv4}; homogeneous bulk sources (Definition~\ref{def:homsrc}) by Lemma~\ref{lem:source4} for the cubic bulk and, given \ref{hyp:bulk}(a), for the free bulk & \ref{hyp:defect} for $h_{ij}\phi_i\phi_j$ in the theory of cubic scalars; \ref{hyp:bulk}(a) for the cubic bulk & \ref{hyp:defect} for the other defects; for the cubic bulk the conditions of Lemma~\ref{lem:source4} on the bulk bare sources; \ref{hyp:bulk} for the free bulk \\
Theorem~\ref{thm:euler}(ii), $p=6$ & \ref{hyp:defect}, \ref{hyp:bulk} & as Theorem~\ref{thm:flat}; curvature counterterms by Theorem~\ref{thm:curv6}; homogeneous bulk sources for the free bulk, the only bulk of the setting at $p=6$, given \ref{hyp:bulk}(a) & -- & \ref{hyp:defect}; \ref{hyp:bulk} \\
Theorem~\ref{thm:euler}(iii), odd $p$ & \ref{hyp:defect}, \ref{hyp:bulk} & as Theorem~\ref{thm:flat} & \ref{hyp:defect} for the cubic defect at $p=3$ & as Theorem~\ref{thm:flat} \\
Proposition~\ref{prop:onerel}, Theorem~\ref{thm:several} & none; Conditions~\ref{hyp:J} and~\ref{hyp:Jk} and, for equal dimensions, \eqref{eq:SigmaB} & \eqref{eq:SigmaB} at first order and with an ${\rm O}(K)$ symmetry & -- & Conditions~\ref{hyp:J} and~\ref{hyp:Jk}; \eqref{eq:SigmaB} in general \\
sections~\ref{sec:nogo} and~\ref{sec:joint} & only Proposition~\ref{prop:ngsign}, as Theorem~\ref{thm:flat} & -- & -- & the joint potentials and monotones as data on the sphere \\
\bottomrule
\end{tabular}
\caption{Status of the main results. The second column gives, by their letters, the Hypotheses on which each result rests, the third those of them which we prove in this paper, the fourth those which the forthcoming work~\cite{Reehorst:finite} proves, and the last those which remain open. Corollary~\ref{cor:LO} rests on the Hypotheses of Theorem~\ref{thm:flat}, and its values of $b$, $a$ and $a_6$ on those of Theorem~\ref{thm:euler}. All results are stated at vanishing odd and non-integer sources, the values at a zero, apart from Corollary~\ref{cor:linezero}, concern zeros which are formal power series in a positive power of $\vep$ without constant term, and the computer-assisted parts are named in the statements.}
\label{tab:status}
\end{table}

\begin{table}[p]
\centering\footnotesize
\setlength{\tabcolsep}{3pt}
\begin{tabular}{>{\raggedright}p{2.4cm}>{\raggedright}p{2.7cm}>{\raggedright}p{3.3cm}>{\raggedright}p{3.3cm}>{\raggedright\arraybackslash}p{2.8cm}}
\toprule
result & Hypotheses & proved in this paper & proved in the forthcoming work~\cite{Reehorst:finite} & open \\
\midrule
Theorem~\ref{thm:codim}, codimension one & \ref{hyp:codim}, \ref{hyp:bulk} & \ref{hyp:bulk} for the $\phi^4$ bulk at the interface, and for the sextic bulk given the finiteness hypothesis of~\cite{Reehorst:sphere} & \ref{hyp:codim} for the cubic interface and boundaries and for the boundaries and the interface of the sextic bulk, with every number of fields and every involution; the bulk finiteness hypothesis of~\cite{Reehorst:sphere} for the $\phi^4$ and the sextic theory & \ref{hyp:codim} for the other interfaces and boundaries \\
Theorem~\ref{thm:codimzero}, $d_c=3,4,6$ & \ref{hyp:codim} for the vertices of weight zero, \ref{hyp:bulk}, \ref{c:residues} & as Theorem~\ref{thm:codim}; \ref{c:residues} on $S^d$ from its form in flat space & \ref{hyp:codim} for these vertices and \ref{c:residues}, at interfaces and boundaries & as Theorem~\ref{thm:codim} \\
Theorem~\ref{thm:dfield} & \ref{hyp:dfield}, \ref{hyp:bulk}(b) & \ref{hyp:bulk} for this bulk; \ref{hyp:defect}(b) & \ref{hyp:dfield} & -- \\
Theorem~\ref{thm:yukawa}, $p=1,2$ & \ref{hyp:defect}(a), \ref{hyp:bulk}(b) in the form \ref{hyp:ferm} & \ref{hyp:bulk} for this bulk (Lemma~\ref{lem:yukbulk}) & \ref{hyp:defect}(a) & -- \\
Theorem~\ref{thm:fermbelow}, $p=1,2$ & \ref{hyp:defect}(a), \ref{hyp:bulk} in the form \ref{hyp:ferm} & -- & \ref{hyp:defect}(a), \ref{hyp:bulk} & -- \\
Theorem~\ref{thm:fermp3} and Corollary~\ref{cor:fermodd}, $p=3$ & \ref{hyp:defect}, \ref{hyp:bulk}(b) in the form \ref{hyp:ferm}, for their vertex sets & \ref{hyp:bulk} (Lemma~\ref{lem:yukbulk}) & \ref{hyp:defect} for both vertex sets & -- \\
Proposition~\ref{prop:fermtwo}, $p=1$ & \ref{hyp:defect}(a), \ref{hyp:bulk} in the form \ref{hyp:ferm}, with the bare couplings of minimal subtraction, at an invariant zero \ref{hyp:bulk}(a) only on $V^{\rm inv}$ & -- & the bulk finiteness hypothesis of~\cite{Reehorst:sphere} and \ref{hyp:defect}(a); for ${\rm tr}\,1>2$ \ref{hyp:bulk}(a) on $V^{\rm inv}$; for ${\rm tr}\,1\,N_f\notin\{2,6\}$, with a forthcoming version of~\cite{Reehorst:sphere}, a zero with invariant couplings of the form of \ref{hyp:bulk}(b) & \ref{hyp:bulk}(a) for ${\rm tr}\,1=2$; the zero for ${\rm tr}\,1\,N_f=6$ \\
\bottomrule
\end{tabular}
\caption{Status of the results at codimension one, for the interface with a field of its own and for the bulks with fermions, with the columns of table~\ref{tab:status}. For the $\phi^4$ bulk Hypothesis~\ref{hyp:bulk} follows from~\cite{Reehorst:sphere} given its finiteness hypothesis, which Hypothesis~\ref{hyp:codim} at the interface and Hypothesis~\ref{hyp:dfield} contain at $h=0$. For the sextic bulk it follows given the finiteness hypothesis of~\cite{Reehorst:sphere} for the sextic theory, which includes the source of the quartic operators and is not contained in Hypothesis~\ref{hyp:codim}. For the Yukawa bulk it follows in the same way from part (a) of Hypothesis~\ref{hyp:defect} (Lemma~\ref{lem:yukbulk}). Table~\ref{tab:codim} gives the status at codimension one in more detail.}
\label{tab:status2}
\end{table}

Outside the setting the properties of the free defect theory are assumptions. At an exceptional dimension Property~\ref{c:exc} is the regularity of the effective couplings, whose part for the source itself Lemma~\ref{lem:twocl} derives from flat finiteness for two separated clusters when the pole order is one and $c_y(0)$ is definite, given that the poles of their exchange come from the descendants of the operator.

The further statements carry their own assumptions. The eigenvalue \eqref{eq:eig} rests on a formal extension of Lemma~\ref{lem:rel} to relevant coordinates. Proposition~\ref{prop:cont} concerns $p=1,2$, where Lemma~\ref{lem:polyn} gives its premise for the ${\rm O}(N)$ model. Proposition~\ref{prop:normal} holds at vanishing bare gauge field of the rotations of the scalar fields, that is for one scalar field and at constant bulk couplings with $a=0$. The window of complex scaling dimensions of section~\ref{sec:continuation} is a one-loop result, obtained in closed form with computer algebra. The relations of table~\ref{tab:first} are computer-assisted, for $p=3,4$ they assume the form of the inner product stated there, and the tests of section~\ref{sec:firstconstraints} use coefficients computed with computer assistance and identified with rational numbers, for the cubic defect with fixed $p=3$. The entries of table~\ref{tab:content} use the vector fields of the examples at lowest order, and Proposition~\ref{prop:On} uses the one-loop vector field of the surface. Finally, the regular quantities are formal power series, and we make no statement on convergence or on the existence of fixed points.

\subsection{Planar defects of scalar bulks}
\label{sec:defectclass}

We now state which defects built from the fields of a scalar bulk of section~\ref{sec:defect} the theorems cover, for $p\leq6$. For $p=6$ the bulk is free, since the interacting bulks have $d_c\leq6$. The free field has the dimension $\Dp=\tfrac12(d_c-2)>\tfrac12(p-2)$ at $\vep=0$, and we list the local operators on the plane of dimension at most $p$ which are built from the restricted fields and their derivatives and are invariant under the rotations of the normal directions, up to total tangential derivatives. A scalar with at least two fields and two derivatives has the dimension at least $2\Dp+2=d_c>p$. A scalar with the Levi-Civita tensor of the defect has its $p$ indices on derivatives of different fields, since two derivatives on one scalar field are symmetric, so that for $p\geq2$ its dimension is at least $p(\Dp+1)>p$, and for $p=1$, where a single field gives a total derivative, at least $2\Dp+1=d_c-1>1$. A single field with derivatives is a descendant $(\hat\nabla^2)^m(\Lp)^n\phi|$ up to terms with the curvature (Lemma~\ref{lem:derivcount}), and for $n\geq2$ its dimension exceeds $\tfrac12p+3\geq p$. Hence the scalar operators are the monomials, the descendants $(\hat\nabla^2)^m\phi|$ and the normal Laplacians $(\hat\nabla^2)^m\Lp\phi|$. The normal Laplacian $\Lp\phi|$ has a dimension at most $p$ if $\Dp\leq p-2$, which among the interacting bulks happens for $(d_c,p)=(4,3)$ and $(6,4)$, where it is marginal, for $(6,5)$, where its source has $y=1$, and for $(\tfrac{10}3,3)$, where $y=\tfrac13$.

A tangential vector which is not a descendant has one derivative on one of at least two fields, since three derivatives give a dimension above $d_c>p$, so that its dimension is $\Dp$ times the number of fields plus one. With two fields these are the restricted currents $\phi_{[i}\hat\nabla_a\phi_{j]}|$, of dimension $d_c-1$, which are marginal at $q_c=1$, for instance for $(d_c,p)=(4,3)$, $(6,5)$ and $(3,2)$, and relevant with a non-integer dimension for $q_c<1$. With three fields the vectors $\phi_i\phi_j\hat\nabla_a\phi_k|$ with mixed symmetry in the field indices have a dimension at most $p$ only for $p=2,3$, and they are marginal for $(d_c,p)=(\tfrac83,2)$ and $(\tfrac{10}3,3)$. At $(\tfrac{10}3,3)$ they are the only marginal operators, since $\phi^4|$ and $\phi^3|$ have $y=\tfrac13$ and $y=1$. With four or more fields a dimension at most $p$ needs $p=2$ and $d_c\leq\tfrac52$. The coupling of a marginal vector has $y-\ell=-1$, and the source of a relevant one a non-integer dimension by Proposition~\ref{prop:tensors}(ii), so that both stay zero when they vanish, by Proposition~\ref{prop:tensors}(i) with the reflection of Lemma~\ref{lem:reflection}.

\begin{proposition}[Planar defects of scalar bulks]
\label{prop:class}
Let the bulk be a scalar bulk of section~\ref{sec:defect} and $p\leq6$. Let the defect action be the integral over the plane of a local polynomial in the restricted fields and their tangential and normal derivatives, with smooth coefficients of compact support, whose terms have dimension at most $p$ at $\vep=0$, with each derivative of a coefficient counted as one, which is invariant under the rotations of the normal directions and whose tangential indices are contracted with the induced metric. (i) After integrations by parts on the plane, the defect action is a sum of the monomial vertices of section~\ref{sec:barefunctional} and of normal-Laplacian vertices $h_L\cdot\Lp\phi|$, with the coefficients of the vertices of dimension $p$, normal-Laplacian vertices included, as couplings and the other coefficients and their derivatives as relevant sources. (ii) For one bulk field, or at constant bulk couplings with vanishing background gauge field, the normal-Laplacian vertices equal on the line, graph by graph, the monomial vertices \eqref{eq:normalred}. (iii) The bare functional is invariant under the reflections along the defect, and under Hypothesis~\ref{hyp:defect}(a) the integral of $\cX_D$ vanishes in flat space for odd $p$ at vanishing odd and non-integer sources.
\end{proposition}

\begin{proof}
(i) follows from the list above. A descendant is moved onto its coefficient by integrations by parts, a coupling of a vector or tensor operator is excluded by the contraction of the tangential indices, the normal derivatives are contracted in pairs by the invariance under the rotations of the normal directions, and the only remaining operators with derivatives are the normal Laplacians. (ii) is Proposition~\ref{prop:normal}, since for one bulk field there is no gauge field of the field rotations. (iii) is Lemma~\ref{lem:reflection} for the vertices of (ii).
\end{proof}

Hence Corollaries~\ref{cor:flat} and~\ref{cor:cases} apply to these defects under Hypothesis~\ref{hyp:bulk} and Hypothesis~\ref{hyp:defect}(a) for the monomial vertices of (ii). We take the couplings of the monomial vertices as the coordinates, and the sources of the normal-Laplacian vertices enter through the shifted couplings and relevant source of (ii), and through a term without the field when the potential has a part linear in the field. For one bulk field this hypothesis is equivalent to the finiteness of minimal subtraction with normal-Laplacian counterterms, and for several bulk fields it contains the reduction at nonzero bare gauge field (section~\ref{sec:corollaries}). Four properties of the setting therefore do not restrict the defects of this kind. The monomial vertices follow from (i) and (ii), and the reflection at odd $p$ from (iii). A coupling of a tangential vector stays zero when it vanishes, so that the couplings may be taken to be scalars. The vanishing of the odd and non-integer relevant sources is not a symmetry, but it is consistent by Lemma~\ref{lem:parity}(ii), and in minimal subtraction it is the critical value of these sources, which with a cutoff would have to be tuned. This restricts the flows which the theorems describe to this critical surface, and they say nothing on flows on which such a source is switched on, such as the source of $\phi_i\phi_j|$ on the cubic defect at $p=3$.

The other restrictions are properties of the defect. A constant coupling of a tangential vector, such as a restricted current or a vector $\phi_i\phi_j\hat\nabla_a\phi_k|$ at $(d_c,p)=(\tfrac{10}3,3)$ or $(\tfrac83,2)$, breaks the rotations along the plane and gives the defect a preferred direction (section~\ref{sec:prefdir}). Vertices with a free normal index, such as $\phi\,\pr_\alpha\phi|$, or a preferred normal direction break the rotations of the normal directions and have no continuation in $q$ (appendix~\ref{app:derivvert}). Defects with fields of their own, with irrelevant couplings, which minimal subtraction with marginal couplings does not generate, or with extrinsic curvature are not of this kind either.

For the bulks with Dirac fermions of section~\ref{sec:fermsetting} the same counting adds the operators with a restricted fermion bilinear, whose dimension is at least $d_c-1$, and the bilinears which the theorems include are the scalar and pseudoscalar bilinears and the two bilinears with the volume element of the defect at $p=3$ in the Yukawa bulk, $\bar\psi M\psi\phi^{m-2}|$ on surfaces below four dimensions and $\bar\psi M\psi|$ on lines in the four-fermion bulks. Theorems~\ref{thm:yukawa}, \ref{thm:fermp3} and~\ref{thm:fermbelow}, Corollary~\ref{cor:fermodd} and Proposition~\ref{prop:fermtwo} cover the defects of these bulks with these bilinears and the vertices of Proposition~\ref{prop:class}(i). The theorems therefore treat in one way the planar defects of scalar fields and of Dirac fermions with bulk vertices without $\gamma_5$ which preserve the rotations along the defect and around it and the reflection along the defect, and, for scalar bulks, boundaries and interfaces with sources even in the normal coordinate, each under the hypotheses which it states. At $p=3$ we include the two bilinears which are odd under the reflection, and at $p=1,2$ we set the pseudoscalar bilinears to zero. For the couplings of weight zero these include a statement on the integrals. Outside this class remain constant vector couplings, which break the rotations along the defect (section~\ref{sec:prefdir}) or, on a line, the reflection along it, the bilinear with the Levi-Civita tensor on surfaces below four dimensions, which is odd under the reflection, defects which break the rotations of the normal directions, Yukawa couplings with $\gamma_5$, and gauge fields. Also outside our theorems are the pseudoscalar bilinears on lines and surfaces, defined through the chirality as at $p=3$. They are allowed by the reflection and are not generated at vanishing pseudoscalar couplings, and we set them to zero there.

\subsection{Limitations and open cases}
\label{sec:nottreated}

\paragraph{Fields on the defect.} Section~\ref{sec:dfield} treats an interface of $\phi^4$ theory with one field of its own and the marginal couplings $\hat\phi^6$ and $\hat\phi^2\phi^2$, in the regularisation with fixed codimension, with one bulk field, three reflections and the relevant directions $\hat\phi^2$, $\hat\phi^4$ and $\phi^2|$ tuned to zero. Theorem~\ref{thm:dfield} holds there under Hypothesis~\ref{hyp:dfield}. With several bulk or interface fields the bare functional contains vertices with derivatives, the bulk current and the bare field of the rotations of $\hat\phi$, and the transfer of the integrals to the sphere and the covariance of the interface counterterms under the background gauge transformations are open. Defect fields at fixed integer $p$ need a second regulator, and the couplings $\phi^3$ and $\hat\phi^4\phi$ at the interface and other bulks are not treated.

\paragraph{Exceptional sources.} An even source with $y\geq\tfrac12p+1$ at even $p$ has an exceptional free dimension. This happens for the source of a free defect field, of dimension $\tfrac12(p+2)$, for $p\geq6$ with $p\equiv2$ modulo four, and in non-unitary theories, where for instance a source of dimension four at $p=6$ is always exceptional. When the operator is a restricted composite, its dimension is exceptional only at $\vep=0$, and Proposition~\ref{prop:flat} holds under Property~\ref{c:exc}, the regularity of the effective couplings of the source, which for a restricted composite means that the one-point function of the null descendant $(\hat\nabla^2)^{k+1}\hO_y$ outside the other sources vanishes at $\vep=0$ (appendix~\ref{app:exceptional}). The poles of the functional linear in a far source leave the null part of the counterterm free, as the one-parameter family of the check of appendix~\ref{app:checks} shows, and Property~\ref{c:exc} fixes it. For a free defect field the dimension stays exceptional for all $\vep$, the null descendant is the equation of motion, and the undetermined terms of the variation are redundancies of the bare functional by the Schwinger--Dyson identity. We do not treat this case. In the setting of section~\ref{sec:defect} no even source is exceptional (Lemma~\ref{lem:E}), so that these statements concern bulks outside the class of the sphere method, for which the other hypotheses are assumed. A symmetry under which the source is odd and the other couplings and relevant sources are even sets it to zero consistently.

\paragraph{Vector and tensor sources.} In the setting of section~\ref{sec:defect} the only relevant non-scalar source is the restricted gauge field (Proposition~\ref{prop:tensors}(ii)), and restricted bilinears of Dirac fermions are not relevant on a defect of positive codimension (section~\ref{sec:fermint}), so that nothing is open there. For theories which are not in this setting, appendix~\ref{app:vectors} shows that tensor sources of rank two and higher do not enter the Killing identity and removes vector sources of odd dimension by a regular redefinition, under the conditions of Proposition~\ref{prop:vec}. Two points are not treated for such theories. First, we do not derive from flat space that the Weyl variation of a vector or tensor source is regular on $\cB$, which the transport to the sphere needs, so that Property~\ref{c:tensor}, with the third kind of appendix~\ref{app:vectors}, is an assumption. Second, we do not treat vectors which keep their free dimension at a zero without being conserved when there are several couplings.

\paragraph{Degenerate two-point matrix.} If $c_y(0)$ is degenerate and $\det c_y(\vep)\neq0$, the argument of Proposition~\ref{prop:flat} determines the poles of the variation along the kernel, which have order at most the largest Smith exponent of $c_y$ and can be nonzero (Lemma~\ref{lem:smith}), and we do not know whether a gradient formula holds. If the kernel decouples, the formula holds on the quotient and with a degenerate inner product on the full space (Proposition~\ref{prop:quot}), as for the ${\rm O}(N)$ surface defect at $N=1$, and for $p\leq2$ in rational families Proposition~\ref{prop:cont} applies at every value of the parameter away from the poles.

\paragraph{Relevant coordinates.} Theorem~\ref{thm:several} treats several relevant coordinates. For pairwise different dimensions it has no condition beyond those for one coordinate, while for coordinates of equal dimension it needs the self-adjointness \eqref{eq:SigmaB} of the anomalous dimension matrix of each block up to terms with $\hb$. This condition holds at first order and with an ${\rm O}(K)$ symmetry, it does not follow from the Killing identity alone (Proposition~\ref{prop:equal}), and for simple zeros it is implied by the self-adjointness of the stability matrix of the block with respect to $G$ on every branch of zeros, which we do not derive in general. With half-integer relevant coordinates a resonance can occur at a dimension which is not exceptional, and we do not treat this case.

\paragraph{Vertices with derivatives.} Proposition~\ref{prop:C} treats defect vertices which are monomials in the restricted fields. The relevant and marginal vertices with derivatives are single restricted fields with derivatives, and those with tangential derivatives reduce to monomial vertices with derivative sources (Lemma~\ref{lem:derivcount}). The remaining ones are the normal Laplacians, marginal at $p=3$ in $\phi^4$ theory and in the Yukawa bulk, at $p=4$ in the cubic theory, and for every $p\geq3$ in the free bulk at $d_c=2p-2$. By Proposition~\ref{prop:normal} the bulk equation of motion reduces them, graph by graph, to a shift of the monomial couplings, in the Yukawa bulk also of the bilinear couplings, and to a shift of the relevant source of the restricted field by terms with derivatives of the coupling, the curvature and the bulk mass source, at vanishing bare gauge field of the rotations of the scalar fields. We therefore do not count their sources among the coordinates of the gradient formula. In the free bulk only the shift of the relevant source remains, and for $p=6$, where the normal Laplacian at $d_c=10$ is the only marginal vertex, Corollary~\ref{cor:normal10} gives the curvature counterterms of this defect and shows that the inner product vanishes in the directions of $h_L$. Where it does not vanish, which Hypothesis~\ref{hyp:defect}(a) includes for several scalar fields, the covariant reduction is not proved, and there it is part of the hypothesis. Section~\ref{sec:defectclass} states which defects built from the bulk fields the theorems cover. Vertices with a free normal index are excluded by the continuation in $q$.

\paragraph{Identity sector and fixed-point values.} The classification of Proposition~\ref{prop:euler} is done for $p=2,4,6$. For $p\geq8$ we expect that the reduction to the defect metric and the normal scalars and the separation by degree go through, and the remaining steps would be a finite rank computation and the homogeneous scheme for even sources of dimension four. For $p=4$ and $d_c=6$ Theorem~\ref{thm:curv4} gives the curvature counterterms of the defect through a computer-assisted classification of classical cocycles in frozen sectors, and Lemma~\ref{lem:source4} gives the homogeneity of the bulk relevant sources under conditions on the bulk bare sources and a condition on the bulk zero which holds at all real zeros and at the Lee--Yang zero. For $p=6$ the setting has only the free bulk, where the bulk relevant sources are homogeneous by the vanishing part of Hypothesis~\ref{hyp:bulk}(a), and Theorem~\ref{thm:curv6} gives the curvature counterterms of its three defects through Lemma~\ref{lem:slice}, which reduces the sectors with couplings only to the conformally flat metric in six dimensions, and Corollary~\ref{cor:normal10} those of the normal-Laplacian defect at $d_c=10$.

\paragraph{Continuation for $p\geq3$.} For $p\geq3$ the scheme of Theorem~\ref{thm:flat} redefines the even sources, and we do not show that these constructions stay inside an $N$-independent family, so that we do not state Proposition~\ref{prop:cont} there.

\paragraph{Joint space.} The theorems concern the defect couplings at a zero of the bulk. For regular joint gradient formulas the mixed block of the inner product vanishes at order zero between couplings of different weights, and under conditions on the one-loop terms the defect block vanishes at order zero on the directions fed by the bulk couplings (Lemma~\ref{lem:jzero}). Formulas with poles in $\vep$ are not covered by this statement. No joint formula is nondegenerate at leading nonzero order for the matrix surface, by the resonance of Lemma~\ref{lem:jres}, which at small fixed $\vep$, where the series converge, also excludes inner products with poles in $\vep$ which are definite at the zero, while for the singlet surface a joint formula exists to all orders and implies no relation among the coefficients. The monotone of Theorem~\ref{thm:jmono} is a formal series whose convergence we have not shown, and the construction needs nondegenerate zeros of the leading-order bulk flow, while the zeros of the defect flow can be degenerate. We have not identified the joint potentials and monotones with data on the sphere.

\paragraph{Boundaries and interfaces.} Interfaces between different bulk theories and sources which are not even in the normal coordinate are not treated. For the transmission couplings $\phi_i\pr_n\phi_j|$ of weight zero, Theorem~\ref{thm:codimzero} assumes Hypothesis~\ref{c:residues}, which Theorem~\ref{thm:codim} does not need. The exclusion of the line in Proposition~\ref{prop:Aline} does not carry over to their integrals, and Lemma~\ref{lem:zerochain} shows instead that the residues on the hyperplanes through the line vanish. For the cubic bulk they make $\pr_n\phi|$ an even relevant source, which the theorem includes. The restricted fermion bilinears have the weight zero with fixed codimension, and we do not treat boundaries and interfaces of bulks with fermions.

\paragraph{Fermion fields on the defect.} A defect vertex with fermion fields and fermion number zero contains at least a bilinear, whose free dimension is $d_c-1$, so that it is irrelevant for $p<d_c-1$. The sources of operators with an odd number of fermion fields anticommute and stay zero. In the bulks of section~\ref{sec:fermions} a defect vertex with fermion fields and without derivatives is marginal in three cases only, and we have a theorem for each of them. These are the bilinears at $p=3$ in the Yukawa bulk (Theorem~\ref{thm:fermp3}), the vertices $\bar\psi M\psi\phi^{m-2}|$ on surfaces in the bulks below four dimensions (Theorem~\ref{thm:fermbelow}) and the bilinears on lines in the four-fermion bulks (Proposition~\ref{prop:fermtwo}). In these cases fermion lines end at points of the defect, and we treat the integrals in Lemma~\ref{lem:fermregion} for $p=3$, in Proposition~\ref{prop:twoexp} for $p=2$ and in appendix~\ref{app:fermlines} for the lines. Each statement says which bilinears with gamma matrices it sets to zero, and the following two paragraphs list the open points of the first and of the third case. In all other cases the marginal defect vertices are monomials in the restricted scalar fields. No fermion propagator then ends at a point of the defect, so that every fermion line of a graph joins two bulk points and all lines which end at defect points are scalar lines, as for the scalar bulks (Proposition~\ref{prop:fermC}).

\paragraph{Fermions at $p=3$.} Theorem~\ref{thm:fermp3} treats the restricted bilinears $\bar\psi M\psi|$ and $\bar\psi\,{\rm i}\gamma_5M_5\psi|$ together with the cubic couplings, and Corollary~\ref{cor:fermodd} adds the two bilinears with the volume element $\gamma_\parallel$ of the defect, the axial bilinear and the normal component of the vector current, which are odd under the reflection along the defect. In the coordinates with positive two-point functions, which are those of the unitary theory at $\vep=0$, the inner product at order zero is definite and the terms of the bare functional which are odd in these couplings are imaginary, while in the real form of their couplings every term of the bare functional is real and the inner product at order zero is indefinite. We have not determined whether the terms of the density with the Levi-Civita tensor vanish. The gradient formula of the theorem and of the corollary holds at all orders. As a check we computed the vector field of $h$, $M$ and $M_5$ at the orders of Propositions~\ref{prop:fermp3close} and~\ref{prop:fermp3M}, and the terms of that of $u_T$ and $u_V$ linear in these couplings at degree at most two in the bulk couplings. At these orders the one-form of the inner product of order zero and the vector field is closed, as the formula requires. The check does not reach the terms of higher order, such as the two-loop terms of the flow of $M$ and the terms of degree five which the symmetries of Corollary~\ref{cor:fermodd} allow between $(u_T,u_V)$ and $(h,M,M_5)$. For several scalar fields the theorem contains the reduction of the normal Laplacian at nonzero bare gauge field as an assumption.

\paragraph{Fermions near two dimensions.} For the bulks with four-fermion couplings near two dimensions of~\cite[sec.~8.6 and app.~O]{Reehorst:sphere} the bilinear $\bar\psi M\psi|$ is marginal on a line. In a bulk of fermions alone every marginal operator on a line is a fermion bilinear, so that these bulks have no defect with scalar vertices. Proposition~\ref{prop:fermtwo} gives the gradient formula under part (a) of Hypothesis~\ref{hyp:defect} and Hypothesis~\ref{hyp:bulk} for these bulks with the bare couplings of minimal subtraction. In this form the hypotheses contain the pole equations of minimal subtraction in the evanescent directions, and at a zero invariant under ${\rm U}(N_f)$ the proposition uses part (a) of Hypothesis~\ref{hyp:bulk} only on the invariant couplings. The defect statements of Proposition~\ref{prop:fermtwo} use neither the inner product of the bulk nor the projection onto the physical couplings which we describe next.

We do not treat the gradient formula of these bulks on their physical couplings. The term of order zero of its inner product is degenerate on the evanescent couplings~\cite[sec.~8.6]{Reehorst:sphere}, and at $\vep=0$ a definite inner product on the physical couplings needs a locality statement for the insertions of the evanescent operators. For constant couplings the locality statement is the projection formula for the evanescent operators of~\cite{Bondi:1989nq}.

For spinors with more than two components the forthcoming work~\cite{Reehorst:finite} proves this locality at $\vep=0$, also at a nonzero gauge field, and for couplings invariant under ${\rm U}(N_f)$ the projection of the evanescent directions onto the physical couplings. From it a forthcoming version of~\cite{Reehorst:sphere} derives the gradient formula of the bulk on the physical invariant couplings, with an inner product whose term of order zero is definite. For couplings which are not invariant the forthcoming work removes the term with the gauge field from the projection by a finite change of the bare gauge field. The gradient formula on these couplings needs in addition a condition on the products of evanescent couplings, under which the bulk vector field is regular, and a derivation at a nonzero coefficient of the gauge field in the Weyl variation, and it remains open.

For spinors with two components the statements on the invariant couplings hold, with a complement of the couplings whose operators vanish in two dimensions in place of the physical couplings, while those on couplings which are not invariant and with a gauge field remain open.

On the invariant couplings, for ${\rm tr}\,1\,N_f\notin\{2,6\}$, a forthcoming version of~\cite{Reehorst:sphere} shows, given the statements of the forthcoming work~\cite{Reehorst:finite} on the counterterms, that the bulk vector field has a zero which is a formal power series in $\vep$ without constant term, with the Gross--Neveu coupling as its leading term, and that at the lowest order in $\vep$ its linearisation at this zero is diagonalisable with real eigenvalues. For ${\rm tr}\,1\,N_f=2$ the one-loop term of the vector field vanishes on the Gross--Neveu coupling, so that there is no zero with this leading term. For ${\rm tr}\,1\,N_f=6$ the same work finds that the linearisation at lowest order has a vanishing eigenvalue on the evanescent couplings, and the existence of such a zero remains open.

At $\vep\neq0$ the free two-point functions are nondegenerate on the invariant couplings, including the evanescent ones, so that the first variation of the functional along every direction which does not vanish at zero coupling is non-local and there is no projection onto the physical couplings, as a forthcoming version of~\cite{Reehorst:sphere} shows. The inner product of the gradient formula on the invariant couplings is then not definite, in the sense of section~\ref{sec:defect}, at zero coupling and at this zero, and the existence at $\vep\neq0$ of a gradient formula with a definite inner product remains open.

The zero above is a zero of the vector field on all couplings, and its components along the evanescent couplings are fixed order by order in $\vep$ together with the Gross--Neveu coupling. The treatment in the literature is different. In~\cite{Gracey:2016mio} the beta function is that of the Gross--Neveu coupling alone. The evanescent operators, which minimal subtraction generates from three loops on, are projected onto the physical operators in two dimensions, and the evanescent couplings are set to zero after renormalisation. The flow does not preserve this value. At vanishing evanescent couplings the beta function of the first of them is a nonzero multiple of the fourth power of the Gross--Neveu coupling~\cite[eq.~(4.3)]{Gracey:2016mio}, so that the Gross--Neveu coupling generates it again. Hence the zero of the beta function of the Gross--Neveu coupling alone near two dimensions is not a zero of the flow of all couplings. The zeros of the beta functions of all couplings are not analysed there.

\paragraph{Chiral couplings.} Yukawa couplings with $\gamma_5$ are outside the class of~\cite{Reehorst:sphere}, whose traces at non-integer $d$ contain no $\gamma_5$.

\paragraph{Gauge theories.} Our bulks contain no dynamical gauge fields, the background gauge field of the field rotations being a source. With dynamical gauge fields the restricted field strengths give relevant form sources on the defect, of which those with odd $y-\ell$ stay zero by Proposition~\ref{prop:tensors}(i), and we do not treat the others. We expect that the properties which the proof uses hold for gauge theories as well, as~\cite{Reehorst:sphere} expects for the bulk, where it constructs the functional of free gauge fields~\cite[app.~N]{Reehorst:sphere}. The main obstruction is on the side of the bulk, since for interacting gauge fields the functional on the sphere at non-integer dimension is not constructed~\cite[sec.~8.4]{Reehorst:sphere}.

Given such a functional, we expect that the argument extends to lines of Wilson type with few changes, since gauge fixing and ghosts would enter only through the bulk, and the path ordering is compatible with the Ward identity on the circle, whose conformal maps preserve the cyclic order. The charge or representation of a Wilson line is a label and not a coupling, since a local charge is not gauge invariant.

Defects defined by singular boundary conditions, such as 't~Hooft lines, the surface defects of Gukov and Witten and monodromy defects, have no local vertex and are outside the method. A bulk whose beta function vanishes identically at $\vep=0$, such as $\mathcal N=4$ super Yang--Mills theory, is conformal there for every value of its coupling. For $\vep\neq0$ the vector field of minimal subtraction of its coupling is the classical term alone, which is linear in the coupling with a coefficient of order $\vep$, and the only zero of the form of Hypothesis~\ref{hyp:bulk}(b) is the free theory. For its defects at nonzero bulk coupling one would have to show that the terms of the Ward identity with the bulk vector field, which is of order $\vep$ (section~\ref{sec:bulkfixed}), vanish in the limit $\vep\to0$ at fixed bulk coupling.

Path-ordered lines in a scalar bulk, such as spin impurities, appear tractable under additional hypotheses on the ordered integrals, and we leave them to future work. We also leave gauge theories, in the bulk and with defects, to future work.

\paragraph{Other cases.} We do not treat nonzero values of the odd and the non-integer sources, that is of the relevant sources whose dimension at $\vep=0$ is odd or not an integer. At zero these sources stay zero under the Weyl variation by Lemma~\ref{lem:parity}(ii), and the theorems set them to zero. At nonzero values a product of two of them can have even dimension, so that it can enter the Weyl variation of the couplings and of the even sources, and Lemma~\ref{lem:parity} does not classify such terms. Appendix~\ref{sec:coordinates} treats a constant relevant source of any dimension as a coordinate, under Condition~\ref{hyp:J}, which assumes the Killing identity at nonzero values of this source and Properties~\ref{c:cov} to~\ref{c:fin} with it as a source. Bulks outside the class of~\cite{Reehorst:sphere}, such as higher-derivative scalars, whose free defect theory enters through the conditions of section~\ref{sec:nonunitaryfree}, bulks with a nonlocal kinetic term, and scalar bulks with $d_c=2$ such as sigma models, need at least the analogue of Proposition~\ref{prop:C}, which we have not shown, and the analogue of Hypothesis~\ref{hyp:bulk}. Beyond the term of order zero of $G'$ the theorems say nothing on the sign of the inner product, and without unitarity at $\vep=0$ this term itself can be indefinite. At $\vep\neq0$ no theory of this paper is unitary~\cite{Hogervorst:2015akt}, and all statements on signs concern formal power series. The sign of $\varsigma_p\Pi'$ along the flow is known only at leading order near the free defect (Proposition~\ref{prop:ngsign}).

\subsection{Defects with a preferred direction}
\label{sec:prefdir}

A constant coupling of a tangential vector operator gives the defect a preferred direction. Such couplings are marginal for the restricted currents $\phi_{[i}\hat\nabla_a\phi_{j]}|$ at $q_c=1$ and for the vectors $\phi_i\phi_j\hat\nabla_a\phi_k|$ at $(d_c,p)=(\tfrac{10}3,3)$ and $(\tfrac83,2)$ (section~\ref{sec:defectclass}). They stay zero when they vanish, so that our theorems hold for the defects without them, but they say nothing on defects on which they are switched on. Here we explain why the proof does not extend to them, and we show in an example that the statement of the main theorem does not hold for them (Proposition~\ref{prop:prefdir}). We then discuss inner products of another kind.

The reason is geometric. An infinitesimal conformal transformation acts at each point as a dilatation combined with a rotation. A constant scalar coupling on the plane is invariant under both, while a constant vector is turned by the special conformal transformations, whose rotation angle grows linearly along the plane. Our proof maps the plane to $S^p$, where the special conformal transformations become combinations of the transformations $\sigma=b\cdot X$ with the rotations of $S^p$. The Ward identity of the former becomes a statement on the derivatives of the free energy because every constant configuration of scalar couplings is invariant under the latter (Lemma~\ref{lem:rotinv}). For $p\geq2$ a vector coupling has no such configuration, since no nonzero one-form on $S^p$ is invariant under ${\rm SO}(p+1)$, the rotations which fix a point leaving no tangent vector at that point fixed. In the stereographic chart from a point $P$ of $S^p$, with $\Omega=2/(1+|x|^2)$, the image of a constant vector $v$ on the plane is the one-form $A=\Omega\,v_a\,dx^a$, whose components in the orthonormal frame $\Omega^{-1}\pr_a$ are the constants $v_a$. It is invariant under the translations and the dilatation of the chart, apart from its Weyl variation, while a rotation of $S^p$ maps it to the image of a rotated vector from another point. In the Ward identity this rotation of the frame leaves a term which is not an inner product contracted with the vector field. In flat space, under a Weyl rescaling the spin connection of the defect changes by the derivatives of $\sigma$, so that the Weyl variation acts on the derivatives of a vector coupling also through a local rotation of the frame.

We write $g^I=(h^a,v^i)$ for the scalar couplings and the frame components of the vector couplings, $C$ for the configuration with constant $h$ and the one-form $A$ above, and $\cW_F(g)$ for the value of $F_D$ at $C$. We write $K_{IJ}(x,y)$ for the second variation of $F_D$ at $C$, and we set $Q_{IJ}=\int\!\!\int X(x)\cdot X(y)\,K_{IJ}(x,y)$. We define $G$ by~\eqref{eq:PiG} with the symmetric matrix $Q/V_p$ in place of $\Lambda$. At $v=0$ the configuration $C$ is invariant under ${\rm SO}(p+1)$ and $Q=V_p\Lambda$, so that this is the inner product of the scalar couplings.

Our example is the following. Let the bulk consist of two or more free scalar fields $\phi_i$ in $d=4-\vep$, and let $p=3$, with the defect action
\begin{equation*}
\int d^3x\,\Big(\tfrac16h_{ijk}\,\phi_i\phi_j\phi_k+v^a_{ij}\,\phi_i\hat\nabla_a\phi_j\Big)\Big| \, ,
\end{equation*}
where $h$ is symmetric and $v^a$ antisymmetric in the field indices. At $v=0$ this is the cubic defect at $p=3$ in the free bulk. In minimal subtraction we find at one loop\footnote{We computed $C_T$ and $C_V$ with a momentum cutoff and with the dimensionally continued propagator, and $C_T$ also in position space.}
\begin{equation*}
\hb_h=-\tfrac32\vep\,h-C_T\,\mathsf T(h)+\dots \, , \qquad \hb_v^a=-\vep\,v^a+C_V\,H(h)\,v^a+\dots \, ,
\end{equation*}
with $\mathsf T_{ijk}=h_{ilm}h_{jmn}h_{knl}$, $(H(h)v)_{kl}=h_{kmn}h_{lnr}v_{rm}$, $C_T=1/(16\pi^2)$ and $C_V=1/(48\pi^2)$. The symmetry $\phi\to-\phi$ maps $h$ to $-h$ and leaves $v$ invariant, and the reflection $x\to-x$ along the defect maps $v$ to $-v$, so that $\hb_h$ is odd in $h$, and $\hb_v$ is even in $h$ and odd in $v$. A graph with at most one cubic vertex and the external legs of a coupling is a tree, whose integral has no pole at $\vep=0$, since the restricted propagator is locally integrable on the plane and the derivatives act on it as derivatives of distributions. Hence at order zero in $\vep$ the component $\hb_h$ has no term of degree below three in $h$, the component $\hb_v$ vanishes at $h=0$, and its term of degree two in $h$ is $C_VH(h)v+O(v^3)$.

\begin{proposition}[Vector couplings]
\label{prop:prefdir}
In this example the following holds. (i) If $\pr\Pi'=G'\hb$ with a regular function $\Pi'$ and a regular matrix $G'$, symmetric or not, then the term of order zero of the block $G'_{vv}$ of $G'$ on the current couplings vanishes at $h=v=0$. (ii) The block $G_{vv}$ of the matrix $G$ defined above is given at $h=v=0$ by the free two-point function of the currents, and its term of order zero is $\tfrac13\varpi_3c_J(0)\neq0$, where $c_J(0)$ is the positive definite matrix of this two-point function. (iii) No regular gradient formula of the example has an inner product which equals $G$ at the trivial defect $h=v=0$, as the inner product of Theorem~\ref{thm:main} does for scalar couplings.
\end{proposition}

\begin{proof}
(i) We set $\vep=0$, where $\alpha=G'\hb$ is a closed one-form, and we expand in the degree in $h$. By the properties of $\hb$ above, the component $\alpha_h$ has no term of degree below two in $h$, and the term of degree two of $\alpha_v$ is $G'_{vv}(0,v)\,\hb_v^{(2)}(h,v)$, where $G'_{vv}(0,v)$ is the block at $h=0$ and $\hb_v^{(2)}$ the term of $\hb_v$ of degree two in $h$. The term of degree one in $h$ of $\pr_h\alpha_v-\pr_v\alpha_h=0$ is therefore $\pr_h\big(G'_{vv}(0,v)\,\hb_v^{(2)}(h,v)\big)=0$, and since the bracket is homogeneous of degree two in $h$, it vanishes. At first order in $v$ this gives $G'_{vv}(0,0)\,H(h)v=0$ for all $h$ and $v$. The span of the matrices $H(h)w$ with antisymmetric $w$ is invariant under the orthogonal rotations of the fields, which act irreducibly on the antisymmetric matrices, and it is not zero, since for two fields $H(h)$ multiplies the antisymmetric matrix by $h_{112}^2+h_{122}^2-h_{111}h_{122}-h_{112}h_{222}$. Hence the vectors $H(h)v$ span the space of the current couplings, and $G'_{vv}(0,0)=0$ at $\vep=0$. The argument uses only the terms of order zero in $\vep$, so that it holds also at a bulk zero of order $\vep$ in the $\phi^4$ bulk. (ii) At $h=v=0$ the configuration $C$ is the trivial defect, and the second variations of $F_D$ in the current directions are integrals of the free two-point function of the currents, which in the frame $\Omega^{-1}\pr_a$ is $c_J\,I_{ab}(x-y)\,\varrho^{-2\Dh}$, with $\Dh=p-\vep$, a matrix $c_J$ on the current couplings which is positive definite at $\vep=0$ and $I_{ab}(x)=\delta_{ab}-2x_ax_b/|x|^2$, by the conformal covariance of the free defect. The other factors of the integrands of $\pr_v\pr_v\cW_F$ and $Q_{vv}$ are invariant under the rotations of the chart about $P$, which act on $I_{ab}$ by conjugation, so that both are $\delta_{ab}/p$ times their traces, and ${\rm tr}\,I=p-2$. The current block of $G$ at $h=v=0$ is therefore $(p-2)/p$ times the expression of Proposition~\ref{prop:low} with $k=1$ and $c_J$ in place of $c_{ab}$, and its term of order zero is $\tfrac13\varpi_3c_J(0)\neq0$ for $p=3$. (iii) This follows from (i) and (ii).
\end{proof}

For $p=2$ the trace of $I$ vanishes, so that the argument for part (ii) does not apply there.

The extra terms of the main theorem are absorbed into the potential and the inner product by terms which vanish at the zeros of $\hb$ (Proposition~\ref{prop:generic}), so that the inner product at the zero $h=v=0$ remains that of the sphere. By Proposition~\ref{prop:prefdir} such an absorption cannot give a gradient formula in the example. The question is therefore whether $\hb$ has a gradient formula with another inner product, and in particular with a definite one. In the example the term of order zero of every regular $G'$ vanishes at $h=v=0$ on the current couplings, as shown above, so that no such $G'$ is definite at order zero. For a symmetric $G'$ also the mixed block vanishes at $h=v=0$, at every order in $\vep$ and for any number of fields. Indeed, the terms of $\hb$ linear in the couplings are $-\tfrac32\vep\,h$ and $-\vep\,v$, so that the closedness of $G'\hb$ at first order in the couplings gives $G'_{hv}=\tfrac32\,G_{vh}^{\prime\,\rm T}$ at $h=v=0$, and with the symmetry $G_{vh}^{\prime\,\rm T}=G'_{hv}$ we obtain $G'_{hv}(0,0)=0$. The term of order zero of a symmetric $G'$ at $h=v=0$ therefore has the current couplings in its kernel. For two fields, on the cubic couplings the equations of the closedness of $G'\hb$ into which terms of $\hb$ of two or more loops do not enter leave the multiples of $h\cdot h'=h_{ijk}h'_{ijk}$.\footnote{We solved these equations, of degree at most five in the couplings, exactly modulo a prime at $\vep=0$ and also with the orders in $\vep$ linked by the linear terms of $\hb$, with the one-loop terms of degree five, which we computed.} This does not exclude a gradient formula whose inner product is definite in the sense of section~\ref{sec:defect} and has a degenerate term of order zero. For two fields we found inner products on the cubic couplings and one current direction, which at $h=v=0$ start at the order $\vep$ on the cubic couplings and $\vep^2$ on the current. The rotations of the plane extend them to all couplings, with the current block proportional to the identity. For three fields we found inner products on the invariant subspace of the couplings $h_{333}$, $h_{113}$, $h_{223}$ and one current direction, which start at the orders $\vep^2$ and $\vep^3$. All of them are definite at every point $\vep^{1/2}x+\dots$ with real $x$. This set contains the trivial defect and the zeros of $\hb$ of the order $\vep^{1/2}$ but not the points of lower order, where we have not excluded further zeros on the couplings at which the one-loop term of third degree of $\hb$ vanishes. For generic values of the terms of $\hb$ which we did not compute, the leading terms of these inner products, which decide the definiteness, extend to solutions of the equations of the gradient formula through those which contain the terms of five loops.\footnote{We computed the two-loop terms of $\hb$ of degree at most one in $v$ and gave all other terms of two to five loops random values. The equations of the highest orders are solved in exact arithmetic modulo a large prime (appendix~\ref{app:checks}). For three fields the inner products are constructed with $\pi^2$ in the two-loop terms replaced by $12337/1250$, and their leading terms extend in the same way with other values in the place of $\pi^2$.} Whether such an inner product exists to all orders, and whether it follows from a functional on the sphere, remains open. For defects with a preferred direction the gradient formula is therefore neither established nor excluded.

\section{Conclusions}
\label{sec:conclusions}

We applied the Ward identity of the conformal Killing vectors which preserve a great sphere $S^p\subset S^d$ to the renormalised functional of a planar defect for odd $p$, and for even $p$ to its response to a constant rescaling of the metric. In both cases the Ward identity of the functional has no anomaly, since the functional is written through the bare sources without the counterterms of the identity sector. For the two reflection-odd bilinears of section~\ref{sec:fermp3} it differs from the renormalised functional by counterterms whose integral does not depend on the metric. We derived a gradient formula $\pr_a\bar\Pi=\bar G_{ab}\hb^b$ for the vector field $\hb$ of the defect couplings at a fixed point of the bulk, with a regular potential $\bar\Pi$ and a regular symmetric inner product $\bar G$. The main theorem derives it from three properties of this functional, its covariance, the regularity of its Weyl variation and its finiteness on the sphere, and we derived these properties from the two hypotheses of section~\ref{sec:hypotheses}, on finiteness in flat space with the defect and on the bulk. The term of order zero of $\bar G$ is a positive constant $|\varpi_p|$ times the free two-point matrix of the marginal operators, which is positive definite for the defects of our class.

Under the two hypotheses the formula holds for every planar or spherical defect of integer dimension $p<d_c$ whose couplings multiply monomials in the restricted bulk fields, at every perturbative fixed point of a theory of scalar fields in $d=d_c-\vep$ dimensions. The bulk interaction is any polynomial in the fields without derivatives, marginal at the critical dimension $d_c>2$, or absent. For $p\leq6$ the defects of this kind are all the defects with a local action built from the bulk fields which preserve the rotations along the defect and around it, since the other vertices with these symmetries reduce to monomials, which for several bulk fields is part of the hypothesis on the defect (section~\ref{sec:defectclass}). The exceptions are defects with a constant coupling of a tangential vector, which have a preferred direction, defects which break the rotations around the defect, defects with fields of their own and defects with extrinsic curvature. The formula describes the flows on which the relevant sources of odd and of non-integer dimension vanish, and these sources are not generated by the couplings. For all these theories we proved the properties of the free defect theory which the derivation requires.

The formula extends to bulks with Dirac fermions. Under the two hypotheses in their form for these bulks, it holds for defects of every dimension $p<d_c$ at the fixed points of every bulk of scalar fields and Dirac fermions whose interaction is marginal and contains neither derivatives nor $\gamma_5$ (with scalar fields only above two dimensions). These are the bulks with Yukawa couplings in $d=4-\vep$, their analogues below four dimensions, in which several scalar fields meet at the Yukawa vertex, and the bulks of fermions alone with four-fermion couplings near two dimensions. The defect couplings are those of the scalar bulks together with vertices with a restricted fermion bilinear where these are marginal, which happens for defects of dimension three in the Yukawa bulks, for surfaces below four dimensions and for lines in the four-fermion bulks. For the Gross--Neveu--Yukawa line the value of the potential at the fixed point reproduces the defect entropy at leading order. For defects of dimension three in the Yukawa bulks the cubic couplings generate the bilinears, for instance at the Gross--Neveu--Yukawa zeros, and the formula includes the scalar and the pseudoscalar bilinear. With the two bilinears with the volume element of the defect, which are odd under the reflection along the defect, it holds under the same hypotheses for the enlarged vertex set, with a density which can contain the Levi-Civita tensor of the defect. The inner product $\bar G$ at order zero is then positive definite in the coordinates with positive two-point functions, those of the unitary theory at $\vep=0$, and indefinite in the coordinates in which the bare functional is real. On surfaces below four dimensions the proof continues the integrals in two independent exponents, one for the fermion propagators and one for the scalar propagators. For the four-fermion bulks the hypotheses are those for these bulks with the bare couplings of minimal subtraction.

The Killing identity with relevant defect sources differs from the gradient formula by a one-form built from the flows of the relevant sources, and we showed that a gradient formula with a regular symmetric inner product holds whenever this one-form is $\pr_a\Xi+T_{ab}\hb^b$ with a regular function $\Xi$ and a regular symmetric tensor $T$ which vanish at the zeros of $\hb$. The derivative terms of the relevant sources are controlled by the numbers $p-y$ and $y$, which do not vanish for $y<p$, so that a regular redefinition removes them, while the constant-$\sigma$ terms are controlled by eigenvalues of order $\vep$, and the Weyl consistency conditions make them quadratic in the vector field. The regularity which the argument needs we derived for a choice of the curvature terms of the bare sources, from the triviality of the local Weyl cohomology of the conformally flat backgrounds for cocycles which vanish in flat space, and from it the finiteness on $S^p$ inside $S^d$. Tables~\ref{tab:status} and~\ref{tab:status2} list which of the hypotheses we proved here and which the forthcoming work~\cite{Reehorst:finite} proves.

At a fixed point of the defect the potential $\bar\Pi$ is $(p/V_p)\sin(\tfrac{\pi p}2)$ times the logarithm of the defect expectation value for odd $p$, including the fixed point of the line $h_i\phi_i$, which does not vanish with $\vep$, and $b/(6\pi)$ for surfaces. For defects of dimension four in six bulk dimensions we constructed the curvature counterterms with a computer-assisted classification of classical cocycles in frozen sectors, and we found the potential $6a/\pi^2$. In the theory of cubic scalars this needs conditions on the bulk bare sources (section~\ref{sec:eulerfixed}) and an invertible coefficient of $\vep$ of $\tfrac12\vep+\gamma_\phi$ at the bulk zero, that is a dimension of $\phi$ other than $d-4$ at leading order, which holds at all real zeros and at the Lee--Yang zero.

For positive free two-point functions the gradient formula has two consequences for the flow. First, the derivative of the potential along the flow is $\hb\bar G\hb$, which is positive wherever $\hb$ does not vanish, so that $\bar\Pi$ decreases towards the infrared to all orders, for every $p$ (Proposition~\ref{prop:ngsign}). Where we identified them, its values at the fixed points are positive multiples of the defect free energy $\tilde D=\sin(\tfrac{\pi p}2)\log\vev{D}$ for odd $p$, which for lines is the defect entropy, and of the Euler coefficients of the defect anomaly for $p=2,4,6$. The direction of the decrease is therefore that of the inequalities which~\cite{Cuomo:2021rkm,Jensen:2015swa,Wang:2021mdq,Kobayashi:2018lil} prove or conjecture for unitary theories in integer dimension. Our statement is restricted to leading order in perturbation theory. It applies to every $p$ and to non-integer bulk dimensions. Second, at a fixed point of the defect the Hessian of the potential is the inner product times the stability matrix, so that the stability matrix is self-adjoint with respect to the inner product. At a real fixed point, with a real zero of the bulk and a real inner product, its eigenvalues are therefore real to all orders, and so are the scaling dimensions of the operators of the defect couplings.

In the examples with several couplings the gradient formula implies relations among the coefficients of $\hb$, which we found with computer assistance. The 14 relations which we tested with coefficients computed in minimal subtraction and identified with rational numbers, at $p=3,4$ for an assumed form of the inner product, all hold, and they give six independent consistency checks of the theorems together with their hypotheses, with nonzero terms, five of which are not the ratio which a constant inner product requires for the openings of one vacuum graph.

For boundaries and interfaces we used the regularisation with fixed codimension, in which the terms with the normal vector do not occur on sources even in the normal coordinate. We proved the meromorphy of the integrals and the properties of the free defect theory at codimension one, and we obtained the gradient formula under the hypotheses of the main theorem in their form at codimension one. For the cubic interface and the cubic Neumann boundary minimal subtraction generates a derivative vertex, which a condition on the poles of the integrals reduces to monomial vertices, and under the premises of the theorem the cubic Neumann boundary has the free energy $\vep^2/288$ at leading order. At a boundary of the sextic bulk with Neumann fields the bulk can generate the boundary coupling, also with several fields and an involution of both signs, and with the boundary at the renormalised coupling $h=0$ as the reference the formula holds under the same premises and gives the difference $\sqrt{10}\,\vep^{3/2}/(600\pi)$ of the potential between the two boundary fixed points. The transmission couplings of weight zero are the restricted normal components of currents which the trivial interface breaks, and the formula extends to them for $d_c=3,4,6$ under a hypothesis of holomorphy of the flat integrals near the line, which we carry to the sphere. For an interface of $\phi^4$ theory with one bulk field, one interface field, the couplings $\hat\phi^6$ and $\hat\phi^2\phi^2$ and the three relevant directions $\hat\phi^2$, $\hat\phi^4$ and $\phi^2|$ tuned to zero, the gradient formula rests on the bare form and the finiteness of the flat functional, with the analytic lemmas needed only for the leading poles. There the rescaling of the interface field enters the bare marginal couplings as well as the bare source, and it keeps their form. Its free energy at leading order agrees with the formula of~\cite{Fei:2015oha}, an agreement equivalent to one identity, which tests the normalisation of the inner product of order zero together with the identification of the potential.

The derivation does not assume unitarity. It uses the free two-point functions and the free dimensions at the critical dimension, which we obtained from the free propagator, so that the gradient formula holds at fixed points with complex couplings, in bulks with a non-integer critical dimension and, for lines and surfaces, in the ${\rm O}(N)$ model at non-integer $N$, where the inner product at order zero can be indefinite and the one-loop flow has real zeros with complex scaling dimensions.

A defect of a free bulk with monomial vertices is a long-range model on the defect, with a fractional power of the Laplacian as kinetic term. For these models the formula is a gradient formula for the beta function of minimal subtraction itself, since a free bulk gives no rotation, and for odd $p$ and for $p=2$ the value of the potential at a fixed point is given by the partition function of the model on the sphere. The hypothesis on the bulk holds for these models, and for the quartic models in one, two and three dimensions the forthcoming work~\cite{Reehorst:finite} proves the hypothesis on finiteness with the defect.

Away from a zero of the bulk the bulk couplings run, and we considered the joint space of bulk and defect couplings. Under conditions on the one-loop terms the defect block of every regular joint inner product vanishes at order zero, and it is degenerate to all orders at joint zeros at which the linearised flows of a bulk and of a defect coupling have the same eigenvalue and the two couplings mix, as for the matrix surface. A monotone of the joint flow, a function which decreases along it, nevertheless exists, as a formal series, when the bulk and defect gradient formulas have inner products definite at leading order and the zeros of the leading-order bulk flow are nondegenerate, with no condition on the zeros of the defect flow. It is the bulk potential plus a suppressed defect potential. The beta function of minimal subtraction, which does not contain the constant field rotation that $\hb$ contains, has no gradient formula with an inner product definite at order zero when the rotation is nonzero on a block on which the linear term of $\hb$ is a multiple of the identity.

Several questions remain open. Some of them lie inside the results which we state. All results rest on the two hypotheses. Tables~\ref{tab:status} and~\ref{tab:status2} list the cases in which they are proved, in this paper or in the forthcoming work~\cite{Reehorst:finite}, and those in which they remain open. For the cubic interface and the cubic Neumann boundary it is open whether the flow for which we prove the gradient formula is the flow of minimal subtraction as it is usually performed. Our theorem concerns the functional with monomial vertices, while that minimal subtraction generates in addition a derivative vertex. At one loop this vertex does not enter the flow. Beyond one loop the identification of the two flows needs the reduction of this vertex to monomial vertices. We gave this reduction under a condition on the poles of the integrals, and the forthcoming work proves it for a subclass of graphs at the interface, at vanishing gauge field. The reduction is open for boundaries and for the other graphs, and with the couplings of weight zero it fails for some graphs.

For lines in the four-fermion bulks our result holds under the two hypotheses for these bulks with the bare couplings of minimal subtraction, at a zero of the flow of all couplings, evanescent ones included. For the bulks themselves a gradient formula with a definite inner product holds at $\vep=0$ on the physical invariant couplings, as a forthcoming version of~\cite{Reehorst:sphere} shows from statements of~\cite{Reehorst:finite} on the counterterms and on the insertions of the evanescent couplings, while at $\vep\neq0$ it is open.

Two further statements hold under conditions which we did not derive in general. With relevant sources used as coordinates, the gradient formula for several coordinates of equal dimension needs their anomalous dimension matrix to be self-adjoint. For even $p$ the identification of the potential at a fixed point with the Euler coefficient of the defect anomaly needs the curvature counterterms of the defect, which we did not construct for $p=4$ with $d_c\neq6$ and for $p\geq8$, and the classification of the Weyl-invariant integrals, which is not done for $p\geq8$.

Other cases the method does not reach as it stands. Constant couplings of tangential vectors give the defect a preferred direction, and our theorems do not extend to them. A constant vector on the plane has no image on the sphere which is invariant under the rotations, so that the rotations of the sphere rotate the direction (section~\ref{sec:prefdir}). In an example at $p=3$, with cubic couplings and the couplings of the restricted currents, we showed that no gradient formula has the inner product which the functional on the sphere defines at the trivial defect, so that a different construction of the inner product is required. For two fields, and for three fields on an invariant subspace, we found inner products whose term of order zero vanishes at the trivial defect and which satisfy the equations of the gradient formula to the orders which we examined. Whether these defects have a gradient formula with a definite inner product is open.

The method also does not reach the following cases. For an interface with fields of its own the gradient formula is open when there are several bulk or interface fields, since the covariance of the interface counterterms under the background gauge transformations is not established. A defect which carries a free field of its own whose source is an even relevant source, which happens for $p=6,10,\dots$, is not covered. Our argument for the even sources excludes operators with the dimension $\tfrac12(p-2)$ of a free field, and one would have to use the equation of motion of the field instead (section~\ref{sec:nottreated}). For free theories outside our class we did not derive the regularity of the Weyl variation of a relevant vector source, and with a degenerate free two-point matrix whose kernel does not decouple we do not know whether a gradient formula holds. Yukawa couplings with $\gamma_5$ are outside our class, since the traces of the fermion loops at non-integer dimension are defined without $\gamma_5$. Defects defined by singular boundary conditions, such as 't~Hooft lines, the surface defects of Gukov and Witten and monodromy defects, have no local vertex and are outside the method.

Several steps would complete the picture. The gradient formula gives a practical way to compute the values of the potential at the fixed points, and with them defect entropies and anomaly coefficients, at higher orders. The potential is the integral of the one-form $\bar G\hb$ from $h=0$. At leading order this needs only the free two-point functions and the one-loop vector field, and at the next order the first correction to the inner product together with the two-loop vector field. It would be interesting to obtain in this way the next order in $\vep$ of the defect entropy of lines, for instance of the line $h_i\phi_i$, and of the coefficient $b$ of surfaces.

It would also be interesting to extend the continuation in a parameter. For lines and surfaces we obtained the gradient formula at non-integer values of a parameter such as $N$ because every coefficient of the formula is a rational function of $N$, and an identity between rational functions which holds at infinitely many integers holds for every $N$. For $p\geq3$ the potential and the inner product contain in addition the terms of the relevant sources of dimension two, and we did not show that the coefficients of these terms are rational functions of $N$. The same continuation is needed for defects with disorder, or with measurements localised on them, which are described with replicas, that is with several copies of the bulk which are coupled to each other only on the defect. For every integer number of copies such a defect with monomial vertices belongs to our class. The limit of quenched disorder needs the continuation of the formula to zero copies, which Proposition~\ref{prop:cont} gives for lines and surfaces when the coefficients are rational functions of the parameter, a condition which we verified for the ${\rm O}(N)$ model only. Finally, it would be interesting to identify the potentials and the monotone of the joint flow of bulk and defect couplings with quantities on the sphere, as we did for the potential of the defect flow.

We expect the method to apply to gauge theories as well, where the main missing step is the functional of interacting gauge fields on the sphere at non-integer dimension. Given this functional we expect the argument to extend to lines of Wilson type with few changes, since the gauge fixing and the ghosts enter only through the bulk and the conformal maps of the circle preserve the path ordering. A bulk whose beta function vanishes identically in the critical dimension, such as $\mathcal N=4$ super Yang--Mills theory, has the free theory as the only zero of its vector field of minimal subtraction in $d=d_c-\vep$, so that its defects at nonzero coupling require the argument to be carried out in the limit $\vep\to0$ at fixed bulk coupling.

Further settings need new input. Path-ordered lines in a scalar bulk, such as spin impurities, appear tractable under additional hypotheses on the ordered integrals. For an interface between two different fixed points of the same bulk fields the hypothesis of finiteness would have to be formulated with bulk couplings which differ on the two sides. It would also be interesting to consider defects inside defects, such as a line on a boundary, and wedges. We leave these cases and gauge theories, in the bulk and with defects, to future work.

\appendix
\section{Integrals with defect points}
\label{app:defectmero}

In this appendix we prove Proposition~\ref{prop:C}. We follow~\cite[apps.~C to~E]{Reehorst:sphere} and write out the steps which the defect points change, and we use the notation of those appendices. Bulk points carry the indices $i$, defect points the indices $j$, and $a,b$ run over both. Let $n$ be the number of bulk points and $\hat n$ the number of defect points, and let $n_{\max}$ be the largest number of legs at a vertex, bulk or defect. In this appendix $a,b$ label points and not couplings. A pair of points carries $n_{ab}$ propagators, of which $r_{ab}\leq n_{ab}$ are marked, and the factor of the pair is $(s_{ab}^2)^{-\mathsf{z}_{ab}}$ with $\mathsf{z}_{ab}=\Dp n_{ab}+r_{ab}$. Marked lines come from the vertices of the current, which are bulk vertices, so that a marked line has a bulk point as its first point, while its second point may lie on the defect. The sources of the bulk points are smooth functions of $X_\parallel$ on the closed ball, and the sources of the defect points are smooth functions on $S^p$. We measure the latter by the suprema of their derivatives on $S^p$ up to a given order. A smooth function on $S^p$ is the restriction of a smooth function on $\mathbb{R}^{p+1}$ with compact support, for instance $\eta(X/|X|)\chi(|X|)$ with $\chi=1$ near $|X|=1$, so that \cite[Lemma~31]{Reehorst:sphere} on the approximation by polynomials and by $(1-P\cdot X)^\mathsf h$ times polynomials holds for them with the same proof.

\subsection{Meromorphy}

We place the bulk points in the triangular coordinates of \cite[eq.~(185)]{Reehorst:sphere}, $w_i=(X_{i\parallel},t_{i1},\ldots,t_{ii})$ on the half sphere of $\mathbb{R}^{p+1+i}$, and we regard a defect point $Y_j\in S^p\subset\mathbb{R}^{p+1}$ as a point $w$ without transverse components. Then $s_{ab}=|w_a-w_b|$ for all pairs, and \eqref{eq:gramD} reads
\begin{equation*}
\prod_i{\rm vol}_{q-i+1}\int\prod_id\varsigma(w_i)\,t_{ii}^{q-i}\int\prod_jd\mu_p(Y_j)\,F \, .
\end{equation*}

\begin{lemma}[Candidate lines of poles]
\label{lem:Acand}
The integral \eqref{eq:gramD} extends to a meromorphic function of $d$ and $\Dp$. Its poles lie on the lines
\begin{equation}
\sum_{\mathsf{B}:\,\hat n_\mathsf{B}=0}\Big[d\,(|\mathsf{B}|-1)-2\mathsf{z}(\mathsf{B})+\vartheta_\mathsf{B}(q+1-i_\mathsf{B})\Big]+\sum_{\mathsf{B}:\,\hat n_\mathsf{B}\geq1}\Big[b_\mathsf{B}\,d+(\hat n_\mathsf{B}-1)\,p-2\mathsf{z}(\mathsf{B})\Big]+\nu=0 \, ,
\label{eq:Acand}
\end{equation}
where the sums are over the sets $\mathsf{B}$ of a partition of all $n+\hat n$ points. Here $b_\mathsf{B}$ and $\hat n_\mathsf{B}$ are the numbers of bulk and defect points in $\mathsf{B}$, and $\mathsf{z}(\mathsf{B})$ is the sum of the exponents over the pairs in $\mathsf{B}$. Further $\vartheta_\mathsf{B}\in\{0,1\}$, $i_\mathsf{B}$ is the smallest index of $\mathsf{B}$, $\nu\geq0$ is an integer, and the partition into single points with all $\vartheta_\mathsf{B}=0$ is excluded. These lines form a locally finite set. The integral converges absolutely if ${\rm Re}\,q>n-1$ and the real part of the bracket of each set with at least two points is positive. With independent exponents of the lines the same holds, with meromorphy in $d$ and the exponents and with hyperplanes in place of lines, where $\mathsf z(\mathsf B)$ is the sum of the exponents of the lines within $\mathsf B$ and the coefficient of $d$ in each bracket is a non-negative integer.
\end{lemma}

\begin{proof}
We cover the domain by a finite number of open sets in which no point approaches a unit vector $P$ of the parallel directions, and we use a partition of unity and the stereographic projection from $P$ in each term, as in the proof of \cite[Prop.~24]{Reehorst:sphere}. A defect point is mapped to $y_j\in\mathbb{R}^p$, with $d\mu_p=\Omega_j^p\,d^py_j$, and a bulk point to $y_i\in\mathbb{R}^{p+i}$. Each term is then an integral of the form of \cite[eq.~(179)]{Reehorst:sphere} on the product of these spaces, with the linear forms $\tau_{ii}$ of the bulk points and the sums of squares $|y_a-y_b|^2$, and \cite[Lemma~27]{Reehorst:sphere} gives the continuation. We find the flats as the sets of coinciding points. For a set without defect points they are those of~\cite{Reehorst:sphere}. If a set $\mathsf{B}$ contains a defect point, its common point lies in $\mathbb{R}^p$, and all linear forms $\tau_{ii}$ of its bulk points vanish. The degree \cite[eq.~(180)]{Reehorst:sphere} of this flat is
\begin{equation}
\sum_{i\in\mathsf{B}}(p+i)+\hat n_\mathsf{B}\,p-p+\sum_{i\in\mathsf{B}}(q-i)-2\mathsf{z}(\mathsf{B})=b_\mathsf{B}\,d+(\hat n_\mathsf{B}-1)\,p-2\mathsf{z}(\mathsf{B}) \, ,
\end{equation}
which is the second bracket in \eqref{eq:Acand}. For local finiteness we note that the coefficient of $d$ is a non-negative integer. If it vanishes, every set is either a single bulk point with $\vartheta=0$ or a set of defect points only, and the left-hand side is $\sum(\hat n_\mathsf{B}-1)p-2\mathsf{z}(\mathsf{B})+\nu$, which either depends on $\Dp$ with a negative coefficient or is a positive constant, since the partition into single points is excluded. The region of convergence follows as in \cite[Lemma~28]{Reehorst:sphere}.
\end{proof}

In integer dimension we recover in the second bracket the familiar count: $b_\mathsf{B}$ bulk points and $\hat n_\mathsf{B}$ defect points which collapse onto a point of the defect leave $b_\mathsf{B}d+(\hat n_\mathsf{B}-1)p$ integrations. We note that \cite[Lemmas~29 and~30]{Reehorst:sphere} on the polar parts and the set of poles use only the sector decomposition and the norms of the sources, and they hold with these candidates.

\subsection{Schwinger parameters}

We use the chart from $P$ and the sources $(1-P\cdot X)^\mathsf h$ times monomials of \cite[eq.~(213)]{Reehorst:sphere}, at the bulk and at the defect points. The integral becomes a sum of terms
\begin{equation}
\int\prod_id^dx_i\prod_jd^py_j\,\prod_a\Omega_a^{c_a}\prod_{a<b}|x_a-x_b|^{-2\mathsf{z}_{ab}}\,\mathcal{N} \, ,
\end{equation}
with $c_i=d-\Dp n_i-r_i+\kappa_i$ for bulk points and $c_j=p-\Dp n_j-r_j+\kappa_j$ for defect points, where $x_j=(y_j,0)$, and with $\kappa_a\geq \mathsf h+\mu_a$ and $\mathsf{n}_a\leq\mu_a+3r_a$ as in \cite[eq.~(216)]{Reehorst:sphere}. The numerator $\mathcal{N}$ contains components $x_a^A$ in the parallel directions and, for the marked lines, scalar products over all $d$ components.

\begin{lemma}[Gaussian integral with defect points]
\label{lem:Aschw}
Let $\mathsf{K}=\mathsf{L}(\alpha)+{\rm diag}(\alpha_{a\infty})$ be the matrix of \cite[eq.~(202)]{Reehorst:sphere} on all $n+\hat n$ points, and $\mathsf{K}_{BB}$ its principal submatrix on the bulk points. Then, for ${\rm Re}\,q>n-1$,
\begin{equation}
\int\prod_id^dx_i\prod_jd^py_j\;e^{-\sum_{ab}\mathsf{K}_{ab}\,x_a\cdot x_b}\,\mathcal{N}=\pi^{(n+\hat n)p/2}\,\pi^{nq/2}\,(\det\mathsf{K})^{-p/2}\,(\det\mathsf{K}_{BB})^{-q/2}\,\vev{\mathcal{N}} \, ,
\label{eq:Aschw}
\end{equation}
where $\vev{\mathcal{N}}$ is the sum over the pairings of Wick's theorem, with the parallel components paired by $\tfrac12\mathsf{K}^{-1}$ and the transverse components of bulk points paired by $\tfrac12\mathsf{K}_{BB}^{-1}$, and with the trace $q$ of the transverse unit matrix. The determinant $\det\mathsf{K}_{BB}$ is the sum over the spanning trees of the graph $\Gamma'_\infty$ obtained from $\Gamma_\infty$ by identifying all defect points with $\infty$, and the entries of $\mathsf{K}_{BB}^{-1}$ are sums over its spanning forests with two trees. The representation with Schwinger parameters of \cite[Lemma~32]{Reehorst:sphere} holds with \eqref{eq:Aschw} in place of \cite[eq.~(204)]{Reehorst:sphere}, under its conditions and the conditions of Lemma~\ref{lem:Acand}.
\end{lemma}

\begin{proof}
We first note that the parallel components of all points form an ordinary Gaussian integral in $p(n+\hat n)$ variables. A defect point has no transverse components, and for a bulk point $i$ and a defect point $j$ we have $|x_i-x_j|^2=|x_{i\parallel}-y_j|^2+|x_{i\perp}|^2$. The transverse quadratic form is therefore $\sum_{ii'}(\mathsf{K}_{BB})_{ii'}\,x_{i\perp}\cdot x_{i'\perp}$, since the diagonal entry of $\mathsf{K}$ at a bulk point contains the parameters of all its edges, including those to defect points. The integral over the transverse parts with the Gram measure is the integral of Ingham and Siegel used in \cite[Lemma~32]{Reehorst:sphere}, with $\mathsf{K}_{BB}$ in place of $\mathsf{K}$. The matrix $\mathsf{K}_{BB}$ is the reduced Laplace matrix of $\Gamma'_\infty$ with the merged vertex removed, and the matrix-tree theorem gives the statements on its determinant and its inverse. The proof of the absolute convergence is that of \cite[Lemma~32]{Reehorst:sphere}, since $x_a^2\leq2/\Omega_a$ holds at defect points as well.
\end{proof}

\subsection{Sectors and exponents}

We divide the range of the parameters into sectors as in \cite[app.~D.3]{Reehorst:sphere}, with the large and the small parameters ordered separately. The monomial of $\det\mathsf{K}$ in a sector is fixed by the tree of \cite[Lemma~33]{Reehorst:sphere} in $\Gamma_\infty$, and that of $\det\mathsf{K}_{BB}$ by the tree of the same lemma in $\Gamma'_\infty$, in which an edge between two defect points is a loop and never belongs to a tree. For a set $\mathsf{a}$ of edges between points let ${\rm rk}(\mathsf{a})$ and ${\rm rk}'(\mathsf{a})$ be its ranks in $\Gamma_\infty$ and in $\Gamma'_\infty$. A forest of $\Gamma'_\infty$ is a forest of $\Gamma_\infty$, so that ${\rm rk}'\leq{\rm rk}\leq|\mathsf{a}|$. For a set $\mathsf{A}_j^-$ of small edges, consisting of edges $\mathsf{a}^-$ between points and of the edges to $\infty$ of a set $\mathsf{S}=\mathsf{S}_B\cup\mathsf{S}_D$ of bulk and defect points, let $\mathsf k$ and $\mathsf k'$ be the numbers of connected components without $\infty$ of $\Gamma_\infty$ and of $\Gamma'_\infty$ without $\mathsf{A}_j^-$. A component of $\Gamma'_\infty$ without $\infty$ consists of bulk points of $\mathsf{S}$ and is a component of $\Gamma_\infty$ without defect points, so that
\begin{equation}
\mathsf k'\leq|\mathsf{S}_B| \, , \qquad 0\leq\mathsf k-\mathsf k'\leq|\mathsf{S}_D| \, .
\label{eq:Arho}
\end{equation}
With the pairings $t$ of parallel components, which use spanning forests $f_t$ of $\Gamma_\infty$ with two trees, and the pairings $t'$ of transverse components, which use such forests $f'_{t'}$ of $\Gamma'_\infty$, the exponents of the sector variables are
\begin{align}
2z_j^+&=-2\mathsf{z}(\mathsf{a}^+)+p\,{\rm rk}(\mathsf{a}^+)+q\,{\rm rk}'(\mathsf{a}^+)+2\textstyle\sum_tb_t^++2\sum_{t'}b_{t'}'^+ \, , \notag\\
2z_j^-&=2\Dp\,\Theta+d\,(2|\mathsf{S}_B|-\mathsf k')+p\,(2|\mathsf{S}_D|-\mathsf k+\mathsf k')+2\mathsf{b} \, ,
\label{eq:Aexp}
\end{align}
with $\Theta=n(\mathsf{a}^-)-n(\mathsf{S})$, $\mathsf{b}=\kappa(\mathsf{S})+r(\mathsf{a}^-)-r(\mathsf{S})+\sum_tb_t^-+\sum_{t'}b_{t'}'^-$, $b_t^+={\rm rk}-|f_t\cap\mathsf{a}^+|\geq0$, $b'^+_{t'}={\rm rk}'-|f'_{t'}\cap\mathsf{a}^+|\geq0$, $b_t^-=|f_t\cap\mathsf{A}_j^-|-\mathsf k\geq-1$ and $b'^-_{t'}=|f'_{t'}\cap\mathsf{A}_j^-|-\mathsf k'\geq-1$. Here $b_t^-=-1$ only if the tree of $f_t$ without $\infty$ lies in $\mathsf{S}$, and $b'^-_{t'}=-1$ only if that of $f'_{t'}$ lies in $\mathsf{S}_B$, by the argument of \cite[app.~D.3]{Reehorst:sphere} in each graph. As there, both factors of a pairing with $b=-1$ contain a point of $\mathsf{S}$, for a transverse pairing a bulk point of $\mathsf{S}_B$. Each factor is counted once in $\mathsf{n}(\mathsf{S})$, whichever kind of pairing it belongs to, so that the number of pairings of both kinds with $b=-1$ is at most $\tfrac12\mathsf{n}(\mathsf{S})$, and $\mathsf{b}\geq(\mathsf h-\tfrac52n_{\max})|\mathsf{S}|$.

\subsection{Exclusion of the line}

\begin{proposition}
\label{prop:Aline}
(i) For $\mathsf h>\tfrac52n_{\max}$ no exponent $z_j^\pm+\nu$ vanishes identically on the line $\Dp=\tfrac12(d-2)$. (ii) No exponent $z_j^\pm+\nu$ is a line of fixed $d=d_0$ for $\mathsf h$ large enough. (iii) An exponent $z_j^+$ which does not depend on $d$ belongs to a set $\mathsf{a}^+$ of edges between defect points. An exponent $z_j^-$ with $\mathsf{S}_B$ empty does not depend on $d$, and for $\mathsf h$ large enough it has no zero in any given compact set with ${\rm Re}\,\Dp>0$. (iv) Let one line $e_0$ from a bulk point have the exponent $\Dp'$ in place of $\Dp$. Then the only plane $z_j^\pm+\nu=0$ which contains the line $\ell_0=\{\Dp=\tfrac12(d-2),\,\Dp'=\tfrac12d\}$ is $d=2\Dp'$.
\end{proposition}

\begin{proof}
We first consider the exponents $z_j^+$ for large parameters. On the line
\begin{equation}
2z_j^++2\nu=d\,\big({\rm rk}'-n(\mathsf{a}^+)\big)+p\,({\rm rk}-{\rm rk}')+2\big(n(\mathsf{a}^+)-r(\mathsf{a}^+)\big)+2\textstyle\sum_tb_t^++2\sum_{t'}b'^+_{t'}+2\nu \, .
\end{equation}
We see that all terms after the first are non-negative, and the first has a non-positive coefficient. If the expression vanishes identically, then ${\rm rk}'=n(\mathsf{a}^+)$, so that $\mathsf{a}^+$ is a forest of $\Gamma'_\infty$ of single lines with ${\rm rk}={\rm rk}'$, all its lines are marked, and all $b^+$ and $\nu$ vanish. The set is not empty and contains a marked line $e$ from a bulk point $i$ to a point $a$. Its difference sits in a pairing. For a parallel pairing the forest $f_t$ separates $i$ and $a$, so that $(f_t\cap\mathsf{a}^+)\cup\{e\}$ is a forest in $\mathsf{a}^+$ and $b_t^+\geq1$. For a transverse pairing, if $a$ is a bulk point, $f'_{t'}$ separates $i$ and $a$ in $\Gamma'_\infty$. If $a$ is a defect point, the transverse part of the difference is $-x_{i\perp}$, and $f'_{t'}$ separates $i$ from the merged vertex, which is the other end of $e$ in $\Gamma'_\infty$. In both cases $b'^+_{t'}\geq1$, which is a contradiction. The coefficient of $\Dp$ in $z_j^+$ is $-n(\mathsf{a}^+)\neq0$, so that $z_j^+$ is never a line of fixed $d$. Its coefficient of $d$ is ${\rm rk}'(\mathsf{a}^+)/2$, which vanishes only if all edges of $\mathsf{a}^+$ join defect points, which is (iii).

We next consider the exponents $z_j^-$ for small parameters. If $\mathsf{S}$ is empty, then $\mathsf k=\mathsf k'=0$, all $b^-\geq0$, and on the line the coefficient of $d$ is $n(\mathsf{a}^-)\geq1$. Let $\mathsf{S}$ be non-empty, so that $\mathsf{b}>0$. On the line
\begin{equation}
2z_j^-+2\nu=d\,\big(\Theta+2|\mathsf{S}_B|-\mathsf k'\big)-2\Theta+p\,(2|\mathsf{S}_D|-\mathsf k+\mathsf k')+2\mathsf{b}+2\nu \, .
\end{equation}
If it vanishes identically, then $\Theta=\mathsf k'-2|\mathsf{S}_B|\leq0$ by \eqref{eq:Arho}, while $2\Theta=p\,(2|\mathsf{S}_D|-\mathsf k+\mathsf k')+2\mathsf{b}+2\nu>0$, which is a contradiction. For a line of fixed $d$ we need $\Theta=0$. If $\mathsf{S}_B$ is not empty, the line lies at $d\leq-2\mathsf{b}/(2|\mathsf{S}_B|)$, which excludes any given $d_0$ for large $\mathsf h$. If $\mathsf{S}_B$ is empty and $\Theta=0$, then $z_j^-$ is a positive constant and gives no pole. If $\mathsf{S}_B$ is empty and $\Theta\neq0$, then $2z_j^-=2\Dp\Theta+p(2|\mathsf{S}_D|-\mathsf k)+2\mathsf{b}$ does not depend on $d$. For $\Theta>0$ it has no zero with ${\rm Re}\,\Dp>0$, and for $\Theta<0$ its zeros lie at ${\rm Re}\,\Dp\geq\mathsf{b}/|\Theta|\geq(\mathsf h-\tfrac52n_{\max})|\mathsf{S}|/n(\mathsf{S})$, which leaves any compact set as $\mathsf h$ grows. These sectors are those in which defect points approach $P$, which is a property of the chart.

We finally turn to (iv). With $e_0$ the exponents change as in \cite[app.~E.6]{Reehorst:sphere}, with $\mathsf{z}(\mathsf{a})=\Dp n'(\mathsf{a})+\Dp'\mathsf{e}+r(\mathsf{a})$. For large parameters on $\ell_0$ the coefficient of $d$ is ${\rm rk}'-n'(\mathsf{a}^+)-\mathsf{e}^+$, and its vanishing again makes $\mathsf{a}^+$ a forest of single lines in both graphs. The bound $\sum_tb_t^++\sum_{t'}b'^+_{t'}\geq r(\mathsf{a}^+)$ of \cite[eq.~(243)]{Reehorst:sphere} holds, since for a pairing of two differences the cycle argument applies in $\Gamma_\infty$ for a parallel pairing and in $\Gamma'_\infty$ for a transverse one, $\mathsf{a}^+$ being a forest in both. As in~\cite{Reehorst:sphere} this leaves $\mathsf{a}^+=\{e_0\}$, for which ${\rm rk}={\rm rk}'=1$ since $e_0$ has a bulk end, and the candidate $p+q-2\Dp'=d-2\Dp'$. For small parameters, if the candidate vanishes identically on $\ell_0$, then $\Theta'+\Theta_0=\mathsf k'-2|\mathsf{S}_B|$ with $\Theta_0\geq-|\mathsf{S}\cap e_0|\geq-2$, so that $\Theta'\leq2$, while $2\Theta'=p(2|\mathsf{S}_D|-\mathsf k+\mathsf k')+2\mathsf{b}+2\nu\geq2\mathsf{b}$. For $\mathsf h>\tfrac52n_{\max}+2$ we have $\mathsf{b}>2$, which is a contradiction. For empty $\mathsf{S}$ the coefficient of $d$ is the number of lines of $\mathsf{a}^-$.
\end{proof}

\paragraph{Proof of Proposition~\ref{prop:C}.} We obtain statement (i) from Lemma~\ref{lem:Acand}. For (ii) we follow the paragraph ``Result'' of \cite[app.~D.3]{Reehorst:sphere}. In the region $0<{\rm Re}\,\Dp<p/(2L)$, with $L$ the number of lines, and large ${\rm Re}\,d$, all exponents of \eqref{eq:Aexp} have positive real parts, except for sets with an edge to $\infty$ among the large parameters, whose factor $e^{-1/y}$ gives no pole. For $z_j^+$ with ${\rm rk}'=0$ this uses $p\,{\rm rk}(\mathsf{a}^+)\geq p>2{\rm Re}\,\Dp\,n(\mathsf{a}^+)$, and for $z_j^-$ with $\mathsf{S}_B$ empty it uses $p|\mathsf{S}_D|+2\mathsf{b}>2{\rm Re}\,\Dp\,n(\mathsf{S})$. The same region gives ${\rm Re}\,c_j>0$ for the exponents $c_j=p-\Dp n_j-r_j+\kappa_j$ of the factors $\Omega_j$ at the defect points, which the convergence of the Schwinger representation also requires. We find that each term of the representation then converges, and \cite[Lemma~26]{Reehorst:sphere} continues it, with poles on the lines $z_j^\pm+\nu=0$ only. By Proposition~\ref{prop:Aline} none of them contains the line $\Dp=\tfrac12(d-2)$, so that the line contains points on no other candidate of Lemma~\ref{lem:Acand} near which the integral is holomorphic. By \cite[Lemma~30]{Reehorst:sphere} the line is not a line of poles for the sources $(1-P\cdot X)^\mathsf h$ times monomials, and by \cite[Lemmas~29 and~31]{Reehorst:sphere} and the covering of \cite[app.~D.3]{Reehorst:sphere}, which now covers $S^p$ by small sets, for all sources. The statements on fixed $d$ and fixed $\Dp$ follow in the same way from (ii) and (iii) of Proposition~\ref{prop:Aline}. The integrals with vertices of the current reduce to those with marked lines by the integration by parts of \cite[app.~D.3]{Reehorst:sphere}, which acts at bulk points only and is not changed by the defect.

For the covariance in (iii) we note that a conformal map $f$ of $S^d$ which preserves $S^p$ restricts to a conformal map of $S^p$ with the factor $\Omega_f|_{S^p}$, under which $d\mu_p\to\Omega_f^pd\mu_p$. A propagator leg at a point gives $\Omega_f^{-\Dp}$ at that point, since the chordal distances satisfy $s(f(X),f(Y))^2=\Omega_f(X)\Omega_f(Y)s(X,Y)^2$. For bulk points the change of variables is that of~\cite[Prop.~10]{Reehorst:sphere}, and for a defect point with $\ell_D$ legs it gives $\Omega_f^{p-\ell_D\Dp}$, the factor of its weight. This proves \eqref{eq:covD} in the region of convergence, and it extends to the line by (i), while its first-order form follows from the bounds of \cite[Lemma~29]{Reehorst:sphere} as in \cite[app.~C.7]{Reehorst:sphere}. For the rotations we use that with one defect point $Y$ held fixed the remaining integral is again of the form \eqref{eq:gramD}, and that its measure is invariant under ${\rm O}(p+1)$ acting on the parallel parts. At constant sources an integral with the factor $\sigma=b\cdot X$ at another point is linear in $b$ and invariant under the simultaneous action on $b$ and $Y$, including the reflections, and hence a multiple of $b\cdot Y$. For the gauge invariance we repeat \cite[app.~E]{Reehorst:sphere}. \cite[Lemma~35]{Reehorst:sphere} integrates over the bulk point $X_0$ of the vertex $V^J[d\omega]$, for which the defect points are fixed unit vectors on the boundary of the ball of \cite[eq.~(229)]{Reehorst:sphere}. \cite[Lemma~36]{Reehorst:sphere} is unchanged, and when the leg $l_1$ sits at a defect point $Z$ the limit of \cite[Lemma~34]{Reehorst:sphere} with $w=Z$ replaces $\phi$ by $\omega\phi$ in that leg, which is the rotation of the defect vertex. Note that \cite[Lemma~34]{Reehorst:sphere} holds for every unit vector $w$ of $\mathbb{R}^{p+1+q}$, and that in~\cite{Reehorst:sphere} the other bulk points already lie on the boundary of the ball. A defect point is such a unit vector, with vanishing components beyond the first $p+1$, so that the lemma applies without change. The restriction to the line requires the property \cite[eq.~(240)]{Reehorst:sphere}, which is (iv) of Proposition~\ref{prop:Aline} together with the reduction of the sources. Then \cite[Prop.~27]{Reehorst:sphere} holds with the defect vertices. Statement (iv) of Proposition~\ref{prop:C} holds as in \cite[app.~C.6]{Reehorst:sphere}.

\subsection{Vertices with derivatives}
\label{app:derivvert}

In this subsection we discuss defect vertices with derivatives of the fields. A normal derivative at a defect point $Y$ on a leg to a bulk point $X$ is the derivative along the normal geodesic $\cos t\,Y+\sin t\,e_\alpha$, and it gives $-2X_{\perp\alpha}$ at first order and a Kronecker delta at second order, while on a leg to another defect point it gives only Kronecker deltas. Hence a vertex whose normal indices are contracted among themselves gives functions of $\delta_{\alpha\alpha}=q$, $|X_{i\perp}|$ and $U_{ii'}$, which are defined in \eqref{eq:gramD}, while a vertex with a free normal index, such as $\phi\,\pr_\alpha\phi$ or the displacement operator, or with the Levi-Civita tensor of the normal space, has no continuation in $q$.

\begin{lemma}[Vertices with derivatives]
\label{lem:derivcount}
In the setting of section~\ref{sec:defect}, let a defect vertex be a monomial in the restricted fields and their derivatives, with its normal indices contracted among themselves, whose free dimension is at most $p$. Then it is a monomial in the restricted fields, or a descendant $(\hat\nabla^2)^m(\Lp)^{n}\phi_I|$ of a single restricted field up to terms with the curvature, or a tangential derivative of one of these.
\end{lemma}

\begin{proof}
A monomial with $\ell_\phi$ fields and $D$ derivatives has the free dimension $\ell_\phi\Dp+D$ at $\vep=0$. A scalar with an odd number of tangential derivatives needs the Levi-Civita tensor of the defect, contracted with at least $p$ derivatives, which gives a dimension above $p$, and the normal derivatives are contracted in pairs. Hence $D$ is even, and for $D\geq2$ and $\ell_\phi\geq2$ the dimension is at least $2\Dp+2=d_c>p$. For $\ell_\phi=1$ the derivatives act on one field and are contracted with the metrics of the defect and of the normal directions, or with the curvature.
\end{proof}

A tangential derivative of a whole vertex is moved onto its source by an integration by parts on $S^p$, so that it gives a monomial vertex with a derivative source. The vertices with first derivatives on two fields are irrelevant in the setting, and the descendants of single fields with normal derivatives carry two derivatives on one field.

Two derivatives on one field produce a marked line without a difference in the numerator, whose exponent $\tfrac12(d-2-2\Dp)$ vanishes on the line $\Dp=\tfrac12(d-2)$, so that the proof of Proposition~\ref{prop:Aline} does not exclude the line. For the normal Laplacian of a single field we find that the line carries a contact term, which is that of the bulk equation of motion. A vertex $h_{L,0}\cdot\Lp\phi|$ has a single leg. We write $x$ for its point on $S^p$ and $s^2=2-2x\cdot y$ for the squared chordal distance to the other end $y$ of the leg. Since $S^p$ is totally geodesic, $\Lp$ at $x$ is the Laplacian of $S^d$ minus the Laplacian $\hat\nabla^2$ of $S^p$, and~\cite[eq.~(230)]{Reehorst:sphere} gives
\begin{equation}
\Lp(s^2)^{-\Dp}=-\hat\nabla^2(s^2)^{-\Dp}+\Dp(d-1-\Dp)(s^2)^{-\Dp}+2\Dp(2\Dp+2-d)(s^2)^{-\Dp-1} \, .
\label{eq:lpdecomp}
\end{equation}
For $y$ on $S^p$ we have $\Lp f(x\cdot y)=-q\,(x\cdot y)\,f'(x\cdot y)$, and the same identity at dimension $p$ gives
\begin{equation}
\Lp(s^2)^{-\Dp}=-\frac{q}{2\Dp+2-p}\,\hat\nabla^2(s^2)^{-\Dp}+\frac{q\Dp(\Dp+1)}{2\Dp+2-p}\,(s^2)^{-\Dp}
\label{eq:lpdefect}
\end{equation}
for all $d$, $\Dp$ and $p$ with $2\Dp+2\neq p$. On the line $\Dp=\tfrac12(d-2)$ we have $2\Dp+2-p=q$ and $\Dp(\Dp+1)=\Dp(d-1-\Dp)=\tfrac14d(d-2)$, which is $\xi R$ on the unit $S^d$ with the conformal coupling $\xi=\tfrac{d-2}{4(d-1)}$. A leg to a defect point therefore gives the vertex $(-\hat\nabla^2h_{L,0}+\xi R\,h_{L,0})\cdot\phi|$ after an integration by parts on $S^p$, without a contact term, also when both ends of the leg carry a normal Laplacian.

For the legs to bulk points we expand each leg with \eqref{eq:lpdecomp}. The first two terms give legs of the exponent $\Dp$, and the last term gives the factor $2\Dp(2\Dp+2-d)$ times a line of the exponent $\Dp+1$, which vanishes on the line at separated points. Let $\mathsf B$ be an integral of the form \eqref{eq:gramD} in which $t$ lines, each from a defect point with a single leg to a bulk point, carry exponents ${\Dp'}_k$ in place of $\Dp$. We call them the \emph{primed lines}, and we write $u$ for the number of different bulk points at which they end, $\ell_0$ for the line $\Dp=\tfrac12(d-2)$, ${\Dp'}_k=\tfrac12d$, and $\mathsf H$ for the plane $d=2\Dp'$ when all ${\Dp'}_k$ equal $\Dp'$. Since each primed line has a bulk end, the representation of Lemma~\ref{lem:Aschw} holds in the region $0<{\rm Re}\,\Dp<p/(2L)$, $0<{\rm Re}\,{\Dp'}_k<1$ with ${\rm Re}\,d$ large, as for the single line of Proposition~\ref{prop:Aline}(iv), and in the bulk of section~\ref{sec:fermsetting} in the corresponding region of Lemma~\ref{lem:fermregion}.

\begin{lemma}[Several primed lines]
\label{lem:severalprimed}
Let $\mathsf h>\tfrac52n_{\max}+2t$. (i) A plane $z_j^++\nu=0$ of \eqref{eq:Aexp} contains $\ell_0$ only if $\nu=0$ and $\mathsf a^+$ is a non-empty set of primed lines which end at different bulk points, and then it is the plane $\sum_{k\in\mathsf a^+}(d-2{\Dp'}_k)=0$. No plane $z_j^-+\nu=0$ contains $\ell_0$. (ii) For equal exponents ${\Dp'}_k=\Dp'$ the function $(d-2\Dp')^u\mathsf B$ is holomorphic near every point of $\ell_0$ outside a discrete set, for all sources of the class.
\end{lemma}

\begin{proof}
(i) On $\ell_0$ we have $2z_j^++2\nu=d\,({\rm rk}'-n'-\mathsf e)+2(n'-r)+p\,({\rm rk}-{\rm rk}')+2\sum_tb_t^++2\sum_{t'}b'^+_{t'}+2\nu$, where $\mathsf e$ is the number of primed lines in $\mathsf a^+$, $n'$ the number of its other lines and $r$ the number of its marked lines. As in the proof of Proposition~\ref{prop:Aline}(iv), identical vanishing makes $\mathsf a^+$ a forest of single lines in $\Gamma_\infty$ and in $\Gamma'_\infty$, and the bound $\sum b\geq r(\mathsf a^+)$ of~\cite[eq.~(243)]{Reehorst:sphere} gives $n'=\nu=0$, so that $\mathsf a^+$ consists of primed lines. Two primed lines with the same bulk end are two edges between this end and the merged vertex of $\Gamma'_\infty$, which do not form a forest. Such a set gives, when the $b^+$ vanish, $2z_j^+=\sum_{k\in\mathsf a^+}(p+q-2{\Dp'}_k)$. For the small parameters identical vanishing gives $\Theta'+\sum_k\Theta_k=\mathsf k'-2|\mathsf S_B|\leq0$ with $\Theta_k\geq-|\mathsf S\cap e_k|\geq-2$, so that $\Theta'\leq2t$, while $2\Theta'\geq2\mathsf b>4t$ for this $\mathsf h$. For empty $\mathsf S$ the coefficient of $d$ is the number of lines of $\mathsf a^-$. (ii) For equal exponents the only plane $z_j^\pm+\nu=0$ through $\ell_0$ is $\mathsf H$, by (i). The sets $\mathsf A_j^+$ of a sector are nested~\cite[app.~D.3]{Reehorst:sphere}, a chain of nested non-empty sets of primed lines with different bulk ends has at most $u$ members, and each sector variable gives at most one factor $1/(z_j+\nu)$ near a point~\cite[Lemma~26]{Reehorst:sphere}. Hence $(d-2\Dp')^u\mathsf B$ is holomorphic near the points of $\ell_0$ which lie on no other plane, for the sources $(1-P\cdot X)^{\mathsf h}$ times monomials. As in the paragraph ``Result'' of the proof of~\cite[Prop.~26]{Reehorst:sphere}, the candidates of Lemma~\ref{lem:Acand} through $\ell_0$ other than $\mathsf H$ are then not planes of poles by~\cite[Lemma~30]{Reehorst:sphere}. Near a point $\mathsf p_0$ of $\ell_0$ which lies on no candidate not containing $\ell_0$ the only plane of poles through $\mathsf p_0$ is $\mathsf H$ by (i), so that $\mathsf B$ is holomorphic at the points of such a candidate outside $\mathsf H$ near $\mathsf p_0$, which~\cite[Lemma~29]{Reehorst:sphere} extends to all sources. Then~\cite[Lemma~30]{Reehorst:sphere} gives that a power of the defining function of $\mathsf H$ times $\mathsf B$ is holomorphic near $\mathsf p_0$, and~\cite[Lemma~29]{Reehorst:sphere}, applied to the Laurent coefficients along $\mathsf H$ of order below $-u$ on compact sets of $\mathsf H$ near $\ell_0$ which meet no other candidate, extends the statement to all sources with the covering of appendix~\ref{app:defectmero}.
\end{proof}

\begin{proposition}[Normal Laplacian]
\label{prop:normal}
Let the bulk be a scalar bulk of section~\ref{sec:defect} with the potential $V(\phi)$, which may contain the bulk relevant sources other than $\sM$, together with the conformal coupling and the mass source $\sM$, or let it be the bulk of section~\ref{sec:fermsetting} at $p=3$. Let the part in ${\rm so}(N)$ of the bare gauge field vanish, which holds for one scalar field and at constant bulk couplings with $a=0$. Then on the line, graph by graph and for any number of vertices $\int h_{L,0}\cdot\Lp\phi|$, these vertices equal the vertices
\begin{equation}
\int\big(-\hat\nabla^2h_{L,0}+\xi R|\,h_{L,0}+\sM|\,h_{L,0}\big)\cdot\phi|+\int h_{L,0}\cdot V'(\phi|) \, ,
\label{eq:normalred}
\end{equation}
together with $\int h_{L,0,i}\,\bar\psi Y^i\psi|$ in the bulk with fermions, and the terms in which the contact terms of two such legs act at one bulk point vanish on the line.
\end{proposition}

\begin{proof}
By \eqref{eq:lpdefect} it suffices to consider the legs to bulk points. By \eqref{eq:lpdecomp} a graph with $t$ such legs is the sum over the subsets $T$ of these legs of $(2\Dp(2\Dp+2-d))^{|T|}\mathsf B_T$, where the lines of $T$ are primed with $\Dp'=\Dp+1$ and the other legs carry the vertex $(-\hat\nabla^2+\xi R|)h_{L,0}$. On the plane $\Dp'=\Dp+1$ we have $2\Dp+2-d=-(d-2\Dp')$. If the lines of $T$ end at $u<|T|$ bulk points, Lemma~\ref{lem:severalprimed}(ii) shows that the term of $T$ is $(-2\Dp)^{|T|}(d-2\Dp')^{|T|-u}$ times a function holomorphic near $\ell_0$, so that it vanishes on the line, which gives the last statement. If $u=|T|$, we treat $\Dp'$ as independent of $\Dp$ and take the region of real $d$, $\Dp$ and $\Dp'$ with $\Dp<-2$, $\Dp'<\tfrac12d$ and $q>n-1$, in which all propagators other than the primed lines are continuous, and we apply~\cite[Lemma~34]{Reehorst:sphere} to each primed line in turn, with its defect point as the unit vector $w$. The limit is uniform in the other points. The iteration over the primed lines, which share the exponent $\Dp'$, holds since each factor $(d-2\Dp')(s^2)^{-\Dp'}$ is a positive kernel whose total mass tends to $A_{d-1}$, so that the error of each step is at most the supremum of the error of the next one times a product of bounded masses. Hence $(d-2\Dp')^u\mathsf B_T$ tends to $A_{d-1}^{\,u}$ times the integral in which each bulk end of a primed line is moved to its defect point, with $A_{d-1}$ the area of the unit sphere $S^{d-1}$. As in the proof of~\cite[Lemma~36]{Reehorst:sphere} this fixes the restriction of $(d-2\Dp')^u\mathsf B_T$ to $\mathsf H$, and by Lemma~\ref{lem:severalprimed}(ii) its restrictions to the plane $\Dp'=\Dp+1$ and to $\mathsf H$ agree on $\ell_0$, as in the proof of~\cite[Prop.~27]{Reehorst:sphere}. With the normalisation $C_\phi$ of the propagator and $(d-2)C_\phi A_{d-1}=1$ each moved line gives the factor $-1$ on the line, and with the sign of the bulk vertex in $e^{-S}$ the moved vertex is a term of $h_{L,0}\cdot V'(\phi|)$, of $h_{L,0}\,\sM|\cdot\phi|$ or of $h_{L,0,i}\,\bar\psi Y^i\psi|$. In the bulk with fermions the moved integrals have bilinear defect points, which Proposition~\ref{prop:fermp3C} treats. The part of the gauge field in ${\rm u}(N_f)$ enters only through fermion lines, which are marked lines with bulk ends, and never through a primed line, whose bulk end is a quartic, mass or Yukawa vertex.
\end{proof}

The proposition is the statement $\delta(0)=0$ of the field shift $\phi\to\phi+h_{L,0}\,\delta(x_\perp)$ at continued codimension. We checked \eqref{eq:lpdefect}, the combinatorial part of statement (i) of Lemma~\ref{lem:severalprimed}, given the exponents of \eqref{eq:Aexp} without marked lines, for thirty randomly generated graphs of $\phi^4$ theory, fourteen of them distinct up to relabelling, and the proposition for a bulk vertex with two legs joined to two vertices $h_{L,0}\cdot\Lp\phi|$ with plane-wave sources, against an integral continued directly in $(q,\Dp)$ (appendix~\ref{app:checks}). For one scalar field there is no gauge field of the field rotations, so that the proposition holds without restriction. With several scalar fields the bare gauge field does not vanish when the gauge field or the derivatives of the bulk couplings are nonzero~\cite[eq.~(137)]{Reehorst:sphere}, and then the bulk has the vertices of the current and the seagull vertices, and the covariant vertex is $h_{L,0}\cdot(D_\perp^2\phi)|$. The equation of motion gives its reduction to $h_{L,0}\cdot V'(\phi|)-(\hat D^2h_{L,0})\cdot\phi|$ and the terms of \eqref{eq:normalred} with the curvature and the mass source. Its proof needs the contacts of a primed line at the vertices of the current and at the seagull vertices, where the line is marked, which Proposition~\ref{prop:normal} does not cover. For several scalar fields with non-constant bulk couplings or a nonzero gauge field the reduction of the normal Laplacian is therefore an assumption.

For $\phi^4$ theory with the bulk vertex $\tfrac1{4!}\lambda_{ijkl}\phi_i\phi_j\phi_k\phi_l$ and the defect vertex $h_{jkl}\phi_j\phi_k\phi_l|$ the proposition shifts the cubic coupling, $h_{jkl,0}\to h_{jkl,0}+\tfrac16\lambda_{0,ijkl}h_{L,0,i}$, and for the cubic theory it shifts the quadratic defect coupling by $\tfrac12g_{0,ijk}h_{L,0,i}$, so that the coupling $h_L$ is redundant. On the unit $S^d$ we have $\xi R|=\tfrac14d(d-2)$, which gives $\Lp\phi|=-\hat\nabla^2\phi|+\tfrac14d(d-2)\phi|$ up to the equation of motion. Tangential first derivatives on single fields are not conformally covariant, and the primaries of the free defect theory which contain them carry two derivatives on one field.

\subsection{Fermion lines between defect points}
\label{app:fermlines}

In this subsection we prove Lemma~\ref{lem:fermregion} and Propositions~\ref{prop:fermp3C}, \ref{prop:fermp3close}, \ref{prop:fermp3M}, \ref{prop:fermunique} and~\ref{prop:twoexp} and the statements of Proposition~\ref{prop:C} for lines in four-fermion bulks. The defect vertices are monomials in the restricted scalar fields and the bilinears $\bar\psi M\psi|$ and $\bar\psi\,{\rm i}\gamma_5M_5\psi|$ at $p=3$, and in the proof of Proposition~\ref{prop:twoexp} the bilinears $\bar\psi M\psi\phi^{m-2}|$ at $p=2$. The defect vertices enter the bare functional with the sign of $\exp\int d\mu_p\,h_0^a\mathcal O_a|$ of section~\ref{sec:barefunctional} and the bulk vertices with the sign of $e^{-S}$, and a term of the exponent below refers to these signs. We first collect the properties of a point with two fermion legs which the proofs use.

\begin{lemma}[Points with two fermion legs]
\label{lem:fermpoint}
Let a point $X_j$ of a fermion loop carry a vertex $\bar\psi\,S\,F_{a_1\dots a_l}\psi\,\phi_{a_1}\cdots\phi_{a_l}$ with $l\geq0$ scalar legs, which enters the factor of the loop~\cite[eq.~(86)]{Reehorst:sphere}, or a slot of the contracted product of~\cite[Lemma~76]{Reehorst:sphere}, with the vertex matrix $S(X_j)F_j$, where $F_j$ is a flavour matrix of sources at $X_j$ which is symmetric in the scalar indices. Let either $X_j$ be a bulk point and $S=1$, or $X_j\in S^p$ and $S(X)=S_0$ or $S(X)=S_0\,\Gamma\!\cdot\!X$, where $S_0$ is a constant multiple of $1$ or of the product $\Gamma_\parallel$ of the gamma matrices of an orthonormal basis of the parallel space $\mathbb R^{p+1}$. Then the following holds. (i) In the chart from a point $P\in S^p$ which differs from the points of the loop, the point $X_j$ gives in~\cite[eq.~(89)]{Reehorst:sphere} the factor $\Omega_j$ and the flat vertex matrix $\pm S_0F_j$ for $S=S_0$ and $\pm S_0\,\Gamma\!\cdot\!P\,F_j$ for $S=S_0\,\Gamma\!\cdot\!X$, with a sign which depends only on $S$. The flat trace is the rule~\cite[eq.~(84)]{Reehorst:sphere} for the flat chords, the flat one-forms, the vector $P$ and the constant vectors of $S_0$. Each product of the numerator contains the chord of each fermion line at $X_j$ exactly once, in a scalar product over all $d$ components or as its component along a constant vector of the parallel space, and $\kappa_j\geq\mathsf h+\mu_j$ and $\mathsf n_j\leq\mu_j+3r_j$ at $X_j$. (ii) Let $X_j$ be the end other than $X_0$ of the line which loses its chord in one of the two terms of~\cite[eq.~(322)]{Reehorst:sphere}. Then in this term the numerator has at $X_j$ one factor $\Omega_j$ and, besides the chord of the other fermion line at $X_j$ and the factors of the marked scalar lines, at most one further linear factor, so that $\kappa_j\geq\mathsf h+\mu_j$ and $\mathsf n_j\leq\mu_j+3r_j$ hold with $r_j$ the number of marked lines at $X_j$. (iii) The vertex satisfies the pointwise identity~\cite[eq.~(319)]{Reehorst:sphere} with $\delta_\omega F_{a_1\dots a_l}=[F_{a_1\dots a_l},\omega_f]-\sum_{k=1}^l\omega_{s,a_kb}F_{a_1\dots a_{k-1}ba_{k+1}\dots a_l}$ and no current term. The identities of~\cite[Lemmas~47 and~48]{Reehorst:sphere} hold when defect points with such vertices or with monomials in the restricted scalar fields are among the points of the integrals, also as the neighbours $X_h$ and $X_j$ of the point $X_0$ of the vertex of the fermion current on its loop. The limit of~\cite[Lemma~48]{Reehorst:sphere} replaces $F_j$ by $\omega_f(X_j)F_j$ and $F_h$ by $-F_h\,\omega_f(X_h)$, which is the replacement $R^\psi_\omega$ at these vertices.
\end{lemma}

\begin{proof}
Let $\mathsf s=1$ if $S_0$ is a multiple of $1$ and $\mathsf s=(-1)^p$ if it is a multiple of $\Gamma_\parallel$, so that $\Gamma\!\cdot\!v\,S_0=\mathsf s\,S_0\,\Gamma\!\cdot\!v$ for every vector $v$ of the parallel space. We use the notation of the proof of~\cite[Lemma~13]{Reehorst:sphere}, $X=P+\Omega\,\tilde y$ with $\tilde y^2=2/\Omega$ and $\tilde y\cdot P=-1$, and the relation~\cite[eq.~(90)]{Reehorst:sphere} for each chord. At a defect point the vectors $\tilde y_j$, $X_j$ and $P$ lie in the parallel space. (i) The factors $\Gamma\!\cdot\!\tilde y_j$ of the two chords at $X_j$ enclose $S(X_j)F_j$, and the flavour matrix commutes with the gamma matrices. We have $\Gamma\!\cdot\!\tilde y_j\,S_0\,\Gamma\!\cdot\!\tilde y_j=\mathsf s\,\tilde y_j^2\,S_0$ and, as in the proof of Lemma~\ref{lem:fermp5}, $\Gamma\!\cdot\!\tilde y_j\,S_0\,\Gamma\!\cdot\!X_j\,\Gamma\!\cdot\!\tilde y_j=-\mathsf s\,\tilde y_j^2\,S_0\,\Gamma\!\cdot\!P$, with $\tilde y_j^2=2/\Omega_j$, so that the point gives the same power of $\Omega_j$ as a Yukawa vertex in that proof. The sign $(-1)^{n+|\mathsf C|}$ of that proof equals the product over the points of $-1$ to the number of gamma matrices of their vertex matrices, since a non-vanishing trace contains an even number of gamma matrices, so that the signs belong to the points. The matrices $S_0$ and $\Gamma\!\cdot\!P$ are constant and add no linear factor. In the rule~\cite[eq.~(84)]{Reehorst:sphere} their vectors pair with each other, which gives constants, or with a flat chord or one-form, which gives zero for $P$, since $P$ is orthogonal to the flat vectors, and otherwise the component along a constant vector of the parallel space. The trace is multilinear in the chords, so that each chord occurs once in each product. The linear factors at $X_j$ are therefore the two chords and three factors for each marked scalar line, as in~\cite[app.~D.3]{Reehorst:sphere}, and the two fermion lines are marked~\cite[Lemma~46]{Reehorst:sphere}, so that $\mathsf n_j-\mu_j\leq2+3(r_j-2)\leq3r_j$, while the factor $\Omega_j$ gives $\kappa_j\geq\mathsf h+\mu_j$ as at a Yukawa vertex~\cite[Lemma~46]{Reehorst:sphere}. For a slot of~\cite[Lemma~76]{Reehorst:sphere} the same computation applies to the factors at the slot. (ii) In the first term of~\cite[eq.~(322)]{Reehorst:sphere} the point $X_j$ follows $X_0$, and its factors are $\Gamma\!\cdot\!X_0\,\Gamma\!\cdot\!X_j\,S(X_j)F_j\,\Gamma\!\cdot\!\tilde y_j$ times the factor $\Omega_j$ of the following chord. With $\Gamma\!\cdot\!X_j=\Gamma\!\cdot\!P+\Omega_j\,\Gamma\!\cdot\!\tilde y_j$ and $(\Gamma\!\cdot\!X_j)^2=1$ we find $\Gamma\!\cdot\!X_j\,S_0\,\Gamma\!\cdot\!\tilde y_j=\mathsf s\,S_0\,(\Gamma\!\cdot\!P\,\Gamma\!\cdot\!\tilde y_j+2)$ and $\Gamma\!\cdot\!X_j\,S_0\,\Gamma\!\cdot\!X_j\,\Gamma\!\cdot\!\tilde y_j=\mathsf s\,S_0\,\Gamma\!\cdot\!\tilde y_j$. In the second term $X_j$ precedes $X_0$, and its factors are $\Gamma\!\cdot\!\tilde y_j\,S(X_j)F_j$, followed by $\omega_f$ at $X_0$, times the factor $\Omega_j$ of the preceding chord, with $\Gamma\!\cdot\!\tilde y_j\,S_0=\mathsf s\,S_0\,\Gamma\!\cdot\!\tilde y_j$ and $\Gamma\!\cdot\!\tilde y_j\,S_0\,\Gamma\!\cdot\!X_j=\mathsf s\,S_0\,(\Gamma\!\cdot\!\tilde y_j\,\Gamma\!\cdot\!P+2)$. In all cases there is one factor $\Omega_j$ and at most the one further linear factor $\tilde x_j$ of $\tilde y_j=\tilde x_j-P$, and the other fermion line at $X_j$ is marked, so that $\mathsf n_j-\mu_j\leq2+3(r_j-1)\leq3r_j$. For a bulk point this is the count of the proof of~\cite[Lemma~49]{Reehorst:sphere}. (iii) The replacement $R_\omega$ changes the fermion legs of the vertex by $\bar\psi\,S\,(\omega_fF-F\omega_f)\psi\,\phi_{a_1}\cdots\phi_{a_l}$, since $\omega_f$ commutes with $S$, and the scalar legs by $-\sum_k\omega_{s,a_kb}\,\phi_{a_1}\cdots\phi_b\cdots\phi_{a_l}\,\bar\psi SF_{a_1\dots a_l}\psi$, with $\phi_b$ in the place of $\phi_{a_k}$. Exchanging the names of $a_k$ and $b$ and using $\omega_{s,ba_k}=-\omega_{s,a_kb}$ we find minus the change of the vertex under $\delta_\omega F$, and the vertex has no derivatives, so that~\cite[eq.~(319)]{Reehorst:sphere} holds without a current term. The proof of~\cite[Lemma~47]{Reehorst:sphere} integrates by parts in $X_0$ for ${\rm Re}\,\Dp<-2$, where all propagators are continuous, also the fermion lines between defect points, with the other points as fixed unit vectors on the boundary of the ball of~\cite[eq.~(229)]{Reehorst:sphere}, and a defect point is such a unit vector (appendix~\ref{app:defectmero}). Its computation holds for every matrix which does not depend on $X_0$ and is a product of flavour matrices and of matrices $\Gamma\!\cdot\!v$ with vectors $v$ in the span of the parallel directions and of the other points, as in~\cite[app.~O]{Reehorst:sphere}, since then the vector $e$ of~\cite[eq.~(229)]{Reehorst:sphere} occurs only in $e\!\cdot\!e$, and the vectors of $S(X_j)$ and $S(X_h)$ are of this kind. The proof of~\cite[Lemma~48]{Reehorst:sphere} uses~\cite[Lemma~34]{Reehorst:sphere} with $w=X_j$ and $w=X_h$, which holds for every unit vector $w$ (appendix~\ref{app:defectmero}). With $\Gamma\!\cdot\!X_j\,\Gamma\!\cdot\!X_j=1$ its limit gives $\omega_f(X_j)$ to the left of $S(X_j)F_j$ in the first term and $-\omega_f(X_h)$ to the right of $S(X_h)F_h$ in the second, where $\omega_f$ at $|X_\parallel|=1$ is the value of a smooth source on the closed ball. Since $\omega_f$ commutes with $S$, these are the replacements of $\bar\psi$ by $\bar\psi\,\omega_f$ and of $\psi$ by $-\omega_f\psi$ at the two vertices.
\end{proof}

By~\cite[Lemma~46]{Reehorst:sphere} and Lemma~\ref{lem:fermpoint}(i) the fermion lines are marked lines with $\mathsf z=\Dp+1$, the bounds $\kappa_a\geq\mathsf h+\mu_a$ and $\mathsf n_a\leq\mu_a+3r_a$ hold at every point, and the bound $\mathsf b\geq(\mathsf h-\tfrac52n_{\max})|\mathsf S|$ of appendix~\ref{app:defectmero} holds. At $p=3$ a bilinear defect point has two fermion legs and no scalar leg. We also note that a closed fermion loop through bilinear points only is a whole connected graph, since these points have no further legs, and a loop through three bilinear points vanishes, since its trace contains three gamma matrices.

\paragraph{Proof of Lemma~\ref{lem:fermregion}.} (i) We follow the proof of~\cite[Lemma~32(ii)]{Reehorst:sphere}, which bounds the integral over the parameters of the modulus of the integrand by $\int\prod d\mu\,\Omega_a^{{\rm Re}\,\kappa_a}\prod(s_{ab}^2)^{-{\rm Re}\,\mathsf z_{ab}}|\mathcal N|$. We bound a scalar product of two factors of $\mathcal N$ by the product of their lengths, using the inequality of Cauchy and Schwarz in the Gram coordinates, and a parallel component by the length of its factor. For the chord of a marked line we use $|x_a-x_b|=s_{ab}(\Omega_a\Omega_b)^{-1/2}$, and for the other factors the bound by $\Omega^{-1/2}$ at each of their points. Hence each product of $\mathcal N$ is bounded by a constant times $\prod_a\Omega_a^{-\mathsf n_a/2}\prod_{a<b}s_{ab}^{r_{ab}}$. With ${\rm Re}\,\kappa_a\geq\tfrac12\mathsf n_a$ and $\Omega_a\leq2$ the integrand is bounded by a constant times $\prod(s_{ab}^2)^{-({\rm Re}\,\mathsf z_{ab}-r_{ab}/2)}$, whose integral converges by Lemma~\ref{lem:Acand}, since its condition of convergence, as that of~\cite[Lemma~28]{Reehorst:sphere}, holds for arbitrary exponents. The theorems of Tonelli and Fubini then give the representation, as in~\cite{Reehorst:sphere}.

(ii) A set $\mathsf B$ with a bulk point has a bracket whose coefficient of $d$ is positive, which is positive for large ${\rm Re}\,d$, since $\Dp$ is bounded. A marked line between two defect points is a fermion line between bilinear points, since a marked line of a current has a bulk end, so that a set of $\hat n\geq2$ defect points has $r(\mathsf B)\leq \hat n$ and the bracket
\begin{equation*}
(\hat n-1)\,p-2{\rm Re}\,\Dp\,n(\mathsf B)-r(\mathsf B)\geq2\hat n-3-2{\rm Re}\,\Dp\,L\geq1-2{\rm Re}\,\Dp\,L>0 \, .
\end{equation*}
The conditions on $c_a$ and $\kappa_a$ hold for $\mathsf h\geq\tfrac32n_{\max}$ by the bounds above, and ${\rm Re}\,\mathsf z_{ab}>0$ for ${\rm Re}\,\Dp>0$. An exponent $z_j^+$ with ${\rm rk}'(\mathsf a^+)\geq1$ contains $q{\rm rk}'$ and is positive for large ${\rm Re}\,d$. If ${\rm rk}'(\mathsf a^+)=0$, all edges of $\mathsf a^+$ join defect points, the chords have no transverse components and $2z_j^+=-2\Dp\,n(\mathsf a^+)-2r(\mathsf a^+)+p\,{\rm rk}(\mathsf a^+)+2\sum_tb_t^+$. We split $\mathsf a^+$ into its connected components $\mathsf C$ with $V_\mathsf C$ points, for which ${\rm rk}=V_\mathsf C-1$. A component of scalar lines contributes $3(V_\mathsf C-1)\geq3$ to $p\,{\rm rk}-2r$. A component of fermion lines is a path, which contributes $V_\mathsf C-1\geq1$, or a closed loop, which contributes $V_\mathsf C-3$. For $V_\mathsf C\geq4$ this is at least one, and $V_\mathsf C=3$ does not occur. For $V_\mathsf C=2$ the loop is a whole graph whose numerator is proportional to $x_{12}\cdot x_{12}$, and each of its two chords sits in a pairing whose forest separates the two points by~\cite[eq.~(217)]{Reehorst:sphere}, so that this pairing has $b_t^+\geq1$. A pairing contains at most two linear factors, so that $\sum_tb_t^+$ is at least the number of such components. Hence we obtain $2{\rm Re}\,z_j^+\geq1-2{\rm Re}\,\Dp\,L>0$. For the exponents $z_j^-$ with empty $\mathsf S$ we have $2z_j^-=2\Dp\,n(\mathsf a^-)+2r(\mathsf a^-)+2\sum b^-$ with $b^-\geq0$, and with non-empty $\mathsf S$ the bound on $\mathsf b$ and the terms $d(2|\mathsf S_B|-\mathsf k')$ and $p(2|\mathsf S_D|-\mathsf k+\mathsf k')$, which are non-negative by \eqref{eq:Arho}, make them positive for large $\mathsf h$ and ${\rm Re}\,d$.

\paragraph{Proof of Proposition~\ref{prop:fermp3close}.} A graph with the cubic vertex, $a$ quartic and $b$ Yukawa vertices and two external fermion legs pairs all of its $3+4a+b$ scalar legs, so that $b$ is odd. For $(a,b)=(0,1)$ two legs of the cubic vertex would be paired with each other, which gives zero. For $(a,b)=(0,3)$ the only graph without a loop through one vertex and without a scaleless subgraph has the three legs of the cubic vertex on three Yukawa vertices of one fermion line. All its proper collisions have positive degree, so that its pole is simple and local. With the defect point at the origin and the middle Yukawa vertex on the unit sphere, the integrals over the two outer vertices factorise, the first of them gives $\int d^4x\,(x-e)|x|^{-2}|x-e|^{-4}=-\pi^2e$ and the last its negative, and the period of the graph is $-2\pi^6$. The graph has the overall degree $2\vep$, so that its pole is the period divided by $2\vep$, that is $-\pi^6/\vep$. With $C_\phi^3C_\psi^2=1/(256\pi^{10})$ and the six pairings of the legs this gives the counterterm $-6h_{ijk}Y^iY^jY^k/(256\pi^4\vep)$ of $M$. For $(a,b)=(1,1)$ the three legs of the cubic vertex end on one quartic vertex. We find the pole $\Box\delta/(512\pi^4\vep)$ of the cube $C_\phi^3|x|^{6-3d}$ of the propagator, so that the counterterm of the normal Laplacian is $h_{L,0,l}=h_{ijk}\lambda_{ijkl}/(512\pi^4\vep)$, and the reduction moves it into $M_0$ as $h_{L,0,l}Y^l$. In both cases the weights give $k_h+3k_Y-k_M=k_h+k_\lambda+k_Y-k_M=2$, so that Lemma~\ref{lem:vecfield} multiplies the residues by two.

\paragraph{Proof of Proposition~\ref{prop:fermp3M}.} We compute the poles at constant couplings and vanishing gauge field, where Proposition~\ref{prop:normal} applies for every $N$. Each pole comes from a collision of bulk points with one defect point, for which \eqref{eq:gramD} is the ordinary integral of dimensional regularisation over the bulk points, and we compute it in momentum space at $d=4-\vep$, where $\int d^dk\,(2\pi)^{-d}k^{-4}$ has the pole $1/(8\pi^2\vep)$. The exchange of a scalar between the two fermion legs of the bilinear point gives the term $-Y^iMY^i/(8\pi^2\vep)$ of the exponent, and the fermion self-energy the pole $Y^iY^i/(16\pi^2\vep)$ of the kinetic term, which gives $\{Y^iY^i,M\}/(32\pi^2\vep)$ through the normalisation of the two legs. The fermion loop through the bilinear point and one Yukawa vertex gives the term $-{\rm tr}\,1\,{\rm tr}(MY^i)\,\Box\phi_i|/(16\pi^2\vep)$ of the exponent, as also the pole $\pi^2/(4\vep)$ of $\int d^du\,|u|^{2-2d}$ against $\Box$ shows in position space. By Proposition~\ref{prop:normal}, with $\Box\phi|=\Lp\phi|+\hat\nabla^2\phi|$ and the bulk equation of motion $\Box\phi_i=\tfrac16\lambda_{ijkl}\phi_j\phi_k\phi_l+\bar\psi Y^i\psi$, its counterterm becomes the bilinear counterterm ${\rm tr}\,1\,{\rm tr}(MY^i)Y^i/(16\pi^2\vep)$ and the cubic counterterm ${\rm tr}\,1\,{\rm tr}(MY^l)\lambda_{lijk}/(96\pi^2\vep)$, and the overall pole of the graph with this loop, a Yukawa vertex and a line to a quartic vertex agrees with this route. The fermion loop through the bilinear point and three Yukawa vertices at vanishing external momenta gives $+{\rm tr}\,1\,{\rm tr}(MY^iY^jY^k)\phi_i\phi_j\phi_k|/(8\pi^2\vep)$, which is also the part linear in $M$ of the pole $-\tfrac12{\rm tr}\,1\,{\rm tr}(\phi_iY^i-M)^4/(16\pi^2\vep)$ of the fermion determinant with the mass matrix $\phi_iY^i-M$, and the counterterm $-{\rm tr}\,1\,{\rm tr}(MY^{(i}Y^jY^{k)})/(8\pi^2\vep)$. The weights give $k_M+2k_Y-k_M=k_M+k_Y+k_\lambda-k_h=k_M+3k_Y-k_h=1$, so that Lemma~\ref{lem:vecfield} multiplies these residues by one. An evaluation with explicit gamma matrices gives the same residues (scripts in the ancillary files). At a pseudoscalar point the exchange of a scalar between the two fermion legs contains $\gamma\!\cdot\!k\,\Gamma\,\gamma\!\cdot\!k$, whose angular average is $c_\Gamma\Gamma k^2$ with $c_\Gamma=\gamma_\mu\Gamma\gamma_\mu/(d\,\Gamma)$, and $c_1=1$ while $c_{{\rm i}\gamma_5}=-1$ in every $d$, so that this term changes its sign. The self-energy of the legs does not depend on $\Gamma$. The loops through the pseudoscalar point and one or three Yukawa vertices have an odd number of pseudoscalar points and vanish by Lemma~\ref{lem:fermp5}, and they also vanish in $d=4$, since their chords sum to zero. Hence $M_5$ neither mixes with $\Box\phi_i|$ nor feeds the other couplings at this order. We obtained the same coefficients from the defect two-point function, whose exchange, self-energy and mixing graphs have, by Lemma~\ref{lem:fermp5}, the integrands of the scalar bilinear times $-1$, $+1$ and $0$, and we checked these ratios with the trace of $d=4$.

\paragraph{Orders of the closedness test.} We count $M$ and $M_5$ together in $a_M$, and the terms with an odd power of $M_5$ in $\hb_h$ and $\hb_M$ vanish by the parity of Theorem~\ref{thm:fermp3}. A term $h^{a_h}M^{a_M}Y^b\lambda^c$ of $\hb_h$ needs $a_h+b$ odd and $a_M+b$ even, and a term of $\hb_M$ needs $a_h+b$ even and $a_M+b$ odd, since the scalar legs pair up and every closed fermion loop and the open fermion line carry an even number of propagators, the trace of an odd number of gamma matrices vanishing for vertex matrices without gamma matrices. With the counting of section~\ref{sec:fermp3} the terms of order $\vep^2$ of $\hb$ are therefore the four cross terms and terms of the forms $h^2MY$ and $M^3Y$ in $\hb_h$ and $h^3Y$ and $hM^2Y$ in $\hb_M$. The terms $M^3Y$ and $hM^2Y$ vanish, since the first has a single scalar leg for three external scalar fields and the second needs a self-contraction at the cubic point. The terms $h^2MY$ and $h^3Y$ vanish at constant couplings, since their connected graphs attach a cubic point to the rest by a single defect line, or contain the subgraph of three cubic points with one external leg, whose degree is negative, so that they contain a scaleless integral over defect points. A term of order $\vep^{1/2}$ of the second variations at constant couplings is linear in $h$, in $M$ or in $Y$ at $\vep=0$. It vanishes, since a free three-point function of the marginal operators has an odd number of scalar legs or a fermion loop through three bilinear points, and a single Yukawa vertex leaves an unpaired scalar leg or a self-contraction at a defect point. The terms of $G'-G$ are proportional to $\hb$, which starts at order $\vep^{3/2}$, so that the terms of order $\vep^2$ of $G'\hb$ are those of \eqref{eq:fermp3G} with the cross terms.

\paragraph{Proof of Proposition~\ref{prop:fermunique}.} Suppose that the flat parts differ, let $k$ be the lowest total degree in all couplings and sources, bulk and defect, at which some flat part differs, and let the highest pole of the difference at this degree be a power of $1/\vep$ times a local polynomial in the values and jets of the sources. We take the bulk couplings and the lower sources with support near the origin of the plane, and a test source $c$ of the same kind as the differing counterterm, a coupling or the relevant source of $\phi_i|$, with support at positive distance. At degree $k+1$ the part of $W-W'$ linear in $c$ is the free two-point function of the operator of $c$ with the difference of the bare sources near the origin. Indeed, a counterterm with sources near the origin and at the support of $c$ vanishes by locality. At the support of $c$ the bulk couplings vanish, so that the bare source of $c$ is $c$ itself at first order, since $L_h$, $L_M$ and $L_{M_5}$ have no term of degree one, $\bar Z=1$ at $h=g=0$, and the flat part of $F$ linear in $h$ at $g=0$ vanishes by Lemma~\ref{lem:low}(b). Counterterms of another kind pair with operators of another free dimension, of the other field content or of the other spin matrix, whose free two-point functions with the operator of $c$ vanish by the proof of Theorem~\ref{thm:fermp3}, so that they enter at degree $k+2$ or higher. Both functionals are finite, so that this term is regular, and Lemma~\ref{lem:far}(i), with $\alpha=3$ for the couplings and $\alpha=1$ for the source of $\phi_i|$, gives that the difference of degree $k$ is regular, so that this polynomial vanishes for all sources near the origin, and hence identically in the jets, which is a contradiction.

\paragraph{Proof of Proposition~\ref{prop:fermp3C}.} Statement (i) is Lemma~\ref{lem:Acand}. In the region of Lemma~\ref{lem:fermregion} every term of the representation converges, and~\cite[Lemma~26]{Reehorst:sphere} continues it with poles on the planes $z_j^\pm+\nu=0$. In the large parameters of Proposition~\ref{prop:Aline}, an exponent which vanishes identically on the line has ${\rm rk}'(\mathsf a^+)=n(\mathsf a^+)$, which excludes the edges between two defect points, since they have rank zero in $\Gamma'_\infty$, and the remaining argument is that of appendix~\ref{app:defectmero}. In the small parameters the argument uses only $\mathsf b>0$ for non-empty $\mathsf S$, which holds by the bound above. The coefficient of $\Dp$ in $z_j^+$ is $-n(\mathsf a^+)\neq0$, so that no line of poles has fixed $d$. The rest of (ii) and statement (iv) follow as in the proof of Proposition~\ref{prop:C}. The loop through two bilinear points is $\int\!\!\int_{S^3}(s^2)^{-2\Dp-1}$ up to a constant, with poles at $2\Dp+1=\tfrac32+k$. The covariance in (iii) follows from~\cite[Lemma~13 and Prop.~34]{Reehorst:sphere}, which gives the factor $\Omega_f^{\,p-2\Dp-1}$ at a bilinear point, the weight of $M_0$, and the rotations act as in Proposition~\ref{prop:C}.

For the gauge invariance we follow the proof of~\cite[Prop.~35]{Reehorst:sphere}. By Lemma~\ref{lem:fermpoint}(iii), with $S=1$, the bilinear vertex satisfies the pointwise identity of~\cite[eq.~(319)]{Reehorst:sphere} with $\delta M=[M,\omega_f]$ and no current term, and~\cite[Lemmas~47 and~48]{Reehorst:sphere} hold when the neighbours of the bulk point $X_0$ of the vertex of the fermion current on its loop are bilinear defect points, with limits which give the rotation of $M$. \cite[Lemma~49]{Reehorst:sphere} uses the representation by Schwinger parameters with the independent exponent $\Dp'$ of the line $e_0$ and the property~\cite[eq.~(240)]{Reehorst:sphere}, which here is Proposition~\ref{prop:Aline}(iv). The line $e_0$ has the bulk end $X_0$, so that the sets of defect points alone are those of Lemma~\ref{lem:fermregion}, and the region $0<{\rm Re}\,\Dp<1/(2L)$, $0<{\rm Re}\,\Dp'<1$ with ${\rm Re}\,d$ large applies, with $e_0$ not marked. In Proposition~\ref{prop:Aline}(iv) the vanishing of the coefficient of $d$ again excludes the edges between defect points, for small parameters we take $\mathsf h>\tfrac52n_{\max}+2$, and at a bilinear end of $e_0$ the bounds hold by Lemma~\ref{lem:fermpoint}(ii). The contact terms at scalar legs of defect points are those of appendix~\ref{app:defectmero}, so that~\cite[Prop.~35]{Reehorst:sphere} holds with the bilinear defect vertices.

With pseudoscalar points each term is, by Lemma~\ref{lem:fermp5}, a constant times a term with $M_5$ at scalar bilinear points, which gives Lemma~\ref{lem:fermregion}, statements (i), (ii) and (iv), the covariance, the rotations, the reflection and the vanishing of the terms with an odd number of pseudoscalar points. For the reality we use that the sum of a loop with scalar points and its reverse is real, and that the sign of Lemma~\ref{lem:fermp5} is real and the same for both orientations. For the gauge invariance Lemma~\ref{lem:fermpoint}, with $S(X)={\rm i}\,\Gamma\!\cdot\!X$, gives the pointwise identity of~\cite[eq.~(319)]{Reehorst:sphere} with $\delta M_5=[M_5,\omega_f]$, \cite[Lemmas~47 and~48]{Reehorst:sphere} with the rotation of $M_5$ and the bounds at a pseudoscalar end of the line $e_0$, and the rest is the proof for scalar points.

\paragraph{Lines in four-fermion bulks.} We prove statements (i), (ii) and (iv) of Proposition~\ref{prop:C} and the covariance and the rotations in (iii) for $p=1$, the vertex $\bar\psi M\psi|$ and the bulk vertices of~\cite[app.~O]{Reehorst:sphere}. Every line is a fermion line with the exponent $n_{ab}(\Dp+1)$, all lines are marked, and each chord occurs once in a scalar product over all $d$ components~\cite[Lemma~75]{Reehorst:sphere}. A four-fermion point has four chords and the factor $\Omega^2$ of~\cite[Lemma~76]{Reehorst:sphere}, and a defect point has two lines and satisfies Lemma~\ref{lem:fermpoint}(i) with $S=1$, so that $\kappa_a\geq\mathsf h+\mu_a$ and $\mathsf n_a\leq\mu_a+3r_a$ hold at every point, with $n_{\max}\geq4$. The lines between defect points form vertex-disjoint paths, or a single loop through defect points only, which is then the whole graph. We find that Lemma~\ref{lem:Acand} and Lemma~\ref{lem:Aschw} hold as stated. We take the region $-1<{\rm Re}\,\Dp<-\tfrac14$ with ${\rm Re}\,d$ large and the exponent $\mathsf h>\tfrac52n_{\max}+L+2$ of the sources, where $L$ is the number of lines. There we find that the brackets of the paths, $\hat n-1-l(2{\rm Re}\,\Dp+1)$, and of a loop through $\hat n\geq2$ defect points, $-1-2\hat n\,{\rm Re}\,\Dp$, are positive. In \eqref{eq:Aexp} an exponent $z_j^+$ whose edges all join defect points has a real part bounded below by $\tfrac12l(1-2{\rm Re}\,\Dp)$ for a forest of $\Gamma_\infty$~\cite[eq.~(243)]{Reehorst:sphere}, and by $\tfrac12(-1-2V{\rm Re}\,\Dp)$ for a loop through $V$ defect points, since each of its chords sits in a pairing with $\mathsf b\geq1$. An exponent $z_j^-$ without bulk points in $\mathsf S$ is positive for large $\mathsf h$. In the proof of Proposition~\ref{prop:Aline}(i) we note that a set $\mathsf a^+$ on which the exponent vanishes on the line has ${\rm rk}'(\mathsf a^+)=n(\mathsf a^+)$, which excludes edges between defect points, so that each of its edges has a bulk end, and the argument of the proposition applies. The remaining steps of the proof of Proposition~\ref{prop:C} apply without change, and no integration by parts is needed, since the vertex of the current has no derivatives. A line of poles of fixed $\Dp$ comes from edges between defect points. For a path, whose kernel is odd in each of its edge vectors, so that the order of the Taylor term is at least the number of edges, it crosses the line $\Dp=\tfrac12(d-2)$ at $d\geq3$, and for a loop through $V$ defect points, which needs an even $V$, at $d=(V-1+2m)/V$ with an integer $m$, which is not an integer. For $V=2$ the integral $\int\!\!\int(s^2)^{-2\Dp-1}$ over $S^1\times S^1$ equals $(2\pi)^2\,\Gamma(-1-4\Dp)/\Gamma(-2\Dp)^2$, with poles at $\Dp=-\tfrac14+\tfrac12k$. We obtain the covariance from the chart identity of~\cite[Lemma~76]{Reehorst:sphere} at every point, with the weight $p-2\Dp-1$ of $M_0$, which is $2-d$ on the line, and the rotations as in the proof of Proposition~\ref{prop:C}, since the traces are polynomials in the scalar products of the chords.

\paragraph{Proof of Proposition~\ref{prop:twoexp}.} In the region $0<{\rm Re}\,\Dp<1/(2L)$, $-\tfrac12<{\rm Re}\,\Delta_\psi<0$ with ${\rm Re}\,d$ large, the bracket of a set of $\hat n\geq2$ defect points is $2(\hat n-1)-2\Dp\,n_s-2\Delta_\psi n_f>0$, where $n_s$ and $n_f$ count its scalar and fermion lines and each fermion line is counted with $\mathsf z-\tfrac12$, as in Lemma~\ref{lem:fermregion}(i), whose proof holds for $p=2$ and independent exponents. At a bilinear point $\kappa_j\geq\mathsf h+\mu_j$ and $\mathsf n_j\leq\mu_j+3r_j$ by Lemma~\ref{lem:fermpoint}(i). A pairing contains at most two chords, and a pairing which contains the chord of a line between defect points has $b_t^+\geq1$, so that $2{\rm Re}\,z_j^+\geq2\,{\rm rk}-2{\rm Re}\,\Dp\,n_s-2{\rm Re}\,\Delta_\psi n_f>0$ for the edges between defect points, and the other exponents are positive as in the proof of Lemma~\ref{lem:fermregion}. The condition ${\rm Re}\,q>n-1$ and the positivity of the brackets are linear in the real parts and define a convex set, on which the integral \eqref{eq:gramD} over the points converges absolutely by Lemma~\ref{lem:Acand}. This set contains the region above, where the integral equals the representation by Schwinger parameters, and the region ${\rm Re}\,\Dp,{\rm Re}\,\Delta_\psi<-2$ with ${\rm Re}\,d$ large. In the latter region the integral over the points on the plane $\Delta_\psi=\Dp+\tfrac12$ is the integral with one exponent, and hence the continuations with one and with two exponents agree. On the line $\Delta_\psi+\tfrac12=\Dp+1$, so that every exponent of \eqref{eq:Aexp} restricted to the line equals the exponent of the analysis with one parameter, and the proof of Proposition~\ref{prop:Aline} applies without change. The plane $\Delta_\psi=\Dp+\tfrac12$ lies on no hyperplane of poles, since the hyperplanes of poles lie among the candidates of Lemma~\ref{lem:Acand} with independent exponents, in which the coefficients of $\Dp$ and $\Delta_\psi$ are $-2$ times the numbers of scalar and of fermion lines within the sets of the partition and have the same sign, and no hyperplane of poles has fixed $d$. The covariance and the rotations are identities of the continuation, as in Proposition~\ref{prop:fermp3C}, with the weight $d-m'\Dp-2\Delta_\psi$ of a vertex with $m'$ scalar and two fermion legs. For the gauge invariance we use Lemma~\ref{lem:fermmleg} for the bulk vertices and Lemma~\ref{lem:fermpoint}(iii), with $S=1$, for the bilinear points. The identities of~\cite[Lemmas~47 and~48]{Reehorst:sphere} are proved where every term converges absolutely, also with fermion lines between defect points, and extend by the uniqueness of the continuation. \cite[Lemma~49]{Reehorst:sphere} concerns one function at a time and needs only a region in which its representation by Schwinger parameters converges, and at the bilinear ends of $e_0$ the bounds hold by Lemma~\ref{lem:fermpoint}(ii). The line $e_0$ without its chord carries $(s^2)^{-\Delta_\psi'}$, the Dirac operator gives the factor $d-1-2\Delta_\psi$, which equals $d-2\Delta_\psi'$ on the plane $\Delta_\psi'=\Delta_\psi+\tfrac12$, and the contact limit sits on $d=2\Delta_\psi'$. Hence the proof of~\cite[Prop.~35]{Reehorst:sphere} goes through with four variables, in the region above with $0<{\rm Re}\,\Delta_\psi'<1$, at a point of the line which lies on none of the finitely many hyperplanes of poles of the functions involved at the given order. \qed

\subsection{Reflection-odd bilinears}
\label{app:fermodd}

In this subsection we prove Corollary~\ref{cor:fermodd}, with the notation and the conventions of appendix~\ref{app:fermlines}.

\paragraph{Proof of Corollary~\ref{cor:fermodd}.} We go through the proof of Theorem~\ref{thm:fermp3} and list the changes. By Lemma~\ref{lem:fermpoint}(i), with $S_0=\Gamma_\parallel$, a point of $u_T$ or $u_V$ gives the same power of $\Omega$ as a scalar point and its two chords as linear factors, and in the trace the vectors of $\Gamma_\parallel$ pair with the chords and the one-forms and give their parallel components. The bounds of the proof of Lemma~\ref{lem:fermregion} estimate a parallel component by the length of its factor, and Lemma~\ref{lem:Aschw} pairs the parallel components as it pairs the parallel parts of a scalar product, so that in the step of the large parameters of Proposition~\ref{prop:Aline} the difference of a marked line again sits in a pairing. A loop through three defect points vanishes, since its chords lie in the plane and sum to zero and its vertex matrices are invariant under the rotations of the plane, so that its trace is a multiple of the determinant of three linearly dependent vectors. A loop through two defect points has a numerator proportional to $x_{12}\cdot x_{12}$, since for tangential $x$ the matrix $\gamma\!\cdot\!x$ commutes with $\gamma_\parallel$ and anticommutes with $\gamma_5\gamma_\parallel$, and the loops through two points of different kinds vanish. Hence Lemma~\ref{lem:fermregion} and statements (i), (ii) and (iv) of Proposition~\ref{prop:fermp3C} hold with these vertices. For the gauge invariance Lemma~\ref{lem:fermpoint}(ii) and~(iii), with $S_0=\Gamma_\parallel$, give the pointwise identity of~\cite[eq.~(319)]{Reehorst:sphere}, \cite[Lemmas~47 and~48]{Reehorst:sphere} with the rotation of $u_T$ and $u_V$, and the bounds at an end of the line $e_0$. A flat inversion $x'=x/x^2$ gives $\gamma\!\cdot\!(x'_i-x'_j)=-\gamma\!\cdot\!x_i\,\gamma\!\cdot\!x_{ij}\,\gamma\!\cdot\!x_j/(x_i^2x_j^2)$, so that it conjugates the vertex matrix at $x_i$ by $\gamma\!\cdot\!x_i$ and multiplies each chord by $-1$. At a point of the plane this conjugation leaves $\gamma_\parallel$ invariant and changes the sign of $\gamma_5$ and of $\gamma_5\gamma_\parallel$, and it maps a current vertex to minus the vertex of the transformed one-form. With the parity of the number of gamma matrices in a non-vanishing trace, a loop therefore changes by $(-1)^{n_T+n_V}$, where $n_T$ and $n_V$ are the numbers of its points with the vertices of $u_T$ and of $u_V$. A special conformal transformation is the product of two inversions and a translation, which leaves the loops invariant, and so do the rotations of $X_\parallel$, while a reflection $R$ of $X_\parallel$ with $\det R=-1$ maps $\Gamma_\parallel$ to $-\Gamma_\parallel$, and the trace is invariant under ${\rm O}(d+1)$. On $S^d$ the identity component of the conformal maps which preserve $S^p$ is generated by the rotations, under which $\Gamma_\parallel$ and the trace are invariant, and by the boost along $P$, which is the dilatation of the chart. Hence statement (iii) holds for the conformal maps in the identity component and the rotations, which is what Proposition~\ref{prop:covrot} uses, and the bare functional is invariant under the map $\tilde R$ which pulls back all sources by $R$ and changes the sign of $(u_T,u_V)$.

For the reality we note that the trace~\cite[eq.~(84)]{Reehorst:sphere} has real coefficients and is invariant under the reversal of the order of the vectors. Let the vertex matrices of a closed loop be $c\,\Gamma_\ell\otimes F$, with $\Gamma_\ell$ a product of $\ell$ mutually orthogonal unit vectors, $F$ a hermitian flavour matrix and a complex number $c$. The reversal of $\Gamma_\ell$ gives $(-1)^{\ell(\ell-1)/2}$, the chords of the reversed loop change sign, the adjoint of the antihermitian matrix of a current vertex gives $-1$, and a non-vanishing trace has an even number of vectors, so that the loop with the reversed orientation is the complex conjugate of the loop when $\bar c/c=(-1)^{\ell(\ell+1)/2}$ at every vertex. The vertices of $u_T$ and $u_V$ have $\ell=3$ and $\ell=4$ with $c=1$, since $\Gamma_\parallel\Gamma\!\cdot\!Y$ is up to a sign the product of an orthonormal basis of the tangent space of $S^3$ at $Y$, the pseudoscalar vertex has $\ell=1$ and $c={\rm i}$, and the scalar and Yukawa vertices have $\ell=0$. Hence each term of the bare functional is real for real $\lambda$ and hermitian $Y^i$, $M$, $M_5$, $u_T$ and $u_V$. At $h=g=0$ the two new operators are restrictions of primaries of the free bulk, with the two-point functions \eqref{eq:fermodd}, and their two-point functions with the other marginal operators vanish, since a mixed trace has an odd number of gamma matrices or of factors $\gamma_5$. Hence Property~\ref{c:twopt} holds with an invertible and indefinite $c_0(0)$. The proofs which we follow use $c_0(0)$ only through its invertibility, apart from the properties $\bar Z=1$ at $h=g=0$ and the absence of a term of $L_h$ linear in $h$ at $g=0$, which are part of the bare form. A coupling of a tangential vector, form or traceless symmetric tensor bilinear, and the restricted currents in Lemma~\ref{lem:rot}, stay zero as in Proposition~\ref{prop:fermtensors}(ii). The only invariant tensor of the defect other than the metric is the Levi-Civita tensor, of rank three, and no vector, two-form or traceless symmetric tensor can be built from it and scalar couplings without derivatives. Property~\ref{c:tensor} holds as in the proof of Theorem~\ref{thm:fermp3}, since Proposition~\ref{prop:fermtensors}(i) and the proof of Proposition~\ref{prop:tensors}(iii) do not use the reflection along the defect.

For the symmetries, the proof of Proposition~\ref{prop:fermunique} uses only the invertibility of the free two-point matrix, so that the bare sources of the sources transformed by $\tilde R$ are the transformed bare sources. A non-vanishing trace has an even number of factors $\gamma_5$, so that the bare functional is invariant under $(M_5,u_V)\to-(M_5,u_V)$. In flat space a closed loop carries one chord for each vertex and in addition one vector for $M_5$, three for $u_T$, four for $u_V$ and the one-form for a current. The number of its vectors is even, so that with the parity of $n_{M_5}+n_V$ in each loop $n_Y+n_M+n_{M_5}$ is even in each loop, where $n_Y$, $n_M$ and $n_{M_5}$ count its vertices of the three kinds. The scalar legs pair up, so that $n_Y+n_h+n_s$ is even in each term, with $n_s$ the number of vertices of the source of $\phi_i|$, and hence $n_h+n_s+n_M+n_{M_5}$ is even, so that the bare functional is invariant under $(h,s,M,M_5)\to-(h,s,M,M_5)$. By Proposition~\ref{prop:fermunique} the counterterms are covariant under the three maps, and by Lemma~\ref{lem:vecfield} so is the vector field.

For the density we write $\cX_D=\cX_D^++\cX_D^-$ with $\cX_D^\pm$ even and odd under $\tilde R$. The argument of Lemma~\ref{lem:reflection}(ii) with $\tilde R$ in place of $R$ gives that the integral of $\cX_D^-$ vanishes in flat space for all sources, and a term of $\cX_D^+$ without the Levi-Civita tensor vanishes for odd $p$ by the count of Lemma~\ref{lem:parity}(i), as in that proof. The remaining terms contain $\epsilon^{abc}$ once and are odd in $(u_T,u_V)$, since $\epsilon^{abc}$ changes its sign under $R$. Their indices are carried by derivatives along the plane of the couplings $\mathsf g=(h,M,M_5,u_T,u_V,g|)$ and by the restricted gauge field, since a factor of a relevant source, of $\sM|$ or of a normal derivative raises the dimension above three. Hence the integral of $\cX_D$ in flat space is $E=\int\mathsf w$, with a local three-form $\mathsf w$ in $\mathsf g$, the restricted gauge field and their first derivatives along the plane, with pure-pole coefficients, which at $a=0$ is a combination of the three-forms $d\mathsf g^I\wedge d\mathsf g^J\wedge d\mathsf g^K$ with coefficients which are functions of $\mathsf g$, since a second derivative of one coupling is symmetric. The functional $E$ does not depend on the metric, and it is gauge invariant, since the bare functional is gauge invariant and $W$ is finite, so that its gauge variation is a finite pure pole and vanishes. Under the Weyl variation the couplings change by $\sigma\hb$ and the restricted gauge field by $\sigma\tilde\rho_\alpha D_ag^\alpha$ up to a background gauge transformation, and after an integration by parts $\delta_\sigma E=\int\sigma\mathsf A$ with a local three-form $\mathsf A$, which is unique and gauge invariant. By its dimension it is $\tfrac16\mathsf Q'_{IJK}(\mathsf g)\,D\mathsf g^I\wedge D\mathsf g^J\wedge D\mathsf g^K+\mathsf P'_I(\mathsf g)\cdot f\wedge D\mathsf g^I$, with the field strength $f$, since $\epsilon^{abc}D_aD_bG$ is a multiple of $f$ and $\epsilon^{abc}D_af_{bc}=0$. We apply the flat Ward identity \eqref{eq:flatWI} to $W-W|_{h=0}$ with $\sigma=2b\cdot x$ and $b$ along the plane. Its left-hand side is finite, since $W$ is finite and the coefficients of the variations are regular, by Proposition~\ref{prop:flat} for the defect couplings and the source of $\phi_i|$, whose proof uses only sources with disjoint supports, and by Hypothesis~\ref{hyp:bulk}(a) for the bulk sources. Its right-hand side is $\delta_\sigma E$, since the integral of $\cX_D^-$ vanishes for all sources and $E$ is invariant under the diffeomorphisms of the plane which preserve its orientation. Hence $\int x_1\mathsf A^{\rm pole}=0$ for all sources, where $\mathsf A^{\rm pole}$ is the pole part taken coefficient by coefficient. We take $\mathsf g$ of compact support and equal to $\mathsf g_0+tz$ on a large ball, and $a=t\alpha$, with a constant $\mathsf g_0$, $z$ and $\alpha$ supported in the ball, $r\geq0$ supported in the ball with $\int r>0$ and $\vartheta$ equal to one on the support of $r$ and supported in the ball. At order $t^2$, with $z=x_3\vartheta\,\mathsf v_I$ for a basis element $\mathsf v_I$ of the couplings and $\alpha=r\,dx_2\,T_A$ for a basis element $T_A$ of the Lie algebra, only $\mathsf P'$ contributes, and the integral is $-\mathsf P'_{I,A}(\mathsf g_0)\int r$. At order $t^3$, with $\alpha=0$ and $z=r\,\mathsf v_I+x_2\vartheta\,\mathsf v_J+x_3\vartheta\,\mathsf v_K$, only $\mathsf Q'$ contributes, and the integral is $-\mathsf Q'_{IJK}(\mathsf g_0)\int r$ for distinct $I$, $J$, $K$. Hence $\mathsf A^{\rm pole}=0$, and $\mathsf A$ is regular.

On a background $\Omega^2\delta$ of $\cB$ we set $F''=F_D+E$. The path of the proof of Proposition~\ref{prop:fin}, with $\sigma=-\log\Omega$ and with vanishing reference bare sources by Hypothesis~\ref{hyp:defect}(b), and $F^{\rm fl}_D=W_D-E$ in flat space give $F''[\Omega^2\delta;\chi]=W_D[\check\chi]+E[\chi]-E[\check\chi]=W_D[\check\chi]+\int_0^1dt\int\log\Omega\,\mathsf A(\chi_t)$, where $\chi$ stands for all sources, $\check\chi$ for the flat sources at the end of the path and $\chi_t$ for the sources along it. The last term is regular, so that $F''$ is finite on the backgrounds. On $S^d$ we set $F''=F_D+E$ with $E$ evaluated on $S^3$, which in the chart is $E$ of the flat sources, since the chart preserves the orientation, and the localisation and the expansion around constant sources of the proof of Proposition~\ref{prop:fin} apply to $F''$. At $a=0$ the functional $E$ is of third order in the variations of $\mathsf g$ around a constant, and it does not depend on the relevant sources, so that $F_D=F''-E$ has a regular value and regular first and second variations in the couplings and the relevant sources, which is Property~\ref{c:fin}. The second variations in the gauge field are not covered, since the terms of $\mathsf w$ with the field strength $f$ contribute to them, and the gradient formula does not use them. With these changes the proof of Theorem~\ref{thm:fermp3} applies, with $F_D=W^\flat_D$, and Proposition~\ref{prop:low} with $\varpi_3=-\tfrac{\pi^2}2$, block by block for the two weights, gives \eqref{eq:fermoddG}.

For the coordinates $(h,M,M_5,M_T,M_V)$ we use that the vector field is covariant under the map $(u_T,u_V)\to-(u_T,u_V)$, so that pulling back the gradient formula by this map gives a second potential and inner product, and the averages of the two pairs satisfy the formula, are regular and have the term of order zero \eqref{eq:fermoddG}, which is covariant under this map. At a zero of the vector field the value of the potential is unchanged, since $\cW_F$ at constant couplings is invariant under $\tilde R$, which maps constant sources to constant sources. The potential is a power series with real coefficients in the real coordinates of the couplings and even in $(u_T,u_V)$, so that a monomial of degree $m$ in $(u_T,u_V)$ gives ${\rm i}^m$ with even $m$ after the substitution, and the potential is real in the new coordinates. The components of the vector field along $M_T$ and $M_V$ are $-{\rm i}$ times those along $u_T$ and $u_V$, which are odd in $(u_T,u_V)$, and the other components are even, so that all are real. We write the inner product in the new coordinates as $J^{\rm T}G'J$, with $J$ the multiplication by ${\rm i}$ on $(M_T,M_V)$. Its block along $(M_T,M_V)$ is $-1$ times a series even in $(u_T,u_V)$, and its mixed blocks are ${\rm i}$ times series odd in $(u_T,u_V)$, so that all blocks are real, and ${\rm tr}(u_Tu_T')=-{\rm tr}(M_TM_T')$ gives the term of order zero.

\section{Derivation of the Weyl consistency conditions}
\label{app:relations}

In this appendix we prove Lemma~\ref{lem:rel}. We work on the unit sphere at vanishing relevant sources and gauge field, with the bulk at $g_*$, and with defect couplings $h_c+\delta h$. At $g_*$ the bulk couplings do not vary, the bulk relevant sources stay zero by Hypothesis~\ref{hyp:bulk}(b), and the indices run over the defect couplings. The gauge field does not vary, since its variation $\sigma\tilde\rho_\alpha D_\mu g^\alpha$ of section~\ref{sec:bare} vanishes at constant couplings and $a=0$, and the only rotation is the constant $\xi_*$ inside $\hb$ and $\Ups$. Using that the terms which vary $\Ups$ multiply $s=0$, the commutator $[\bW_1,\bW_\sigma]s=0$ gives
\begin{equation}
\bW_1\cV_\sigma-\bW_\sigma\cV_1+(y-\Ups)\cV_\sigma-\sigma(y-\Ups)\cV_1+\cZ_\sigma[\delta^{\rm W}_1s']-\cZ_1[\delta^{\rm W}_\sigma s']=0 \, ,
\label{eq:comm}
\end{equation}
with $\Ups$ taken at the point $h(x)$, as in~\cite[eq.~(48)]{Reehorst:sphere}. We write $\bW_\sigma=\delta^{\rm met}_\sigma+D_{\sigma\hb}$, where $\delta^{\rm met}_\sigma$ is the variation of the metric and $D_{\sigma\hb}$ the variation of the couplings by $\sigma\hb(h(x))$, which acts on the functions $\vk$, on the coefficients of $\sL$ and $\sQ$, and on their arguments. We use four rules. First, $\cV_\sigma$ has dimension $y$, so that $\delta^{\rm met}_1\cV_\sigma=-y\cV_\sigma$. Second, for a harmonic $\sigma$ the metric variation is $\cL_v\gamma_{\mu\nu}$ with $v$ tangent to $S^p$ (Lemma~\ref{lem:ckv}), so that on a covariant scalar $E$ of the defect it acts as $\delta^{\rm met}_\sigma E=v\cdot\pr E-D_{v\cdot\pr h}E$, and $\int_{S^p}v\cdot\hat\nabla E=-p\int_{S^p}\hat\sigma E$. Third, the facts on the sphere of section~\ref{sec:spheredata}. Fourth, $\sL_a[1;\cdot]$ is self-adjoint on $S^p$ with constant coefficients, so that $\sL_a[1;\hat\sigma]=-\ell_{{\rm c}a}\hat\sigma$.

\paragraph{Zeroth order.} At constant couplings each term of \eqref{eq:comm} is $\sigma$ times a constant. The first and third terms give $-\sigma(\hb\cdot\pr-\Ups)\kh$, since $\sL[\sigma;\hb]$ vanishes for constant $\hb$. In the second term the metric variation vanishes, since $\cV_1$ is a constant on the round sphere and is transported into itself, and $D_{\sigma\hb}\cV_1=-\sigma\hb\cdot\pr\kc-\sL_a[1;\sigma\hb^a]=-\sigma\hb\cdot\pr\kc+\sigma\ell_{{\rm c}a}\hb^a$ by the fourth rule. The fourth term gives $\sigma(y-\Ups)\kc$. The terms with $\cZ$ are $\sigma$ times a linear map applied to $\vk'$, since $\delta^{\rm W}_1s'=-\vk'$ and $\delta^{\rm W}_\sigma s'=-\sigma\vk'$ at constant couplings. Collecting,
\begin{equation*}
-(\hb\cdot\pr-\Ups)\kh+\hb\cdot\pr\kc-\ell_{{\rm c}a}\hb^a+(y-\Ups)\kc+\cY\cdot\vk'=0 \, ,
\end{equation*}
which is \eqref{eq:R1}.

\paragraph{First order.} We set $\delta h=fe_a$ and integrate \eqref{eq:comm} over $S^p$ with the weight one, keeping the terms linear in $f$. All of them are multiples of $\int\hat\sigma f$, and we give the coefficients term by term.
The first and third terms, $(D_{\hb}-\Ups)\cV_\sigma$, give $-\pr_a[(\hb\cdot\pr-\Ups)\kh]+[(\tL-\Ups)\lh]_a$. Here $\tL$ collects $\hb\cdot\pr$ acting on the coefficients of $\sL_a$ and $\pr_a\hb^b$ from the argument $\hb(h_c+f)$, while $\sQ[\sigma;\hb,f]$ vanishes for constant $\hb$.

The metric part of the second term is $-v\cdot\pr\,\sL_a[1;f]+\sL_a[1;v\cdot\pr f]$, by the second rule. Its integral is $-p\,\ell_{{\rm c}a}$, since the integral of $\sL_a[1;\cdot]$ vanishes. With the minus sign of \eqref{eq:comm} it contributes $+p\,\ell_{{\rm c}a}$.

The coupling part of the second term, with its minus sign, gives $\pr_a(\hb\cdot\pr\kc)-\hb\cdot\pr\ell_{{\rm c}a}-\pr_a\ell_{{\rm c}b}\hb^b+2\cM_{ab}\hb^b$. The second term comes from the coefficients of $\sL_a[1;\cdot]$ at $h_c+\sigma\hb$, the third from the coefficients of $\sL_b[1;\cdot]$ at $h_c+f$ acting on $\sigma\hb^b$ by the fourth rule, and the last from $\sQ$ with one argument $\sigma\hb$. The term $\sL_b[1;\sigma f\pr_a\hb^b]$ integrates to zero.

The fourth term gives $(y-\Ups)(\pr_a\kc-\ell_{{\rm c}a})-\pr_a\Ups\,\kc$.
Differentiating \eqref{eq:R1} without the terms $\cY$ gives $-\pr_a[(\hb\cdot\pr-\Ups)\kh]=-y\pr_a\kc+\pr_a\ell_{{\rm c}b}\hb^b+\ell_{{\rm c}b}\pr_a\hb^b-\pr_a(\hb\cdot\pr\kc)+\pr_a(\Ups\kc)$. Inserting this in the contribution of the first and third terms, the terms with $\kc$ cancel against the contributions of the coupling part of the second term and of the fourth term, and so do the terms with $\pr_a\ell_{{\rm c}b}\hb^b$. The remaining terms are
\begin{equation*}
\ell_{{\rm c}b}\pr_a\hb^b+[(\tL-\Ups)\lh]_a+(p-y+\Ups)\ell_{{\rm c}a}-\hb\cdot\pr\ell_{{\rm c}a}+2\cM_{ab}\hb^b \, ,
\end{equation*}
which equals $2\hP^{(y)}{}_a{}^b\ell_{{\rm c}b}+[(\tL-\Ups)(\lh-\lc)]_a+2\cM_{ab}\hb^b$, by $\tL\lc=\hb\cdot\pr\lc+\pr\hb\,\lc$. This is \eqref{eq:R2} without lower sources.

\paragraph{Lower sources.} At $s'=0$ the lower sources enter \eqref{eq:comm} only through $\cZ_\sigma[\delta^{\rm W}_1s']-\cZ_1[\delta^{\rm W}_\sigma s']$, since the terms $\sQ$ are of degree two in $s'$. At first order the argument is $-f\pr_a\vk'-\sL'_a[\cdot;f]$, and the coefficients of $\cZ$ at $h_c+f$ multiply $\vk'$. Integrated with the weight one, $\cZ_\sigma[F]$ gives a number times $\int\hat\sigma F$, since $\hat\sigma$ is an eigenfunction of the transposed operator, and $\cZ_1[F]$ gives its term without derivatives times $\int F$. Hence these terms are linear combinations of $\pr_a\vk'$, $\vk'$, $\ell'_{{\rm c}a}$ and $\ell'_{{\rm h}a}$ with regular coefficients determined by $\cZ$, and in the scheme of the lower sources $\ell'_{\rm h}=0$. This gives the last three terms of \eqref{eq:R2}. The coefficients of these maps are polynomials in the regular coefficients of $\cZ_\sigma$ and their derivatives, so that the maps are regular.

We checked \eqref{eq:R1} and \eqref{eq:R2} without lower sources by a brute-force computation of the first-order Weyl variations of every structure, without the transport rule, for symbolic $p$, for $y=2$, and for $y=4$ with fourteen structures for one coupling and six for two couplings (appendix~\ref{app:checks}). Replacing $p-y$ by $p-y+1$, dropping $\Ups$ or dropping $\cM$ makes the check fail.

\section{Proof of the cohomology lemma}
\label{app:coh}

In this appendix we prove Lemma~\ref{lem:coh}. We write a background of $\cB$ as $e^{2\omega}\delta_{\mu\nu}$, with $\omega$ a function of $x_\parallel$ and $|x_\perp|^2$. The classical variation shifts $\omega$ by $\sigma$ and keeps $\cB$. For a covariant scalar $Q$ of dimension $y$ we set $\tilde Q=e^{y\omega}Q$ and $\tilde s_t=e^{y_t\omega}s_t$. The Christoffel symbols are linear in $\pr\omega$, the curvature with lower indices is polynomial in $\pr\omega$ and $\pr^2\omega$, and each inverse metric is $e^{-2\omega}\delta$, so that a complete contraction of dimension $y$ contains $e^{-y\omega}$ in total. Hence $\tilde Q$ is a polynomial in the flat derivatives $\pr^k\omega$ with $k\geq1$ and in the flat jets of the couplings and of the $\tilde s_t$. Under $\omega\to\omega+\sigma$ at fixed $\tilde s_t$ we have $\delta_\sigma\tilde Q=e^{y\omega}(\delta^{\rm cl}_\sigma+y\sigma)Q$. The jets at a point of the defect of the functions $\omega$ and $\sigma$ of the class are arbitrary jets invariant under the rotations of the normal directions. The cocycle condition and the identities below are therefore polynomial identities in these jets, and we also use them for the jets of functions outside the class, such as a constant $\sigma$ and the conformal factor of a conformal map of flat space. We proceed in five steps.

\paragraph{No undifferentiated $\sigma$.} For $\sigma'=1$ we have $\delta^{\rm cl}_1C_\sigma=-yC_\sigma$ by dimension, so that the cocycle condition gives $(\delta^{\rm cl}_\sigma+y\sigma)C_1=0$. Thus $\delta_\sigma\tilde C_1=0$ for all $\sigma$, and integrating along $t\omega$ with $0\leq t\leq1$ gives $\tilde C_1[\omega]=\tilde C_1[0]$, the flat value for $\sigma=1$, which is part of the visible part and vanishes. The terms of $C_\sigma$ without derivatives of $\sigma$ are $\sigma C_1$, so that every term of $\tilde C_\sigma$ contains $\pr^k\sigma$ with $k\geq1$.

\paragraph{Local primitive.} The cocycle condition states that $\tilde C_\sigma[\omega]$ is a closed one-form on the affine space of functions $\omega$, $\delta_{\sigma'}\tilde C_\sigma=\delta_\sigma\tilde C_{\sigma'}$. Let $\tilde C^{(n)}$ be its part of degree $n$ in $\omega$, which is closed by itself, and set $\tilde K=\sum_n\tilde C^{(n)}_\omega[\omega]/(n+1)$. By closedness and homogeneity $\delta_\sigma\tilde C^{(n)}_\omega[\omega]=(n+1)\tilde C^{(n)}_\sigma[\omega]$, so that $\delta_\sigma\tilde K=\tilde C_\sigma$. By the first step $\tilde K$ contains only $\pr^k\omega$ with $k\geq1$, so that it is a polynomial of the same kind as $\tilde Q$, and $\tilde K[0]=0$. We set $K=e^{-y\omega}\tilde K$, which satisfies $(\delta^{\rm cl}_\sigma+y\sigma)K=C_\sigma$ and vanishes for $\omega=0$.

\paragraph{Covariance.} Let $\mathrm{Conf}_D$ be the connected group generated by the translations and rotations along the defect, the rotations of the normal directions, the dilatations and the special conformal transformations with parameter parallel to the defect, acting locally near the defect. An element $f$ preserves $\cB$ and the class of the sources, since the special conformal maps with parallel parameter change $x_\perp$ by a factor which depends on $x_\parallel$ and $|x_\perp|^2$ only. We write $f^*(e^{2\omega}\delta)=e^{2\omega_f}\delta$ with $\omega_f=\omega\circ f+\log\Omega_f$, where $\Omega_f$ is the conformal factor of $f$, and the sources are pulled back with their weights. The cocycle is covariant, $C_{\sigma\circ f}[f^*\gamma]=f^*C_\sigma[\gamma]$. We set $E[\gamma]=K[f^*\gamma]-f^*K[\gamma]$. A variation of $\omega$ by $\sigma$ varies $\omega_f$ by $\sigma\circ f$, so that the second step and the covariance of $C$ give $(\delta^{\rm cl}_\sigma+y\,\sigma\circ f)E=C_{\sigma\circ f}[f^*\gamma]-f^*C_\sigma[\gamma]=0$. Integrating along $t\omega$ as in the first step we find $E[e^{2\omega}\delta]=e^{-y\,\omega\circ f}E[\delta]$, and $E[\delta]=K[\Omega_f^2\delta]$, since $K$ vanishes on flat backgrounds with arbitrary sources. We compute $\tilde K[\log\Omega_f]$ by integrating $\delta\tilde K=\tilde C$ along a path $f_\tau$ in $\mathrm{Conf}_D$ from the identity to $f$, on which all metrics $f_\tau^*\delta$ are flat. When $f_{\tau+d\tau}$ is $f_\tau$ followed by an infinitesimal element of $\mathrm{Conf}_D$ with the conformal factor $\sigma_\tau=\lambda+2b\cdot x$, we have $\pr_\tau\log\Omega_{f_\tau}=\sigma_\tau\circ f_\tau$, and by covariance $\tilde C_{\sigma_\tau\circ f_\tau}[\log\Omega_{f_\tau}]$ is $e^{y\log\Omega_{f_\tau}}$ times the pull-back of $C_{\sigma_\tau}[\delta]$ with pulled-back sources. At a point $x_0$ of the defect we write $\lambda+2b\cdot x=(\lambda+2b\cdot x_0)+2b\cdot(x-x_0)$, so that by the translation covariance $C_{\sigma_\tau}[\delta](x_0)$ is a combination of the visible parts at $x_0$, which vanish for all jets. Hence $E=0$, and $K$ is covariant under $\mathrm{Conf}_D$.

\paragraph{Expression in the blocks.} Let $x_0$ be a point of the defect, which we take as the origin. A dilatation and a special conformal transformation with parallel parameter fix the origin and change $\omega(0)$ and $\pr_\parallel\omega(0)$ by arbitrary amounts, since $\log\Omega_f=\log\lambda+2b\cdot x+O(x^2)$ for the composition, while the normal first derivatives vanish on $\cB$. Hence there is $f\in\mathrm{Conf}_D$ with $f(0)=0$, $\omega_f(0)=0$ and $\pr\omega_f(0)=0$. By the covariance and $f(0)=0$, $K[\gamma](0)=K[f^*\gamma](0)=\tilde K[\omega_f](0)$, a polynomial in $\pr^k\omega_f(0)$ with $k\geq2$ and in the flat jets of the pulled-back sources at the origin. In this gauge the Schouten tensor $P_{\mu\nu}=-\pr_\mu\pr_\nu\omega+\pr_\mu\omega\pr_\nu\omega-\tfrac12\delta_{\mu\nu}|\pr\omega|^2$ gives, by induction in $m$, $\pr_{\mu_1}\cdots\pr_{\mu_{m+2}}\omega(0)=-\nabla_{(\mu_1}\cdots\nabla_{\mu_m}P_{\mu_{m+1}\mu_{m+2})}(0)$ plus a polynomial in the jets of lower order, since every term with $\pr\omega(0)$ vanishes and the Christoffel symbols are linear in $\pr\omega$. Since $\omega$ depends on $x_\perp$ only through $\rho=|x_\perp|^2$, the jets with normal indices are products of Kronecker deltas and of the derivatives $\pr_\rho^l\pr_\parallel^m\omega(0)$, and the latter are recovered from contractions such as $\delta^{ij}\pr_i\pr_j\omega=2q\pr_\rho\omega$ at $x_\perp=0$ by dividing by $2q$, and at higher order by $4q(q+2)$ and so on, which is allowed for $q\notin\{0,-2,\dots\}$. The same holds for the flat jets of the couplings and relevant sources in terms of their covariant derivatives, since $\tilde s_t=s_t$ at the origin in this gauge, and for the gauge field, which we take in the Fock--Schwinger gauge at the origin, so that its flat jets are polynomials in the covariant derivatives of its field strength. The homotopy of the second step commutes with gauge transformations, so that $K$ is gauge covariant when $C_\sigma$ is. Substituting, $K(0)$ becomes a polynomial in the components of restricted covariant derivatives of the bulk curvature and in the covariant jets of the couplings and relevant sources, which by the covariance under the rotations along the defect and of the normal directions is a complete contraction with the tangential and normal metrics and possibly the Levi-Civita tensor of the defect, that is a covariant scalar $K_{\rm cov}$. The Levi-Civita tensor of the normal directions does not occur in it, since the jets with normal indices are products of Kronecker deltas. Both $K$ and $K_{\rm cov}$ are covariant under $\mathrm{Conf}_D$ and agree at the origin in this gauge, and every point and background of $\cB$ can be brought to this gauge, so that $K=K_{\rm cov}$ on $\cB$. For a flat background all the jets $\pr^k\omega_f(0)$ with $k\geq2$ vanish, since $P$ and its derivatives vanish, so that $K_{\rm cov}$ vanishes whenever the curvature does.

\paragraph{Uniqueness.} The difference of two solutions satisfies $(\delta^{\rm cl}_\sigma+y\sigma)(K-K')=0$, hence $K-K'=e^{-y\omega}(K-K')[\delta]=0$, since both vanish on flat space. The construction of the second step is linear and acts on the structures only, which gives the statement on the coefficients.

\section{Regularity of the vector field in flat space}
\label{app:flat}

In this appendix we prove Lemma~\ref{lem:low}, Proposition~\ref{prop:flat} and Theorem~\ref{thm:regW}. All tests take test functions near the origin of the plane and one test source $s_{y,2}$ with support at positive distance from them.

\subsection{Potential lemma}
\label{app:potential}

\begin{lemma}[Potential]
\label{lem:potential}
Let $p\geq3$, $\mu=\tfrac12(p-2)$, and let $\alpha>0$ with $\alpha\neq\mu-k$ for all integers $k\geq0$. Let $\Psi$ be a smooth function on $\mathbb R^p$ with support in a ball around the origin such that $\int d^px\,\Psi(x)|x-x'|^{-2\alpha}=0$ for all $x'$ outside a larger ball. Then $\Psi=0$.
\end{lemma}

\begin{proof}
For $|x|<|x'|$ the generating function of the Gegenbauer polynomials gives $|x-x'|^{-2\alpha}=\sum_l|x|^l|x'|^{-l-2\alpha}C^\alpha_l\big(x\cdot x'/(|x||x'|)\big)$, uniformly for $x$ in the support of $\Psi$ and $x'$ outside the larger ball, and $C^\alpha_l=\sum_ka_{l,k}C^\mu_{l-2k}$ with the connection coefficients $a_{l,k}=(\alpha)_{l-k}(\alpha-\mu)_k(l-2k+\mu)/((\mu)_{l-k+1}k!)$. The polynomials $C^\mu_{l-2k}\big(x\cdot x'/(|x||x'|)\big)$ are, up to normalisation, the zonal spherical harmonics of degree $l-2k$ on $S^{p-1}$. The vanishing of the potential for all large $x'$ gives, at each power of $|x'|$ and for each harmonic in the direction of $x'$, $a_{l,k}\int\Psi(x)|x|^{2k}H_{l-2k}(x)=0$ for every harmonic polynomial $H_{l-2k}$ of degree $l-2k$. Under the assumptions $a_{l,k}\neq0$, since $(\alpha)_{l-k}\neq0$ for $\alpha>0$, $(\alpha-\mu)_k\neq0$ for $\alpha\neq\mu-j$, and $\mu>0$. The polynomials $|x|^{2k}H_{l-2k}(x)$ span all polynomials, so that all moments of $\Psi$ vanish. The Fourier transform of $\Psi$ is entire with all derivatives zero at the origin, so that $\Psi=0$.
\end{proof}

At $\alpha=\mu-k$ the kernel $|x|^{-2\alpha}$ is, up to a constant, a fundamental solution of $(\hat\nabla^2)^{k+1}$, and $\Psi=(\hat\nabla^2)^{k+1}\chi$ with compactly supported $\chi$ has vanishing potential outside its support. Appendix~\ref{app:exceptional} treats this case with Lemma~\ref{lem:moments} and Property~\ref{c:exc}. We use Lemma~\ref{lem:potential} with $\alpha=\Dh_y(0)$ for the relevant sources which are not exceptional.

All tests with a far source reduce to the following lemma.

\begin{lemma}[Far source]
\label{lem:far}
Let $c(\vep)$ be a regular matrix with $c(0)$ invertible, let $\Dh(\vep)$ be a regular diagonal matrix equal to $\alpha>0$ times the unit matrix at $\vep=0$, and let $\Psi$ be a vector of Laurent series in $\vep$ whose coefficients are smooth functions on $\mathbb R^p$ with support in a ball $\mathbb B$. Let
\begin{equation*}
I[s]=\int\!\!\int d^px\,d^px'\,\Psi(x)^{\rm T}c(\vep)\,|x-x'|^{-2\Dh(\vep)}s(x')
\end{equation*}
be regular for every smooth vector $s$ with compact support at positive distance from $\mathbb B$. Then $\Psi$ is regular in each of the following cases. (i) $p\geq3$ and $\alpha\neq\tfrac12(p-2)-k$ for all integers $k\geq0$. (ii) Every Laurent coefficient of $\Psi$ is $\chi^nA$ with a constant vector $A$, a fixed integer $n\geq1$ and a fixed smooth $\chi\geq0$ which does not vanish identically.
\end{lemma}

\begin{proof}
Suppose that $\Psi$ has a pole, and let $\vep^{-\mathsf r}\Psi_{\mathsf r}$ with $\mathsf r\geq1$ be its highest pole. At separated points $|x-x'|^{-2\Dh(\vep)}$ is $|x-x'|^{-2\alpha}$ times a power series in $\vep$ with smooth coefficients, so that the coefficient of $\vep^{-\mathsf r}$ in $I[s]$ is $\int\!\!\int\Psi_{\mathsf r}(x)^{\rm T}c(0)|x-x'|^{-2\alpha}s(x')$, which therefore vanishes for all $s$. Hence $\int d^px\,\Psi_{\mathsf r}(x)^{\rm T}c(0)|x-x'|^{-2\alpha}=0$ for all $x'$ at positive distance from $\mathbb B$. In case (i) Lemma~\ref{lem:potential}, applied to the components of $c(0)^{\rm T}\Psi_{\mathsf r}$, gives $c(0)^{\rm T}\Psi_{\mathsf r}=0$. In case (ii) we take $\Psi_{\mathsf r}=\chi^nA$ and $s=\eta\bar k$ with a constant vector $\bar k$ and a smooth $\eta\geq0$ which does not vanish identically, and the integral $\int\!\!\int\chi(x)^n\eta(x')|x-x'|^{-2\alpha}$ is positive, so that $A^{\rm T}c(0)\bar k=0$ for all $\bar k$. In both cases $\Psi_{\mathsf r}=0$ since $c(0)$ is invertible, which is a contradiction.
\end{proof}

\subsection{Counterterms at low orders}
\label{app:low}

\begin{proof}[Proof of Lemma~\ref{lem:low}]
(a) At zero couplings the functional is the free one evaluated at the bare sources. We proceed downward in the dimension $y$. For a source $s_{y,1}$ near the origin and $s_{y,2}$ far away, the term of order $s_{y,1}s_{y,2}$ is $\int\!\!\int s_{y,1}Z_y(0)^{\rm T}c_yZ_y(0)|x-x'|^{-2\Dh_y}s_{y,2}$, plus terms from the parts of the bare sources of higher dimension linear in $s_y$, which vanish by the induction hypothesis. The property $Z_y(0)=1$ is part of the bare form of section~\ref{sec:barefunctional}. For positive $c_y(0)$ it also follows here, since finiteness gives that $Z_y(0)^{\rm T}c_y(0)Z_y(0)$ has no pole, while for $Z_y(0)=1+A\vep^{-\mathsf r}+\dots$ with real $A\neq0$ the leading pole $A^{\rm T}c_y(0)A\,\vep^{-2\mathsf r}$ does not vanish. For a lower source $s_{w,1}$ near the origin the term of order $s_{w,1}s_{y,2}$ is $-\int\!\!\int F_y[s_{w,1}]\,c_y|x-x'|^{-2\Dh_y}s_{y,2}$, plus the free correlator of the operators of $s_w$ and $s_y$, which vanishes by Property~\ref{c:twopt}, plus terms with the $F_u$ of higher dimension, which vanish by the induction hypothesis. This term is finite by Hypothesis~\ref{hyp:defect}(a), and Lemma~\ref{lem:far}(i) gives that the pure pole $F_y[s_w]$ is regular, hence zero at zero couplings, and the part of $F_y$ independent of the relevant sources has no flat structure of positive dimension. (b) We take $h_1$ near the origin and $s_{y,2}$ far away at $g=0$. The term linear in both is $-\int\!\!\int F_y^{(1)}[h_1]\,c_y|x-x'|^{-2\Dh_y}s_{y,2}$, since the free two-point function of $\hO_a$ and $\hO_y$ vanishes by Property~\ref{c:twopt} and the terms with $F_v$ above $y$ vanish by (a). This term is finite by Hypothesis~\ref{hyp:defect}(a), and Lemma~\ref{lem:far}(i) gives that the pure pole $F_y^{(1)}$ is regular, hence zero in flat space. For the term $Ah$ of $L_h$ linear in $h$ at $g=0$, with a pure pole $A$, a coupling $h_1$ near the origin and a coupling $h_2$ far away give the term $\int\!\!\int h_1^{\rm T}(1+A)^{\rm T}c_0(1+A)|x-x'|^{-2\Dh_0}h_2$, since the linear term acts at both points, and for definite $c_0(0)$ the leading pole of $(1+A)^{\rm T}c_0(1+A)$ does not vanish unless $A=0$, as in (a). For indefinite $c_0(0)$ this test does not exclude such a term, as the example with a nilpotent matrix in section~\ref{sec:flatward} shows. The parts of $F_t$ linear in the restricted bulk couplings at $h=0$ are covered by (c), and $L_h$ vanishes at $h=0$ by the bare form (section~\ref{sec:barefunctional}). (c) At $h\equiv0$ the defect action consists of the bare sources only, and the functional is the bulk functional with these sources localised on the plane. In this proof we write $\bar Z_t=Z^{\rm b}_tZ_t$ at $h\equiv0$ with a matrix $Z^{\rm b}_t$ of Hypothesis~\ref{hyp:defect}(b), which need not be that of the split of section~\ref{sec:barefunctional}, and we show that $Z_t=1$, so that the two agree. We proceed by induction in the degree $n$ in the bulk couplings, jointly for all defect sources, at fixed $n$ upward in the number of sources near the origin, and then downward in $y$ as in (a). Since $L_h$ vanishes at $h=0$ by the bare form, the bare couplings vanish at $h\equiv0$. We take the bulk couplings with compact support near the origin, and at most one lower source, or a monomial of restricted bulk relevant sources, near the origin. The term of degree $n$ in the bulk couplings, linear in $s_{y,2}$ and of the chosen degree in the sources near the origin, is the sum of the correlators of the renormalised restricted operators, which are finite by Hypothesis~\ref{hyp:defect}(b), of $-\int\!\!\int F_y^{(n)}\,c_y|x-x'|^{-2\Dh_y}s_{y,2}$, and of terms with parts of $Z-1$ or $F$ of lower degree, of the same degree with fewer sources near the origin, or of higher dimension, which vanish by the induction hypothesis. The other parts of $Z-1$ and of the $F_t$ of degree $n$ with the same sources near the origin have $t\neq y$ and multiply the free two-point function of the operators of $s_t$ and $s_y$, which vanishes by Property~\ref{c:twopt}. Hence the term with $F_y^{(n)}$ is finite, and Lemma~\ref{lem:far}(i) gives that $F_y^{(n)}$ is regular, hence zero, since $F_y$ consists of pure poles. The test with $s_{y,1}$ near the origin gives $Z_y^{(n)}=0$ in the same way. Here the compact support of the bulk couplings near the origin is used, since the term of degree $n$ then contains $Z_y^{(n)}$ only at the point near the origin, $\int\!\!\int s_{y,1}^{\rm T}Z_y^{(n)\rm T}c_y|x-x'|^{-2\Dh_y}s_{y,2}$, and not in the combination $Z^{(n)\rm T}c_y+c_yZ^{(n)}$ which a coupling at both points would give.
\end{proof}

Statement (a) shows that at zero couplings the bare sources equal the renormalised ones up to terms of degree two and higher in the lower sources. Such terms do occur, for instance a pole proportional to the square of the source of $\hat\phi^4$, of dimension one, in the bare mass source of an interface field, from two vertices $\hat\phi^4$ joined by three lines of the field, a case outside the setting of the main theorem, since the interface carries a field of its own.

\subsection{Regularity in flat space}
\label{app:flatstep}

\begin{proof}[Proof of Proposition~\ref{prop:flat}]
We proceed by induction upward in $(n,\nu)$, jointly for all couplings and even sources. We fix $(n,\nu)$ and a relevant source $s_y$, or a coupling, for which we write $s_y$ with $y=0$. For a coupling only $\nu=1$ occurs, since $\hb$ does not depend on the relevant sources, and for $p=1,2$ only the couplings occur, since an even source with $0<y<p$ needs $p\geq3$. We take couplings $g_1$ and the sources of $\nu$ near the origin, with $s_{y,1}$ near the origin if $\nu$ contains $s_y$, and $s_{y,2}$ far away, and we take the part of \eqref{eq:flatWI} of degree $n$ in $g_1$, multilinear in the sources of $\nu$ and linear in $s_{y,2}$. Its terms are of five kinds. (i) The coefficients of order $(n,\nu)$ of the variations of all sources $s_u$, each multiplying the second derivative of $W$ in $s_u$ and $s_y$ at zero couplings. This is the free two-point function of $\hO_u$ and $\hO_y$, since $L_h$ has no term linear in $h$ at $g=0$, since $\cX_D$ is local and, for $p\geq3$, by Lemma~\ref{lem:low}(a) and~(b). By Property~\ref{c:twopt} only $u=y$ remains, which gives $\int\!\!\int\mathcal F(x)\,c_y|x-x'|^{-2\Dh_y}s_{y,2}(x')$, where $\mathcal F$ is the visible part of the variation of $s_y$ of order $(n,\nu)$ evaluated on the test functions. (ii) Coefficients of lower order times derivatives of $W$, which are regular by the induction hypothesis and by Hypothesis~\ref{hyp:defect}(a). (iii) Structures evaluated at the support of $s_{y,2}$, where the couplings and the other relevant sources vanish. Their coefficients are of degree zero in the couplings and linear in $s_y$, which gives $\Ups_y(0)=-\vep k_y$ for $u=y$ by Lemma~\ref{lem:low}(a) and zero for $u\neq y$ by Lemma~\ref{lem:low}(a) and~(b), and for the coupling target the part of $\hb$ of degree one at $g=0$ is $-\vep kh$ by Lemma~\ref{lem:vecfield}(i). (iv) The variations of the bulk couplings and the bulk relevant sources, the gauge term and the transport terms $v\cdot\pr$, which are regular by Hypothesis~\ref{hyp:bulk}(a), by Lemma~\ref{lem:rot} and by the induction hypothesis, times finite derivatives of $W$. (v) The local term $\cA_\sigma$, whose part linear in $s_{y,2}$ and of positive degree in the test functions near the origin vanishes, since the supports are disjoint. Odd and non-integer sources do not enter by Lemma~\ref{lem:parity}. Hence the term (i) is regular. For a coupling we take $\sigma=1$, $a=0$, the bulk couplings $\chi\bar g$ and $h_1=\chi|\,\bar h$, with constant $(\bar h,\bar g)$ and a smooth bump function $\chi\geq0$ of the class with $\chi(0)=1$. The visible variation of a coupling has no structure other than $\sigma$, and since $g_1=\chi|\,(\bar h,\bar g)$ on the plane we find $\mathcal F=\chi^n\,\hb^{(n)}(\bar h,\bar g)$, with the term $\hb^{(n)}$ of $\hb$ of degree $n$, whose Laurent coefficients are constant vectors times $\chi^n$. Lemma~\ref{lem:far}(ii) gives that $\hb^{(n)}(\bar h,\bar g)$ is regular for all $(\bar h,\bar g)$. For a relevant source which is not exceptional Lemma~\ref{lem:far}(i) with $\alpha=\Dh_y(0)$ gives that $\mathcal F$ is regular. Finally $\mathcal F$ is a polynomial in the jets of the test functions at $x$, with $\sigma=1$, or with $\sigma(x)$ and $b$ for $\sigma=2b\cdot x$. The jets at a point of test functions are independent, so that each coefficient of the visible part is regular, and comparing $\sigma=1$ with $\sigma=2b\cdot x$ separates the terms with $\hat\nabla\sigma$ from those with $\sigma$. For an exceptional source we use appendix~\ref{app:exceptional}.
\end{proof}

For the couplings the pole of the Ward identity is tested against a far coupling with the positivity of Lemma~\ref{lem:far}(ii), and for the relevant sources the potential lemma takes its place. The joint induction over all sources is needed because the variation of a source of higher dimension also enters \eqref{eq:flatWI} and multiplies correlators with the lower sources, and the orthogonality of Property~\ref{c:twopt} decouples the sources at the same order.

\subsection{Regular variation}
\label{app:regW}

\begin{proof}[Proof of Theorem~\ref{thm:regW}]
We proceed by induction in $y$, and the statements of the theorem on $\cV_\sigma$, on $F_t$ and on $u_0$ are part of the induction hypothesis. By dimension counting the variation of $s_y$ is a polynomial in the lower sources, $\cV_\sigma+\cZ_\sigma+\sU_\sigma$, and we treat all its parts together. The terms which the curvature terms of $F_t$ add vanish in flat space for $\sigma=1$ and $\sigma=2b\cdot x$, since they carry a curvature factor and the variation of the curvature in flat space is linear in $\pr\pr\sigma$, so that they do not change the visible part. We expand the coefficients in the degree $n$ in the couplings, in poles $\vep^{-\mathsf r}$, in the degree $t$ in the lower defect sources and the restricted bulk relevant sources together, in the total dimension $w$ of these sources, where a derivative of a source counts as the source, and in the number $t_\sM$ of restricted bulk relevant sources among them. We proceed upward in $n$, at fixed $n$ downward in the highest pole order $\mathsf r\geq1$, and at fixed $(n,\mathsf r)$ upward in $t$, then downward in $w$ and then upward in $t_\sM$. Since the variation of $s_y$ is $(\bW_\sigma+\sigma(y-\Ups))F_y$ and the variations commute, it satisfies the commutation relation of two Weyl variations, in which the lower sources vary by \eqref{eq:var} and the restricted bulk relevant sources by their own variations. Consider its part of order $(n,\mathsf r,t,w,t_\sM)$. The terms with $\hb$, the rotation parameter and $\Ups$ either lower the order of the pole, through the weights $-\vep k$, or raise the degree, since their other parts have no term of order zero. The inhomogeneous terms of the restricted bulk relevant sources have no part of degree zero in the couplings by Hypothesis~\ref{hyp:bulk}(a), and neither have the parts of the inhomogeneous terms $\cV'$ of the lower defect sources which are independent of the restricted bulk relevant sources, by the induction in $y$, so that both act on parts of lower degree, which are regular. The other parts of $\cV'$ of degree zero in the couplings replace a lower defect source by one or more restricted bulk relevant sources, with coefficients which are regular by the induction in $y$. By dimension counting they do not lower $t$ and do not raise $w$, and they raise $t_\sM$, so that they act on parts which come earlier. The terms $\sU'$ raise $t$, so that they act on parts which come earlier, and the terms $\cZ'$ raise the degree, raise $t$ or lower $w$ at fixed $t$. The weights of the restricted bulk relevant sources lower the order of the pole, and the terms of their variations which replace one of them by other bulk relevant sources raise $t$ or lower $w$ at fixed $t$. No term replaces a restricted bulk relevant source by a lower defect source, so that no term lowers $t_\sM$ at fixed $(n,t,w)$. The classical variation depends on $\vep$ through $d$, and this dependence lowers the order of the pole. Hence the part of order $(n,\mathsf r,t,w,t_\sM)$ at $d=d_c$ is a classical cocycle of dimension $y$. Its visible part vanishes by Proposition~\ref{prop:flat}. By Lemma~\ref{lem:coh} at $d=d_c$ it equals $(\delta^{\rm cl}_\sigma+y\sigma)K$ with $K$ vanishing on flat space, whose coefficients are regular at $\vep=0$ since $q_c=d_c-p>0$. Replacing the curvature terms of $F_y$ by themselves minus $\vep^{-\mathsf r}K$ removes this part and changes only parts which come later in the ordering, and $\vep^{-\mathsf r}K$ is a pure pole. Uniqueness at each step follows from the uniqueness in Lemma~\ref{lem:coh}. The regularity of $\hb$ is Proposition~\ref{prop:flat}, since its variation has no structure other than $\sigma$.

We now show the statements of degree zero in the couplings. At $h=g=0$ the parts of $F_y$ of degree zero or one in the lower defect sources which are independent of the restricted bulk relevant sources have no flat part, by Lemma~\ref{lem:low}(a), and we write $K$ for their curvature part. At degree zero in the couplings $\Ups=-\vep k_y$ (proof of Proposition~\ref{prop:flat}), $\hb$ and $\hB$ have no term, the parts of the inhomogeneous variations of the lower sources which are independent of the restricted bulk relevant sources have no term of degree zero or one in the lower sources by the induction in $y$, and the inhomogeneous variations of the bulk relevant sources vanish at $g=0$ by Hypothesis~\ref{hyp:bulk}(a). Hence the part of the variation of $s_y$ of degree zero in the couplings, of degree zero or one in the lower defect sources and independent of the restricted bulk relevant sources is $(\delta^{\rm cl}_\sigma+y\sigma)K$ plus terms of order $\vep$ times $K$, which come from $\Ups$, from the weights of the lower sources and from the dependence of $\delta^{\rm cl}$ on $d$. Its regularity at the leading pole $\vep^{-\mathsf r}K_{\mathsf r}$ of $K$ gives $(\delta^{\rm cl}_\sigma+y\sigma)K_{\mathsf r}=0$ at $d=d_c$, so that $K_{\mathsf r}=0$ by the uniqueness of Lemma~\ref{lem:coh}, and downward in $\mathsf r$ we find $K=0$. Hence these parts of $F_y$ vanish on $\cB$, and so does the part of $\cV_\sigma$ of degree zero in the couplings which is independent of the restricted bulk relevant sources. In the same way the part of $\cV_\sigma$ linear in the couplings and independent of all relevant sources, at $g=0$, is $(\delta^{\rm cl}_\sigma+y\sigma)F^{(1)}_y$ plus terms of order $\vep$ times $F^{(1)}_y$, since the terms of $F_y$ of degree zero in the couplings and one in a lower source vanish. Its flat part vanishes by Lemma~\ref{lem:low}(b), and regularity of the leading pole of its curvature part $K^{(1)}$ requires $(\delta^{\rm cl}_\sigma+y\sigma)K^{(1)}=0$, hence $K^{(1)}=0$ by uniqueness. On the sphere at constant couplings the terms of order zero of $\lh$, $\lc$ and of the first derivatives of $\kh-\kc$ at $h=0$ come from the part of $\cV_\sigma$ linear in $h$ at $g=0$, since $g_*$ has no constant term and these coefficients multiply a jet of $h$ or are first derivatives in $h$, and the value of $\kh-\kc$ at $h=g=0$ comes from the part of degree zero in the couplings. Both parts vanish when the restricted bulk relevant sources vanish. By Lemma~\ref{lem:scheme}, $u_a=-(O^{-1}\lh)_a$ then has no term of order zero, since the term of order zero of $O$ is $p-y$, neither has $\pr_au_0=-\pr_a(\kh-\kc+u_b\hb^b)/y$, since $\hb$ and $\pr\hb$ have no term of order zero, and $u_0=-(\kh-\kc)/y$ vanishes at $h=g=0$, since $\hb=0$ at $h=0$ by Lemma~\ref{lem:vecfield}(i), as $L_h(0,g|)=0$ by the bare form. This is the statement on $u$ for the source of lowest dimension, and for the others we proceed by induction in $y$. Let the lower sources $s'$ be redefined by $Y'$ with $u'_a$ and $\pr_au'_0$ without term of order zero and with $u'_0$ vanishing at $h=g=0$. The variation of $s$ then gains the terms $\cZ_\sigma[Y']+\sU_\sigma[Y',Y']$. On the unit sphere at $h_c+\delta h$ we have $Y'=u'_0(h_c)+\pr_au'_0\,\delta h^a+u'_aD'\delta h^a+{\rm O}(\delta h^2)$, with $D'$ the operator of \eqref{eq:Y} for $s'$. The coefficients of $\cZ_\sigma$ are regular, so that the change of $\lh$, of $\kh-\kc$ at $h=0$ and of the first derivatives of $\kh-\kc$ consists of regular coefficients times $u'_0$, $\pr_au'_0$ or $u'_a$, and has no term of order zero, and the change of $\kh-\kc$ vanishes at $h=g=0$, while $\sU_\sigma[Y',Y']$ contributes products with at least one factor $u'_0$. Hence $\lh$ and $\pr_a(\kh-\kc)$ of $s$ in the new variables have no term of order zero, $\kh-\kc$ vanishes at $h=g=0$, and the argument above gives the statement on $u$ for $s$.

Under Hypothesis~\ref{hyp:defect}(b) we show in addition the vanishing at $h\equiv0$, by induction in $y$. We note that $\hb=0$ at $h=0$ by Lemma~\ref{lem:vecfield}(i), since $L_h(0,g|)=0$ by the bare form, so that $\bW_\sigma$ maps functions at $h\equiv0$ to functions at $h\equiv0$. The part of the variation of $s_y$ at $h\equiv0$ independent of the lower defect sources, $\cV_\sigma$, is built from the parts of $F_y$ at $h\equiv0$ independent of the lower defect sources, and from the parts with lower defect sources replaced by their inhomogeneous variations at $h\equiv0$. By Lemma~\ref{lem:low}(c) the flat part of the former vanishes, since these parts are built from restricted bulk relevant sources alone, and by the induction in $y$ so do the latter. With the corresponding curvature terms at $h\equiv0$ set to zero, these parts of $F_y$ and $\cV_\sigma$ vanish at $h\equiv0$ on $\cB$. Restriction to $h\equiv0$ commutes with $\delta^{\rm cl}$, so that the unique $K$ of each step vanishes at $h\equiv0$ for these parts, and this choice is the one constructed above. The coefficients of $\cV_\sigma$ which multiply structures without derivatives of $h$ vanish at $h=0$, since at $h\equiv0$ the structures with derivatives of $h$ vanish and the others are independent.
\end{proof}

\section{Exceptional dimensions and tensor sources}
\label{app:beyond}

In the setting of section~\ref{sec:defect} no relevant defect operator has an exceptional free dimension (Lemma~\ref{lem:E}), and the only relevant non-scalar source is the restriction of the bulk gauge field (Proposition~\ref{prop:tensors}). In this appendix we prove Proposition~\ref{prop:tensors} (appendix~\ref{app:tensors}). We also show how the method treats two cases which go beyond the main theorem. The first is a relevant operator with an exceptional dimension (appendices~\ref{app:excdim} and~\ref{app:exceptional}). It occurs for free bulks which are not unitary (section~\ref{sec:nonunitary}), where for instance a source of dimension four at $p=6$ is exceptional. The source of a free field localised on the defect is exceptional at every $\vep$, for $p\geq6$ with $p\equiv2$ modulo four, and we do not treat it (section~\ref{sec:nottreated}). The second is a relevant source which is a tensor or a vector (appendix~\ref{app:vectors}), which also occurs for free bulks which are not unitary.

\subsection{Exceptional dimensions}
\label{app:excdim}

The potential lemma of appendix~\ref{app:potential} needs that the free dimensions of the operators of the even sources are not exceptional. At an exceptional dimension the following property, which we then assume, replaces it.

\begin{property}[Exceptional dimensions]
\label{c:exc}
If a relevant defect operator with an even source has a free dimension $\Dh=\tfrac12(p-2)-k$ with an integer $k\geq0$ at $\vep=0$, an exceptional dimension, then the diagonal entries of $\Dh(\vep)-\tfrac12(p-2)+k$ do not vanish identically in $\vep$, and the effective couplings of its source are regular (Definition~\ref{def:cluster}), and so are, at $h\equiv0$, the effective couplings to $\hO_y$ of the correlators of the renormalised restricted operators of Hypothesis~\ref{hyp:defect}(b).
\end{property}

By Lemma~\ref{lem:E} the number $y=4$ is never exceptional at $p=5$ and always exceptional at $p=6$, where its operator would have the dimension $\tfrac12(p-2)$ of a free defect field, which no operator of the setting has. At an exceptional dimension the defect Verma module of $\hO_y$ contains the null descendant $\sP_y\hO_y$ with $\sP_y=(\hat\nabla^2)^{k+1}$, and the kernel $|x|^{-2\Dh_y}$ is a multiple of the fundamental solution of $\sP_y$. Its potential does not see the moments
\begin{equation}
\int d^px\,\Psi(x)\,|x|^{2j}H(x) \, , \qquad j\geq k+1 \, ,
\label{eq:moments}
\end{equation}
of a function $\Psi$ with compact support, where $H$ is a harmonic polynomial of degree $l-2j$. We call these moments \emph{null}.

\begin{lemma}[Moments]
\label{lem:moments}
Let $p\geq3$, and let $\alpha(\vep)$ be regular with $\alpha(0)=\tfrac12(p-2)-k>0$ and $\alpha(\vep)-\alpha(0)=c\,\vep^r+{\rm O}(\vep^{r+1})$ with $c\neq0$ and $r\geq1$, and let $\Psi(\vep)$ be a Laurent series of smooth functions with support in a ball $\mathbb B_R$, or a sequence of formal moments with Laurent-series values. Then $\int\Psi(x)|x-x'|^{-2\alpha(\vep)}d^px$ vanishes for all $|x'|>R$ if and only if $\Psi=0$, and it is regular for all $|x'|>R$ if and only if the moments of $\Psi$ with $j\leq k$ and $\vep^r$ times its null moments are regular. At $\vep=0$ a smooth $\Psi$ with vanishing potential outside $\mathbb B_R$ is $(\hat\nabla^2)^{k+1}\chi$ with a smooth $\chi$ with support in $\bar{\mathbb B}_R$.
\end{lemma}

\begin{proof}
In the multipole expansion of the proof of Lemma~\ref{lem:potential} every term carries the factor $|x'|^{-2\alpha(\vep)}$, which is regular and invertible, and the remaining functions $|x'|^{-l}H(x'/|x'|)$ do not depend on $\vep$. The connection coefficient $a_{l,j}$ contains $(\alpha-\mu)_j$, which for $j\geq k+1$ has the factor $\alpha-\mu+k$ of order $\vep^r$, and is otherwise nonzero. Laurent series form a field, which gives the first two statements. At $\vep=0$ the kernel $|x|^{-2\alpha(0)}$ is a multiple of the fundamental solution of $(\hat\nabla^2)^{k+1}$, and we take for $\chi$ the convolution of $\Psi$ with this fundamental solution, which vanishes outside $\mathbb B_R$.
\end{proof}

We take the couplings and relevant sources of a monomial near the origin, which we call a \emph{cluster}, and a source $s_{y,2}$ far away. The part of the flat functional linear in $s_{y,2}$ is $\int\mathcal P\cdot s_{y,2}$, and for large $|x'|$ the function $\mathcal P$ is a sum over the descendants of $\hO_y$, since by Property~\ref{c:twopt} only these have a nonzero two-point function with $\hO_y$. Hence we can write $\mathcal P$ as the multipole expansion of the potential of a function, with Laurent series in place of its moments.

\begin{definition}[Effective coupling]
\label{def:cluster}
The effective coupling of a cluster to $\hO_y$ is the sequence of formal moments which reproduces $\mathcal P$ in this way. The effective couplings of a source are regular if for every cluster all moments, including the null ones, are regular.
\end{definition}

By Lemma~\ref{lem:moments} finiteness alone gives regular moments with $j\leq k$ and null moments with poles of order at most $r$, so that for a source which is not exceptional the effective couplings are regular by Hypothesis~\ref{hyp:defect}(a). For $r=1$, which holds for restricted composites by Lemma~\ref{lem:E}, regularity of the effective couplings means that the one-point function of the null descendant $\sP_y\hO_y$ outside the cluster vanishes at $\vep=0$. We note that the poles of the functional linear in a far source do not fix the null part of the counterterm. The example at $p=6$ which we check in appendix~\ref{app:checks} has a marginal coupling $s_A$, a source $s_B$ of dimension two, a source $s_y$ of dimension four, the dimensions $\Dh_A=6-\vep k_A$, $\Dh_B=4-\vep k_B$, $\Dh_y=2-\vep k_y$ and a conformal three-point function. There we find that the part of the functional linear in a far source is finite for every $t$ with a counterterm $F_y$ proportional to $(\vep(k_A+k_B-k_y))^{-1}E_t$, where $E_t=-s_B\hat\nabla^2s_A-2\hat\nabla s_A\cdot\hat\nabla s_B+t\hat\nabla^2(s_As_B)$, while the null moment of the effective coupling is regular only for $t=(k_y+k_A-k_B)/(2k_y)$. This value is the limit of the counterterm which cancels the pole at $\vep\neq0$. For a generalised free field of dimension $2-\tfrac12\vep$ with the vertices $\phi^3$, $\phi^2$ and $\phi$ it gives $E_t=s_A\hat\nabla^2s_B$, the structure of the Wick contraction. With two separated clusters the functional fixes the null part, since adding to the counterterm $\vep^{-1}$ times $\sP_y$ applied to a local term gives a nonlocal pole quadratic in that term, so that at most one choice is finite.

\begin{lemma}[Two clusters]
\label{lem:twocl}
Let $r=1$ and $c_y(0)$ definite. Assume Hypothesis~\ref{hyp:defect}(a), and assume that the pole part of the term of the functional which is linear in a cluster and in its translate by $T$, as a function of $T$, comes from the exchange of the descendants of $\hO_y$. Then the effective couplings of $s_y$ are regular.
\end{lemma}

\begin{proof}
A null moment pairs with the derivative $\sP_y$ of the kernel $K_y=|x|^{-2\Dh_y}$, and $\sP_yK_y={\rm O}(\vep)$ at separated points. Hence only the products of two null moments contribute poles, where $\sP_y^2K_y$ is $\vep$ times a nonzero multiple of $|\cdot|^{-p-2k-2}$ up to ${\rm O}(\vep^2)$, since $(\hat\nabla^2)^n|x|^{-2\alpha}=4^n(\alpha)_n(\alpha-\mu)_n|x|^{-2\alpha-2n}$ and $\alpha-\mu+k$ is the only factor which vanishes at $\vep=0$. The residue is a bilinear form in the residues of the null moments of the two clusters. If these do not all vanish, the term of lowest order in $|T|^{-1}$ is $Q(\pr)^{\rm T}c_y(0)Q(-\pr)|T|^{-p-2k-2}$ with a nonzero homogeneous polynomial $Q$, whose Fourier transform is $Q^{\rm T}c_y(0)Q$ times $|\xi|^{2k+2}\log|\xi|$ up to a polynomial, so that it does not vanish for all $T\neq0$.
\end{proof}

\subsection{Regularity in flat space at an exceptional source}
\label{app:exceptional}

In this subsection we prove Lemma~\ref{lem:low} and Proposition~\ref{prop:flat} for an exceptional source $s_y$ under Property~\ref{c:exc}. We take the cluster of the order $(n,\nu)$ under study in $\mathbb B_R$ and $s_{y,2}$ outside $\mathbb B_R$. The far source changes by $-(v\cdot\pr+w\sigma)s_{y,2}$ with $w=p-\Dh_y(\vep)$, by Lemma~\ref{lem:low}(a) for its matrix $\Ups$ at zero couplings, and the two-point function $c_yK_y$ of a primary satisfies
\begin{equation}
\int\!\!\int f^{\rm T}c_yK_y\,(v\cdot\pr+w\sigma)g=-\int\!\!\int\big((v\cdot\pr+w\sigma)f\big)^{\rm T}c_yK_y\,g
\label{eq:antisym}
\end{equation}
for $\sigma=1$ and $\sigma=2b\cdot x$, by $(v\cdot\pr_x+\Dh\sigma(x)+v\cdot\pr_{x'}+\Dh\sigma(x'))K_y=0$, $\pr\cdot v=p\sigma$ and an integration by parts. Every near term of \eqref{eq:flatWI} is a change of near quantities inserted into the cluster. Hence the part of \eqref{eq:flatWI} linear in $s_{y,2}$ says that the effective coupling of the combination
\begin{equation}
\mathcal F+\sum_{0<\nu_1<(n,\nu)}A_{\nu/\nu_1}\big[\delta^{(\nu_1)}\big]+A_\nu\big[\delta^{(0)}\big]+(v\cdot\pr+w\sigma)A_\nu
\label{eq:Aprime}
\end{equation}
has a vanishing potential outside $\mathbb B_R$, as a Laurent series. Here $\mathcal F$ is the visible variation of $s_y$ of order $(n,\nu)$, the variations of the same order of the other sources do not enter by Property~\ref{c:twopt}, $A_{\nu/\nu_1}[\delta^{(\nu_1)}]$ is the effective coupling of the cluster of the remaining order with a variation of order $\nu_1$ inserted, and $A_\nu[\delta^{(0)}]$ is that of the cluster with its test functions changed by $-v\cdot\pr$ and the weights. By Lemma~\ref{lem:moments} all moments of \eqref{eq:Aprime} vanish. The inserted variations are regular by the induction hypothesis, Hypothesis~\ref{hyp:bulk}(a) and Lemma~\ref{lem:rot}, and the effective couplings of clusters with regular test functions are regular by Property~\ref{c:exc}, so that all moments of $\mathcal F$ are regular. Its pole coefficients are smooth functions with support in $\mathbb B_R$ whose moments vanish, so that they vanish. For Lemma~\ref{lem:low} we note that at zero couplings the effective coupling of a single lower source $s_w$ to $\hO_y$ is $-F_y[s_w]$, since the free correlator vanishes by Property~\ref{c:twopt}, so that the pure pole $F_y[s_w]$ has regular moments and vanishes, and part (b) follows in the same way. In part (c) the term linear in the far source contains, besides $-F_y^{(n)}$, the correlators of the renormalised restricted operators, and the first clauses of Property~\ref{c:exc} give the regularity of the sum only. For an exceptional source the last clause of Property~\ref{c:exc} gives that at $h\equiv0$ the effective couplings of these correlators to $\hO_y$ are regular, so that the pure pole $F_y^{(n)}$ has regular moments and vanishes, and part (c) follows.

Note that we use the identity at every order in $\vep$. Without the regularity of the effective couplings we would only find that the pole part of $\mathcal F$ is $\vep^{-1}\sP_y\chi$, whose contribution to the test with a far source is finite. At higher orders such a term meets the contact terms of $\sP_yK_y$, a multiple of $\delta$ up to ${\rm O}(\vep)$, at the vertices of the cluster, and it becomes a pole of the variation of another source.

\subsection{Tensor sources in the setting}
\label{app:tensors}

We now show that in the setting of section~\ref{sec:defect} the only relevant non-scalar source is the restriction of the bulk gauge field, so that Property~\ref{c:tensor} holds there. In appendix~\ref{app:vectors} we then show which non-scalar sources can enter the Killing identity and the relations of the scalar sources, and we treat vector sources.

\begin{proposition}[Tensor sources]
\label{prop:tensors}
In parts (i) and (iii) let $p\geq2$, let the odd and non-integer scalar sources vanish, and for odd $p$ let the theory be invariant under a reflection along the defect. (i) A source of a tangential tensor operator of rank $\ell$ and dimension $y$ with $y-\ell$ odd or non-integer stays zero under the Weyl variation. (ii) In the setting of section~\ref{sec:defect}, for every $p\geq1$, a relevant non-scalar source other than the restriction of the bulk gauge field has a non-integer dimension and stays zero under the Weyl variation, and for integer $d_c$ there is no such source, so that Property~\ref{c:tensor} holds. (iii) Sources of operators with an odd number of normal indices, and sources of traceless normal tensors, stay zero under the Weyl variation on $\cB$ at vanishing values.
\end{proposition}

\begin{proof}
(i) We argue as in Lemma~\ref{lem:parity}. Every block other than $\hat\nabla_a$ and the gauge field has even dimension and an even number of tangential indices, while $\hat\nabla_a$ and $a_a$ have dimension one and one index, so that a term with $\ell$ free indices has $\ell\equiv y$ modulo two, since the Levi-Civita tensor of the defect is excluded by the reflection for odd $p$. (ii) Sources of descendants $\hat\nabla_aO$ are removed by an integration by parts onto the source, so that it suffices to consider primaries. With continued $q$ the normal indices of the derivatives of one restricted field are contracted in pairs, so that a tangential tensor built from one field is a tangential derivative of a scalar and hence a descendant. For scalar bulk fields a tangential tensor primary of rank $\ell\geq1$ therefore needs $k\geq2$ fields and $D\geq1$ derivatives, with $D\geq\ell$ when the Levi-Civita tensor carries none of its indices, so that its dimension at $\vep=0$ is $\tfrac12k(d_c-2)+D$, which is at least $d_c-2+\ell$ in the latter case. For $d_c\geq p+1$, which holds for integer $d_c$ since then $q_c\geq1$, this is at least $p-1+\ell$, so that its source has $y\leq1-\ell\leq0$, and with the Levi-Civita tensor it is at least $d_c-1\geq p$, so that the source is not relevant either. If the dimension is an integer below $p$, then $\tfrac12k(d_c-2)\leq p-1-D\leq p-2$, while $\tfrac12k(d_c-2)\geq d_c-2>p-2$. Hence a relevant tensor primary has a non-integer dimension, which needs a non-integer $d_c<p+1$ and thus $p\geq2$, and its source stays zero by the counting of part (i), which for a non-integer dimension does not use the reflection symmetry. For integer $d_c$, where the free bulk is unitary at $\vep=0$, this also follows from the unitarity bound $\Dh\geq p-2+\ell$~\cite{Minwalla:1997ka} for $\ell\geq2$. For integer $d_c$ the bound $d_c-1\geq p$ is an equality at $q_c=1$, as for the cubic defect at $p=3$, where the vectors $\phi_{[i}\hat\nabla_a\phi_{j]}$ are marginal at $\vep=0$, and their sources, which are not relevant and lie outside part (ii), have $y-\ell=-1$ and stay zero by part (i). A form with $k\geq2$ antisymmetrised indices needs $k$ fields with a derivative each, since for scalar fields two indices on one field are symmetric, so that its dimension is at least $\tfrac12kd_c>p$. The count uses neither the reflection symmetry nor the vanishing of the odd sources, and for non-integer $d_c$ only the vanishing of the non-integer sources, and it holds for $p=1$, where only vectors occur. (iii) Operators with an odd number of normal indices cannot be contracted with an invariant of the normal directions, so that their sources stay zero by the counting of Lemma~\ref{lem:parity}, and since the backgrounds and the sources of the class are invariant under ${\rm O}(q)$, every normal tensor built from them is a multiple of $\delta_{ij}$ on the plane.
\end{proof}

With Dirac fermions in the bulk the restricted bilinears $\bar\psi\gamma_a\psi|$ and $\bar\psi\gamma_{ab}\psi|$ are tensors without derivatives, but their free dimension $d_c-1$ is at least $p$, so that they give no relevant source (section~\ref{sec:fermint}). With dynamical gauge fields in the bulk, restricted field strengths give relevant form sources. A source with $y-\ell$ odd stays zero by part (i), such as the source of $F_{ab}|$ with $y=1$ on $p=3$ at $d_c=4$, and we do not treat the others (section~\ref{sec:scope}).

\subsection{Tensor and vector sources}
\label{app:vectors}

Outside the setting a relevant source of a tangential tensor operator can be present which is neither the restriction of the bulk gauge field nor vanishes consistently. Property~\ref{c:tensor} then admits a third kind, a vector source of odd dimension whose Weyl variation has regular coefficients on $\cB$, for zeros of $\hb$ which form isolated branches and a matrix $\Ups_V$ which satisfies the conditions of Proposition~\ref{prop:vec} below. A vector source whose inhomogeneous Weyl variation on the unit sphere vanishes at constant couplings and vanishing relevant sources does not change Proposition~\ref{prop:killing}, since its terms vanish at first order around constant couplings by part (ii) of the following proposition, and the regular redefinition of Proposition~\ref{prop:vec} brings every vector source of the third kind to this form. Hence Proposition~\ref{prop:killing} and Theorem~\ref{thm:main} hold with relevant sources of the three kinds, where the sources of the third kind are first brought to this form, and so does the proof of Theorem~\ref{thm:flat} outside its setting, wherever Properties~\ref{c:twopt} and~\ref{c:tensor} with the third kind are assumed.

\begin{proposition}[Tensor and vector sources]
\label{prop:tensorsvec}
Let $p\geq2$, let the odd and non-integer scalar sources vanish, and for odd $p$ let the theory be invariant under a reflection along the defect. (i) A source of a symmetric traceless tangential tensor of rank $\ell\geq2$, or of a tangential form of degree $2\leq k\leq p-2$, does not contribute to the Ward identity~\eqref{eq:ward} at first order around constant couplings, nor to the relations~\eqref{eq:R1} and~\eqref{eq:R2} of the scalar sources. For $k=p-1$ the same holds when the theory is invariant under a reflection along the defect. (ii) A source $A_a$ of a vector operator of odd dimension contributes $p\,\tilde c\cdot\Lambda_{Vb}$ to the one-form $n_b$ of~\eqref{eq:killing}, where $\tilde c\,\hat\nabla_a\sigma$ is its inhomogeneous variation on the unit sphere at constant couplings and $\Lambda_{Vb}\hat\nabla^a\hat\sigma$ is the first variation of $\delta F_D/\delta A_a$ in the direction $\hat\sigma e_b$.
\end{proposition}

\begin{proof} (i) At first order we write the contribution of a source $t$ to~\eqref{eq:ward} as the variation of $t$ at constant couplings paired with the first variation of $\delta F_D/\delta t$, plus the first variation of the variation of $t$ paired with $\delta F_D/\delta t$ at constant couplings. The latter is a tensor field on $S^p$ invariant under ${\rm SO}(p+1)$, and it vanishes, since the stabiliser ${\rm SO}(p)$ of a point leaves no symmetric traceless tensor of rank $\ell\geq1$ and no form of degree $1\leq k\leq p-1$ invariant. The variation of $t$ at constant couplings on the unit sphere is a local tensor linear in $\sigma$, built from the metric, the constant curvature blocks and derivatives of $\sigma$. On $S^p$ we have $\hat\nabla_a\hat\nabla_b\hat\sigma=-\hat\sigma\hat\gamma_{ab}$ and $\Lp\sigma=-q\sigma$, and the first normal and the mixed derivatives of $\sigma$ vanish, so that every derivative of $\sigma$ reduces to $\hat\sigma$ or $\hat\nabla\hat\sigma$ times metrics. A symmetric traceless tensor of rank $\ell\geq2$, or a form of degree $k\geq2$ without the Levi-Civita tensor, built linearly from these vanishes, and with the Levi-Civita tensor the only form is of degree $p-1$. In the relations of appendix~\ref{app:relations} the tensor enters through integrals $\int X\cdot t$ in which, after integration by parts, $X$ is built from $\sigma$ or from the constant one, and the same reduction gives $X\cdot t=0$. (ii) The first variation of $F_D$ in $A$ at constant couplings vanishes, since no vector field on $S^p$ is invariant for $p\geq2$. The pairing of $\tilde c\,\hat\nabla\sigma$ with the first variation of $\delta F_D/\delta A$ gives $\tilde c\cdot\Lambda_{Vb}\int|\hat\nabla\hat\sigma|^2=p\,\tilde c\cdot\Lambda_{Vb}\int\hat\sigma^2$, which enters as the term $\kh\cdot\Lambda_{sb}$ does in the proof of Proposition~\ref{prop:killing}.
\end{proof}

For a vector source we evaluate the commutation of $\bW_1$ and $\bW_\sigma$ at $A=0$ on the unit sphere at constant couplings, as in appendix~\ref{app:relations}. The inhomogeneous term at $\sigma=1$ vanishes there, since no vector is available, and we obtain
\begin{equation}
(\hb\cdot\pr-\Ups_V)\,\tilde c=\tilde c'_a\hb^a+\cY^V\cdot\vk' \, ,
\label{eq:vecWZ}
\end{equation}
where $\Ups_V$ is the matrix of the homogeneous part of the variation of $A$, $\tilde c'_a\hat\nabla\hat\sigma$ is the first variation of the inhomogeneous term at $\sigma=1$ in the direction $\hat\sigma e_a$, and $\cY^V$ is a regular linear map acting on the flows $\vk'$ of the scalar sources of lower dimension. Unlike~\eqref{eq:R1}, this relation has no term of order zero on its left-hand side, since the constant rescaling multiplies the structure of $\tilde c\hat\nabla_a\sigma$ by $-(y_V-1)$, which cancels the weight of the one-form. A redefinition of $A$ by $\mathsf X^V_a\hat\nabla(-\hat\nabla^2/p)^{(y_V-1)/2}h^a$ with regular $\mathsf X^V$ changes $\tilde c$ by $-\mathsf X^V_a\hb^a$. In minimal subtraction the bare source of $A$ can contain a pole, $\vep^{-1}$ times a regular coefficient contracted with $\hat\nabla(-\hat\nabla^2/p)^{(y_V-1)/2}h^a$. It gives $\tilde c$ equal to $-\vep^{-1}$ times the same coefficient contracted with $\hb^a$, which suggests that $\mathsf X^V$ needs a pole. The following proposition shows that this is not so when $\tilde c$ is regular.

We write $\cR$ for the ring of regular functions of $h$ at $g_*$, formal power series in $h$ and $\vep$, and $\cI\subset\cR$ for the ideal generated by the components $\hb^a$.

\begin{proposition}[Vector sources]
\label{prop:vec}
Let the coefficients of the Weyl variation of a vector source of odd dimension $y_V<p$ on $\cB$ be regular, let $\cR/\cI$ have dimension one, and let $\det\Ups_V$ be nonzero on every minimal prime of $\cI$. Then $\tilde c=\mathsf X^V_a\hb^a$ with a regular $\mathsf X^V$, and after the corresponding regular redefinition the vector source does not contribute to $n_b$.
\end{proposition}

\begin{proof}
By Proposition \ref{prop:flows}, $\vk'\in\cI$, so that \eqref{eq:vecWZ} gives $\Ups_V\tilde c\in\cI$ componentwise, and multiplying by the adjugate gives $\det(\Ups_V)\tilde c\in\cI$. The ideal $\cI$ is generated by as many elements as there are marginal couplings and has a quotient of dimension one, so that it is a complete intersection without embedded primes, and an element outside its minimal primes is not a zero divisor modulo $\cI$. Hence $\tilde c\in\cI$, and Proposition \ref{prop:tensorsvec}(ii) gives the vanishing contribution.
\end{proof}

The condition that $\cR/\cI$ has dimension one says that the zeros of $\hb$ form isolated branches, which excludes continuous families of conformal defects. The condition on $\Ups_V$ says that the vector operators do not keep their free dimension $p-y_V$ at any zero of $\hb$, including the trivial defect at $g_*$. For one coupling with $\hb=-\vep h+bh^2$ and $\Ups_V=-\vep k+kbh$, which vanishes at the zero $h=\vep/b$, the coefficient $\tilde c=h$ solves \eqref{eq:vecWZ} and is not in $\cI$. A protected vector of dimension $p-1$ which is conserved at the zero contributes only a background gauge transformation there, while in a non-unitary defect the divergence of such a vector can be a nonzero null descendant, and we do not treat that case for several couplings. The argument of Proposition~\ref{prop:flat} does not give the regularity of the vector variation, since Lemma~\ref{lem:coh} and the potential lemma concern scalars, so that the third kind of Property~\ref{c:tensor} assumes it. In the setting of section \ref{sec:defect} no such source exists by Proposition~\ref{prop:tensors}(ii). Without unitarity an example is the tangential restriction of $\phi_1\pr_\mu\phi_2-\phi_2\pr_\mu\phi_1$ for two scalars with the kinetic term $\phi\Box^2\phi$ to a defect of codimension two, a vector primary of dimension $p-1$ which is not conserved, at $p=4$ for $d_c=6$.

Sources of tensors of rank two and higher which are present in a theory also need regular Weyl variations on $\cB$ for the transport of Proposition~\ref{prop:fin}, which Proposition~\ref{prop:flat} does not provide, since Lemma~\ref{lem:coh} and the potential lemma concern scalars. Outside the setting this is assumed, and in the setting of section~\ref{sec:defect} it holds by Proposition~\ref{prop:tensors}(ii). For $p=1$ there are no traceless symmetric tensors of rank two and no forms of degree two on the defect, and the gauge field, whose variation is that of the bulk by Lemma~\ref{lem:rot}, does not vary at $g_*$.

\section{Relevant sources as coordinates}
\label{sec:coordinates}

The theorems of the main text treat the relevant sources as functions which vanish at the point of interest. A relevant source can also be added to the coordinates, together with the couplings, as a constant relevant coordinate $j$ of dimension $y_J$. In this section we show where resonances then appear and that, for one relevant coordinate, they do not obstruct a gradient formula on the space of $(h,j)$.

\subsection{Resonances}
\label{sec:resonance}

With $j$ among the coordinates the vector field has the invertible linear term $\hb^j=-(y_J-\Ups_J)j+\dots$, and the term of order zero of the operator $O$ of Lemma~\ref{lem:scheme} depends on the monomial in $j$. For a term of $\sL$ with $D$ derivatives acting on the coordinate $j$, in the variation of a source of dimension $y$, and a monomial $\prod_kj_k^{t_k}$ in the relevant coordinates of dimensions $y_k$, we find the eigenvalue
\begin{equation}
p-y-y_J+\sum_kt_ky_k=p-D-2y_J \, ,
\label{eq:eig}
\end{equation}
where we used $y=D+y_J+\sum_kt_ky_k$. For a marginal coordinate and without further relevant factors this is $p-y$, as in Lemma~\ref{lem:change}. It vanishes when $D=p-2y_J$, and without further relevant factors this is $y+y_J=p$, that is $\Dh_J=\Dh_y+D$, where the operator of the coordinate is degenerate with a descendant of the operator of the source. Terms with $D=0$ belong to the matrix $\Ups$, and by parity $D$ is even, so that $D\geq2$. Examples are $(y_J,y)=(1,3)$ at $p=4$, $(1,5)$ and $(2,4)$ at $p=6$, and the non-integer pair $(\tfrac12(p-2),\tfrac12(p+2))$ with $D=2$. The eigenvalue \eqref{eq:eig} follows from the relations of Lemma~\ref{lem:rel} with $j$ among the coordinates, under the assumption that these relations hold with $j$ among the coordinates with regular coefficients, and appendix~\ref{app:checks} checks it for $D=2,4$ with a coordinate of symbolic weight and without further relevant factors.

At a resonance the dimensions satisfy $\Dh_y=y_J$ and $\Dh_J=y$, so that $\Dh_J+\Dh_y=p$ and $\Dh_J-\Dh_y=D$, which gives $\Dh_y=\tfrac12(p-D)\leq\tfrac12(p-2)$. More generally the following holds.

\begin{lemma}[Resonances]
\label{lem:res}
Let the eigenvalue~\eqref{eq:eig} vanish for a source of dimension $y=D+y_J+\sum_kt_ky_k<p$ with even $D\geq2$ and integer $y_k\geq1$. Then the free dimension of the source $s_y$ is exceptional. Without further relevant factors, $t_k=0$, the coordinate $j$ has the dimension of the null descendant $(\hat\nabla^2)^{D/2}\hO_y$.
\end{lemma}

\begin{proof}
The vanishing of~\eqref{eq:eig} means $p=D+2y_J$, so that $\Dh_y=p-y=\tfrac12(p-2)-(\tfrac12D-1)-\sum_kt_ky_k$, with $\tfrac12D-1+\sum_kt_ky_k$ a non-negative integer. Without further relevant factors $\Dh_J=p-y_J=\Dh_y+D$.
\end{proof}

A resonance with integer $y_k$ and an even source $s_y$, in particular every resonance of a single relevant coordinate, therefore needs an exceptional source, at which Property~\ref{c:exc} imposes the regularity of its effective couplings. With half-integer relevant coordinates this need not hold, as for $p=5$, $D=2$, $y_J=\tfrac32$ and a further coordinate of dimension $\tfrac12$, where $y=4$ and the free dimension $\Dh_y=1$ is not exceptional. Resonances with an odd source, such as $(p,y_J,y)=(4,1,3)$, also have an exceptional source, and they matter only when an odd relevant coordinate is switched on, where Proposition~\ref{prop:onerel} below applies. When the free theory is unitary at $\vep=0$, a resonance requires $D=2$ and $\Dh_y=\tfrac12(p-2)$, the dimension of a free defect field, whose descendant $\hat\nabla^2\hat\phi$ is null. In the setting of section~\ref{sec:defect} the defect operators have $\Dh\geq\tfrac12(d_c-2)>\tfrac12(p-2)$, so that no resonance occurs there. The resonances concern non-unitary theories, always with an exceptional source, and the source of a field localised on the defect, which we do not treat (section~\ref{sec:nottreated}). If $j$ is kept as a relevant source, the resonant term is a term of $\cZ_\sigma$ of the source $s_y$, linear in the lower source $j$, and Theorem~\ref{thm:main} applies without change. The resonance concerns only the use of $j$ as a coordinate.

\subsection{One relevant coordinate}
\label{sec:onerel}

On the space of $(h,j)$ the Killing identity reads $d\Pi=G\hb-n$, with $\Pi=\Pi_F-\sum\kh\cdot m$ summed over the remaining relevant sources, and with $\hb=(\hb^a,\hb^j)$. A decomposition $n=d\Xi+T\hb$ with regular symmetric $T$ always exists, namely $T=G$ and $\Xi=-\Pi$, and it gives the empty statement $\Pi+\Xi=0$, $G-T=0$. The content of a gradient formula on this space is therefore a decomposition in which $T$ vanishes at the free point $h=j=0$, or at least does not change the inner product there in the marginal directions. We use the following assumptions.

\begin{condition}[Relevant coordinate]
\label{hyp:J}
(J0) The Killing identity holds on the space of $(h,j)$, that is at nonzero constant $j$, with $\Pi$, $G$ and $n$ regular and $n$ with regular exterior derivative. (J1) The vector field obeys dimension counting, $\hb^a$ does not depend on $j$, and $\hb^j=-(y_J-\Ups_J(h))j-\vk_j(h)$, where $\vk_j$ is the flow of $j$ as a source on the unit sphere and $j$ varies only by $\sigma\hb^j$. (J2) Properties~\ref{c:cov} to~\ref{c:fin} and Hypothesis~\ref{hyp:bulk}(b) hold in the source picture, with $j$ in its divergence scheme if $y_J$ is even. (J3) At $j=0$ the source $s_y$ is in a scheme of the source picture in which the redefinitions $u_a$ and $u_0$ of Lemma~\ref{lem:scheme}, which are not resonant, have been made, and $u_0$ has no term of order zero.
\end{condition}

By (J2) and Proposition~\ref{prop:flows} we have $\vk_j=\hb^a\mathcal H_{j,ab}\hb^b$ for even $y_J$, while for odd and non-integer $y_J$ we have $\vk_j=0$ by Lemma~\ref{lem:parity}. At $\vep=0$ the mixed entry $G_{aj}$ vanishes at $h=j=0$ for primary operators of different dimensions, whose two-point functions and first harmonics vanish, provided the scheme of $j$ has $u^{(j)}_a=0$ at order zero, as in Lemma~\ref{lem:G0}(b). At $\vep\neq0$ it can fail at the order of $g_*$ for even $y_J$, when the operator of $h^a$ contains a defect descendant $\hat\nabla^{y_J}\hO_j$, as the restricted $\phi^2$ of a cubic bulk contains $\hat\nabla^2\phi|$ by the equation of motion.

\begin{proposition}[One relevant coordinate]
\label{prop:onerel}
Let the coordinates be the marginal couplings $h^a$ and one relevant coordinate $j$ with $y_J>0$, and let $n$ be the one-form of the Killing identity on the space of $(h,j)$. (i) Under (J1) and (J2) there is a regular function $\varphi(h)=\hb^af_{ab}\hb^b$ with regular symmetric $f$ such that the surface $\{j=\varphi(h)\}$ is invariant under the flow, with $\varphi=0$ for odd and non-integer $y_J$. In the coordinate $j'=j-\varphi(h)$ we have $\hb^{j'}=-(y_J-\Ups_J)j'$. (ii) Under (J0) to (J3) of Condition~\ref{hyp:J} there are a regular function $\Xi$ and a regular symmetric $T$ with $n=d\Xi+T\hb$, such that at every zero of $\hb$ we have $\Xi=0$, $T_{ab}=0$, $T_{j'j'}=0$ and $T_{aj'}=G_{aj'}$. Hence the gradient formula $d(\Pi+\Xi)=(G-T)\hb$ holds with a regular symmetric inner product, which at the zeros of $\hb$ agrees with $G$ in the marginal block and in the relevant direction and has no mixed entries, and it agrees with $G$ at $h=j=0$ if and only if $G_{aj}=0$ there.
\end{proposition}

We prove the proposition in appendix~\ref{app:onerel}. It shows that the resonance $y+y_J=p$ of a single relevant coordinate, with an odd or an even operator and without a $\mathbb Z_2$ symmetry, is absorbed by a redefinition of the potential and by the mixed block of the inner product. The marginal problem on the invariant surface follows from Theorem~\ref{thm:main} in the source picture, and the resonant redefinition of Lemma~\ref{lem:scheme} is not needed. For even $p$, where $F_D=W^\sharp_D$, the inner product in the relevant direction is in general of order $\vep$, as for the marginal directions at odd $p$ with $W^\sharp_D$, and it need not be definite.

\subsection{Several relevant coordinates}
\label{sec:several}

We now take relevant coordinates $j^k$ of free dimensions $y_k>0$, with $Y={\rm diag}(y_k)$, and in the definition of regular functions we count them together with the couplings, so that regular functions are formal power series in $(h,j)$ with coefficients formal power series in $\vep$. With $\cR$ and $\cI$ as in appendix~\ref{app:vectors} we group the coordinates into blocks of equal dimension.

\begin{condition}[Several relevant coordinates]
\label{hyp:Jk}
(J0) to (J3) of Condition~\ref{hyp:J} hold with every $j^k$ in place of $j$, where in (J1) the vector field reads $\hb^k=-\vk_k(h)-A_{kl}(h)j^l+Q_k(h,j)$ with $Q_k$ of degree at least two in $j$, and we assume $A=Y$ at order zero, which holds when the Weyl variation is classical at zero couplings. (J4$'$) The term of order zero of $G$ has no entries between coordinates of different free dimension, the marginal couplings counted as dimension zero.
\end{condition}

As for one coordinate, a decomposition $n=d\Xi+T\hb$ is the same as an inner product $S=G-T$ for which $S\hb=d(\Pi+\Xi)$ is exact, so that the question is whether $\hb$ admits a gradient formula with a prescribed term of order zero. By Lemma~\ref{lem:normalcoord} and the first two steps of appendix~\ref{app:onerel} there are coordinates $j'=P(h)(j-\varphi(h))$, with $\varphi_k=\hb f_k\hb$ and $P$ the identity at order zero, in which $\Sigma=\{j'=0\}$ is invariant, the linear part $-A'j'$ of $\hb^{j'}$ is block diagonal, and the pull-back of $n$ to $\Sigma$ is $d\Xi_0+T_\Sigma\hb$ with $\Xi_0$ vanishing at the zeros and $T_\Sigma$ proportional to $\hb$. In a block of dimension $y$ we write $A'=y-\Ups_\mathsf K(h)$, and $\Ups_\mathsf K$ agrees with the matrix $\Ups$ of the relevant sources at first order. The extension off $\Sigma$ is controlled by the second of the following lemmas.

\begin{lemma}[Normal coordinates]
\label{lem:normalcoord}
Under (J1) and (J2) there are a regular $\varphi_k=\hb^af_{k,ab}\hb^b$ and a regular $P(h)=1+R(h)$, with $R$ of order at least one and nonzero only between blocks, such that in $j'=P(j-\varphi)$ the surface $j'=0$ is invariant and the linear part of $\hb^{j'}$ is block diagonal.
\end{lemma}

\begin{lemma}[Leading map]
\label{lem:leadmap}
Let $y_k\neq0$. A one-form in $j$ with homogeneous polynomial coefficients of degree $w$ is $\tau Yj+df$ with a symmetric polynomial matrix $\tau$ of degree $w-1$, except for $w=1$, where $W_{kl}j^ldj^k$ has this form if and only if $W_{kl}=W_{lk}$ whenever $y_k=y_l$. For $w=1$ the matrix $\tau$ can be chosen without entries within blocks.
\end{lemma}

\begin{theorem}[Several relevant coordinates]
\label{thm:several}
Assume Condition~\ref{hyp:Jk}. There are a regular function $\Xi$ and a regular symmetric $T$ without term of order zero with $n=d\Xi+T\hb$, $T_{ab}=T_\Sigma$ and $\Xi=\Xi_0$ on $\Sigma$, if and only if for every block $\mathsf K$ there are a regular symmetric $S_\mathsf K(h)$ equal to $G_{\mathsf K\mathsf K}$ at order zero and regular $X_{kl,a}=-X_{lk,a}$ with
\begin{equation}
S_\mathsf K\Ups_\mathsf K-(S_\mathsf K\Ups_\mathsf K)^{\rm T}=X_a\hb^a \, .
\label{eq:SigmaB}
\end{equation}
Then $\pr(\Pi+\Xi)=(G-T)\hb$ is a gradient formula on the space of $(h,j)$ with a regular symmetric inner product which agrees with $G$ at order zero and, at the zeros of $\hb$, in the marginal block, and the potential equals $\Pi$ at the zeros. For coordinates of pairwise different dimensions the condition is empty.
\end{theorem}

We prove the lemma and the theorem in appendix~\ref{app:several}. For one coordinate the theorem gives the gradient formula of Proposition \ref{prop:onerel} with the inner product of the free defect at order zero, without the refinements at the zeros. The resonances of appendix~\ref{sec:resonance} play no role, and the curvature terms which mix coordinates of different dimension at linear order are removed by $P$. Within a block, \eqref{eq:SigmaB} says that the stability matrix of the block is self-adjoint with respect to $S_\mathsf K$ up to terms with $\hb$, and at a zero of $\hb$ it is the condition of Proposition \ref{prop:ngzero}(i) restricted to the block. Any gradient formula on the enlarged space whose inner product agrees with $G$ at order zero implies it, so that deriving it from such a formula is circular. The following example shows that the Killing identity, (J1), (J4$'$) and the structure on $\Sigma$ do not imply it.

\begin{proposition}[Equal dimensions]
\label{prop:equal}
(i) Let $\hb^h=-\vep h+h^2$ for one marginal coupling and $\hb^j=-(y-h^2J)j$ for two coordinates of dimension $y$, with $J=\big(\begin{smallmatrix}0&1\\-1&0\end{smallmatrix}\big)$, and let $G=1$, $\pr_h\Pi=\hb^h$ and $n=G\hb-d\Pi$. Then the Killing identity, (J1), (J4$'$) and the structure of $n$ on $\Sigma$ hold, while every regular gradient formula $S\hb=d\tilde\Pi$ has ${\rm tr}\,S_{\mathsf K\mathsf K}=0$ at order zero, so that no gradient formula has an inner product which is definite at order zero. (ii) Condition \eqref{eq:SigmaB} holds with $S_\mathsf K=G_{\mathsf K\mathsf K}$ if and only if $(dn)_{kl}\in\cI$ at $j=0$ for $k,l\in \mathsf K$. When $\cR/\cI$ has dimension one and the determinant of the marginal Jacobian $\pr_a\hb^b$ is nonzero on each of its minimal primes, this holds if and only if $G_{\mathsf K\mathsf K}\Ups_\mathsf K$ is symmetric on every branch of zeros of $\hb$, and \eqref{eq:SigmaB} holds for some $S_\mathsf K$ if and only if some regular $S_\mathsf K$ equal to $G_{\mathsf K\mathsf K}$ at order zero makes $S_\mathsf K\Ups_\mathsf K$ symmetric on every branch. (iii) If the bulk, the defect and the block carry an ${\rm O}(K)$ symmetry under which the marginal couplings form a symmetric matrix $h_{ij}$, the block is the vector representation and its free two-point matrix is proportional to $1$, then $\Ups_\mathsf K$ is symmetric and \eqref{eq:SigmaB} holds with $S_\mathsf K=G_{\mathsf K\mathsf K}(0)\propto1$, the normal coordinates being built equivariantly.
\end{proposition}

\begin{proof}
(i) At $j=0$ the component $(kl)$ of $d(S\hb)=0$ gives $h^2(S_{11}+S_{22})=Xh(h-\vep)$ with a regular $X$, and the substitution $h=\vep$ shows that $S_{11}+S_{22}$ vanishes at $h=\vep$, hence at order zero. (ii) The Killing identity gives $dn=d(G\hb)$, whose component $(kl)$ at $j=0$ is $-[G\Ups_\mathsf K-(G\Ups_\mathsf K)^{\rm T}]_{kl}+(\pr_kG_{la}-\pr_lG_{ka})\hb^a$. Under the condition on the zeros, $\cI$ is a complete intersection which is reduced at its minimal primes and hence radical, so that membership is decided on the branches of zeros, and an element of $\cI$ has the form $X_a\hb^a$. (iii) A covariant matrix function of a symmetric matrix commutes at diagonal arguments with the reflections which fix them, hence is diagonal there, and by conjugation it is symmetric at every argument, coefficientwise in $h$.
\end{proof}

In example (i) the stability matrix of the block at the zero $h=\vep$ has the eigenvalues $-y\pm i\vep^2$, which an inner product definite at order zero excludes by Proposition~\ref{prop:ngzero}(ii). The anomalous dimension matrix of a block is symmetric with respect to the free two-point matrix at first order, since at this order it is the free three-point coefficient of the block with a marginal operator contracted with the inverse of the block of $c_y$, which is block diagonal by Property~\ref{c:twopt}, and the three-point coefficients are symmetric, and (iii) covers the relevant coordinates $j_i\phi_i$ of the surface defect of the ${\rm O}(N)$ model. In general we expect \eqref{eq:SigmaB} from the Weyl consistency conditions extended to first order in the coordinates, which would remove the first $j$-derivatives of the flows and the derivative data of the remaining relevant sources at the zeros when there is no resonance, that is when the dimension of none of these sources adds up to $p$ with a $y_k$, and with (ii) this would give the condition. This extension lies outside the scope of this paper.

\section{Proof for one relevant coordinate}
\label{app:onerel}

In this appendix we prove Proposition~\ref{prop:onerel}. We write $y_J$ for the dimension of $j$ and $\Ups_J(h)$ for its anomalous term.

\paragraph{Invariant surface.} Invariance of $\{j=\varphi(h)\}$ means $\hb^j(h,\varphi)=\hb^a\pr_a\varphi$, which under (J1) reads $(y_J-\Ups_J)\varphi+\hb^a\pr_a\varphi=-\vk_j$. With the ansatz $\varphi=\hb^af_{ab}\hb^b$ every term on the left is a contraction of $\hb^a\hb^b$ with an expression linear in $f$, since $\hb^c\pr_c\hb^a=\pr_c\hb^a\hb^c$ is linear in $\hb$. The operator acting on $f$ is $(y_J-\Ups_J)f+\hb\cdot\pr f+(\pr\hb)^{\rm T}f+f(\pr\hb)$, whose term of order zero is $y_J>0$, so that $f$ is regular when $\vk_j=\hb\mathcal H_j\hb$ with regular $\mathcal H_j$, which holds by (J2), and $\varphi=0$ when $\vk_j=0$. In the coordinate $j'=j-\varphi$ we find $\hb^{j'}=\hb^j-\hb^a\pr_a\varphi=-(y_J-\Ups_J)j'$, by the invariance condition. This proves (i).

\paragraph{The surface $j=0$.} At $j=0$ the coordinate picture and the source picture at $s_j=0$ are the same Ward identity restricted to variations of $h$. The redefinitions $u_a(h,j)$, $u_0(h,j)$ of $s_y$ in the coordinate picture are a redefinition of $s_y$ by $Y(h,s_j)$ in the source picture, whose parts linear in $s_j$ change only terms of $\cZ_\sigma$, so that by (J3) the data at $j=0$ are those of an admissible scheme of the source picture. The two pictures differ only in that the coordinate picture counts $\hb^j\pr_j\cW_F/V_p$ in $\Pi$ and $G_{aj}\hb^j$ in $G\hb$, with $\hb^j=-\vk_j$ at $j=0$, while the source picture counts the term $\vk_j\cdot m_j$ in its potential and $\vk_j(\pr_am_j-\Lambda_{ja})=\vk_jG_{aj}$ in its one-form, where $\pr_am_j-\Lambda_{ja}=G_{aj}$ since $m_j=V_p^{-1}\pr_j\cW_F$ at $j=0$ and the second variations \eqref{eq:Lambda} agree, by \eqref{eq:PiG}. Hence the pull-back of $n$ to $j=0$ is $n_{\rm src}-G_{aj}\vk_j$, where $n_{\rm src}$ is the one-form of the source picture. By (J2), Proposition~\ref{prop:flows} and the proof of Theorem~\ref{thm:main}, $n_{\rm src}=z_{aKL}\hb^K\hb^L$, and $G_{aj}\vk_j=G_{aj}\mathcal H_{j,KL}\hb^K\hb^L$. Lemma~\ref{lem:sym} gives that $\iota_0^*n$ is a regular symmetric matrix proportional to $\hb$ applied to $\hb$.

\paragraph{The surface $\Sigma$.} Let $\iota_\tau(h)$ be $(h,\tau\varphi(h))$, which is the flow of the vector field $\varphi\,\pr_j$ for the time $\tau$ applied to $\iota_0$. By the Cartan formula $\iota_1^*n-\iota_0^*n=\int_0^1d\tau\,\iota_\tau^*(d\,i_{\varphi\pr_j}n+i_{\varphi\pr_j}dn)$. The first term is exact, $d\int_0^1\iota_\tau^*(\varphi n_j)d\tau$, and its primitive vanishes where $\varphi$ does, in particular at the zeros of $\hb$. The second term is $\varphi\,(dn)_{ja}$ pulled back, since $(i_{\varphi\pr_j}dn)_j=0$, and since $\varphi=\hb f\hb$ it is of the form $z_{aKL}\hb^K\hb^L$, hence a regular symmetric matrix proportional to $\hb$ applied to $\hb$, by Lemma~\ref{lem:sym}. Thus $\iota_1^*n=d\Xi_0+T_\Sigma\hb$, with $T_\Sigma$ regular, symmetric and proportional to $\hb$, and $\Xi_0$ vanishing at the zeros of $\hb$.

\paragraph{Extension off $\Sigma$.} We expand in $j'$ in the coordinates $(h,j')$, in which $\hb^a$ does not depend on $j'$ and $\hb^{j'}=-(y_J-\Ups_J)\,j'$. We set $T_{ab}=T_\Sigma$, independent of $j'$, $T_{j'j'}=0$ and $\Xi=\Xi_0+\sum_{k\geq1}\Xi_kj'^k$, and we write $t^{(k-1)}_a$ for the coefficient of $j'^{k-1}$ in $T_{aj'}$. The component $n_{j'}$ at order $j'^{k-1}$ reads $n^{(k-1)}_{j'}=k\Xi_k+t^{(k-1)}_b\hb^b$ and fixes $\Xi_k$ once $t^{(k-1)}$ is chosen. The components along $h$ at order $j'^0$ are the previous step, and at order $j'^k$ with $k\geq1$ they read $n^{(k)}_a=\pr_a\Xi_k+(\Ups_J-y_J)\,t^{(k-1)}_a$. Inserting $\Xi_k$ we obtain
\begin{equation}
(\Ups_J-y_J)\,t_a-\tfrac1k\pr_a\big(t_b\hb^b\big)=n^{(k)}_a-\tfrac1k\pr_an^{(k-1)}_{j'} \, ,
\label{eq:tk}
\end{equation}
with $t=t^{(k-1)}$. The operator acting on $t$ is multiplication by $\Ups_J-y_J$, whose term of order zero is $-y_J\neq0$, plus terms which raise the order, since $\hb$ and $\pr\hb$ have no term of order zero. It is invertible on regular functions, which gives regular $t^{(k-1)}$ and $\Xi_k$, and $n=d\Xi+T\hb$ holds order by order in $j'$. At a zero $h_*$ of $\hb$ we have $j'=0$, so that $\Xi(h_*)=\Xi_0(h_*)=0$ and $T_{ab}(h_*)=0$. For the mixed entries we compare $dn=d(G\hb)$, which follows from $n=G\hb-d\Pi$, with $dn=d(T\hb)$. At $h_*$ and $j'=0$, using $\hb=0$, $\pr_{j'}\hb^b=0$ by (J1), $\pr_{j'}\hb^{j'}=\Ups_J-y_J$ and $\pr_a\hb^{j'}=0$ at $j'=0$, the first gives $(dn)_{j'a}=G_{aj'}(\Ups_J-y_J)-G_{j'c}\pr_a\hb^c$, and the second the same expression with $T$ in place of $G$. Since $G$ and $T$ are symmetric, $(T-G)_{j'c}((\Ups_J-y_J)\delta^c{}_a-\pr_a\hb^c)=0$, and since $\Ups_J-y_J-(\pr\hb)^{\rm T}$ has the invertible term of order zero $-y_J$, we find $T_{aj'}(h_*)=G_{aj'}(h_*)$. At $h=j=0$ the coordinates $j$ and $j'$ agree to first order, since $\pr\varphi(0)=0$, so that $G_{aj'}(0)=G_{aj}(0)$. This proves (ii).

\subsection{Several relevant coordinates}
\label{app:several}

In this subsection we prove Lemmas~\ref{lem:normalcoord} and~\ref{lem:leadmap} and Theorem~\ref{thm:several}.

\paragraph{Leading map.} We work modulo the image $\mathcal J$ of $(\tau,f)\mapsto\tau Yj+df$. A diagonal $\tau_{kk}=j^{m-e_k}$ gives $y_kj^mdj^k$, so that $j^mdj^k$ with $m_k\geq1$ lies in $\mathcal J$. For $k\neq l$, $\tau_{kl}=\tau_{lk}=j^r$ gives $y_lj^{r+e_l}dj^k+y_kj^{r+e_k}dj^l\in\mathcal J$. Taking $r=m-e_l$ for $m_k=0$, $m_l\geq2$ shows that $j^mdj^k$ lies in $\mathcal J$ whenever $m$ is not squarefree. For squarefree $m$ we write $x^M_k=j^{M\setminus k}dj^k$ with $M\ni k$, $|M|=w+1$, and the remaining relations are $y_lx^M_k+y_kx^M_l$ and $d(j^M)=\sum_kx^M_k$. Divided by $y_ky_l$, the first read $x_k/y_k+x_l/y_l=0$, which for $|M|\geq3$ forces all $x_k=0$, while for $|M|=1$ the second gives $x=0$. For $|M|=2$ the two relations are independent if and only if $y_k\neq y_l$, and otherwise $x_k-x_l$ survives, which is the condition on $W$.

\paragraph{Normal coordinates.} Invariance of $j=\varphi(h)$ reads $A\varphi+\hb^a\pr_a\varphi=-\vk+Q(h,\varphi)$. With $\varphi_k=\hb f_k\hb$ the left-hand side is $\hb(\tilde Of)\hb$ with $\tilde Of_k=Af_k+\hb\cdot\pr f_k+(\pr\hb)^{\rm T}f_k+f_k\pr\hb$, whose term of order zero is $Y$, and $\vk_k=\hb\mathcal H_k\hb$ by (J2), while $Q(h,\varphi)$ is of the same form and of higher order, so that $f$ is regular. In $j''=j-\varphi$ the linear part of the vector field is block diagonal up to a part $E$ between blocks of order one, and it is made block diagonal by $j'=(1+R)j''$ when $RY-YR=-E+(\text{terms of higher order than }R)$, which is solved by iteration since $R_{kl}$ is multiplied by $y_l-y_k\neq0$. In the Cartan formula along $\iota_\tau(h)=(h,\tau\varphi(h))$ the pull-back of $i_{\varphi\cdot\pr_j}dn$ contains $\varphi_k(dn)_{ka}$ and $\tau\pr_a\varphi_l\varphi_k(dn)_{kl}$, both proportional to $\varphi$ and hence of the form $z\hb\hb$, so that the second step of appendix~\ref{app:onerel} goes through.

\paragraph{Necessity.} If $S=G-T$ has $d(S\hb)=0$, the component $(kl)$ at $j=0$, where $\hb^k=0$ and $\pr_k\hb^m=-A'_{mk}$, reads
\begin{equation}
(SA')_{kl}-(SA')_{lk}+(\pr_kS_{la}-\pr_lS_{ka})\hb^a=0 \, ,
\label{eq:curlB}
\end{equation}
which within a block is \eqref{eq:SigmaB} with $S_\mathsf K=S_{\mathsf K\mathsf K}|_{j=0}$ and $X_{kl,a}=(\pr_kS_{la}-\pr_lS_{ka})|_{j=0}$.

\paragraph{Sufficiency.} We take the trial inner product with $S^{\rm tr}_{ab}=G_{ab}|_\Sigma-T_\Sigma$, $S^{\rm tr}_{\mathsf K\mathsf K}=S_\mathsf K$, $S^{\rm tr}_{ak}=\tfrac12\sum_{l\in \mathsf K(k)}X_{lk,a}j^l$ and other entries zero, with $S^{\rm tr}$ symmetric, which agrees with $G$ at order zero by (J4$'$). The closed two-form $\Theta=d(S^{\rm tr}\hb)$ vanishes at order zero, its components $(ab)$ vanish on $\Sigma$ by the pull-back of the Killing identity, and its components $(kl)$ within blocks vanish on $\Sigma$ by \eqref{eq:curlB} and \eqref{eq:SigmaB}. We solve $d(T''\hb)=\Theta$ in the components $(kl)$ and $(ak)$ order by order, with $T''_{ab}=0$, no entries within blocks on $\Sigma$ and no antisymmetric part of $\pr_kT''_{la}$ within blocks on $\Sigma$. Since $\hb-\hb_0$ with $\hb_0=(0,-Yj)$ has order two in every component, the equation at order $\nu$ is $d(T''^{(\nu)}\hb_0)=d\rho$ in these components, where $d\rho$ is the term of order $\nu$ of $\Theta-d(T''^{(<\nu)}\hb)$. Lemma~\ref{lem:leadmap} writes the $j$-components of $\rho$ as $\tau Yj+df$, since the obstruction at degree one within blocks is the component $(kl)$ on $\Sigma$, which vanishes by the constraints on $T''$. The components $(ak)$ are matched by $t_{ak}y_kj^k=\rho_a-\pr_af$ minus its value on $\Sigma$. For the part quadratic in $j$ we take $t_{ak}=\sum_lQ_{a,kl}j^l/y_k$ with the symmetric matrix $Q_a$ of the quadratic form, so that $\pr_lt_{ak}$ has no antisymmetric part within blocks, and the constraints are kept at every order. Finally the components $(ab)$ of $\Theta-d(T''\hb)$ do not depend on $j$ by closedness and vanish on $\Sigma$, so that $S=S^{\rm tr}-T''$ has $S\hb$ exact, and $T=G-S$ with the primitive $\Xi$ of $n-T\hb$, normalised to $\Xi_0$ on $\Sigma$, gives the theorem.

\section{Proofs at codimension one}
\label{app:codim}

In this appendix we prove the statements of section~\ref{sec:codim} and Theorem~\ref{thm:dfield}, and we relate the monomial vertices at codimension one to the vertices of minimal subtraction. We write $X=(X_F,X_n,X_c)$ for the embedding coordinates of a point of $S^d$, with $X_F\in\mathbb R^{D_0+1}$ along the defect, the normal coordinate $X_n$ and the continued part $X_c$ of dimension $m=p-D_0$.

\begin{lemma}[Chart]
\label{lem:dfchart}
Let $X_\parallel\in\mathbb B^K$, with $|X_c|=(1-|X_\parallel|^2)^{1/2}$, be the Gram coordinates of a point of the sphere with $m$ continued directions, and let $(x_\parallel,r)$ be those of its stereographic image from a point $P$ with $P_c=0$. Then $|X_c|^{m-2}d^KX_\parallel=\Omega^{K-1+m}r^{m-1}dr\,d^{K-1}x_\parallel$ for every complex $m$, with $\Omega=2/(1+x_\parallel^2+r^2)$, the cosines between the continued parts are unchanged and $|X_a-X_b|^2=\Omega_a\Omega_b|x_a-x_b|^2$.
\end{lemma}

\begin{proof}
The map $(x_\parallel,r)\mapsto X_\parallel$ does not involve $m$, and for $m=1$ it is the stereographic chart of $S^K$ on the half $x_c\geq0$, whose volume form is $\Omega^Kd^Kx$, while the volume form of $S^K$ in the coordinates $X_\parallel$ is $|X_c|^{-1}d^KX_\parallel$. Hence $d^KX_\parallel=|X_c|\Omega^Kd^Kx=\Omega^{K+1}r\,dr\,d^{K-1}x_\parallel$, and $|X_c|=\Omega r$ gives the statement. The direction of $X_c$ is that of $x_c$, and the chordal identity is an algebraic identity in the Gram variables which holds in every integer dimension.
\end{proof}

With $K=D_0+2$ for bulk points and $K=D_0+1$ for defect points the lemma gives the measures $\Omega^d$ and $\Omega^p$.

\paragraph{Proof of Proposition~\ref{prop:C1}.} We follow appendix~\ref{app:defectmero} with $q=1$ and $p=d-1$, and we write out the steps which change. Each term is multilinear in the sources of its points. We expand every source in a finite partition of unity of the ball of $(X_F,X_n)$ by smooth functions even in $X_n$ with supports of diameter less than $\varrho_0$. The distance of a point from a point $P=(P_F,0,0)$ of the sphere $S^{D_0}$ of the fixed directions along the defect is the same for the point and its mirror image, so that by the covering argument of the proof of Proposition~\ref{prop:fin}, with $S^{D_0}$ in place of $S^p$, in each term all supports avoid a neighbourhood of some such $P$. In the chart from $P$ the term becomes, by Lemma~\ref{lem:dfchart}, the flat integral \eqref{eq:ifgram} with the test function $\prod_a\Omega_a^{c_a}f_a$, with the weights $c_a$ of the vertices, in the common region of absolute convergence. Hence it suffices to treat the flat integrals with test functions of the class, and the statement with one defect point held fixed is the Gram reduction of~\cite[app.~B.3]{Reehorst:sphere}, in which the continued direction of that point becomes one more fixed direction and the defect does not enter.

We begin with the Gaussian integral. In the representation with Schwinger parameters a point has $D_0$ integer and $m$ continued coordinates along the defect, and a bulk point also its normal coordinate. We find that the exponent splits into a quadratic form $\mathsf K$ on the parallel parts of all $n+\hat n$ points, with $p$ components, and a form $\mathsf K_\perp$ on the normal coordinates of the $n$ bulk points, with one component. At an interface $\mathsf K_\perp=\mathsf K_{BB}$ of Lemma~\ref{lem:Aschw}. At a boundary a line between $x$ and the image of $y$ contributes $\alpha(x_n+y_n)^2$ and a self-image line $4\alpha x_n^2$, so that $\mathsf K_\perp=\sum_e\alpha_ev_ev_e^{\rm T}$, where $v_e$ is $e_i-e_j$, $e_i+e_j$, $2e_i$ or $e_i$ for an ordinary line, an image line, a self-image line and a line to a defect point or to $\infty$. We see that this is the Laplace matrix of a signed graph with a ground. By the formula of Cauchy and Binet its determinant is the sum over the sets $F$ of $n$ edges with independent columns $v_e$ of $\prod_{e\in F}\alpha_e$ times the square of their determinant, which is a power of four, and its cofactors are sums of such monomials over the sets $F$ which become independent when one edge is added. At a boundary the sum over the choices of ordinary and image lines is invariant under the reflection of the normal coordinate of each bulk point separately, which exchanges the ordinary and the image lines at that point, while the self-image lines and the sources of the even class are even and the bulk vertices are invariant under $\mathsf J$. Hence the integral over the half-space is $2^{-n}$ times the integral over all normal coordinates. The parallel integral is that of Ingham and Siegel in the $m$ continued directions, for ${\rm Re}\,m>n+\hat n-1$, and the normal integral is an ordinary Gaussian integral. Hence we obtain \eqref{eq:Aschw} with $q=1$ and $\mathsf K_\perp$ in place of $\mathsf K_{BB}$. Lines of the field of the interface join interface points and enter $\mathsf K$ only.

We next consider the sectors. The exponents \eqref{eq:Aexp} hold with $q=1$, with a term $2\Delta_{\hat\phi}$ for each line of the interface field in place of $2\Dp$, where ${\rm rk}'$ is the rank in the matroid of the columns $v_e$, the graphic matroid of $\Gamma'_\infty$ at an interface, and $\mathsf k'$ is the number of components without $\infty$ which contain no defect point, no self-image line and no cycle with an odd number of image lines. We note that their derivation uses only the scaling of $\det\mathsf K$ and $\det\mathsf K_\perp$ in a sector and the sets which enter the pairings, and the bounds $b'^+\geq0$ and $b'^-\geq-1$ hold with the sets $F$ above in place of the forests. We find $\mathsf k'\leq|\mathsf S_B|$, since a component counted by $\mathsf k'$ consists of bulk points of $\mathsf S$, and $\mathsf k\leq|\mathsf S|$, while the second bound of \eqref{eq:Arho}, which fails at a boundary, is not used. A self-image line has the rank zero in $\Gamma_\infty$ and the rank one in the matroid of $\mathsf K_\perp$.

We now consider the exponents $z_j^+$ for large parameters. Let $\mathsf a^+$ contain $l$ lines of $\phi$, $\hat l$ lines of the interface field and $r$ marked lines. On the line $2\Dp=d-2$, $2\Delta_{\hat\phi}=d-3$ we obtain
\begin{equation}
2z_j^++2\nu=d\,\big({\rm rk}-l-\hat l\big)+2l+3\hat l-{\rm rk}+{\rm rk}'-2r+2\textstyle\sum b^++2\nu \, ,
\end{equation}
with the sum over the pairings of both kinds. If this vanishes identically, then ${\rm rk}=l+\hat l$, so that $\mathsf a^+$ is a forest of single lines in $\Gamma_\infty$ without self-image lines, and the constant is $l+2\hat l+{\rm rk}'-2r+2\sum b^++2\nu$. As in the proof of Proposition~\ref{prop:Aline} each marked line places its difference in a pairing with $b\geq1$, and a pairing holds at most two differences, so that $\sum b^+\geq\tfrac12r$ and the constant is at least $(l-r)+2\hat l+{\rm rk}'$. We see that for $r\geq1$ it is positive since a marked line has a bulk end and is independent in the matroid of $\mathsf K_\perp$, and for $r=0$ it is at least $l+2\hat l\geq1$. The coefficient of $\Dp$ in $z_j^+$ is $-l\neq0$ when $\mathsf a^+$ contains a line of $\phi$, and otherwise the coefficient of $\Delta_{\hat\phi}$ is $-\hat l\neq0$, so that no such exponent is a hyperplane of fixed $d$.

We next consider the exponents $z_j^-$ for small parameters. On the same line
\begin{equation}
2z_j^-+2\nu=d\,\big(\Theta+\hat\Theta+2|\mathsf S|-\mathsf k\big)-2\Theta-3\hat\Theta-2|\mathsf S_D|+\mathsf k-\mathsf k'+2\mathsf b+2\nu \, ,
\end{equation}
with $\hat\Theta$ the analogue of $\Theta$ for the lines of the interface field. For empty $\mathsf S$ we find that the coefficient of $d$ is the number of lines of $\mathsf a^-$. For non-empty $\mathsf S$ identical vanishing requires $\Theta+\hat\Theta=\mathsf k-2|\mathsf S|\leq-|\mathsf S|$, and then $2\mathsf b+2\nu=\mathsf k+\mathsf k'-4|\mathsf S|+2|\mathsf S_D|+\hat\Theta\leq-2|\mathsf S_B|-|\mathsf S_D|+\hat\Theta$, which contradicts $\mathsf b\geq(\mathsf h-\tfrac52n_{\max})|\mathsf S|$ for large $\mathsf h$, since $\hat\Theta$ is bounded by the number of lines of the graph. A hyperplane of fixed $d$ needs $\Theta=0$, and it then lies at a value of $d$ which leaves every compact set as $\mathsf h$ grows, as in the proof of Proposition~\ref{prop:Aline}.

Finally we continue the terms from the region in which they converge. In the region with small positive ${\rm Re}\,\Dp$ and ${\rm Re}\,\Delta_{\hat\phi}$ and large ${\rm Re}\,d$ every exponent has a positive real part, since a set with a bulk point has a positive coefficient of $d$ and a set of defect points has $(\hat n-1)p-2\Dp l-2\Delta_{\hat\phi}\hat l$ with a large real part, and the factors $\Omega_a^{c_a}$ converge. We continue each term by~\cite[Lemma~26]{Reehorst:sphere}, with poles on the hyperplanes $z_j^\pm+\nu=0$ only, of which none contains the line. The candidates are those of Lemma~\ref{lem:Acand} with $q=1$ and the exponents of all lines, with $m$ in place of $q$ in the terms with $\vartheta$, which run over all points, and at a boundary with the collapse of bulk points onto the plane without a defect point, which form a locally finite set since the coefficient of $d$ of each bracket is a non-negative integer. As in the proof of Proposition~\ref{prop:C} in appendix~\ref{app:defectmero}, \cite[Lemmas~29 to~31]{Reehorst:sphere} and the covering give the exclusion of the line and the bounds for all sources. The vertices of the current reduce to marked lines by the integration by parts of~\cite[app.~D.3]{Reehorst:sphere}, which acts at bulk points only. At a boundary a set whose only large lines are $k\geq1$ self-image lines at one bulk point has $2z^+=-2k\Dp+1+2b^+$, which on the line vanishes at $d=2+(1+2\nu)/k$, a point. \qed

\paragraph{Proof of Proposition~\ref{prop:rot1}.} We follow~\cite[app.~C.7]{Reehorst:sphere} for the covariance. The conformal map generated by $\sigma=b\cdot X$ with $b$ among the fixed directions along the defect acts projectively on the fixed embedding coordinates, among which $X_n$, multiplies the radius of the continued part by its conformal factor $\Omega_f$ and leaves the cosines among the continued parts unchanged, so that the bulk measure changes by $\Omega_f^d$ for complex $d$. Since $b\perp e_n$ it multiplies $X_n$ by $\Omega_f$ and maps the equator to itself, where it acts as a conformal map of $S^p$, whose measure changes by $\Omega_f^p$ by the same computation with $D_0$ fixed coordinates. The squared chordal distances change by $\Omega_f(X)\Omega_f(Y)$, also between $X$ and $\bar Y$, since the reflection commutes with the map and $\Omega_f(\bar Y)=\Omega_f(Y)$. For a self-image line $|2x_n|^{-2\Dp}$ we use the case $Y=X$. We find that a propagator leg gives $\Omega_f^{-\Dp}$ at its end, and a defect point with $\ell_D$ legs gives $\Omega_f^{p-\ell_D\Dp}$, the factor of its weight, as in appendix~\ref{app:defectmero}. In the region of convergence we obtain the covariance of each term from the change of variables, and by the meromorphy of both sides it holds on the line away from the poles. For the rotations we follow~\cite[app.~B.3]{Reehorst:sphere}. With a defect point $Y$ held fixed the integral over the other points is again of the form of \eqref{eq:ifgram}, with the continued direction of $Y$ as one more fixed direction along the defect, by Proposition~\ref{prop:C1}. We note that the integrand depends on $Y$, $b$ and the other points through scalar products, the normal coordinates enter only through the lengths and the reflection, and the measure is invariant under the orthogonal transformations of the enlarged fixed space along the defect, which act on $b$ and $Y$. At constant sources we find that the one-point function is constant, and that the integral with $b\cdot X$ at another point is linear in $b$ and invariant, hence a multiple of $b\cdot Y$. \qed

\begin{lemma}[Leading poles]
\label{lem:dfeps0}
Let $p_c\geq3$, and let the defect be one of Theorem~\ref{thm:codim} or of Theorem~\ref{thm:codimzero} or the interface of section~\ref{sec:dfield}. In the proofs of Lemmas~\ref{lem:low} and~\ref{lem:transparent}, Proposition~\ref{prop:flat} and Theorem~\ref{thm:regW}, Lemmas~\ref{lem:potential} and~\ref{lem:coh} and the independence of the jets are applied to coefficients of leading poles at $\vep=0$, and in the proof of Proposition~\ref{prop:fin} the uniqueness step of appendix~\ref{app:coh} is applied order by order in $\vep$. At $\vep=0$ these statements hold in their form at $p=p_c$ and $q=1$, and Lemma~\ref{lem:moments} is not needed.
\end{lemma}

\begin{proof}
In the proof of Proposition~\ref{prop:flat} the coefficient of $\vep^{-\mathsf r}$ in the Ward identity tested against a far source is an integral of smooth functions with separated supports, holomorphic in $\vep$, which at $\vep=0$ is an integral over $\mathbb R^{p_c}$ of functions of the class. Near a point with $x_c\neq0$ these are arbitrary smooth functions, since at $\vep=0$ the defect has one continued direction. Lemma~\ref{lem:potential} at $p=p_c$ applies, since the free dimensions of the operators of the even sources are not exceptional. For the restricted operators this follows from the bound $\tfrac12(p_c-1)$ of Proposition~\ref{prop:free1}, which lies above the exceptional exponents $\tfrac12(p_c-2)-j$, and for the interface of section~\ref{sec:dfield} from step (4) of appendix~\ref{app:dfield}, where only the field of the interface has an exceptional dimension and its source vanishes. For the defects of Theorem~\ref{thm:codimzero} the further source $s_{\rm d}$ has the free dimension three, which is not exceptional. The proofs of Lemmas~\ref{lem:low} and~\ref{lem:transparent} apply Lemma~\ref{lem:far}(i) to coefficients of leading poles of the same kind, so that the same argument holds for them. A cocycle condition is a polynomial identity in the jets, and at $x_c\neq0$ the jets of the class are those of arbitrary functions even in $x_n$, so that Lemma~\ref{lem:coh} applies at $p=p_c$ and $q=1$. We evaluate its primitive at $p=p_c$, so that it is a pure pole, as in the proof of Theorem~\ref{thm:regW}. The vanishing of the visible part for $b$ along the continued direction follows at $\vep=0$ from that for $b$ along the $D_0=p_c-1\geq2$ integer directions along the defect, since the visible part is then a covariant expression in $p_c$ dimensions. The independence of the jets in the proof of Theorem~\ref{thm:regW} applies to the full coefficients by iteration in the powers of $\vep$, and the uniqueness step in Proposition~\ref{prop:fin} integrates along $t\omega$ and uses neither $p$ nor the jets. We note that Lemma~\ref{lem:moments} concerns exceptional even sources, of which there are none for the same reasons.
\end{proof}

\paragraph{Proof of Theorem~\ref{thm:codim}.} We go through the proofs of Theorem~\ref{thm:flat} and Corollary~\ref{cor:flat}. Proposition~\ref{prop:C} is replaced by Propositions~\ref{prop:C1} and~\ref{prop:rot1}, which give Property~\ref{c:cov} through the proof of Proposition~\ref{prop:covrot}, and Lemma~\ref{lem:rotinv} is replaced by the rotation statements of Proposition~\ref{prop:rot1}, which are the only properties of the rotations that the proof of Proposition~\ref{prop:killing} uses. In the Killing identity the second variation in the directions $(b\cdot Y)e_a$ and $(b'\cdot Y)e_b$ is $\Lambda_{ab}(b\cdot b')V_p/(p+1)$, with a constant $\Lambda_{ab}$, by the statement of Proposition~\ref{prop:rot1} with one point held fixed, which replaces the argument with ${\rm SO}(p+1)$. We take the functional of Lemma~\ref{lem:ident1} for even $p_c$, whose premises hold since the density $\cX_D$ has the form of section~\ref{sec:barefunctional} with dimensions counted at $\vep=0$, and $W^\flat_D$ is the renormalised defect functional for odd $p_c$ by Proposition~\ref{prop:class1}. We note that Lemma~\ref{lem:vecfield} holds since its proof is pointwise, and that Lemma~\ref{lem:rot} holds with Lemma~\ref{lem:even} for $a_n|$ and the symmetry of Theorem~\ref{thm:codim} for a term localised on the defect. By Proposition~\ref{prop:class1} we find that the Weyl variations are built from the blocks of section~\ref{sec:blocks} at $q=1$, Lemma~\ref{lem:parity} holds, and only the even sources enter the one-form $n_a$. The Killing identity, Lemma~\ref{lem:sym}, Proposition~\ref{prop:generic}, Lemmas~\ref{lem:change}, \ref{lem:scheme} and~\ref{lem:rel} and Proposition~\ref{prop:flows} use, as we see from their proofs, $p$ only through $\int v\cdot\hat\nabla F=-p\int\hat\sigma F$, which Lemma~\ref{lem:ckv1} supplies, through the curvature $\hR/(p(p-1))$ of \eqref{eq:Y}, which needs $p_c\geq2$, and through the term of order zero $p_c-y$ of $O$, which is invertible for $0<y<p_c$. Proposition~\ref{prop:free}, Lemma~\ref{lem:E} and Proposition~\ref{prop:tensors}(ii) are replaced by Proposition~\ref{prop:free1}. Lemma~\ref{lem:low}, Proposition~\ref{prop:flat} and Theorem~\ref{thm:regW} use the flat Ward identity, whose invariance is the flat form of Proposition~\ref{prop:rot1} through the proof of Lemma~\ref{lem:flatinv}, together with Hypothesis~\ref{hyp:defect}(b) in part (c) of Lemma~\ref{lem:low} and in the last statement of Theorem~\ref{thm:regW}, and for $p_c\geq3$ with Lemma~\ref{lem:dfeps0} in place of Lemmas~\ref{lem:potential}, \ref{lem:coh} and~\ref{lem:moments}. For the couplings Proposition~\ref{prop:flat} uses, for every $p_c$, the positivity of $\int\!\!\int\chi^n\eta\,|x-x'|^{-2p}$, which holds for non-negative functions of the class. For $p_c=2$ there is no even relevant defect source, so that Proposition~\ref{prop:flat} gives the regularity of $\hb$, Lemma~\ref{lem:low} and Theorem~\ref{thm:regW} are not used, Property~\ref{c:reg}(b) and part (b) of Lemma~\ref{lem:G0} are empty, and the admissibility in Proposition~\ref{prop:fin} concerns $\hb$ alone. The uniqueness step of appendix~\ref{app:coh} in Proposition~\ref{prop:fin} integrates along $t\omega$ in $\cB_1$ and uses neither $p$ nor the jets. In Proposition~\ref{prop:fin} we use that the path of backgrounds stays in the even class, since $\sigma=-\log\Omega$ is even, and the covering by caps concerns the sphere $S^{D_0}$ of the fixed directions along the defect, on which the sources of the class depend, as in~\cite[app.~G.8]{Reehorst:sphere}, while the bulk enters through Hypothesis~\ref{hyp:bulk}(a). Theorem~\ref{thm:main} and Lemma~\ref{lem:G0} then give the gradient formula and the term of order zero, by Proposition~\ref{prop:low} at $p=p_c-\vep$ and Lemma~\ref{lem:ident1}. For a boundary we apply the same steps with the propagator \eqref{eq:image}, and the free one-point functions of the restricted operators, which the proof of Lemma~\ref{lem:G0} uses, vanish also there, since a self-image line at a point of the boundary has length zero, and the other properties which that proof uses hold as stated after Definition~\ref{def:FD}. The reference term of \eqref{eq:FD} does not depend on $h$ and $s$, so that it drops out of the Killing identity by the proof of Proposition~\ref{prop:killing}, it is transported along its own path in Proposition~\ref{prop:fin}, and the boundary at the renormalised $h\equiv0$ enters only through Hypothesis~\ref{hyp:codim}. \qed

\subsection{Derivative vertex}
\label{app:Yred}

For the cubic interface the set of an interface vertex and a bulk vertex joined by three lines has one leg $\phi$, at the bulk point, and its rooted integral is isotropic in $d$ dimensions. At a Neumann boundary it is even in the normal coordinate and again isotropic. Hence its counterterm of minimal subtraction is a vertex $Y_r(\pr^2\phi_r)|$ on the defect, with $Y_r$ a nonzero multiple of the product of the defect and the bulk coupling divided by $\vep$, and the bare functional of minimal subtraction contains these vertices, which are not monomial vertices. With continued $q$ the same vertices are reduced by the bulk equation of motion by Proposition~\ref{prop:normal}, at vanishing bare gauge field of the scalar rotations. At fixed codimension the leg of such a vertex is a contact term on the line, since $\pr^2|x|^{-2\Dp}=2\Dp(2\Dp+2-d)|x|^{-2\Dp-2}$ vanishes there at separated points. For one such leg at a bulk point we find in the cases we computed that the vertex equals $Y_r$ times the bulk vertex moved to the defect (appendix~\ref{app:checks}). In general this reduction follows from a condition on the location and the order of the poles, which we state in the following proposition.

For a graph with monomial vertices in which each bulk point $z$ carries an additional factor $|z_n|^{-\lambda_z}$ with an independent exponent $\lambda_z$, we call a \emph{cluster} a set $\mathsf B$ of points which is connected by lines and has at least two points, or a single bulk point. For a cluster with $b$ bulk points, $\hat n$ defect points and $L$ lines we write
\begin{equation}
e(\mathsf B)=b\,d+(\hat n-1)\,p-2\Dp L-\sum_{z\in\mathsf B}\lambda_z \, ,
\label{eq:clusterexp}
\end{equation}
which is the exponent of the collapse of $\mathsf B$ onto a point of the plane. At a boundary the lines to image points count as lines.

\begin{proposition}[Derivative vertex]
\label{prop:Yred}
Let the defect be the cubic interface or the cubic Neumann boundary of $\phi^4$ theory, let the bare gauge field of the scalar rotations vanish, which holds for one field and at constant bulk couplings with $a=0$, and let the bare functional in flat space contain the vertices $Y_{r,0}(\pr^2\phi_r)|$ besides the monomial vertices. Assume the following pole condition for the integrals with the factors $|z_n|^{-\lambda_z}$, with sources of the even class. Near every point of the line $\ell_j=\{\Dp=\tfrac12(d-2),\ \lambda_z=j_z\}$, for integers $j_z\geq0$, outside a discrete set of $d$, the integral is a finite sum of terms $I_{\mathcal N}\prod_{\mathsf B\in\mathcal N}(e(\mathsf B)+\nu_{\mathsf B})^{-1}$, with $I_{\mathcal N}$ holomorphic, where $\mathcal N$ runs over the laminar families of clusters with even integers $\nu_{\mathsf B}\geq0$ whose hyperplanes $e(\mathsf B)+\nu_{\mathsf B}=0$ contain $\ell_j$. For a family of single bulk points $z$ with $\nu_{\{z\}}=0$, that is with $j_z=1$, the restriction of $I_{\mathcal N}$ to $\ell_j$ is the iterated residue, the integral in which these points lie on the plane, times $2^{|\mathcal N|}$ at an interface and times one at a boundary. Then on the line every graph equals the graph in which each vertex $Y_{r,0}(\pr^2\phi_r)|$ whose leg ends at a bulk vertex is replaced by $Y_{r,0}$ times this bulk vertex with the leg removed and its point moved to the defect. A graph vanishes on the line when the leg of such a vertex ends at a defect point or when two or more such legs end at one bulk point. Hence the bare functional equals the functional with monomial vertices in which $h_{ijk,0}$ is replaced by $h_{ijk,0}+\lambda_{0,ijkr}Y_{r,0}$ and the bare source of $\phi_r|$ receives the term $Y_{r,0}\,\sM|$.
\end{proposition}

\paragraph{Proof of Proposition~\ref{prop:Yred}.} We write $l=2\Dp+2-d$, which vanishes on the line. A leg of a vertex $Y_{r,0}(\pr^2\phi_r)|$ to a defect point $y$ is $\pr^2_x|x-y|^{-2\Dp}=2\Dp\,l\,|x-y|^{-2\Dp-2}$ with $x$ and $y$ on the plane, and the Laplacian of the plane gives $\hat\nabla^2_x|x-y|^{-2\Dp}=2\Dp(2\Dp+2-p)|x-y|^{-2\Dp-2}$, so that the leg is $l/(2\Dp+2-p)$ times $\hat\nabla^2_x|x-y|^{-2\Dp}$. We integrate $\hat\nabla^2$ by parts onto $Y_{r,0}$, which gives $l/(2\Dp+2-p)$ times a graph with the monomial vertex $(\hat\nabla^2Y_{r,0})\phi_r|$, where $2\Dp+2-p=1$ on the line. This applies also when both ends of the leg are such vertices.

For a leg to a bulk point $z$ we integrate over the point $x$ of the vertex first, in the region of convergence, and we obtain at $z$ the factor
\begin{equation}
\mathcal P(z)=2\Dp\,l\int d^px\,Y_{r,0}(x)\,|x-z|^{-2\Dp-2} \, ,
\end{equation}
twice this at a Neumann boundary, where both terms of \eqref{eq:image} agree for $x$ on the plane. With $t=z_n$ and the expansion of $Y_{r,0}$ around the foot of $z$ on the plane we find $\mathcal P=l\big(|t|^{-1-l}A(z_\parallel,t^2)+E(z_\parallel,t^2)\big)$, since $p-2\Dp-2=-1-l$, with $A$ and $E$ smooth and holomorphic in $l$ near $l=0$. The coefficients of $A$ are Gamma functions of $\tfrac12(1+l)-k$ and those of $E$ finite parts of integrals over the plane, both with poles at odd $l$ only. For constant $Y_{r,0}$ we find $C_\phi\mathcal P=(\tfrac12+{\rm O}(l))\,Y_{r,0}\,l|t|^{-1-l}$ at an interface, and $l|t|^{-1-l}$ tends to $-2\delta(t)$ as $l\to0$, so that $C_\phi\mathcal P$ tends to $-Y_{r,0}\delta(t)$, the contact term of $\pr^2(C_\phi|x|^{2-d})=-\delta^d(x)$. At a Neumann boundary the factor two of $\mathcal P$ compensates the half-line $t\geq0$. A bulk point $z$ at which $s_z$ such legs end therefore carries $l^{s_z}$ times a sum of terms $|t|^{-j_z(1+l)}$ with $0\leq j_z\leq s_z$ and smooth coefficients even in $t$. A graph with $S$ legs to bulk points and $S'$ legs to defect points is thus $l^{S+S'}$ times a sum of integrals with monomial vertices and the factors $|z_n|^{-\lambda_z}$ at $\lambda_z=j_z(1+l)$, which tend to $\ell_j$ as $l\to0$.

On $\ell_j$ the exponent \eqref{eq:clusterexp} of a cluster is $d\,(b+\hat n-1-L)+2L-\hat n+1-\sum_{z\in\mathsf B}j_z$. Hence the hyperplane $e(\mathsf B)+\nu=0$ contains $\ell_j$ only if $L=b+\hat n-1$ and $\kappa(\mathsf B)=\nu$, where $\kappa(\mathsf B)=\sum_{z\in\mathsf B}j_z-2b-\hat n+1$, so that by the pole condition $\kappa(\mathsf B)$ is even and non-negative. We now show that a laminar family $\mathcal N$ of such clusters has at most $\sum_z\lceil j_z/2\rceil$ members. For $\mathsf B\in\mathcal N$ let $\beta(\mathsf B)$ be $\sum_{z\in\mathsf B}\lceil j_z/2\rceil$ minus the number of members of $\mathcal N$ contained in $\mathsf B$. We show $\beta(\mathsf B)\geq\tfrac12\kappa(\mathsf B)$ by induction. Let $\mathsf C_1,\dots,\mathsf C_k$ be the maximal members properly contained in $\mathsf B$, and let the remaining points of $\mathsf B$ be $b_F$ bulk points, $o_F$ of them with odd $j_z$, and $\hat n_F$ defect points, with the sum $J_F$ of the $j_z$. Then $\kappa(\mathsf B)=\sum_i\kappa(\mathsf C_i)-k+J_F-2b_F-\hat n_F+1$ and $\beta(\mathsf B)=\sum_i\beta(\mathsf C_i)+\tfrac12(J_F+o_F)-1$, so that by the induction hypothesis it suffices that $o_F+2b_F+\hat n_F+k\geq3$. Since $\kappa(\mathsf B)$ and the $\kappa(\mathsf C_i)$ are even, $J_F-\hat n_F-k+1$ is even, and with $J_F\equiv o_F$ we find that $o_F+\hat n_F+k$ is odd. For $b_F\geq1$ the sum is therefore at least three. For $b_F=0$ we have $o_F=0$ and $\hat n_F+k$ odd, and $\hat n_F+k=1$ would make $\mathsf B$ equal to $\mathsf C_1$ or a single defect point, which is not a cluster, so that $\hat n_F+k\geq3$. Summing $\beta\geq\tfrac12\kappa\geq0$ over the maximal members of $\mathcal N$ gives the bound.

Hence each term of the pole condition has a pole of order at most $\sum_z\lceil j_z/2\rceil\leq\sum_z\lceil s_z/2\rceil$ in $l$, and the graph is $l^{S+S'}$ times a function with a pole of at most this order near the points of the line outside a discrete set. If $S'\geq1$ or some $s_z\geq2$, this order is below $S+S'$, since $\lceil s/2\rceil<s$ for $s\geq2$, and the graph vanishes on the line. Let all $s_z\leq1$ and $S'=0$. Then $\sum_{z\in\mathsf B}j_z\leq b$ for every cluster, and $\kappa(\mathsf B)\geq0$ requires $b+\hat n\leq1$, so that the clusters whose hyperplanes contain $\ell_j$ are the single bulk points with $j_z=1$, for which $e(\{z\})=1-\lambda_z=-l$. The order $S$ is reached only by the term with all $j_z=1$ and the family of all these points. By the pole condition its value on the line is the integral with each such $z$ on the plane, times the factor of its residue, and with the normalisation above each leg gives the contact term $-\delta^d$. As in the proof of Proposition~\ref{prop:normal}, the factor $-1$ of each contact and the sign of the bulk vertex in $e^{-S}$ turn the bulk vertex at $z$ into $Y_{r,0}\pr_rV(\phi|)$ at the point of the defect, where the potential $V$ contains $\tfrac1{4!}\lambda_0\phi^4$ and the mass source. For $\tfrac1{4!}\lambda_{0,ijkr}\phi_i\phi_j\phi_k\phi_r$ this is the vertex $\tfrac1{3!}\lambda_{0,ijkr}Y_{r,0}\phi_i\phi_j\phi_k|$, which shifts $h_{ijk,0}$, and the mass source gives $Y_{r,0}\sM|\phi_r|$. \qed

The term of a graph with $S$ such legs at bulk points carries the factor $(2\Dp+2-d)^S$, and the proof counts the clusters whose hyperplanes contain the line, by which the order of the pole is at most $\sum_z\lceil s_z/2\rceil$ when $s_z$ legs end at the bulk point $z$. When each bulk point carries at most one leg, only the term in which every leg gives a pole reaches the order $S$, and its coefficient is the contact term of the equation of motion. The coefficients $Y_{r,0}$ are pure poles which vanish at $h=0$ and have no term of degree zero or one, so that the new bare couplings have the bare form of section~\ref{sec:barefunctional}, and the term $Y_{r,0}\sM|$ has the form of $F_t$. Hence under the pole condition, and at vanishing gauge field of the scalar rotations, part (a) of Hypothesis~\ref{hyp:defect} with monomial vertices is equivalent to the finiteness of minimal subtraction with the vertices $Y_r(\pr^2\phi_r)|$, by the uniqueness of minimal subtraction. We do not prove the pole condition at non-integer $p$. The evenness of $\nu_{\mathsf B}$, which follows from the point reflection through a point of the plane, holds at non-integer $p$ as well, since the components of the relative positions in the continued directions enter only through their scalar products, which the reflection leaves unchanged. For the cubic interface the forthcoming work~\cite{Reehorst:finite} proves the conclusion of the proposition without the pole condition for the graphs in which each bulk point carries at most one leg of the vertices $Y_{r,0}(\pr^2\phi_r)|$ and no such leg ends at a defect point, and for the graphs of a single bulk point joined to defect points only by such legs and by lines without derivatives. The boundary and the other graphs with two or more such legs at one bulk point or with such a leg at a defect point remain open there. The rule is stated for monomial vertices and the vertices $Y_{r,0}(\pr^2\phi_r)|$, and it does not extend to the vertices $\theta^{ij}\phi_i\pr_n\phi_j|$ of the couplings of weight zero of section~\ref{sec:codimzero}. At the interface a graph with one bulk vertex joined to the leg of a vertex $Y_{r,0}(\pr^2\phi_r)|$ and to the legs $\pr_n\phi$ of two of these vertices has, for suitable sources, a nonzero value in the plane of $(d,\Dp)$, while the rule gives zero, as the forthcoming work~\cite{Reehorst:finite} proves. With several fields, non-constant bulk couplings or a nonzero gauge field the reduction also needs the contacts at the vertices of the current, as for Proposition~\ref{prop:normal}. Note that Theorem~\ref{thm:codim} does not use this equivalence, since its hypothesis is stated for the functional with monomial vertices, and neither do the values \eqref{eq:ifF} and \eqref{eq:bdyF}.

\subsection{Interface with its own field}
\label{app:dfield}

In this subsection we prove Theorem~\ref{thm:dfield}, with one bulk field $\phi$ and one interface field $\hat\phi$, at $p_c=3$, with $D_0=2$ and $m=1-\vep$.

For the source $s_2$ the cohomology of dimension two is explicit. On $\cB_1$ the extrinsic curvature and the Weyl tensor vanish, so that the Gauss equation gives $\hR=2(p-1)(J-P_{\perp \perp})$ at the interface, and $\hR$ and $P_{\perp \perp}$ span the curvature scalars of dimension two. We find $(\delta^{\rm cl}_\sigma+2\sigma)\hR=-2(p-1)\hat\nabla^2\sigma$, $(\delta^{\rm cl}_\sigma+2\sigma)P_{\perp \perp}=-\nabla_\perp\nabla_\perp\sigma$ and $(\delta^{\rm cl}_\sigma+2\sigma)\hat\nabla^2h=(p-2)\hat\nabla\sigma\cdot\hat\nabla h$, while a term $\hat\nabla\sigma\cdot\hat\nabla h$ of a cocycle is visible for $\sigma=2b\cdot x$ and vanishes by the argument of Proposition~\ref{prop:flat}. Hence a cocycle $a\hat\nabla^2\sigma+b\nabla_\perp\nabla_\perp\sigma$ has the primitive $-\tfrac{a}{2(p-1)}\hR-bP_{\perp \perp}$, evaluated at $p=3$, which fixes $A$ and $C$. The self-energies of $\hat\phi$ at the orders $h_6^2$ and $h_4^2$ have kernels whose residue at $\vep=0$ is proportional to the eigenvalue $(l+\tfrac32)(l+\tfrac12)$ of the conformal Laplacian on $S^3$, so that their pole is removed by the rescaling $\hat{\mathsf Z}$ of the field $\hat\phi$ and contributes nothing to $A$ and $C$ at these orders.

\paragraph{Proof of Theorem~\ref{thm:dfield}.} We go through the proof of Theorem~\ref{thm:codim}, which follows that of Theorem~\ref{thm:flat}. The integrals are those of Proposition~\ref{prop:C1}, part (a) of Hypothesis~\ref{hyp:defect} follows from Hypothesis~\ref{hyp:dfield} by step (2) below, its part (b) and the free data are shown in steps (3) and (4), and the analytic lemmas are replaced by Lemma~\ref{lem:dfeps0}. The field $\hat\phi$ enters the proof at five places, which we now go through.

(1) Integrals. Proposition~\ref{prop:C}(iii) and Lemma~\ref{lem:rotinv} are replaced by Proposition~\ref{prop:rot1}, which holds for the lines of $\hat\phi$, since such a line of exponent $\Delta_{\hat\phi}$ gives $\Omega^{-\Delta_{\hat\phi}}$ at its ends under a conformal map which preserves the equator, and with one point held fixed by Proposition~\ref{prop:C1}. The flat Ward identity follows as in the proof of Lemma~\ref{lem:flatinv}, with the boost of $S^d$ along $P\in S^{D_0}$ as the dilatation of the chart and the boosts along the other directions of $S^{D_0}$ as the special conformal transformations with $b$ along the two integer directions, which are the only ones the visible part needs. The Killing identity then follows as in the proof of Theorem~\ref{thm:codim}.

(2) Bare form. The flat bare functional of Hypothesis~\ref{hyp:dfield} is written in the field $\hat\chi$ with $\hat\phi=\hat{\mathsf Z}\hat\chi$, where $\hat{\mathsf Z}=(1+\hat\zeta)^{-1/2}$ and $\hat\zeta$ is a real pure pole in $(h,g|)$ which vanishes at $h=0$ and has no term of degree zero or one, and where the legs of $\phi$ at the interface carry the rescaling $\mathsf Z|$ of the bulk field, with $\mathsf Z|^2-1$ a real pure pole in $g|$ without term of degree zero or one. Each leg of $\hat\phi$ at a vertex carries $\hat{\mathsf Z}$ at that point. Hence the vertex $\tfrac1{6!}h_6\hat\phi^6$ enters through the effective bare coupling $h_{6,0}\hat{\mathsf Z}^6$, the vertex $\tfrac14h_4\hat\phi^2\phi^2$ through $h_{4,0}\hat{\mathsf Z}^2\mathsf Z|^2$, and the source of $\hat\phi^2$ through $s_{2,0}\hat{\mathsf Z}^2$. Powers and products of pure poles are pure poles, and $\hat{\mathsf Z}^6-1$ and $\hat{\mathsf Z}^2\mathsf Z|^2-1$ are pure poles without term of degree zero or one in $(h,g|)$, since $\hat\zeta$ and $\mathsf Z|^2-1$ have none. By Hypothesis~\ref{hyp:dfield} the bare marginal couplings, with these factors included, are $\mu^{\vep k}(h+L_h)$ with real pure poles $L_h$ which vanish at $h=0$ and have no term of degree zero or one. This is the bare form of section~\ref{sec:barefunctional}, and the factor $\hat{\mathsf Z}^2$ of the source is part of $Z_t(h,g|)$, which equals one at $h\equiv0$. The lines are those of $\hat\chi$, and $\hat{\mathsf Z}$ enters only through the legs at the vertices, so that couplings which depend on the point give no further term. The weight of each vertex does not depend on $\hat{\mathsf Z}$, so that \eqref{eq:defcurved} defines the functional on $\cB_1$ and on the spheres, and Lemma~\ref{lem:vecfield}, whose proof is pointwise in the couplings, gives $\hb$ and $\Ups$ from these effective bare quantities.

(3) Free data. At $h=g=0$ the operators $\hat\phi^6$, $\hat\phi^2\phi^2|$ and $\hat\phi^2$ are primaries of the free interface theory, the product of the free field $\hat\phi$ and the trivial interface of the free bulk, with the exponents $6\Delta_{\hat\phi}=3-3\vep$, $2\Delta_{\hat\phi}+2\Dp=3-2\vep$ and $2\Delta_{\hat\phi}=1-\vep$, positive two-point coefficients and vanishing two-point functions between different monomials, so that Property~\ref{c:twopt} holds without a change of basis. At $h\equiv0$ the field $\hat\phi$ is free and decoupled from the bulk, so that no graph connects the source $s_2$ with any bulk source, $Z^{\rm b}=1$ for $s_2$, and Hypothesis~\ref{hyp:defect}(b) holds. Hypothesis~\ref{hyp:bulk}(a) concerns the bulk and holds for $\phi^4$ theory as in section~\ref{sec:corollaries}, since Hypothesis~\ref{hyp:dfield} contains the bulk finiteness statement at $h=0$. The free one-point function of $\hat\phi^2$ on the sphere vanishes on the plane of the regularisation, as the proof of Lemma~\ref{lem:G0} requires.

(4) Exceptional dimension and vectors. At $\vep=0$ the dimension of an interface operator is half the number of its fields $\hat\phi$ plus the number of its fields $\phi$ and of its derivatives, which is at least $\tfrac12$ and equals the exceptional value $\tfrac12(p_c-2)-j=\tfrac12-j$ only for $\hat\phi$ itself, whose source has the non-integer dimension $\tfrac52$ and vanishes. Hence Property~\ref{c:exc} imposes nothing. A tangential vector operator with a relevant source has dimension below three, and at vanishing odd sources it is $\hat\phi\hat\nabla\hat\phi$, while $\hat\phi^3\hat\nabla\hat\phi$ and $\phi\hat\nabla\phi|$ have dimension three and are marginal. With one field of each kind all three are tangential derivatives of scalars, so that Property~\ref{c:tensor} holds and there is no gauge field.

(5) Defect density. At vanishing odd and non-integer sources the only relevant source is $s_2$, and a scalar of dimension three built from the couplings, $\hat\nabla$, the curvature, the bulk blocks of even normal parity and $s_2$ does not exist, so that $\cX_D=0$ on the even class by Proposition~\ref{prop:class1}, and its Weyl weight plays no role. Since the bare interface quantities vanish at $h=s=0$ for the curvature terms of Theorem~\ref{thm:regW}, by its last statement and Hypothesis~\ref{hyp:defect}(b), which holds by step (3), $F_D=W^\flat_D$ is then the renormalised functional.

With these, the remaining steps of the proof of Theorem~\ref{thm:codim} do not refer to the content of the defect. The even source $s_2$ has $y=2<p_c$ and no lower source, the operator $O$ has the term of order zero $p_c-y=1$, and Proposition~\ref{prop:low} at $p=3-\vep$ gives the term of order zero $\varpi_3c_{ab}(0)$. The value at a zero is that of Theorem~\ref{thm:main} with $\cX_D=0$. \qed

\subsection{Couplings of weight zero}
\label{app:codimzero}

In this subsection we prove the statements of section~\ref{sec:codimzero}. Let $\mathsf B$ be a set of $b$ bulk and $\hat n$ defect points which is connected by its $l$ lines, whose ends carry $D$ derivatives in total, two for a line of $\pr_n\phi$ with $\pr_n\phi$ and one for a marked line. Its collapse onto a point of the plane has the bracket $bd+(\hat n-1)p-2\Dp l-D$ in \eqref{eq:Acand}, and its hyperplane, with the order $\nu$ of the Taylor term added, contains the line when this sum vanishes identically there. Its number of independent cycles is $l-b-\hat n+1$.

\begin{lemma}[Collapse onto the plane]
\label{lem:zerochain}
Let the vertices be monomials in the restricted fields, bulk vertices, vertices of $\theta$ and, for $p_c=5$, vertices of $s_{\rm d}$.
(i) On the line the bracket of a connected set $\mathsf B$ is $2b+\hat n-1-D-(d-2)(l-b-\hat n+1)$, and with $\nu$ added it vanishes identically only if $\mathsf B$ is a tree. For bulk vertices without derivative legs a tree has the constant $-1$ only if it contains no bulk point and no vertices other than those of $\theta$ and $s_{\rm d}$, with all derivative legs internal, and the constant $0$ only if it contains no bulk point, at most one vertex $V$ other than those of $\theta$ and $s_{\rm d}$, and at most one vertex of $s_{\rm d}$. In the latter case the vertices of $\theta$ form paths which hang from the legs of $V$. When there is no $V$ they form a single path, which has two free legs or starts at the vertex of $s_{\rm d}$ and has one free leg. All other trees have a positive constant. A vertex of the current, with its derivative leg at a bulk point, adds the trees of a current vertex with paths of vertices of $\theta$ on its legs, each of which can end in a vertex of $s_{\rm d}$, with the constant $0$.
(ii) Let $|y|^{\alpha-p}=\gamma(\alpha)I_\alpha(y)$ with $\gamma(\alpha)=\pi^{p/2}2^\alpha\Gamma(\tfrac\alpha2)/\Gamma(\tfrac{p-\alpha}2)$. In flat space the integral over the inner points of a path of defect points whose lines are $|y|^{\alpha_e-p}$ is $\prod_e\gamma(\alpha_e)\,\gamma(\sum_e\alpha_e)^{-1}|y_0-y_L|^{\sum_e\alpha_e-p}$, and its integral over $y_L$ against a smooth function has no pole on the hyperplane $\sum_e\alpha_e=0$.
(iii) The residues of the trees of (i) with the constant $0$ and $\nu=0$ and with the constant $-1$ and $\nu=1$ vanish identically on their hyperplanes, on $S^d$ and in flat space. So do the residues of every set of coincidences with two or more components, that is of a partition with two or more sets of at least two points or of a set which is not connected by its lines.
(iv) Under Hypothesis~\ref{c:residues} the statements of Proposition~\ref{prop:C1} hold for the integrals with these vertices, on $S^d$ and in flat space, for sources of the class and couplings which depend on the point.
\end{lemma}

\begin{proof}
(i) On the line $p=d-1$ and $2\Dp=d-2$, so that the bracket is $(d-2)(b+\hat n-1-l)+2b+\hat n-1-D$. Since $d=d_c-\vep$, it vanishes identically with $\nu$ added only if its coefficient of $\vep$, the number $l-b-\hat n+1\geq0$ of independent cycles, vanishes. Derivative legs sit at the vertices of $\theta$ and of $s_{\rm d}$, one at each, so that with $\hat n_{\rm o}$ the number of defect points which carry neither a vertex of $\theta$ nor a vertex of $s_{\rm d}$ we have $2b+\hat n-1-D\geq2b+\hat n_{\rm o}-1$, with equality only if all derivative legs are internal. This gives the statements for $p_c\leq3$. For $p_c=5$ the only defect vertices are those of $\theta$ and of $s_{\rm d}$, which have at most two and one neighbours, so that a tree of defect points is a path, along which the lines alternate between the two kinds since the mixed lines vanish. A path with a vertex of $s_{\rm d}$ at both ends has the constant $-1$, so that the constant $0$ allows at most one vertex of $s_{\rm d}$. For the constant $0$ with $b=0$ and $\hat n_{\rm o}\leq1$ counting legs gives the stated paths. A derivative leg at a bulk point adds one to $D$, which gives the trees with a current vertex.

(ii) The kernels $I_\alpha$ are the Riesz potentials, which satisfy $I_\alpha*I_\beta=I_{\alpha+\beta}$, and in the Gram representation this holds for non-integer $p$, since both sides are Gamma functions of $p$ and of the orders. The integral of $|y|^{s-p}$ against a smooth function $f$ is $\Omega_pf(0)/s$ plus a function holomorphic at $s=0$, with $\Omega_p$ the volume of $S^{p-1}$, and $\gamma(s)^{-1}=s\,\Gamma(\tfrac p2)/(2\pi^{p/2})+{\rm O}(s^2)$, so that the product is holomorphic.

(iii) The lines of a path of (i) are lines of $\phi$ and of $\pr_n\phi$ in turn, with the orders $d-1-2\Dp$ and $d-3-2\Dp$, and for the trees with the constant $0$ the residue of a path vanishes by (ii). Several paths at $V$ form a product in the relative coordinates of each path and fall under the last statement. On $S^d$ the residue is the same, since it is an integral over the normal sphere of the set of coincidences, that is in the tangent space at the point of collapse. For the trees with the constant $-1$ the lines depend on the distances only and $P_1$ is odd. For a current vertex with its paths the residue vanishes on the even class, since $a_n=x_n\beta$ costs one Taylor order and the tangential components give an odd angular integral. Let $F$ have the components $F_1,\dots,F_k$, $k\geq2$, where a single point is a component with $K=1$ and $s$ equal to $p$ or $d$. For $K$ homogeneous of degree $s-N$ on $\mathbb R^N$ we have $\int K\,e^{-|w|^2}=\tfrac12\Gamma(\tfrac s2)\int_{S^{N-1}}K$, and applying this to the product and to each factor gives $\int_{S(H_F)}\prod_iK_{F_i}P_i=2^{1-k}\,\Gamma(\tfrac12\sum_is_i)^{-1}\prod_i\Gamma(\tfrac12s_i)\int_{S_i}K_{F_i}P_i$. This vanishes on $\sum_is_i=0$, since at generic points of this hyperplane in the space of independent exponents no $s_i$ vanishes.

(iv) Meromorphy, the form with one defect point held fixed and the bounds of the polar parts hold as stated in section~\ref{sec:codimzero}. In flat space Hypothesis~\ref{c:residues} gives the holomorphy near the points of the line with $d$ outside a discrete set, with the couplings which depend on the point among the sources, and on $S^d$ Lemma~\ref{lem:sphereflat} below gives it. As in~\cite[Lemma~30]{Reehorst:sphere}, a hyperplane of poles which contained the line would make every point of the line a pole, so that no hyperplane of poles contains the line.
\end{proof}

\begin{lemma}[Spheres from flat space]
\label{lem:sphereflat}
Assume Hypothesis~\ref{c:residues}. On $S^d$, at an interface and at a boundary, let the vertices be those of Lemma~\ref{lem:zerochain}, with sources of the class, couplings which depend on the point and independent exponents of the lines. Then every term of the functional, and every such term with one defect point held fixed, is holomorphic near each point of the line with $d$ outside a discrete set, which depends only on its graph and on $D_0$. The neighbourhood does not depend on the sources, and on it the term is bounded by a constant times the product of the norms of the sources. No hyperplane of poles contains the line.
\end{lemma}

\begin{proof}
We follow the proof of Proposition~\ref{prop:C1}. A term is multilinear in the sources of its points, among them the couplings which depend on the point and the gauge field, and we expand each of them in the finite partition of unity of that proof, by functions of $(X_F,X_n)$ even in $X_n$ with small supports. In each term all supports avoid a neighbourhood of a point $P=(P_F,0,0)$ of $S^{D_0}$, together with their mirror images, and for a term with a defect point $Y$ held fixed we count $Y$ as one more point in the covering argument, so that this neighbourhood avoids $Y$ as well. In the stereographic chart from $P$, with $\Omega=2/(1+|x|^2)$ and $|x|^2=|x_\parallel|^2+x_n^2+r^2$, the embedding coordinates orthogonal to $P$ are $\Omega$ times the corresponding coordinates of $x$, among them $X_n=\Omega x_n$, and the coordinate along $P$ depends on $x$ only through $|x|^2$. Hence the chart maps the equator to the plane $x_n=0$, the hemisphere $X_n\geq0$ to the half-space $x_n\geq0$ and the mirror image $\bar X$ to the mirror image $\bar x$, and $\Omega(\bar x)=\Omega(x)$. By Lemma~\ref{lem:dfchart} the measures of bulk and defect points are $\Omega^d$ and $\Omega^p$ and $|X-Y|^2=\Omega_x\Omega_y|x-y|^2$, which applies also to $\bar Y$, while $\varrho(X,\bar X)=2|X_n|=2\Omega_x|x_n|$. The metric is $\Omega^2\delta$, so that the unit normal of the equator is $\Omega^{-1}\pr_n$, and $\pr_n\Omega=-\Omega^2x_n$ vanishes on the plane.

We give each line $l$ its own exponent $\Delta_l$, that is the propagator with $\Dp$ replaced by $\Delta_l$, at a boundary with the direct and the image term together. A line without derivatives, ordinary, image or self-image, is then the product of $\Omega^{-\Delta_l}$ at each of its ends and of its flat form, where a self-image line at $x$ gives $\Omega_x^{-2\Delta_l}$. A normal derivative $\Omega^{-1}\pr_n$ at a defect point $z$ acts on $\Omega_z^{-\Delta_l}$ times the flat form, and since $\pr_n\Omega_z=0$ at $z_n=0$ it gives $\Omega_z^{-\Delta_l-1}$ times the normal derivative of the flat form. This holds also for a line with such derivatives at both ends and, at a boundary, for the image term, so that the lines of $\pr_n\phi$ of the vertices of $\theta$ and of $s_{\rm d}$, between defect points and into the bulk, are $\Omega^{-\Delta_l}$ at each end, times $\Omega^{-1}$ at each end with a derivative, times their flat forms. Each bulk point gives $\Omega^d$, each defect point $\Omega^p$, and a vertex of the current or of the seagull at $x$ the factor $\Omega_x^{-2}$ of $g^{\mu\nu}$. The derivative at a vertex $a_\mu^{ij}\phi_i\pr^\mu\phi_j$ of the current at $x$ whose legs lie on the lines $l$ and $l'$ also acts on $\Omega_x^{-\Delta_l}$ and $\Omega_x^{-\Delta_{l'}}$. By the antisymmetry of $a_\mu$ the two pairings of the legs give the factors above times the flat vertex of the current, plus $(\Delta_l-\Delta_{l'})\,a^\mu\pr_\mu\log\Omega$ times the pairing in which $\phi_i$ sits on $l$, without the derivative. Here $a^\mu\pr_\mu\log\Omega=-\Omega\,x^\mu a_\mu=-\Omega(\alpha_ax^a_\parallel+\beta x_n^2)$ is a matrix of functions of the even class which commutes with $\mathsf J$, so that this is a vertex with two distinguished legs of Hypothesis~\ref{c:residues}. A self-image line at a vertex of the current carries the factor ${\rm tr}(a_\mu\mathsf J)$, which vanishes since $a_\mu\mathsf J$ is antisymmetric.

Let $\mu$ denote $d$ and the exponents of the flat lines, and for a graph $\Gamma_k$ in flat space let $I_k(\mu)[\psi]$ be its integral with the functions $\psi_a$ at its points, with $y$, the image of $Y$, held fixed for a term with $Y$ held fixed. In the common region of absolute convergence the change of variables gives the term as $T(\mu)=\sum_kI_k(\mu)[\psi_{k,\lambda}]$ at $\lambda=\mu$. Here $\Gamma_k$ runs over the finitely many graphs obtained from the graph of the term by replacing some vertices of the current by the vertex with two legs above, and $\psi_{k,\lambda,a}$ is a polynomial in $\lambda$ times $\Omega_a^{c_a(\lambda)}f_a$, with $c_a$ affine in $\lambda$ and $f_a$ the product of the pulled-back sources of the point $a$, which at a vertex with two legs includes $a^\mu\pr_\mu\log\Omega$. These functions are of the even class with support in a fixed compact set, they are entire in $\lambda$ with values in $C^K$, and their norms are bounded by constants times the norms of the sources on $S^d$. Let $p_0$ be a point of the line at which no candidate hyperplane of the flat integrals of the graphs $\Gamma_k$ crosses the line without containing it. These crossings form a discrete set of $d$, which depends only on the graph and on $D_0$, since the candidates are locally finite and do not depend on the sources. Let $U$ be a polydisc around $p_0$ which meets only the candidates through $p_0$, all of which contain the line. For each $\psi$ the hypothesis gives a point of the line in $U$ near which $I_k(\mu)[\psi]$ is holomorphic. As in~\cite[Lemma~30]{Reehorst:sphere}, the poles in $U$ lie on whole hyperplanes through $p_0$, each of which contains that point, so that $I_k(\mu)[\psi]$ is holomorphic on $U$. With the polynomial $\mathcal D$ of the bounds of the polar parts on the closure of $U$, the maximum principle on a torus in $U$ on which no factor of $\mathcal D$ vanishes, with suitably ordered radii, gives $|I_k(\mu)[\psi]|\leq C\prod_a\|\psi_a\|_K$ on a smaller polydisc, which we call $U$ again, with the norms of~\cite[Lemma~29]{Reehorst:sphere}. Hence for fixed $\lambda$ the function $\mu\mapsto I_k(\mu)[\psi_{k,\lambda}]$ is holomorphic on $U$. For fixed $\mu$ in $U$ this bound makes $I_k(\mu)$ a continuous multilinear function of the $\psi_a$, so that $\lambda\mapsto I_k(\mu)[\psi_{k,\lambda}]$ is holomorphic, and the function is locally bounded on $U\times U$. By Hartogs' theorem it is holomorphic on $U\times U$, so that $I(\mu)=\sum_kI_k(\mu)[\psi_{k,\mu}]$ is holomorphic on $U$ and bounded there by a constant times the product of the norms of the sources.

To identify $T$ with $I$ on $U$ we take a compact connected set $\mathcal C$ which joins $p_0$ to a point of the region of absolute convergence. The bounds of the polar parts of section~\ref{sec:codimzero} hold for the flat integrals of the graphs $\Gamma_k$, in which a vertex with two legs and no derivative enters only through its coefficient, as the vertex of the mass source does. They give a polynomial $\mathcal D$ such that $\mathcal D(\mu)I_k(\mu)[\psi]$ is holomorphic near $\mathcal C$ and bounded there by a constant times the product of the norms of the $\psi_a$, and by the same argument $\mathcal D(\mu)I(\mu)$ is holomorphic near $\mathcal C$. The term $T$ is meromorphic near $\mathcal C$, with a polynomial $\mathcal D'$ such that $\mathcal D'T$ is holomorphic there. Then $\mathcal D\mathcal D'T$ and $\mathcal D\mathcal D'I$ agree in the region of absolute convergence, hence near $\mathcal C$, so that $T=I$ on $U$ outside the zeros of $\mathcal D\mathcal D'$, and $T$ is holomorphic on $U$ with the bound of $I$. As in~\cite[Lemma~30]{Reehorst:sphere}, a hyperplane of poles which contained the line would make every point of the line a pole, so that none does. At an interface the same steps apply without the image and self-image lines.
\end{proof}

On the line $C_\phi|y|^{-2\Dp}$ and $2\Dp C_\phi|y|^{-2\Dp-2}$ compose to $C_\phi^2\,2\Dp\,\gamma(1)\gamma(-1)\,\delta(y)=-\tfrac14\delta(y)$. In momentum $k$ along the plane the restricted propagators are $1/(2|k|)$ and $-|k|/2$, and their product is the same constant.

\begin{proposition}[Free interface]
\label{prop:zerofree}
At $g=h=0$ the bare functional with the vertices of $\theta$, summed to all orders, is the free interface with the gluing conditions $\phi_+=M\phi_-$ and $\pr_n\phi_+=M^{-{\rm T}}\pr_n\phi_-$ of section~\ref{sec:codimzero}. For one field the propagator between two points on one side is $C_\phi(\varrho(x,y)^{-2\Dp}\pm r\,\varrho(x,\bar y)^{-2\Dp})$, with the sign of the side, and across the interface it is $C_\phi t\,\varrho(x,y)^{-2\Dp}$, with $r=\theta/(1+\tfrac14\theta^2)$ and $t=(1-\tfrac14\theta^2)/(1+\tfrac14\theta^2)$. At $g=h=0$ and constant $\theta$ the functional $W^\flat_D$ on the unit sphere vanishes for non-integer $p$, at every order in $\theta$, at an interface and at a boundary.
\end{proposition}

\begin{proof}
In momentum $k$ along the plane we write $u=\phi|$ and $v=\pr_n\phi|$, with $\vev{uu}=1/(2|k|)$, $\vev{vv}=-|k|/2$ and $\vev{uv}=0$, and the lines from a bulk point at the normal coordinate $x$ are $e^{-|k||x|}/(2|k|)$ and ${\rm sgn}(x)e^{-|k||x|}/2$. The vertices of $\theta$ form chains, whose sum is the geometric series $\mathsf V(1-\mathsf D\mathsf V)^{-1}$ with $\mathsf V$ the matrix of the vertex on $(u,v)$ and $\mathsf D={\rm diag}(\vev{uu},\vev{vv})$. Inserting the lines we find reflection and transmission coefficients which do not depend on $k$, and the two gluing conditions with the stated $M$. The propagator is conformally covariant, and on $S^d$ it follows by Proposition~\ref{prop:rot1}.

For the functional, the connected graphs are rings of $2m$ vertices of $\theta$, since a vertex of $\theta$ has two legs and the lines of $\phi$ with $\pr_n\phi$ between defect points vanish. A ring is an index factor times $R_m=\int\prod_id\mu_p(Y_i)\,K_\phi(Y_1,Y_2)K_{\rm d}(Y_2,Y_3)\cdots K_{\rm d}(Y_{2m},Y_1)$, with $K_\phi=C_\phi\varrho^{-2\Dp}$ and $K_{\rm d}=2\Dp C_\phi\varrho^{-2\Dp-2}$, and at a boundary with the factors of Proposition~\ref{prop:free1}. Where both kernels are Hilbert--Schmidt operators on $S^p$, which holds for large ${\rm Re}\,d$ and small ${\rm Re}\,\Dp$ inside the region of convergence, $R_m$ is the trace $\sum_\ell\deg_p(\ell)\,(C_\phi^2\,2\Dp\,\mu_\ell(\Dp)\mu_\ell(\Dp+1))^m$, with $\mu_\ell(\Delta)$ the eigenvalues \eqref{eq:mu} of $\varrho^{-2\Delta}$ and $\deg_p(\ell)$ the continued multiplicities, $\sum_\ell\deg_p(\ell)z^\ell=(1+z)(1-z)^{-p}$. With $u=p-2\Dp-1$ and $x=\ell+\Dp$ the summand is $A^m\deg_p(\ell)\kappa_\ell^m$, where $A$ does not depend on $\ell$ and $\kappa_\ell=\Gamma(x)\Gamma(x+1)/(\Gamma(x+1+u)\Gamma(x+u))$. Both $\deg_p(\ell)$ and $\kappa_\ell^m$ have asymptotic expansions in the powers $x^{p-1-j}$ and $x^{-2mu-j}$ with coefficients holomorphic in $\Dp$ and $u$. Subtracting finitely many terms we write the sum as a combination of Hurwitz zeta functions $\zeta(2mu+j+1-p,\Dp)$ plus an absolutely convergent sum, which continues $R_m$ holomorphically to a neighbourhood of $u=0$ for non-integer $p$. At $u=0$ we have $\kappa_\ell=1$, so that $R_m/A^m$ is the value $Z(0)$ of the continuation of $Z(s)=\sum_\ell\deg_p(\ell)(\ell+\Dp)^{-s}$. For an expansion in non-integer powers $Z(0)$ is the constant term of the expansion of $\sum_\ell\deg_p(\ell)e^{-t(\ell+\Dp)}$ at small $t$. This sum equals $e^{-t\Dp}(1+e^{-t})(1-e^{-t})^{-p}$, whose expansion contains only the powers $t^{j-p}$ with integer $j\geq0$, so that $Z(0)=0$.
\end{proof}

The series in $\theta$ converges for $\|\theta\|<2$, and larger $\theta$ is reached by continuation. We find $r^2+t^2=1$, and $\theta=\pm2$ gives the Neumann and the Dirichlet boundary on the two sides. The dressed restricted propagators are $\vev{uu}$ and $\vev{vv}$ divided by $1+\tfrac14\theta^2$, which gives $c(\theta)$ of section~\ref{sec:codimzero}. For $p_c=2$ also $W^\sharp_\vep=(\vep+\Ec)W_D$ vanishes at $g=h=0$. For integer $p$ the constant term does not vanish in general, as $2\zeta(-1,\tfrac12)=\tfrac1{12}$ for $p=2$ shows, so that the second statement of the proposition uses the regularisation with fixed codimension.

\paragraph{Proof of Theorem~\ref{thm:codimzero}.} We go through the proof of Theorem~\ref{thm:codim} and list the steps which the vertices of $\theta$ and of $s_{\rm d}$ change. Lemma~\ref{lem:zerochain}(iv) replaces Proposition~\ref{prop:C1}. For $\sigma=b\cdot X$ with $b\perp e_n$ the conformal factor has $\pr_\perp\Omega_f=0$ on the equator, so that $\pr_\perp\phi|$ transforms with the weight $\Dp+1$ and the vertex of $\theta$ with the weight zero, and Proposition~\ref{prop:rot1} and Lemma~\ref{lem:flatinv} hold. At the trivial interface $\phi|$ and $\pr_n\phi|$ are primaries of the defect conformal group, and $\vev{\mathcal T_{ij}\mathcal T_{kl}}=2\Dp C_\phi^2\delta_{ik}\delta_{jl}|x|^{-2p}$, since the contraction of $\phi$ with $\pr_n\phi$ vanishes on the plane, so that Properties~\ref{c:twopt}, \ref{c:exc} and~\ref{c:tensor} hold as in Proposition~\ref{prop:free1}. For $p_c=5$ also $\pr_n\phi|$ is a primary, with $\vev{\pr_n\phi\,\pr_n\phi}=2\Dp C_\phi|x|^{-2\Dp-2}$ at an interface, twice this for a Dirichlet field at a boundary, and the free dimension three, which is not exceptional, and its free one-point function vanishes. In Lemma~\ref{lem:rot} the term proportional to $\sigma\,\delta(x_n)\,dx_n$ in the variation of the gauge field, which counting allows at $q=1$, is by the convention of section~\ref{sec:blocks} part of the bare source of the normal component of the restricted current, so that its coefficient is the antisymmetric part of $\hb^\theta$, while the smooth gauge field varies as in the bulk. Proposition~\ref{prop:class1} uses the even class of the sources and not the reflection of the vertices. The coupling $\theta$ has dimension zero, so that a scalar of odd dimension $p_c$ still needs a block of odd normal parity, also with $s_{\rm d}$, and a source of odd dimension has no local variation on the even class for $\pr_\perp\sigma=0$, which keeps the odd sources at zero. The source $s_{\rm d}$ has $y=2<p_c$ and enters Theorem~\ref{thm:regW} and the defect divergence scheme as any even source. Lemma~\ref{lem:vecfield}, Proposition~\ref{prop:flat}, Theorem~\ref{thm:regW} and Lemma~\ref{lem:low} use the free two-point matrix of the couplings and not their weights, and $c_\theta(0)$ is positive. By Proposition~\ref{prop:low} at $\vep k=0$ the inner product of $W^\flat_D$ at the free defect is $2c\,2^{-p}\pi^{p/2}\Gamma(1-\tfrac p2)$, which tends to $\varpi_{p_c}c$ for odd $p_c$, and for $p_c=2$ the factor $\vep(1+2k)=\vep$ of Lemma~\ref{lem:ident1} multiplies the pole of $\Gamma(1-\tfrac p2)$ at $p=2-\vep$, which gives $\varpi_2c$. The reference bare sources are those at the renormalised $h=\theta=s=0$. At an interface they vanish by Lemma~\ref{lem:transparent}, whose proof applies with $\theta$ among the couplings, since $c_\theta(0)$ is positive. At a Neumann boundary of the sextic bulk $L_h(0,g|)\neq0$, and for an involution $\mathsf J$ of both signs the couplings $\theta^{ab}$ occur, since $\phi_a\pr_n\phi_b|$ has the dimension $\tfrac12+\tfrac32=p_c$ at $\vep=0$. There is no even relevant source at $p_c=2$, so that the bare form with $L_h(0,g|)\neq0$ applies. The restricted Dirichlet fields vanish, so that the monomial boundary vertices, the bulk vertices and $L_h(0,g|)$ are invariant under $\mathsf J$, while the vertex of $\theta$ is odd. Hence $L_h$ is even and $L_\theta$ is odd in $\theta$, the reference bare coupling of $\theta$ vanishes, and $\hb(0,g|)$ has no component along $\theta$, so that the reference stays at $\theta=0$ along the path of Proposition~\ref{prop:fin}. At $h=0$ the coupling $\theta$ enters $L_h$ only through terms which are even in $\theta$ and contain $g|$, since the chains of vertices of $\theta$ need no counterterm at $g=h=0$ (Proposition~\ref{prop:zerofree}), and these terms have the bare form of section~\ref{sec:barefunctional}. Neither $L_h$ nor $L_\theta$ has a term linear in $(h,\theta)$ at $g=0$, and $L_\theta$ has no term linear in $g|$. Hence Lemmas~\ref{lem:vecfield} and~\ref{lem:ident1} and Propositions~\ref{prop:killing}, \ref{prop:flat} and~\ref{prop:fin} hold with $h$ replaced by $(h,\theta)$, and the value at a zero is measured from the boundary at the renormalised $h=\theta=s=0$. Theorem~\ref{thm:main} and Lemma~\ref{lem:G0} then give the statement. \qed

\section{Curvature counterterms at dimensions four and six}
\label{app:curv4}

In this appendix we first prove Proposition~\ref{prop:euler} at $p=4$. We then prove Proposition~\ref{prop:reduce4} and Lemma~\ref{lem:frozen4}, and we describe the computation of Lemma~\ref{lem:comp4}, and then the same at $p=6$ together with Lemma~\ref{lem:slice}. We use the notation of section~\ref{sec:curv4}, and we write $\omega=f_0+\rho f_1+\tfrac12\rho^2f_2+\dots$ with $\rho=|x_\perp|^2$ for a background $e^{2\omega}\delta$ of $\cB$.

\paragraph{Proof of Proposition~\ref{prop:euler} for $p=4$.} By the first part of the proof in section~\ref{sec:euler}, $L$ is a combination with constant coefficients of the contractions of dimension four of $\hat\nabla^m\hP_{ab}$ and of $\phi_2$ and $\phi_4$ with their derivatives. With the contracted Bianchi identity $\hat\nabla^a\hP_{ab}=\hat\nabla_b\hat J$ there are seven of them, and
\begin{equation}
L=c_1\hat J^2+c_2\hP_{ab}\hP^{ab}+c_3\hat\nabla^2\hat J+c_4\hat J\phi_2+c_5\hat\nabla^2\phi_2+c_6\phi_2^2+c_7\phi_4 \, .
\label{eq:L4}
\end{equation}
The scalar $\phi_2$ contains $f_1$ linearly, with a coefficient which is $-2q$ times a power of $e^{f_0}$, and $\phi_4$ contains $f_2$ linearly, with $-4q(q+2)$ in the place of $-2q$. The other terms of $\phi_2$ contain only $f_0$, and those of $\phi_4$ only $f_0$ and $f_1$. For $q(q+2)\neq0$ the functions $f_0$, $\phi_2$ and $\phi_4$ therefore determine $f_0$, $f_1$ and $f_2$, and a change of one triple with compact support is such a change of the other. Hence the integral of $\sqrt{\hat\gamma}L$ over the plane is invariant under the changes with compact support of each of $f_0$, $\phi_2$ and $\phi_4$ at fixed values of the other two. A change of $\phi_4$ gives $c_7=0$. Under a change of $\phi_2$ the term with $c_5$ changes by a divergence, so that $\int\sqrt{\hat\gamma}\,(c_4\hat J+2c_6\phi_2)\,\delta\phi_2=0$. Since $\hat J$ depends only on $f_0$, this gives $c_4=c_6=0$. Under $\delta f_0=\sigma$ we have $\delta\sqrt{\hat\gamma}=4\sigma\sqrt{\hat\gamma}$, $\delta\hP_{ab}=-\hat\nabla_a\hat\nabla_b\sigma$ and $\delta\hat J=-2\sigma\hat J-\hat\nabla^2\sigma$, so that
\begin{equation}
\delta\int\sqrt{\hat\gamma}\,\big(c_1\hat J^2+c_2\hP_{ab}\hP^{ab}\big)=-2\int\sqrt{\hat\gamma}\,\big(c_1\hat J\,\hat\nabla^2\sigma+c_2\hP^{ab}\hat\nabla_a\hat\nabla_b\sigma\big)=-2(c_1+c_2)\int\sqrt{\hat\gamma}\,\sigma\,\hat\nabla^2\hat J \, ,
\label{eq:L4var}
\end{equation}
where the last step uses the Bianchi identity again. The integrals of the terms with $c_3$ and $c_5$ do not change, since these terms are divergences. Since $\hat\nabla^2\hat J$ does not vanish identically, we find $c_2=-c_1$, and with $\hat E_4=8(\hat J^2-\hP_{ab}\hP^{ab})$
\begin{equation}
L=\tfrac18c_1\hat E_4+\hat\nabla_a\big(c_3\hat\nabla^a\hat J+c_5\hat\nabla^a\phi_2\big) \, ,
\end{equation}
which is the statement of the proposition. The computation of section~\ref{sec:euler} at $p=4$ finds the same three invariant integrals.

\paragraph{Proof of Proposition~\ref{prop:reduce4}.} The representation of an admissible functional is unique, since $(\nabla^4\sigma)|$ is the only block which contains the coefficient of $\rho^2$ in $\sigma$, and $(\nabla^2\sigma)|$ then the only one which contains the coefficient of $\rho$. We call \emph{level} the degree in $g^I$. The Weyl variation $\bW_\sigma$ is $\delta_\sigma$ plus terms proportional to $\vep$, which preserve the level, plus terms which raise it, namely $\hb+\vep kh$, $\hB+\tfrac12\vep g$, $\xi$, $\tilde\rho$, $\Ups+\vep k$, $\cV_\sigma$ and the inhomogeneous variations of the bulk relevant sources. These are regular by Theorem~\ref{thm:regW} and Hypothesis~\ref{hyp:bulk}(a), and they vanish at level zero by Theorem~\ref{thm:regW}, \eqref{eq:Upsdef} and the vanishing part of Hypothesis~\ref{hyp:bulk}(a). At $p=4$ the defect source has no lower source, so that $\cZ_\sigma=\sU_\sigma=0$. We proceed upward in the level and, at fixed level and degrees in the sources, downward in the highest order $\mathsf r$ of the poles. By the commutation of the variations, the coefficient $\cA_{\mathsf r}$ of $\vep^{-\mathsf r}$, evaluated at $d=6$, is a classical cocycle, since the terms which raise the level act on parts of lower level, which are regular, and the terms proportional to $\vep$ act on poles of order at most $\mathsf r$. The flat Ward identity \eqref{eq:flatWI} with $\sigma=1$ and $\sigma=2b\cdot x$ has a finite left-hand side, and its bulk part is finite by itself, since it does not depend on the defect quantities. The curvature terms do not contribute in flat space, and the defect couplings, the relevant defect sources and the Taylor coefficients of the bulk sources at the plane are arbitrary functions on the plane, so that the visible part of $\cA_{\mathsf r}$ vanishes. By assumption $\cA_{\mathsf r}=\delta_\sigma\int\sqrt{\hat\gamma}\,C$, with $C$ invariant under the field rotations after averaging, and we replace $\cX_D$ by $\cX_D-\vep^{-\mathsf r}C$, with $C$ built with $d$ as a parameter. This lowers the order of the poles at this level, and it changes neither the flat functional nor the bare sources. \qed

\paragraph{Expansion in the gauge field.} Let $A$ be an admissible functional at $p=4$ or $p=6$. We replace the gauge field $a$ in the chart by $\mathfrak t a$ with a real number $\mathfrak t$. The integrand of $A$ is polynomial in the field strength, its blocks and the covariant derivatives of the couplings and of the relevant sources, so that $A$ becomes a polynomial in $\mathfrak t$, and we write $A^{[n]}$ for the coefficient of $\mathfrak t^n$, so that $A^{[0]}$ is the value of $A$ at $a=0$. Since $\delta_\sigma$ leaves the gauge field unchanged, each $A^{[n]}$ of a classical cocycle satisfies the cocycle condition, and since $A[1]$ and $A[x^a]$ in flat space are polynomials in $\mathfrak t$, the visible part of each $A^{[n]}$ vanishes when that of $A$ vanishes. Let $\mathfrak t^m$ be the lowest power which occurs. By the uniqueness of the representation of an admissible functional, $A^{[n]}$ is the functional whose scalars $X_k^{[n]}$ are the coefficients of $\mathfrak t^n$ of the scalars $X_k$ of $A$ at $\mathfrak t a$, and $A^{[n]}=0$ means $X_k^{[n]}=0$ at every point. We now apply a gauge transformation by $e^{\mathfrak t\zeta}$, with a function $\zeta$ of the class with values in the Lie algebra. It changes $\mathfrak t a$ by $-\mathfrak t\,d\zeta$ plus terms of order $\mathfrak t^2$, and the couplings and the relevant sources by terms of order $\mathfrak t$. The scalars $X_k$ are gauge invariant and $X_k^{[n]}=0$ for $n<m$, so that at order $\mathfrak t^m$ we find $X_k^{[m]}(a-d\zeta)=X_k^{[m]}(a)$ at fixed couplings and relevant sources. The jets of $a$ at a point of the plane are, by a linear invertible map, the jets of such a $\zeta$ with at least one derivative together with the jets of $\pr_aa_b-\pr_ba_a$ and of $\pr_a\beta-2\pr_\rho a_a$, where $a_i=x_i\beta$, subject to the closure of the first and to the linearised Bianchi identity which relates the two. Indeed, we choose $\pr_\rho\zeta=\tfrac12\beta$ to remove the normal component and then fix the tangential gradient of $\zeta$ on the plane. In this gauge the second set of jets determines the normal derivatives of the tangential components, and the first set determines their jets on the plane. Hence $X_k^{[m]}$ depends on $a$ only through the abelian field strength $\pr_\mu a_\nu-\pr_\nu a_\mu$ of each component of $a$. By the step ``Expression in the blocks'' of appendix~\ref{app:coh} with an abelian gauge field, $A^{[m]}$ is then an admissible functional of the abelian problem, in which the components of $a$ are abelian gauge fields, which enter through their field strengths and their blocks with total degree $m$, the couplings and the relevant sources are neutral, and the commutators of covariant derivatives contain the curvature of the metric only. Conversely, let $\tilde C$ be a counterterm of the abelian problem of degree $m$ in the field strengths, invariant under the global rotations, which act on the components of the field strengths by the adjoint action. We obtain $C$ from $\tilde C$ by replacing each derivative of a coupling or of a relevant source by the covariant derivative and each abelian field strength and its blocks by the field strength of $a$ and its blocks. Then $C$ is gauge invariant, and its terms contain the curvature blocks of the terms of $\tilde C$. Each block of the field strength of $\mathfrak t a$ is $\mathfrak t$ times its abelian counterpart plus terms of order $\mathfrak t^2$, and each covariant derivative is the Levi-Civita derivative plus terms of order $\mathfrak t$, so that at $\mathfrak t a$ we find $C=\mathfrak t^m\tilde C$ plus terms of higher order in $\mathfrak t$. If $A^{[m]}=\delta_\sigma\int\sqrt{\hat\gamma}\,\tilde C$, the lowest power of $\mathfrak t$ in $A-\delta_\sigma\int\sqrt{\hat\gamma}\,C$ is therefore above $m$. A non-vanishing $A^{[m]}$ contains $m$ field strengths or blocks of them, each of dimension at least two, so that $m\leq p/2$, and after at most $p/2+1$ such steps $A$ is a coboundary when the lowest coefficient is a coboundary of the abelian problem at each step. We define the coefficients $A^{[n]}$ by the values of $A$, and the way a term is written does not affect them. For instance $\mathrm{tr}(\sM F^{ab}[D_a,D_b]h)$ and $\mathrm{tr}(\sM F^{ab}[F_{ab},h])$ are the same function, and at $\mathfrak t a$ both start at $\mathfrak t^2$.

\paragraph{Filtration.} We now work in the abelian problem. An integration by parts lowers no $k$, since a derivative of a coefficient gives $\pr_Ic\,\hat\nabla g^I$, and $\delta_\sigma$ does not lower $k$, since the couplings are neutral. The visible condition is not graded, since an integration by parts mixes the components $A_j$ with $j$ differentiated couplings. Let $A=\sum_{j\geq k}A_j$, and take $g^I=\chi g^I_0+t\varphi^I$ with constant $g^I_0$ and a bump function $\chi$ of the class equal to one on the supports of $\varphi$, of the sources and of the gauge field. Since the couplings are neutral, $A_j={\rm O}(t^j)$, the terms with derivatives of $\chi$ have disjoint supports and drop out at the orders $t^k$ with $k\geq1$, and the coefficient of $t^k$ of $A[1]$ and of $A[x^a]$ in flat space is the visible part of the frozen part of $A_k$ at $g_0$. Hence the vanishing of the visible part of $A$ implies that of the frozen part of its lowest component. The expansion in $\mathfrak t$ precedes this step, since for a charged coupling $D(\chi g_0)=\chi[a,g_0]$ need not vanish where $\chi=1$.

\paragraph{Proof of Lemma~\ref{lem:frozen4}.} By the paragraph ``Expansion in the gauge field'' it suffices to show that the lowest coefficient $A^{[m]}$, a classical cocycle of the abelian problem with vanishing visible part, is a coboundary of the abelian problem, with a counterterm invariant under the global rotations, which we obtain by averaging. For $m\geq1$ every frozen sector of $A^{[m]}$ contains a field strength, and $A^{[0]}$ vanishes at $h=s=0$. Let $A_k$ be the first non-vanishing component of $A^{[m]}$. Its frozen part at $g_0$ is a cocycle with vanishing visible part, and for $k\geq2$, or with relevant sources or field strengths, (F0) and polarisation give a counterterm with polynomial coefficients which removes it. For $k=0$ with couplings only we find $A_0=\int\sqrt{\hat\gamma}\,\sigma\,c(g^I)\hat E_4$ up to a coboundary. Since $\delta_\tau(\sqrt{\hat\gamma}\,\hat E_4)$ is the divergence of $-16\sqrt{\hat\gamma}\,T^{ab}\hat\nabla_b\tau$, the component of the cocycle condition with one differentiated coupling, at a point with $g^I=g^I_0$, is the cocycle condition of $\int\sqrt{\hat\gamma}\,\sigma\,\pr_Ic(g_0)u^I\hat E_4+A^{\rm fr}_1(g_0)$, a functional of degree one in $u$ whose visible part vanishes. By (F1) it is a coboundary, whose part with $u$ undifferentiated is $u$ times a coboundary of the sector without couplings. Hence $\pr_Ic(g_0)=0$ by (F0), and $c$ vanishes, since it is constant and $A$ vanishes at $h=0$. For $k=1$ with couplings only we find $A_1=\int\sqrt{\hat\gamma}\,\sigma\,c_I(g^J)\,T^{ab}\hat\nabla_a\hat\nabla_bg^I$ up to a coboundary. The symmetric part of $\pr_Jc_I$ is that of the coboundary of $-\tfrac1{16}\mathfrak a\hat E_4$ when $c_I=\pr_I\mathfrak a$. The antisymmetric part, with a coefficient $\mathsf c$, gives the cocycle $\mathsf c\int\sqrt{\hat\gamma}\,\sigma\,(v\,T^{ab}\hat\nabla_a\hat\nabla_bu-u\,T^{ab}\hat\nabla_a\hat\nabla_bv)+A^{\rm fr}_2$ of degree one in $u$ and $v$ with vanishing visible part, which by (F2) is the coboundary of some $C=\lambda\,uv\,\hat E_4+uv\,C'_0+v\,C_u+u\,C_v+C_2$, where $C'_0$ belongs to the sector without couplings, $C_u$ and $C_v$ contain one differentiated coupling and $C_2$ two. Since the tangential derivatives of $\sigma$ are integrated by parts onto the other factors, a part of the variation in which $v$ is undifferentiated comes only from terms of $C$ in which $v$ is undifferentiated. The part of $\delta_\sigma\int\sqrt{\hat\gamma}\,C$ with $v$ undifferentiated and $u$ differentiated is therefore $v$ times $(\lambda+\alpha)\mathcal T_u$ plus a frozen coboundary of the sector of $u$, where $\alpha$ is the coefficient of $\mathcal T_u$ in the frozen part of $\delta_\sigma\int\sqrt{\hat\gamma}\,u\,C'_0$, and it equals $-\tfrac{\mathsf c}{16}v\,\mathcal T_u$. In the same way the part with $u$ undifferentiated is $u$ times $(\lambda+\alpha)\mathcal T_v$ plus a frozen coboundary, with the same $\alpha$, since $C'_0$ multiplies the symmetric product $uv$, and it equals $\tfrac{\mathsf c}{16}u\,\mathcal T_v$. Since $\mathcal T$ is not a frozen coboundary in either sector, $-\tfrac{\mathsf c}{16}=\lambda+\alpha=\tfrac{\mathsf c}{16}$, so that $\mathsf c=0$, for couplings of the same or of different kinds. Hence $c_I$ is closed, $c_I=\pr_I\mathfrak a$ with $\mathfrak a=\int_0^1dt\,g^Ic_I(tg)$, which vanishes at $h=0$, and we subtract the coboundary of $-\tfrac1{16}\mathfrak a\hat E_4$. The procedure ends since $k\leq4$ and $m\leq2$. \qed

\begin{lemma}[Non-trivial classes]
\label{lem:nontriv4}
Let $p=4$ and $d=6$. The cocycle $\int\sqrt{\hat\gamma}\,\sigma\hat E_4$ is not a coboundary in the frozen sector without sources, and for a defect coupling or a restricted bulk coupling $u$ the cocycle $\mathcal T_u$ of \eqref{eq:Tu} is not a coboundary in the frozen sector of $u$.
\end{lemma}

\begin{proof}
We first show that $\hat E_4$ is not the divergence $\hat\nabla_aV^a$ of a local covariant vector $V^a$ built from the blocks of the background on $\cB$. Such an identity is local. Consider the round sphere $S^6$ with the great sphere $S^4$, which belongs to $\cB_S$. Every point $Q$ of $S^4$ has a neighbourhood on which, in the stereographic chart from the antipode of $Q$, the metric is $\Omega^2\delta$ with $\Omega=2/(1+x^2)$, a function of $x_\parallel$ and $|x_\perp|^2$. After a change of $\Omega$ outside this neighbourhood the background lies in $\cB$, so that the identity would hold at $Q$ on the round sphere. Since $V^a$ is covariant, it is a smooth vector field on $S^4$, and the identity would give $\int_{S^4}\sqrt{\hat\gamma}\,\hat E_4=0$, while this integral is $4!\,V_4=64\pi^2$.

We now show that the cocycle $\int\sqrt{\hat\gamma}\,\sigma\hat E_4$ is not a coboundary. Let $\int\sqrt{\hat\gamma}\,\sigma\hat E_4=\delta_\sigma\int\sqrt{\hat\gamma}\,C$, where $C$ is a covariant scalar of dimension four with constant coefficients built from the curvature blocks. Then $D_\sigma=\sqrt{\hat\gamma}\,\sigma|\hat E_4-\delta_\sigma(\sqrt{\hat\gamma}\,C)$ is a local density, linear in the jets of $\sigma$, whose integral vanishes for all $\sigma$ of the class. Integrating the tangential derivatives of $\sigma|$, $(\nabla^2\sigma)|$ and $(\nabla^4\sigma)|$ by parts with $\hat\nabla$ we write $D_\sigma=\sqrt{\hat\gamma}\,\big(\sigma|X_0+(\nabla^2\sigma)|X_2+(\nabla^4\sigma)|X_4\big)+\sqrt{\hat\gamma}\,\hat\nabla_aV_\sigma^a$ with covariant scalars $X_k$ and a covariant vector $V_\sigma^a$ linear in the jets of $\sigma$. The functional $\int D_\sigma$ vanishes, and by the uniqueness of the representation of an admissible functional $X_0=X_2=X_4=0$, so that $D_\sigma=\sqrt{\hat\gamma}\,\hat\nabla_aV_\sigma^a$ at every point. We now take $\sigma$ equal to one on a neighbourhood $U$ of a point of the plane. On $U$ all derivatives of $\sigma$ vanish, so that $V_\sigma^a=W^a$ there, where $W^a$ collects the terms of $V_\sigma^a$ with undifferentiated $\sigma$ at $\sigma=1$ and is a covariant vector built from the background. On $U$ the variation $\delta_\sigma$ is the constant rescaling $\omega\to\omega+t$, under which every block of dimension $y$ is multiplied by $e^{-yt}$, the extrinsic curvature vanishing on $\cB$, while $\sqrt{\hat\gamma}$ is multiplied by $e^{4t}$. Hence $\delta_\sigma(\sqrt{\hat\gamma}\,C)=0$ on $U$, and $\hat E_4=\hat\nabla_aW^a$ there. Since the point of the plane is arbitrary, $\hat E_4=\hat\nabla_aW^a$ on $\cB$, which we have excluded.

We turn to the cocycle $\mathcal T_u$. In the frozen sector of $u$ the coupling enters each term once and differentiated, through the tangential derivatives of $u_0=u|$ and, for a bulk coupling, also through $u_1=(\nabla^2u)|$ and $u_2=(\nabla^4u)|$ and their tangential derivatives. On a given background of $\cB$ the triple $(u_0,u_1,u_2)$ is related to the Taylor coefficients of $u$ in $|x_\perp|^2$ by a triangular local map with invertible diagonal, so that every triple of smooth compactly supported functions on the plane occurs. Let $\mathcal T_u=\delta_\sigma\int\sqrt{\hat\gamma}\,C'$, where every term of $C'$ contains a curvature block and a derivative of $u$, and set $I[\omega]=\int\sqrt{\hat\gamma}\,(u\hat E_4-C')$ on the background $e^{2\omega}\delta$ of $\cB$ at fixed $u$. Since $\delta_\sigma$ leaves the couplings unchanged, \eqref{eq:Tu} gives $\delta_\sigma I=0$ for all $\sigma$ of the class, in particular along the path $t\omega$, $0\leq t\leq1$, so that $I[\omega]=I[0]$. In flat space $\hat E_4$ and the curvature blocks vanish, so that $I[\omega]=0$ for every background of $\cB$ and every $u$. We take $u_1=u_2=0$ and integrate the tangential derivatives of $u_0$ in $C'$ by parts, which gives $\int\sqrt{\hat\gamma}\,C'=\int\sqrt{\hat\gamma}\,u_0\hat\nabla_aW^a$ with a covariant vector $W^a$ built from the background, since each term of $C'$ contains at least one derivative of $u_0$. Then $\int\sqrt{\hat\gamma}\,u_0(\hat E_4-\hat\nabla_aW^a)=0$ for all smooth compactly supported $u_0$, so that $\hat E_4=\hat\nabla_aW^a$ on $\cB$, which we have excluded.
\end{proof}

The same argument at $p=2$ shows that $\int\sqrt{\hat\gamma}\,\sigma\hat J$ and $\mathcal T_u\propto\int\sqrt{\hat\gamma}\,\sigma\hat\nabla^2u$ are not coboundaries in their sectors, since $\int_{S^2}\sqrt{\hat\gamma}\,\hat J=4\pi$.

\paragraph{Computation.} We prove Lemma~\ref{lem:comp4} with a plane-wave engine on the plane. Each field is a plane wave with a nilpotent amplitude, a bulk scalar carries the amplitudes of its Taylor coefficients at the plane, and $\delta_\sigma$ shifts $f_0$, $f_1$, $f_2$ by the Taylor coefficients of $\sigma$ and leaves the sources multiplied by $e^{y\omega}$ unchanged. The blocks are computed from explicit formulas in the flat jets, and a comparator computes $J|$, $(\nabla^2J)|$, $(\nabla^2X)|$, $(\nabla^4X)|$ and $\hP_{ab}$ independently from the Christoffel symbols of explicit metrics and agrees exactly. In each sector we generate the anomaly candidates as all complete contractions of one block of $\sigma$, one jet of each matter field and curvature jets of total dimension four, and the counterterm candidates likewise without $\sigma$ and with at least one curvature factor. We evaluate them modulo a prime at random momenta and amplitudes. The cocycle condition is the symmetry of the kernel under the exchange of the leg of $\sigma$ with a leg of $\omega$, and the visible conditions are the coefficients of $t^0$ and $t^1$ of the kernel without legs of $\omega$, for $\sigma=e^{w\cdot x}$ and the matter momenta shifted by $t$. The number of covariant scalars of a sector, counted as the orbits of the pairings of the free jets, is an upper bound for the dimension of the anomalies, since the free jets span them (appendix~\ref{app:coh}), and it equals the rank of the sampled candidates in every sector. The dimension of the solutions of the sampled conditions is an upper bound for the dimension of the cocycles with vanishing visible part over $\mathbb Q$, and the rank of the sampled coboundaries is a lower bound for the dimension of the coboundaries. Table~\ref{tab:sectors4} shows that the two agree in every sector once the classes are added, whose cocycle and visible residuals vanish. By Lemma~\ref{lem:nontriv4} the classes are not coboundaries in their sectors, so that there the dimension of the cocycles with vanishing visible part is at least the lower bound on the coboundaries plus one, which is the upper bound. We ran the computation at the primes $2^{31}-1$ and $2^{31}-19$, with the same numbers.

\begin{table}[h]
\centering\small
\begin{tabular}{lrrrr}
\toprule
sector & count & cocycles $\leq$ & coboundaries $\geq$ & with classes\\
\midrule
none & 10 & 5 & 4 & 5\\
one coupling, defect / bulk & 7 / 12 & 3 / 5 & 2 / 4 & 3 / 5\\
two couplings (three kinds) & 8--13 & 3 & 3 & 3\\
three or four couplings (nine kinds) & 3--9 & 0 & 0 & 0\\
$s$ / $\sM$ & 4 / 5 & 2 & 2 & 2\\
$s$ or $\sM$ with couplings (ten kinds) & 1--3 & 0 & 0 & 0\\
$F$, $F$ with couplings, $FF$ (seven kinds) & 1--2 & 0 & 0 & 0\\
$ss$, $\sM\sM$, $s\sM$, $\mathsf H$ & 1 & 0 & 0 & 0\\
\midrule
(F1), defect / bulk coupling & 17 / 22 & 7 / 9 & 7 / 9 & 7 / 9\\
(F2), three kinds & 32--47 & 12--16 & 12--16 & 12--16\\
\bottomrule
\end{tabular}
\caption{The $38$ non-empty frozen sectors at $p=4$, $d=6$ and the sectors of (F1) and (F2): number of covariant scalars, equal to the rank of the candidates, upper bound on the cocycles with vanishing visible part, lower bound on the coboundaries, and the same with the classes $\int\sqrt{\hat\gamma}\,\sigma\hat E_4$ and $\mathcal T_u$ added.}
\label{tab:sectors4}
\end{table}

\paragraph{Proof of Lemma~\ref{lem:slice}.} We use the variables of appendix~\ref{app:coh}: the relevant sources multiplied by their weights, such as $e^{2\omega}\sM$, the couplings and the gauge field are unchanged by $\delta_\sigma$, and $\delta_\sigma$ shifts $\omega$ by $\sigma$. A block of dimension at most six restricted to the plane is a polynomial in flat derivatives of $\omega$ of order at most six at $x_\perp=0$, and these are products of Kronecker deltas with $\pr_\parallel^mf_k$, $m+2k\leq6$. An admissible functional of the sector is therefore a function of $\bar\omega=(f_0,f_1,f_2,f_3)$ and of the weighted relevant sources, linear in $\bar\sigma=(\sigma_0,\sigma_1,\sigma_2,\sigma_3)$, and $\delta_\sigma$ is the derivative $D_{\bar\sigma}$ along the translation by $\bar\sigma$. The cocycle condition $D_{\bar\tau}A[\bar\sigma]=D_{\bar\sigma}A[\bar\tau]$ states that $A$ is a closed one-form on the affine space of the $\bar\omega$, and every quadruple of compactly supported functions occurs.

We first consider rescalings of the metric by $e^{2\mathfrak r\nu}$, with a number $\mathfrak r$ and a function $\nu$ of the class which vanishes on the plane, $\nu|=0$. We call them \emph{normal rescalings}. On the plane the tangential derivatives of $\nu$ vanish, and so do its first normal derivatives, since $\nu$ depends on $x_\perp$ through $\rho$. The curvature, the Christoffel symbols and the weighted relevant sources of $e^{2\mathfrak r\nu}\gamma$ differ from those of $\gamma$ by terms which are polynomial in $\mathfrak r$, in $e^{\pm2\mathfrak r\nu}$ and in covariant derivatives of $\nu$ of order at least one. On the plane the exponentials are one and the first derivatives vanish, so that every restricted block of $e^{2\mathfrak r\nu}\gamma$, including the blocks of the sources and of the gauge field, is a polynomial in $\mathfrak r$, in the blocks of $\gamma$ and in the restricted covariant derivatives of $\nu$ of order at least two. We apply the step ``Expression in the blocks'' of appendix~\ref{app:coh} to the scalar $\nu$ of the class. It shows that a restricted covariant derivative of $\nu$ of order $m\leq6$ is a polynomial in $\mathfrak b_k=(\nabla^{2k}\nu)|$ with $2k\leq m$, in their tangential covariant derivatives and in the blocks of $\gamma$. Its coefficients are rational in $q$, with denominators which are products of integers and of $q$, $q+2$ and $q+4$. We note that $\mathfrak b_k=2^k\prod_{j<k}(q+2j)\,e^{-2kf_0}n_k$ plus terms with $n_l$, $l<k$, and the jets of $\omega$, since the flat normal Laplacian gives $(\pr_\perp^2)^k(\rho^k/k!)=2^k\prod_{j<k}(q+2j)$. For $q(q+2)(q+4)\neq0$ the map from $(n_1,n_2,n_3)$ to $(\mathfrak b_1,\mathfrak b_2,\mathfrak b_3)$ is therefore triangular and invertible, and every triple $(\mathfrak b_1,\mathfrak b_2,\mathfrak b_3)$ of functions on the plane is realised by unique $n_1,n_2,n_3$. We take $\nu$ equal to $\rho n_1+\tfrac12\rho^2n_2+\tfrac16\rho^3n_3$ times a smooth function of $\rho$ which equals one near $\rho=0$, so that $\nu$ is of the class. Only its jets at the plane up to order six enter the blocks.

We next rescale a given background onto the slice. Let $\gamma'=e^{-2\nu}\gamma$. The intrinsic metric does not change, since $\nu|=0$, so that $\hat J'=\hat J$. From $J'=e^{2\nu}\big(J+\nabla^2\nu-\tfrac12(d-2)|\nabla\nu|^2\big)$ we find $J'|=J|+\mathfrak b_1$, so that $\mathfrak n_2'=\mathfrak n_2+\mathfrak b_1$. With $\nabla'^2X=e^{2\nu}\big(\nabla^2X-(d-2)\nabla\nu\cdot\nabla X\big)$ the restriction $(\nabla'^{2(k-1)}J')|$ contains a covariant derivative of $\nu$ of order $2k$ only in the term $(\nabla^{2k}\nu)|=\mathfrak b_k$, with coefficient one, since every other term distributes the derivatives over factors of $e^{2\nu}$, $\nabla\nu$ and $\nabla^2\nu$ of lower order, and a factor $\nabla\nu$ without further derivatives vanishes on the plane. Hence
\begin{equation}
\mathfrak n_{2k}'=\mathfrak n_{2k}+\mathfrak b_k+\mathfrak q_k\, , \qquad k=1,2,3\, ,
\label{eq:chishift}
\end{equation}
where $\mathfrak q_1=0$ and $\mathfrak q_k$ is a polynomial in $\mathfrak b_1,\dots,\mathfrak b_{k-1}$, their tangential derivatives and the blocks of $\gamma$, each term of which contains some $\mathfrak b_l$. The conditions $\mathfrak n_{2k}'=0$ are solved recursively by $\mathfrak b_1=-\mathfrak n_2$, $\mathfrak b_2=-\mathfrak n_4-\mathfrak q_2$ and $\mathfrak b_3=-\mathfrak n_6-\mathfrak q_3$, which are polynomials in the slice scalars, their tangential derivatives and the blocks of $\gamma$, each term of which contains a slice scalar. With the previous paragraph this gives a unique $\nu$, which proves (i). We write $\bar\nu(\bar\omega)$ for its Taylor coefficients and $\mathrm{pr}(\bar\omega)=\bar\omega-\bar\nu(\bar\omega)$. Since $\bar\nu$ vanishes where the slice scalars vanish, $\mathrm{pr}$ is a retraction onto the slice with the same $f_0$, and the slice is the graph of a polynomial map from $f_0$ to $(f_1,f_2,f_3)$.

We now write a classical cocycle $A$ of the sector as the sum of a variation and of its value on the slice. Let $T=1-D\bar\nu$ be the derivative of $\mathrm{pr}$, set $\varphi_t=\mathrm{pr}(\bar\omega)+t\bar\nu$ for $0\leq t\leq1$, and
\begin{equation}
\Gamma(\bar\omega)=\int_0^1dt\,A[\bar\nu](\varphi_t)\, .
\label{eq:Gammahom}
\end{equation}
For a fixed $\bar\tau$ we write $\mathfrak w_t=D_{\bar\tau}\varphi_t=T\bar\tau+tD_{\bar\tau}\bar\nu$. Then
\begin{equation}
\frac{d}{dt}\Big(A[\mathfrak w_t](\varphi_t)\Big)=\big(D_{\bar\nu}A[\mathfrak w_t]\big)(\varphi_t)+A[D_{\bar\tau}\bar\nu](\varphi_t)\, ,
\end{equation}
where in the first term $\mathfrak w_t$ is kept fixed. By the cocycle condition $(D_{\bar\nu}A[\mathfrak w])(\varphi)=(D_{\mathfrak w}A[\bar\nu])(\varphi)$ for fixed vectors $\mathfrak w$ and $\bar\nu$, and the sum of the two terms is then the derivative $D_{\bar\tau}\big(A[\bar\nu](\varphi_t)\big)$, in which $\bar\nu$ and $\varphi_t$ both depend on $\bar\omega$. Integrating over $t$, with $\mathfrak w_1=\bar\tau$, $\varphi_1=\bar\omega$, $\mathfrak w_0=T\bar\tau$ and $\varphi_0=\mathrm{pr}(\bar\omega)$, we obtain
\begin{equation}
A[\bar\tau](\bar\omega)=D_{\bar\tau}\Gamma(\bar\omega)+A[T\bar\tau](\mathrm{pr}(\bar\omega))\, .
\label{eq:homotopy}
\end{equation}
The argument uses only the cocycle condition.

We next show that $\Gamma$ is the integral of a local covariant scalar. The integrand of $A[\bar\nu](\varphi_t)$ is $\sum_{k\geq1}(\nabla_t^{2k}\nu)|X_{2k}[\gamma_t]$ with $\gamma_t=e^{-2(1-t)\nu}\gamma$, since $\nu|=0$, and $\sqrt{\hat\gamma}$ is the same for all $t$. By the normal rescalings with $\mathfrak r=-(1-t)$, every restricted block of $\gamma_t$, the blocks of the sources and of the gauge field included, and every $(\nabla_t^{2k}\nu)|$ is a polynomial in $t$, in the blocks of $\gamma$ and in $\mathfrak b_1,\mathfrak b_2,\mathfrak b_3$, and by (i) in the slice scalars. The integral over $t$ therefore gives $\Gamma=\int\sqrt{\hat\gamma}\,K$ with a local covariant scalar $K$ of dimension six. Each term of $K$ contains some $\mathfrak b_k$, hence a slice scalar or a tangential derivative of one, so that $K$ is a counterterm in the sense of Definition~\ref{def:adm6} and vanishes in flat space. The construction is linear in $A$ and acts on the structures only, with rational coefficients that depend on $q$ and are regular at $q=q_c$. The coefficients of $K$ are therefore linear combinations of those of $A$, and they are pure poles which vanish at $h=0$ when those of $A$ are. The construction introduces no Levi-Civita tensor, and $K$ is gauge invariant since $\nu$ is built from the metric.

We now consider the second term of \eqref{eq:homotopy}. We set $A_S[\bar\tau](\bar\omega)=A[T\bar\tau](\mathrm{pr}(\bar\omega))$. The vector $T\bar\tau$ is tangent to the slice at $\mathrm{pr}(\bar\omega)$ and has the component $\tau_0$, since $\bar\nu$ has no component of order zero, and a tangent vector of the graph is fixed by this component. Hence $A_S$ depends on $\bar\tau$ only through $\tau|$ and on $\bar\omega$ only through $f_0$. On the slice $D_{\bar\tau}\bar\nu=0$ for $\bar\tau$ tangent to it, since $\bar\nu$ vanishes there, so that $A_S$ agrees with $A$ for such $\bar\tau$, and by \eqref{eq:homotopy} it is $A-\delta_\sigma\int\sqrt{\hat\gamma}K$, a difference of cocycles. Its integrand is a covariant scalar by the normal rescalings. In flat space all slice scalars vanish, so that $\bar\nu=0$ and $\mathrm{pr}(0)=0$. For $\sigma=1$ and $\sigma=2b\cdot x$ every derivative of order two of $\sigma$ vanishes, so that the variations of the slice scalars in flat space vanish, $D_{\bar\tau}\bar\nu=0$ there and $T\bar\tau=\bar\tau$. The visible part of $A_S$ is therefore that of $A$, which proves (ii).

It remains to prove (iii). If $A=\delta_\sigma\int\sqrt{\hat\gamma}\,C$, then on the slice $A$ is the variation of $C$ evaluated on the slice, where $J|=\hat J$ and $(\nabla^2J)|=(\nabla^4J)|=0$. Each term of $C$ which does not vanish there contains $\hP_{ab}$ or $\hat J$, so that the restriction is a coboundary of the slice problem. Conversely, let the restriction of $A$ to the slice be $\delta_\sigma\int\sqrt{\hat\gamma}\,C_S$ with $C_S$ a covariant scalar of the slice blocks whose terms contain $\hP_{ab}$. The functional $\int\sqrt{\hat\gamma}\,C_S[e^{-2\nu}\gamma]$ is the integral of a covariant scalar $C'$ by the normal rescalings, its terms contain $\hP_{ab}$, which does not change, and \eqref{eq:homotopy} gives $A=\delta_\sigma\int\sqrt{\hat\gamma}\,(K+C')$. Finally, a cocycle $B$ of the slice problem extends to the cocycle $B[T\bar\tau](\mathrm{pr}(\bar\omega))$ of the sector, the pull-back of a closed one-form, with the same visible part. This proves (iii). \qed

\paragraph{Proof of Proposition~\ref{prop:reduce6}.} The representation of an admissible functional is unique, as stated after Definition~\ref{def:adm6}. We call \emph{level} the degree in $h$. The Weyl variation $\bW_\sigma$ is $\delta_\sigma$ plus terms proportional to $\vep$, which preserve the level, plus terms which raise it. In the free bulk there are no bulk couplings, so that $\hB$, $\xi$ and $\tilde\rho$ are absent, the inhomogeneous variations of $\sM$ and of $\mathsf H$ vanish by the vanishing part of Hypothesis~\ref{hyp:bulk}(a), and at vanishing odd sources the only relevant defect source is the even source $s$ at $d_c=10$, which has no lower source, so that $\cZ_\sigma=\sU_\sigma=0$. The terms which raise the level are therefore $\hb+\vep kh$ and, at $d_c=10$, $\Ups+\vep k$ and $\cV_\sigma$, with the curvature terms of the even defect source of Theorem~\ref{thm:regW}. They are regular by Theorem~\ref{thm:regW} and vanish at level zero by Theorem~\ref{thm:regW} and \eqref{eq:Upsdef}. The Weyl variation of the gauge field is $\sigma\tilde\rho_\alpha D_\mu g^\alpha$ by Lemma~\ref{lem:rot}, which vanishes without bulk couplings, so that the parts of $\cA_D$ at $a=0$ form an admissible functional by themselves, on which the following steps act at $a=0$. We proceed upward in the level and, at fixed level and degrees in the sources, downward in the highest order $\mathsf r$ of the poles. By the commutation of the variations, the coefficient $\cA_{\mathsf r}$ of $\vep^{-\mathsf r}$, evaluated at $d=d_c$, is a classical cocycle, since the terms which raise the level act on parts of lower level, which are regular, and the terms proportional to $\vep$ act on poles of order at most $\mathsf r$. The flat Ward identity \eqref{eq:flatWI} with $\sigma=1$ and $\sigma=2b\cdot x$ has a finite left-hand side, and its bulk part is finite by itself, since it does not depend on the defect quantities. The curvature terms do not contribute in flat space, and the defect couplings, the relevant defect sources and the Taylor coefficients of the bulk sources at the plane are arbitrary functions on the plane, so that the visible part of $\cA_{\mathsf r}$ vanishes. By assumption $\cA_{\mathsf r}=\delta_\sigma\int\sqrt{\hat\gamma}\,C$, with $C$ invariant under the field rotations after averaging, and we replace $\cX_D$ by $\cX_D-\vep^{-\mathsf r}C$, with $C$ built with $d$ as a parameter. This lowers the order of the poles at this level, and it changes neither the flat functional nor the bare sources. \qed

\paragraph{Proof of Lemma~\ref{lem:frozen6}.} As in the proof of Lemma~\ref{lem:frozen4} we treat the lowest coefficient $A^{[m]}$ of the expansion in $\mathfrak t$ in the abelian problem, with $m\leq3$. At $a=0$ only $A^{[0]}$ occurs, and only the sectors without field strengths enter. Let $A_k$ be the first non-vanishing component of $A^{[m]}$. We write $h=\chi h_\circ+t\varphi$ as in the paragraph ``Filtration'' with constant $h_\circ$. Its frozen part at $h_\circ$ is a cocycle with vanishing visible part, and for $k\geq2$, or with relevant sources or field strengths, (F0) and polarisation give a counterterm with polynomial coefficients which removes it. For $k=0$ with couplings only we find $A_0=\int\sqrt{\hat\gamma}\,\sigma\,c(h)\hat E_6$ up to a coboundary. By \eqref{eq:E6var} the component of the cocycle condition with one differentiated coupling, at a point with $h=h_\circ$, is the cocycle condition of $\int\sqrt{\hat\gamma}\,\sigma\,\pr_ac(h_\circ)u^a\hat E_6+A^{\rm fr}_1(h_\circ)$, a functional of degree one in $u$ whose visible part vanishes. By (F1) it is a coboundary, whose part with $u$ undifferentiated is $u$ times a coboundary of the sector without couplings. Hence $\pr_ac(h_\circ)=0$ by (F0), and $c$ vanishes, since it is constant and $A$ vanishes at $h=0$. For $k=1$ with couplings only we find $A_1=\int\sqrt{\hat\gamma}\,\sigma\,c_a(h)\,T_2^{cd}\hat\nabla_c\hat\nabla_dh^a$ up to a coboundary. By \eqref{eq:Tu6}, $\delta_\sigma\int\sqrt{\hat\gamma}\,\mathfrak a(h)\hat E_6=-288\int\sqrt{\hat\gamma}\,\sigma\,T_2^{cd}\big(\pr_a\mathfrak a\,\hat\nabla_c\hat\nabla_dh^a+\pr_a\pr_b\mathfrak a\,\hat\nabla_ch^a\hat\nabla_dh^b\big)$, so that the symmetric part of $\pr_bc_a$ is that of the coboundary of $-\tfrac1{288}\mathfrak a\hat E_6$ when $c_a=\pr_a\mathfrak a$. The antisymmetric part, with a coefficient $\mathsf c$, gives the cocycle $\mathsf c\int\sqrt{\hat\gamma}\,\sigma\,(v\,T_2^{cd}\hat\nabla_c\hat\nabla_du-u\,T_2^{cd}\hat\nabla_c\hat\nabla_dv)+A^{\rm fr}_2$ of degree one in $u$ and $v$ with vanishing visible part, which by (F2) is the coboundary of some $C=\lambda\,uv\,\hat E_6+uv\,C'_0+v\,C_u+u\,C_v+C_2$, where $C'_0$ belongs to the sector without couplings, $C_u$ and $C_v$ contain one differentiated coupling and $C_2$ two. Since the tangential derivatives of $\sigma$ are integrated by parts onto the other factors, a part of the variation in which $v$ is undifferentiated comes only from terms of $C$ in which $v$ is undifferentiated. The part of $\delta_\sigma\int\sqrt{\hat\gamma}\,C$ with $v$ undifferentiated and $u$ differentiated is therefore $v$ times $(\lambda+\alpha)\mathcal T^{(6)}_u$ plus a frozen coboundary of the sector of $u$, where $\alpha$ is the coefficient of $\mathcal T^{(6)}_u$ in the frozen part of $\delta_\sigma\int\sqrt{\hat\gamma}\,u\,C'_0$, and it equals $-\tfrac{\mathsf c}{288}v\,\mathcal T^{(6)}_u$. In the same way the part with $u$ undifferentiated is $u$ times $(\lambda+\alpha)\mathcal T^{(6)}_v$ plus a frozen coboundary, with the same $\alpha$, since $C'_0$ multiplies the symmetric product $uv$, and it equals $\tfrac{\mathsf c}{288}u\,\mathcal T^{(6)}_v$. Since $\mathcal T^{(6)}$ is not a frozen coboundary in either sector, $-\tfrac{\mathsf c}{288}=\lambda+\alpha=\tfrac{\mathsf c}{288}$, so that $\mathsf c=0$. Hence $c_a$ is closed, $c_a=\pr_a\mathfrak a$ with $\mathfrak a=\int_0^1dt\,h^ac_a(th)$, which vanishes at $h=0$, and we subtract the coboundary of $-\tfrac1{288}\mathfrak a\hat E_6$. The procedure ends since $k\leq6$ and $m\leq3$. \qed

\begin{lemma}[Non-trivial classes at dimension six]
\label{lem:nontriv6}
Let $p=6$ and $d=d_c$ with $q_c(q_c+2)(q_c+4)\neq0$. The cocycle $\int\sqrt{\hat\gamma}\,\sigma\hat E_6$ is not a coboundary in the frozen sector without sources, and for a defect coupling $u$ the cocycle $\mathcal T^{(6)}_u$ of \eqref{eq:Tu6} is not a coboundary in the frozen sector of $u$.
\end{lemma}

\begin{proof}
We first show that $\hat E_6$ is not the divergence $\hat\nabla_aV^a$ of a local covariant vector $V^a$ built from the blocks of the background on $\cB$. Such an identity is local. Consider the round sphere $S^d$ with the great sphere $S^6$, which belongs to $\cB_S$. Every point $Q$ of $S^6$ has a neighbourhood on which, in the stereographic chart from the antipode of $Q$, the metric is $\Omega^2\delta$ with $\Omega=2/(1+x^2)$, a function of $x_\parallel$ and $|x_\perp|^2$. After a change of $\Omega$ outside this neighbourhood the background lies in $\cB$, so that the identity would hold at $Q$ on the round sphere. Since $V^a$ is covariant, it is a smooth vector field on $S^6$, and the identity would give $\int_{S^6}\sqrt{\hat\gamma}\,\hat E_6=0$. On the unit sphere $\hP_{ab}=\tfrac12\hat\gamma_{ab}$, so that $\hat E_6=288\binom63 2^{-3}=720$, and the integral is $6!\,V_6=768\pi^3\neq0$.

We now show that the cocycle $\int\sqrt{\hat\gamma}\,\sigma\hat E_6$ is not a coboundary. Let $\int\sqrt{\hat\gamma}\,\sigma\hat E_6=\delta_\sigma\int\sqrt{\hat\gamma}\,C$, where $C$ is a covariant scalar of dimension six with constant coefficients built from the curvature blocks. Then $D_\sigma=\sqrt{\hat\gamma}\,\sigma|\hat E_6-\delta_\sigma(\sqrt{\hat\gamma}\,C)$ is a local density, linear in the jets of $\sigma$, whose integral vanishes for all $\sigma$ of the class. Integrating the tangential derivatives of $\sigma|$ and of $(\nabla^{2k}\sigma)|$, $k\leq3$, by parts with $\hat\nabla$ we write $D_\sigma=\sqrt{\hat\gamma}\,\sum_{k=0}^3(\nabla^{2k}\sigma)|X_{2k}+\sqrt{\hat\gamma}\,\hat\nabla_aV_\sigma^a$ with covariant scalars $X_{2k}$ and a covariant vector $V_\sigma^a$ linear in the jets of $\sigma$. The functional $\int D_\sigma$ vanishes, and by the uniqueness of the representation \eqref{eq:adm6} all $X_{2k}$ vanish, so that $D_\sigma=\sqrt{\hat\gamma}\,\hat\nabla_aV_\sigma^a$ at every point. We now take $\sigma$ equal to one on a neighbourhood $U$ of a point of the plane. On $U$ all derivatives of $\sigma$ vanish, so that $V_\sigma^a=W^a$ there, where $W^a$ collects the terms of $V_\sigma^a$ with undifferentiated $\sigma$ at $\sigma=1$ and is a covariant vector built from the background. On $U$ the variation $\delta_\sigma$ is the constant rescaling $\omega\to\omega+t$, under which every block of dimension $y$ is multiplied by $e^{-yt}$, the extrinsic curvature vanishing on $\cB$, while $\sqrt{\hat\gamma}$ is multiplied by $e^{6t}$. Hence $\delta_\sigma(\sqrt{\hat\gamma}\,C)=0$ on $U$, and $\hat E_6=\hat\nabla_aW^a$ there. Since the point of the plane is arbitrary, $\hat E_6=\hat\nabla_aW^a$ on $\cB$, which we have excluded.

We turn to the cocycle $\mathcal T^{(6)}_u$. In the frozen sector of $u$ the coupling enters each term once and differentiated, through the tangential derivatives of $u$, which are arbitrary compactly supported functions on the plane. Let $\mathcal T^{(6)}_u=\delta_\sigma\int\sqrt{\hat\gamma}\,C'$, where every term of $C'$ contains a curvature block and a derivative of $u$, and set $I[\omega]=\int\sqrt{\hat\gamma}\,(u\hat E_6-C')$ on the background $e^{2\omega}\delta$ of $\cB$ at fixed $u$. Since $\delta_\sigma$ leaves the couplings unchanged, \eqref{eq:Tu6} gives $\delta_\sigma I=0$ for all $\sigma$ of the class, in particular along the path $t\omega$, $0\leq t\leq1$, so that $I[\omega]=I[0]$. In flat space $\hat E_6$ and the curvature blocks vanish, so that $I[\omega]=0$ for every background of $\cB$ and every $u$. We integrate the tangential derivatives of $u$ in $C'$ by parts, which gives $\int\sqrt{\hat\gamma}\,C'=\int\sqrt{\hat\gamma}\,u\,\hat\nabla_aW^a$ with a covariant vector $W^a$ built from the background, since each term of $C'$ contains at least one derivative of $u$. Then $\int\sqrt{\hat\gamma}\,u(\hat E_6-\hat\nabla_aW^a)=0$ for all smooth compactly supported $u$, so that $\hat E_6=\hat\nabla_aW^a$ on $\cB$, which we have excluded.
\end{proof}

\paragraph{Proof of Lemma~\ref{lem:comp6}.} By Lemma~\ref{lem:slice}(iii) the statements (F0), (F1) and (F2) in a sector, and the dimensions of the cocycles with vanishing visible part modulo coboundaries, may be computed in the slice problem. In the sectors with couplings only and in those of (F1) and (F2) the slice problem is the classical cohomology of the conformally flat metric $e^{2f_0}\delta$ on $\mathbb R^6$ with couplings of compact support, with the visible conditions at $\sigma=1$ and $\sigma=2b\cdot x$, $b\in\mathbb R^6$, and with coboundaries whose terms contain the Schouten tensor. We compute it with the code of the sectors with field strengths, and we find that in the sector without sources the cocycles with vanishing visible part are coboundaries plus multiples of $\int\sqrt{\hat\gamma}\,\sigma\hat E_6$, in the sector of one coupling coboundaries plus multiples of $\mathcal T^{(6)}_u$, in the sectors of two to six couplings they are coboundaries, and (F1) and (F2) hold, (F1) even without the visible conditions. The numbers are listed in table~\ref{tab:sectors6}. The statement that the two classes are not coboundaries is Lemma~\ref{lem:nontriv6}.

The sectors with relevant sources and without field strength, nine with mass sources only and, at $d_c=10$, fourteen with the even defect source and the sector of $\mathsf H$, we compute in the full sector, with the blocks $J|$, $(\nabla^2J)|$, $(\nabla^4J)|$, $(\nabla^{2k}\sigma)|$ for $k\leq3$, $(\nabla^{2k}\sM)|$ for $k\leq2$, the source $s$ and $\mathsf H|$, by the method of the paragraph ``Computation'' above, extended to the normal Taylor coefficients of order three. The normal series of the blocks are computed with the bulk Laplacian of the backgrounds of $\cB$ acting on power series in $\rho$. The number of covariant scalars of a sector, an upper bound on the dimension of the anomalies, is the number of orbits of the pairings of the free jets, which are the symmetrised tangential derivatives of $\hP_{ab}$, of $J|$, $(\nabla^2J)|$ and $(\nabla^4J)|$, of the couplings, of $s$ and of the blocks of $\sM$, and $\mathsf H|$.

In the thirteen sectors with field strengths, and at $d_c=10$ in the four sectors with field strengths and the even defect source, we compute the slice problem of the abelian problem of the paragraph ``Expansion in the gauge field''. An abelian field strength of the class has $F_{ia}=-x_i\mathfrak g_a$ and $F_{ij}=0$, and the Bianchi identity gives $2\pr_\rho F_{ab}=-(\pr_a\mathfrak g_b-\pr_b\mathfrak g_a)$, so that its gauge-invariant data at the plane are $F_{ab}|$ and the Taylor coefficients of $\mathfrak g_a$ in $\rho$. A block of dimension at most six linear in the gauge field is built from $F_{ab}|$, from $\mathfrak g_a|$, which enters through $\mathfrak f_a=q\,e^{-2f_0}(\pr_bf_0\,F_{ba}-\mathfrak g_a)|$ with flat contractions, and from the coefficient $\mathfrak g'_a$ of $\rho$ in $\mathfrak g_a$, of dimension five. The normal Laplacian $(\Lp F_{ab})|$ contains $\mathfrak g_a|$ only through $\hat\nabla_a\mathfrak f_b-\hat\nabla_b\mathfrak f_a$ and is otherwise a combination of $\hat\nabla^2F_{ab}$, of $\hat\nabla^c\hat\nabla_{[a}F_{b]c}$ and of curvature blocks times $F$, so that it is not a new block, and the block of dimension six which contains the coefficient of $\rho^2$ of $F_{ab}$ has no non-vanishing contraction in a sector of dimension six. The coefficient $\mathfrak g'_a$ enters only the structures $\sigma|\,\hat\nabla^a\mathfrak v_a$ in the sector of one field strength and $\sigma|\,\mathfrak v_a\hat\nabla^au$ in the sector of one coupling and one field strength, where $\mathfrak v_a$ is a vector block of dimension five which contains $\mathfrak g'_a$ with a non-vanishing coefficient. Since $\mathfrak g'_a$ is an arbitrary function on the plane and enters no other structure, the visible conditions at $\sigma=2b\cdot x$ and at $\sigma=1$, respectively, force the coefficients of these structures to vanish. The blocks $(\nabla^{2k}\sM)|$ with $k\geq1$ have no non-vanishing contraction in the sectors with field strengths. The anomalies of these sectors are therefore spanned by the complete contractions of $\sigma|$, of the tangential derivatives of $\hP_{ab}$, of the couplings, of $\sM|$, of $s$, of $F_{ab}$ and of $\mathfrak f_a$. Their number is the dimension of the ${\rm O}(6)$-invariants in the free jets, which are the modules ${\rm Sym}^{j+2}$ for the derivatives of $\hP_{ab}$, ${\rm Sym}^j$ for those of a coupling, of $\sM|$ and of $s$, $V\otimes{\rm Sym}^j$ for those of $\mathfrak f_a$, and the module of Young diagram $(j+1,1)$ for the derivatives of $F_{ab}$, which respects the Bianchi identity. Every term has at most three pairs of indices, so that the complete contractions of the free jets are linearly independent in six dimensions. We count the invariants exactly over $\mathbb Q$ as the rank of the matchings of the slots, written through $F_{ab,c_1\dots c_j}=\alpha_{b,ac_1\dots c_j}-\alpha_{a,bc_1\dots c_j}$ with symmetric derivatives of a potential $\alpha$. The orbit count of the paragraph ``Computation'' does not respect the Bianchi identity at $p=6$, where it exceeds this number in the sectors $uuF$, $u^3F$, $FF$ and $uFF$, while at $p=4$ the two agree. For a non-abelian gauge field of the class, with $a_i=x_i\beta$, the identity reads $(2\pr_\rho+[\beta,\cdot\,])F_{ab}=-(D_a\mathfrak g_b-D_b\mathfrak g_a)$ with $\mathfrak g_a=D_a\beta-2\pr_\rho a_a$, and in the gauge $\beta=0$ the next coefficient obeys $2\pr_\rho^2F_{ab}=-(D_a\pr_\rho\mathfrak g_b-D_b\pr_\rho\mathfrak g_a)+[\mathfrak g_a,\mathfrak g_b]$. Its commutator terms, like those of the covariant derivatives on the plane, are of higher order in $\mathfrak t$ than the field strengths they accompany, so that the count above, with commuting derivatives, is the count of the abelian problem, which is the one the proof of Lemma~\ref{lem:frozen6} uses.

In each sector, those with couplings only included, we evaluate the candidates at random integer momenta modulo the primes $2^{31}-1$ and $2^{31}-19$, for the cocycle condition and the visible conditions as in the paragraph ``Computation'', with at least $\lfloor n/2\rfloor+2$ visible samples of two conditions each for a count $n$, and at $q_c=4$ with ten more. Fewer samples give weaker upper bounds. In every sector the rank of the sampled candidates equals the count, the coboundaries lie in their span, and the upper bound on the cocycles with vanishing visible part equals the lower bound on the coboundaries, plus one in the sectors without sources and with one coupling, at both primes. There the classes, which are cocycles with vanishing visible part by \eqref{eq:E6var} and \eqref{eq:Tu6} and are not coboundaries by Lemma~\ref{lem:nontriv6}, account for the difference. In the sectors with couplings only $q$ does not enter. The sectors with mass sources were computed at $q_c=2$, $4$ and $8$, and those with the even defect source and with $\mathsf H$ at $q_c=4$. In the sectors with field strengths $q$ enters only as the factor of $\mathfrak f_a$. The block $q^{-1}\mathfrak f_a$ and its variation do not depend on $q$, so that for $q\neq0$ we obtain the conditions of these sectors from those at $q=2$ by a rescaling of the candidates, and the results hold at $d_c=8$, $10$ and $14$. We computed these sectors at $q_c=2$ and $q_c=4$ and, as a check, five of them at $q_c=8$. Table~\ref{tab:sectors6} lists the results. \qed

\begin{table}[h]
\centering\small
\begin{tabular}{lrrrr}
\toprule
sector & count & cocycles $\leq$ & coboundaries $\geq$ & with classes\\
\midrule
none & 8 & 4 & 3 & 4\\
$u$ & 15 & 5 & 4 & 5\\
$uu$, $u^3$, $u^4$ & 31, 51, 61 & 10, 13, 9 & 10, 13, 9 & 10, 13, 9\\
$u^5$, $u^6$ & 45, 15 & 0 & 0 & 0\\
$\sM$, $u\sM$, $uu\sM$ & 22, 17, 15 & 9, 5, 3 & 9, 5, 3 & 9, 5, 3\\
$u^3\sM$, $u^4\sM$ & 9, 3 & 0 & 0 & 0\\
$\sM\sM$, $u\sM\sM$, $uu\sM\sM$, $\sM\sM\sM$ & 8, 3, 1, 1 & 2, 0, 0, 0 & 2, 0, 0, 0 & 2, 0, 0, 0\\
$F$, $uF$, $uuF$ & 6, 15, 21 & 1, 4, 3 & 1, 4, 3 & 1, 4, 3\\
$u^3F$, $u^4F$ & 17, 6 & 0 & 0 & 0\\
$FF$, $uFF$, $uuFF$, $FFF$ & 11, 8, 3, 1 & 2, 0, 0, 0 & 2, 0, 0, 0 & 2, 0, 0, 0\\
$\sM F$, $u\sM F$, $uu\sM F$, $\sM FF$ & 3, 3, 1, 1 & 0 & 0 & 0\\
\midrule
$s$, $us$, $uus$ & 17, 15, 14 & 7, 5, 3 & 7, 5, 3 & 7, 5, 3\\
$u^3s$, $u^4s$ & 9, 3 & 0 & 0 & 0\\
$ss$, $uss$, $uuss$, $sss$ & 6, 3, 1, 1 & 2, 0, 0, 0 & 2, 0, 0, 0 & 2, 0, 0, 0\\
$s\sM$, $us\sM$, $uus\sM$, $ss\sM$, $s\sM\sM$ & 7, 3, 1, 1, 1 & 2, 0, 0, 0, 0 & 2, 0, 0, 0, 0 & 2, 0, 0, 0, 0\\
$sF$, $usF$, $uusF$, $sFF$ & 3, 3, 1, 1 & 0 & 0 & 0\\
$\mathsf H$ & 1 & 0 & 0 & 0\\
\midrule
(F1) & 23 & 8 & 8 & 8\\
(F2) & 69 & 22 & 22 & 22\\
\bottomrule
\end{tabular}
\caption{The non-empty frozen sectors at $p=6$, $29$ at $d_c=8,14$ and $48$ at $d_c=10$, where the rows with $s$ and $\mathsf H$ occur in addition and only the rows without $u$ are used, and the sectors of (F1) and (F2), written by their fields, with $u$ for a differentiated defect coupling and $F$ for a field strength with its normal divergence. The rows with couplings only and those of (F1) and (F2) are the slice problem of Lemma~\ref{lem:slice}, the rows with relevant sources and without $F$ the full sectors, and the rows with $F$ the slice problem. The columns give the number of covariant scalars, equal to the rank of the candidates, the upper bound on the cocycles with vanishing visible part, the lower bound on the coboundaries, and this lower bound plus the number of the classes $\int\sqrt{\hat\gamma}\,\sigma\hat E_6$ and $\mathcal T^{(6)}_u$ in the sector, which are not coboundaries by Lemma~\ref{lem:nontriv6}.}
\label{tab:sectors6}
\end{table}

The numbers of the rows with couplings only and of (F1) and (F2) agree with those of the conformally flat problem in six dimensions in the forthcoming work~\cite{Reehorst:finite}, which were computed with another code at other primes.

\section{Computer checks}
\label{app:checks}

The scripts are in the ancillary files, together with a log of each run. The file \texttt{README.md} there lists for every script the statement which it tests, its control and its log, folder by folder, in the order of the paragraphs below. A control is a run in which one ingredient of a check, such as a coefficient, a weight, a sign or a condition, is changed on purpose, and which must then fail. We state here only what each check tests and its result, and we name the controls which are detected. All checks pass. The checks without a control compare with an independent computation or with the literature, or they evaluate formulas of the paper. Several comparators use formulas of the paper, such as the values $\varpi_p$ or the combinatorial factor of a one-loop graph, and then they test the remaining steps and not these formulas. Several checks use exact arithmetic modulo a large prime, in which every rational number is replaced by its residue. A relation which holds for the rational numbers holds for the residues, and one which does not hold can hold for the residues only if the prime divides a number fixed by the computation.

\paragraph{Sphere algebra.} We use an engine which represents functions on $S^p$ by polynomials in $\hat\sigma=b\cdot X$. It computes the first-order Weyl variation of every local structure from the standard formulas, with $p$ symbolic and without the transport rule of appendix~\ref{app:relations}. With it we checked the relations \eqref{eq:R1} and \eqref{eq:R2} without lower sources for $y=2$, and for $y=4$ with fourteen structures, which do not form a complete list. Replacing $p-y$ by $p-y+1$ in \eqref{eq:R2}, or dropping $\Ups$ or $\cM$ there, is detected. We also checked the changes \eqref{eq:change} for $y=2,4,6$ with one coupling, and for $y=2,4$ we checked the changes of $\lh$ and $\lc$ under the term with $u_a$ also with an independent implementation of the same calculus in Mathematica. For $(p,y)=(3,2),(4,2),(5,2),(5,4),(6,2),(6,4)$ we checked the existence, uniqueness and regularity of the redefinition of Lemma~\ref{lem:scheme} and the form \eqref{eq:flowsform} with regular $\mathcal H$. At four of these pairs we also checked the lowest-order coefficient \eqref{eq:xlow}. Imposing $\kh=\kc$ without $\lh=0$ spoils this form, as a control, and at the resonance $y=p$ we find a pole of the redefinition. With the same engine we check Proposition~\ref{prop:flows} with a lower source of dimension two in the bare form of a source of dimension four at $p=5,6$. We find that omitting the redefinition of the lower source spoils the result, and an extra term which violates the Weyl consistency conditions is detected. This check tests the conclusion of the induction and not the explicit maps $\cY$. We also use a covariant Gaussian model with adjustable weights, in which the Weyl variation of the source is the coboundary of an explicit local term. In it we checked the Killing identity through total degree two in two couplings with symbolic $\vep$. We checked the gradient formula \eqref{eq:main} with $G'$ symmetric and $\vk\neq0$ through total degree three at $\vep=\tfrac17$, for $(p,y)=(3,2),(4,2),(5,2),(5,4),(6,4)$. As controls we use equal eigenvalues $\mu_0=\mu_1$ and a shift of $p-y$, which break the identity and the scheme. We also detect that the inner product without the correction from $\mathcal H$ does not give the gradient formula. In this model we find a pole of $\mu_0$ in the cases computed with even $p$ and $2y\leq p$, which are resonances of the identity sector (section~\ref{sec:resonid}), and none in the other cases, while $\Ec W$ stays finite. The model has no bulk couplings and a regular $F$, so that it does not test Property~\ref{c:reg}(b). We confirmed the eigenvalue \eqref{eq:eig} for $D=2,4$ with a coordinate of symbolic weight and without further relevant factors, without a control (folder \texttt{sphere\_algebra}).

\paragraph{Cohomology and regularity in flat space.} We checked Lemma~\ref{lem:coh} at $y=4$ for one coupling and one lower source of dimension two. We evaluate every structure at a point of the defect for random jets, modulo a large prime, of the explicit metric $e^{2\omega}\delta$, of $\sigma$, $\sigma'$, the coupling and the source, without a choice of gauge. We use $58$ structures linear in $\sigma$ and $17$ scalars which vanish on flat backgrounds, and separate computations show that they span all such scalars on $\cB$. At a point of the plane a local covariant scalar of dimension four is $e^{-4\omega}$ times a polynomial in the flat jets of $\omega$, $\sigma$, the coupling and $e^{2\omega}s_2$. This polynomial is invariant under the rotations of the plane and under the special conformal transformations along it. We form all complete contractions of these jets and solve the invariance condition in exact arithmetic modulo two primes. This gives the dimensions $58$ and $17$ for $3\leq p\leq9$, while the codimension does not enter the count. We obtain the same dimensions from a count of the polynomials on the slice $\pr_\parallel\omega=0$. We find that the listed structures lie in these spaces and have full rank, and that with a changed weight of the source in the special conformal transformations they no longer lie in them. The cocycles with vanishing visible part span a space of dimension $17$, which coincides with the image of $\delta^{\rm cl}_\sigma+4\sigma$ on the $17$ scalars, and this map is injective. We find this for $(p,q)=(5,2),(5,3),(5,\tfrac73),(6,2),(6,\tfrac{11}5),(7,3)$. Its controls detect a change of the statement, since without the condition on the visible part the space is larger, and without the normal blocks in $K$ the image has dimension nine. Two couplings, the gauge field, the restricted bulk relevant sources, the statement on the denominators and $y=6$ are not tested. For Proposition~\ref{prop:flat} we used conformal three-point functions as described in section~\ref{sec:flatstep}, at $p=5,7$ and for $y=6$ at $p=9$. As controls we use three-point functions of non-conformal exponents and a changed form of the counterterm, which give a nonzero visible pole. At the exceptional dimension $p=6$ we find a one-parameter family of counterterms which differ by multiples of $\hat\nabla^2(s_As_B)$, all with a vanishing visible pole. We checked the connection coefficients of Lemma~\ref{lem:potential}, including their vanishing at $\alpha=\mu-k$, with non-exceptional values of $\alpha$ as a control (folder \texttt{flat\_space}).

\paragraph{Exceptional sources and normal Laplacians.} For the example at $p=6$ of appendix~\ref{app:excdim} we compute the null moment of the effective coupling exactly for Gaussian test functions. We find it regular only at the value of $t$ stated there. As a control we use three-point functions of non-conformal exponents, which give a double pole which no value of $t$ removes. We also check that the null descendant of the kernel of the three-point function of this example is of order $\vep$ at separated points, as used in the proof of Lemma~\ref{lem:twocl}. Further scripts check Lemma~\ref{lem:moments} on the connection coefficients and the ratio of the eigenvalues \eqref{eq:mu} at the exceptional exponents by quadrature. They check the identity of Proposition~\ref{prop:normal} for one bulk point near the defect point, with both sides continued in $(d,\Dp)$, at four values of $(p,d)$, where omitting the contact term is detected. These checks concern first order in the couplings and one bulk point. For Proposition~\ref{prop:normal} with several vertices, a script checks \eqref{eq:lpdefect} symbolically, with the identity off the line as a control. A second script checks \eqref{eq:lpdefect} by finite differences along explicit normal geodesics. It also checks the proposition on two flat graphs with two normal-Laplacian points, with the legs on one bulk vertex or on a chain of two. There we detect a contact vertex of the opposite sign and a shifted line, as controls. We check the combinatorial part of statement (i) of Lemma~\ref{lem:severalprimed} by enumeration of the sets of edges on thirty randomly generated graphs, fourteen of them distinct up to relabelling, with the exponents of \eqref{eq:Aexp} without marked lines. With $b=0$ we find identically vanishing exponents, as a control. A further script checks the proposition for a bulk vertex with two legs joined to two normal-Laplacian vertices with plane-wave sources. It compares with a radial integral continued in $(q,\Dp)$, and the controls off the line and without the contact term fail. A script lists the defect operators of dimension at most $p$ built from the restricted fields of the bulks $\phi^M$ for $p\leq6$, as in section~\ref{sec:defectclass}. It uses the same building blocks, so that it is not an independent derivation of the list. For Corollary~\ref{cor:normal10} scripts check \eqref{eq:Dvar} in explicit coordinates on flat backgrounds and on a background of $\cB$ which is not flat. They also check the values of $u$ and $u_0$ in its proof and the two-point coefficient $1920\,C_\phi$, without a control (folder \texttt{exceptional\_sources\_and\_normal\_laplacians}).

\paragraph{Relevant coordinates.} The solvability of the leading-order equations for several relevant coordinates was checked degree by degree, for $y=(1,2),(1,3),(2,4)$ through degree four and $y=(1,2,3)$ through degree three. For $y=(1,1)$ and $(1,1,2)$ we detect the deficit of rank one at degree one. The extension step of appendix~\ref{app:onerel}, including $T_{aj'}(0)=G_{aj'}(0)$, was checked on random data with $G_{aj}(0)\neq0$ at the orders $\vep^0$ and $\vep^1$. Imposing $T(0)=0$ there makes the system unsolvable. We checked the leading map of Lemma~\ref{lem:leadmap} by exact ranks for nine vectors of dimensions up to degree four, and with equal dimensions, where the rank at degree one drops as the lemma states. We check the existence of an inner product with prescribed term of order zero in Theorem~\ref{thm:several} and Proposition~\ref{prop:equal} by a direct linear system up to order four, with solvable and unsolvable cases. A second solver, written independently, confirms the existence statement of Theorem~\ref{thm:several} in further cases, with unsolvable cases as controls. Among them are three coordinates with a block of equal dimensions, mixing between blocks and two marginal couplings. For Proposition~\ref{prop:vec} a script checks the relation \eqref{eq:vecWZ} from a bare form and the ideal argument for one coupling, which tests the algebra and not an independent derivation. A variant of the relation with an extra term is detected. A further script checks the step of the ideal argument for two marginal couplings, with a zero divisor modulo the ideal as a control (folder \texttt{relevant\_coordinates}).

\paragraph{Weyl-invariant integrals.} The classification of Proposition~\ref{prop:euler} at $p=6$ uses a plane-wave engine in exact arithmetic modulo two primes. At $p=4$, where the proposition is proved by hand, the same engine confirms the result. Its controls rediscover the Euler density when it is removed from the list, detect a mutated Euler density and a mutated Schouten tensor, and detect an incomplete list of divergences. For a Weyl-inert scalar of dimension zero they find exactly one invariant beyond the divergences at $p=4$, the Paneitz form, and at most one at $p=6$. We compared the coefficients $-2q$, $-4q(q+2)$, $-8q(q+2)(q+4)$ of the normal scalars with an independent Cartesian computation, and we checked the value $\int_{S^6}\hat E_6=768\pi^3$ separately (folder \texttt{weyl\_invariant\_integrals}).

\paragraph{Gauge field.} We use a model on $S^1$ with two field components, a quadratic bare functional with parallel transport along arcs and a spectator coupling. The counterterm of the spectator coupling, put in by hand, produces the rotation. We checked that the Ward identity holds with the rotated vector field and no variation of the gauge field, and that it fails without the bulk term away from the zero. With the rotation put into the vector field by hand the identity needs the term $\xi\,\pr\sigma$ of the gauge field. Its residual without this term is $\xi G_{ab}(Jh)^b$, as the gauge invariance predicts. The model has no poles and $\xi_*=0$ at the zero of its coupling. It therefore tests the sign conventions of Lemma~\ref{lem:rot} and of the proof of Proposition~\ref{prop:killing}, not a renormalised case with $\xi_*\neq0$ (folder \texttt{gauge\_field}).

\paragraph{Without unitarity.} We confirm with a script the counterexample of section~\ref{sec:flatward} for an indefinite two-point matrix of signature $(2,1)$. For a real definite matrix the script checks the two steps of the proof of Lemma~\ref{lem:low}(a), and an indefinite matrix and complex entries are detected as controls. With a definite two-point matrix the nilpotent matrix of the counterexample gives poles, as a control. A second script computes the norms of the defect primaries in the restriction of a bulk field of dimension $a$, with their lower terms fixed by orthogonality. This gives the coefficient of $\hat\nabla^2\phi|$ in $\hP$ of section~\ref{sec:nonunitaryfree}, and the script finds the opposite signs used there. It has no control. For the surface defect of the ${\rm O}(N)$ model we compute with a third script \eqref{eq:Onbeta} from explicit tensors, with the convention $h\to-h$, which does not change the eigenvalues. It compares the linear part with the bulk anomalous dimensions and computes $\varpi_2c_{ab}(0)$ from the sphere. It checks that every symmetric constant $\cG_0$ with $\cG_0\pr\hb$ symmetric is proportional to ${\rm diag}(1,N-1)$. The script scans the real zeros for complex eigenvalues and finds the Jordan blocks at $N=0$. A further script derives the window of section~\ref{sec:continuation} in closed form, as the interval between the two real roots of the quartic polynomial stated there. For section~\ref{sec:degenerate} a script checks the decoupling at $N=1$, the Jordan blocks at $N=0$ and Lemma~\ref{lem:smith}, with a control with a double pole. A second script checks Lemma~\ref{lem:smith} independently from the determinantal divisors, with degenerate restrictions of $c_1$ as controls. A last script checks Lemma~\ref{lem:E} and Lemma~\ref{lem:res} on all pairs $(p,y)$ up to $p=14$, with at most two further relevant factors. It uses the formulas of the paper and has no control (folder \texttt{without\_unitarity}).

\paragraph{Potential at a fixed point.} For the defect $\exp\int h_0\phi^2$ in the free bulk in $d=p+2-\vep$ at $p=2,4,6$ we compute $W^\sharp_D$ from the spectral sums of the kernel. We check its regularity through order $h^6$. We compare its value at the zero with~\cite[eq.~(6.23)]{Giombi:2023dqs} through order $\vep^5$. The comparison uses the relation between $r\pr_r\log\vev{D}$ and the defect free energy of~\cite{Kobayashi:2018lil}, which contains the sign $\varsigma_p$. We also compare the value with Corollary~\ref{cor:LO} at order $\vep^3$, with the values $\varpi_p$ of the paper. At $p=2$ the terms beyond $\vep^3$ vanish on both sides, and the value is $b=-\vep^3/8$ as in~\cite[eq.~(6.24)]{Giombi:2023dqs}. A second script repeats the computation for $p=1,3,5$, where the functional is $\log\vev{D}$ and the comparison with~\cite[eq.~(6.23)]{Giombi:2023dqs} needs no such relation. The values agree through order $\vep^5$. As a control the script repeats the computation with one more harmonic of degree zero in the spectral sums, for which the regularity and both comparisons fail. A third script checks the two relations of Lemma~\ref{lem:hom} and the coboundary \eqref{eq:Yhom} with the Weyl variations of the structures. The first and the third script have no control (folder \texttt{potential\_at\_fixed\_point}).

\paragraph{No-go statements.} A script checks the vanishing of the defect and the mixed blocks of the joint inner product at order zero, Lemma~\ref{lem:jzero}. It solves exactly, independently of the solver of the paragraph on the joint space. It covers the singlet surface of the ${\rm O}(N)$ model with symbolic $N$, its matrix surface with $N=2,3$ and the matrix surface with a general quartic bulk with two fields. We check with further scripts the counts of Lemma~\ref{lem:ngcount}, the entries of table~\ref{tab:content} and the next order for the surface with two fields. They also check Propositions~\ref{prop:ngzero}(iii), \ref{prop:ngrot} and~\ref{prop:ngsign}. We check case (e) of Proposition~\ref{prop:empty} with a construction of the inner product which differs from that of the proof, with a control in which the construction fails. These scripts have no other controls (folder \texttt{nogo\_statements}).

\paragraph{First relations.} The relations of table~\ref{tab:first} come from a graph enumeration with the closedness of $G'\hb$ solved at zeros of the bulk vector field. We solve it in floating point at numerically found complex zeros, with ranks from singular values separated by at least nine orders of magnitude at every rank cut. We also solve it exactly modulo two primes at points of the zero set over the finite field which lift to algebraic zeros. A script checks that every zero supplied as data is a zero of the bulk vector field, and it regenerates the zeros. The numerical zeros have no continuous stabiliser, and the zeros over the finite field have an invertible reduced Jacobian. A changed coordinate of a zero is detected. We find that the exact relations lie in the floating-point relation spaces, with the same rational coefficients where both give the full count. Each count of table~\ref{tab:first} other than the count at $\vep^5$ is unchanged when we double the number of sample points. In every example a random non-gradient one-form added as an unknown gives one more relation, and bulk tensors which are not a zero change the counts. For the line and the surface a gradient one-form gives none. A script compares the counts of all runs and the outcomes of these controls with table~\ref{tab:first} and section~\ref{sec:firstconstraints}. Two further scripts, written independently of the relation search, recount the relations at order four for the surface and for the cubic defect. With the free part of the term of order one of $G'$ added as unknowns they find one and five relations, as without them. As a control we add to the free part a column which removes a relation, and the counts drop to zero and four. For the cubic defect we find the relations of section~\ref{sec:firstconstraints} at orders four and five with the computed coefficients of lower order, in floating point and modulo two primes. A further script repeats it at order five with the coefficients of lower order shifted along directions which keep the relations of order four. It shows on which of them the right-hand sides of \eqref{eq:cubich5} depend. At $p=4$ the relation search with $c_u=\tfrac16$ reproduces \eqref{eq:p4triv} to \eqref{eq:p4iii}. A script checks the coefficient $\tfrac16$ of $\lambda_{ijkm}\lambda_{mabc}h_{abc}$ of the cubic defect with the equation of motion for four fields at a numerically found zero. The residual is $3\cdot10^{-14}$, against $0.08$ for the values $0$ and $\tfrac13$ (folder \texttt{first\_relations}).

\paragraph{Loop coefficients.} We compute the coefficients of section~\ref{sec:firstconstraints} which test the relations in momentum space. Scripts evaluate the Laurent coefficients of products of Gamma functions to 60 digits for the surface and 50 digits at $p=4$, and identify them with rational numbers. Separate scripts give the second determinations. One works in position space with all factors of minimal subtraction. The other uses a mass regulator and zero external momenta, with a quadrature of a hypergeometric function fitted at twelve values of $\vep$. A third script computes $b_{h\tilde\gamma h}$ with a separate symbolic code. A fourth evaluates the bulk mass term of the vector fields of~\cite[eqs.~(2.4), (3.6)]{Osborn:2017ucf} and gives $b_{\lambda\tilde\gamma h}=-\tfrac38$ and the value $\tfrac7{36}$ of $(4,1)\#14$. At $p=4$ we reduce the kite by integration by parts and check it against $6\zeta_3$ as $d\to4$. An independent recomputation of $(4,1)\#2$ and $(4,1)\#17$ checks the kite against a twofold Mellin--Barnes representation at four values of $d$, with agreement to $4\cdot10^{-8}$. We insert all values into the full linear system in exact arithmetic modulo a prime, with the bulk fixed-point equations imposed as an ideal. The controls of this check are those stated in section~\ref{sec:firstconstraints}, and all of them make the system inconsistent. A script compares the double poles of the graphs of \eqref{eq:surfvalues} and of table~\ref{tab:p4test} with those which the renormalisation group predicts. The prediction for a graph is a sum over its divergent subgraphs of products of two simple poles, that of the subgraph and that of the graph with the subgraph contracted to a point, each weighted by the ratio of the numbers of loops of the subgraph and of the graph. For the cubic defect a script evaluates the Laurent coefficients with fixed $p=3$ to 40 digits by a contour integral in $\vep$. It checks for each graph that the poles do not depend on the external momentum. With the dimensions changed it gives the values with fixed codimension, which we compare with~\cite{Harribey:2024gjn}. Further scripts compute $(1,3)\#9$ with a second routing and the large-momentum coefficient which enters $(1,3)\#0$ by a quadrature. They also compute the transverse bubble of $(1,3)\#3$ with a Bessel representation. An independent recomputation with Schwinger parameters gives $(1,3)\#3$ exactly and $(1,3)\#0$ to $3\cdot10^{-12}$. A parametric evaluation of the residue of $(1,3)\#9$ gives $c_3=\tfrac12c_9$. A script computes the coefficient of the triangle $(0,5)\#9$ with fixed $p$ and with fixed codimension, $\tfrac3{64}$ in both. A script evaluates eqs.~(A.4), (A.15) and (A.16) of~\cite{Harribey:2024gjn} in our normalisation and gives $-\tfrac38$ for $U_4$ and $\tfrac3{32}$ for $K_2$. For one field a script imposes that $\phi^3|$ of the trivial defect has the dimension $\Delta_\phi+2$. This condition gives the coefficient $\tfrac16$ of $\lambda_{ijkm}\lambda_{mabc}h_{abc}$, the value of the diagram, while the value $0$ gives $d-\Delta_\phi$ (folder \texttt{loop\_coefficients}).

\paragraph{Codimension one.} A first script computes the mean curvature of the plane in $e^{2w}\delta$ from the Christoffel symbols and checks Lemma~\ref{lem:Kvar}. It checks the vanishing on the even class, with an odd part of $w$ as a control. It also checks Lemma~\ref{lem:ckv1} and the conformal Killing vectors of a sphere of latitude from the embedding of $S^3$, with $\pr_\perp\sigma\neq0$ and the field without the rotation as controls, and the variation of the Robin parameter. A second script integrates the kernel $\varrho^{-2\Dh}$ on $S^p$ at $p=2.7$ and $p=2.45$ in the measure of the defect class. It confirms the Funk--Hecke eigenvalues and the identity $(p-\vep k)\mu_0=\vep k\,\mu_1$ to $10^{-8}$, with the measure of one more dimension as a control which fails. It does not test the argument of Proposition~\ref{prop:rot1} with a defect point held fixed. A third script checks the closedness of the vector fields of~\cite{Harribey:2023xyv} with the inner product of order zero, with the identity matrix as a control. It also checks the expansion \eqref{eq:Gcubic} and the zeros and potentials of section~\ref{sec:codimcubic}. A further script recomputes the terms of order $\vep$ of \eqref{eq:Gcubic} by numerical differentiation of the closed form. It also computes the weights of the restricted operators of sections~\ref{sec:codimzero} and~\ref{sec:codimbdy} at fixed codimension, and checks the free gradient formula at second order at $p=2.7$. We detect a changed weight in the expansion and the opposite sign of the term with the vector field in the potential, as controls. A further script computes the one-loop residues of the cubic interface and of the cubic Neumann boundary from Gamma functions, which give \eqref{eq:HKS} at $N=1$ and \eqref{eq:bdybeta}. It also checks the two-point function of the normal derivatives at a Dirichlet boundary of Proposition~\ref{prop:free1}. Another script computes the one-loop terms of \eqref{eq:HKS} from the graphs for $N=1$, and for $N=2,3,4$ from the tensor structure of the two graphs with the same residues, and compares them with~\cite{Harribey:2023xyv}. A script computes the pole of the normal-Laplacian counterterm of the cubic interface, and it checks that the contact term of appendix~\ref{app:Yred} has no pole, with codimension zero as a control. A script checks with the exact chain formula that a leg of the normal Laplacian into the bulk gives the contact value on the line. It checks that a leg between defect points vanishes there, with codimension zero as a control, and that the nonlocal poles cancel at the next order, where a doubled reduced vertex is detected. We consider one derivative vertex whose leg ends at a bulk vertex joined by two lines to fixed points of the plane. Its value on the line equals the contact value to $2\cdot10^{-20}$ at four values of $d$, while a non-integer codimension gives no contact value. With two such legs the value vanishes on the line. Further scripts check that the determinant of the normal quadratic form at a boundary is a sum of monomials over the independent sets of edges. The coefficients are powers of four, and a graph which is not signed is detected. They check the counting of laminar families in the proof of Proposition~\ref{prop:Yred} by enumeration, on point sets and on graphs, with the parity condition dropped as a control which fails. A last script checks the numbers of section~\ref{sec:codimbdy} and the interface value \eqref{eq:ifF}, with a changed one-loop coefficient as a control which fails. These checks test the geometric steps and the statements of lowest order, and not the hypotheses of Theorem~\ref{thm:codim} (folder \texttt{codimension\_one}).

\paragraph{Curvature counterterms at dimension four.} A plane-wave engine computes the blocks on $\cB$ from explicit formulas. A comparator computes $J|$, $(\nabla^2J)|$, the restricted Laplacians and $\hP_{ab}$ from the Christoffel symbols of explicit metrics, with one to four legs of the conformal factor, the largest number which the sectors use, and agrees exactly, while a mutated Schouten tensor is detected. A further script checks that the engine gives a vanishing Cotton tensor, the contracted Bianchi identity and a symmetric Hessian, and it detects the mutated Schouten tensor. We compute the frozen sectors of Lemma~\ref{lem:comp4} modulo the primes $2^{31}-1$ and $2^{31}-19$. In all $38$ sectors and in those of (F1) and (F2) we find that the bounds agree. Eight of the sectors, computed with other random data modulo $2^{31}-61$, give the same numbers. At $p=4$ five control runs with three different changes change the outcome. The changes are a mutated Schouten tensor, the omission of the normal blocks from the counterterms and the omission of the visible condition. The same scripts at $p=2$ and codimension two reproduce the statements in the proof of Proposition~\ref{prop:surf}. A further script checks the counterterm of order $h\sM$ and the Paneitz form with local couplings, with controls which drop or change one term. Another script checks the values of $a$ of section~\ref{sec:potentialfix}. These checks do not test the induction of Proposition~\ref{prop:reduce4} beyond the lowest order (folder \texttt{curvature\_counterterms\_dimension\_four}).

\paragraph{Curvature counterterms at dimension six.} We compare the normal series of the blocks at $p=6$ with an independent computation in explicit normal coordinates. It computes the scalar curvature from the Christoffel symbols and uses the Laplace--Beltrami operator. We use the same random data at $q=1,2,3,4$, modulo each of the primes $2^{31}-1$ and $2^{31}-19$, with one to four legs of the conformal factor, the largest number which the full sectors use. The blocks $J|$, $(\nabla^{2k}J)|$, $(\nabla^{2k}\sigma)|$ and $(\nabla^{2k}\sM)|$ agree. Since both are polynomials of degree at most three in $q$ at fixed data, they agree at $q=8$. We detect a mutated Schouten trace. With the blocks of the independent computation the sectors $uu\sM$, $\sM\sM$ and $u\sM\sM$ give the numbers of table~\ref{tab:sectors6} at both primes. For the sectors with field strengths a second code uses the Ricci tensor in place of the Schouten tensor and the Christoffel symbols of the metric. It computes the normal divergence $\mathfrak f_a$ from a potential in explicit coordinates of $\mathbb R^{6+q}$ and parametrises the visible conditions in another way. The outcomes of the first code do not depend on the coefficient of $\pr^bf_0\,F_{ba}$ in $\mathfrak f_a$, so that the agreement does not test this coefficient. It reproduces all thirteen sectors at both primes, with twelve visible samples in the sectors $u^3F$ and $uuF$. A script counts for each sector with field strengths the orbits and the invariants which respect the Bianchi identity. The two counts differ exactly in $uuF$, $u^3F$, $FF$ and $uFF$ at $p=6$ and agree at $p=4$. The count of the sector $FF$, $11$ instead of $14$ orbits, is confirmed by the rank of its candidates in the second code. In the sectors $uF$, $uuF$ and $u^3F$ a further script shows that the upper bound on the cocycles decreases with the number of visible samples until it equals the lower bound. For the defect at $d_c=10$ the second code with the even defect source added reproduces, at both primes, the sectors $sF$ and $sFF$ of table~\ref{tab:sectors6} and the slice problems of $s$ and $us$. In these, as in the full sectors, the upper bound on the cocycles equals the lower bound on the coboundaries. A non-covariant term added to the block of $s$ is detected by this code in the slice problem of $s$ at both primes. The first code detects it in the full sectors $s$, $ss$ and $s\sM$. Without the visible conditions we find that the bounds no longer agree in the sectors $FF$, $\sM F$, $uF$ and $u\sM F$. A mutated Schouten tensor is detected in the sectors $F$ and $FF$. The rows with couplings only and those of (F1) and (F2) are computed by one code. A script compares them with the numbers of~\cite{Reehorst:finite}, which were computed with another code and which it contains as data. The largest sector, that of (F2), took 72 minutes per prime on one thread of an Intel Core i7-14700 processor (folder \texttt{curvature\_counterterms\_dimension\_six}).

\paragraph{Joint space.} We solve the joint gradient formula order by order exactly modulo a prime for the singlet surface and for the matrix surface. For the singlet surface the family of order one is also derived symbolically and, with a separate code, solved again. For the matrix surface a non-gradient deformation of the one-loop defect term removes the solutions whose defect block of order one is nonzero. For the singlet surface scripts also check the surjectivity of $\cG\mapsto d(\cG v)$ used in Remark~\ref{rem:jsinglet}. As controls we use values of the coefficients at which its rank drops. A script checks that the term of order one of the defect block can be chosen positive at the four zeros of the leading-order flow. A further script finds, in an example, a regular joint formula whose potential restricts to $\vep\Pi'$ (section~\ref{sec:ngjoint}). The same conditions without the factor $\vep$ have no solution. The solver also checks Lemma~\ref{lem:jzero} at higher orders of truncation. For the matrix surface of the ${\rm O}(N)$ model it reaches order seven with $N=2$ and order six with $N=3$, and with a general quartic bulk with two fields order six. We check Corollary~\ref{cor:jmatrix} for the matrix surface of the ${\rm O}(2)$ model, with a control in which a different bulk weight removes the resonance (folder \texttt{joint\_space}).

\paragraph{Interface with its own field.} We check with scripts the Jacobian of Lemma~\ref{lem:dfchart}, the Funk--Hecke numbers and the covariance of a two-point integral at $p=2.7$, with a shifted weight as a control. They check the vector field \eqref{eq:dfbeta} to second order in the couplings against a direct contraction of the vertex polynomials. They check the closedness of $G_0\beta$, with the identity matrix as a control, the zeros, \eqref{eq:dfF} and the formula of~\cite{Fei:2015oha}. They check the residues of the self-energies of $\hat\phi$ and the primitive of the cocycle of dimension two at $p=3$ in appendix~\ref{app:dfield}. A separate script derives the same terms and the term $-\tfrac{15}{16\pi^2}h_4^3$ of $\hb^6$ from the Wick counting of the graphs and their pole residues, with controls on the triangle term. A further script enumerates the Wick contractions of one vertex $h_6$ and two vertices $h_4$ and computes the term $-\tfrac1{1024\pi^2}h_6h_4^2$ of $\hb^4$ from the one graph which they form. It finds the value which the closedness of $G_0\hb$ requires at third order. Both values share the propagators, the integral and the normalisation of the term $h_4^3$, so that the agreement tests the counting of the contractions and the factors of the vertices. An independent script recomputes the vector field, the inner product, the zeros and the free energies from an enumeration of the Wick contractions. These checks do not test Hypothesis~\ref{hyp:dfield} (folder \texttt{interface\_with\_field}).

\paragraph{Evanescent operators.} A script evaluates the lowest dimensions of the normal and tangential evanescent operators in eleven settings of the paper from the counting of antisymmetrised indices (section~\ref{sec:flatward}), and compares them with $p$. A second one computes the norm of the traceless part of $(\pr_i\pr_j\phi)|$ and the norms of the antisymmetrised products of two and three factors $(\pr_i\pr_j\phi)|$ as polynomials in $q$. It interpolates them at integer $q$ under a bound on their degree. As a control we drop one term of the Wick contraction, which changes all three polynomials (folder \texttt{evanescent\_operators}).

\paragraph{Fermions.} A script checks the fermion-loop graph of~\cite[eq.~(2.39)]{Giombi:2022vnz} and the comparison of section~\ref{sec:fermlinesurf} for the Gross--Neveu--Yukawa line, with two controls which fail. For section~\ref{sec:fermp3} a script recomputes the coefficients of \eqref{eq:fermp3close} from the integral $-\pi^2$, the pole of the cube of the propagator and the period $-2\pi^6$. It also recomputes the anomalous dimension of $\phi$ at two loops from the same pole. A second script checks the closedness of the cross terms of the vector field with random couplings, with controls in which a sign, a coefficient or a weight factor is changed. It also checks the eigenvalue of Proposition~\ref{prop:fermp3M} at the zero of the Gross--Neveu--Yukawa model. A third script recomputes the residues of \eqref{eq:fermp3M} and \eqref{eq:fermp3close} with explicit gamma matrices and through the pole of the fermion determinant. It repeats the closedness test with the same controls. A fourth script computes the residues of \eqref{eq:fermp3M} by two routes each and repeats the closedness test and the eigenvalue, with controls. For the pseudoscalar bilinear a script checks Lemma~\ref{lem:fermp5} with explicit gamma matrices of $\mathbb R^6$ for four hundred random loops. Others compute $c_\Gamma$ in $d=4$ and $d=6$, with a Monte Carlo comparator which agrees to $0.01$. They also compute the ratios of the graphs of the defect two-point function with the trace of $d=4$. For the two bilinears with the volume element of the defect scripts compute $c_\Gamma$ with symbolic $d$, with explicit gamma matrices and by a Monte Carlo average which agrees to about two per cent. With explicit gamma matrices they also check the sign of the reflected loops. A further script checks with random couplings the closedness of $G'\hb$ for \eqref{eq:fermoddM} at a fixed small $\vep$, without separating the orders in $\vep$. It also checks the Gross--Neveu--Yukawa eigenvalues and the three symmetries. The asymmetry of the derivative is $7\cdot10^{-12}$, against a threshold of $10^{-6}$. A changed coefficient of a cross term raises it to $4\cdot10^{-5}$, and a non-symmetric map of $u_T$ to $0.2$. When we change the sign of the blocks of $u_T$ and $u_V$, the result is unchanged. For the surfaces below four dimensions scripts compute the graphs of \eqref{eq:fermbelowex} from the poles in position space and in momentum space and assemble \eqref{eq:fermbelowex} from them. The term $h^2$ they compare with its closed form from conformal perturbation theory. They check the regions of Proposition~\ref{prop:twoexp} on sample graphs, and they compare the representation with two exponents with a closed form of a loop with a scalar line. A further script computes the terms of order $h^2$ and $\lambda h$ of the example with $m=3$ of section~\ref{sec:fermbelow} and the value $\gamma_{\phi^6}=\tfrac97\vep$ (folder \texttt{fermions}).

\paragraph{Boundaries and couplings of weight zero.} A script checks for $p_c=2,4,6$ that the inner product of $(\vep+\Ec)W_0$ at the free defect tends to $\varpi_{p_c}c(0)$. It also lists the relevant restricted composites at codimension one. For the sextic Neumann boundary scripts enumerate the Wick contractions of the graphs of \eqref{eq:sexticbdy} and evaluate their poles in closed form with quadrature checks. They solve the renormalisation group equation as a series and integrate $G_0\hb$ to \eqref{eq:sexticPi}. They give the order in $\vep$ of the contribution of each neglected term at the ultraviolet zero. For boundaries with several fields a script compares the tensors of the graphs of the cubic boundary, and of the graph which generates the boundary coupling of the sextic bulk, with an enumeration of the Wick pairings. It uses random tensors invariant under $\mathsf J$. For the couplings of weight zero scripts check the composition of the restricted propagators of $\phi$ and $\pr_n\phi$ to $-\tfrac14\delta$ in two ways. They sum the chains of vertices of $\theta$ in momentum space and compare the gluing conditions with an independent solution of the gluing problem. As a control we add a contact term which breaks the scale invariance. They verify \eqref{eq:zerocheck} for all $\theta$, with an undressed inner product and undressed coefficients of the restricted fields as controls which fail. A script continues the rings of vertices of $\theta$ on $S^p$ to the line and finds that they vanish there for non-integer $p$, the last statement of Proposition~\ref{prop:zerofree}. At a point off the line, which we use as a control, the rings do not vanish. Further scripts check the formula for the constant in statement (i) of Lemma~\ref{lem:zerochain} on all tree clusters of up to five vertices for $p_c=3,5$ and list the trees with the constants $0$ and $-1$. They check the product formula in the proof of its statement (iii) by quadrature at non-integer dimensions (folder \texttt{boundaries\_and\_weight\_zero}).

\paragraph{Long-range models.} For the quartic ${\rm O}(N)$ coupling a script computes the two-point coefficient $8N(N+2)C_\phi^4$ and the coefficient $8(N+8)C_\phi^2$ of the operator product by explicit sums over tensors for $N\leq4$. It inserts the one-loop zero into Corollary~\ref{cor:LO} and reproduces \eqref{eq:lrON}, the values for $p=1,2,3$ and those of the Ising model. We compare them with the leading terms of~\cite[sec.~4]{Benfatto:2026esr} for $p=2,3$ and of~\cite{Fraser-Taliente:2026iuj} for $p=1,3$, with the values of the literature entered as data. It also checks the entries of table~\ref{tab:longrange}, the even relevant source and the marginal vectors of section~\ref{sec:lrdict}. A second script uses a general tensor coupling in the normalisation of the kinetic term and solves the one-loop equations for the zeros exactly. It agrees with the values of~\cite{Benfatto:2026esr} at the ${\rm O}(N)$ zero for $N=2,\dots,5$. These checks use the values $\varpi_p$ of the paper and have no control (folder \texttt{long\_range}).

\paragraph{Defects with a preferred direction.} For the example of section~\ref{sec:prefdir} two codes written independently compute $C_T$ and $C_V$ from the poles with the dimensionally continued propagator. One of them also computes $C_T$ from the logarithm in position space. A third script computes both coefficients at $\vep=0$ as the coefficients of the logarithm of a momentum cutoff. A further script expands the one-loop vector field with the propagator resummed in $v$, whose normalisation it takes as given. It reproduces $C_VH(h)v$ with a relative error which decreases as $v^2$. A Monte Carlo integration over $S^p\times S^p$ confirms the factor $(p-2)/p$ of the current block in Proposition~\ref{prop:prefdir} for $p=2,3,4$, at dimensions where the integrals converge. Further scripts compute the one-loop terms of degree five structure by structure and the two-loop terms of degree at most one in $v$. For the latter they use an infrared rearrangement and, for several graphs, two routings of the momenta. A separate script evaluates the graphs with subdivergences and the ladder again with Gamma functions alone. We solve the closedness of $G'\hb$ for two fields exactly modulo a prime, at $\vep=0$ and with the orders in $\vep$ linked. We use the equations of degree at most five into which the two-loop terms do not enter. We find that the terms of order zero of $G'$ on the cubic couplings are the multiples of $h\cdot h'$, where the ratio $C_V/C_T=\tfrac13$ is taken from the first scripts. For the inner product for two fields a script checks, with $\pi^2$ symbolic, its terms of lowest order, the equations which contain the terms of at most two loops, and its parity in the current coupling, by which the rotations of the plane extend it to all couplings. A rational Gram matrix with positive pivots certifies that its current entry is positive at the points $\vep^{1/2}x$. We then take random values modulo a prime for the terms of two to five loops which we did not compute and for $\pi^2$. With one set of random values, the part of these inner products which decides the definiteness is not restricted by the equations up to those which contain the terms of five loops. For three fields on the invariant subspace an exact check confirms three inner products, with these terms of three and four loops set to zero or to random integers. It confirms the equations through those with the terms of four loops, the orders $\vep^2$ and $\vep^3$ and the definiteness at the points $\vep^{1/2}x$ by Gram certificates. We detect a changed entry. Modulo a prime the same leading terms satisfy the equations which contain the terms of five loops, with zero and with random values of the terms we did not compute. The three inner products are constructed with $\pi^2$ in the two-loop terms replaced by $12337/1250$, and their terms beyond the leading ones belong to this value. The leading terms satisfy the equations through those with the terms of five loops also with $\pi^2$ replaced by $9.8696044$ and by another residue modulo the prime. Apart from the changed entry these checks have no control (folder \texttt{preferred\_direction}).

\paragraph{Lowest-order inner product.} We check with a script the values of the lowest-order inner product \eqref{eq:low} for $p\leq6$ and its signs for $p\leq8$. It computes the eigenvalues $\mu_0$, $\mu_1$ by quadrature on $S^p$ for $p=3,\dots,6$. It checks Lemma~\ref{lem:sym} on random data and the identity \eqref{eq:Ohat} with two couplings in exact arithmetic. It also checks the arithmetic of the coefficients of table~\ref{tab:cases} against a list of values computed from the same formula. The controls of this script concern Lemma~\ref{lem:sym} and \eqref{eq:Ohat}. A second script computes $\varpi_p$ from \eqref{eq:mu}, independently of \eqref{eq:low}. These checks concern the formulas of the paper and do not test the hypotheses (folder \texttt{lowest\_order\_inner\_product}).

\end{document}